%% file: main.tex
\pdfoutput=1
\documentclass[a4paper,11pt]{article}
\usepackage{jheppub}
\usepackage[T1]{fontenc}
\usepackage{amsmath}
\usepackage{amssymb}
\usepackage{amsfonts}
\usepackage{amsthm}
\usepackage{mathtools}
\usepackage{bm}

\usepackage{graphicx}
\usepackage{epstopdf}
\usepackage{subcaption}
\usepackage{overpic}
\usepackage{tikz}
\usepackage{ifthen}
\usetikzlibrary{calc,shapes.misc,shapes.geometric}

\usepackage{booktabs}
\usepackage{longtable}
\usepackage{fontawesome5}
\usepackage{multirow}
\usepackage{array}
\usepackage{tabularx}
\usepackage{dcolumn}

\usepackage{siunitx}
\usepackage{slashed}

\usepackage{hyperref}
\usepackage{cleveref}
\crefname{figure}{figure}{figures}
\Crefname{figure}{Figure}{Figures}
\crefname{appendix}{appendix}{appendices}
\Crefname{appendix}{Appendix}{Appendices}
\crefalias{subsection}{section}
\crefalias{subsubsection}{section}
\crefalias{paragraph}{section}
\usepackage{url}

\usepackage{float}
\usepackage{placeins}

\usepackage{enumitem}

\usepackage{xcolor}

\usepackage{comment}
\usepackage{soul}

\usepackage{caption}

\usepackage{ifthen}
\usepackage{xspace}

\usepackage{booktabs}
\usepackage{tikz}
\usetikzlibrary{decorations.pathmorphing,decorations.markings,arrows.meta}

\preprint{\begin{tabular}[t]{@{}r@{}}IRMP-CP3-26-42\\COMETA-2026-50\\IFJPAN-IV-2026-28\\TIF-UNIMI-2026-16\\MLQC4FC-2026-0013\\MCNET-26-40\end{tabular}}

\title{Physics simulations with MadGraph7
}

\author[a]{Spyros Argyropoulos,}
\author[b]{Valentin Durupt,}
\author[c]{Rikkert Frederix,}
\author[d]{Stefano Frixione,}
\author[b]{Theo Heimel,}
\author[e]{Valentin Hirschi,}
\author[f,g]{Lenart Jerala,}
\author[b,h,i]{Fabio Maltoni,}
\author[j]{Daniele Massaro,}
\author[b,k]{Olivier Mattelaer,}
\author[l]{Kentarou Mawatari,}
\author[m]{Luca Maxia,}
\author[i]{Davide Pagani,}
\author[n,o]{Tilman Plehn,}
\author[j]{Stefan Roiser,}
\author[p]{Richard Ruiz,}
\author[m]{Hua-Sheng Shao,}
\author[m,q]{Lukas Simon,}
\author[r]{Tim Stelzer,}
\author[j,s]{Franti\v{s}ek Stloukal,}
\author[q]{Paolo Torrielli,}
\author[t]{Andrea Valassi,}
\author[u,v]{Timea Vitos,}
\author[n]{Zenny Wettersten,}
\author[w,x]{Ramon Winterhalder}
\author[w,x]{and Marco Zaro}

\affiliation[a]{Department of Physics, Aristotle University of Thessaloniki, GR-54124 Thessaloniki, Greece}
\affiliation[b]{Centre for Cosmology, Particle Physics and Phenomenology (CP3), Universit\'e catholique de Louvain, Chemin du Cyclotron 2, B-1348 Louvain-la-Neuve, Belgium}
\affiliation[c]{Department of Physics, Lund University, S\"olvegatan 14A, SE-223 62 Lund, Sweden}
\affiliation[d]{INFN, Sezione di Genova, Via Dodecaneso 33, I-16146 Genova, Italy}
\affiliation[e]{Albert Einstein Center for Fundamental Physics, Institute for Theoretical Physics, University of Bern, Sidlerstrasse 5, CH-3012 Bern, Switzerland}
\affiliation[f]{Jo\v{z}ef Stefan Institute, Jamova cesta 39, SI-1000 Ljubljana, Slovenia}
\affiliation[g]{Faculty of Mathematics and Physics, University of Ljubljana, Jadranska ulica 19, SI-1000 Ljubljana, Slovenia}
\affiliation[h]{Dipartimento di Fisica e Astronomia, Universit\`a di Bologna, Via Irnerio 46, I-40126 Bologna, Italy}
\affiliation[i]{INFN, Sezione di Bologna, Via Irnerio 46, I-40126 Bologna, Italy}
\affiliation[j]{CERN, Information Technology Department, CH-1211 Geneva 23, Switzerland}
\affiliation[k]{Center for High Performance Computing and Mass Storage (CISM), Universit\'e catholique de Louvain, Place Louis Pasteur 3, B-1348 Louvain-la-Neuve, Belgium}
\affiliation[l]{Faculty of Education, Iwate University, Morioka, Iwate 020-8550, Japan}
\affiliation[m]{Laboratoire de Physique Th\'eorique et Hautes Energies (LPTHE), UMR 7589, Sorbonne Universit\'e et CNRS, 4 place Jussieu, 75252 Paris Cedex 05, France}
\affiliation[n]{Institut f\"ur Theoretische Physik, Universit\"at Heidelberg, Philosophenweg 16, D-69120 Heidelberg, Germany}
\affiliation[o]{Interdisciplinary Center for Scientific Computing (IWR), Universit\"at Heidelberg, Germany}
\affiliation[p]{Institute of Nuclear Physics, Polish Academy of Sciences, ul.~Radzikowskiego 152, PL-31-342 Krak\'ow, Poland}
\affiliation[q]{Dipartimento di Fisica, Universit\`a di Torino and INFN, Sezione di Torino, Via P.~Giuria 1, I-10125 Torino, Italy}
\affiliation[r]{University of Illinois at Urbana-Champaign, 61820, Illinois, US}
\affiliation[s]{Sorbonne Universit\'e, CNRS, LIP6, Paris, 75005, France}
\affiliation[t]{CERN, Experimental Physics Department, CH-1211 Geneva 23, Switzerland}
\affiliation[u]{Institute for Theoretical Physics, ELTE E\"otv\"os Lor\'and University, P\'azm\'any P\'eter s\'et\'any 1/A, H-1117 Budapest, Hungary}
\affiliation[v]{Department of Physics and Astronomy, Uppsala University, Box 516, SE-751 20 Uppsala, Sweden}
\affiliation[w]{TIFLab, Dipartimento di Fisica, Universit\`a degli Studi di Milano, Via Celoria 16, I-20133 Milano, Italy}
\affiliation[x]{INFN, Sezione di Milano, Via Celoria 16, I-20133 Milano, Italy}

\emailAdd{olivier.mattelaer@uclouvain.be}
\emailAdd{rikkert.frederix@fysik.lu.se}
\emailAdd{marco.zaro@unimi.it}
\emailAdd{Stefano.Frixione@cern.ch}
\emailAdd{fabio.maltoni@uclouvain.be}
\emailAdd{tstelzer@illinois.edu}

\abstract{
We present MadGraph7, the successor of MadGraph5\_aMC@NLO. Like the latter program, it automates the computation of cross sections and the generation of events in user-defined theories, at the leading and next-to-leading order, with matching to parton showers and merging across jet multiplicities. In order to meet the computing needs of the High-Luminosity LHC, leading-order event generation has been rebuilt: matrix-element evaluation and phase-space sampling run on vector CPUs and on GPUs, neural importance sampling is part of the default workflow, and recursive, leading-colour-sampled amplitudes extend the reach to higher multiplicities. These developments leave the unweighted events distributed according to the exact matrix elements, while their generation for multi-jet LHC processes is around two orders of magnitude faster than before, on both architectures. At the next-to-leading order, where GPUs and neural sampling are not yet used, the subtraction, matching, and merging methods are still based on standard methodologies, but with faster implementations, new options to reduce the fraction of negative weights, and reformulated Monte Carlo counterterms. This paper is also the first comprehensive description of the MadGraph framework since 2014, and chiefly describes the physics features added since then, notably electroweak and mixed QCD–electroweak corrections, lepton and ultra-peripheral collisions, loop-induced processes, polarised predictions and quarkonium production.}

\input{definition_global.inc}
\input{definition.inc}
\showstatusfalse

\begin{document}

\maketitle
\flushbottom

\clearpage
\input{section_introduction}
\input{sub_collider_simulation}

\clearpage
\input{section_matrix_elements}
\input{sub_gauge}
\input{sub_madmatrix}

\input{sub_recursion}
\input{sub_polarization}
\input{sub_bsm}
\input{sub_quarkonia}
\input{sub_loop}

\clearpage
\input{section_lo_generation}
\input{sub_madspace}
\input{sub_madnis}
\input{sub_gpu_benchmark}
\input{sub_amplicol}
\input{sub_mlm}

\clearpage
\input{section_nlo_qcd}
\input{sub_fks_born}
\input{sub_virt_trick}
\input{sub_mc_counterterm}
\input{sub_nlo_acceleration}
\input{sub_fxfx}

\input{sub_negative_weights}
\input{sub_polarization_nlo.tex}
\input{sub_loop_induced}

\clearpage
\input{section_nlo_ew}
\input{sub_sudakov}
\clearpage
\input{sub_lepton}

\clearpage
\input{section_tools}
\input{sub_reweighting}
\input{sub_madstr}
\input{sub_madspin}
\input{sub_quantum_info}
\input{sub_upc_pdf}
\input{sub_madboard}

\clearpage
\input{sub_ml}

\clearpage
\input{section_conclusion}

\clearpage
\acknowledgments

{\emergencystretch=2em
The breadth of the MG endeavour has benefitted from collaboration at different levels with several people in the HEP community. In particular
we are grateful to
Johan Alwall,
Federico Ambrogi,
Rafael Aoude,
Chiara Arina,
Pierre Artoisenet,
Mihailo Backovi\'c,
Luca Beccatini,
Josh Bendavid,
Dipesh Bhandari,
Saptaparna Bhattacharya,
Bu\u{g}ra Bilin,
Enrico Bothmann,
Ilaria Brivio,
Diogo Buarque Franzosi,
Anja Butter,
Stefano Carrazza,
Juxiao Che,
Andrew Cheek,
Taylor Childers,
Jin Choi,
Guglielmo Coloretti,
Alice Colpani Serri,
Eric Conte,
Kyle Cranmer,
Nicolas Cr\'epet,
Juan Cruz-Martinez,
Priscila de Aquino,
Giovanni De Crescenzo,
J\'er\^ome de Favereau,
C\'eline Degrande,
Morgan Del Gratta,
Pavel Demin,
David d'Enterria,
Simon de Visscher,
Mattia Di Mauro,
Claude Duhr,
Gauthier Durieux,
Hesham El Faham,
Saad El Farkh,
Laurence Field,
Chris Flett,
Carlo Flore,
Veronica Fossa,
Damien Fran\c{c}ois,
Benjamin Fuks,
Maria Vittoria Garzelli,
Leif Gellersen,
Stephan Hageb\"ock,
Kaoru Hagiwara,
Jan Heisig,
Michel Herquet,
Walter Hopkins,
Lucien Huber,
Nathan Huetsch,
Shahriar Iravanian,
Joshua Isaacson,
Sho Iwamoto,
Sihyun Jeon,
Fabienne J\'ez\'equel,
Junichi Kanzaki,
Daniel Kiko\l{}a,
Kyoungchul Kong,
Ullrich K\"othe,
Claudius Krause,
Aleksander Kusina,
Jean-Philippe Lansberg,
Congqiao Li,
Andrew Lifson,
Gian Marco Lucchetti,
Yang Ma,
Zachary Marschal,
Michelangelo Mangano,
Laboni Manna,
Luca Mantani,
Javier Mari\~no Villadamigo,
Zach Marshall,
Antony Martini,
Mathew McCaskey,
Ken Mimasu,
Manimala Mitra,
Gopolang Mohlabeng,
Tetiana Moskalets,
Miha Mu\v{s}kinja,
Jasmina Nasufi,
Nathan Nichols,
Filip Optolowicz,
Kiran Ostrolenk,
Andreas Papaefstathiou,
Andrew Papanastasiou,
Philipp Pigard,
Roberto Pittau,
Stefan Prestel,
Christian Preuss,
David Rainwater,
Ben Ruijl,
Anton Safronov,
Dario Satco,
Daniel Schiller,
Nikita Schmal,
Robert Sch\"ofbeck,
Michele Selvaggi,
Ambresh Shivaji,
Malin Sj\"odahl,
David Smith,
J{\o}rgen Teig,
Simone Tentori,
Konstantinos Theofilatos,
Ameya Thete,
Riccardo Torre,
Ioannis Tsinikos,
Eleni Vryonidou,
Carl Vuosalo,
Bryan Webber,
Marius Wiesemann,
Cen Zhang
and Xiaoran Zhao
for their contributions to the project,
for their collaboration on the developments presented here
and for many useful discussions over the years.\par}
We also thank the Monte Carlo generator groups of the ATLAS and CMS collaborations,
and the MCnet network, in particular the \pythia{}8 authors,
for their feedback and their long-standing collaboration.

We thank the Universit\`a degli Studi di Milano and INFN Milano, the LHC Physics Centre at CERN (LPCC) and the Institut f\"ur Theoretische Physik of Heidelberg University for hospitality and financial support during the MadGraph meetings, where part of this work was started and carried out.

Computational resources have been provided by the Consortium des \'Equipements de Calcul Intensif (C\'ECI), funded by the Fonds de la Recherche Scientifique de Belgique (F.R.S.-FNRS) under Grant No.~2.5020.11 and by the Walloon Region.
We also acknowledge the usage of computing resources hosted at CERN, through the CERN IT Department and through the Next Generation Triggers project (grant agreement SIF-2023-004), and the usage of the INFN Milan computing farm Galileo.
We thank the IRMP institute (UCLouvain) for its help with the purchase of \acr{GPU} hardware,
and the NLOAccess platform~\cite{Flore:2023dps} for giving online access to the code.

VD is supported by an FSR grant from UCLouvain.
TH is supported by the PDR-Weave grant FNRS-DFG No.~T019324F (40020485).
VH acknowledges support from the Swiss National Science Foundation under grant PCEFP2\_203335.
The MadGraph collaboration, and in particular FM, OM and TH, is supported by the F.R.S.-FNRS (Belgian National Scientific Research Fund) IISN project 4.4503.16 (MaxLHC).
The work of DM, FS and SR is supported by the Eric \& Wendy Schmidt Fund for Strategic Innovation through the CERN Next Generation Triggers project (grant agreement SIF-2023-004).
KM is supported by JSPS Grant-in-Aid for Scientific Research (KAKENHI) Grants No.~21H01077, No.~23K20840, No.~24K07032, and No.~26K00694.
The work of LM, HSS and LS is supported by the ERC (grant 101041109 ``BOSON'') and the French ANR (grant ANR-20-CE31-0015, ``PrecisOnium'').
DP and MZ acknowledge the financial support by the MUR (Italy), with funds of the European Union (NextGenerationEU), through the PRIN2022 grant 2022EZ3S3F.
TP and the Heidelberg group are supported by the KISS consortium (05D23GU4) funded by BMFTR in the ErUM-Data action plan and the Deutsche Forschungsgemeinschaft (DFG, German Research Foundation) under grant 396021762 -- TRR~257 \textsl{Particle Physics Phenomenology after the Higgs Discovery}.
RR acknowledges the support of the Narodowe Centrum Nauki (NCN) under Grant No.~2023/49/B/ST2/04330 (SNAIL).
TV is supported by the Swedish Research Council (Vetenskapsr\aa{}det) under grant VR2023-00221.
This article is based upon work from the COST Actions MLQC4FC (CA22130) and COMETA (CA24146), supported by COST (European Cooperation in Science and Technology).
This project has received funding from the European Union's Horizon Europe research and innovation programme under the grant agreement No.~101292522 (HADRON-2030) in order to contribute to the EU Virtual Accesses NLOAccess.
This project has also received funding from the Agence Nationale de la Recherche (ANR) via the grants ANR-20-CE31-0015 (``PrecisOnium''), and via the IDEX Paris-Saclay ``Investissements d'Avenir'' (ANR-11-IDEX-0003-01) through the GLUODYNAMICS project funded by the ``P2IO LabEx (ANR-10-LABX-0038)''.

The \mg{} project started long before the advent of agentic coding.
In its final months, coding agents were used to very different extents by the authors, from essentially no assistance to extended agentic workflows, which extended the scope and the depth of some parts of the project.
The authors take full responsibility for the code and for the content of this paper.

\subsection*{Disclaimer}
\begin{figure}[H]
  \centering
  \begin{minipage}{0.35\textwidth}
    \includegraphics[width=\linewidth]{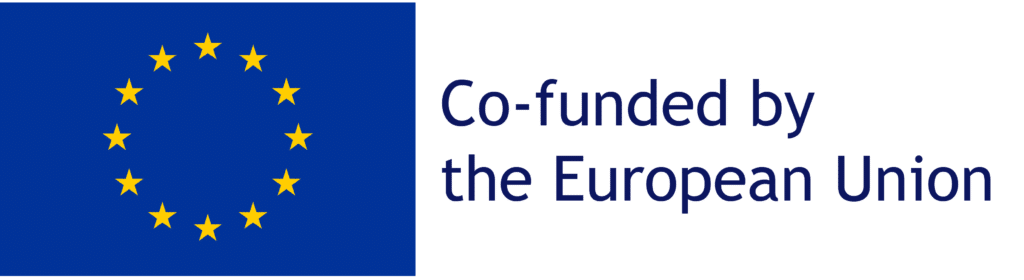}
  \end{minipage}
  \hfill
  \begin{minipage}{0.6\textwidth}
    Co-funded by the European Union. Views and opinions expressed are however those of the author(s) only and do not necessarily reflect those of the European Union, the European Research Executive Agency (REA) or the European Research Council Executive Agency (ERCEA). Neither the European Union nor the granting authorities can be held responsible for them.
  \end{minipage}
\end{figure}

\appendix
\crefalias{section}{appendix}

\clearpage
\input{app_capabilities}
\clearpage
\input{app_madevent_ps}
\clearpage
\input{app_ci}
\clearpage
\input{app_acronyms}

\clearpage
\bibliographystyle{JHEP}
\bibliography{biblio.bib}

\end{document}

%% file: definition_global.inc
\newcommand{\mg}{\texttt{MadGraph7}}
\newcommand{\mgamcfull}{\texttt{MadGraph5\_aMC@NLO}}
\newcommand{\mgamc}{\texttt{MG5aMC}}

\newcommand{\madspin}{\texttt{MadSpin}}
\newcommand{\madmatrix}{\texttt{MadMatrix}}
\newcommand{\madgraphfourgpu}{\texttt{MadGraph4GPU}}
\newcommand{\cudacpp}{\texttt{CUDACPP}}
\newcommand{\pepper}{\texttt{Pepper}}
\newcommand{\madspace}{\texttt{MadSpace}}
\newcommand{\madnis}{\texttt{MadNIS}}
\newcommand{\madboard}{\texttt{MadBoard}}
\newcommand{\muF}{\mu_{\rm F}}
\newcommand{\muR}{\mu_{\rm R}}
\newcommand{\HT}{H_T}
\newcommand{\madagents}{\texttt{MadAgents}}
\newcommand{\rootx}{\texttt{ROOT}}
\newcommand{\madevent}{\texttt{MadEvent}}
\newcommand{\madonia}{\texttt{MadOnia}}

\newcommand{\madstr}{\texttt{MadSTR}}
\newcommand{\amplicol}{\texttt{AmpliCol}}
\newcommand{\fxfx}{\acr{FxFx}}
\newcommand{\mlm}{\acr{MLM}}
\newcommand{\mcatnlo}{MC@NLO}

\newcommand{\madloop}{\texttt{MadLoop}}
\newcommand{\madfks}{\texttt{MadFKS}}
\newcommand{\madvfold}{\texttt{MadVfold}}

\newcommand{\aloha}{\texttt{ALOHA}}

\newcommand{\madtrex}{\texttt{MadtRex}}

\newcommand{\alpgen}{\texttt{ALPGEN}}

\newcommand{\powheg}{\texttt{POWHEG}}

\newcommand{\helac}{\texttt{HELAC}}
\newcommand{\openloops}{\texttt{OpenLoops}}

\newcommand{\helaconia}{\texttt{HELAC-Onia}}

\newcommand{\cuttools}{\texttt{CutTools}}
\newcommand{\ninja}{\texttt{Ninja}}
\newcommand{\oneloopmaster}{\texttt{OneLOopMaster}}
\newcommand{\ninjars}{\texttt{NinjaRS}}
\newcommand{\ninjaall}{\texttt{Ninja[RS]}}
\newcommand{\tirust}{\texttt{TIRust}}
\newcommand{\rust}{\texttt{Rust}}
\newcommand{\fortran}{\texttt{Fortran}}
\newcommand{\python}{\texttt{Python}}
\newcommand{\cpp}{\texttt{C++}}
\newcommand{\pytorch}{\texttt{PyTorch}}
\newcommand{\numpy}{\texttt{NumPy}}
\newcommand{\nnpdf}{\texttt{NNPDF}}

\newcommand{\iregi}{\texttt{IREGI}}

\newcommand{\collier}{\texttt{COLLIER}}

\newcommand{\pythia}{\texttt{Pythia}}
\newcommand{\herwig}{\texttt{Herwig7}}
\newcommand{\sherpa}{\texttt{Sherpa}}

\newcommand{\delphes}{\texttt{Delphes}}
\newcommand{\fastjet}{\texttt{FastJet}}
\newcommand{\rivet}{\texttt{Rivet}}
\newcommand{\maddm}{\texttt{MadDM}}
\newcommand{\maddump}{\texttt{MadDump}}
\newcommand{\ma}{\texttt{MadAnalysis5}}

\newcommand{\lhapdf}{\texttt{LHAPDF}}

\newcommand{\gammaupc}{\texttt{gamma-UPC}}

\newcommand{\ufo}{\texttt{UFO}}
\newcommand{\feynrules}{\texttt{FeynRules}}
\newcommand{\nloct}{\texttt{NLOCT}}

\newcommand{\hepmc}{\texttt{HepMC}}

\newcommand{\OM}[1]{{\color{red}{OM:#1}}}
\newcommand{\VH}[1]{{\color{blue}{VH:#1}}}
\newcommand{\RF}[1]{{\color{green!50!black}\bfseries RF: #1}}
\newcommand{\dmass}[1]{{\color{red!40!blue}\small\sffamily DM -- #1}}
\newcommand{\code}[1]{\texttt{#1}}
\newcommand{\MZ}[1]{{\color{pink}{MZ:#1}}}
\newcommand{\FM}[1]{{\color{blue}{FM:#1}}}
\newcommand{\KM}[1]{{\color{orange!80!black}{KM:#1}}}
\newcommand{\SF}[1]{{\color{cyan!60!black}{SF:#1}}}

%% file: definition.inc
\newcommand{\alphas}{\alpha_s}
\newcommand{\msb}{\overline{\textrm{MS}}}
\newcommand{\gmu}{G_{\mu}}

\newcommand{\newms}{\texttt{MadSpin2}}

\newcommand{\rambo}{\texttt{RAMBO}}
\newcommand{\helas}{\texttt{HELAS}}
\newcommand{\mgplain}{\texttt{MadGraph}}
\newcommand{\tearex}{\texttt{TEAREX}}
\newcommand{\umami}{\texttt{UMAMI}}
\newcommand{\pyamplicol}{\texttt{pyAmpliCol}}
\newcommand{\amcfast}{\texttt{aMCfast}}
\newcommand{\pineappl}{\texttt{PineAPPL}}
\newcommand{\madflow}{\texttt{MadFlow}}

\DeclareMathOperator{\Tr}{Tr}

\soulregister{\cite}{7}
\soulregister{\cref}{7}
\soulregister{\Cref}{7}
\soulregister{\mg}{0}
\soulregister{\madloop}{0}
\newcolumntype{?}{!{\color{black!25}\vrule width 0.4pt}}

\makeatletter
\def\acr@list{}
\newcommand{\defacronym}[5][]{%
  \expandafter\gdef\csname acr@short@#2\endcsname{#3}%
  \expandafter\gdef\csname acr@long@#2\endcsname{#4}%
  \expandafter\gdef\csname acr@plural@#2\endcsname{#5}%
  \if\relax\detokenize{#1}\relax
    \g@addto@macro\acr@list{\acr@row{#2}{#3}{#4}}%
  \else
    \g@addto@macro\acr@list{\acr@row{#2}{#3}{#1}}%
  \fi}
\newcommand{\acr@blacklink}[2]{\begingroup\hypersetup{linkcolor=black}#1{#2}\endgroup}
\newcommand{\acr@link}[2]{\acr@blacklink{\hyperlink{acr:#1}}{#2}}
\newcommand{\acr@first}[1]{\phantomsection\label{acrfirst:#1}%
  \global\expandafter\let\csname acr@used@#1\endcsname\@empty}
\newcommand{\acrshortonly}[1]{\expandafter\gdef\csname acr@plain@#1\endcsname{}}
\DeclareRobustCommand{\acr}[1]{%
  \ifcsname acr@long@#1\endcsname
    \ifcsname acr@used@#1\endcsname\acr@link{#1}{\csname acr@short@#1\endcsname}%
    \else\acr@first{#1}%
      \ifcsname acr@plain@#1\endcsname\acr@link{#1}{\csname acr@short@#1\endcsname}%
      \else\csname acr@long@#1\endcsname\ (\acr@link{#1}{\csname acr@short@#1\endcsname})\fi\fi
  \else\textbf{??#1}\PackageWarning{acr}{undefined acronym #1}\fi}
\DeclareRobustCommand{\acrpl}[1]{%
  \ifcsname acr@long@#1\endcsname
    \ifcsname acr@used@#1\endcsname\acr@link{#1}{\csname acr@short@#1\endcsname s}%
    \else\acr@first{#1}%
      \ifcsname acr@plain@#1\endcsname\acr@link{#1}{\csname acr@short@#1\endcsname s}%
      \else\csname acr@plural@#1\endcsname\ (\acr@link{#1}{\csname acr@short@#1\endcsname s})\fi\fi
  \else\textbf{??#1}\PackageWarning{acr}{undefined acronym #1}\fi}
\newcommand{\acr@row}[3]{%
  \raisebox{\ht\strutbox}[0pt][0pt]{\hypertarget{acr:#1}{}}%
  \ifcsname acr@used@#1\endcsname\expandafter\@firstoftwo\else\expandafter\@secondoftwo\fi
    {\acr@blacklink{\hyperref[acrfirst:#1]}{#2} & #3 & \pageref{acrfirst:#1} \\}%
    {#2 & #3 & -- \\}}
\newcommand{\acronymtable}{%
  \begin{longtable}{l p{0.62\textwidth} r}
  \toprule Acronym & Meaning & First use (page) \\ \midrule \endhead \bottomrule \endfoot
  \acr@list
  \end{longtable}}
\let\sym@muR\muR \let\sym@muF\muF \let\sym@HT\HT
\newcommand{\sym@link}[2]{\@ifnextchar^{\sym@linksup{#1}{#2}}{\sym@linkbox{#1}{#2}{}}}
\def\sym@linksup#1#2^#3{\sym@linkbox{#1}{#2}{^{#3}}}
\newcommand{\sym@linkbox}[3]{\mathord{\text{\begingroup\hypersetup{linkcolor=.}\hyperlink{sym:#1}{$#2#3$}\endgroup}}}
\DeclareRobustCommand{\muR}{\sym@link{muR}{\sym@muR}}
\DeclareRobustCommand{\muF}{\sym@link{muF}{\sym@muF}}
\DeclareRobustCommand{\HT}{\sym@link{HT}{\sym@HT}}
\newcommand{\symbolentry}[1]{\raisebox{\ht\strutbox}[0pt][0pt]{\hypertarget{sym:#1}{}}$\csname sym@#1\endcsname$}
\makeatother
\defacronym[Artificial Intelligence]{AI}{AI}{artificial intelligence}{artificial intelligences}
\defacronym[Application Programming Interface]{API}{API}{application programming interface}{application programming interfaces}
\defacronym[Advanced Vector eXtensions]{AVX}{AVX}{Advanced Vector Extensions}{Advanced Vector Extensions}
\defacronym[Brookhaven National Laboratory]{BNL}{BNL}{Brookhaven National Laboratory}{Brookhaven National Laboratories}
\defacronym[Beyond-the-Standard-Model]{BSM}{BSM}{beyond-the-Standard-Model}{beyond-the-Standard-Models}
\defacronym[Charge Form Factor]{ChFF}{ChFF}{charge form factor}{charge form factors}
\defacronym[Clauser--Horne--Shimony--Holt inequality~\cite{Clauser:1969ny}]{CHSH}{CHSH}{Clauser--Horne--Shimony--Holt}{Clauser--Horne--Shimony--Holts}
\defacronym[Continuous Integration]{CI}{CI}{continuous integration}{continuous integrations}
\defacronym[Catani--Krauss--Kuhn--Webber method~\cite{Catani:2001cc,Krauss:2002up}]{CKKW}{CKKW}{Catani--Krauss--Kuhn--Webber}{Catani--Krauss--Kuhn--Webbers}
\defacronym[Cabibbo--Kobayashi--Maskawa matrix~\cite{Cabibbo:1963yz,Kobayashi:1973fv}]{CKM}{CKM}{Cabibbo--Kobayashi--Maskawa}{Cabibbo--Kobayashi--Maskawas}
\defacronym[Compact LInear Collider]{CLIC}{CLIC}{Compact Linear Collider}{Compact Linear Colliders}
\defacronym[Complex-Mass]{CM}{CM}{complex-mass}{complex-mass}
\defacronym[Central Processing Unit]{CPU}{CPU}{central processing unit}{central processing units}
\defacronym[Dokshitzer--Gribov--Lipatov--Altarelli--Parisi \mbox{evolution}~\cite{Gribov:1972ri,Altarelli:1977zs,Dokshitzer:1977sg}]{DGLAP}{DGLAP}{Dokshitzer--Gribov--Lipatov--Altarelli--Parisi}{Dokshitzer--Gribov--Lipatov--Altarelli--Parisi}
\defacronym[Del Duca--Dixon--Maltoni basis~\cite{DelDuca:1999iql,DelDuca:1999rs}]{DDM}{DDM}{Del Duca--Dixon--Maltoni}{Del Duca--Dixon--Maltoni}
\defacronym[Deep-Inelastic Scattering]{DIS}{DIS}{deep-inelastic scattering}{deep-inelastic scatterings}
\defacronym[Double Logarithms]{DL}{DL}{double logarithms}{double logarithms}
\defacronym[Denner--Pozzorini method~\cite{Denner:2000jv,Denner:2001gw}]{DP}{DP}{Denner--Pozzorini}{Denner--Pozzorini}
\defacronym[Diagram Removal]{DR}{DR}{diagram removal}{diagram removals}
\defacronym[Diagram Subtraction]{DS}{DS}{diagram subtraction}{diagram subtractions}
\defacronym[Electric Dipole Form Factor]{EDFF}{EDFF}{electric dipole form factor}{electric dipole form factors}
\defacronym[Effective Field Theory]{EFT}{EFT}{effective field theory}{effective field theories}
\defacronym[Equivalent Photon Approximation]{EPA}{EPA}{equivalent photon approximation}{equivalent photon approximations}
\defacronym[Effective Vector-boson Approximation]{EVA}{EVA}{effective vector-boson approximation}{effective vector-boson approximations}
\defacronym[ElectroWeak]{EW}{EW}{electroweak}{electroweaks}
\defacronym[ElectroWeak Sudakov Logarithms]{EWSL}{EWSL}{electroweak Sudakov logarithms}{electroweak Sudakov logarithms}
\defacronym[Future Circular Collider, electron--positron stage]{FCCee}{FCC-ee}{Future Circular Collider, electron--positron stage}{Future Circular Collider, electron--positron stages}
\defacronym[Feynman-Diagram]{FD}{FD}{Feynman-diagram}{Feynman-diagrams}
\defacronym[Frixione--Kunszt--Signer method~\cite{Frixione:1995ms,Frixione:1997np}]{FKS}{FKS}{Frixione--Kunszt--Signer}{Frixione--Kunszt--Signers}
\defacronym[Frixione--Laenen--Motylinski--Webber method~\cite{Frixione:2007zp}]{FLMW}{FLMW}{Frixione--Laenen--Motylinski--Webber}{Frixione--Laenen--Motylinski--Webbers}
\defacronym[Floating Point]{FP}{FP}{floating point}{floating points}
\defacronym[Final-State Radiation]{FSR}{FSR}{final-state radiation}{final-state radiations}
\defacronym[Frederix--Frixione method~\cite{Frederix:2012ps}]{FxFx}{FxFx}{Frederix--Frixione}{Frederix--Frixione}
\defacronym[Graphics Processing Unit]{GPU}{GPU}{graphics processing unit}{graphics processing units}
\defacronym[High-Performance Computing]{HPC}{HPC}{high-performance computing}{high-performance computing}
\defacronym[International Linear Collider]{ILC}{ILC}{International Linear Collider}{International Linear Colliders}
\defacronym[InfraRed]{IR}{IR}{infrared}{infrareds}
\defacronym[Initial-State Radiation]{ISR}{ISR}{initial-state radiation}{initial-state radiations}
\defacronym[Leading Colour]{LC}{LC}{leading colour}{leading colours}
\defacronym[Long-Distance Matrix Element]{LDME}{LDME}{long-distance matrix element}{long-distance matrix elements}
\defacronym[Large Hadron Collider]{LHC}{LHC}{Large Hadron Collider}{Large Hadron Colliders}
\defacronym[Les Houches Event]{LHE}{LHE}{Les Houches Event}{Les Houches Events}
\defacronym[Leading Logarithmic]{LL}{LL}{leading logarithmic}{leading logarithmics}
\defacronym[Leading-Logarithmic Approximation]{LLA}{LLA}{leading-logarithmic approximation}{leading-logarithmic approximations}
\defacronym[Large Language Model]{LLM}{LLM}{large language model}{large language models}
\defacronym[Leading Order]{LO}{LO}{leading order}{leading orders}
\defacronym[Monte Carlo]{MC}{MC}{Monte Carlo}{Monte Carlos}
\defacronym[Machine Learning]{ML}{ML}{machine learning}{machine learnings}
\defacronym[Michelangelo L. Mangano method~\cite{Mangano:2002ea,Mangano:2006rw}]{MLM}{MLM}{Michelangelo L. Mangano}{Michelangelo L. Mangano}
\defacronym[Next-to-Leading Colour]{NLC}{NLC}{next-to-leading colour}{next-to-leading colours}
\defacronym[Next-to-Leading Logarithmic]{NLL}{NLL}{next-to-leading logarithmic}{next-to-leading logarithmics}
\defacronym[Next-to-Leading Order]{NLO}{NLO}{next-to-leading order}{next-to-leading orders}
\defacronym[Next-to-Next-to-Leading Order]{NNLO}{NNLO}{next-to-next-to-leading order}{next-to-next-to-leading orders}
\defacronym[Non-Relativistic QCD]{NRQCD}{NRQCD}{non-relativistic QCD}{non-relativistic QCDs}
\defacronym[Non-Relativistic QED]{NRQED}{NRQED}{non-relativistic QED}{non-relativistic QEDs}
\defacronym[Non-Uniform Memory Access]{NUMA}{NUMA}{non-uniform memory access}{non-uniform memory accesses}
\defacronym[Ossola--Papadopoulos--Pittau method~\cite{Ossola:2006us}]{OPP}{OPP}{Ossola--Papadopoulos--Pittau}{Ossola--Papadopoulos--Pittaus}
\defacronym[On-Shell]{OS}{OS}{on-shell}{on-shells}
\defacronym[Parton Distribution Function]{PDF}{PDF}{parton distribution function}{parton distribution functions}
\defacronym[Positive Partial Transpose]{PPT}{PPT}{positive partial transpose}{positive partial transposes}
\defacronym[Parton Shower]{PS}{PS}{parton shower}{parton showers}
\defacronym[Quantum ChromoDynamics]{QCD}{QCD}{quantum chromodynamics}{quantum chromodynamics}
\defacronym[Quantum ElectroDynamics]{QED}{QED}{quantum electrodynamics}{quantum electrodynamics}
\defacronym[Quantum Field Theory]{QFT}{QFT}{quantum field theory}{quantum field theories}
\defacronym[Quantum Information]{QI}{QI}{quantum information}{quantum informations}
\defacronym[Relativistic Heavy Ion Collider]{RHIC}{RHIC}{Relativistic Heavy Ion Collider}{Relativistic Heavy Ion Colliders}
\defacronym[Single-Diagram Enhanced]{SDE}{SDE}{single-diagram enhanced}{single-diagram enhanced}
\defacronym[Single Instruction, Multiple Data]{SIMD}{SIMD}{single instruction, multiple data}{single instruction, multiple data}
\defacronym[Single Instruction, Multiple Threads]{SIMT}{SIMT}{single instruction, multiple threads}{single instruction, multiple threads}
\defacronym[Single Instruction, Single Datum]{SISD}{SISD}{single instruction, single datum}{single instruction, single datum}
\defacronym[Single Logarithms]{SL}{SL}{single logarithms}{single logarithms}
\defacronym[Standard Model]{SM}{SM}{Standard Model}{Standard Models}
\defacronym[Standard Model Effective Field Theory]{SMEFT}{SMEFT}{Standard Model effective field theory}{Standard Model effective field theories}
\defacronym[Single Parton Scattering]{SPS}{SPS}{single parton scattering}{single parton scatterings}
\defacronym[Streaming SIMD Extensions]{SSE}{SSE}{Streaming SIMD Extensions}{Streaming SIMD Extensions}
\defacronym[Tensor-Integral Reduction]{TIR}{TIR}{tensor-integral reduction}{tensor-integral reductions}
\defacronym[Transverse-Momentum-Dependent]{TMD}{TMD}{transverse-momentum-dependent}{transverse-momentum-dependents}
\defacronym[Universal FeynRules Output~\cite{Degrande:2011ua,Darme:2023jdn}]{UFO}{UFO}{Universal FeynRules Output}{Universal FeynRules Outputs}
\defacronym[Ultra-Peripheral Collision]{UPC}{UPC}{ultra-peripheral collision}{ultra-peripheral collisions}
\defacronym[UltraViolet]{UV}{UV}{ultraviolet}{ultraviolets}
\defacronym[Vector-Boson Fusion]{VBF}{VBF}{vector-boson fusion}{vector-boson fusions}
\defacronym[Vector-Boson Scattering]{VBS}{VBS}{vector-boson scattering}{vector-boson scatterings}
\defacronym[Weizs\"acker--Williams Approximation~\cite{vonWeizsacker:1934nji,Williams:1934ad}]{WWA}{WWA}{Weizs\"acker--Williams approximation}{Weizs\"acker--Williams approximations}
\defacronym[Yennie--Frautschi--Suura approach~\cite{Yennie:1961ad}]{YFS}{YFS}{Yennie--Frautschi--Suura}{Yennie--Frautschi--Suuras}
\defacronym[Zero-Degree Calorimeter]{ZDC}{ZDC}{zero-degree calorimeter}{zero-degree calorimeters}
\acrshortonly{CHSH}
\acrshortonly{CKKW}
\acrshortonly{CKM}
\acrshortonly{DDM}
\acrshortonly{DGLAP}
\acrshortonly{DP}
\acrshortonly{FKS}
\acrshortonly{FLMW}
\acrshortonly{FxFx}
\acrshortonly{MLM}
\acrshortonly{OPP}
\acrshortonly{YFS}

\makeatletter
\newcount\contrib@head
\newcommand{\contributors}[1]{%
  \immediate\write\@auxout{\string\contrib@set{\the\contrib@head}{\unexpanded{#1}}}%
  \addtocontents{sts}{\protect\statuscontribentry{\status@secnum}{\unexpanded\expandafter{\status@sectitle}}{\unexpanded{#1}}{\unexpanded\expandafter{\status@sechref}}}}
\newcommand{\contrib@set}[2]{\expandafter\gdef\csname contrib@list@#1\endcsname{#2}}
\newcommand{\contribsymbol}{\ensuremath{\ast}}
\newcommand{\contrib@mark}{%
  \@ifundefined{contrib@list@\the\contrib@head}{}%
    {\begingroup\let\thefootnote\contribsymbol
     \expandafter\let\expandafter\contrib@tmp\csname contrib@list@\the\contrib@head\endcsname
     \expandafter\in@\expandafter,\expandafter{\contrib@tmp}%
     \ifin@\def\contrib@word{Contributors}\else\def\contrib@word{Contributor}\fi
     \footnotemark[0]%
     \footnotetext[0]{\contrib@word: \csname contrib@list@\the\contrib@head\endcsname.}%
     \endgroup}}
\makeatother

\newif\ifshowresponsible \showresponsiblefalse
\makeatletter
\newcommand{\responsible}[1]{\gdef\status@resp{#1}\ifshowresponsible\noindent{\color{orange}\small\textit{Responsible (not included in final paper): #1}}\par\medskip\fi}
\makeatother

\newif\ifshowstatus \showstatustrue
\makeatletter
\def\status@resp{}
\newif\ifstatus@intable
\newcommand{\status@record}[2]{%
  \addtocontents{sts}{\protect\statusentryD{\status@secnum}{\unexpanded\expandafter{\status@sectitle}}{#1}{\unexpanded{#2}}{\unexpanded\expandafter{\status@resp}}{\unexpanded\expandafter{\status@sechref}}{}}}
\newcommand{\status@line}[3]{\ifshowstatus\noindent\hyperlink{statussec.\status@sechref}{\small #1 #2: #3}\par\medskip\fi}
\newcommand{\done}[1]{\status@record{done}{#1}\status@line{\color{green!50!black}\itshape}{Done}{#1}}
\newcommand{\urgent}[1]{\status@record{urgent}{#1}\status@line{\color{red}\bfseries}{Urgent}{#1}}
\newcommand{\todo}[1]{\status@record{todo}{#1}\status@line{\color{orange}\itshape}{To do}{#1}}
\def\status@secnum{}\def\status@sectitle{}\def\status@sechref{}
\def\status@numsec{}%
\AtBeginDocument{%
  \let\status@sect@orig\@sect
  \def\@sect#1#2#3#4#5#6[#7]#8{\global\advance\contrib@head\@ne
    \status@sect@orig{#1}{#2}{#3}{#4}{#5}{#6}[{#7}]{#8\contrib@mark}\status@aftersect{#2}}%
  \let\status@ssect@orig\@ssect
  \def\@ssect#1#2#3#4#5{\global\advance\contrib@head\@ne
    \status@ssect@orig{#1}{#2}{#3}{#4}{#5\contrib@mark}\status@afterssect{#5}}}
\def\status@afterssect#1{%
  \gdef\status@secnum{--}%
  \gdef\status@sectitle{#1}%
  \xdef\status@sechref{\@currentHref}%
  \gdef\status@resp{}}
\def\status@aftersect#1{%
  \ifnum #1>\c@secnumdepth\else
    \protected@xdef\status@secnum{\@currentlabel}%
    \global\let\status@numsec\status@secnum
    \global\let\status@sectitle\@currentlabelname
    \xdef\status@sechref{\@currentHref}%
    \gdef\status@resp{}%
  \fi}
\newcounter{statusremark}
\newcommand{\status@remark}[4]{%
  \ifstatus@intable
    {#3#4#2}%
  \else
    \stepcounter{statusremark}%
    \addtocontents{sts}{\protect\statusentryD{\status@secnum}{\unexpanded\expandafter{\status@sectitle}}{remark}{\unexpanded{#2}}{#1}{\unexpanded\expandafter{\status@sechref}}{statusremark\thestatusremark}}%
    \ifx\status@resp\@empty\else
      \addtocontents{sts}{\protect\statusentryD{\status@secnum}{\unexpanded\expandafter{\status@sectitle}}{incharge}{}{\unexpanded\expandafter{\status@resp}}{\unexpanded\expandafter{\status@sechref}}{}}%
    \fi
    \hypertarget{statusremark\thestatusremark}{}%
    {#3\status@samecolorlink{statusentry.statusremark\thestatusremark}{#4}#2}%
  \fi}
\newcommand{\status@samecolorlink}[2]{\begingroup\hypersetup{linkcolor=.}\hyperlink{#1}{#2}\endgroup}
\DeclareRobustCommand{\OM}[1]{\status@remark{OM}{#1}{\color{red}}{OM:}}
\DeclareRobustCommand{\VH}[1]{\status@remark{VH}{#1}{\color{blue}}{VH:}}
\DeclareRobustCommand{\RF}[1]{\status@remark{RF}{#1}{\color{green!50!black}\bfseries}{RF: }}
\DeclareRobustCommand{\dmass}[1]{\status@remark{DM}{#1}{\color{red!40!blue}\small\sffamily}{DM -- }}
\DeclareRobustCommand{\MZ}[1]{\status@remark{MZ}{#1}{\color{pink}}{MZ:}}
\DeclareRobustCommand{\FM}[1]{\status@remark{FM}{#1}{\color{blue}}{FM:}}
\DeclareRobustCommand{\KM}[1]{\status@remark{KM}{#1}{\color{orange!80!black}}{KM:}}
\DeclareRobustCommand{\SF}[1]{\status@remark{SF}{#1}{\color{cyan!60!black}}{SF:}}
\newcounter{statustask}
\newcommand{\status@recordtask}[2]{%
  \stepcounter{statustask}%
  \addtocontents{sts}{\protect\statusentryD{\status@secnum}{\unexpanded\expandafter{\status@sectitle}}{task}{\unexpanded{#2}}{\unexpanded{#1}}{\unexpanded\expandafter{\status@sechref}}{statustask\thestatustask}}}
\newcommand{\status@taskline}[3]{\ifshowstatus\noindent\hypertarget{statustask\thestatustask}{}\hyperlink{statusentry.statustask\thestatustask}{\small #1 #2: #3}\par\medskip\fi}
\newcommand{\task}[2]{\status@recordtask{#1}{#2}\status@taskline{\color{blue!60!black}\itshape}{Task for #1}{#2}}
\newcommand{\statusentry}[4]{}%
\newcommand{\statusentryB}[5]{}
\newcommand{\statusentryD}[7]{%
  \statusmatrixentry{#1}{#2}{#3}{#4}{#5}{#6}{#7}%
  \statusbysectionentry{#1}{#2}{#3}{#4}{#5}{#6}{#7}}
\newif\ifstatus@loaded
\newcommand{\status@load}{\ifstatus@loaded\else\global\status@loadedtrue\@starttoc{sts}\global\status@intabletrue\fi}
\newcommand{\status@floatsec}[3]{\expandafter\gdef\csname status@fsec@#1@#2\endcsname{#3}}
\newcommand{\status@floathooks}[3][end]{%
  \AddToHook{env/#2/begin}{\expandafter\xdef\csname status@fstart@#2\endcsname{\the\value{#3}}}%
  \AddToHook{env/#2/#1}{%
    \ifnum\csname status@fstart@#2\endcsname=\value{#3}\else
      \immediate\write\@auxout{\string\status@floatsec{#3}{\the\value{#3}}{\status@numsec}}%
    \fi}}
\status@floathooks{table}{table}
\status@floathooks{table*}{table}
\status@floathooks{figure}{figure}
\status@floathooks{figure*}{figure}
\status@floathooks[after]{longtable}{table}%
\def\status@firstsentence#1. #2\@nil{#1}
\def\status@floatentry\numberline#1#2\@nil#3#4{%
  \g@addto@macro\status@floatbody{%
    \hyperlink{#4}{#1} &
    \@ifundefined{status@fsec@\status@floatkind @#1}{--}{\csname status@fsec@\status@floatkind @#1\endcsname} &
    #3 & {\small \status@firstsentence#2 . \@nil.} \\}}
\newcommand{\status@floatlist}[3]{%
  \begingroup
  \gdef\status@floatbody{}%
  \def\status@floatkind{#2}%
  \def\contentsline##1##2##3##4{\status@floatentry##2\@nil{##3}{##4}}%
  \@starttoc{#1}%
  \ifx\status@floatbody\@empty
    \textit{Empty list (two \LaTeX{} runs are needed).}\par
  \else
    \begin{longtable}{@{} l l r ? >{\raggedright\arraybackslash}p{0.70\textwidth} @{}}
    \toprule #3 & Section & Page & Caption (first sentence) \\ \midrule \endhead
    \bottomrule \endfoot
    \status@floatbody
    \end{longtable}%
  \fi
  \endgroup}
\newcommand{\statuslistoftables}{\status@floatlist{lot}{table}{Table}}
\newcommand{\statuslistoffigures}{\status@floatlist{lof}{figure}{Figure}}
\ExplSyntaxOn
\seq_new:N \g_status_sections_seq
\seq_new:N \g_status_tags_seq
\seq_new:N \g_status_resp_seq
\prop_new:N \g_status_titles_prop
\prop_new:N \g_status_cells_prop
\prop_new:N \g_status_ntodo_prop
\prop_new:N \g_status_nurgent_prop
\prop_new:N \g_status_ntask_prop
\prop_new:N \g_status_nremark_prop
\seq_new:N \g_status_remarks_seq
\bool_new:N \l_status_sep_bool
\prop_new:N \g_status_respsec_prop
\prop_new:N \g_status_incharge_prop
\prop_new:N \g_status_tasks_prop
\prop_new:N \g_status_anchors_prop
\seq_new:N \l_status_anchor_seq
\prop_new:N \g_status_href_prop
\tl_new:N \l_status_pre_tl
\tl_new:N \l_status_head_tl
\tl_new:N \l_status_body_tl
\seq_new:N \l_status_tmp_seq
\int_new:N \l_status_a_int
\int_new:N \l_status_b_int
\int_new:N \l_status_c_int
\cs_new_protected:Npn \status_tag:nnn #1#2#3
  {
    \seq_if_in:NnF \g_status_tags_seq {#3} { \seq_gput_right:Nn \g_status_tags_seq {#3} }
    \prop_gput:Nnn \g_status_cells_prop { #1 / #3 } {#2}
  }
\cs_new_protected:Npn \status_prop_add:Nnn #1#2#3
  {
    \prop_if_in:NnF #1 {#2} { \prop_gput:Nnn #1 {#2} {0} }
    \prop_gput:Nne #1 {#2} { \int_eval:n { \prop_item:Nn #1 {#2} + #3 } }
  }
\cs_new_protected:Npn \status_anchor_add:nn #1#2
  {
    \prop_if_in:NnF \g_status_anchors_prop {#1} { \prop_gput:Nnn \g_status_anchors_prop {#1} {} }
    \prop_get:NnN \g_status_anchors_prop {#1} \l_tmpa_clist
    \clist_put_right:Nn \l_tmpa_clist {#2}
    \prop_gput:NnV \g_status_anchors_prop {#1} \l_tmpa_clist
  }
\cs_new_protected:Npn \status_person_section:nn #1#2
  {
    \seq_if_in:NnF \g_status_resp_seq {#1}
      {
        \seq_gput_right:Nn \g_status_resp_seq {#1}
        \prop_gput:Nnn \g_status_respsec_prop {#1} {}
      }
    \prop_get:NnN \g_status_respsec_prop {#1} \l_tmpa_clist
    \clist_if_in:NnF \l_tmpa_clist {#2}
      {
        \clist_put_right:Nn \l_tmpa_clist {#2}
        \prop_gput:NnV \g_status_respsec_prop {#1} \l_tmpa_clist
      }
  }
\cs_new_protected:Npn \statusmatrixentry #1#2#3#4#5#6#7
  {
    \seq_if_in:NnF \g_status_sections_seq {#1}
      {
        \seq_gput_right:Nn \g_status_sections_seq {#1}
        \prop_gput:Nnn \g_status_titles_prop {#1} {#2}
        \prop_gput:Nnn \g_status_href_prop {#1} {#6}
        \prop_gput:Nnn \g_status_ntodo_prop {#1} {0}
        \prop_gput:Nnn \g_status_nurgent_prop {#1} {0}
        \prop_gput:Nnn \g_status_ntask_prop {#1} {0}
        \prop_gput:Nnn \g_status_nremark_prop {#1} {0}
      }
    \str_if_eq:nnTF {#3} {remark}
      {
        \status_prop_add:Nnn \g_status_nremark_prop {#1} {1}
        \status_anchor_add:nn { #1 / remarks } {#7}
        \seq_gput_right:Nn \g_status_remarks_seq { {#1} {#5} {#4} {#7} }
      }
      {
    \str_if_eq:nnTF {#3} {task}
      {
        \status_person_section:nn {#5} {#1}
        \status_prop_add:Nnn \g_status_tasks_prop { #1 / #5 } {1}
        \status_prop_add:Nnn \g_status_ntask_prop {#1} {1}
        \status_anchor_add:nn { #1 / #5 } {#7}
        \status_anchor_add:nn {#1} {#7}
      }
      {
        \clist_map_inline:nn {#5}
          {
            \status_person_section:nn {##1} {#1}
            \prop_gput:Nnn \g_status_incharge_prop { #1 / ##1 } {1}
          }
        \str_case:nn {#3}
          {
            {done}   { \clist_map_inline:nn {#4} { \status_tag:nnn {#1} {done} {##1} } }
            {urgent} { \clist_map_inline:nn {#4} { \status_tag:nnn {#1} {urgent} {##1} }
                       \status_prop_add:Nnn \g_status_nurgent_prop {#1} { \clist_count:n {#4} } }
            {todo}   { \status_prop_add:Nnn \g_status_ntodo_prop {#1} { \clist_count:n {#4} } }
          }
      }
      }
  }
\cs_new_protected:Npn \status_cell:nn #1#2
  {
    \prop_get:NnNT \g_status_cells_prop { #1 / #2 } \l_tmpa_tl
      {
        \str_if_eq:eeTF { \l_tmpa_tl } {done}
          { \textcolor{green!50!black}{\checkmark} }
          { \textcolor{red}{\faExclamationTriangle} }
      }
  }
\cs_new_protected:Npn \status_row_head:n #1
  {
    \prop_get:NnN \g_status_titles_prop {#1} \l_tmpa_tl
    \prop_get:NnN \g_status_href_prop {#1} \l_tmpb_tl
    \tl_put_right:Ne \l_status_body_tl
      { \exp_not:N \hyperlink { \l_tmpb_tl } {#1} & \exp_not:N \hyperlink { \l_tmpb_tl } { \exp_not:V \l_tmpa_tl } }
  }
\cs_new_protected:Npn \status_tasks_links:n #1 { \status_links:nnn {#1} {task} {tasks} }
\cs_new_protected:Npn \status_remark_links:n #1 { \status_links:nnn { #1 / remarks } {remark} {remarks} }
\cs_new_protected:Npn \status_links:nnn #1#2#3
  {
    \prop_get:NnN \g_status_anchors_prop {#1} \l_tmpb_clist
    \seq_set_from_clist:NN \l_status_anchor_seq \l_tmpb_clist
    \int_compare:nNnTF { \seq_count:N \l_status_anchor_seq } = { 1 }
      {
        \tl_put_right:Ne \l_status_body_tl
          { \exp_not:N \hyperlink { \seq_item:Nn \l_status_anchor_seq {1} } { 1~#2 } }
      }
      {
        \tl_put_right:Ne \l_status_body_tl { \seq_count:N \l_status_anchor_seq \c_space_tl #3~( }
        \seq_map_indexed_inline:Nn \l_status_anchor_seq
          {
            \tl_put_right:Ne \l_status_body_tl
              { \int_compare:nNnF {##1} = {1} { ,~ } \exp_not:N \hyperlink {##2} {##1} }
          }
        \tl_put_right:Nn \l_status_body_tl { ) }
      }
  }
\cs_new_protected:Npn \status_row:n #1
  {
    \status_row_head:n {#1}
    \seq_map_inline:Nn \g_status_tags_seq
      { \tl_put_right:Nn \l_status_body_tl { & \status_cell:nn {#1} {##1} } }
    \tl_put_right:Nn \l_status_body_tl { & }
    \prop_get:NnN \g_status_ntodo_prop {#1} \l_tmpa_tl
    \int_compare:nNnF { \l_tmpa_tl } = { 0 }
      { \tl_put_right:NV \l_status_body_tl \l_tmpa_tl }
    \bool_set:Nn \l_status_sep_bool { ! \int_compare_p:nNn { \l_tmpa_tl } = { 0 } }
    \int_set:Nn \l_status_c_int { \prop_item:Nn \g_status_ntask_prop {#1} }
    \int_compare:nNnT { \l_status_c_int } > { 0 }
      {
        \bool_if:NT \l_status_sep_bool { \tl_put_right:Nn \l_status_body_tl { ~+~ } }
        \status_tasks_links:n {#1}
        \bool_set_true:N \l_status_sep_bool
      }
    \status_remarks_cell:n {#1}
    \tl_put_right:Nn \l_status_body_tl { \\ }
  }
\cs_new_protected:Npn \status_remarks_cell:n #1
  {
    \int_set:Nn \l_status_c_int { \prop_item:Nn \g_status_nremark_prop {#1} }
    \int_compare:nNnT { \l_status_c_int } > { 0 }
      {
        \bool_if:NT \l_status_sep_bool { \tl_put_right:Nn \l_status_body_tl { ~+~ } }
        \status_remark_links:n {#1}
        \bool_set_true:N \l_status_sep_bool
      }
  }
\cs_new_protected:Npn \status_row_person:nn #1#2
  {
    \prop_if_in:NnTF \g_status_incharge_prop { #2 / #1 }
      {
        \status_row_head:n {#2}
        \seq_map_inline:Nn \g_status_tags_seq
          { \tl_put_right:Nn \l_status_body_tl { & \status_cell:nn {#2} {##1} } }
        \tl_put_right:Nn \l_status_body_tl { & }
        \prop_get:NnN \g_status_ntodo_prop {#2} \l_tmpa_tl
        \int_compare:nNnF { \l_tmpa_tl } = { 0 }
          { \tl_put_right:NV \l_status_body_tl \l_tmpa_tl }
        \bool_set:Nn \l_status_sep_bool { ! \int_compare_p:nNn { \l_tmpa_tl } = { 0 } }
        \prop_get:NnNT \g_status_tasks_prop { #2 / #1 } \l_tmpb_tl
          {
            \bool_if:NT \l_status_sep_bool { \tl_put_right:Nn \l_status_body_tl { ~+~ } }
            \status_tasks_links:n { #2 / #1 }
            \bool_set_true:N \l_status_sep_bool
          }
        \status_remarks_cell:n {#2}
        \tl_put_right:Nn \l_status_body_tl { \\ }
      }
      {
        \status_row_head:n {#2}
        \tl_put_right:Ne \l_status_body_tl
          { & \exp_not:N \multicolumn { \seq_count:N \g_status_tags_seq } {?c?} { \exp_not:n { \textit{not~in~charge} } } & }
        \prop_get:NnN \g_status_tasks_prop { #2 / #1 } \l_tmpb_tl
        \status_tasks_links:n { #2 / #1 }
        \tl_put_right:Nn \l_status_body_tl { \\ }
      }
  }
\cs_new_protected:Npn \status_matrix_begin:
  {
    \tl_set:Nn \l_status_pre_tl { l >{\raggedright\arraybackslash}p{0.26\textwidth} ? }
    \tl_put_right:Ne \l_status_pre_tl { *{ \seq_count:N \g_status_tags_seq }{c} }
    \tl_put_right:Nn \l_status_pre_tl { ? >{\raggedright\arraybackslash}p{0.3\textwidth} }
    \tl_set:Nn \l_status_head_tl { Section & Title }
    \seq_map_inline:Nn \g_status_tags_seq { \tl_put_right:Nn \l_status_head_tl { & ##1 } }
    \tl_put_right:Nn \l_status_head_tl { & To~do \\ }
    \tl_clear:N \l_status_body_tl
  }
\cs_new_protected:Npn \status_matrix_end:
  {
    \exp_args:NnV \begin {longtable} \l_status_pre_tl
    \toprule \tl_use:N \l_status_head_tl \midrule \endhead
    \bottomrule \endfoot
    \tl_use:N \l_status_body_tl
    \end{longtable}
  }
\cs_new_protected:Npn \status_matrix:n #1
  {
    \status_matrix_begin:
    \clist_map_function:nN {#1} \status_row:n
    \status_matrix_end:
  }
\cs_new_protected:Npn \status_matrix_person:nn #1#2
  {
    \status_matrix_begin:
    \clist_map_inline:nn {#2} { \status_row_person:nn {#1} {##1} }
    \status_matrix_end:
  }
\cs_new_protected:Npn \statusmatrix
  {
    \status@load
    \seq_if_empty:NTF \g_status_sections_seq
      { \textit{No~status~tag~yet~(two~LaTeX~runs~are~needed~after~adding~tags).} \par }
      { \exp_args:Ne \status_matrix:n { \seq_use:Nn \g_status_sections_seq { , } } }
  }
\cs_new_protected:Npn \status_resp_counts:nNNN #1#2#3#4
  {
    \int_zero:N #2 \int_zero:N #3 \int_zero:N #4
    \prop_get:NnN \g_status_respsec_prop {#1} \l_tmpa_clist
    \clist_map_inline:Nn \l_tmpa_clist
      {
        \prop_if_in:NnT \g_status_incharge_prop { ##1 / #1 }
          {
            \int_add:Nn #2 { \prop_item:Nn \g_status_nurgent_prop {##1} }
            \int_add:Nn #3 { \prop_item:Nn \g_status_ntodo_prop {##1} }
            \int_add:Nn #3 { \prop_item:Nn \g_status_nremark_prop {##1} }
          }
        \prop_get:NnNT \g_status_tasks_prop { ##1 / #1 } \l_tmpb_tl
          { \int_add:Nn #4 { \l_tmpb_tl } }
      }
  }
\cs_new_protected:Npn \statusbyresponsible
  {
    \status@load
    \seq_if_empty:NTF \g_status_resp_seq
      { \textit{No~status~tag~yet~(two~LaTeX~runs~are~needed~after~adding~tags).} \par }
      {
        \seq_set_eq:NN \l_status_tmp_seq \g_status_resp_seq
        \seq_sort:Nn \l_status_tmp_seq
          {
            \status_resp_counts:nNNN {##1} \l_status_a_int \l_tmpa_int \l_status_c_int
            \int_set:Nn \l_status_a_int { \l_tmpa_int + \l_status_c_int }
            \status_resp_counts:nNNN {##2} \l_status_b_int \l_tmpb_int \l_status_c_int
            \int_set:Nn \l_status_b_int { \l_tmpb_int + \l_status_c_int }
            \int_compare:nNnTF { \l_status_a_int } < { \l_status_b_int }
              { \sort_return_swapped: }
              { \sort_return_same: }
          }
        \tl_clear:N \l_status_body_tl
        \seq_map_indexed_inline:Nn \l_status_tmp_seq
          {
            \status_resp_counts:nNNN {##2} \l_status_a_int \l_status_b_int \l_status_c_int
            \prop_get:NnN \g_status_respsec_prop {##2} \l_tmpa_clist
            \tl_put_right:Nn \l_status_body_tl { \hyperlink{statusresp##1}{##2} & }
            \tl_put_right:Ne \l_status_body_tl
              { \clist_count:N \l_tmpa_clist & \int_use:N \l_status_b_int & \int_use:N \l_status_c_int }
            \tl_put_right:Nn \l_status_body_tl { \\ }
          }
        \begin{longtable}{l ? c c c}
        \toprule Responsible & Sections & To~do & Tasks \\ \midrule \endhead
        \bottomrule \endfoot
        \tl_use:N \l_status_body_tl
        \end{longtable}
        \seq_map_indexed_inline:Nn \l_status_tmp_seq
          {
            \hypertarget{statusresp##1}{}
            \paragraph{##2}
            \prop_get:NnN \g_status_respsec_prop {##2} \l_tmpa_clist
            \exp_args:NnV \status_matrix_person:nn {##2} \l_tmpa_clist
          }
      }
  }
\cs_new_protected:Npn \status_remark_row:nnnn #1#2#3#4
  {
    \tl_put_right:Nn \l_status_body_tl
      { \hyperlink{#4}{#1} & \hyperlink{#4}{#2} & {\small #3} \\ }
  }
\cs_new_protected:Npn \statusremarks
  {
    \status@load
    \seq_if_empty:NTF \g_status_remarks_seq
      { \textit{No~remark~yet~(two~LaTeX~runs~are~needed).} \par }
      {
        \tl_clear:N \l_status_body_tl
        \seq_map_inline:Nn \g_status_remarks_seq { \status_remark_row:nnnn ##1 }
        \begin{longtable}{l l ? >{\raggedright\arraybackslash}p{0.74\textwidth}}
        \toprule Section & Who & Remark \\ \midrule \endhead
        \bottomrule \endfoot
        \tl_use:N \l_status_body_tl
        \end{longtable}
      }
  }
\seq_new:N \g_status_bysec_seq
\prop_new:N \g_status_bysec_prop
\int_new:N \l_status_n_int
\tl_new:N \l_status_kind_tl
\cs_new_protected:Npn \status_bysec_add:nnnn #1#2#3#4
  {
    \prop_get:NnNTF \g_status_bysec_prop { #1 / #2 } \l_tmpa_tl
      { \tl_put_right:Nn \l_tmpa_tl { #4 #3 } }
      { \tl_set:Nn \l_tmpa_tl {#3} }
    \prop_gput:NnV \g_status_bysec_prop { #1 / #2 } \l_tmpa_tl
  }
\cs_new_protected:Npn \statusbysectionentry #1#2#3#4#5#6#7
  {
    \seq_if_in:NnF \g_status_bysec_seq {#6}
      {
        \seq_gput_right:Nn \g_status_bysec_seq {#6}
        \prop_gput:Nnn \g_status_bysec_prop { #6 / num } {#1}
        \prop_gput:Nnn \g_status_bysec_prop { #6 / title } {#2}
      }
    \str_case:nnF {#3}
      {
        {task}   { \status_bysec_add:nnnn {#6} {tasks} { \status_bysec_row:nnn {#5} {#4} {#7} } {} }
        {remark} { \status_bysec_add:nnnn {#6} {remarks} { \status_bysec_row:nnn {#5} {#4} {#7} } {} }
      }
      {
        \status_bysec_add:nnnn {#6} {#3} {#4} { ,~ }
        \tl_if_blank:nF {#5}
          { \prop_if_in:NnF \g_status_bysec_prop { #6 / resp } { \prop_gput:Nnn \g_status_bysec_prop { #6 / resp } {#5} } }
      }
  }
\cs_new_protected:Npn \status_bysec_row:nnn #1#2#3
  {
    \int_incr:N \l_status_n_int
    \tl_put_right:Ne \l_status_body_tl
      {
        \exp_not:N \hypertarget { statusentry.#3 } { }
        \exp_not:N \hyperlink {#3} { \l_status_kind_tl \int_use:N \l_status_n_int }
        & \exp_not:n {#1} & \exp_not:n { \small #2 } \exp_not:N \\
      }
  }
\cs_new_protected:Npn \status_bysec_tags:nnnn #1#2#3#4
  {
    \prop_get:NnNT \g_status_bysec_prop { #1 / #2 } \l_tmpa_tl
      {
        \bool_if:NT \l_status_sep_bool { \quad }
        { #3 #4 :~ \tl_use:N \l_tmpa_tl }
        \bool_set_true:N \l_status_sep_bool
      }
  }
\cs_new_protected:Npn \status_bysec_part:nnnn #1#2#3#4
  {
    \prop_get:NnNT \g_status_bysec_prop { #1 / #2 } \l_tmpa_tl
      {
        \tl_if_empty:NTF \l_status_body_tl
          { \tl_put_right:Nn \l_status_body_tl { \toprule } }
          { \tl_put_right:Nn \l_status_body_tl { \addlinespace } }
        \tl_put_right:Nn \l_status_body_tl { \textbf{#3} & \textbf{#4} & \textbf{What} \\ \midrule }
        \tl_set:Nn \l_status_kind_tl { \str_head:n {#3} }
        \int_zero:N \l_status_n_int
        \tl_use:N \l_tmpa_tl
      }
  }
\cs_new_protected:Npn \status_bysec_block:n #1
  {
    \par \addvspace { \bigskipamount }
    \group_begin:
    \prop_get:NnN \g_status_bysec_prop { #1 / num } \l_tmpa_tl
    \prop_get:NnN \g_status_bysec_prop { #1 / title } \l_tmpb_tl
    \noindent \hypertarget { statussec.#1 } { }
    \hyperlink {#1} { \textbf { \tl_use:N \l_tmpa_tl \quad \tl_use:N \l_tmpb_tl } }
    \prop_get:NnNT \g_status_bysec_prop { #1 / resp } \l_tmpa_tl
      { \hfill { \small \textit { Responsible:~ \tl_use:N \l_tmpa_tl } } }
    \par \nopagebreak \smallskip
    \noindent
    \bool_set_false:N \l_status_sep_bool
    {
      \small Tags:~
      \status_bysec_tags:nnnn {#1} {done} { \color{green!50!black} } { Done }
      \status_bysec_tags:nnnn {#1} {urgent} { \color{red} \bfseries } { Urgent }
      \status_bysec_tags:nnnn {#1} {todo} { \color{orange} } { To~do }
      \bool_if:NF \l_status_sep_bool { \textit{none} }
    }
    \par
    \tl_clear:N \l_status_body_tl
    \status_bysec_part:nnnn {#1} {tasks} {Task} {For}
    \status_bysec_part:nnnn {#1} {remarks} {Comment} {By}
    \tl_if_empty:NF \l_status_body_tl
      {
        \setlength { \LTleft } { 0pt }
        \setlength { \LTpre } { \smallskipamount }
        \setlength { \LTpost } { 0pt }
        \begin{longtable}{ @{} l >{\raggedright\arraybackslash}p{0.21\textwidth} >{\raggedright\arraybackslash}p{0.63\textwidth} @{} }
        \tl_use:N \l_status_body_tl
        \bottomrule
        \end{longtable}
      }
    \group_end:
  }
\cs_new_protected:Npn \statusbysection
  {
    \status@load
    \seq_if_empty:NTF \g_status_bysec_seq
      { \textit{No~status~tag~yet~(two~LaTeX~runs~are~needed~after~adding~tags).} \par }
      { \seq_map_function:NN \g_status_bysec_seq \status_bysec_block:n }
  }
\seq_new:N \g_status_contrib_sec_seq
\seq_new:N \g_status_contrib_person_seq
\prop_new:N \g_status_contrib_person_prop
\prop_new:N \g_status_contrib_count_prop
\seq_new:N \l_status_name_seq
\tl_new:N \l_status_keya_tl
\tl_new:N \l_status_keyb_tl
\cs_new_protected:Npn \statuscontribentry #1#2#3#4
  {
    \seq_gput_right:Nn \g_status_contrib_sec_seq { {#1} {#2} {#3} {#4} }
    \clist_map_inline:nn {#3}
      {
        \seq_if_in:NnF \g_status_contrib_person_seq {##1}
          { \seq_gput_right:Nn \g_status_contrib_person_seq {##1} }
        \prop_get:NnNTF \g_status_contrib_person_prop {##1} \l_tmpa_tl
          { \tl_put_right:Nn \l_tmpa_tl { ,~ \hyperlink {#4} {#1} } }
          { \tl_set:Nn \l_tmpa_tl { \hyperlink {#4} {#1} } }
        \prop_gput:NnV \g_status_contrib_person_prop {##1} \l_tmpa_tl
        \status_prop_add:Nnn \g_status_contrib_count_prop {##1} {1}
      }
  }
\cs_new_protected:Npn \status_surname:nN #1#2
  {
    \seq_set_split:Nnn \l_status_name_seq { ~ } {#1}
    \seq_get_right:NN \l_status_name_seq #2
  }
\cs_new_protected:Npn \status_contrib_row:nnnn #1#2#3#4
  { \tl_put_right:Nn \l_status_body_tl { \hyperlink {#4} {#1} & \hyperlink {#4} {#2} & #3 \\ } }
\cs_new_protected:Npn \statuscontributorsbysection
  {
    \status@load
    \seq_if_empty:NTF \g_status_contrib_sec_seq
      { \textit{No~contributor~recorded~yet~(two~LaTeX~runs~are~needed).} \par }
      {
        \tl_clear:N \l_status_body_tl
        \seq_map_inline:Nn \g_status_contrib_sec_seq { \status_contrib_row:nnnn ##1 }
        \begin{longtable}{l >{\raggedright\arraybackslash}p{0.34\textwidth} ? >{\raggedright\arraybackslash}p{0.5\textwidth}}
        \toprule Section & Title & Contributors \\ \midrule \endhead
        \bottomrule \endfoot
        \tl_use:N \l_status_body_tl
        \end{longtable}
      }
  }
\cs_new_protected:Npn \statuscontributorsbyperson
  {
    \status@load
    \seq_if_empty:NTF \g_status_contrib_person_seq
      { \textit{No~contributor~recorded~yet~(two~LaTeX~runs~are~needed).} \par }
      {
        \seq_set_eq:NN \l_status_tmp_seq \g_status_contrib_person_seq
        \seq_sort:Nn \l_status_tmp_seq
          {
            \status_surname:nN {##1} \l_status_keya_tl
            \status_surname:nN {##2} \l_status_keyb_tl
            \str_compare:eNeTF { \l_status_keya_tl } > { \l_status_keyb_tl }
              { \sort_return_swapped: }
              { \sort_return_same: }
          }
        \tl_clear:N \l_status_body_tl
        \seq_map_inline:Nn \l_status_tmp_seq
          {
            \prop_get:NnN \g_status_contrib_person_prop {##1} \l_tmpa_tl
            \tl_put_right:Nn \l_status_body_tl { ##1 & }
            \tl_put_right:Ne \l_status_body_tl { \prop_item:Nn \g_status_contrib_count_prop {##1} & }
            \tl_put_right:NV \l_status_body_tl \l_tmpa_tl
            \tl_put_right:Nn \l_status_body_tl { \\ }
          }
        \begin{longtable}{l ? c ? >{\raggedright\arraybackslash}p{0.6\textwidth}}
        \toprule Contributor & Number & Sections \\ \midrule \endhead
        \bottomrule \endfoot
        \tl_use:N \l_status_body_tl
        \end{longtable}
      }
  }
\ExplSyntaxOff
\makeatother

%% file: section_introduction.tex
\section{Introduction}

\label{section_introduction}

Accelerator experiments test our understanding of matter and its fundamental interactions by comparing measured rates and distributions with the predictions of quantum field theory.
Extracting masses and couplings, characterising the Higgs sector, resolving the
dynamics of strong and \acr{EW} interactions, and searching for new
particles therefore all rely on quantitative predictions for both signals and
backgrounds. As experimental precision increases, the distinction between a
small new-physics effect and a \acr{SM} prediction of limited accuracy becomes
increasingly delicate: what is already understood sets the sensitivity to what
is not. The same requirement holds beyond colliders, in dark-matter searches
that connect accelerator, underground and astrophysical observations, and in
high-intensity experiments that probe weakly coupled sectors.

\acr{MC} event generators provide the most complete realisation of this
connection between theory and measurement~\cite{Campbell:2022qmc}. By combining
short-distance scattering amplitudes with \acrpl{PDF} and \acrpl{PS}, and through
interfaces to hadronisation and detector simulation, they produce events that
can be compared directly with data. Beyond reference cross sections, simulated
events guide detector design, determine acceptances, underpin the construction
of observables and statistical models, and allow theoretical uncertainties to be
propagated through an analysis. The accuracy, flexibility and computational
cost of the generator therefore shape the questions that can be asked of the
data. Machine-learning methods for event classification and simulation-based
inference increasingly use simulated events as training data. Their physics
reach thus depends on the accuracy, phase-space coverage and uncertainty
estimates of the predictions on which they rely.

\paragraph{\mg{} in brief}
In order to meet these growing demands, \mg{} combines the accumulated physics
capabilities of the framework with a renewed computational architecture.
\madmatrix{} provides reusable amplitude libraries for vector \acrpl{CPU} and \acrpl{GPU};
\amplicol{} uses recursive amplitudes and colour sampling to reach high
multiplicities; \madspace{} provides a modular framework for phase-space
integration and event generation; and \madnis{} incorporates learned sampling
into the standard leading-order workflow. Together, these components bring
hardware acceleration, physics-informed mappings and neural optimisation
into a common event-generation chain.

\paragraph{From \mgplain{} to \mgamcfull{}}
The guiding idea of \mgplain{} has been to make event generation general. The
automatic generation of tree-level helicity amplitudes~\cite{Stelzer:1994ta}
and \madevent{}~\cite{Maltoni:2002qb} established a route from a process
definition to unweighted events, and \texttt{MadGraph5} extended it to a much wider
class of theories~\cite{Alwall:2011uj}. The \acr{UFO} format and the \aloha{} helicity-amplitude libraries separated the specification of a
model from the machinery that computes its
predictions~\cite{Degrande:2011ua,deAquino:2011ub}.
In parallel, \madfks{} and
\madloop{} automated~\cite{Frederix:2009yq,Hirschi:2011pa} \acr{FKS}~\cite{Frixione:1995ms,Frixione:1997np} subtraction and one-loop
amplitudes, while \mcatnlo{}~\cite{Frixione:2002ik} matching and
\fxfx{}~\cite{Frederix:2012ps} merging connected \acr{NLO} \acr{QCD} calculations to parton
showers and to samples of different jet
multiplicities. These advances, the work
of a growing collaboration and of a wider community of model builders and tool
developers, were combined in 2014 into \mgamcfull{} (\mgamc{} in the following)~\cite{Alwall:2014hca},
which gave access to tree-level and \acr{NLO} calculations, fixed-order predictions,
shower matching and multi-jet merging through a single process-oriented
interface. Its essential change was in what automation made routine: the user
specifies the physics question, and the program assembles the process-dependent
calculation from general building blocks.  The vast and diverse uses of \mgamc{} reflect the breadth of research this approach has
enabled, and illustrate the principle that has guided subsequent development: a
theoretical advance acquires its full reach when it becomes a robust tool
available to the whole community.

\paragraph{Physics developments since 2014}
Since then, the physics content of the framework has grown considerably. Loop-induced processes were included~\cite{Hirschi:2015iia}, and automated calculations were supplemented with specialised higher-order \acr{QCD} information, such as jet-veto resummation and heavy-quark mass effects in Higgs-plus-jets production~\cite{Becher:2014aya,Frederix:2016cnl}. The automation of \acr{NLO} \acr{EW} corrections, and more generally of the leading and subleading terms of mixed-coupling expansions~\cite{Frederix:2018nkq}, required a coherent treatment of \acr{QCD} and \acr{QED} \acr{IR} singularities, renormalisation and unstable particles. At high energies, the \acr{EW} Sudakov logarithms provide an economical approximation of the enhanced weak corrections~\cite{Pagani:2021vyk}, since incorporated into shower-matched and merged \acr{NLO} \acr{QCD} predictions, including the decays of resonances~\cite{Pagani:2023wgc,Jerala:2026lip}. The same programme has opened the framework to simulations at lepton colliders~\cite{Frixione:2021zdp}, through the next-to-leading-logarithmic electron structure functions~\cite{Frixione:2019lga,Bertone:2019hks}, now known at \acr{NNLO} in \acr{QED}~\cite{Frixione:2026rii}. Studies of their factorisation schemes and of predictions within collinear factorisation~\cite{Frixione:2021wzh,Bertone:2022ktl,Frixione:2022ofv} followed, together with the effective vector-boson approximation~\cite{Ruiz:2021tdt} and \acr{NLO} \acr{EW} cross sections with double neutral-current contributions at lepton colliders~\cite{Frixione:2025wsv,Frixione:2025guf}.

Generality in the choice of theory has remained equally central. The automatic
computation of decay widths~\cite{Alwall:2014bza} and the construction of
ultraviolet and $R_2$ counterterms with \nloct{}~\cite{Degrande:2014vpa} have extended
the path from a Lagrangian to precision predictions. \acr{NLO} implementations
followed for coloured scalars and supersymmetric
\acr{QCD}~\cite{Degrande:2014sta,Degrande:2015vaa}, for general supersymmetric
simulations, including the treatment of overlapping resonances with
\madstr{}~\cite{Frixione:2019fxg}, and for heavy neutrinos and effective
left--right models~\cite{Degrande:2016aje,Mattelaer:2016ynf}. Effective field
theories became a major direction: \acr{NLO} predictions for \acr{EW} Higgs
production~\cite{Degrande:2016dqg,Zhang:2016snc}, automated one-loop \acr{SMEFT}
computations~\cite{Degrande:2020evl}, and the renormalisation-group running and
mixing of Wilson coefficients~\cite{Aoude:2022aro} have enabled increasingly
systematic interpretations, supported by community validation and simulation
studies~\cite{Durieux:2019lnv,Belvedere:2024nzh}. The common model language has
evolved accordingly, as formalised in \ufo{}~2.0~\cite{Darme:2023jdn}.

The ability to reuse calculations enhances their value. \acr{NLO}-accurate
reweighting allows an existing sample to be reinterpreted under new theoretical
hypotheses~\cite{Mattelaer:2016gcx}. At the \acr{LO}, the \madtrex{} module performs this reweighting with the data-parallel amplitude libraries on vector \acrpl{CPU} and \acrpl{GPU}~\cite{Roiser:2025bsk}. \amcfast{} and \pineappl{} turn expensive
perturbative computations into fast repeated evaluations for phenomenological
fits~\cite{Bertone:2014zva,Carrazza:2020gss,Jezo:2026adf}. Interfaces to independent
amplitude providers offer complementary routes to validation and
simulation~\cite{vanDeurzen:2015cga}.

For
simulations matched to parton showers with \mcatnlo{}, \acr{NLO} calculations with off-shell
resonances~\cite{Frederix:2016rdc}, improved treatments of non-logarithmically
enhanced jets and of radiation in resonance
decays~\cite{Frederix:2021agh,Frixione:2023hwz,Frederix:2024psm}, and generation
strategies adapted to difficult flavour selections~\cite{Frederix:2024sfi} have
widened the range of realistic predictions. The cost of \acr{NLO} event generation is
further governed by the cancellation between positive and negative weights. \mcatnlo{}-$\Delta$~\cite{Frederix:2020trv} and Born spreading~\cite{Frederix:2023hom} reduce the negative-weight fraction by
modifying, respectively, the matching prescription and the distribution of Born
contributions over the radiative phase
space. \mcatnlo{} events can also be
generated by reweighting unweighted Born samples~\cite{ElFarkh:2026wtx}.

The physics reach has also grown through plugins built on the common framework.
\maddm{} connects model-based calculations of the relic abundance with direct and
indirect detection~\cite{Backovic:2013dpa,Backovic:2015cra},
and its later releases added further observables, loop-induced annihilation and
spectral lines~\cite{Ambrogi:2018jqj,Arina:2021gfn}.
\maddump{} simulates beam-dump experiments, combining production, propagation, and
decay or scattering in a distant detector~\cite{Buonocore:2018xjk}. Further
extensions cover asymmetric hadronic collisions and resolved
photoproduction~\cite{Safronov:2022uuy,Manna:2024qzf,Flore:2025ync,Manna:2024ltm};
exclusive photon-induced reactions in ultra-peripheral proton and ion collisions,
through \gammaupc{} and including \acr{NLO} \acr{QCD} and \acr{EW}
corrections~\cite{Shao:2022cly,Shao:2025bma}; and, most recently, quarkonium and
leptonium production in \acr{NRQCD} and \acr{NRQED}, first for S-wave states and then for
P-wave states with physical-mass
effects~\cite{ColpaniSerri:2025vdz,Maxia:2026ved,ColpaniSerri:2026uax}.

A further line of development concerns the information retained from the
amplitudes. Polarised matrix elements give direct access to spin-resolved
predictions~\cite{BuarqueFranzosi:2019boy}, and the Feynman-diagram gauge
provides an alternative organisation of helicity
amplitudes~\cite{Hagiwara:2024xdh}. The automated computation of production
spin-density matrices makes coherent helicity information available for quantum
observables~\cite{Durupt:2025wuk}. Quantities that were previously
summed over thus become objects of study in their own right. The same computation also underlies \newms{}, which extends the
treatment of spin-correlated decays in \madspin{}~\cite{Artoisenet:2012st} to a
wider class of resonances and production
configurations~\cite{Argyropoulos:2026qnd}.

\paragraph{Computational developments}
Alongside this broadening of physics scope, a sustained effort has changed the computing techniques
that underpin the program, as the computational demands of the High-Luminosity
\acr{LHC} and future facilities make performance an integral part of physics
capability~\cite{HSFPhysicsEventGeneratorWG:2020gxw,HSFPhysicsEventGeneratorWG:2021xti}.
Helicity recycling and improved phase-space strategies reduced the cost of
leading-order generation~\cite{Mattelaer:2021xdr}. Colour flows,
next-to-leading-colour matrices and recursive evaluation addressed the rapid
growth of complexity with
multiplicity~\cite{Frixione:2021yim,Frederix:2021wdv,Lifson:2022mxf}.
Leading-colour generation followed by reweighting to full colour decoupled
efficient sampling from the recovery of the complete colour
dependence~\cite{Frederix:2024uvy}, and \amplicol{} extended this strategy to
general \acr{SM} processes with a much more favourable scaling of the
event-generation cost~\cite{Frederix:2026ejl}. Work on multiplet recursion and
exact colour sums continues to strengthen these
foundations~\cite{Bolinder:2025gbj,Frederix:2026cay}.

In parallel, amplitude evaluation and event generation have been re-engineered
for vector \acrpl{CPU} and \acrpl{GPU}. Portable execution strategies and successive \cudacpp{}
implementations connected the generated amplitudes to data-parallel
architectures~\cite{Valassi:2021ljk,Valassi:2022dkc,Valassi:2023yud,Hageboeck:2023blb}.
Production deployment and detailed benchmarks established the gains for
leading-order event generation~\cite{Valassi:2025xfn,Hagebock:2025jyk}, and
further optimisations addressed kernel organisation, helicity processing and
colour sums~\cite{Valassi:2025gmq}.
\madflow{} explored complementary \acr{GPU} pipelines
built on machine-learning software
frameworks~\cite{Carrazza:2021zug,Carrazza:2021gpx}, and dedicated studies and a
multi-event interface have extended data-parallel execution to
\acr{NLO}~\cite{Wettersten:2023ekm,Wettersten:2025hrb,Frederix:2026dyl}. A central
lesson of this effort is that physics algorithms and software architecture
must evolve together: a fast amplitude routine delivers its full benefit only if
the surrounding integration and generation machinery can keep pace with it.

Machine learning offers a complementary route to improving that machinery.
\madnis{} introduced neural multi-channel importance sampling, learning both the
distribution of points within each channel and the relative channel
weights~\cite{Heimel:2022wyj}. Its integration with \mgplain{} and the
development of differentiable, physics-informed mappings have advanced neural
phase-space integration~\cite{Heimel:2023ngj,Heimel:2024wph}. In \mg{}, neural
sampling is now part of the standard leading-order workflow, with automatic
selection between neural and conventional adaptive sampling and automatically
configured training~\cite{Heimel:2026uiv}.
\madspace{} provides a modular framework for phase-space construction, adaptive and neural
sampling, and unweighting, with native \acr{GPU} support and interfaces to
machine-learning libraries~\cite{Heimel:2026hgp}. Full-colour and multi-jet
amplitude surrogates, as well as \madnis{} at \acr{NLO}, are being explored for further
gains~\cite{Villadamigo:2025our,Beccatini:2025tpk,DeCrescenzo:2026tsp}. Learned
sampling and amplitude surrogates play different statistical roles. With a
correctly evaluated sampling density covering the relevant phase space,
importance sampling preserves an unbiased estimator of the specified
perturbative prediction using the original matrix-element weights. Amplitude
surrogates can likewise enter an unbiased calculation when accompanied by an
exact correction; when used directly in the prediction, their approximation
uncertainty must be quantified and propagated.

\paragraph{The \mg{} framework and outlook}
Together, these developments renew the computational framework of \mg{}
while continuing its long programme of physics development. The new components
are designed to exploit
heterogeneous hardware and to widen the ways in which amplitudes and events can
be used, while retaining the accumulated capabilities for \acr{SM} and
new-physics calculations, \acr{NLO} \acr{QCD} and \acr{EW} predictions, spin
correlations, and specialised experimental environments.

Looking further ahead, differentiable calculations may enable new approaches to
fitting theories, and learned algorithms could concentrate simulation effort
where it is most informative for a measurement. Workflows assisted by \acr{AI} have
already been explored through \madagents{} in the \mgplain{}
ecosystem~\cite{Plehn:2026gxv,Diefenbacher:2026azr}. \madagents{} now also
support \mg{}, which could make complex chains of
prediction and validation more accessible. These directions rely on calculational methods with
controlled accuracy, interfaces that expose their structure, and software that
a broad community can develop and scrutinise. Providing that foundation is the
purpose of \mg{}.

\paragraph{Scope of this paper}
Throughout, we
distinguish the functionality inherited from \mgamc{} and preserved in \mg{},
the features new to \mg{}, and the developments still in progress, so as to
give both a practical account of the new framework and a clear view of the
physics and computational choices that underlie it.
This paper is not a manual.
The commands, options and syntax are documented in the user manual released online,\footnote{\url{https://mg7.readthedocs.io}} and are mentioned here only where they are needed to make a statement precise. The paper describes version~1.0.0 of \mg{}.\footnote{The code is available at \url{https://github.com/MadGraphTeam/MadGraph7}.}
The emphasis is on the physics description of what \mg{} can do, illustrated with examples obtained with the code.

\paragraph{Organisation of the paper}
The paper is organised as follows. After a brief overview of event simulation at
colliders in \cref{subsection_collider_simulation}, \cref{section_matrix_elements}
is devoted to the evaluation of matrix elements: the gauge choices, the \madmatrix{} amplitude
libraries and their data-parallel execution on \acr{SIMD} \acrpl{CPU} and \acrpl{GPU}, the recursive
construction of amplitudes in \amplicol{}, the spin structure of the
amplitudes, including polarised matrix elements and spin-density matrices, the
support for \acr{BSM} models, quarkonium and leptonium production,
and loop computations. \Cref{section_lo_generation} addresses leading-order event
generation: phase-space mapping with \madspace{}, neural
importance sampling with \madnis{}, \acr{GPU} benchmarks and validation, event
generation with \amplicol{}, and \mlm{} merging. \Cref{section_nlo_qcd} turns to
\acr{NLO} \acr{QCD} event generation, covering fixed-order calculations and \mcatnlo{}
matching, the Born building blocks of the subtraction, the approximate treatment of the virtual contribution, the Monte Carlo counterterms and shower starting scales, the hardware acceleration of the real emission, \fxfx{} merging, the reduction of negative weights, polarised massive particles in \acr{NLO} \acr{QCD} samples, and the prospects for loop-induced processes. \Cref{section_nlo_ew} presents \acr{NLO}
\acr{EW} and mixed \acr{QCD}--\acr{EW} corrections and the automated treatment of \acr{EW} Sudakov logarithms. \Cref{subsection_lepton} is devoted to lepton collisions, with beamstrahlung, \acr{NLO} corrections and the effective vector-boson approximation.
\Cref{section_tools} describes the tools built around the core framework:
reweighting and systematic uncertainties, \madstr{}, \newms{}, quantum-information observables, two-photon processes
in ultra-peripheral collisions, and the interfaces and extensions of the framework
(\madboard{}, \madagents{}). \Cref{section_ml} discusses
the future role of machine learning. \Cref{section_conclusion} recalls
the main lines of development and looks ahead. \Cref{appendix_capabilities} lists the status of the main features of \mg{} with respect to \mgamc{}, \cref{appendix_madevent_ps} documents the treatment of the tails of the event weights in \madevent{}, \cref{appendix_ci} describes the continuous integration and testing of the code, and \cref{appendix_acronyms} lists the acronyms.

\paragraph{Authorship} Most section titles bear a footnote, which contains
a subset of the authors of this paper. This does {\em not} imply
that the contribution of such authors is limited to that
specific topic, but rather that those authors contributed in a
particularly prominent way to that subject.

%% file: sub_collider_simulation.tex
\subsection{Simulation of events at colliders}
\label{subsection_collider_simulation}

The comparison between theory and data at a collider rests on the factorisation of the cross section into a long-distance part, which describes the incoming beams, and a short-distance part, which describes the scattering of their constituents~\cite{Collins:1989gx}.
For two incoming hadrons,
\begin{equation}
  \sigma = \sum_{a,b}\int \mathrm{d}x_1\,\mathrm{d}x_2\;
  f_a(x_1,\muF)\,f_b(x_2,\muF)\;
  \hat\sigma_{ab}(x_1 x_2 s;\muR,\muF)\,,
  \label{eq_collider_simulation_factorisation}
\end{equation}
where the \acrpl{PDF} $f_a(x,\muF)$ give the density of partons of species $a$ carrying a fraction $x$ of the hadron momentum, $s$ is the squared centre-of-mass energy of the collision, and $\hat\sigma_{ab}$ is the partonic cross section, computed in perturbation theory as an expansion in the strong and \acr{EW} couplings, evaluated at the renormalisation scale $\muR$.
The \acrpl{PDF} are not calculable in perturbation theory but are universal. Their dependence on the factorisation scale $\muF$ is given by the \acr{DGLAP} evolution~\cite{Gribov:1972ri,Altarelli:1977zs,Dokshitzer:1977sg}, and their shape at a reference scale is extracted from global fits of deep-inelastic-scattering, fixed-target and collider data by several groups~\cite{NNPDF:2021njg,Hou:2019efy,Bailey:2020ooq,Alekhin:2017kpj}, whose results are combined for use at the \acr{LHC}~\cite{PDF4LHCWorkingGroup:2022cjn}.
All these sets are distributed in a common format and accessed through the \lhapdf{} library~\cite{Buckley:2014ana}, which every generator, \mg{} included, uses for their evaluation.
The same structure holds for lepton collisions, with the structure functions of the electron, which resum the collinear emission of photons~\cite{Kuraev:1985hb,Skrzypek:1990qs,Frixione:2019lga,Bertone:2019hks}, in the role of the \acrpl{PDF}.

\acr{MC} event generators~\cite{Buckley:2011ms,Campbell:2022qmc,vanBeekveld:2026uxl} turn \cref{eq_collider_simulation_factorisation} into fully exclusive events, i.e.\ lists of final-state particles with their momenta, that can be passed through the simulation of a detector and analysed like the data.
They do so by a sequence of steps of decreasing energy scale, from the hard scattering at the scale of the process down to the formation of hadrons at $\mathcal{O}(1\,\mathrm{GeV})$ and their decays. Each step is described by a different approximation of \acr{QCD} and of the \acr{EW} theory, and is often implemented in a different code.

\paragraph{The model}
Technically, the chain starts upstream of \cref{eq_collider_simulation_factorisation}, from the Lagrangian of the theory.
Programs such as \feynrules{}~\cite{Christensen:2008py,Alloul:2013bka}, \texttt{LanHEP}~\cite{Semenov:2014rea} and \texttt{SARAH}~\cite{Staub:2013tta} derive the Feynman rules of an arbitrary Lagrangian and write them in the \acr{UFO} format~\cite{Degrande:2011ua,Darme:2023jdn}, which the generators read; the counterterms needed at \acr{NLO} are derived in the same way~\cite{Degrande:2014vpa}.
The \acr{SM} is one such model among the hundreds in use, and the steps below apply to all of them, provided that the model contains what a step needs, such as the counterterms at \acr{NLO}.

\paragraph{The hard process}
The partonic cross section $\hat\sigma_{ab}$ is obtained from the matrix elements of the process at a fixed order in the couplings, integrated over the phase space of the final state with \acr{MC} techniques, which also provide the generation of unweighted events.
At \acr{LO}, tree-level matrix elements for arbitrary processes in arbitrary models have been automated for three decades~\cite{Stelzer:1994ta,Yuasa:1999rg,Krauss:2001iv,Mangano:2002ea,CompHEP:2004qpa,Cafarella:2007pc,Kilian:2007gr,Gleisberg:2008fv,Belyaev:2012qa,Alwall:2011uj}, so that the \acr{LO} prediction for any final state, in the \acr{SM} or beyond, is available without process-specific work.
At \acr{NLO}, the virtual corrections require one-loop amplitudes, provided by dedicated programs~\cite{Hahn:1998yk,Hahn:2000kx,Berger:2008sj,Bevilacqua:2011xh,Hirschi:2011pa,Cascioli:2011va,Badger:2012pg,Cullen:2014yla,Actis:2016mpe,Denner:2017wsf,Buccioni:2019sur}, and the real-emission corrections require a subtraction of their infrared singularities, with the \acr{FKS}~\cite{Frixione:1995ms} or the dipole~\cite{Catani:1996vz} method, so that both can be integrated numerically. The automation of these steps for \acr{QCD} corrections~\cite{Alwall:2014hca,Sherpa:2019gpd,Platzer:2011bc,Alioli:2010xd,Campbell:2019dru}, and more recently for \acr{EW} and mixed corrections~\cite{Kallweit:2014xda,Kallweit:2015dum,Biedermann:2017yoi,Schonherr:2017qcj,Frederix:2018nkq,Denner:2026phn,Actis:2016mpe}, has made \acr{NLO} the standard accuracy of collider predictions.
At \acr{NNLO}, the cancellation of singularities between the double-real, real-virtual and double-virtual contributions requires schemes~\cite{Gehrmann-DeRidder:2005btv,Catani:2007vq,Czakon:2010td,Boughezal:2015dva,Gaunt:2015pea} that are not automated.
The production of one or two heavy particles or jets is available in dedicated public codes~\cite{Grazzini:2017mhc,Campbell:2019dru,NNLOJET:2025rno}, and $2\to3$ processes are computed one at a time~\cite{Chawdhry:2019bji,Kallweit:2020gcp,Chawdhry:2021hkp,Badger:2023mgf,Czakon:2021mjy,Hartanto:2022qhh,Catani:2022mfv,Buonocore:2023ljm}, in most cases with an approximation of the two-loop amplitude.

\paragraph{Decays}
Unstable particles of the hard process, such as top quarks and \acr{EW} bosons, decay on a time scale shorter than that of hadronisation.
Their decays can be part of the matrix element, which then includes off-shell and non-resonant effects. They can also be generated afterwards from the on-shell production event, as in \texttt{BRIDGE}~\cite{Meade:2007js} and, for $\tau$ leptons, \texttt{TAUOLA}~\cite{Jadach:1990mz,Jadach:1993hs}, \texttt{TauDecay}~\cite{Hagiwara:2012vz} or within the general-purpose generators~\cite{Richardson:2001df,Ilten:2012zb}. The spin correlations and the off-shell effects of the resonance can then be restored a posteriori, as done in \madspin{}~\cite{Artoisenet:2012st} and \newms{}~\cite{Argyropoulos:2026qnd}.

\paragraph{Parton shower}
The coloured partons of the hard process radiate gluons, which in turn radiate further gluons or split into quark--antiquark pairs, and the electrically charged particles radiate photons; this cascade extends from the hard scale down to the hadronisation scale.
The \acr{PS} generates this radiation in the soft and collinear approximation, resumming the logarithms of the ratio of the two scales at leading-logarithmic accuracy, with next-to-leading-logarithmic accuracy now within reach~\cite{Nagy:2007ty,Dasgupta:2020fwr,Nagy:2020rmk,Herren:2022jej}.
The \acr{PS} is part of the general-purpose generators \pythia{}8~\cite{Bierlich:2022pfr}, \herwig{}~\cite{Bewick:2023tfi,Bellm:2025pcw} and \sherpa{}~\cite{Sherpa:2019gpd,Sherpa:2024mfk}, which also implement the subsequent steps.
The combination of the \acr{PS} with the fixed-order hard process without double counting is the subject of matching, at \acr{NLO} with the \mcatnlo{}~\cite{Frixione:2002ik} and \powheg{}~\cite{Nason:2004rx,Frixione:2007vw} methods. Merging combines samples of different jet multiplicities, at \acr{LO} with the CKKW-L and \mlm{} methods~\cite{Catani:2001cc,Lonnblad:2001iq,Mangano:2001xp,Mangano:2006rw,Alwall:2007fs} and at \acr{NLO} with \fxfx{}, MEPS@NLO, UNLOPS and MiNLO~\cite{Frederix:2012ps,Hoeche:2012yf,Lonnblad:2012ix,Hamilton:2012np}. The matching of \acr{NNLO} calculations to the shower is available for the simplest processes~\cite{Hamilton:2013fea,Hoeche:2014aia,Alioli:2015toa,Monni:2019whf}.

\paragraph{Hadronisation and the underlying event}
At the end of the shower, the partons are turned into hadrons by phenomenological models, the string~\cite{Andersson:1983ia} and the cluster~\cite{Webber:1983if} models, and the unstable hadrons are decayed~\cite{Lange:2001uf}.
The remnants of the incoming hadrons and their additional, softer, parton--parton scatterings~\cite{Sjostrand:1987su} are simulated alongside, and the parameters of all these models are tuned to data~\cite{Buckley:2009bj,Skands:2014pea}.
These steps belong to the general-purpose generators and are not affected by the choice of the hard-process generator, except through the colour flow and the resonance structure that the latter transmits with the event.

\paragraph{Detector simulation and analysis}
The particle-level events are then passed through a simulation of the detector, either the full simulation of the interaction of each particle with the detector material, with \texttt{Geant4}~\cite{GEANT4:2002zbu} as the standard, or a fast, parametrised one, as in \delphes{}~\cite{deFavereau:2013fsa} or \ma{}~\cite{Araz:2020lnp}, before the reconstruction and the analysis that are applied to the data.
Comparisons with measurements corrected to the particle level bypass this step and are standardised by \rivet{}~\cite{Bierlich:2019rhm}. Jets are defined at every level by the same algorithms~\cite{Cacciari:2008gp}, through \fastjet{}~\cite{Cacciari:2011ma}. The events are exchanged between the codes in the \acr{LHE}~\cite{Alwall:2006yp} and \hepmc{}~\cite{Buckley:2019xhk} formats.
The same chain serves the reinterpretation, or recasting, of the published searches and measurements in terms of other models, with public implementations of the experimental analyses in frameworks such as \ma{}~\cite{Conte:2012fm,Conte:2014zja,Dumont:2014tja,Conte:2018vmg}, \texttt{CheckMATE}~\cite{Drees:2013wra,Dercks:2016npn}, \texttt{Contur}~\cite{Butterworth:2016sqg}, \texttt{ColliderBit}~\cite{GAMBIT:2017qxg} and \texttt{HackAnalysis}~\cite{Goodsell:2024aig}, or with the simplified-model results used by \texttt{SModelS}~\cite{Kraml:2013mwa,Alguero:2021dig}. The status of these reinterpretations and the corresponding recommendations are reviewed in ref.~\cite{LHCReinterpretationForum:2020xtr}.

The accuracy of a simulation is therefore not a single number: for a given observable it is set by the least accurate of the steps that shape it, for instance \acr{NLO} for an inclusive cross section, the shower for the structure of jets and the hadronisation models for the hadron content.

%% file: section_matrix_elements.tex
\section{Matrix-element evaluation}
\label{section_matrix_elements}

Scattering amplitudes are one of the main ingredients of the differential cross section of particle collisions, and their efficient evaluation is crucial for Monte Carlo event generation at colliders.
This section is dedicated to the developments regarding the evaluation of the scattering amplitudes within \mg{}.
The differential cross section for the production of a final state $X$ in the collision of two hadrons reads, at \acr{LO},
\begin{equation}
    \mathrm{d}\sigma = \sum_{a,b} f_a(x_1, \muF)\, f_b(x_2, \muF)\; \frac{1}{2\hat s}\, \overline{\lvert \mathcal{M}_{ab\to X}(\muR) \rvert^2}\; \mathrm{d}\Phi_n\, \mathrm{d}x_1\, \mathrm{d}x_2\,,
    \label{eq_matrix_elements_xsec}
\end{equation}
where $f_a$ and $f_b$ are the \acrpl{PDF} of the two incoming partons, evaluated at the momentum fractions $x_1$ and $x_2$ and at the factorisation scale $\muF$. The renormalisation scale $\muR$ is the scale at which the couplings of the matrix element are evaluated, $1/(2\hat s)$ is the flux factor with $\hat s = x_1 x_2 s$ and $s$ the squared centre-of-mass energy of the hadronic collision, and $\mathrm{d}\Phi_n$ is the Lorentz-invariant phase-space measure of the $n$-body final state,
\begin{equation}
    \mathrm{d}\Phi_n = (2\pi)^4\,\delta^{(4)}\Big(p_a+p_b-\sum_{i=1}^n p_i\Big)\prod_{i=1}^n \frac{\mathrm{d}^3 p_i}{(2\pi)^3\,2E_i}\,,
    \label{eq_matrix_elements_dphi}
\end{equation}
with $p_a$ and $p_b$ the momenta of the incoming partons, and $p_i$ and $E_i$ the momenta and energies of the final-state particles.

The term $\overline{\lvert\mathcal{M}\rvert^2}$ is the squared scattering amplitude, summed over the final-state colours and helicities and averaged over the initial-state ones, which we call the spin- and colour-averaged squared amplitude. It collects the contributions of all the Feynman diagrams describing the process at a given order in perturbation theory,
\begin{equation}
  \overline{\lvert\mathcal{M}\rvert^2} = \frac{1}{\mathcal{S}\,N_{\rm avg}}
  \sum_{\{\lambda\}}\;\sum_{\rm colours} |\mathcal{M}(\{p,\lambda\})|^2\,,
  \label{eq_matrix_elements_average}
\end{equation}
with $\{p,\lambda\}$ the momenta and helicities of the external particles,
$N_{\rm avg}$ the number of initial-state spin and colour states and
$\mathcal{S}$ the symmetry factor for identical final-state particles.

Before describing the new developments, we recall the technical steps through
which \mg{} turns a process definition into a cross section and a sample of
events at leading order.

\paragraph{Diagram generation}
Given a process and a model in the \acr{UFO} format~\cite{Degrande:2011ua,Darme:2023jdn}, \mg{}
constructs all the tree-level Feynman diagrams by recursively merging the
external legs through the vertices of the model, subject to the requested
coupling-order constraints, and identifies the partonic subprocesses that
share the same set of diagrams~\cite{Alwall:2011uj}. This step is essentially
unchanged with respect to \mgamc~\cite{Alwall:2014hca}, up to details (for
example the treatment of flavour as a run-time label and the crossing fold,
described in \cref{subsubsection_madmatrix_flavour,subsubsection_madmatrix_crossing}).

\paragraph{Evaluation of the amplitude}
Each Feynman diagram is the product of a colour factor and of a colour-stripped amplitude.
For fixed momenta and helicities $\{p,\lambda\}$ of the external particles,
the colour-stripped amplitude of the $i$-th diagram is a complex number, $\mathcal{M}_i(\{p,\lambda\})$.
It is evaluated numerically with the helicity-amplitude method of
\helas{}~\cite{Hagiwara:1990dw,Murayama:1992gi}.
The helicity routines that are required for the evaluation of each diagram are generated automatically from the
Lorentz structures of the model by \aloha~\cite{deAquino:2011ub}, and a wavefunction shared by several diagrams is computed only once.

 The helicity sum can be performed in three ways:
  explicitly, evaluating each
helicity configuration in turn; by
Monte Carlo, drawing one helicity configuration for each phase-space point;
or with helicity recycling~\cite{Mattelaer:2021xdr}, where the parts of the
computation shared by several configurations are evaluated only once. In all
three cases, the helicity configurations that vanish identically are identified
numerically on the first phase-space points and skipped afterwards (helicity
filtering).

\paragraph{Colour}
Each diagram comes with a colour factor $c_i^{\{a\}}$, a product of
generators and structure constants read off its vertices, where
$\{a\}$ denotes the colour indices of the external legs, initial state
included, and the full amplitude is
$\mathcal{M}^{\{a\}}=\sum_i c_i^{\{a\}}\,\mathcal{M}_i$. The
colour degrees of freedom are factored out by decomposing the colour factors
on a basis of colour structures $F_\sigma$, labelled by the colour orderings
$\sigma$ of the external legs, $c_i=\sum_\sigma \kappa_{\sigma i}\,F_\sigma$, so
that
\begin{equation}
  \mathcal{M}^{\{a\}}(\{p,\lambda\}) =
  \sum_{\sigma} \mathcal{A}_\sigma(\{p,\lambda\})\,F_\sigma^{\{a\}}\,,
  \qquad
  \mathcal{A}_\sigma = \sum_i \kappa_{\sigma i}\, \mathcal{M}_i\,.
  \label{eq_matrix_elements_colourdecomposition}
\end{equation}
The default basis is the trace
basis~\cite{Paton:1969je,Mangano:1987xk,Mangano:1990by}: for $n_g$ gluons,
\begin{equation}
  F_\sigma^{a_1\ldots a_{n_g}} =
  \mathrm{Tr}\big(T^{a_{\sigma(1)}}\,T^{a_{\sigma(2)}}\cdots T^{a_{\sigma(n_g)}}\big)\,,
  \label{eq_matrix_elements_tracebasis}
\end{equation}
with $\sigma$ running over the permutations of the $n_g$ legs that are not
related by the cyclicity of the trace, which can be taken as those with
$\sigma(1)=1$. For a quark line, the trace is replaced by the open string
$(T^{a_{\sigma(1)}}\cdots T^{a_{\sigma(m)}})_{i_q i_{\bar q}}$ of the
generators of the $m$ gluons attached to it, with $i_q$ and $i_{\bar q}$ the
fundamental indices of the quark and the antiquark and $\sigma$ running over
all the orderings of these gluons. With several quark lines, it is replaced by a product of such strings, one per line. The
coefficients $\mathcal{A}_\sigma$ are the colour-ordered (also called partial, or
dual) amplitudes: gauge-invariant combinations of the diagram amplitudes, with
the rational coefficients $\kappa_{\sigma i}$ obtained from the colour algebra,
which is performed symbolically when the code is generated. The sum over colours in
\cref{eq_matrix_elements_average} then takes the form
\begin{equation}
  \sum_{\rm colours} |\mathcal{M}|^2 =
  \sum_{\sigma,\sigma'} \mathcal{A}_\sigma^{*}\, C_{\sigma\sigma'}\, \mathcal{A}_{\sigma'}\,,
  \qquad
  C_{\sigma\sigma'} = \sum_{\{a\}} \big(F_\sigma^{\{a\}}\big)^{*}\,
  F_{\sigma'}^{\{a\}}\,,
  \label{eq_matrix_elements_coloursum}
\end{equation}
where the colour matrix $C_{\sigma\sigma'}$ is a symmetric matrix of real numbers computed once and for
all at generation time. For $n_g$ gluons the basis has $(n_g-1)!$ elements, so
that this quadratic form eventually dominates the cost of the evaluation (see
\cref{subsubsection_madmatrix_ddm}). At \acr{LC}, i.e.\ at leading order in $1/N_c$, with $N_c=3$ the number of colours, the
colour matrix is diagonal and each element of the trace basis corresponds to a
single colour flow~\cite{Maltoni:2002mq}. The term
$C_{\sigma\sigma}|\mathcal{A}_\sigma|^2$ is then the weight of that flow, which allows \mg{} to assign an \acr{LC} colour flow to each event, as required by the parton
shower.

\paragraph{Integration}
The last step is the integration of $\overline{\lvert\mathcal{M}\rvert^2}$, convoluted
with the parton densities, over the phase space of the final state,
\cref{eq_matrix_elements_xsec}, with Monte Carlo methods that also deliver
unweighted events. The difficulty is that the matrix element is a strongly
peaked function of the momenta: its peaks follow the propagator structure of
the individual diagrams, different diagrams peak in different regions of
phase space, and no single parametrisation of the phase space can flatten all
of them at once. How this is addressed is the topic of
\cref{section_lo_generation}.

\paragraph{Organisation of the section}
\mg{} ships four codes that evaluate the amplitudes along the lines described
above. The first is the \fortran{} code inherited from \mgamc{}: one routine per
subprocess, generated from the \helas{} calls diagram by diagram, which remains
the reference against which the others are validated. The second,
\madmatrix{} (\cref{subsection_madmatrix}), follows the same
diagram-by-diagram strategy but is written in \cpp{} with \acr{SIMD} and \acr{GPU}
execution in mind, and adds many optimisations absent from \mgamc{}. The
third, \pyamplicol{} (\cref{subsection_recursion}), abandons Feynman diagrams
altogether and builds the colour-ordered amplitudes by Berends--Giele
recursion, which is the method of choice at high multiplicity. The fourth,
\madloop{} (\cref{subsection_loop}), extends the diagram-by-diagram helicity
method to one-loop amplitudes, the loop integrals being reduced numerically at
run time. These codes are not alternatives for the same task. \madmatrix{} is the default for the tree-level matrix elements of the \acr{LO} event generation; \pyamplicol{} is an option for high-multiplicity processes (\cref{subsection_amplicol}); the \fortran{} code serves the \madevent{} mode and most building blocks of the \acr{NLO} computations; and \madloop{} provides the one-loop amplitudes. \Cref{appendix_capabilities} lists the status of each.

\Cref{subsection_gauge} and \crefrange{subsection_polarization}{subsection_quarkonia} cover
topics that cut across these codes, with the restrictions stated in
each of them: the gauges available for the vector-boson propagators and
polarisation vectors (\cref{subsection_gauge}); the spin structure of the amplitudes,
i.e.\ polarised matrix elements and spin-density matrices
(\cref{subsection_polarization}); the support of models beyond the \acr{SM},
from the \acr{UFO} input to coupling orders, decay widths and running
parameters (\cref{subsection_bsm}); and finally the extension of the amplitude
evaluation to the production of quarkonia and leptonia
(\cref{subsection_quarkonia}).

%% file: sub_gauge.tex
\subsection{Gauge choices}
\label{subsection_gauge}
\contributors{Kentarou Mawatari}

Since the release of \mgamc{}, several new gauge choices have been introduced in the code~\cite{Hagiwara:2020tbx,Chen:2022gxv,Hagiwara:2024xdh}.
We briefly introduce the gauges supported by \mg{} in this subsection: the unitary, Feynman, axial (parton-shower) and \acr{FD} gauges.

\paragraph{Unitary and Feynman gauges}
The original \helas{} library employs covariant gauges for vector-boson propagators and interactions. In particular, it uses
the unitary gauge for massive vector bosons, such as the $W$ and $Z$ bosons, of mass $m_V$,
\begin{align}
  D_{\mu\nu}(q)=\frac{i}{q^2-m_V^2+i\epsilon}
   \left[-g_{\mu\nu}+\frac{q_\mu q_\nu}{m_V^2}\right]\,,
   \qquad
  D_{\pi}(q)=0\,,
\end{align}
and the Feynman gauge
(or Feynman--'t Hooft gauge) for massless vector bosons, such as photons and gluons,
\begin{align}
  D_{\mu\nu}(q)=\frac{-i g_{\mu\nu}}{q^2+i\epsilon}\,.
\end{align}
Here $D_\pi$ denotes the propagator of the Goldstone boson $\pi$ associated with the massive vector boson. The Goldstone bosons are completely removed in the unitary gauge.
These gauges have been adopted as the default gauge choices for tree-level calculations in \mg{} and its predecessors. \mg{} switches to the \acr{FD} gauge, process by process, where it is needed (\cref{subsubsection_madmatrix_validation}).\footnote{The fixed-width scheme breaks gauge invariance, so that with a finite width the prediction can differ from one gauge to the other, typically by terms of order $\Gamma/M$. For consistency with the external states, which are on shell, the propagators of a particle that is also an external state automatically carry no width. If such a propagator can go on shell, the process itself is not well defined and the region where it does has to be removed by cuts.}

In \mgamc, the Feynman gauge is also available for massive gauge bosons, in particular for loop calculations,
\begin{align}
  D_{\mu\nu}(q)=\frac{-ig_{\mu\nu}}{q^2-m_V^2+i\epsilon}\,,
    \qquad
  D_{\pi}(q)=\frac{i}{q^2-m_V^2+i\epsilon}\,,
\end{align}
where the associated Goldstone-boson propagator, as well as the ghost propagator, also contributes.

In the unitary and Feynman gauges, the polarisation vectors $\varepsilon^\mu(p,\lambda)$ of a vector boson of momentum $p$ and helicity $\lambda=\pm1,0$ are the standard ones of \helas{}~\cite{Hagiwara:1990dw,Murayama:1992gi}. The longitudinal one, absent for massless vector bosons, grows like $E/m_V$ with the energy $E$ of the boson, which can lead to severe cancellations among individual amplitudes at high energy.

\paragraph{Parton-shower gauge} While non-covariant gauges have long been studied in \acr{QCD}~\cite{Hagiwara:2020tbx,Amati:1978wx,Amati:1978by,Ellis:1978sf,Ellis:1978ty,Kalinowski:1980ju,Kalinowski:1980wea,Gunion:1985pg,Catani:1999ss,Nagy:2007ty},
a special light-cone gauge, referred to as the parton-shower gauge~\cite{Hagiwara:2020tbx}, was introduced in \mgamc{} for massless gauge bosons in \acr{QED} and \acr{QCD} to avoid unphysical gauge cancellations among individual Feynman amplitudes,
\begin{align}
  D_{\mu\nu}(q)
  &=\frac{-i}{q^2+i\epsilon}
    \left[g_{\mu\nu}
    -\frac{n_\mu q_\nu+q_\mu n_\nu}{n\cdot q}\right]
   \equiv\frac{-i\tilde g_{\mu\nu}}{q^2+i\epsilon}\,,
  \label{eq_gauge_ps_prop}
\end{align}
where the gauge vector $n^\mu$ is light-like for any virtuality of the gauge boson, $n^2=0$, and points opposite to its three-momentum,
\begin{align}
  n^\mu=\left({\rm sgn}(q^0),\,-\vec q/|\vec q|\right)\,.
  \label{eq_gauge_n}
\end{align}

\paragraph{Feynman-diagram gauge} The parton-shower gauge was subsequently extended to massive gauge bosons in spontaneously broken gauge theories, which defines the \acr{FD} gauge~\cite{Chen:2022gxv}.
Starting from the Lagrangian in the light-cone gauge, the equation of motion for massive weak bosons mixes the four-component gauge-boson field with the associated Goldstone boson. The resulting five-component fields have $5\times5$ matrix propagators~\cite{Chen:2022gxv,Chen:2022xlg},
\begin{align}
  D_{MN}(q) = \frac{i}{q^2-m_V^2+i\epsilon}
  \begin{pmatrix}
          -\tilde g_{\mu\nu}
           & i \dfrac{m_V\, n_\mu}{n\cdot q} \\
          -i \dfrac{m_V\, n_\nu}{n\cdot q} & 1 \\
  \end{pmatrix}\,,
\end{align}
where $M,N=0,\ldots,4$, with $0,\ldots,3$ corresponding to the Lorentz indices $\mu,\nu$ and $4$ to the Goldstone-boson component. The tensor $\tilde g_{\mu\nu}$ and the gauge vector $n^\mu$ are defined in \cref{eq_gauge_ps_prop,eq_gauge_n}, respectively.

The polarisation vectors of massive gauge bosons with helicity $\lambda=\pm1,0$ in the \acr{FD} gauge are represented as five-component vectors~\cite{Chen:2022gxv},
\begin{align}
  \varepsilon^M(p,\pm)&=(\varepsilon^\mu(p,\pm),\,0)\,,\\
  \varepsilon^M(p,0)&=(\tilde\varepsilon^\mu(p,0),\,i)\,,
  \label{eq_gauge_5eL}
\end{align}
with the reduced longitudinal polarisation vector~\cite{Hagiwara:2020tbx,Chen:2022gxv}
\begin{align}
  \tilde\varepsilon^\mu(p,0)&=\varepsilon^\mu(p,0)-\frac{p^\mu}{m_V}
   =-\frac{m_V\,n^\mu}{n\cdot p}\,,
  \label{eq_gauge_eL-tilde}
\end{align}
where $\varepsilon^\mu(p,\lambda)$ denotes the ordinary polarisation vector. Note that the propagators and polarisation vectors of massless gauge bosons in the \acr{FD} gauge are identical to those in the parton-shower gauge.

The reduced longitudinal polarisation vector in \cref{eq_gauge_eL-tilde} is suppressed by the energy, while the fifth component in \cref{eq_gauge_5eL}, corresponding to the Goldstone boson, becomes dominant at high energies. This provides a direct manifestation of the Goldstone-boson equivalence theorem. Consequently, numerical evaluations in the \acr{FD} gauge can, in general, substantially reduce cancellations among individual Feynman amplitudes, particularly in high-energy collisions~\cite{Hagiwara:2020tbx,Chen:2022gxv,Chen:2022xlg,Hagiwara:2024xdh,Furusato:2024ghr,Furusato:2026vhc}, thereby improving numerical stability~\cite{Hagiwara:2026lul}.

\begin{figure}[htbp]
  \centering
  \begin{subfigure}{0.49\textwidth}
    \centering
    \includegraphics[width=\textwidth]{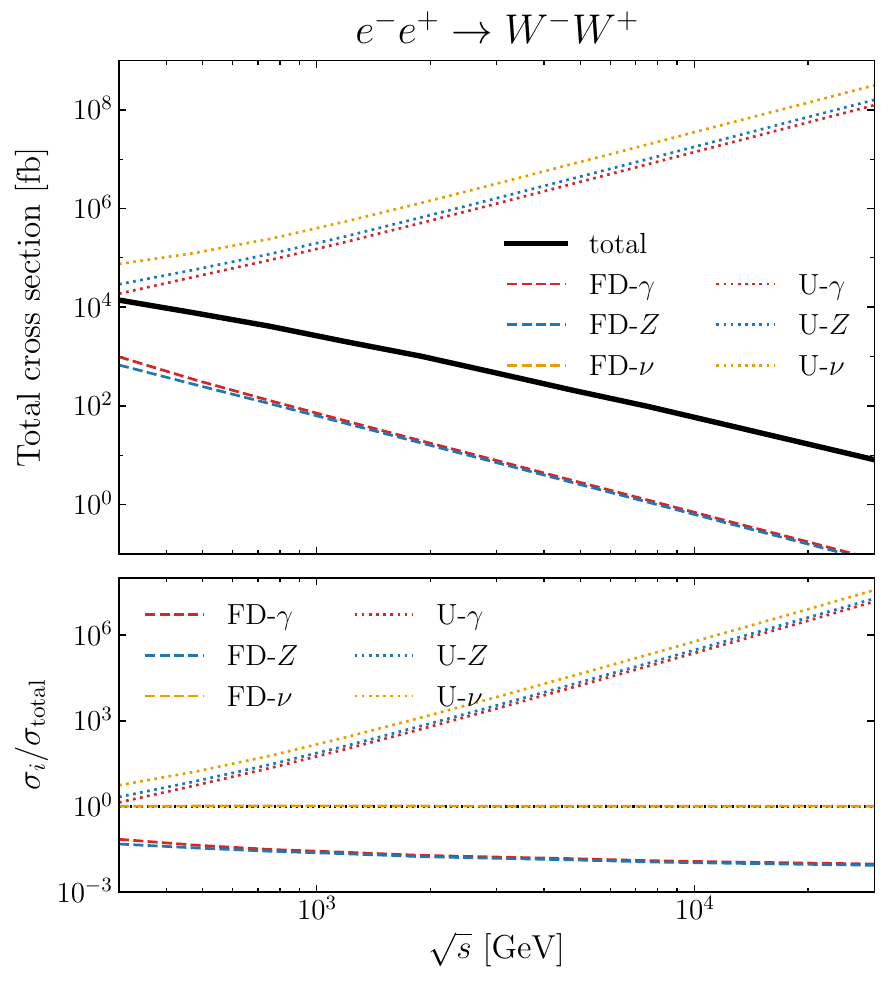}
    \caption{$e^-e^+\to W^-W^+$}
    \label{fig_gauge_fd_cross_ww}
  \end{subfigure}
  \hfill
  \begin{subfigure}{0.49\textwidth}
    \centering
    \includegraphics[width=\textwidth]{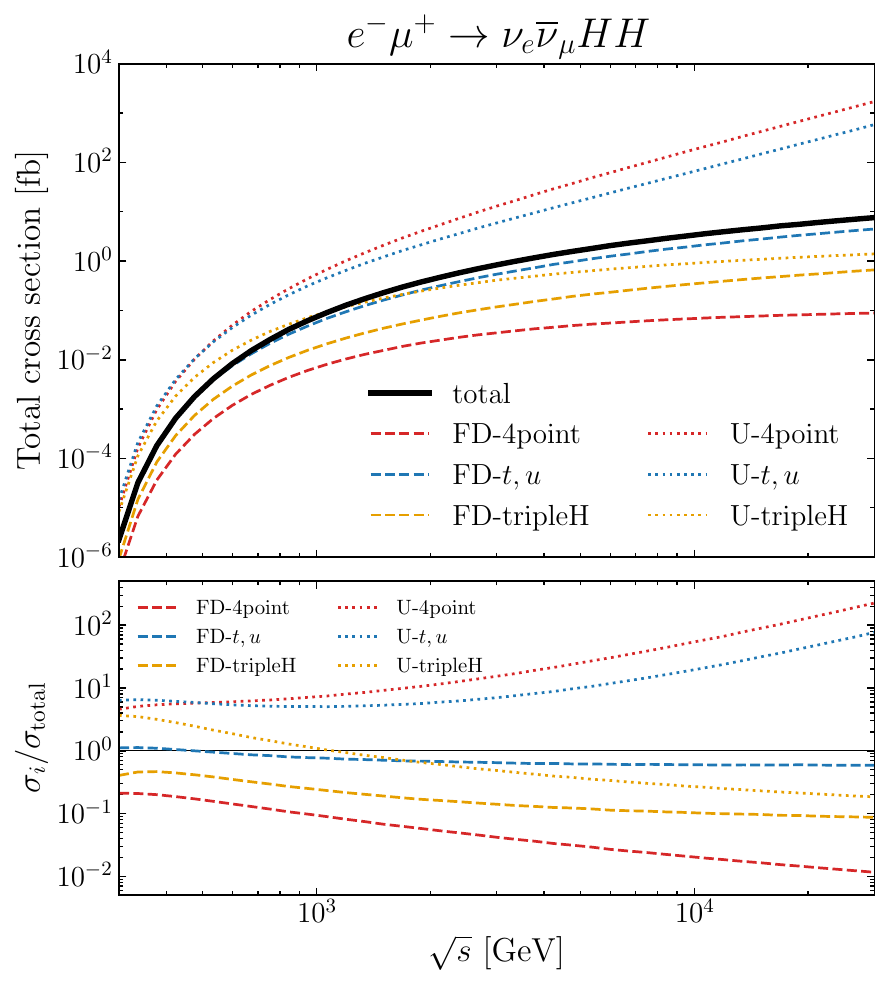}
    \caption{$e^-\mu^+\to\nu_e\bar\nu_\mu HH$}
    \label{fig_gauge_fd_cross_hh}
  \end{subfigure}
  \caption{Total cross sections (solid black) of $e^-e^+\to W^-W^+$ (left) and $e^-\mu^+\to\nu_e\bar\nu_\mu HH$ (right) as a function of the collision energy, compared with the contributions of the individual diagrams squared on their own, in the \acr{FD} gauge (dashed) and in the unitary gauge (dotted): the photon, $Z$ and neutrino exchanges for $W$-pair production, the last one lying under the total in the \acr{FD} gauge; the four-point $WWHH$ contact interaction, the $t$- or $u$-channel $W$ exchange and the $s$-channel triple-Higgs coupling for Higgs-pair production. Lower panels: ratio of each contribution to the total cross section.}
  \label{fig_gauge_fd_cross}
\end{figure}

\Cref{fig_gauge_fd_cross} compares the high-energy behaviour of individual \acr{FD}-gauge amplitudes with that of their counterparts in the conventional unitary gauge.
The left panel shows the collision-energy dependence of the total cross section for the $e^-e^+\to W^-W^+$ process as a representative example.
The total cross section, shown by the solid black line, is identical in the two gauges, as required by gauge invariance, and decreases with the energy.
Only the sum of the three amplitudes is gauge invariant:
the $s$-channel photon and $Z$ exchanges and the $t$-channel neutrino exchange.
In the unitary gauge, all three individual amplitudes squared, shown by dotted lines, grow with energy
because of the longitudinal polarisation vectors of the final-state $W$ bosons.
The ratio in the lower panel provides a measure of the cancellation among interfering amplitudes.
In contrast, in the \acr{FD} gauge, shown by dashed lines, no such energy growth is observed, and the $\nu$-exchange amplitude entirely dominates the total cross section.
The energy dependence of each amplitude varies with the polarisation of the initial and final states~\cite{Chen:2022gxv,Furusato:2024ghr}.

The right panel of \cref{fig_gauge_fd_cross} shows the same comparison for the $e^-\mu^+\to\nu_e\bar\nu_\mu HH$ process.
We consider $e^-\mu^+$ collisions to isolate \acr{VBF} production, $W^{-*}W^{+*}\to HH$, in a gauge-invariant manner~\cite{Ruiz:2021tdt}.
The process has four Feynman diagrams: the four-point $WWHH$ contact diagram, the $t$- and $u$-channel $W$-exchange diagrams, and the $s$-channel diagram involving the triple-Higgs coupling.
In the unitary gauge, despite the absence of external massive gauge bosons,
we still observe unphysical energy growth at high energies in all contributions except the one from the triple-Higgs coupling.
In the \acr{FD} gauge, in contrast, there is no subtle cancellation among the amplitudes.
The dashed blue line indicates positive interference between the $t$- and $u$-channel amplitudes at high energies.

With little interference among \acr{FD}-gauge amplitudes, the channel weights in \cref{eq_lo_intro_alpha_amplitude} closely follow the integrand in the single-diagram-enhanced multi-channel integration described in \cref{subsection_lo_intro}.
This can significantly improve the integration~\cite{Hagiwara:2026lul}.
By removing these cancellations, the \acr{FD} gauge also keeps the numerical precision of the amplitudes independent of the energy, which allows their evaluation in mixed precision (\cref{subsubsection_madmatrix_validation}).

%% file: sub_madmatrix.tex
\subsection{MadMatrix}
\label{subsection_madmatrix}
\contributors{Daniele Massaro, Olivier Mattelaer, Stefan Roiser, Frantisek Stloukal, Andrea Valassi, Zenny Wettersten}

One of the new tree-level matrix-element code providers introduced in \mg{} is \madmatrix.
It keeps the
diagram-by-diagram evaluation of the helicity amplitudes of the \fortran{} code,
but it is written in \cpp{} and is built around a set of optimisations of the
generated code, both at generation time and at run time. The most far-reaching of these is the data-parallel evaluation of the amplitudes on
vector \acrpl{CPU} and on \acrpl{GPU}.

The motivation for these optimisations is the cost of the matrix element itself. At \acr{LO}, the
computational cost of the naive diagram-based matrix-element evaluation scales factorially
with the number of final-state particles, due to the combinatorial nature of
the Feynman diagrams, and it quickly becomes the bottleneck of the
event-generation workflow. Profiling a typical \mgamc{} event-generation job
confirms this: for $g g \to t\bar t g g$ more than $90\%$ of the run time
of the \madevent{} executable is spent in the matrix-element routine, and the
fraction grows with the multiplicity of the process. For lower-multiplicity
processes the other steps of the event generation weigh more, those steps
being the subject of \cref{section_lo_generation}.

The \madmatrix{} output is the default both for \acr{LO} cross-section and event generation and for the \emph{standalone} mode.
This second mode generates a simplified version of the code, consisting only of the components related to the computation of the matrix element, with which the user can compute the matrix element of a given subprocess for a set of events.
In this subsection, we use this mode to measure the matrix-element throughput, called throughput for short, i.e.\ the number of squared matrix elements evaluated per second for a given subprocess on given hardware, e.g.\ a \acr{CPU} with vector instructions or a \acr{GPU}.\footnote{In this mode, the phase-space points are generated by an implementation of \rambo{} running on both \acrpl{CPU} and \acrpl{GPU}.}

The optimisations fall into two groups, which the rest of this subsection describes.
The first group reduces the amount of code to generate and the amount of work per phase-space point.
Flavour is promoted to a run-time label, so that partonic channels that differ only by the flavour of their massless fermions share a single matrix element (\cref{subsubsection_madmatrix_flavour}).
Crossing symmetry further reduces the number of matrix elements to generate, and the parity symmetry of \acr{QCD} the number of helicity configurations to evaluate (\cref{subsubsection_madmatrix_crossing}).
For multi-gluon amplitudes, the overcomplete trace basis of \cref{eq_matrix_elements_tracebasis} is replaced by a basis of $(n_g-2)!$ half-ladder structures, which lowers the cost of the colour sum (\cref{subsubsection_madmatrix_ddm}).
The second group is data parallelism.
The evaluation of the helicity amplitudes follows the same sequence of operations at every phase-space point, with almost no branching, so that many events can be processed in lockstep. This is done either in the lanes of a vector register on a \acr{CPU}, through \acr{SIMD} instructions, or in the threads of a \acr{GPU}, through the \acr{SIMT} paradigm.
The two execution models, the constraints they put on the code and the history of this development are described in \cref{subsubsection_madmatrix_simd}.
Finally, \cref{subsubsection_madmatrix_validation} introduces the mixed-precision mode of \madmatrix{} and validates it, and \cref{subsubsection_madmatrix_performance} summarises the validation of the code and measures its throughput on \acrpl{CPU} and \acrpl{GPU} in double, single and mixed precision.

\subsubsection{Flavour as a run-time label}
\label{subsubsection_madmatrix_flavour}

A hadron-collider signature is never a single partonic process: $W$-pair
production receives contributions from $u\bar u$, $d\bar d$, $c\bar c$ and
$s\bar s$ initial states and many more with the full \acr{SM} \acr{CKM} matrix, and adding one or two jets turns a handful of channels
into several tens.  Each used to be a process in its own right, generated and
compiled independently of the others, so that the number of matrix elements
grew combinatorially with the number of light-quark legs -- and with it the
generation time, the volume of code, the compilation time and the number of
phase-space integrations to optimise.

Part of this cost was already avoided in \mgamc{}: channels whose matrix elements are analytically identical, such as the $u\bar u$ and $c\bar c$ ones above,
share one piece of code.\footnote{For a model in which both flavours are massless and the \acr{CKM} matrix is diagonal.}  But that identification stops at exact equality.
Channels that differ only slightly, such as $u\bar u\to W^+W^-$ and
$d\bar d\to W^+W^-$, are still generated separately, although their Feynman
diagrams share the same spinor structures, the same propagators and the same
colour algebra.  Flavour enters in only two places -- which vertices exist, and
the value of the coupling at each of them.  Everything else is flavour blind.

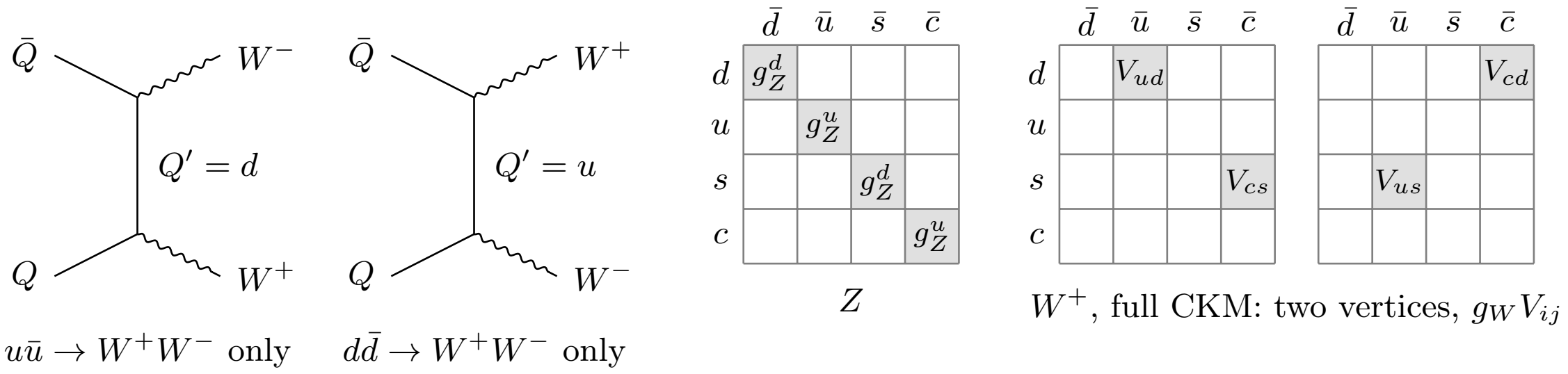
\begin{figure}[t]
\centering
\begin{tikzpicture}[
  x=0.985cm, y=1cm, line width=0.5pt,
  bos/.style={draw, decorate,
      decoration={snake, amplitude=0.7pt, segment length=4pt, post length=1.5pt}},
  lbl/.style={font=\footnotesize},
  cel/.style={font=\scriptsize},
]
\newcommand{\ctab}[5]{%
  \foreach \c/\r/\t in {#4} {
     \fill[black!12] ({#1+0.52*\c},{#2-0.52*\r-0.52}) rectangle ++(0.52,0.52);
     \node[cel] at ({#1+0.52*\c+0.26},{#2-0.52*\r-0.26}) {$\t$};}
  \draw[black!50, step=0.52, shift={({#1},{#2-2.08})}] (0,0) grid (2.08,2.08);
  \foreach \l [count=\i from 0] in {\bar d,\bar u,\bar s,\bar c}
     \node[lbl] at ({#1+0.52*\i+0.26},{#2+0.22}) {$\l$};
  \ifnum#5=1
  \foreach \l [count=\i from 0] in {d,u,s,c}
     \node[lbl] at ({#1-0.22},{#2-0.52*\i-0.26}) {$\l$};
  \fi
  \node[lbl, anchor=north] at ({#1+1.04},{#2-2.18}) {#3};}

\newcommand{\wwdiag}[5]{%
  \draw ({#1},0.35) -- ({#1+0.80},0.75);
  \draw ({#1},2.45) -- ({#1+0.80},2.05);
  \draw ({#1+0.80},0.75) -- ({#1+0.80},2.05);
  \draw[bos] ({#1+0.80},0.75) -- ({#1+1.60},0.35);
  \draw[bos] ({#1+0.80},2.05) -- ({#1+1.60},2.45);
  \node[lbl, anchor=east] at ({#1-0.02},0.35) {$Q$};
  \node[lbl, anchor=east] at ({#1-0.02},2.45) {$\bar Q$};
  \node[lbl, anchor=west] at ({#1+1.62},0.35) {$#2$};
  \node[lbl, anchor=west] at ({#1+1.62},2.45) {$#3$};
  \node[lbl, anchor=west] at ({#1+0.86},1.40) {$Q'=#4$};
  \node[lbl, anchor=north] at ({#1+0.90},-0.05) {#5 only};}
\wwdiag{-2.40}{W^+}{W^-}{d}{$u\bar u\to W^+W^-$}
\wwdiag{0.85}{W^-}{W^+}{u}{$d\bar d\to W^+W^-$}

\ctab{4.25}{2.55}{$Z$}
  {0/0/g_Z^d,1/1/g_Z^u,2/2/g_Z^d,3/3/g_Z^u}{1}
\ctab{7.30}{2.55}{}
  {1/0/V_{ud},3/2/V_{cs}}{1}
\ctab{9.80}{2.55}{}
  {3/0/V_{cd},1/2/V_{us}}{0}
\node[lbl, anchor=north] at (9.59,0.37) {$W^+$, full CKM: two vertices, $g_W V_{ij}$};
\end{tikzpicture}
\caption{A merged vertex is a coupling table indexed by flavour. Rows give the flavour $f_1$ of the first leg and columns that of the second, $\bar f_2$, all fields outgoing, so that a filled cell is a physical vertex, such as $u\bar uZ$ or $d\bar uW^+$, and holds the coupling to use; an empty cell makes the vertex return zero. A table holds at most one coupling per row and per column, so that the flavour of one leg fixes that of the other. Left panel: in $q\bar q\to W^+W^-$ the flavour $Q'$ of the exchanged quark is read from the $W$ table. The diagram with the $W^+$ on the quark leg exists only for $u\bar u$, with $Q'=d$, and the one with the two $W$ bosons exchanged only for $d\bar d$, with $Q'=u$: one matrix element holding both diagrams serves both channels. Right panel: the table of the $Z$ boson and the two tables of the $W^+$ boson with the full \acr{CKM} matrix, whose off-diagonal elements require a second vertex; with a diagonal \acr{CKM} matrix only the first one remains. Every wavefunction carries its flavour, so that each \helas{} call reads the cell it needs.}
\label{fig_madmatrix_flavour_vertex}
\end{figure}

The new flavour mode (enabled by default in \mg{}) resolves the flavour when the code is \emph{run} rather than
when it is \emph{generated}.  In the \acr{UFO} model, all massless quarks are replaced by
a single generic field $Q$, all massless charged leptons by a field $\ell$, and
the neutrinos by a field
$\nu$.
Interactions are merged accordingly, and a coupling associated with a merged vertex is no longer a single
number but a small table indexed by flavour, holding the allowed flavour flows and the coupling to use for each of them (\cref{fig_madmatrix_flavour_vertex}).
Each table holds at most one coupling per row and per column, so that the flavour of one fermion of a vertex fixes that of the other. A vertex with flavour mixing, such as that of the $W$ boson with the full \acr{CKM} matrix, is therefore split into several merged vertices.

The evaluation of the matrix element then requires, in addition to the momenta and helicities, the flavour index of each external particle. This flavour is propagated through all the \helas{} calls of the computation. Flavour conservation (or violation) is thereby enforced by the very chain of \helas{} calls that
computes the amplitude, at the cost of one integer comparison per vertex.

\begin{figure}[t]
\centering
\begin{tikzpicture}[
  x=1cm, y=1cm, line width=0.5pt,
  bos/.style={draw, decorate,
      decoration={snake, amplitude=0.6pt, segment length=3.8pt, post length=1.5pt}},
  card/.style={draw=black!65, rounded corners=2pt, fill=black!3},
  ttl/.style={font=\footnotesize\bfseries},
  lbl/.style={font=\footnotesize},
  tny/.style={font=\scriptsize},
]
\newcommand{\Schan}[4]{%
  \begin{scope}[shift={(#1,#2)}, draw=#4, text=#4]
    \draw (0,0.34) -- (0.34,0) -- (0,-0.34);
    \draw[bos]  (0.34,0) -- (0.74,0);
    \draw (1.08,0.34) -- (0.74,0) -- (1.08,-0.34);
    \node[tny] at (0.54,0.22) {$#3$};
  \end{scope}}
\newcommand{\Tchan}[4]{%
  \begin{scope}[shift={(#1,#2)}, draw=#4, text=#4]
    \draw (0,0.34) -- (1.08,0.34);
    \draw[bos]  (0.54,0.34) -- (0.54,-0.34);
    \draw (0,-0.34) -- (1.08,-0.34);
    \node[tny] at (0.76,0) {$#3$};
  \end{scope}}

\node[ttl] at (4.20,5.70) {(a) one matrix element per channel};
\node[lbl, anchor=east] at (1.85,4.42) {$e^+e^-\to\mu^+\mu^-$};
\draw[card] (1.90,4.00) rectangle (4.71,4.84);
\Schan{2.10}{4.42}{\gamma}{black} \Schan{3.42}{4.42}{Z}{black}
\node[lbl, anchor=east] at (1.85,2.92) {$e^+e^-\to e^+e^-$};
\draw[card] (1.90,2.50) rectangle (7.35,3.34);
\Schan{2.10}{2.92}{\gamma}{black} \Schan{3.42}{2.92}{Z}{black}
\Tchan{4.74}{2.92}{\gamma}{black} \Tchan{6.06}{2.92}{Z}{black}
\node[lbl, anchor=north] at (4.62,2.40) {2 matrix elements, with 2 and 4 diagrams};

\begin{scope}[shift={(-0.6,0)}]
\node[ttl] at (11.52,5.70) {(b) one matrix element for $\ell^+\ell^-\to\ell^+\ell^-$};
\node[lbl, anchor=south west] at (8.80,4.86) {$e^+e^-\to\mu^+\mu^-$};
\draw[card] (8.80,4.00) rectangle (14.25,4.84);
\Schan{9.00}{4.42}{\gamma}{black} \Schan{10.32}{4.42}{Z}{black}
\Tchan{11.64}{4.42}{\gamma}{black!30} \Tchan{12.96}{4.42}{Z}{black!30}
\node[lbl, anchor=south west] at (8.80,3.36) {$e^+e^-\to e^+e^-$};
\draw[card] (8.80,2.50) rectangle (14.25,3.34);
\Schan{9.00}{2.92}{\gamma}{black} \Schan{10.32}{2.92}{Z}{black}
\Tchan{11.64}{2.92}{\gamma}{black} \Tchan{12.96}{2.92}{Z}{black}
\end{scope}
\end{tikzpicture}
\caption{One matrix element serves several channels, and a mask skips the diagrams of the others. \textbf{(a)} $e^+e^-\to\mu^+\mu^-$ proceeds only through an $s$-channel photon and $Z$ boson, while $e^+e^-\to e^+e^-$ has that pair again in the $t$-channel: two matrix elements, with two and four diagrams. \textbf{(b)} With the massless leptons merged into one field $\ell$, one matrix element holds all four diagrams and serves both channels. A mask precomputed at generation time for each run-time flavour assignment switches off the diagrams that vanish for it: the two $t$-channel diagrams (grey) for $e^+e^-\to\mu^+\mu^-$, none for $e^+e^-\to e^+e^-$. The masked diagrams are never evaluated.}
\label{fig_madmatrix_flavour_mode}
\end{figure}
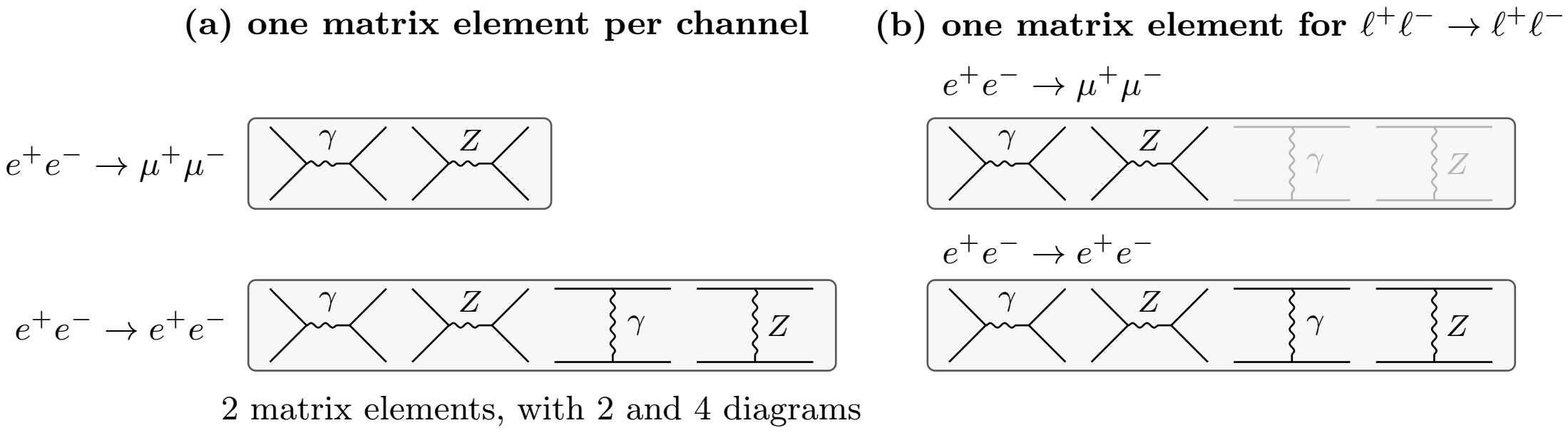

One matrix element then serves every channel, holding the \emph{union} of their
diagrams (\cref{fig_madmatrix_flavour_mode}). Evaluating a diagram that does not contribute to the requested flavour assignment costs time. This is avoided by precomputing, for each allowed flavour assignment, a bit mask over the wavefunctions and amplitudes. At run time, a single bitwise test on this mask then prevents the execution of the calls that do not contribute to the requested assignment.

The gains on the generation side are fewer matrix-element functions and a smaller
source code to generate and compile. The gain grows with the number of
light-quark legs: $pp\to W^++2j$ goes from 20 matrix elements and $842\,\mathrm{kB}$ of
source down to 7 and $375\,\mathrm{kB}$.  It comes on top of the identification of
identical matrix elements, so processes whose channels are already degenerate
-- $pp\to\ell^+\nu_\ell j$ with a diagonal \acr{CKM} matrix -- show no
reduction.  The diagram count per matrix element goes \emph{up}, as the union
property requires, but far less than the matrix-element count goes down. A
dedicated comparison is collected in \cref{tab_madmatrix_flavor_efficiency}.

At run time, on the other hand, the new mode is not expected to be faster than dedicated code, which does not need to handle flavour and has
neither vanishing diagrams nor masks to evaluate. The last two columns of
\cref{tab_madmatrix_flavor_efficiency} give this price. For a given flavour assignment, the slow-down per flavour is the ratio of the time needed to evaluate the matrix element for one event with flavour grouping, i.e.\ with the merged matrix element evaluated for that assignment, to the time needed without flavour grouping, i.e.\ with the dedicated matrix element of that assignment. Both times are averaged over many evaluations, so that any fixed overhead is negligible. They are measured with the \madmatrix{} standalone output built for AVX-512 with 512-bit vectors and single-precision amplitudes, on one core of an AMD EPYC 9355 with GCC 13.3, at a common phase-space point at $\sqrt{\hat s}=1\,\mathrm{TeV}$. Two assignments of the masked $pp\to 3j$ output, which the flavour-by-flavour output generates with the final-state legs in another order, are not compared. The ratio is given without (unmasked) and with (masked) the masks that switch off the diagrams vanishing for that assignment, and the table quotes its range over the flavour assignments of each process.

For most processes the difference is at the per cent level. It is larger for processes whose dedicated matrix element has far fewer diagrams than the merged one: without the masks, the slow-down is up to $1.39$ (for $pp\to W^++2j$).
The masks reduce this price to $1.09$ for the worst case: they switch off the additional diagrams and the wavefunctions that only these diagrams use. What remains is a fixed cost per event of the merged code, the sorting of the batch by flavour and the flavour-dependent identical-particle factor. A few entries fall below one, down to $0.95$ for $pp\to t\bar t j$; differences of a few per cent either way are within the spread of repeated measurements.
In the vectorised code the events of a call are sorted by flavour, so that each \acr{SIMD} vector holds one flavour assignment: a masked diagram is skipped for the whole vector, and so are the helicity configurations that vanish for that flavour, whose list is kept per flavour as in the \fortran{} code. A batch of mixed flavours costs at most $5\%$ more than a batch of a single flavour.

The merged matrix element reproduces the dedicated ones: over the 174 flavour assignments of the ten processes (with and without masks), on 128 phase-space points each, $|\mathcal{M}|^2$ agrees to a relative $1.5\times10^{-13}$ in double precision.

This mode is currently restricted to tree-level matrix elements and applied only to massless particles.

\begin{table}[t]
\centering
\small
\begin{tabular}{l?rrc?rrc?cc}
\toprule
 & \multicolumn{3}{c?}{flavour-by-flavour} & \multicolumn{3}{c?}{flavour mode} & \multicolumn{2}{c}{slow-down per flavour} \\
\cmidrule(lr){2-4}\cmidrule(lr){5-7}\cmidrule(lr){8-9}
process & $N_{\rm dir}$ & size\,[kB] & $N_{\rm diag}$ & $N_{\rm dir}$ & size\,[kB] & $N_{\rm diag}$ & unmasked & masked \\
\midrule
$pp\to \ell^{+}\,\ell^{-}$ & 2 & 68 & 2 & 1 & 34 & 2 & 1.01--1.02 & 1.01 \\
$pp\to W^{+}\,W^{-}$ & 2 & 96 & 3 & 1 & 52 & 4 & 1.32 & 1.02 \\
$pp\to Z\,Z$ & 2 & 85 & 2 & 1 & 43 & 2 & 1.00--1.02 & 1.02--1.03 \\
$pp\to \ell^{+}\,\nu_\ell j$ & 3 & 99 & 2 & 3 & 100 & 2 & 0.99--1.00 & 0.99--1.01 \\
$pp\to \ell^{+}\,\ell^{-} j$ & 6 & 248 & 4 & 3 & 124 & 4 & 1.00--1.04 & 1.01--1.04 \\
$pp\to t\bar t$ & 2 & 68 & 1--3 & 2 & 67 & 1--3 & 1.00 & 1.00 \\
$pp\to 2j$ & 12 & 389 & 1--4 & 8 & 265 & 2--4 & 1.00--1.19 & 1.00--1.07 \\
$pp\to W^{+}+2j$ & 20 & 842 & 2--8 & 7 & 375 & 6--8 & 0.97--1.39 & 0.96--1.09 \\
$pp\to t\bar t j$ & 4 & 209 & 5--16 & 4 & 208 & 5--16 & 0.95--1.01 & 0.95--1.00 \\
$pp\to 3j$ & 16 & 906 & 5--25 & 10 & 671 & 10--25 & 0.99--1.19 & 1.00--1.04 \\
\bottomrule
\end{tabular}
\caption{Effect of the flavour mode at \acr{LO}. $N_{\rm dir}$ is the number of independent matrix elements, ``size'' the volume of generated matrix-element source code and $N_{\rm diag}$ the number of Feynman diagrams per matrix element (range over the directories); both halves already share the code of numerically identical channels. The last two columns give the range, over the flavour assignments, of the slow-down per flavour, the ratio of the time to evaluate one event with and without flavour grouping (see the text), without and with the masks.}
\label{tab_madmatrix_flavor_efficiency}
\end{table}

\subsubsection{Crossing and parity symmetries}
\label{subsubsection_madmatrix_crossing}

Two symmetries of tree-level amplitudes are exploited to reduce the number of matrix elements that have to be generated and the number of helicity configurations that have to be evaluated: crossing, which is exact,\footnote{This includes the treatment of the widths: the width of a propagator is kept for time-like and dropped for space-like momenta, a choice made at run time from the sign of $p^2$ and not from the topology of the diagram, so that all the members of a crossing orbit share the same function.} and parity, which holds for \acr{QCD} but is broken by the chiral couplings of the electroweak sector.

\paragraph{Crossing symmetry}

A hadronic cross section is a sum over partonic channels which are largely not
independent: $g u \to t\bar t u$, $g \bar u \to t\bar t \bar u$ and
$u\bar u \to t\bar t g$ are one analytic function evaluated in different
physical regions. At tree level, with all momenta outgoing,
a single $\mathcal{M}(\{p_i,\lambda_i\})$ describes the whole family, its members
differing only by which legs are continued to $p \to -p$. For helicity amplitudes
that continuation exchanges the $u$- and $v$-type external wavefunctions and
reverses the helicity of the continued leg,
\begin{equation}
\label{eq_madmatrix_crossing_relation}
\mathcal{M}_{\rm crossed}\big(\{p_i,\lambda_i\}\big) \;=\;
\mathcal{M}_{\rm base}\big(\{\eta_i\, p_i,\; \eta_i\, \lambda_i\}\big)\,,
\qquad
\eta_i = \begin{cases} -1 & \text{leg $i$ crossed,}\\ +1 & \text{otherwise,}\end{cases}
\end{equation}
up to a phase that cancels in $|\mathcal{M}|^2$. Nothing has to be continued at run time, because the \helas{} external wavefunctions~\cite{Murayama:1992gi} already take the sign $\eta_i$ of \cref{eq_madmatrix_crossing_relation} as an argument.
One compiled matrix element can thus serve a whole crossing orbit, i.e.\ the full family of channels related by crossing. Crossing acts only on the external wavefunctions and leaves the couplings untouched, so that complex couplings, and with them CP violation, carry over to every member of the orbit. This is checked explicitly with a complex \acr{CKM} matrix for processes up to $pp\to W^+W^-b j$, in which crossings relate channels with CP asymmetries in $|\mathcal{M}|^2$ of up to 14\%: the folded and the unfolded matrix elements agree to within a relative difference of $10^{-11}$, both in the \fortran{} standalone output and in \madmatrix{}.

Even though the amplitude is crossing covariant, the normalisation of $|\mathcal{M}|^2$ is not:
the initial-state average $N_{\rm avg}$ and the symmetry factor $\mathcal{S}$ of
\cref{eq_matrix_elements_average} belong to the channel, not to the analytic function.\footnote{Note that the same care is needed for the symmetry factor in flavour grouping.} For example, the average changes whenever a gluon
and a quark exchange sides ($(2\cdot 8)\times(2\cdot 3) = 96$ for $g u$ against
$36$ for $u\bar u$). \mg\
hence rebuilds the denominator at run time out of a per-leg table of the spin
times colour multiplicity.%

\begin{table}[t]
\centering
\small
\setlength{\tabcolsep}{2pt}
\begin{tabular}{l?rr?rr?rr?rr?rr}
\toprule
 & \multicolumn{2}{c?}{$N_{\rm sub}$} & \multicolumn{2}{c?}{$N_{\rm diag}$}
 & \multicolumn{2}{c?}{size [MB]}
 & \multicolumn{2}{c?}{$t_{\rm gen}$ [s]} & \multicolumn{2}{c}{$t_{\rm comp}$ [s]} \\
\cmidrule(lr){2-3}\cmidrule(lr){4-5}\cmidrule(lr){6-7}\cmidrule(lr){8-9}\cmidrule(lr){10-11}
process & off & on & off & on & off & on & off & on & off & on \\
\midrule
\multicolumn{11}{l}{(a) \texttt{standalone} (\madmatrix{}) output}\\
$pp\to W^++2j$ & 7 & 2 & 56 & 16 & 0.26 & 0.09\,(2.8$\times$) & 0.5 & 0.3\,(1.6$\times$) & 25.8 & 7.7\,(3.3$\times$) \\
$pp\to t\bar t+2j$ & 8 & 3 & 309 & 173 & 0.49 & 0.25\,(2.0$\times$) & 1.6 & 1.0\,(1.6$\times$) & 30.3 & 11.9\,(2.5$\times$) \\
$pp\to 3j$ & 10 & 3 & 139 & 51 & 0.40 & 0.15\,(2.7$\times$) & 1.1 & 0.7\,(1.7$\times$) & 37.1 & 11.4\,(3.3$\times$) \\
$pp\to W^++3j$ & 9 & 2 & 440 & 98 & 0.59 & 0.15\,(3.8$\times$) & 2.3 & 0.8\,(2.8$\times$) & 34.9 & 8.2\,(4.3$\times$) \\
$pp\to 4j$ & 14 & 4 & 1\,270 & 457 & 1.53 & 0.61\,(2.5$\times$) & 9.0 & 4.5\,(2.0$\times$) & 57.7 & 17.8\,(3.2$\times$) \\
$pp\to t\bar t+3j$ & 10 & 3 & 3\,244 & 1\,709 & 3.98 & 2.31\,(1.7$\times$) & 17.2 & 10.4\,(1.7$\times$) & 94.1 & 54.8\,(1.7$\times$) \\
$pp\to 5j$ & 16 & 4 & 13\,457 & 4\,791 & 20.76 & 10.17\,(2.0$\times$) & 124.0 & 67.1\,(1.8$\times$) & 617.0 & 370.5\,(1.7$\times$) \\
\midrule
\multicolumn{11}{l}{(b) \madspace\ output}\\
$pp\to W^++2j$ & 7 & 2 & 56 & 16 & 0.26 & 0.09\,(2.9$\times$) & 0.6 & 0.5\,(1.1$\times$) & 25.9 & 7.8\,(3.3$\times$) \\
$pp\to t\bar t+2j$ & 8 & 3 & 309 & 173 & 0.49 & 0.25\,(2.0$\times$) & 1.6 & 1.5\,(1.0$\times$) & 30.4 & 12.0\,(2.5$\times$) \\
$pp\to 3j$ & 10 & 3 & 139 & 51 & 0.40 & 0.15\,(2.7$\times$) & 1.0 & 1.0\,(1.0$\times$) & 37.3 & 11.5\,(3.2$\times$) \\
$pp\to W^++3j$ & 9 & 2 & 440 & 98 & 0.59 & 0.15\,(3.9$\times$) & 2.3 & 2.2\,(1.0$\times$) & 35.0 & 8.2\,(4.2$\times$) \\
$pp\to 4j$ & 14 & 4 & 1\,270 & 457 & 1.53 & 0.61\,(2.5$\times$) & 9.0 & 9.3\,(1.0$\times$) & 57.5 & 17.7\,(3.3$\times$) \\
$pp\to t\bar t+3j$ & 10 & 3 & 3\,244 & 1\,709 & 3.98 & 2.31\,(1.7$\times$) & 17.7 & 16.7\,(1.1$\times$) & 94.2 & 55.1\,(1.7$\times$) \\
$pp\to 5j$ & 16 & 4 & 13\,457 & 4\,791 & 20.76 & 10.16\,(2.0$\times$) & 126.9 & 122.1\,(1.0$\times$) & 618.6 & 370.7\,(1.7$\times$) \\
\bottomrule
\end{tabular}
\caption{Effect of the crossing fold on code generation, with crossing disabled
(\emph{off}) and enabled (\emph{on}). $N_{\rm sub}$ is the number of partonic
subprocesses for which diagrams are generated and $N_{\rm diag}$ the corresponding
number of diagrams; \emph{size} is the total size of the generated
matrix-element sources, including the colour-flow masks of the integration
channels where an output has them, but not the diagram drawings;
$t_{\rm gen}$ is the wall time of the process generation and code output
and $t_{\rm comp}$ the single-threaded compilation time of those sources,
the part shared by all subprocesses excluded.
In (b) a folded channel is an
entry of the subprocess list evaluated by its base's library.}
\label{tab_madmatrix_crossing_scaling}
\end{table}

\Cref{tab_madmatrix_crossing_scaling} shows the impact of the crossing fold on code generation for the two output formats.
The times are the minimum of three runs on one pinned core of an otherwise idle AMD~EPYC~9655 node, with the default \madmatrix{} build of each output (\texttt{g++~14.3} at \texttt{-O3}, \acr{SIMD} backend with AVX-512 instructions).
By exploiting crossing symmetries, the number of independently generated matrix elements is substantially reduced, leading to smaller source files and shorter compilation times.
Across the considered processes, source sizes decrease by a factor $1.7$--$3.9$, while compilation times improve by a factor $1.7$--$4.3$.
These benefits become particularly relevant for complex processes, such as $pp\to 5j$, where the number of generated matrix elements decreases from 16 to 4.
The impact on code-generation time is less uniform and depends on the output format, with an improvement for the standalone output, but none for \madspace{}, our new event generator (see \cref{subsection_madspace}). The generation time of the latter is dominated by the fixed-size metadata related to the phase space, which is not crossing invariant.

\paragraph{Event labels and other metadata}
Besides the spin- and colour-averaged squared amplitude $\overline{\lvert\mathcal{M}\rvert^2}$, the code returns the quantities written to the \acr{LHE} output~\cite{Alwall:2006yp,Butterworth:2010ym,Andersen:2014efa} (the \acr{LC} colour flow, the helicity and the on-shell propagators of the event) and those steering the integration (the \acr{SDE} multi-channel weight of \cref{subsection_lo_intro}).
The colour flow and the helicity written to the event record are always those of the crossed channel, so that folding a channel never changes the labels of its events.

\paragraph{Helicity filtering and parity symmetry}

The helicity filtering of \cref{section_matrix_elements}, and with it helicity
recycling~\cite{Mattelaer:2021xdr}, survives crossing. For a helicity configuration $h=\{\lambda_i\}$, a crossed process evaluates the base matrix element at the configuration $\tau(h)$, where
$\tau:\{\lambda_i\}\mapsto\{\eta_i\,\lambda_i\}$, with the signs $\eta_i$ of
\cref{eq_madmatrix_crossing_relation}, reverses the helicity of every crossed leg. The crossed amplitude,
being the analytic continuation of the base one, vanishes on the same
configurations. One filter therefore serves the base and all its crossings.
The only exception comes from massive legs: their helicity is not Lorentz
invariant, so a configuration that vanishes at the kinematics of the base
process can be non-zero at those of a crossing, and each crossing adds these
few configurations to the filter.

The code also checks whether the matrix element is invariant under the reversal of all the helicities at fixed momenta,
\begin{equation}
\label{eq_madmatrix_parity_mirror}
|\mathcal{M}(\{\lambda_i\})|^2 \;=\; |\mathcal{M}(\{-\lambda_i\})|^2\,,
\end{equation}
which holds for tree-level amplitudes with parity-conserving, real couplings and real propagators, as in \acr{QCD}, but not for the chiral couplings of the electroweak sector, nor with a finite width in a time-like propagator.\footnote{As the propagators of a particle that is also an external state carry no width (\cref{subsection_gauge}), processes such as $t\bar t$ plus jets keep the symmetry.} This symmetry was already exploited by the \acr{NLO} code of \mgamc{} but not, so far, by the \acr{LO} one. It is tested at run time for each flavour assignment: if all the pairs of mirror configurations agree, only one member of each pair is evaluated and counted twice.

This optimisation is compatible with the crossing symmetry: negating every helicity commutes with the relabelling of the legs and with the sign flips $\tau$ of the crossing. A base and all its crossings therefore share the pairing of mirror configurations, the set of non-vanishing configurations being closed under it. They also share the outcome of the test, which each crossing nevertheless confirms on its own first calls.

\subsubsection{Colour basis for multi-gluon amplitudes}
\label{subsubsection_madmatrix_ddm}

For $n_g$ gluons the trace basis of \cref{eq_matrix_elements_tracebasis} has $(n_g-1)!$
elements~\cite{Cvitanovic:1980bu,Maltoni:2002mq}, which makes the direct evaluation of the colour sum an
$\mathcal{O}\big(((n_g-1)!)^2\big)$ operation and, from six or seven gluons on, a leading cost of
the evaluation~\cite{Mattelaer:2021xdr,Lifson:2022mxf}.

For a process whose colour structure is purely adjoint -- every coloured external
leg an octet -- the redundancy of that basis is simple to remove. The Jacobi identity, equivalently the
Kleiss--Kuijf relations~\cite{Kleiss:1988ne}, leaves only $(n_g-2)!$ independent structures, which can be
taken to be the half-ladder (multi-peripheral) chains
\begin{equation}
\label{eq_madmatrix_ddm_halfladder}
F_\sigma^{a_1\ldots a_{n_g}} \;=\; f^{a_1 a_{\sigma(2)} x_1}\, f^{x_1 a_{\sigma(3)} x_2} \cdots
              f^{x_{n_g-3} a_{\sigma(n_g-1)} a_{n_g}}\,,
\end{equation}
with legs $1$ and $n_g$ held at the two ends of the ladder and $\sigma$ running over
the permutations of the remaining $n_g-2$ legs: the \acr{DDM} basis~\cite{DelDuca:1999iql,DelDuca:1999rs}. The
vector of colour-ordered amplitudes shrinks by a factor $n_g-1$ and the colour matrix by $(n_g-1)^2$.

\mg\ recognises the situation from the colour structures themselves -- every
structure a product of $f$'s over one and the same set of external legs -- and
decomposes each of them onto the half-ladder structures of \cref{eq_madmatrix_ddm_halfladder}, falling back on the trace
basis for anything else.\footnote{As far as the Kleiss--Kuijf relations are concerned, the trace basis is the optimal one in the one-quark-line case, but it is again overcomplete with several quark lines~\cite{Johansson:2015oia,Melia:2015ika}, for which implementing the optimal basis was not found worthwhile. Smaller, orthogonal bases exist at fixed $N_c$, the multiplet bases~\cite{Keppeler:2012ih}, at the price of a more involved decomposition of the amplitude.}
However, the colour flow of an event written to file is still selected with the trace-basis decomposition. An output that has to assign a colour flow therefore keeps the $(n_g-1)!$ flow structures alongside and obtains their weights from the half-ladder amplitudes through the Kleiss--Kuijf relations, while the colour sum of \cref{eq_matrix_elements_coloursum} itself still runs on the smaller basis.

\Cref{tab_madmatrix_ddm_basis} compares the two bases. The throughput is measured on one pinned core of an otherwise idle AMD~EPYC~9355 node, with a double-precision \madmatrix{} build (\texttt{g++~14.2}, \texttt{-O3}) and the \acr{SIMD} backend using AVX-512 instructions. Each timing lasts 1.3 to 3\,s, i.e.\ $10^3$--$2\times10^6$ evaluations, and the timings of the two bases are interleaved. The generated source is essentially unchanged in size (not shown), as it is dominated by the amplitude calls and not by the colour matrix. The gain is therefore not in the code generation but in the evaluation. The colour-sum part shrinks by a factor $(n_g-1)^2$ by construction, and since its share of the evaluation grows with multiplicity, so does the overall gain, from a little more than ten per cent at five gluons to a factor $2.29\pm0.02$ for the full matrix element, helicity sum included, at seven gluons. While this also allows \madmatrix{} to go to six-gluon final states, such large multiplicities are better handled by the \pyamplicol{} method (\cref{subsection_recursion}) and therefore not reported here.

\begin{table}[t]
\centering
\small
\setlength{\tabcolsep}{4pt}
\begin{tabular}{l?rr?rr?rr}
\toprule
 & \multicolumn{2}{c?}{$N_{\rm col}$} & \multicolumn{2}{c?}{colour matrix}
 & \multicolumn{2}{c}{throughput [$\mathrm{s}^{-1}$]} \\
\cmidrule(lr){2-3}\cmidrule(lr){4-5}\cmidrule(lr){6-7}
process & trace & DDM & trace & DDM & trace & DDM \\
\midrule
$g g \to 3g$ &  24 &   6 &    576 &    36 & $680\,000 \pm 4\,000$ & $772\,000 \pm 5\,000$\,(1.1$\times$) \\
$g g \to 4g$ & 120 &  24 &  14\,400 &   576 & $25\,220 \pm 130$     & $39\,930 \pm 250$\,(1.6$\times$)     \\
$g g \to 5g$ & 720 & 120 & 518\,400 & 14\,400 & $353.0 \pm 2.0$       & $810 \pm 6$\,(2.3$\times$)           \\
\bottomrule
\end{tabular}
\caption{The trace and \acr{DDM} bases for multi-gluon processes:
number $N_{\rm col}$ of colour-ordered amplitudes, number of colour-matrix entries, and
throughput, i.e.\ the number of full (helicity-summed) matrix-element evaluations
per second (with, in parentheses, the gain of the smaller basis) in double precision at a fixed phase-space point (\rambo{},
$\sqrt{\hat s}=1\,\mathrm{TeV}$). The entries are the mean $\pm$ the standard
deviation of 20 timings.}
\label{tab_madmatrix_ddm_basis}
\end{table}

\subsubsection{SIMD CPUs and SIMT GPUs}
\label{subsubsection_madmatrix_simd}

The idea of evaluating helicity amplitudes on \acrpl{GPU} goes back to early
studies~\cite{Hagiwara:2010ujr,Hagiwara:2010oca,Hagiwara:2013oka} on selected processes. It was taken up again recently both in \pepper{}~\cite{Bothmann:2021nch,Bothmann:2023gew} and in the
\madgraphfourgpu{} project~\cite{Hagebock:2025jyk}, whose \cudacpp{} plugin
for \mgamc{} offloads the helicity-amplitude evaluation to vector \acrpl{CPU} and
\acrpl{GPU}. The plugin brought significant speed-ups to the event-generation
workflow for the processes where the matrix element is the main
computational bottleneck. \madmatrix{} is the integration of \cudacpp{} into
\mg{}, where the hardware-accelerated code becomes the main computational engine. The technical details of the implementation, to which no substantial change was
made, can be found in refs.~\cite{Hagebock:2025jyk,Valassi:2025gmq}.

\begin{figure}[b]
\centering
\begin{tikzpicture}[font=\small,>=Stealth,
panel/.style={draw=black!25,rounded corners=1pt,line width=0.5pt},
title/.style={font=\small\bfseries},
instr/.style={draw=black!70,fill=black!4,rounded corners=1pt,line width=0.6pt,minimum height=8mm,align=center},
data/.style={draw=black!55,fill=white,line width=0.5pt,minimum width=7mm,minimum height=7mm,align=center},
unit/.style={draw=blue!60!black,fill=blue!6,rounded corners=1pt,line width=0.6pt,minimum width=10mm,minimum height=7mm,align=center},
flow/.style={->,draw=black!75,line width=0.6pt},
issue/.style={-{Latex[length=1.5mm]},draw=blue!60!black,line width=0.6pt},
bus/.style={draw=blue!60!black,line width=0.6pt},
note/.style={font=\footnotesize,text=black!65,align=center}]
\draw[panel] (0,0) rectangle (4.6,5.6);
\node[title] at (2.3,5.15) {(a) SISD};
\node[instr,minimum width=2.2cm] (i1) at (2.3,4.25) {\textbf{Instruction}\\$I_k$};
\node[data] (a1) at (0.9,2.3) {$d_0$};
\node[unit] (u1) at (2.3,2.3) {$f$};
\node[data] (o1) at (3.7,2.3) {$r_0$};
\draw[issue] (i1.south) -- (u1.north);
\draw[flow] (a1.east) -- (u1.west);
\draw[flow] (u1.east) -- (o1.west);

\begin{scope}[xshift=5.1cm]
\draw[panel] (0,0) rectangle (4.6,5.6);
\node[title] at (2.3,5.15) {(b) SIMD};
\node[instr,minimum width=2.4cm] (i2) at (2.3,4.25) {\textbf{Vector instruction}\\$I_k$};

\draw[draw=black!55,fill=white,line width=0.5pt] (0.55,0.35) rectangle (1.25,3.45);
\draw[draw=black!55,dashed,line width=0.5pt] (0.55,2.7) -- (1.25,2.7);
\draw[draw=black!55,dashed,line width=0.5pt] (0.55,1.9) -- (1.25,1.9);
\draw[draw=black!55,dashed,line width=0.5pt] (0.55,1.1) -- (1.25,1.1);
\node at (0.9,3.1) {$d_0$}; \node at (0.9,2.3) {$d_1$}; \node at (0.9,1.5) {$d_2$}; \node at (0.9,0.7) {$d_3$};

\draw[draw=blue!60!black,fill=blue!6,rounded corners=1pt,line width=0.6pt] (1.75,0.35) rectangle (2.85,3.45);
\draw[draw=blue!60!black,dashed,line width=0.6pt] (1.75,2.7) -- (2.85,2.7);
\draw[draw=blue!60!black,dashed,line width=0.6pt] (1.75,1.9) -- (2.85,1.9);
\draw[draw=blue!60!black,dashed,line width=0.6pt] (1.75,1.1) -- (2.85,1.1);
\node at (2.3,3.1) {$L_0$}; \node at (2.3,2.3) {$L_1$}; \node at (2.3,1.5) {$L_2$}; \node at (2.3,0.7) {$L_3$};

\draw[draw=black!55,fill=white,line width=0.5pt] (3.35,0.35) rectangle (4.05,3.45);
\draw[draw=black!55,dashed,line width=0.5pt] (3.35,2.7) -- (4.05,2.7);
\draw[draw=black!55,dashed,line width=0.5pt] (3.35,1.9) -- (4.05,1.9);
\draw[draw=black!55,dashed,line width=0.5pt] (3.35,1.1) -- (4.05,1.1);
\node at (3.7,3.1) {$r_0$}; \node at (3.7,2.3) {$r_1$}; \node at (3.7,1.5) {$r_2$}; \node at (3.7,0.7) {$r_3$};

\draw[issue] (i2.south) -- (2.3,3.45);
\draw[flow] (1.25,3.1) -- (1.75,3.1); \draw[flow] (1.25,2.3) -- (1.75,2.3);
\draw[flow] (1.25,1.5) -- (1.75,1.5); \draw[flow] (1.25,0.7) -- (1.75,0.7);
\draw[flow] (2.85,3.1) -- (3.35,3.1); \draw[flow] (2.85,2.3) -- (3.35,2.3);
\draw[flow] (2.85,1.5) -- (3.35,1.5); \draw[flow] (2.85,0.7) -- (3.35,0.7);
\end{scope}

\begin{scope}[xshift=10.2cm]
\draw[panel] (0,0) rectangle (4.9,5.6);
\node[title] at (2.45,5.15) {(c) SIMT};
\node[instr,minimum width=2.6cm] (i3) at (2.45,4.25) {\textbf{Issued instruction}\\$I_k$};

\draw[draw=black!55,fill=white,line width=0.5pt] (0.3,0.35) rectangle (1.5,3.45);
\draw[draw=black!55,dashed,line width=0.5pt] (0.3,2.7) -- (1.5,2.7);
\draw[draw=black!55,dashed,line width=0.5pt] (0.3,1.9) -- (1.5,1.9);
\draw[draw=black!55,dashed,line width=0.5pt] (0.3,1.1) -- (1.5,1.1);
\node at (0.9,3.1) {$d_0$}; \node at (0.9,2.3) {$d_1$}; \node at (0.9,1.6) {$\vdots$}; \node at (0.9,0.7) {$d_{n-1}$};

\node[unit] (w0) at (2.45,3.1) {$T_0$}; \node[unit] (w1) at (2.45,2.3) {$T_1$}; \node at (2.45,1.6) {$\vdots$}; \node[unit] (wN) at (2.45,0.7) {$T_{n-1}$};

\draw[draw=black!55,fill=white,line width=0.5pt] (3.4,0.35) rectangle (4.6,3.45);
\draw[draw=black!55,dashed,line width=0.5pt] (3.4,2.7) -- (4.6,2.7);
\draw[draw=black!55,dashed,line width=0.5pt] (3.4,1.9) -- (4.6,1.9);
\draw[draw=black!55,dashed,line width=0.5pt] (3.4,1.1) -- (4.6,1.1);
\node at (4.0,3.1) {$r_0$}; \node at (4.0,2.3) {$r_1$}; \node at (4.0,1.6) {$\vdots$}; \node at (4.0,0.7) {$r_{n-1}$};

\draw[bus] ($(i3.south) + (-0.75,0)$) -- ($(w1.south) + (-0.75,-0.2)$);
\draw[bus,dotted] ($(w1.south) + (-0.75,-0.2)$) -- ($(wN.north) + (-0.75,0.2)$);
\draw[issue] let \p2 = (wN.west) in ($(wN.north) + (-0.75,0.2)$) -- ($(wN) + (-0.75,0.2)$) -- (\x2,\y2+0.2cm);
\draw[issue] let \p0 = (w0.west) in ($(w0) + (-0.75,0.2)$) -- (\x0,\y0+0.2cm);
\draw[issue] let \p1 = (w1.west) in ($(w1) + (-0.75,0.2)$) -- (\x1,\y1+0.2cm);
\draw[issue] let \p2 = (wN.west) in ($(wN) + (-0.75,0.2)$) -- (\x2,\y2+0.2cm);

\draw[flow] (1.5,3.1) -- (w0.west); \draw[flow] (1.5,2.3) -- (w1.west); \draw[flow] (1.5,0.7) -- (wN.west);
\draw[flow] (w0.east) -- (3.4,3.1); \draw[flow] (w1.east) -- (3.4,2.3); \draw[flow] (wN.east) -- (3.4,0.7);
\end{scope}
\end{tikzpicture}
\caption{Comparison of the \acr{SISD}, \acr{SIMD} and \acr{SIMT} execution models. In \acr{SISD}, a single instruction operates on a single data element. In \acr{SIMD}, a single vector instruction operates concurrently on multiple data elements through vector lanes ($L_i$), each lane processing one element of the input vector. In \acr{SIMT}, a single instruction is issued concurrently to a large number of logical threads ($T_i$), with each thread operating on its own data element and maintaining its own execution state.}
\label{fig_madmatrix_sisd-simd-simt}
\end{figure}
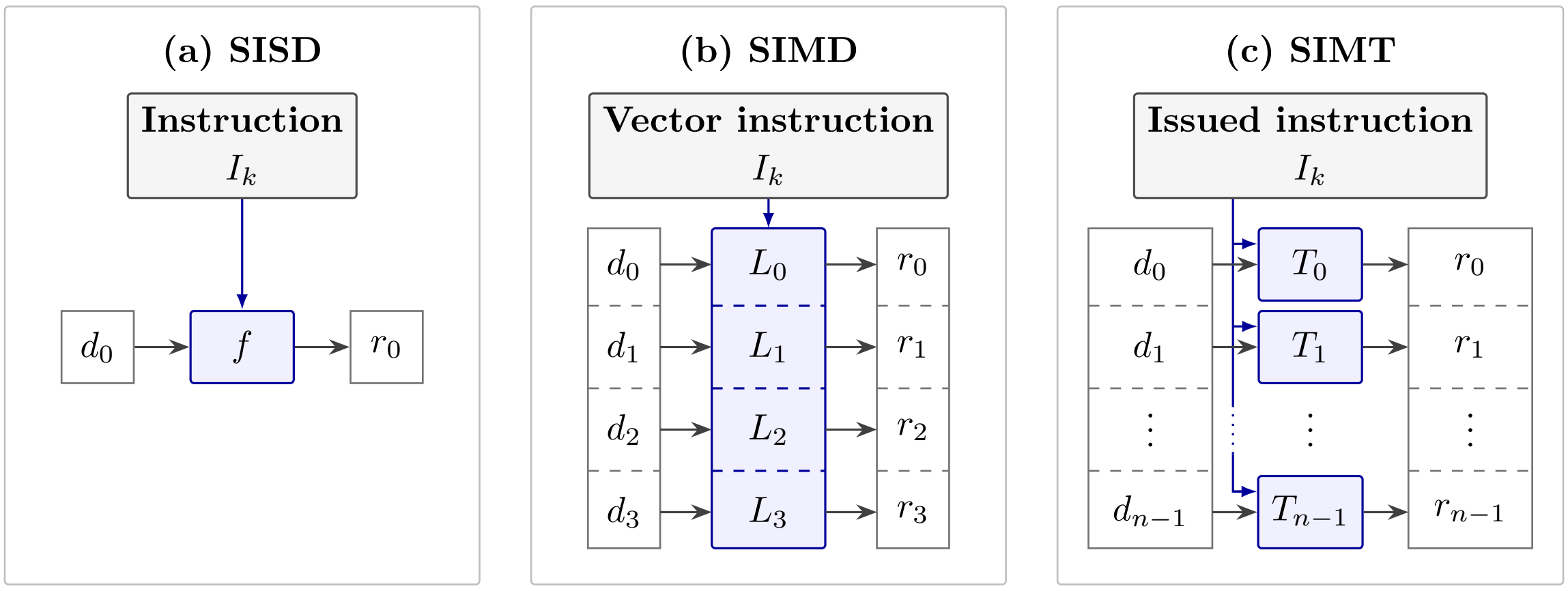

As already mentioned, scattering amplitudes are well suited to the \emph{data-parallel} paradigm, in which the same sequence of operations is executed concurrently on a large collection of input data. This increases the throughput without changing the underlying algorithm.
From the hardware point of view, there are several mechanisms to employ this technique, most notably \acr{SIMD} execution on \acrpl{CPU} and \acr{SIMT} execution on \acrpl{GPU}.
A simple sketch of the difference between these execution models with respect to the sequential \acr{SISD} paradigm is shown in \cref{fig_madmatrix_sisd-simd-simt}.

Modern processors can make use of the \acr{SIMD} execution model by applying the same single instruction concurrently to all the elements packed in a vector register, with each input datum belonging to a separate \emph{lane}.
The main advantage of \acr{SIMD} execution is that it can be exploited directly on the \acr{CPU}, without the need for additional devices.
Indeed, \acr{SIMD} instructions (usually called \emph{vector instructions}) are supported by the vast majority of \acr{CPU} microarchitectures, and compilers are able to vectorise portions of code automatically, if both the algorithm and the data type are suitable.
However, using \acr{SIMD} efficiently imposes additional constraints on the software: the data should be organised so that elements to be processed together can be loaded and stored efficiently, favouring the use of contiguous and aligned memory layouts.
The adoption of such a layout (a structure of arrays) is one of the key changes that allow the \acr{SIMD} speed-ups reported in \cref{subsubsection_madmatrix_performance}.
The prime examples of \acr{SIMD} instruction sets on the x86 architecture are \acr{SSE} and \acr{AVX}, which pack the input data in vector registers of 128 to 512 bits, i.e.\ two to eight double-precision or four to sixteen single-precision numbers.
In practice, a 128-bit vector register corresponds to the SSE4.2 instruction set, while 256-bit and 512-bit registers correspond to the AVX2 and AVX-512 instruction sets, respectively.

\acr{SIMT} execution extends the same general principle of data-parallel computation to a much larger degree of concurrency.
According to the \acr{SIMT} paradigm, input data are distributed across many logical threads, each maintaining its own execution state and operating on its own data.
Threads are scheduled in groups, known as \emph{warps}, where each group issues the same instruction to the active threads, maintaining nearly perfect lockstep across all of them.
This execution model is commonly used by modern \acrpl{GPU}, and can provide very high computational throughput.
Reaching that throughput, however, requires proper management of the memory accesses and of the instruction parallelism.
Neighbouring threads can profit greatly from accesses to neighbouring memory locations, allowing these accesses to be coalesced into a smaller number of memory transactions.
Threads of the same warp share the instruction issue, so that control-flow statements can create branching, the so-called \emph{thread divergence}, which leaves some threads of the warp inactive and reduces the utilisation of the hardware.
Finally, the \acr{SIMT} paradigm requires additional hardware, the \acr{GPU}, and introduces the overhead of the host--device communication, which can be efficiently amortised over sufficiently large computations or hidden by certain programming techniques (e.g.\ CUDA/HIP streams).
In the following, a \emph{backend} denotes the hardware target of a \madmatrix{} build: a \acr{CPU} with a given \acr{SIMD} instruction set (scalar, SSE4.2, AVX2 or AVX-512) or a \acr{GPU}.

\paragraph{Parallelisation strategy}
\madmatrix{} maps the two execution models onto the evaluation of
\cref{eq_matrix_elements_average} differently. On \acrpl{CPU}, the lanes of a
vector register hold different events, so that one \acr{SIMD} instruction
advances as many events as the register holds, while the non-vanishing helicity
configurations are looped over sequentially, each iteration processing a full vector of events. This is where helicity recycling~\cite{Mattelaer:2021xdr}
reuses the wavefunctions and the parts of the amplitudes that several configurations share. On \acrpl{GPU}, the parallelism is spread over both events and helicity
configurations: each configuration is evaluated by a separate kernel, i.e.\ a function executed on the \acr{GPU}, launched
in its own stream so that the configurations run concurrently~\cite{Valassi:2025gmq}, and within a
kernel each thread handles one event. All the threads of a warp, and in fact of
a kernel, therefore follow the same helicity configuration and differ only by
their kinematics and, in the flavour mode, by the couplings of their flavour, which keeps the lockstep perfect. The per-helicity results are
combined by a last kernel, in which the colour sum of
\cref{eq_matrix_elements_coloursum} can also be delegated to a linear-algebra
library. The performance of this organisation is measured in
\cref{subsubsection_madmatrix_performance}.

\paragraph{Validation}
The developments described above for the hardware acceleration of \acr{LO} matrix-element computations are of no avail unless the correctness of the physics is preserved.
The many execution modes of \madmatrix{} -- its backends, its floating-point modes and run-time options such as the flavour grouping and the crossing fold -- have therefore been validated extensively against one another and against the \mgamc{} \fortran{} code, for a large set of processes.\footnote{These tests are automated in the \texttt{check} command of \mg{}; for instance, \texttt{check precision} compares the floating-point modes of \madmatrix{} on random phase-space points for any process definition.} The \acr{CI} of \mg{} also checks, at every change of the code, that the backends give the same matrix elements on a set of processes, on \acrpl{CPU} and \acrpl{GPU} (\cref{appendix_ci}). One of these validation plots, the comparison with \mgamc{} for $pp\to t\bar t+3j$, is shown in \cref{fig_ci_dashboard_example} of that appendix.

\input{sub_madmatrix_validation}

%% file: sub_madmatrix_validation.tex
\subsubsection{Mixed-precision mode}
\label{subsubsection_madmatrix_validation}

The developments of \madmatrix{} are centred on hardware acceleration. In both the vectorised execution on \acrpl{CPU} and the \acr{SIMT} execution on \acrpl{GPU}, a significant gain in performance can be achieved by employing lower-precision types. If the execution is bound by arithmetic alone, changing the data type from double to single precision can increase the performance by up to a factor two in both paradigms. On \acr{GPU} hardware with limited native double-precision support the improvement can be even larger. \madmatrix{} therefore offers a pure single-precision execution mode, denoted \texttt{all32}. However, a gain in performance is meaningless if accuracy is lost, and, as shown below, this mode is not precise enough for event generation. The evaluation of the amplitudes involves large cancellations in the propagator denominators and in the external wavefunctions, the very places where ref.~\cite{Bothmann:2024hgq} locates the instabilities of double precision near the infrared limits. In single precision these cancellations leave too many phase-space points with no (or too few) correct digits for this mode to be reliable.
To recover most of the gain of \texttt{all32} while keeping the accuracy of the full double-precision mode, denoted \texttt{all64}, a mixed-precision mode is introduced in \madmatrix{}. This mode, denoted \texttt{denom64}, computes only the momenta and the propagator denominators, of the form $q^2 - m^2 + im\Gamma$, in double precision, as these are prone to numerical cancellation in single precision, while the rest is executed in single precision.

Four processes of the \acr{SM} are studied. The two standard candles are top-quark pair production and Drell--Yan production, each with three jets, $pp\to t\bar t+3j$ and $pp\to \ell^+\ell^-+3j$ with $\ell=e,\mu$, which comprise $165$ and $328$ partonic processes in $3$ and $2$ subprocesses, respectively. The two electroweak processes are \acr{VBF} Higgs production, $pp\to H+2j$, and \acr{VBS}, $pp\to W^+W^-+2j$, both at order $\alpha_s^0$, which comprise $104$ partonic processes each, in a single subprocess. The jets contain the gluon and the four lightest quark flavours.

\begin{figure}[htbp]
    \centering
    \begin{subfigure}{0.48\textwidth}
        \centering
        \includegraphics[width=\textwidth]{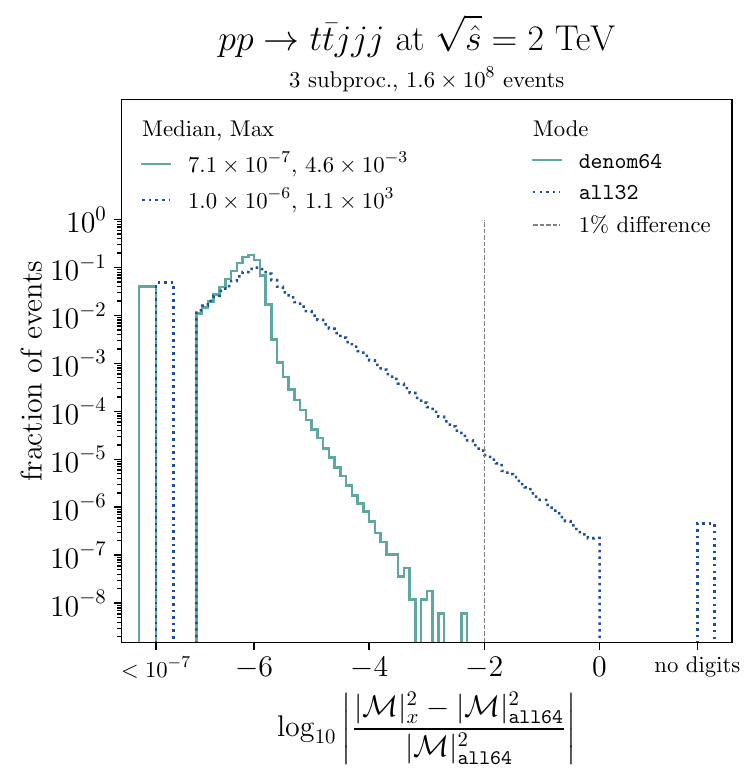}
        \caption{$pp\to t\bar t+3j$}
        \label{fig_madmatrix_validation_fptype_ac_pp_ttx3j}
    \end{subfigure}
    \hfill
    \begin{subfigure}{0.48\textwidth}
        \centering
        \includegraphics[width=\textwidth]{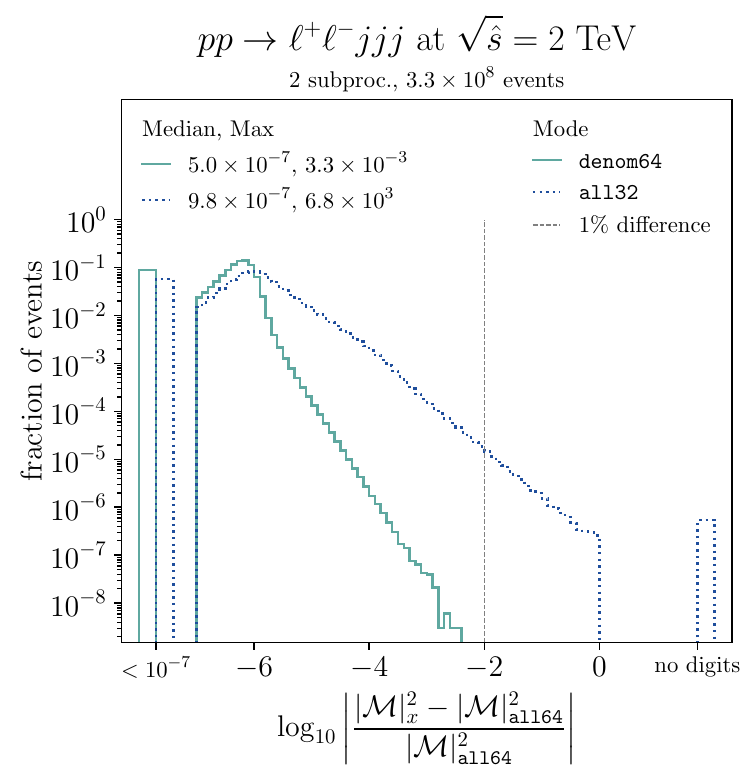}
       \caption{$pp\to \ell^+\ell^-+3j$}
        \label{fig_madmatrix_validation_fptype_ac_dy3j}
    \end{subfigure}
     \caption{Relative difference of the mixed- and single-precision modes of \madmatrix{} with respect to double precision, for the standard-candle processes. Relative differences below $10^{-7}$ are collected in the first bin, and those above one in the bin labelled ``no digits''.}
    \label{fig_madmatrix_validation_candle_fp}
\end{figure}

\begin{figure}[htbp]
    \raggedright
    \begin{subfigure}{0.48\textwidth}
        \centering
        \includegraphics[width=\textwidth]{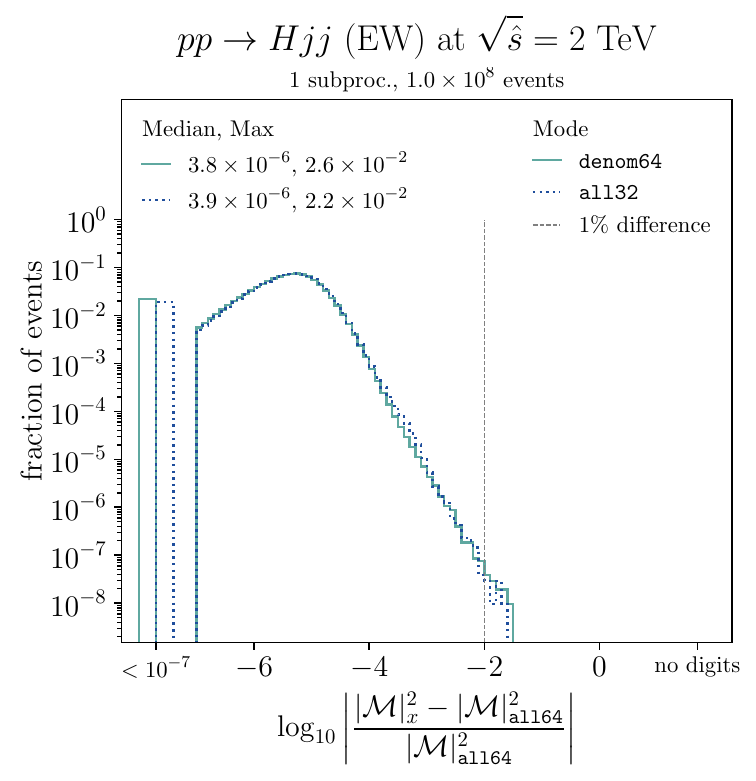}
        \caption{$pp\to H+2j$, unitary gauge}
        \label{fig_madmatrix_validation_fptype_ac_vbf_hjj}
    \end{subfigure}
    \hspace{0.015\textwidth}%
    \begin{subfigure}{0.48\textwidth}
        \centering
        \includegraphics[width=\textwidth]{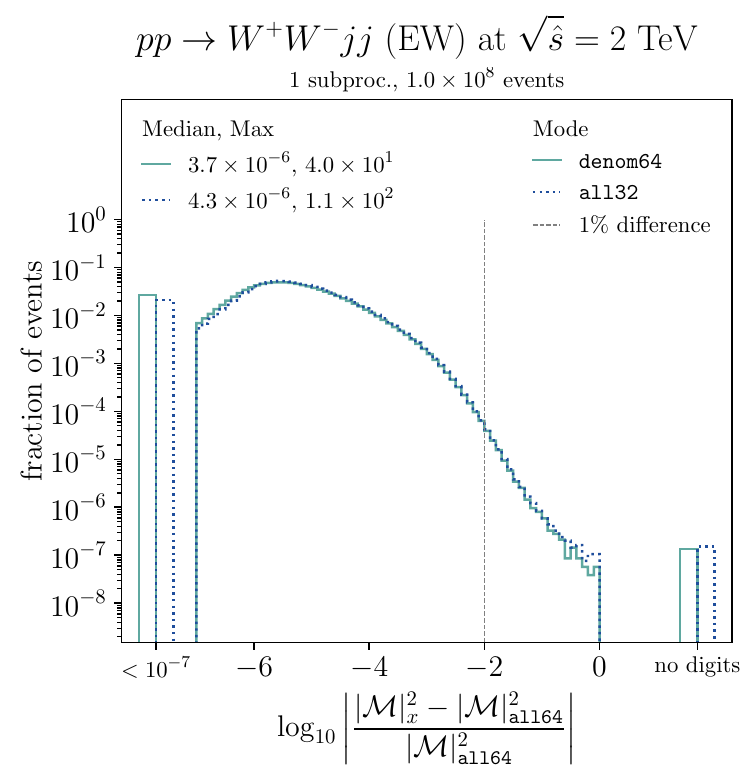}
        \caption{$pp\to W^+W^-+2j$, unitary gauge}
        \label{fig_madmatrix_validation_fptype_ac_vbs_wwjj}
    \end{subfigure}
    \\[1ex]
    \begin{subfigure}{0.48\textwidth}
        \centering
        \includegraphics[width=\textwidth]{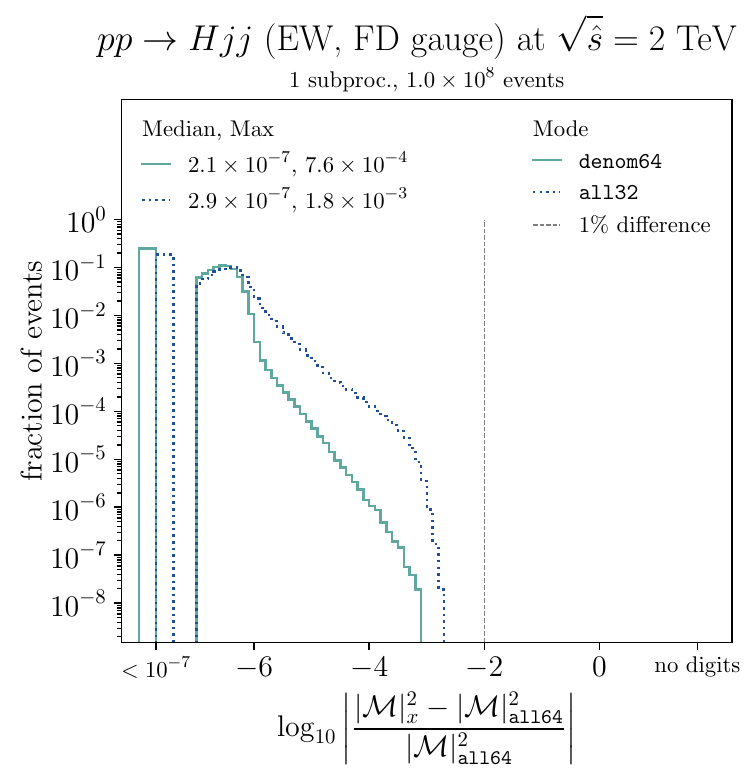}
        \caption{$pp\to H+2j$, \acr{FD} gauge}
        \label{fig_madmatrix_validation_fptype_ac_vbf_hjj_fd}
    \end{subfigure}
    \hspace{0.015\textwidth}%
    \begin{subfigure}{0.48\textwidth}
        \centering
        \makebox[\textwidth][l]{\includegraphics[width=1.051\textwidth]{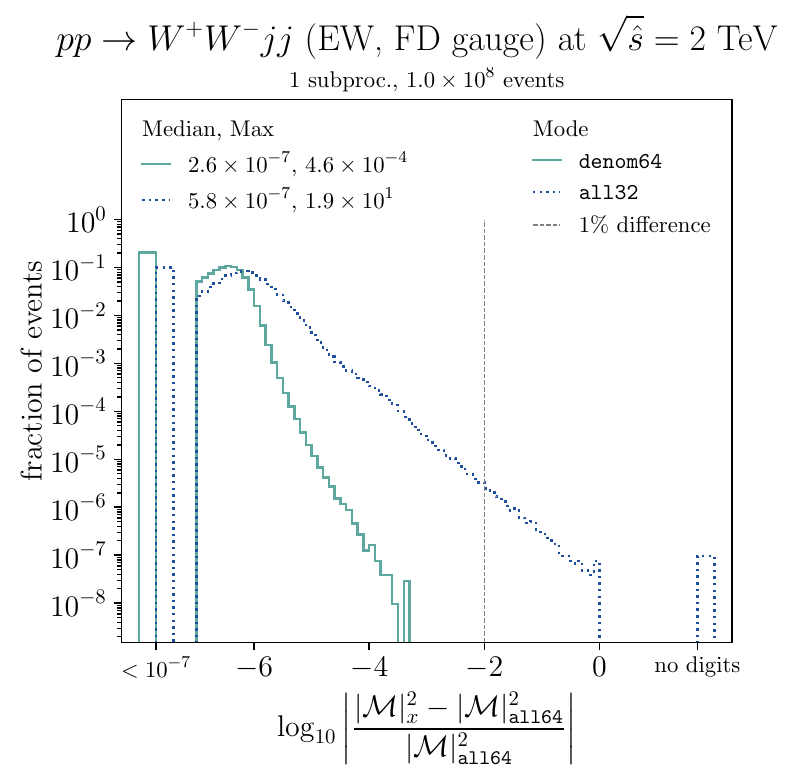}}%
        \caption{$pp\to W^+W^-+2j$, \acr{FD} gauge}
        \label{fig_madmatrix_validation_fptype_ac_vbs_wwjj_fd}
    \end{subfigure}
    \caption{Relative difference of the mixed- and single-precision modes of \madmatrix{} with respect to double precision, for the vector-boson fusion and scattering processes in the unitary gauge (upper panels) and in the \acr{FD} gauge (lower panels).}
    \label{fig_madmatrix_validation_boson_fp}
\end{figure}

\begin{figure}[htbp]
    \centering
    \includegraphics[width=\textwidth]{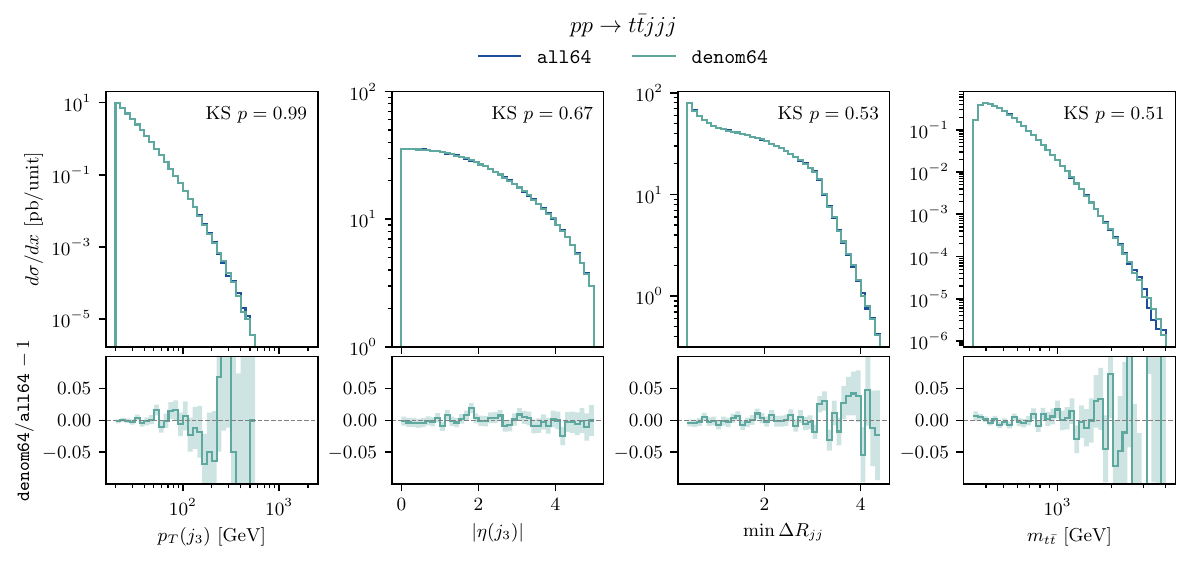}
    \caption{Generation-level comparison of the \texttt{denom64} mode of \madmatrix{} with \texttt{all64} for $pp\to t\bar t+3j$. Upper panels: distributions of the transverse momentum and of the absolute pseudorapidity of the third jet, of the minimum jet separation and of the top-pair invariant mass, with the Kolmogorov--Smirnov probability of each comparison. Lower panels: relative deviation of \texttt{denom64} from \texttt{all64}, with the statistical uncertainty of both samples.}
    \label{fig_madmatrix_validation_genprec}
\end{figure}

\Cref{fig_madmatrix_validation_candle_fp,fig_madmatrix_validation_boson_fp} show the accuracy of the mixed- and single-precision modes on $10^6$ phase-space points per partonic process.
Following ref.~\cite{Beccatini:2025tpk}, we consider here a value of $|\mathcal{M}|^2$ reliable if it deviates by less than 1\% from the double-precision result, as indicated by the dashed vertical line. This threshold keeps the numerical error below the \acr{PDF} uncertainty of a few per cent~\cite{PDF4LHCWorkingGroup:2022cjn}, and well below the scale uncertainty on the shape of an \acr{LO} prediction. Whether the numerical errors bias a prediction is tested on generated events below (\cref{fig_madmatrix_validation_genprec}).

For both standard-candle processes shown in \cref{fig_madmatrix_validation_candle_fp}, top-quark pair and Drell--Yan production with three jets, a purely single-precision execution is not satisfactory. The tail of the distribution exceeds the threshold, and some points retain no correct digit, with $|\mathcal{M}|^2$ wrong by up to a factor $7 \times 10^3$: about one point in $10^4$ is above the threshold, which is too many to be reliable in samples of millions of events. The numerical stability deteriorates in the soft and collinear regions, where the computation of the virtuality $q^2 - m^2$ of the propagators suffers from severe cancellations. This instability is largely removed by computing the virtuality in double precision, as in the \texttt{denom64} mode.

The improvement from the \texttt{denom64} mode is, however, not observed for the electroweak \acr{VBF} and \acr{VBS} processes, as depicted in the upper panels of \cref{fig_madmatrix_validation_boson_fp}. In these cases the instability also arises in the numerators of the massive vector-boson propagators, whose $q_\mu q_\nu/m_V^2$ term in the unitary gauge leads to large numerical cancellations, as discussed in \cref{subsection_gauge}. For such processes the \texttt{denom64} mode should therefore be used only in combination with the \acr{FD} gauge of \cref{subsection_gauge}. In this gauge a clear increase in its accuracy is seen for both processes in the lower panels of \cref{fig_madmatrix_validation_boson_fp}, where even the pure single-precision mode stays within 1\% for $pp\to H+2j$.

\begin{figure}[htbp]
  \centering
  \includegraphics[width=0.85\textwidth]{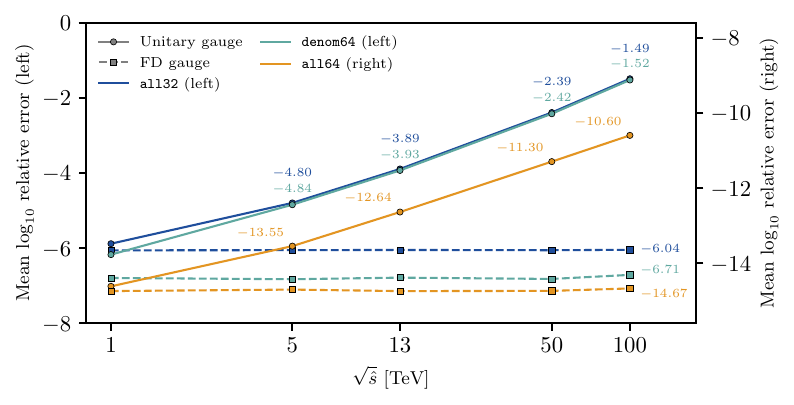}
  \caption{Numerical precision of $|\mathcal{M}|^2$ for $uu\to H+4j$ in the unitary and \acr{FD} gauges, for $100\,000$ phase-space points per partonic process at $\sqrt{\hat s}=1$, 5, 13, 50 and $100\,\mathrm{TeV}$. Mean of $\log_{10}$ of the relative error with respect to double-word arithmetic as a function of the energy, for \texttt{all32} and \texttt{denom64} (left axis) and \texttt{all64} (right axis), for the unitary (solid) and \acr{FD} (dashed) gauges.}
  \label{fig_gauge_fd_precision}
\end{figure}

\paragraph{Energy dependence and gauge choice}
These cancellations grow with the energy, as \cref{fig_gauge_fd_precision} shows for $uu\to H+4j$, a \acr{VBF} process dominated by the exchange of weak bosons between the quark lines, evaluated in the \texttt{all32}, \texttt{denom64} and \texttt{all64} modes at $\sqrt{\hat s}=1$, 5, 13, 50 and $100\,\mathrm{TeV}$, for $100\,000$ phase-space points for each of its six partonic processes, $uu\to Huu\,q\bar q$ with $q=d,u,s,c$, $uu\to Hud\,c\bar s$ and $uu\to Huugg$, which are not weighted by their cross sections. The relative error of each evaluation is determined with respect to a reference evaluated in double-word arithmetic~\cite{stloukal:hal-05854138} on the same points. Relative errors below the double-precision unit round-off, $1.1\times10^{-16}$, are counted as equal to it. The figure shows, in the unitary and \acr{FD} gauges, the mean of $\log_{10}$ of the relative error of $|\mathcal{M}|^2$ as a function of the energy, which is the logarithm of the geometric mean of the relative error. This mean is quoted below as a precision in digits, i.e.\ as $-\log_{10}$ of the relative error.

In the unitary gauge the precision degrades steadily with the energy, by about two digits per decade in all three modes, as expected from the $E^2$ growth of the $q_\mu q_\nu/m_V^2$ term. At $100\,\mathrm{TeV}$, \texttt{all32} and \texttt{denom64} retain between one and two digits on average, and \texttt{all64} fewer than eleven.

In the \acr{FD} gauge this growth is absent, as discussed in \cref{subsection_gauge}, and the precision is independent of the energy: $6.0$ digits in \texttt{all32}, $6.7$--$6.8$ in \texttt{denom64} and $14.7$ in \texttt{all64} at all five energies. The gain over the unitary gauge therefore grows with the energy and reaches four to five digits at $100\,\mathrm{TeV}$. The \acr{FD} gauge thus makes it possible to evaluate such processes in reduced precision, also at the multi-TeV partonic energies where the unitary gauge would require double precision. These processes can thus profit from the throughput gains of the mixed-precision mode. The \texttt{denom64} mode is therefore the default of \madmatrix{}. Since its accuracy for processes such as \acr{VBF} and \acr{VBS} relies on the \acr{FD} gauge, \mg{} switches to this gauge automatically whenever a massive vector propagator is attached to anything other than a conserved current, such as an $HVV$ or triple-gauge vertex or a top-quark line.

\paragraph{Impact on generated distributions}
The pointwise comparison does not tell whether the residual differences of the mixed-precision mode bias a physical prediction. Such a bias depends on their correlation with the weight of the phase-space points rather than on their frequency. \Cref{fig_madmatrix_validation_genprec} therefore compares, for $pp\to t\bar t+3j$, the distributions obtained in the \texttt{denom64} mode with those obtained in \texttt{all64}: the transverse momentum and the absolute pseudorapidity of the third jet, the minimum separation between two jets and the invariant mass of the top-quark pair. Each sample comprises $10^6$ unweighted events, generated on an L40S \acr{GPU} for $pp$ collisions at $\sqrt{s}=13\,\mathrm{TeV}$ with the default settings of \mg{}: the NNPDF4.0 \acr{LO} \acr{PDF} set, a dynamical scale equal to half the sum of the transverse masses, jets with $p_T>20\,\mathrm{GeV}$, $|\eta|<5$ and $\Delta R_{jj}>0.4$, and \madnis{} (\cref{subsection_madnis}). The relative deviations from \texttt{all64} are compatible with zero within the statistical uncertainties, with no bin beyond $2.5$ standard deviations, including the soft and collinear regions where the pointwise differences are largest. The Kolmogorov--Smirnov probabilities of the four comparisons range from $0.51$ to $0.99$. The cross sections are $108.447\pm0.019\,\mathrm{pb}$ in \texttt{all64} and $108.425\pm0.020\,\mathrm{pb}$ in \texttt{denom64}, a ratio of $0.99980$ and a statistical pull of $-0.81$. Such a comparison can be applied automatically to an unweighted event sample by setting the \texttt{validation} flag of the run card to the reference mode. It uses the \madtrex{} reweighting module described in \cref{subsection_reweighting}.

\subsubsection{Performance}
\label{subsubsection_madmatrix_performance}

\paragraph{Benchmark setup}
We now turn to the performance: the matrix-element call of \madmatrix{} is timed in the three floating-point modes on all the backends, \acrpl{CPU} and \acrpl{GPU} alike. An Intel Xeon Gold 6530 is employed for the scalar and vectorised runs, and NVIDIA H100 and L40S are used as \acr{GPU} accelerators. To ensure that the timing is not influenced by concurrent load, the \acr{CPU} runs are executed one at a time on a single pinned core, with memory bound to the local \acr{NUMA} domain. The code is compiled with \texttt{gcc 14.3.0} for the \acr{CPU} and host parts, and with \texttt{nvcc} of CUDA 12.8 for the \acr{GPU}. Each execution evaluates three batches of $65\,536$ phase-space points, as the first one carries one-time start-up costs, mainly on the \acr{GPU}. For the comparison we use the largest throughput of the three batches. For the \acr{GPU} runs of the electroweak processes, thirty batches are evaluated instead. This benchmark is run without the flavour grouping, so that each subprocess is evaluated for a single flavour assignment. With the crossing fold of \cref{subsubsection_madmatrix_crossing} and the identification of identical matrix elements, $pp\to t\bar t+3j$, $pp\to \ell^+\ell^-+3j$, $pp\to H+2j$ and $pp\to W^+W^-+2j$ then comprise $15$, $28$, $12$ and $12$ subprocesses, respectively, as indicated in the panels, instead of the $3$, $2$, $1$ and $1$ of the accuracy study of \cref{subsubsection_madmatrix_validation}. The throughput of a process is the total number of matrix-element evaluations divided by the summed time of its subprocesses, so that every subprocess has equal weight. Each subprocess is executed ten times. The repetitions are interleaved, so that every configuration runs once before any is repeated and drifts affect all of them alike. The figures show the mean over the ten repetitions, with error bars spanning their minimum and maximum.

The reference is the \mgamc{} \fortran{} code in its standalone mode, compiled with \texttt{gfortran 14.3.0} at \texttt{-O3 -ffast-math}, the same optimisation as \madmatrix{}. At this level \texttt{gfortran} auto-vectorises the colour-matrix part of the code, i.e.\ the quadratic form of \cref{eq_matrix_elements_coloursum}. The reference runs in double precision on one core. As for \madmatrix{}, the largest throughput of the three batches is used. Its timing covers only the loop of matrix-element calls, while the timing of \madmatrix{} also includes the overhead of its interface. Both codes evaluate the same \rambo{} phase-space points.

\begin{figure}[htbp]
    \centering
    \begin{subfigure}{0.48\textwidth}
        \centering
        \includegraphics[width=\textwidth]{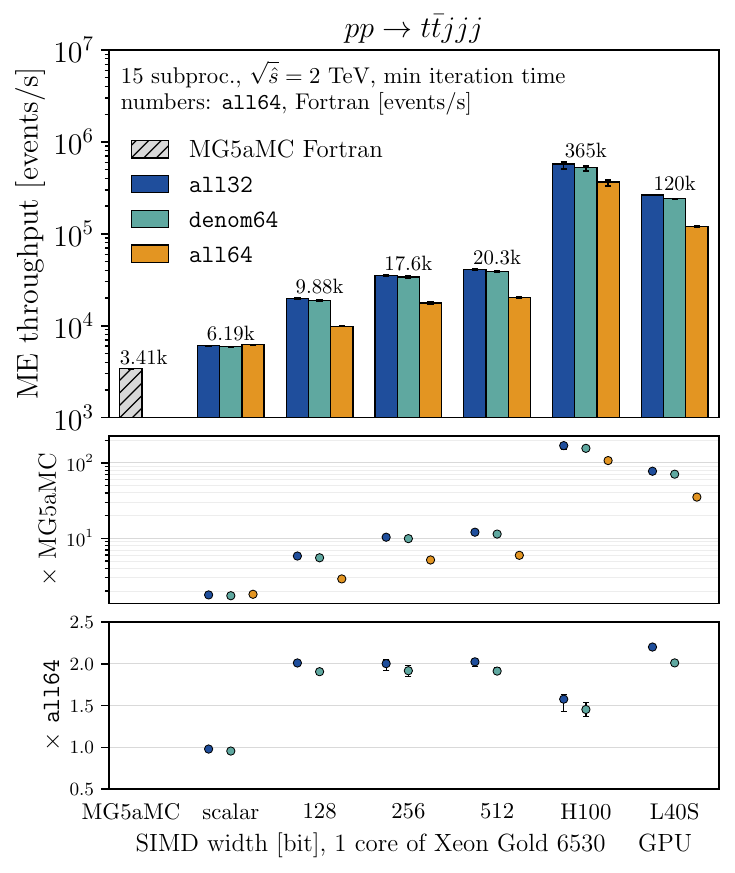}
        \caption{$pp\to t\bar t+3j$, unitary gauge}
        \label{fig_madmatrix_validation_bench_throughput_min_pp_ttx3j}
    \end{subfigure}
    \hfill
    \begin{subfigure}{0.48\textwidth}
        \centering
        \includegraphics[width=\textwidth]{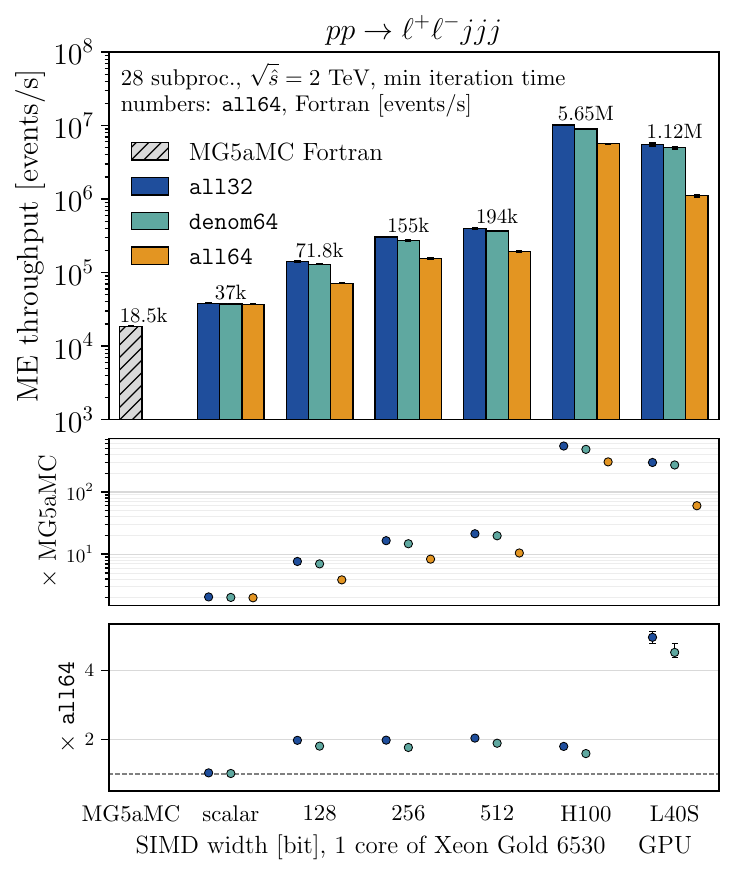}
        \caption{$pp\to \ell^+\ell^-+3j$, unitary gauge}
        \label{fig_madmatrix_validation_bench_throughput_min_dy3j}
    \end{subfigure}
    \\[1ex]
    \begin{subfigure}{0.48\textwidth}
        \centering
        \includegraphics[width=\textwidth]{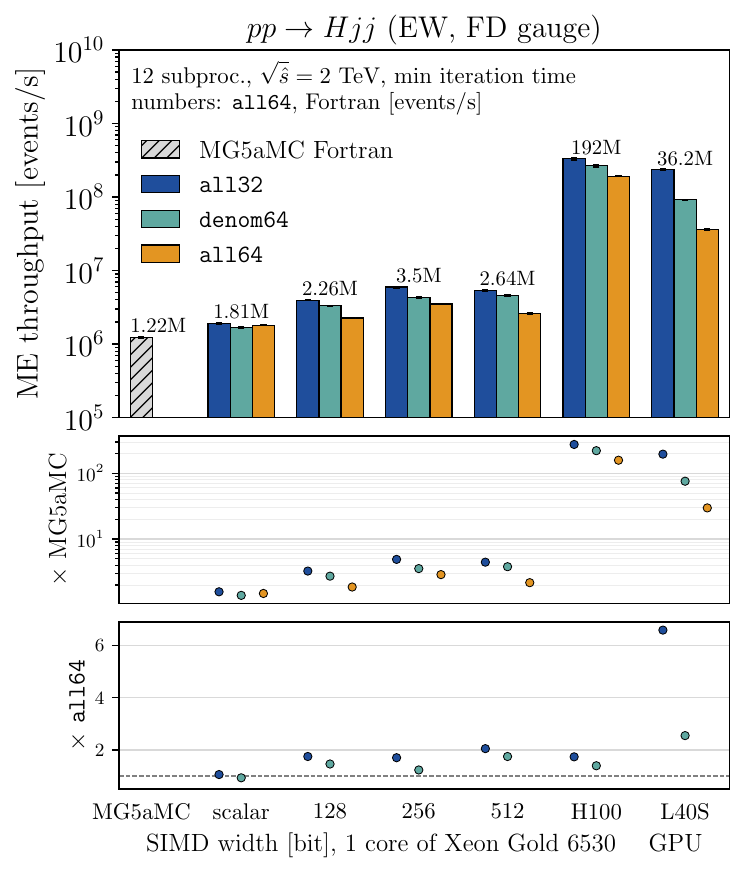}
        \caption{$pp\to H+2j$, \acr{FD} gauge}
        \label{fig_madmatrix_validation_bench_throughput_min_vbf_hjj_fd}
    \end{subfigure}
    \hfill
    \begin{subfigure}{0.48\textwidth}
        \centering
        \includegraphics[width=\textwidth]{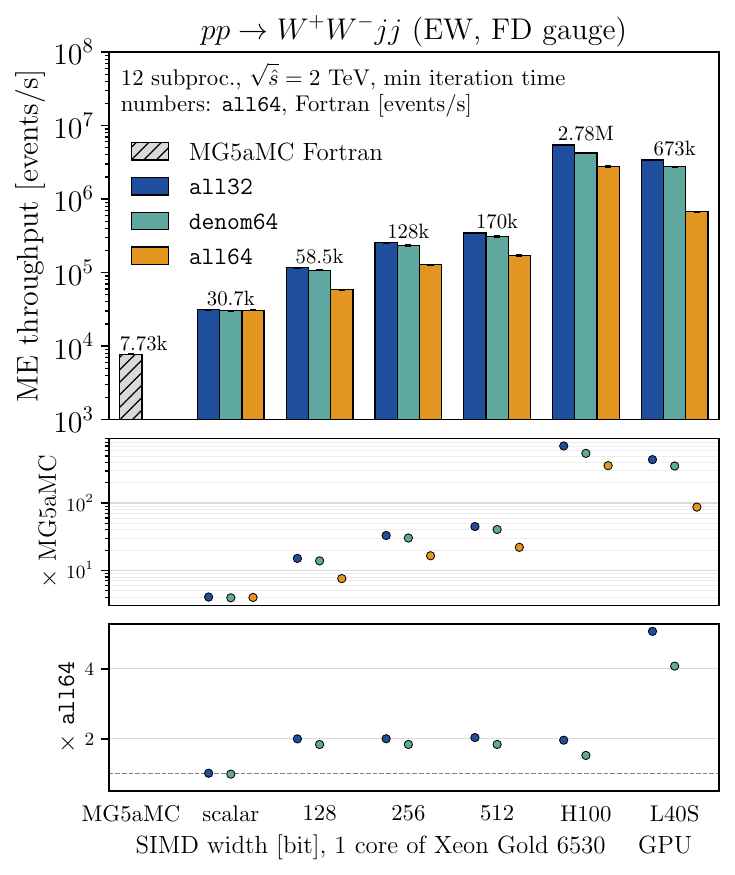}
        \caption{$pp\to W^+W^-+2j$, \acr{FD} gauge}
        \label{fig_madmatrix_validation_bench_throughput_min_vbs_wwjj_fd}
    \end{subfigure}
    \caption{Matrix-element throughput of \madmatrix{} compared with that of \mgamc{} on \acr{CPU} and \acr{GPU} backends for all floating-point modes, for the standard-candle processes in the unitary gauge (upper panels) and for the vector-boson fusion and scattering processes in the \acr{FD} gauge (lower panels). The events of the axis labels are matrix-element evaluations.}
    \label{fig_madmatrix_validation_benchmark_candle}
\end{figure}

\paragraph{Throughput on \acrpl{CPU}}
\Cref{fig_madmatrix_validation_benchmark_candle} compares the throughput of the matrix-element evaluation of \madmatrix{} with that of the \mgamc{} \fortran{} code, for the scalar and \acr{SIMD} backends (SSE4.2, AVX2, AVX-512) on one \acr{CPU} core and for the two \acr{GPU} models, in the three precision modes. The end-to-end event-generation benchmark is given in \cref{subsection_gpu_benchmark}. The lower panels show the speed-up over the \mgamc{} \fortran{} code and, for each backend, the throughput of the \texttt{denom64} and \texttt{all32} modes relative to \texttt{all64}.

On a single \acr{CPU} core, the scalar \texttt{all64} build of \madmatrix{} reaches $1.5$--$4.0$ times the throughput of the \mgamc{} \fortran{} code, and vectorisation brings a clear gain. With 512-bit AVX-512 instructions in \texttt{all64} the speed-up over \fortran{} is $6.0$--$22.0$ for the standard candles and \acr{VBS}, and $2.2$ for \acr{VBF} Higgs production.\footnote{For \acr{VBF} Higgs production AVX-512 is slower than AVX2, as some selection and sign operations of the external wavefunctions were evaluated element by element in the vector registers. This has since been addressed, which raises the AVX-512 throughput by $47\%$.} The \texttt{denom64} mode increases the throughput with 512-bit registers by a factor $1.8$--$1.9$ with respect to \texttt{all64}, which brings the speed-up over \fortran{} to $3.8$--$40.5$. It recovers most of the gain of the \texttt{all32} mode, reaching $85$--$95\%$ of its throughput. The smaller speed-up over \fortran{} for \acr{VBF} Higgs production stems from its low computational cost. With few diagrams per subprocess, the parts of each call that do not scale with the arithmetic, such as the input and output handling of the interface and, on the \acr{GPU}, the kernel launches, take a larger share of the timing. This limits the benefit of vectorisation and of the \acr{GPU} acceleration. In the \texttt{denom64} mode the conversions between double and single precision are then not hidden by the arithmetic, which keeps its throughput further below that of \texttt{all32}.

\paragraph{Throughput on \acrpl{GPU}}
On the \acrpl{GPU} the speed-ups over the \mgamc{} \fortran{} code reach two orders of magnitude. On the H100 the speed-up over \fortran{} is $107$--$359$ in \texttt{all64} and $156$--$547$ in \texttt{denom64}, a factor $1.4$--$1.6$ from the mixed precision. The gain from the mixed precision is the smallest, a factor $1.4$, for \acr{VBF} Higgs production, the arithmetically cheapest process. The L40S, with its limited native double-precision support, profits most from the mixed precision: its \texttt{denom64} mode is $2.0$--$4.5$ times faster than \texttt{all64}. This raises the throughput of the L40S from $19$--$33\%$ to $34$--$65\%$ of that of the H100, and its speed-up over \fortran{} from $30$--$87$ to $71$--$355$.\footnote{In a development version, to be released with version~1.1, the \acr{GPU} throughput of the processes shown is higher by up to a factor $4.4$ in the \texttt{all32} and \texttt{denom64} modes and $2.7$ in the \texttt{all64} mode.}

On the H100 and in the \texttt{denom64} mode, \madmatrix{} thus evaluates the matrix elements more than two orders of magnitude faster than the \mgamc{} \fortran{} code on one core. What this brings to the event generation is measured in \cref{subsection_gpu_benchmark}.

%% file: sub_recursion.tex
\subsection{pyAmpliCol}
\label{subsection_recursion}
\contributors{Rikkert Frederix, Valentin Hirschi, Timea Vitos}

At high multiplicity, the evaluation of a tree-level matrix element
faces two sources of factorial growth: the number of Feynman diagrams,
and the number of colour orderings, whose interferences enter the
colour sum of \cref{eq_matrix_elements_coloursum} quadratically.
\pyamplicol{}~\cite{Frederix:2026lml} is a generator of tree-level
matrix elements that constructs the amplitudes with recursion
relations for off-shell currents, instead of enumerating diagrams, and
that organises the colour sum efficiently. Such recursions are the
method of choice of dedicated high-multiplicity generators such as
\helac{}~\cite{Kanaki:2000ey,Cafarella:2007pc},
\texttt{O'Mega}~\cite{Moretti:2001zz}, \texttt{Comix}~\cite{Gleisberg:2008fv}
and \pepper{}~\cite{Bothmann:2023gew}. \pyamplicol{} extends the
colour-ordered, off-shell-current construction of
\amplicol{}~\cite{Frederix:2026ejl} to models in the
\acr{UFO} format~\cite{Degrande:2011ua,Darme:2023jdn} and to any number of
quark lines. It provides \acr{LC}, \acr{NLC} and full-colour matrix elements, for selected or summed
helicities and colour flows, as well as the colour- and
spin-correlated Born matrix elements of local subtraction schemes
(\cref{subsection_fks_born}).
What sets it apart is the combination of a recursion derived
symbolically from the \acr{UFO} model with the exact full-colour sum of
the colour-ordered amplitudes. It
thereby complements the diagram-based matrix elements of \madmatrix{}
(\cref{subsection_madmatrix}) at high multiplicities.

\paragraph{Off-shell recursion}
\pyamplicol{} constructs the colour-ordered amplitudes $\mathcal{A}_\sigma$
of \cref{eq_matrix_elements_colourdecomposition} from off-shell
currents, following Berends and Giele~\cite{Berends:1987me}. A current $J_f(I)$
is the sum of all the tree subdiagrams that connect a subset $I$ of
the external legs to one off-shell leg of field $f$. Its Lorentz or
spinor index is suppressed, and it is labelled by the helicities of
the legs in $I$, their colour ordering and its coupling order. The
one-particle currents are the external wavefunctions, and the larger
ones follow from
\begin{equation}
  J_f(I) = P_f(q_I)
  \sum_{I=A\,\dot\cup\,B}\;\sum_{v:\,f_A f_B\to f}
  g_v\,V_v(q_A,q_B)\,J_{f_A}(A)\,J_{f_B}(B)\,,
  \qquad
  q_I=\sum_{i\in I}q_i\,,
  \label{eq_recursion_current}
\end{equation}
where the momenta $q_i$ of the external legs are all taken as
outgoing, $P_f$ is the propagator of field $f$, the first sum runs
over the partitions of $I$ into two non-empty subsets compatible with
the colour ordering, and the second over the three-point vertices $v$
of the model that join the fields $f_A$ and $f_B$ into $f$, with
coupling $g_v$ and colour-stripped Lorentz structure $V_v$. The
fermion signs and the constant factors of the colour-ordered vertices are absorbed in $V_v$. One external leg is kept aside: once the current of all the other legs has been built, the propagator of this current is dropped and it is contracted with the wavefunction of that leg, which gives the amplitude. Every current is computed once
and reused wherever it appears, in larger currents, in other colour
orderings and for other helicities of the remaining legs, so that the
evaluation is a sequence of vertex operations on a directed acyclic
graph of currents. For one colour ordering at fixed helicity, the cost
grows only cubically with the number of external legs, instead of
factorially as the number of diagrams. For $d\bar d\to Zgg$, for
instance, the five diagrams of one colour ordering would need fifteen
vertex evaluations per helicity configuration, against ten with
\cref{eq_recursion_current}, and building the two colour orderings
together saves another 17\% of the evaluations~\cite{Frederix:2026lml}.
Only the currents needed by the requested amplitudes are evaluated,
helicity configurations that vanish identically are skipped
(\cref{section_matrix_elements}), and an optional numerical search
identifies currents that are equal, opposite or zero, which are then
evaluated only once.

\paragraph{Contact interactions}
Vertices with more than three legs are reduced to sequences of
three-point steps through auxiliary currents, which have no propagator
and therefore introduce no pole~\cite{Duhr:2006iq,Gleisberg:2008fv}.
The reduction is derived from the Lorentz structure of the \acr{UFO}
vertex by exact tensor contraction, rather than from hand-written
routines. For a four-point vertex without momentum dependence, the
first step contracts the vertex with two of the currents and keeps the
components of the result that are independent up to a sign, and the
second step contracts them with the third current. For the four-gluon
vertex the first step yields the antisymmetric tensor
$J_i^\mu J_j^\nu-J_i^\nu J_j^\mu$, with six independent components,
which is equivalent to rewriting the quartic term of the Yang--Mills
Lagrangian with an auxiliary antisymmetric tensor field.
Colour-singlet contact interactions with any number of legs are reduced
in the same way through a balanced tree of auxiliary currents, whose
last step contracts the full vertex with all its input currents.
Coloured contact interactions are supported for the colour structures of the four-gluon vertex (a product of two structure constants) and of the $Hggg$ and $Hgggg$ vertices of the Higgs effective theory, for which the reduction is checked algebraically. Other coloured contact interactions are not yet supported.

\paragraph{Models}
The model is read from its \acr{UFO} files, or taken from the built-in
\acr{SM}, and reduced once to local rules for joining currents,
whose numerical kernels are compiled from the symbolic expressions of
the vertices. The supported \acr{UFO} input covers scalars, Dirac
fermions, vectors and massless spin-two particles; colour singlets,
triplets and octets; three-point vertices with the colour structures
$1$, $\delta$, $T^a$ and $f^{abc}$; and the contact interactions above.
Not yet supported are Majorana fermions, particles of spin $3/2$,
massive spin-two particles and higher spins, colour sextets, the colour tensors $\epsilon$ and $d^{abc}$,
Levi--Civita Lorentz structures and other coloured contact interactions,
such as four-fermion operators. The complex-mass
scheme~\cite{Denner:1999gp,Denner:2005fg} and the \acr{FD} gauge of
\cref{subsection_gauge} are not yet supported either~\cite{Frederix:2026lml}.

\paragraph{Colour flows and helicities}
At \acr{LC}, the squared amplitude of one colour flow,
$C_{\sigma\sigma}|\mathcal{A}_\sigma|^2$ in \cref{eq_matrix_elements_coloursum}, or a
sum of such terms, is returned without any interference; at \acr{NLC}, the
colour matrix is truncated to its two leading powers of $N_c$, with a
process-dependent prescription for open quark
lines~\cite{Frederix:2021wdv,Frederix:2024uvy}; at full colour, it is
kept exactly. The graph of currents is organised in one of two ways for its use
in \mg{}: for one colour flow and
all helicity configurations, sharing the currents between the
helicities, or for one helicity configuration and all colour flows,
sharing them between the orderings. The first is the natural choice
for the \acr{LC} event generation, and the second for the full-colour
reweighting, as used in the \amplicol{} method~\cite{Frederix:2026ejl} described in \cref{subsection_amplicol}.

\paragraph{Colour sums}
Since the number of colour orderings grows factorially, the
contraction of \cref{eq_matrix_elements_coloursum} eventually dominates
the full-colour evaluation, however fast the partial amplitudes are
obtained. For amplitudes whose $n_g$ coloured legs are all gluons, \pyamplicol{} therefore
uses the \acr{DDM} basis of \cref{subsubsection_madmatrix_ddm}, with
$(n_g-2)!$ partial amplitudes, while it uses the trace basis for all other amplitudes.
Moreover, since the colour
matrix depends only on the relative permutation $\sigma^{-1}\sigma'$ of the gluons in the
two orderings it connects, the exact sum can be evaluated with a fast Fourier
transform on the symmetric group, which replaces the direct double sum
by smaller contractions~\cite{Frederix:2026cay}. This transform is used by
default for the \acr{NLC} and full-colour sums wherever the orderings
include all the permutations of a set of gluons.

\paragraph{Implementation}
\pyamplicol{} is written in \python{} and \rust{}. \acr{UFO} models are read
with \texttt{ufo-model-loader}~\cite{Hirschi:2026ufoloader},
and the expressions of the currents are derived and compiled with
three libraries. \texttt{Spenso}~\cite{Huber:2026spenso}
contracts the Lorentz and Dirac structures of the \acr{UFO} vertices with
symbolic input currents, which gives one scalar expression for each
component of the output current, and is also used to derive the
factorised contact interactions.
\texttt{Symbolica}~\cite{Ruijl:2026symbolica} simplifies these
expressions and turns them into optimised numerical evaluators, with
Horner schemes and the removal of common
subexpressions~\cite{Kuipers:2013pba}, which can be evaluated in
double, double-double or arbitrary precision.
\texttt{SymJIT}~\cite{Iravanian:2026symjit}
compiles the double-precision evaluators just in time into machine
code for the available \acr{CPU}, with \acr{SIMD} vectorisation, in a time that
grows only as $N\log N$ with the number $N$ of operations. The
self-contained process output is evaluated by \texttt{RustiCol}, the
\rust{} evaluator of \pyamplicol{}, which chains these kernels on batches
of phase-space points and provides the interfaces to \python{}, C, \cpp{},
\fortran{} and \rust{}. A single request with multi-particle labels
generates all the partonic subprocesses of a process together, sharing
the model information and the kernels.

\paragraph{Performance}
\Cref{tab_recursion_performance} gives the matrix-element throughput of \pyamplicol{}~0.4.0.1, in its default recurrence mode with just-in-time compiled kernels, on one pinned core of an otherwise idle AMD~EPYC~9355 node, compared with the standalone outputs of \mgamc{}~3.7.3 and \madmatrix{} and with \amplicol{}. For \amplicol{}, the full-colour column is the evaluation of its colour-probe driver and the column of one \acr{LC} flow that of its generated amplitude library, as used for event generation, on the same flow as \pyamplicol{}. The same \rambo{} points at $\sqrt{\hat s}=1\,\mathrm{TeV}$ without cuts are used for all the codes. Each timing covers about three seconds, or one pass over the eight phase-space points of the process when that takes longer, and the entries are the inverse of the minimum of three timings. The \mgamc{} standalone output is compiled with \texttt{gfortran}~13.3 at \texttt{-O3}, \amplicol{} at \texttt{-O3 -ffast-math}, and \madmatrix{} with \texttt{g++}~13.3 at \texttt{-O3} with its \acr{SIMD} backend, i.e.\ AVX-512 instructions. On the same phase-space points per process, the full-colour matrix elements of the codes available for that process agree to a relative precision better than $10^{-11}$. For this comparison, the $t\bar t$ outputs of \madmatrix{} keep the top-quark width in the internal top propagators, as the other codes do, while \mg{} drops it by default (\cref{subsection_gauge}). \pyamplicol{} is 4.8--40 times faster than \mgamc{},
wherever the latter can still be generated, and 1.1--1.7 times faster
than \amplicol{} for a single \acr{LC} flow, the gain growing with the multiplicity. Compared with
\madmatrix{} in its \acr{SIMD} build, it is slower at low multiplicities, where the diagrammatic
code is still compact, but faster at the highest ones, and it reaches multiplicities that are inaccessible
to \madmatrix{}. \pyamplicol{} evaluates $gg\to 7g$ at full colour at
1.8 points per second, while a single \acr{LC} flow, summed over the
helicities, exceeds $2\,500$ points per second for all the processes of
the table.

\begin{table}[t]
  \centering
  \small
  \setlength{\tabcolsep}{4pt}
  \input{plots/recursion/benchmark/tab_recursion_performance.tex}
  \caption{Throughput, in phase-space points per second, of tree-level matrix elements in double precision on one \acr{CPU} core: the full-colour matrix element summed over the helicities (columns headed \mgamc{}, \madmatrix{} and ``full colour'') and a single \acr{LC} colour flow, the first one, summed over the helicities (columns headed ``one \acr{LC} flow''), averaged over the initial-state helicities and colours. \acr{SM}, with $m_t=173\,\mathrm{GeV}$, and Higgs effective theory for $gg\to H+ng$. Entries marked ``--'': (a) not attempted, the number of Feynman diagrams being too large; (b) generation and compilation not finished within a budget of 2\,h; (c) no Higgs effective theory in \amplicol{}.}
  \label{tab_recursion_performance}
\end{table}

%% file: plots/recursion/benchmark/tab_recursion_performance.tex
\begin{tabular}{l?rrr?r?rr}
\toprule
 & \multicolumn{6}{c}{throughput [points per second]} \\
\cmidrule(lr){2-7}
 & & \multicolumn{2}{c}{\amplicol{}} & & \multicolumn{2}{c}{\pyamplicol{}} \\
\cmidrule(lr){3-4}\cmidrule(lr){6-7}
process & \mgamc{} & full colour & one \acr{LC} flow & \madmatrix{} & full colour & one \acr{LC} flow \\
\midrule
$gg\to 4g$ & 668 & 587 & 176\,000 & 40\,200 & 10\,700 & 250\,000 \\
$gg\to 5g$ & 16.8 & 18.4 & 57\,100 & 799 & 678 & 90\,300 \\
$gg\to 6g$ & --$^{\rm a}$ & 0.219 & 20\,800 & --$^{\rm a}$ & 34.1 & 34\,400 \\
$gg\to 7g$ & --$^{\rm a}$ & 0.0021 & 7\,840 & --$^{\rm a}$ & 1.77 & 13\,100 \\
\midrule
$d\bar d\to Z+4g$ & 433 & 559 & 139\,000 & 13\,400 & 6\,630 & 181\,000 \\
$d\bar d\to Z+5g$ & 20.0 & 38.3 & 51\,400 & 294 & 444 & 70\,100 \\
$d\bar d\to Z+6g$ & --$^{\rm a}$ & 1.52 & 19\,200 & --$^{\rm a}$ & 17.6 & 28\,100 \\
$d\bar d\to Z+7g$ & --$^{\rm a}$ & 0.0208 & 7\,660 & --$^{\rm a}$ & --$^{\rm b}$ & 11\,200 \\
\midrule
$gg\to t\bar t+2g$ & 1\,970 & 2\,720 & 219\,000 & 73\,300 & 9\,530 & 242\,000 \\
$gg\to t\bar t+3g$ & 105 & 171 & 74\,300 & 1\,350 & 600 & 87\,600 \\
$gg\to t\bar t+4g$ & --$^{\rm a}$ & 5.71 & 28\,100 & 26.3 & 29.1 & 34\,000 \\
$gg\to t\bar t+5g$ & --$^{\rm a}$ & 0.0758 & 10\,600 & --$^{\rm a}$ & --$^{\rm b}$ & 12\,700 \\
\midrule
$gg\to H+4g$ & 72.9 & --$^{\rm c}$ & --$^{\rm c}$ & 1\,500 & 963 & 23\,300 \\
$gg\to H+5g$ & --$^{\rm b}$ & --$^{\rm c}$ & --$^{\rm c}$ & 15.5 & 59.2 & 7\,680 \\
$gg\to H+6g$ & --$^{\rm a}$ & --$^{\rm c}$ & --$^{\rm c}$ & --$^{\rm a}$ & 2.04 & 2\,620 \\
\bottomrule
\end{tabular}

%% file: sub_polarization.tex
\subsection{Spin structure of the amplitudes}
\label{subsection_polarization}
\contributors{Valentin Durupt, Olivier Mattelaer, Richard Ruiz}

The propagation of helicity polarisation in scattering amplitudes has been at
the core of \mgplain{} since its inception~\cite{Stelzer:1994ta}. Using the
helicity amplitudes of \cref{section_matrix_elements}, \mg{} evaluates
helicity-polarised amplitudes in several complementary modes. Besides the
explicit and Monte Carlo sums over the external helicities recalled at the
beginning of \cref{section_matrix_elements}, the helicity of any external or
intermediate particle can be fixed, and the spin-density matrix of any subset
of the external particles can be computed. The polarised propagators of the weak bosons depend on the gauge: they are available in the unitary and \acr{FD} gauges, but not in the Feynman gauge
(\cref{subsection_gauge}).

\paragraph{Polarised matrix elements}
\label{subsubsection_polarization_polarizedME}
Polarised matrix elements, in which the sum over the helicities is restricted
to selected ones, give access to the spin structure of the hard process. For
weak bosons it is tied to electroweak symmetry breaking, since their
longitudinal modes are the would-be Goldstone bosons of the Higgs sector, and
polarisation fractions and spin correlations have become key observables at
the \acr{LHC}~\cite{Ballestrero:2017bxn,Carrivale:2025mjy}. In \mg{}, any external particle, massless or
massive, fermion or boson, up to spin $3/2$ and $2$, can be assigned a
helicity, e.g.\ $\lambda=\pm\frac12$ or $\pm1$, $\lambda=0$
for massive vector bosons, or the sum of the two transverse polarisations. When the initial-state particle is the beam particle itself,
this is equivalent to a polarised beam.

Intermediate weak bosons and heavy
fermions can be polarised
through polarised propagators built from the outer product of their
polarisation vectors or
spinors~\cite{Ballestrero:2017bxn,BuarqueFranzosi:2019boy,Basu:2025zds}.\footnote{Polarised propagators can also be defined in the \acr{UFO} model itself~\cite{Javurkova:2024bwa}.} In
the unitary gauge,
\begin{align}
 D^V_{\mu\nu}(q)\big\vert_{\rm unitary} &=
 \sum_{\lambda=\pm1,0,A} D^V_{\mu\nu}(q,\lambda)\big\vert_{\rm unitary}\,, \nonumber\\
 D^V_{\mu\nu}(q,\lambda)\big\vert_{\rm unitary} &=
 \frac{i\,\eta_\lambda\,\varepsilon_\mu(q,\lambda)\,\varepsilon^*_\nu(q,\lambda)}
      {q^2-m_V^2+im_V\Gamma_V}\,,
 \label{eq_polarization_pol_prop}
\end{align}
where the sum includes, besides the transverse ($\lambda=\pm1$) and
longitudinal ($\lambda=0$) polarisations, the unphysical scalar one,
$\lambda=A$~\cite{Halzen:1984mc,Coleman:2018mew}. For $\lambda=A$, the product
$\eta_A\,\varepsilon_\mu\varepsilon^*_\nu$ stands for the remainder of the
numerator, $q_\mu q_\nu\,(q^2-m_V^2)/(q^2 m_V^2)$, while $\eta_{\pm1}=\eta_0=1$. In the \acr{FD} gauge, the five-component numerator of the propagator (\cref{subsection_gauge}) is decomposed in the same way: the transverse terms are those of the unitary gauge, the longitudinal one is built from the five-component vector $\varepsilon^M(q,0)=\left(-m_V n^\mu/(n\cdot q),\,i\right)$, and the remainder, $(q^2-m_V^2)\,n_\mu n_\nu/(n\cdot q)^2$, has no Goldstone component. The transverse pieces are thus the same in the two gauges and the longitudinal ones coincide on shell, while the remainders, which vanish on shell, differ. A process with a polarised massive propagator is generated in the \acr{FD} gauge by default.

Unlike other implementations, which project
the boson on its mass shell (the pole approximation of
refs.~\cite{Ballestrero:2017bxn,Denner:2020bcz,Carrivale:2025mjy}), \mg{}
defines the polarisation vectors for any time-like virtuality $q^2>0$, with
$m_V\to\sqrt{q^2}$ in the longitudinal one. In the resonance-dominated region
the two definitions differ by terms of order $(q^2-m_V^2)/E_V^2\sim m_V\Gamma_V/E_V^2$,
below the narrow-width error $\mathcal{O}(\Gamma_V/m_V)$~\cite{Basu:2025zds}. Besides the physical modes,
the scalar one can be selected, alone or summed with the longitudinal one; in the sum, the scalar term is taken with $m_V^2\to m_V^2-im_V\Gamma_V$~\cite{Basu:2025zds}.
The sum removes the spurious $1/q^2$ poles of each and gives access to the Ward
identities of the polarised amplitudes~\cite{Basu:2025zds,Basu:2026zmz}. The
resonant contributions are isolated as for an unpolarised process, by
phase-space cuts, diagram selection or the narrow-width approximation of
\newms{} (\cref{subsection_madspin}).

The helicity of a massive particle depends on the reference frame, so that a matrix element in which the helicity of a massive particle is fixed is not Lorentz invariant. A polarised matrix
element is therefore defined together with a frame, by default the partonic
centre-of-mass frame, or any frame built from a combination of the external
momenta, and with a reference axis, the $z$ axis of that frame. The spin of a
particle at rest in the frame is quantised along this axis, and the phases of
the helicity states of the other particles are defined with respect to it.
With \acrpl{PDF}, the initial-state legs stay
unpolarised, unless the \acrpl{PDF} themselves carry the polarisation
(\cref{subsection_eva}).

\paragraph{Spin-density matrix}
\label{subsubsection_polarization_density}
Consider a set of selected external particles, e.g.\ the top quark and
antiquark in $t\bar t$ production, with definite helicities
$\lambda=(\lambda_1,\ldots,\lambda_m)$, and denote by $h$ the helicities of
all the other external particles. The amplitude $\mathcal{M}_{\lambda h}$ is
the component of the state of the selected particles along the helicity
configuration $\lambda$. Since the helicities of the other particles are not
observed, they are summed over, together with all the colours, and the spin
state of the selected particles, including their spin correlations, is given
by the (unnormalised) spin-density matrix
\begin{equation}
  \rho_{\lambda\lambda'} = \frac{1}{\mathcal{S}\,N_{\rm avg}}
  \sum_{h}\;\sum_{\rm colours}
  \mathcal{M}_{\lambda h}\,\mathcal{M}^{*}_{\lambda' h}\,,
  \qquad
  \bar\rho = \frac{\rho}{\mathrm{Tr}\,\rho}\,,
  \label{eq_polarization_density}
\end{equation}
with the same normalisation as in \cref{eq_matrix_elements_average}, so
that $\mathrm{Tr}\,\rho=\overline{\lvert\mathcal{M}\rvert^2}$. The normalised matrix
$\bar\rho$ is Hermitian and positive semi-definite, with $\mathrm{Tr}\,\bar\rho=1$, and the
expectation value of any spin observable $\mathcal{O}$ of the selected particles is
$\langle\mathcal{O}\rangle=\mathrm{Tr}[\mathcal{O}\bar\rho]$. The diagonal elements of $\bar\rho$ are the polarised matrix elements above, normalised to their sum, i.e.\ the probabilities of the individual helicity configurations. Its off-diagonal elements are the
interferences between different helicity configurations: they do not enter
the cross sections polarised in this helicity basis, but they determine the
angular distributions of the decay products of the selected particles and are
required to quantify the entanglement between them.

Inserting the colour decomposition of
\cref{eq_matrix_elements_colourdecomposition} gives
\begin{equation}
  \rho_{\lambda\lambda'} = \frac{1}{\mathcal{S}\,N_{\rm avg}}
  \sum_{h}\;\sum_{\sigma,\sigma'}
  \mathcal{A}^{*}_\sigma(\lambda',h)\; C_{\sigma\sigma'}\;
  \mathcal{A}_{\sigma'}(\lambda,h)\,,
  \label{eq_polarization_density_colour}
\end{equation}
the quadratic form of \cref{eq_matrix_elements_coloursum}, with the same
colour-ordered amplitudes and the same colour matrix. The only difference
is that the amplitude and its conjugate are evaluated for different
helicities of the selected particles. The usual matrix element is
recovered for $\lambda=\lambda'$, summed over $\lambda$. The density matrix
therefore needs no amplitude beyond those of the explicit helicity sum. Its
additional cost lies in the colour contractions, $d(d+1)/2$ per $h$ instead of
$d$, with $d$ the number of helicity configurations of the selected particles. The off-diagonal elements depend on the phase convention of the external wavefunctions, here that of \helas{} in the chosen frame, so that they may differ from those of other computations by convention-dependent phases.

In \mg{}, \cref{eq_polarization_density_colour} can be evaluated within the standalone outputs for an arbitrary process and any
subset of its external particles, incoming or outgoing, at tree
level~\cite{Durupt:2025wuk} and for loop-induced processes~\cite{Argyropoulos:2026qnd}, where the
$\mathcal{A}_\sigma$ are the one-loop amplitudes projected on the colour
basis (\cref{subsection_loop}). It is also available for each event of an existing
sample through the ``classic'' reweighting module (\cref{subsection_quantum_info}). The
extension to the virtual corrections at \acr{NLO}, i.e.\ to the interference
between the Born and the one-loop amplitudes with different helicities, is under validation.

\paragraph{Applications}
The density matrix has three main uses in \mg{}. The first is the \acr{NLO}
subtraction: the spin-correlated Born $\tilde{\mathcal{B}}$ of the collinear
counterterms (\cref{eq_nlo_intro_born_blocks}) is built from the helicity-flip
elements of the density matrix of the splitting gluon. The second is the decay of
heavy resonances in \newms{} (\cref{subsection_madspin}), which contracts the
density matrix of the production process with that of the decay, and thereby
retains the full spin correlations without ever evaluating the matrix element
of the complete decayed process, including for loop-induced production. The
third is quantum information (\cref{subsection_quantum_info}): the purity,
negativity~\cite{Vidal:2002zz,Plenio:2005cwa},
trace distance~\cite{Fabbrichesi:2025ywl}, concurrence~\cite{Wootters:1997id} and
magic~\cite{Bravyi:2004isx,Leone:2021rzd,Jain:2020pnj,White:2024nuc} of the state of e.g.\ a
top-quark or $\tau$-lepton pair are functions of $\bar\rho$ only, and their
computation is automated~\cite{Durupt:2025wuk,Lamba:2026sni,Lamba:2026jfm}.

A fourth, in progress, concerns \acr{TMD} factorisation. When the transverse
momentum of the partons inside the hadron is retained, an unpolarised hadron
delivers linearly polarised gluons~\cite{Mulders:2000sh}, which are coherent
superpositions of the two helicity states. The cross section then involves the
helicity-flip elements of the density matrix of the two incoming gluons, which
affect the transverse-momentum spectrum of the Higgs
boson~\cite{Catani:2010pd,Boer:2011kf} and the azimuthal distributions of
photon and heavy-quark pairs~\cite{Qiu:2011ai,Boer:2010zf}.

%% file: sub_bsm.tex
\subsection{BSM support}
\label{subsection_bsm}
\contributors{Olivier Mattelaer}

As in \mgamc{}, no part of the generation chain of \mg{} is hard-wired to the \acr{SM}, so that \acr{BSM} models are supported in the same way. The Lagrangian is an \emph{input}, delivered in the
\acr{UFO} format~\cite{Degrande:2011ua,Darme:2023jdn}, typically produced
from a symbolic Lagrangian by \feynrules~\cite{Christensen:2008py,Alloul:2013bka},
and every subsequent stage -- Feynman-rule handling, helicity amplitudes, colour
algebra, phase-space integration, decay treatment -- is derived from that input.

In both the \fortran{} and the \madmatrix{} outputs, the helicity-amplitude routines are generated by \aloha{} from the Lorentz
structures of the \acr{UFO} model, so that the set of
supported vertices is not a fixed library: any Lorentz structure built from $\gamma^\mu$, $\gamma_5$,
$\sigma^{\mu\nu}$, the metric, the Levi--Civita tensor, momenta and scalar form
factors is handled. External and internal states of spin $0$, $1/2$, $1$,
$3/2$~\cite{Hagiwara:2010pi,Christensen:2013aua} and $2$~\cite{Hagiwara:2008jb} are supported, together with
Majorana fermions and fermion-flow-violating
interactions~\cite{Denner:1992vza}. The colour algebra, handled analytically, covers the singlet,
(anti)fundamental, sextet and adjoint representations of $SU(3)$, including the
$\epsilon_{ijk}$ (diquark-type) and sextet vertices appearing in
$R$-parity-violating and colour-sextet models. \pyamplicol{} supports the subset of these structures listed in \cref{subsection_recursion}.

Models are usually imported together with a \emph{restriction card}, a
param-card whose entries declare which parameters vanish, which are equal to
unity and which are numerically degenerate. Such a card simplifies an existing model, e.g.\ by removing particle masses or mixings.\footnote{\mg{} introduces a new command, \texttt{customize\_model}, to simplify the creation of such restriction cards.}
In the same spirit, \mg{} allows two models to be merged into one (e.g.\ a new-physics
model and a dedicated $\tau$-decay module, or a \acr{BSM} model and the Higgs-effective-theory vertices~\cite{Dawson:1990zj,Djouadi:1991tka,Christensen:2008py}).

The rest of this section summarises the physics tools provided on top of
the bare Lagrangian: the coupling orders and effective-field-theory
expansions, the automatic computation of the decay widths, and the running
couplings and parameters.

\subsubsection{Coupling orders and effective-field-theory expansions}
\label{subsection_bsm_orders}
Each vertex carries a set of coupling orders (\texttt{QCD}, \texttt{QED},
\texttt{NP}, \ldots) and the user can constrain them either at the
amplitude level or at the squared-amplitude level. The distinction matters for
effective-field-theory studies. For a dimension-six operator, whose insertion
is suppressed by two powers of the new-physics scale $\Lambda$, the amplitude is
$\mathcal{M} = \mathcal{M}_{\rm SM} + \mathcal{M}_{\rm NP}$ and its square reads
\begin{equation}
  |\mathcal{M}|^2 = |\mathcal{M}_{\rm SM}|^2
  + 2\,\mathrm{Re}\left(\mathcal{M}_{\rm SM}^*\mathcal{M}_{\rm NP}\right)
  + |\mathcal{M}_{\rm NP}|^2\,,
  \label{eq_bsm_eft_expansion}
\end{equation}
where the three terms are respectively of order $(1/\Lambda)^0$, $(1/\Lambda)^2$
and $(1/\Lambda)^4$ ($\texttt{NP}^0$, $\texttt{NP}^2$ and $\texttt{NP}^4$) in the \emph{squared} amplitude. Constraints can be set either on the amplitude, where a maximum number of operator insertions keeps all three terms of
\cref{eq_bsm_eft_expansion}, or on the squared amplitude, where each order is selected separately: the interference term, linear in the Wilson coefficient, or the terms of second order.\footnote{In the syntax of \mg{}, \texttt{NP<=2} is a constraint on the amplitude, while \texttt{NP\textasciicircum{}2==2} is a constraint applied on the squared amplitude. The power of \texttt{NP} assigned to an operator insertion is a choice of the model builder; here it follows the power of $1/\Lambda$, as in \texttt{SMEFT@NLO}~\cite{Degrande:2020evl}.} At \acr{NLO} the coupling orders are in general well defined only on the squared amplitude: the infrared divergences cancel only among contributions of the same order of the squared amplitude, which a selection on the amplitude does not single out.

Amplitudes are evaluated for each coupling order independently and the selection of the requested term is implemented when squaring the colour-ordered amplitude (\cref{eq_matrix_elements_coloursum}). This method avoids subtracting large quantities, is numerically stable and provides each term of \cref{eq_bsm_eft_expansion} separately, as required for the \acr{SMEFT} global fits based on
e.g.\ \texttt{SMEFTsim}~\cite{Brivio:2017btx} or
\texttt{SMEFT@NLO}~\cite{Degrande:2020evl}.
While these squared-order constraints have been supported since \texttt{MadGraph5}~1.5.0, they were never
properly published or documented, out of concern that \madevent{} and the
single-diagram-enhanced strategy (\cref{subsection_lo_intro}) were poor
phase-space integrators in such a scenario. The inclusion of \madspace{} and
\madnis{} (\cref{subsection_madspace,subsection_madnis}) mitigates this
concern within \mg{}.

\begin{figure}[htbp]
  \centering
  \includegraphics[width=0.55\textwidth]{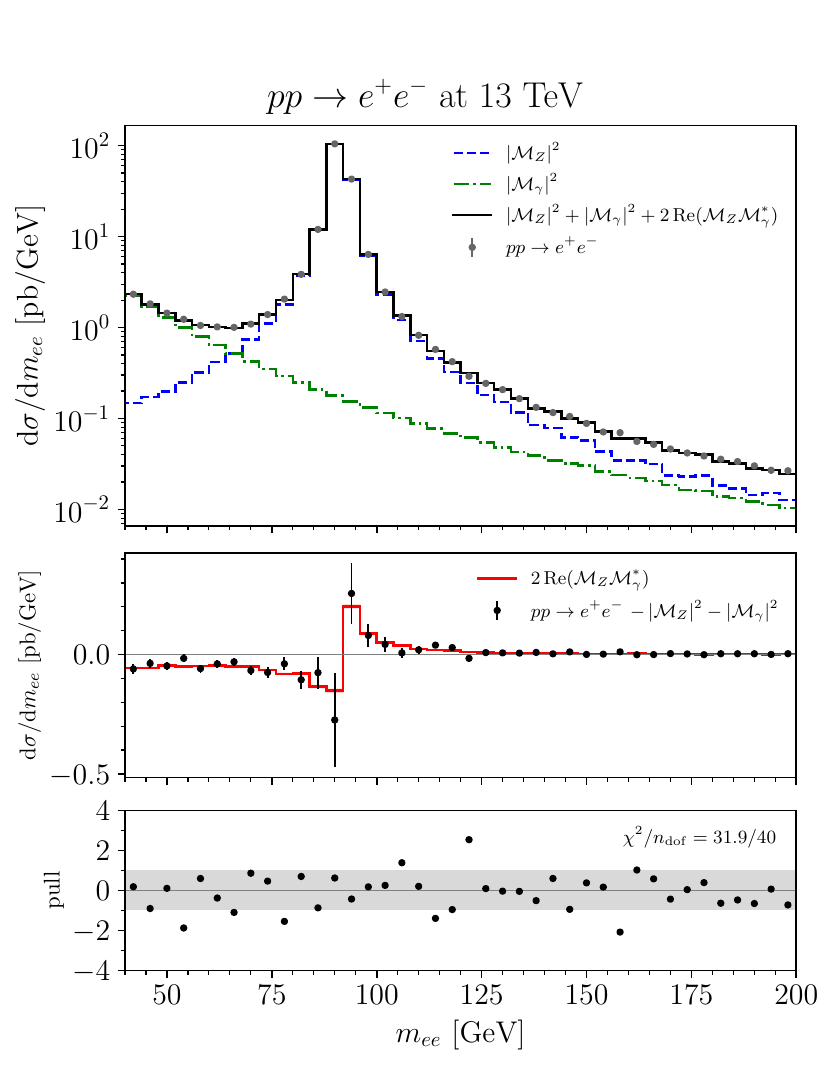}
  \caption{Invariant mass of the lepton pair in $pp\to e^+e^-$ at $13\,\mathrm{TeV}$ and
  \acr{LO}, split into the squared $Z$-boson and photon amplitudes and their
  interference, obtained as three separate event samples which, like that of
  the full process, are generated with \madspace{} and hold $10^6$ unweighted
  events each. Upper panel: the two squared amplitudes and the sum of the three
  terms, compared with the full process. Middle panel: the interference sample
  (line, band: statistical uncertainty) compared with the full process minus the
  two squared amplitudes (points). Lower panel: difference of the two divided
  by its statistical uncertainty. Cuts $p_{T,\ell}>10\,\mathrm{GeV}$, $|\eta_\ell|<2.5$ and
  $40<m_{ee}<200\,\mathrm{GeV}$; \nnpdf{}4.0 \acr{LO} parton densities, scales $\HT/2$, with $\HT$ the scalar sum of the transverse masses of the final-state particles.}
  \label{fig_bsm_z_photon}
\end{figure}

While \mgamc{} could only compute interferences through such squared-order constraints, \mg{} introduces the possibility of specifying two processes and of computing their interference directly, which simplifies these computations significantly.
For instance, the interference between the $Z$-boson
and the photon contributions to Drell--Yan production can now be computed directly: the two processes have
the same coupling orders but differ by an $s$-channel
requirement.\footnote{The command is \code{generate p p > z > e+ e- [treextree] p p > a > e+ e-}.} Internally, the amplitudes of the right-hand process
are tagged with a hidden coupling order, and a squared-order constraint on that
order, exactly of the kind described above, keeps only the products of one
amplitude of each side, i.e.\ the interference
$2\,\mathrm{Re}(\mathcal{M}_{\rm left}\mathcal{M}_{\rm right}^*)$, which is
integrated into events with signed weights.\footnote{The same trick has been implemented for the interference between a loop-induced and a tree-level process (\cref{subsection_loop}).} \Cref{fig_bsm_z_photon} shows the Drell--Yan example:
the interference between the $Z$-boson and photon amplitudes is negative below
the $Z$ pole, changes sign at $m_Z$ and is positive above it, at the level of a
few per cent of the squared amplitudes on either side. The interference sample, integrated with \madspace{}, agrees bin by bin with the full process minus the two squared amplitudes, with $\chi^2/\mathrm{dof}=31.9/40$. Between $40$ and $80\,\mathrm{GeV}$ the interference amounts to $-2.19\pm0.06\,\mathrm{pb}$ directly and to $-1.88\pm0.25\,\mathrm{pb}$ by difference, and between $100$ and $200\,\mathrm{GeV}$ to $0.89\pm0.04$ and $0.79\pm0.20\,\mathrm{pb}$. The difference thus resolves the interference at $7.5$ and $3.9$ standard deviations in these two ranges, while around the pole its uncertainty exceeds the interference.

\subsubsection{Automatic computation of decay widths}
\label{subsection_bsm_width}

Some new-physics models come with a spectrum generator that computes their total and partial widths~\cite{Porod:2003um, Djouadi:2006bz, Muhlleitner:2003vg, Ellwanger:2004xm, Baglio:2013iia, Lee:2003nta, Djouadi:1997yw,Djouadi:2018xqq,Kanemura:2019slf,Aiko:2023xui},
but in general the widths are computed by the Monte Carlo generators themselves~\cite{Kilian:2007gr,Belyaev:2012qa,Alwall:2014bza}.
Like \mgamc{}, \mg{} provides an automatic
evaluation of the total and partial widths of all unstable particles of a model~\cite{Alwall:2014bza}
in the narrow-width approximation, and extends it with two-body decays at \acr{NLO} accuracy.

For a particle of mass $m$ decaying into two particles of masses $m_1$ and
$m_2$, the partial width is
\begin{equation}
  \Gamma_{1\to 2} = \frac{\sqrt{\lambda(m^2,m_1^2,m_2^2)}}{16\pi m^3}\,
  \overline{\lvert\mathcal{M}\rvert^2}\,, \qquad
  \lambda(x,y,z) = (x-y-z)^2-4yz\,,
  \label{eq_bsm_width_2body}
\end{equation}
with $\lambda$ the K\"all\'en function and $\overline{\lvert\mathcal{M}\rvert^2}$ as in
\cref{eq_matrix_elements_average}, the average running over the spin and colour
states of the decaying particle. Since the two-body phase space is trivial, these widths are
evaluated from the analytic expressions of $\overline{\lvert\mathcal{M}\rvert^2}$ stored
in the \acr{UFO} model when available~\cite{Alwall:2014bza,Darme:2023jdn}. For a
decay into $N\geq 3$ particles the width is obtained by numerical integration
over the $N$-body phase space of \cref{eq_matrix_elements_dphi},
\begin{equation}
  \Gamma_{1\to N} = \frac{1}{2m}\int \overline{\lvert\mathcal{M}\rvert^2}\,
  \mathrm{d}\Phi_N\,.
  \label{eq_bsm_width_nbody}
\end{equation}
In \mg, such phase-space integration is performed with \madspace{}, which speeds up the computation by at least a factor two compared with the equivalent code in \mgamc{}.

Care is needed to avoid double counting when combining channels of different
multiplicities. A three-body diagram in which an intermediate particle can go on
shell (e.g.\ $\tilde\chi_2^0\to\tilde\chi_1^0 Z^*\to\tilde\chi_1^0 f\bar f$ with
$m_{\tilde\chi_2^0}-m_{\tilde\chi_1^0}>m_Z$) is, in the narrow-width
approximation, already accounted for by the two-body decay
$\tilde\chi_2^0\to\tilde\chi_1^0 Z$ followed by $Z\to f\bar f$. The $N$-body
matrix elements entering \cref{eq_bsm_width_nbody} are therefore built
only from the diagrams that do \emph{not} contain an intermediate propagator
which can be on shell. All resonant contributions are attributed to the
lower-multiplicity channel, and the total width is the sum of these exclusive
partial widths~\cite{Alwall:2014bza}.

The number of $N$-body channels grows quickly with the multiplicity and with
the size of the spectrum, and most of them are numerically irrelevant. The computation is thus organised around several estimators of increasing cost and accuracy for each partial width. Before any phase-space integration, a fast
estimate of each channel is obtained from the couplings and propagators of its
diagrams together with the phase-space volume. This estimate is used to discard
the channels whose contribution to the total width is below the requested
precision. The surviving channels are integrated numerically with a Monte Carlo
error estimate, and the multiplicity is increased only as long as the estimated contribution of the higher channels
exceeds the target precision on the total width.

Additionally, for the \acr{SM} the widths of the Higgs boson, the top quark and the electroweak bosons can be evaluated beyond the tree-level approximation, through a dedicated library of \acr{NLO} widths (\texttt{SMWidth}~\cite{Frederix:2018nkq}, which relies on \texttt{HDECAY}~\cite{Djouadi:1997yw} for the Higgs boson) that includes the \acr{QCD} and the electroweak corrections.

New with respect to \mgamc{}, the automatic computation of the widths includes two-body decays at \acr{NLO}, in \acr{QCD} and in the \acr{EW} theory.
The \acr{NLO} width then replaces the \acr{LO} one in the decay table, whereas the decays into three or more bodies, which are not part of this \acr{NLO} computation, stay at \acr{LO}.
A decay that cannot be run, for instance because the model carries no loop information, keeps its \acr{LO} width.

For validation, \cref{tab_bsm_width_nlo} compares \mg{} with \texttt{SMWidth} for the \acr{SM}, with the same model and the same parameters, for the \acr{QCD} corrections alone, for the electroweak ones alone and for both together.\footnote{The Higgs boson is not part of the comparison: \texttt{HDECAY} returns the total width, with the running of the quark masses and the loop-induced decays, whereas \mg{} only handles the channels present at tree level (no $H\to gg$, $\gamma\gamma$ or $Z\gamma$), with the Yukawa couplings of the model. For the Higgs boson the dedicated library should therefore be preferred.}
Both codes run on the \texttt{loop\_qcd\_qed\_sm} model with its default parameters: $\alpha(m_Z)$ scheme, $m_t=173.3\,\mathrm{GeV}$, $m_H=125\,\mathrm{GeV}$ and $\alpha_s(m_Z)=0.118$.
The widths of \mg{} agree with those of \texttt{SMWidth} within the statistical uncertainty of the fixed-order runs.
Adding the electroweak corrections to the \acr{QCD} ones lowers the widths of the $W$ and $Z$ bosons by $3.4$ and $3.5\%$ and that of the top quark by $1.5\%$.
For the top quark, the table uses \texttt{SMWidth} without the finite width of the $W$ boson, $1.3918\,\mathrm{GeV}$; its default result, which includes it, is $1.3673\,\mathrm{GeV}$. This is a three-body effect, which the two-body decays do not contain, although at $1.8\%$ it exceeds the electroweak correction.

\begin{table}[t]
  \centering
  \small
  \begin{tabular}{l?c?l?cc?c}
    \toprule
    & \acr{LO} & \acr{NLO} & \texttt{SMWidth} & \mg{} & ratio \\
    \midrule
    \multirow{3}{*}{$\Gamma_t$} & \multirow{3}{*}{1.5462} & \acr{QCD} & 1.4136 & $1.4130\pm0.0020$ & $0.9996\pm0.0014$ \\
    & & \acr{EW} & 1.5245 & $1.5260\pm0.0034$ & $1.0010\pm0.0022$ \\
    & & \acr{QCD}+\acr{EW} & 1.3918 & $1.3900\pm0.0021$ & $0.9987\pm0.0015$ \\
    \midrule
    \multirow{3}{*}{$\Gamma_W$} & \multirow{3}{*}{2.1049} & \acr{QCD} & 2.1586 & $2.1576\pm0.0022$ & $0.9995\pm0.0010$ \\
    & & \acr{EW} & 2.0309 & $2.0307\pm0.0021$ & $0.9999\pm0.0010$ \\
    & & \acr{QCD}+\acr{EW} & 2.0847 & $2.0839\pm0.0024$ & $0.9996\pm0.0012$ \\
    \midrule
    \multirow{3}{*}{$\Gamma_Z$} & \multirow{3}{*}{2.5138} & \acr{QCD} & 2.5793 & $2.5783\pm0.0020$ & $0.9996\pm0.0008$ \\
    & & \acr{EW} & 2.4234 & $2.4232\pm0.0017$ & $0.9999\pm0.0007$ \\
    & & \acr{QCD}+\acr{EW} & 2.4888 & $2.4878\pm0.0019$ & $0.9996\pm0.0008$ \\
    \bottomrule
  \end{tabular}
  \caption{Total widths, in GeV, of the top quark and of the $W$ and $Z$ bosons in the \acr{SM} at \acr{LO} and at \acr{NLO} in \acr{QCD}, in the \acr{EW} theory and in both, with the dedicated library \texttt{SMWidth} and with \mg{} at fixed order (statistical uncertainty of the runs); the ratios are $\mg{}/\texttt{SMWidth}$.
  \label{tab_bsm_width_nlo}}
\end{table}

\subsubsection{Running couplings and running parameters}
\label{subsection_bsm_running}

In addition to the running of the strong coupling, which is solved from the \acr{QCD} $\beta$ function,
\mg{} (like \mgamc) has a second, more general, mechanism for the running of the model parameters
themselves, where the running information is encoded within the \acr{UFO} model~\cite{Darme:2023jdn}. The typical application is the \acr{SMEFT}, where the
Wilson coefficients $C_i$ mix under the renormalisation
group~\cite{Jenkins:2013zja,Jenkins:2013wua,Alonso:2013hga}. In the convention
of the \acr{UFO} format~\cite{Darme:2023jdn},
\begin{equation}
  \frac{\mathrm{d}C_i}{\mathrm{d}\ln\mu} = \gamma_{ij}\,C_j\,,
  \label{eq_bsm_running_rge}
\end{equation}
where the anomalous-dimension matrix $\gamma_{ij}$ is provided by the model
and depends on the strong coupling. \mg{} solves
\cref{eq_bsm_running_rge} at leading-logarithmic accuracy, i.e.\ with the
one-loop anomalous dimensions, which resums all the terms
$\left(\alpha_s\ln\mu/\mu_0\right)^n$ but not the subleading
$\alpha_s\left(\alpha_s\ln\mu/\mu_0\right)^n$ ones. The anomalous-dimension
matrix declared by the model is the sum of a term linear in the strong coupling
$g_s$ and of a term proportional to $\alpha_s=g_s^2/4\pi$,
\begin{equation}
  \gamma_{ij}(\mu) = g_s(\mu)\,\gamma^{(g)}_{ij}
  + \alpha_s(\mu)\,\gamma^{(\alpha)}_{ij}\,,
  \label{eq_bsm_running_gamma}
\end{equation}
with constant coefficient matrices $\gamma^{(g)}$ and $\gamma^{(\alpha)}$, which may
contain other couplings evaluated at $\mu_0$ (the top Yukawa coupling in the
\texttt{SMEFT@NLO} example below). No other form is supported. In particular, the mixing induced by the Yukawa and electroweak couplings alone is not included, although for top-quark operators it can be of comparable size~\cite{Jenkins:2013wua,Alonso:2013hga,DiNoi:2023onw}.
The parameters
are evolved from the scale $\mu_0$ at which they are given in the param-card
to the scale $\mu$ of the event, which is either fixed or follows the
dynamical scale choice of the run card, and the evolution is performed event
by event in the generated code. Running to a fixed scale is equivalent to providing the coefficients at that scale without any running. Dedicated external codes performing such running are available~\cite{Celis:2017hod,Aebischer:2018bkb}.

In addition to the \acr{LO} running already available in \mgamc{}, \mg{} extends this evolution to \acr{NLO} \acr{QCD} computations. The one-loop counterterms of \texttt{SMEFT@NLO}~\cite{Degrande:2020evl} (see also ref.~\cite{Ventura:2026wlk} for their derivation without flavour assumptions) are written for coefficients defined at an \acr{EFT} scale $\mu$ that is independent of the renormalisation scale $\muR$ of the \acr{SM} couplings: the finite part of the counterterm, proportional to $\gamma_{ij}C_j\ln(\mu^2/\muR^2)$, converts the $\overline{\rm MS}$ coefficients between the two scales.
Three choices of the scale $\mu$ are compared, as in the \acr{LO} study of ref.~\cite{Aoude:2022aro}: ignoring the running, $\mu=\mu_0$; running once to a fixed scale typical of the process, $\mu=m_t$; and running event by event to a dynamical scale, $\mu=\HT/2$. The scale $\mu$ is independent of the renormalisation and factorisation scales, which are set to $\HT/2$ in the three cases for this comparison. The coefficients are evolved separately for the kinematics of the Born, of the real emission and of the virtual contribution.

We illustrate the running at \acr{NLO} with top-quark pair production, $pp\to t\bar t$ at $13\,\mathrm{TeV}$, and two four-fermion operators whose running was studied at \acr{LO} in ref.~\cite{Aoude:2022aro}: the colour-octet operator $c_{tq}^{(8)}$ and the colour-singlet operator $c_{Qu}^{(1)}$. Each is set to one at $\mu_0=\Lambda=2\,\mathrm{TeV}$ with the others vanishing, with $\muR=\muF=\HT/2$ and the \nnpdf{}4.0 \acr{NLO} parton densities at both orders.\footnote{The processes are generated with \code{generate p p > t t\textasciitilde{} QED=0 NP\textasciicircum{}2<=4 [QCD]} for the interference with the \acr{QCD} amplitude, and with \code{generate p p > t t\textasciitilde{} QED\textasciicircum{}2<=2 NP\textasciicircum{}2<=2 [QCD]} for the interference with the \acr{EW} amplitude, from \texttt{SMEFT@NLO} with its \texttt{running.py} restricted to the four-fermion coefficients. The interference alone is integrated by selecting its squared coupling orders with the entry \texttt{SelectedCouplingOrders} of \texttt{FKS\_params.dat}, which prevents its integration from being dominated by the much larger \acr{SM} contribution. The top-quark mass is $172.5\,\mathrm{GeV}$, equal to the fixed scale.}
The interference with the \acr{QCD} amplitude is computed at \acr{NLO} and the one with the \acr{EW} amplitude at \acr{LO}; the \acr{LO} results contain both.

\begin{figure}[htbp]
  \centering
  \begin{subfigure}{0.45\textwidth}
    \centering
    \includegraphics[width=\textwidth]{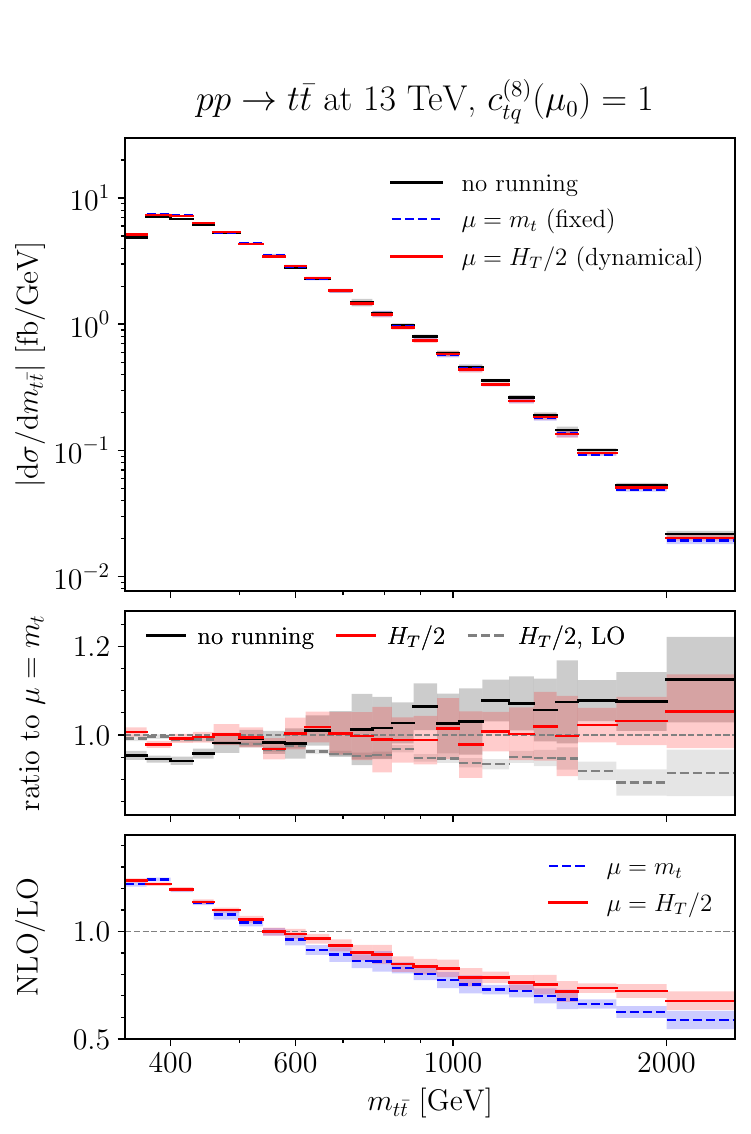}
    \caption{$c_{tq}^{(8)}$}
    \label{fig_bsm_running_nlo_ctq8}
  \end{subfigure}
  \hfill
  \begin{subfigure}{0.45\textwidth}
    \centering
    \includegraphics[width=\textwidth]{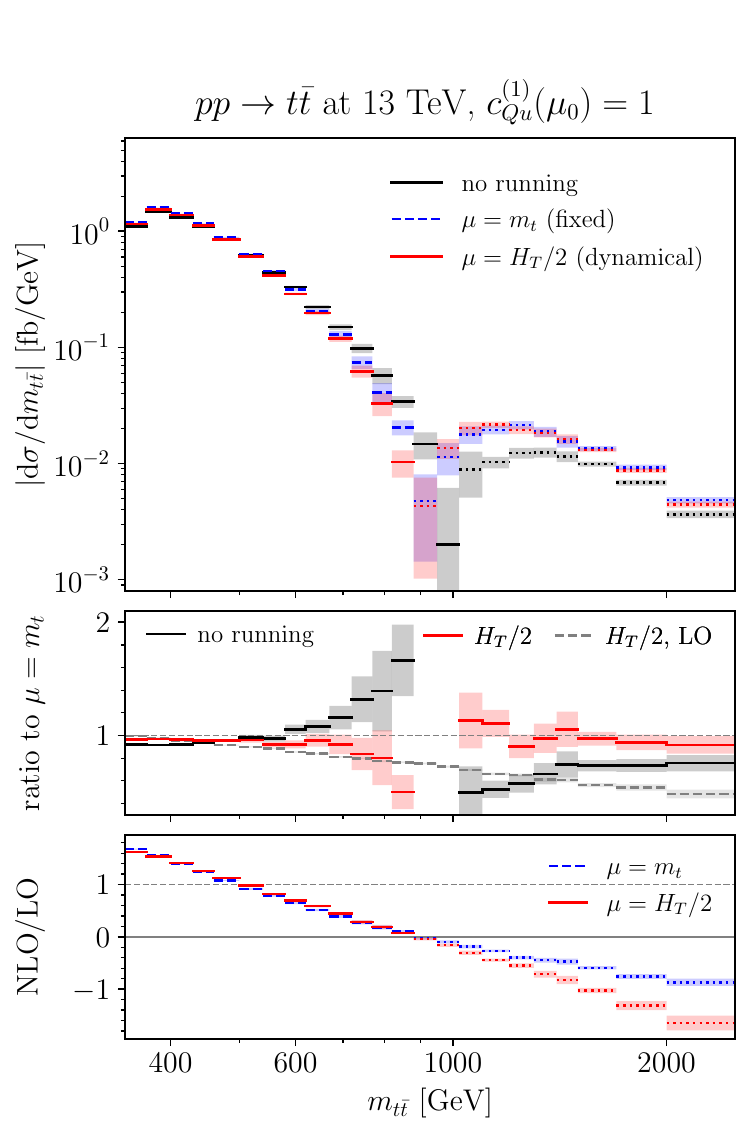}
    \caption{$c_{Qu}^{(1)}$}
    \label{fig_bsm_running_nlo_cQu1}
  \end{subfigure}
  \caption{Linear (interference) \acr{SMEFT} contribution to the invariant mass of the top-quark pair in $pp\to t\bar t$ at $13\,\mathrm{TeV}$, for $c_{tq}^{(8)}$ (a) and $c_{Qu}^{(1)}$ (b) equal to one at $\mu_0=\Lambda=2\,\mathrm{TeV}$, without running (black), with running to the fixed scale $\mu=m_t$ (dashed blue) and with running event by event to the dynamical scale $\mu=\HT/2$ (red), at \acr{NLO} \acr{QCD} for the interference with the \acr{QCD} amplitude and \acr{LO} for the interference with the \acr{EW} amplitude; $\muR=\muF=\HT/2$, \nnpdf{}4.0 \acr{NLO}, bands: Monte Carlo uncertainty. Upper panels: absolute value of the interference, dotted where it is negative. Middle panels: ratio to the fixed scale of the result without running at \acr{NLO} (black) and of the dynamical scale at \acr{NLO} (red) and at \acr{LO} (dashed grey); the bins where the Monte Carlo uncertainty of the denominator exceeds $25\%$, around the change of sign in (b), are not shown. Lower panels: \acr{NLO} over \acr{LO} for the fixed (dashed blue) and the dynamical (red) scale, dotted where it is negative.}
  \label{fig_bsm_running_nlo}
\end{figure}

\Cref{fig_bsm_running_nlo} shows the resulting distributions in the invariant mass of the top-quark pair.
The upper panels compare the three choices of the scale $\mu$ at \acr{NLO}. The middle panels show the ratios to the fixed scale, of the result without running at \acr{NLO} and of the dynamical scale at \acr{LO} and at \acr{NLO}, which measure how much the choice of $\mu$ matters at each order, and the lower panels show the ratio of \acr{NLO} to \acr{LO} for the two scales with running.
At \acr{LO} the ratio of the dynamical to the fixed scale decreases with the invariant mass, since the dynamical scale follows the hard scale of the event and stops the evolution earlier than $\mu=m_t$ in the hard events. The decrease is mild for the colour octet and reaches one half for the colour singlet. The singlet does not interfere with the \acr{QCD} amplitude at \acr{LO} and acquires this interference only through its mixing into colour octets, so that it rests entirely on the running.
At \acr{NLO} the dependence on $\mu$ is strongly reduced: the total rates of the three choices agree within $1.5\%$ for the octet and $5\%$ for the singlet, against $15\%$ and a factor four at \acr{LO}. This is expected, since the one-loop amplitude contains the same mixing explicitly, with the logarithm evaluated at the hard scale of each event, so that the choice of $\mu$ enters only beyond the order of the computation. Differences of that order remain in the shape. Without running, the octet lies $5\%$ below the other two at threshold and, beyond $1.1\,\mathrm{TeV}$, $8\%$ above the fixed scale and $6\%$ above the dynamical one. For the singlet, the dynamical scale lies $3$ to $5\%$ below the fixed one up to $500\,\mathrm{GeV}$, while the result without running lies $8\%$ below the fixed one at threshold and is $30\%$ smaller in absolute value beyond $1.1\,\mathrm{TeV}$. Without running, the change of sign of the singlet interference also moves from $0.9$ to $1\,\mathrm{TeV}$.
The \acr{LO} computation with running reproduces the \acr{NLO} rate of the octet within $2\%$ but not its shape (\acr{NLO} over \acr{LO} falls from $1.2$ at threshold to $0.6$ for $\mu=m_t$ and $0.7$ for $\mu=\HT/2$ at $2\,\mathrm{TeV}$). It fails for the singlet, where the finite one-loop terms are as large as the logarithm: its rate exceeds the \acr{NLO} one by $20$ to $35\%$ and it shows no change of sign.
The singlet result is of mixed order: the \acr{EW}-induced interference, kept at \acr{LO} since its \acr{QCD} corrections are not available, is $35\%$ of its rate ($0.3\%$ for the octet). Resumming the logarithms at next-to-leading-logarithmic accuracy, with the two-loop anomalous dimensions, is planned for a later release.

%% file: sub_quarkonia.tex
\subsection{Quarkonia and leptonia}
\label{subsection_quarkonia}
\contributors{Luca Maxia, Hua-Sheng Shao, Lukas Simon}

Quarkonia and leptonia, the bound states of a heavy quark--antiquark or
lepton--antilepton pair, are among the simplest composite systems of particle
physics.
The phenomenology of quarkonium production is reviewed in ref.~\cite{Lansberg:2019adr}.
Automated event generators for their production have nevertheless remained scarce, \madonia{}~\cite{Artoisenet:2007qm} and
\helaconia{}~\cite{Shao:2012iz,Shao:2015vga} being the most representative,
both restricted to tree level.
\mg{} inherits the \texttt{MadSONS}
module (MadGraph Simulations Of NRQFT States, with NRQFT standing for
non-relativistic quantum field theory) developed in \mgamc{} in refs.~\cite{ColpaniSerri:2025vdz,Maxia:2026ved}.
\texttt{MadSONS}
automates the tree-level generation of quarkonium and leptonium
production in the \acr{NRQCD}~\cite{Bodwin:1994jh} and
\acr{NRQED}~\cite{Caswell:1985ui} factorisation frameworks. It covers S- and P-wave states, including their dominant colour-singlet and colour-octet Fock-state components in the non-relativistic velocity expansion~\cite{Bodwin:1994jh}.
Bound states are introduced in \mg{} through dedicated \acr{UFO} models, such as the \texttt{sm\_onia} model derived from \texttt{sm}. The
bound-state matrix elements are built from those of heavy-pair
production by covariant projection onto colour, spin, orbital and total
angular
momentum~\cite{Kuhn:1979bb,Guberina:1980dc,Berger:1980ni,Petrelli:1997ge,Maltoni:1997pt}.
For P-wave states, the derivative with respect to the relative momentum
of the constituents is computed by forward-mode automatic
differentiation with dual numbers~\cite{Clifford:1871}.
The module also accounts for physical mass effects through
momentum-reshuffling routines, which map the phase-space momenta onto
the parton-level momenta used to evaluate the matrix elements. This improves the description near threshold and ensures that each quarkonium state is assigned its physical mass, even when multiple states share the same constituents. It also makes it possible to assign a heavier mass to the colour-octet states and to generate them together with the colour-singlet ones in a single run, which simplifies the interface with general-purpose event generators such as \pythia{}8.
Bound-state processes are generated with the
\fortran{} matrix elements of the \madevent{} and standalone outputs,
at \acr{LO} and for final-state bound states only. Since the momenta of
the constituents of a bound state are not independent, the
single-diagram-enhanced channels of \cref{section_lo_generation} are
replaced by a sampling in $s$-channel variables~\cite{Byckling:1971vca}.
\madmatrix{}, \pyamplicol{} and \madspace{} do not support bound states yet.

\paragraph{Illustration}
Ref.~\cite{Maxia:2026ved} applied the \texttt{MadSONS} framework to $pp\to J/\psi+\psi(2S)$ production at the \acr{LHC}, considering all \acr{LO} \acr{SPS} contributions, which include the direct channel and the $J/\psi$ feed-down from $\psi(2S)$ and $\chi_{cJ}$ ($J=0,1,2$) decays.
The analogous comparison is presented here, for the first time in \acr{NRQCD} within the \mgplain{} framework, for di-$J/\psi$ production, as measured by LHCb in $13\,\mathrm{TeV}$ proton--proton collisions~\cite{LHCb:2023ybt}.
The setup is that of appendix~A of ref.~\cite{Maxia:2026ved}, which corresponds to the default options of the \texttt{sm\_onia} model with the \texttt{c\_mass} restriction. It uses the \nnpdf{}4.0 \acr{NLO} parton densities with four active flavours (\texttt{NNPDF40\_nlo\_nf\_4\_pdfas})~\cite{NNPDF:2021njg} and the central scales $\muR=\muF=\HT/2$, varied with the seven-point prescription.
Accordingly, the phase space is generated with the physical colour-singlet quarkonium masses of the Particle Data Group~\cite{ParticleDataGroup:2026mpi}, while the colour-octet states are taken to be $200\,\mathrm{MeV}$ heavier than their colour-singlet counterparts, following the \pythia{} convention. Short-distance amplitudes are evaluated with the charm-quark mass $m_c=1.55\,\mathrm{GeV}$ by means of the momentum reshuffling, with the option \texttt{mom\_resh\_type=1}.
The \acrpl{LDME} are those listed in table~13 of ref.~\cite{Maxia:2026ved}, which are based on refs.~\cite{Buchmuller:1980su,Eichten:1995ch,Han:2014jya}.
While \mg{} generates all parton-level events, \pythia{}8.315~\cite{Bierlich:2022pfr} simulates the \acr{PS}, the hadronisation, the multi-parton interactions and the feed-down to $J/\psi$ from $\psi(2S)$ and $\chi_{cJ}$ decays. Primordial-$k_T$ smearing is switched off.
The fiducial cuts reported by the LHCb collaboration, $p_T(J/\psi)<14\,\mathrm{GeV}$ and $2<y(J/\psi)<4.5$ for each meson, are applied after the shower.
The predictions contain only the \acr{SPS} contribution and are therefore compared with the \acr{SPS} component extracted by LHCb.
The loop-induced and colour-octet \acr{SPS} contributions to this process are studied in ref.~\cite{Lansberg:2019fgm}.

\begin{figure}[t]
    \centering
    \begin{subfigure}{0.31\textwidth}
        \centering
        \includegraphics[width=\textwidth]{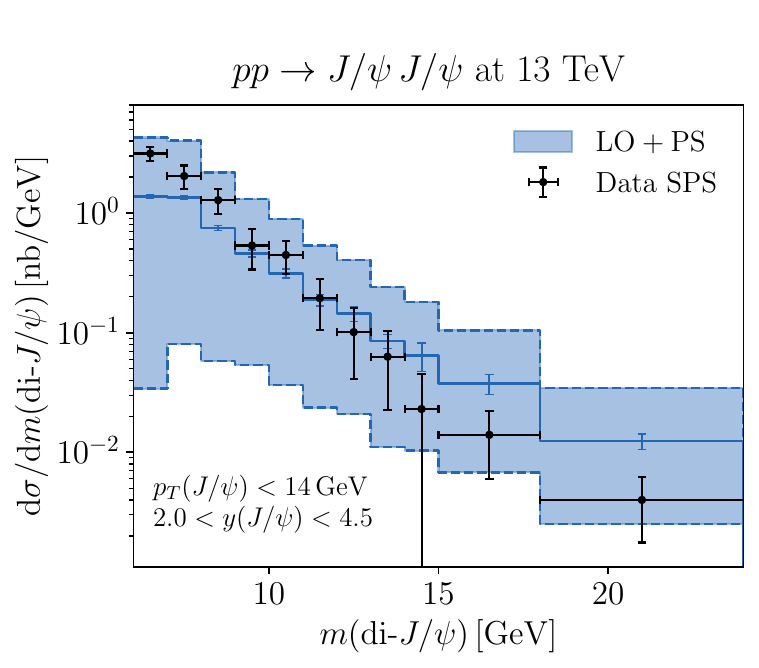}
        \caption{}
        \label{fig_quarkonia_JpsiJpsi-mQQ}
    \end{subfigure}
    \hfill
    \begin{subfigure}{0.31\textwidth}
        \centering
        \includegraphics[width=\textwidth]{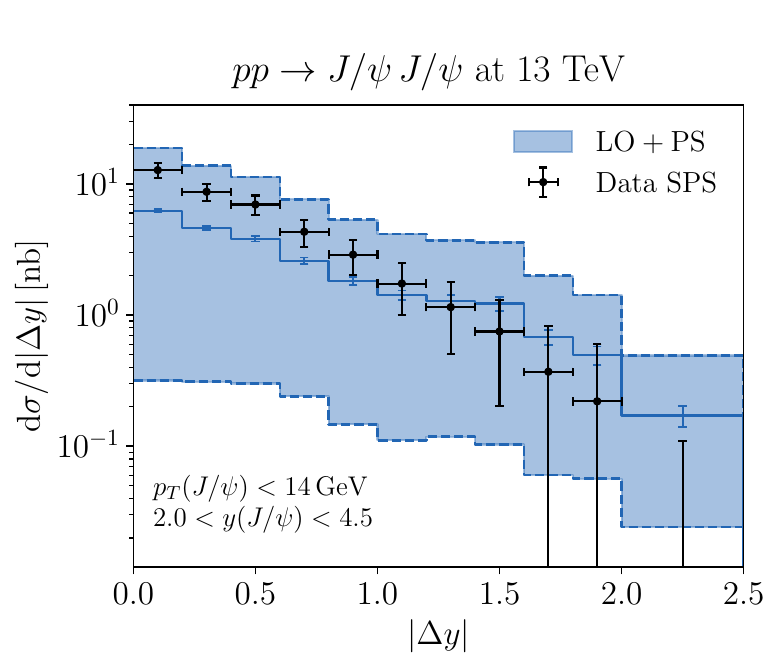}
        \caption{}
        \label{fig_quarkonia_JpsiJpsi-Deltarap}
    \end{subfigure}
    \hfill
    \begin{subfigure}{0.31\textwidth}
        \centering
        \includegraphics[width=\textwidth]{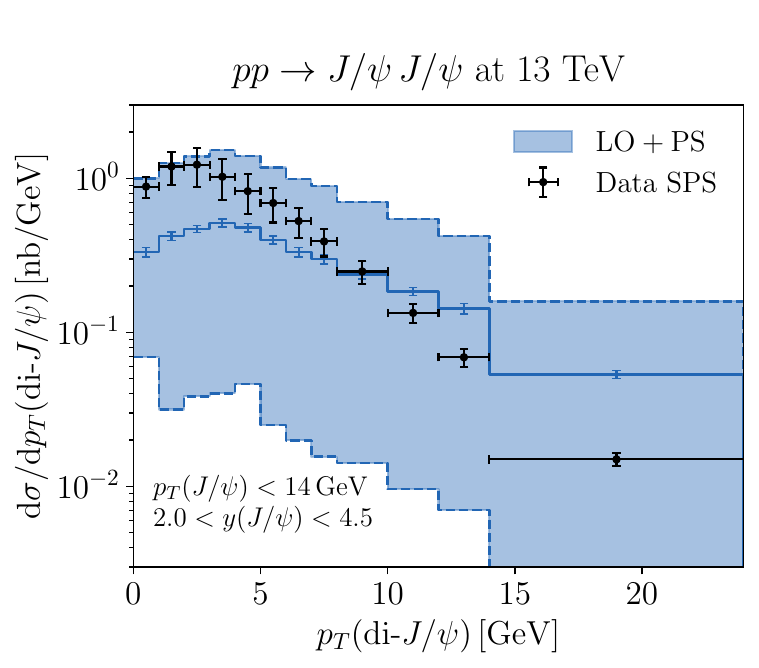}
        \caption{}
        \label{fig_quarkonia_JpsiJpsi-ptQQ}
    \end{subfigure}
    \\
    \begin{subfigure}{0.31\textwidth}
        \centering
        \includegraphics[width=\textwidth]{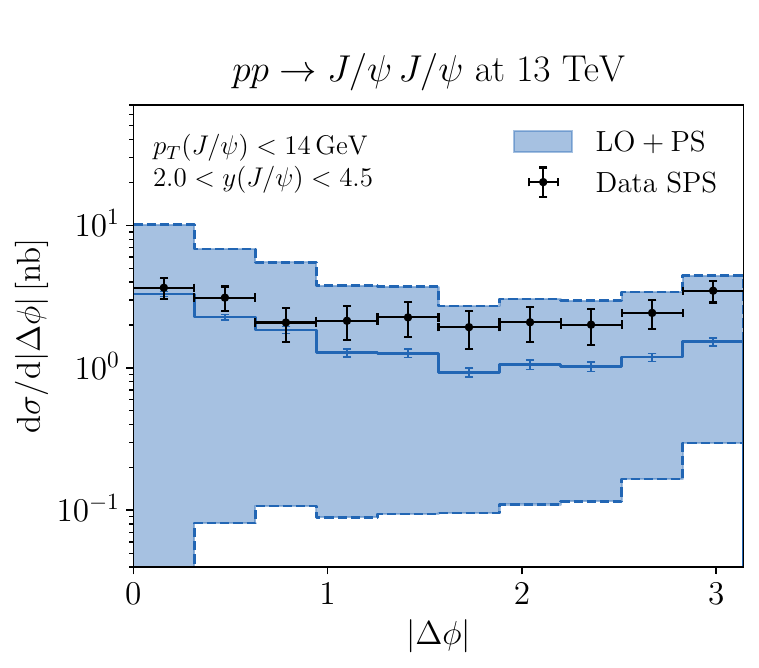}
        \caption{}
        \label{fig_quarkonia_JpsiJpsi-phiQQ}
    \end{subfigure}
    \hfill
    \begin{subfigure}{0.31\textwidth}
        \centering
        \includegraphics[width=\textwidth]{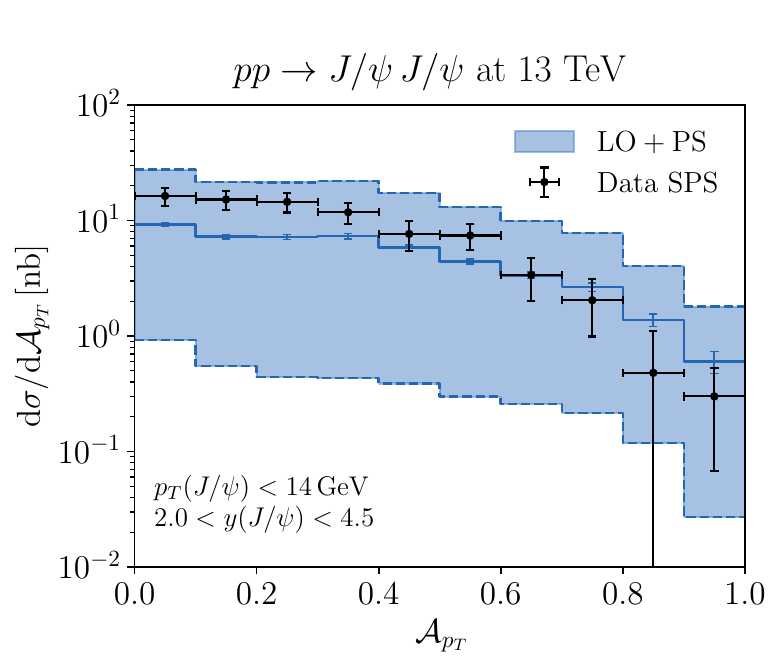}
        \caption{}
        \label{fig_quarkonia_JpsiJpsi-Apt}
    \end{subfigure}
    \hfill
    \begin{subfigure}{0.31\textwidth}
        \centering
        \includegraphics[width=\textwidth]{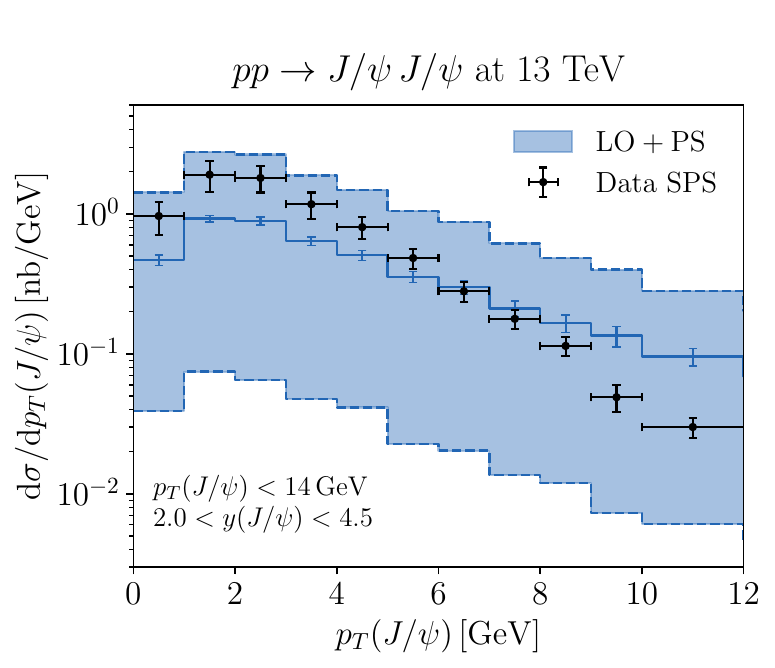}
        \caption{}
        \label{fig_quarkonia_JpsiJpsi-average-pt}
    \end{subfigure}
    \caption{Differential cross sections for di-$J/\psi$ production at the \acr{LHC}, \acr{SPS} contribution at \acr{LO}+\acr{PS} with \mg{} and \pythia{}8 against the \acr{SPS} extraction of LHCb~\cite{LHCb:2023ybt}, as a function of (a) the invariant mass, (b) the absolute rapidity difference, (c) the transverse momentum and (d) the absolute azimuthal-angle difference of the pair, (e) the transverse-momentum asymmetry ${\cal A}_{p_T}$ and (f) the transverse momentum of the individual mesons, averaged over the two mesons of each event. Fiducial cuts as indicated in the panels.}
    \label{fig_quarkonia_JpsiJpsi-distributions}
\end{figure}

\begin{figure}[t]
    \centering
    \begin{subfigure}{0.31\textwidth}
        \centering
        \includegraphics[width=\textwidth]{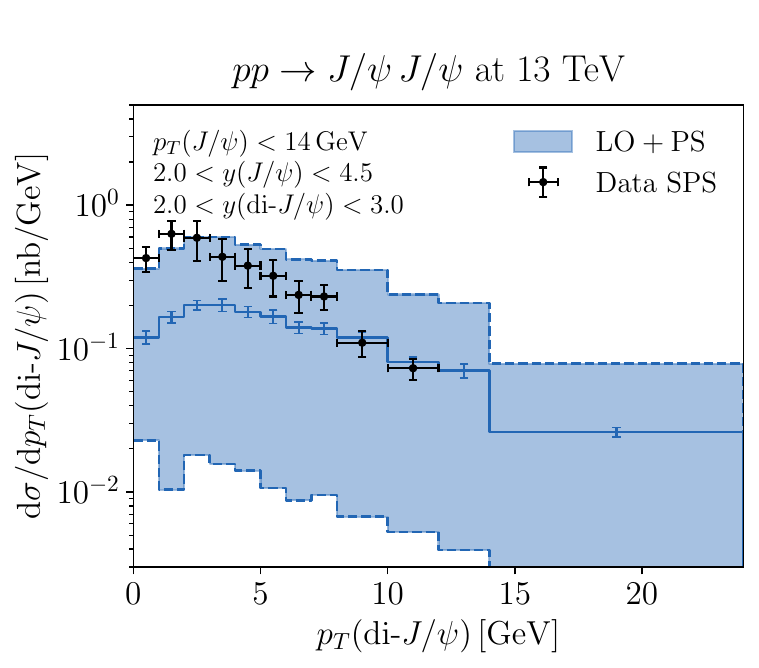}
        \caption{}
        \label{fig_quarkonia_JpsiJpsi-ptdecomp-yinv-2.0-3.0}
    \end{subfigure}
    \hfill
    \begin{subfigure}{0.31\textwidth}
        \centering
        \includegraphics[width=\textwidth]{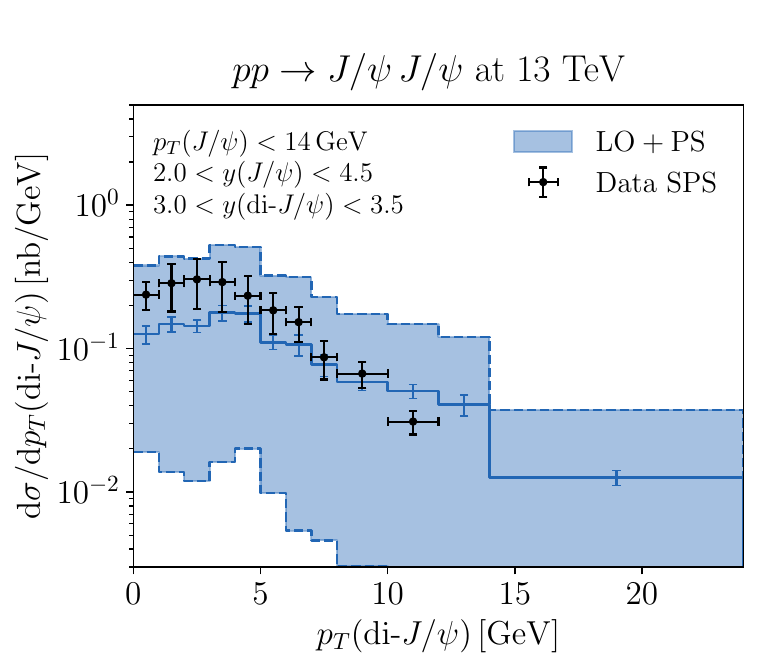}
        \caption{}
        \label{fig_quarkonia_JpsiJpsi-ptdecomp-yinv-3.0-3.5}
    \end{subfigure}
    \hfill
    \begin{subfigure}{0.31\textwidth}
        \centering
        \includegraphics[width=\textwidth]{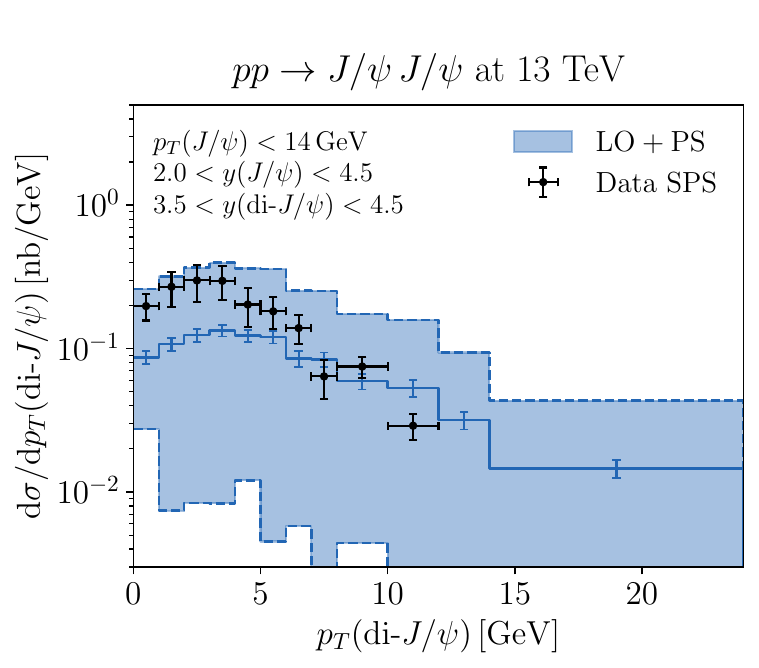}
        \caption{}
        \label{fig_quarkonia_JpsiJpsi-ptdecomp-yinv-3.5-4.5}
    \end{subfigure}
    \\
    \begin{subfigure}{0.31\textwidth}
        \centering
        \includegraphics[width=\textwidth]{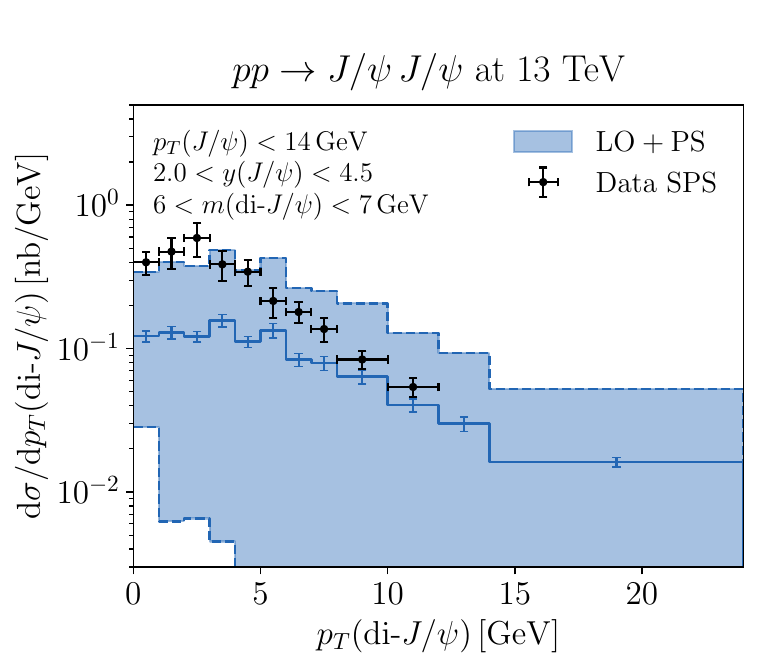}
        \caption{}
        \label{fig_quarkonia_JpsiJpsi-ptdecomp-minv-6-7}
    \end{subfigure}
    \hfill
    \begin{subfigure}{0.31\textwidth}
        \centering
        \includegraphics[width=\textwidth]{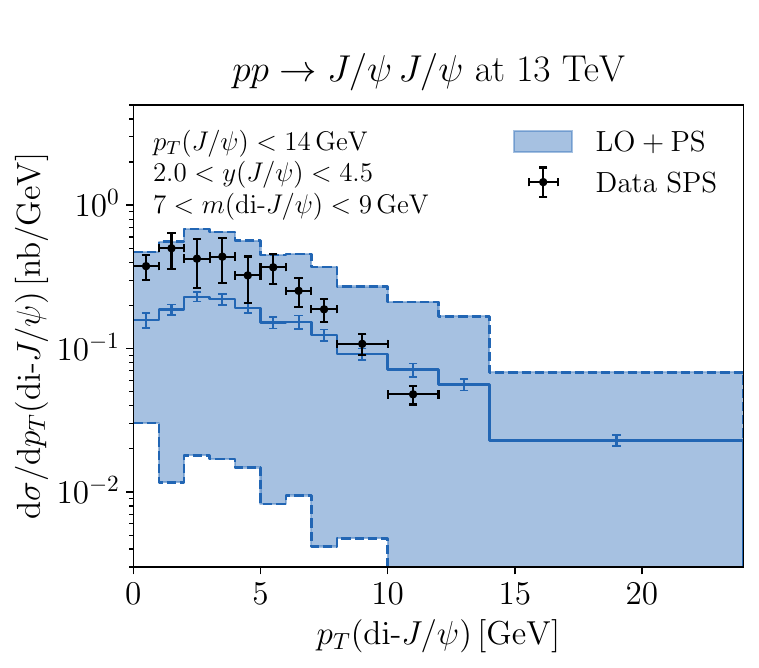}
        \caption{}
        \label{fig_quarkonia_JpsiJpsi-ptdecomp-minv-7-9}
    \end{subfigure}
    \hfill
    \begin{subfigure}{0.31\textwidth}
        \centering
        \includegraphics[width=\textwidth]{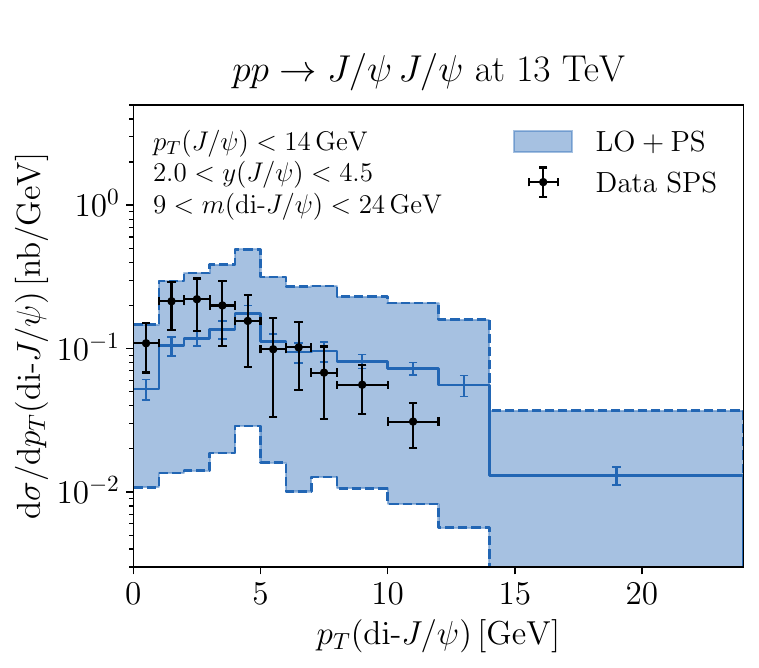}
        \caption{}
        \label{fig_quarkonia_JpsiJpsi-ptdecomp-minv-9-24}
    \end{subfigure}
    \caption{Differential cross sections for di-$J/\psi$ production at the \acr{LHC} as a function of the pair transverse momentum in the (a)--(c) rapidity and (d)--(f) invariant-mass regions of the pair indicated in the panels, \acr{SPS} contribution at \acr{LO}+\acr{PS} with \mg{} and \pythia{}8 against the \acr{SPS} extraction of LHCb~\cite{LHCb:2023ybt}.}
    \label{fig_quarkonia_JpsiJpsi-pt-decomp}
\end{figure}

The fiducial cross sections,
\begin{equation}
  \sigma^{\rm LHCb~SPS}_{{\rm di\mbox{-}}J/\psi}
  = 7.9 \pm 1.2\,({\rm stat}) \pm 1.1\,({\rm syst})\,\mathrm{nb}\,,
  \qquad
  \sigma^{\rm LO+PS~SPS}_{{\rm di\mbox{-}}J/\psi}
  = 4.93^{+9.69}_{-4.56}\,({\rm scale})\,\mathrm{nb}\,,
  \label{eq_quarkonia_xsec}
\end{equation}
are compatible within the uncertainties, the central value lying $38\%$ below the data.
The large scale uncertainty associated with the \acr{LO} prediction ($+197\%$ and $-92\%$) points to sizeable \acr{NLO} corrections.
\Cref{fig_quarkonia_JpsiJpsi-distributions} compares six differential distributions: the invariant mass, absolute rapidity difference, transverse momentum and absolute azimuthal-angle difference of the pair, the transverse-momentum asymmetry ${\cal A}_{p_T}=|p_T(J/\psi_1)-p_T(J/\psi_2)|/[p_T(J/\psi_1)+p_T(J/\psi_2)]$ and the transverse momentum of the individual mesons, $p_T(J/\psi)$.
The latter is defined as the average of the $p_T(J/\psi_1)$ and $p_T(J/\psi_2)$ distributions, where in each event the labels $J/\psi_1$ and $J/\psi_2$ are assigned to the two mesons at random.
All six measured distributions are compatible with the \acr{LO}+\acr{PS} prediction within its very large scale uncertainty, shown as the blue band.
For some observables, in particular $p_T(J/\psi)$ and $p_T(\text{di-}J/\psi)$, the predicted shapes do not reproduce the data, with the simulated spectra found harder than the measured ones. The discrepancy is attributed mainly to initial-state radiation, since suppressing hard initial-state emissions improves the agreement. Nevertheless, the \pythia{} settings used here provide a reasonable overall description of the data and are suited to the illustrative purpose of this section, so no further tuning is performed. Ultimately, a full \acr{NLO} computation would be needed to establish whether \acr{NRQCD} correctly describes these transverse-momentum distributions.
The real-emission contributions of order $\alpha_s^5$ are known to dominate at large transverse momentum of the pair~\cite{Lansberg:2013qka,Lansberg:2014swa}, and a complete \acr{NLO} study, based on \mgamc{}, exists in the colour-evaporation model~\cite{Lansberg:2020rft}.
The same conclusion holds for the slices of the double-differential cross section in the pair transverse momentum and the pair rapidity or invariant mass of \cref{fig_quarkonia_JpsiJpsi-pt-decomp}.

%% file: sub_loop.tex
\subsection{Loop computations}
\label{subsection_loop}
\contributors{Valentin Hirschi, Hua-Sheng Shao}

One-loop amplitudes enter collider predictions both as virtual corrections to
processes with a tree-level contribution and as the leading contribution to
loop-induced reactions.
These two
applications place different demands on the amplitude generator: an \acr{NLO}
calculation needs the interference with a Born amplitude, whereas a loop-induced
calculation requires the square of the full one-loop amplitude. Since the
previous \mgamc\ publication~\cite{Alwall:2014hca}, developments in \madloop\ have
extended the available reduction methods, enabled automated loop-induced event
generation, improved numerical reliability, and given access to the colour-
and helicity-resolved loop amplitudes. We summarise these developments, which all build on
the polynomial representation of the loop numerators introduced by
\openloops~\cite{Cascioli:2011va}.

\paragraph{Polynomial numerators and reduction}
For fixed external momenta and helicities, the four-dimensional numerator of a
loop diagram is a polynomial in the loop momentum $q$. It can be written as
\begin{equation}
  N(q)=\sum_{r=0}^{R} C_{\mu_1\ldots\mu_r}\,
  q^{\mu_1}\cdots q^{\mu_r}\,,
  \qquad C_{\mu_1\ldots\mu_r}=C_{(\mu_1\ldots\mu_r)}\,,
  \label{eq_loop_polynomial}
\end{equation}
where $R$ is the maximum rank and the parentheses denote the symmetrisation of
the Lorentz indices: since the components of $q$ commute, only the symmetric
part of each coefficient tensor contributes, and a homogeneous polynomial of
rank $r$ has $\binom{r+3}{3}$ independent coefficients rather than $4^r$.
\madloop\ constructs these coefficients recursively from the wavefunctions and
vertices generated by \aloha{}, which tracks the loop momentum parametrically.
Everything that does not depend on the
loop momentum, in particular the external wavefunctions and their helicities, is thus
computed once per phase-space point and stored in the coefficients, which then
serve the two reduction methods in different ways. \acr{TIR} contracts them
with tensor integrals that depend only on the propagator momenta and masses.
Integrand reduction in the \acr{OPP} style~\cite{Ossola:2006us} determines
the coefficients of a basis of scalar integrals from the values of the
numerator on multiple cuts of the loop propagators, i.e.\ from many
evaluations of \cref{eq_loop_polynomial} at different loop momenta, each a
fast contraction of the stored coefficients with powers of $q$.

The representation in \cref{eq_loop_polynomial} describes the
four-dimensional numerator, rather than the complete dimensionally regulated
amplitude. The latter also requires the rational terms associated with the
extra-dimensional numerator components, conventionally denoted by $R_2$~\cite{Ossola:2008xq,Draggiotis:2009yb,Garzelli:2009is,Garzelli:2010qm,Shao:2011tg,Shao:2012ja,Page:2013xla,Chen:2019fhs}, and
the \acr{UV} counterterms, both of which the model has to provide in its \acr{UFO}~\cite{Darme:2023jdn}.
The other rational terms, $R_1$, which stem from the dimensional dependence of the loop denominators, are generated by the reduction itself~\cite{Ossola:2008xq}.

In addition to the original \acr{OPP} implementation in \cuttools~\cite{Ossola:2007ax} and to the \acr{TIR} library \iregi~\cite{Alwall:2014hca}, which supports raised propagator powers, \madloop\ is interfaced with the following reduction tools, the last two of which are new in \mg{}:
\begin{itemize}
  \item{
          \collier~\cite{Denner:2016kdg,Frixione:2019fxg} provides scalar and tensor one-loop
          integrals, including complex masses, together with dedicated treatments of
          numerically delicate kinematics.
        }
  \item{
          \ninja~\cite{Peraro:2014cba,Hirschi:2016mdz} offers a faster and more stable version of \acr{OPP}-style reduction.
        }
  \item{
          \ninjars{}~\cite{Hirschi:2026ninjars} is a native, vectorised \rust{} implementation of the \ninja{} algorithm, extended to numerator ranks exceeding the number of loop lines by two. It evaluates the one-loop master integrals with \oneloopmaster{}~\cite{Hirschi:2026oneloopmaster}, a \rust{} transcription of the \texttt{OneLOop} library~\cite{vanHameren:2010cp}, and supports generic number types.
        }
  \item{
          \tirust{}~\cite{Hirschi:2026tirust} is a \rust{} implementation of tensor-integral reduction which, like \iregi{}, supports raised propagator powers; it also relies on \oneloopmaster{} for the scalar integrals.
        }
\end{itemize}
The choice of reduction backends offered by \madloop{} is useful for validation and avoids resorting to high-precision arithmetic for problematic phase-space points.

\paragraph{Loop-induced amplitudes}
Automated cross-section calculations and event generation for loop-induced
processes were introduced in ref.~\cite{Hirschi:2015iia}. At \acr{NLO}, the linearity of the reduction allows one to contract the loop numerators with the complex-conjugate Born amplitude and to sum over colours and helicities before reducing groups of diagrams with compatible propagators. For a loop-induced contribution, there is no such Born
interference. The relative complex phases of the loop amplitudes must be
retained until their coherent square is formed. This makes reduction a more
prominent part of the computational cost and changes which optimisations are
most effective.

\acr{TIR} is particularly suited to this setting, and more generally whenever
the loop amplitudes are needed helicity by helicity rather than summed against
a Born amplitude. For a given set of propagators the tensor integrals are
independent of the external helicities, so that they are computed once and
contracted with the numerator coefficients of each helicity configuration,
whereas integrand reduction has to be repeated for every one of them. The gain
is largest when many helicities share the same integral families.
Ref.~\cite{Hirschi:2015iia} demonstrated this strategy with the \acr{TIR} libraries
available at the time, while the later \collier\ interface broadens the
choice, with the full mass dependence of the particles in the loop
retained.

For each helicity configuration, \madloop{} projects the loop amplitudes onto the colour basis of \cref{eq_matrix_elements_colourdecomposition}, so that these complex partial amplitudes play the role of the $\mathcal{A}_\sigma$ of \cref{eq_matrix_elements_coloursum}.
They can be kept for all helicity configurations, rather than squared and summed immediately, which gives access to two quantities beyond the squared amplitude.
The first is the spin-density matrix of a subset of the external particles, \cref{eq_polarization_density_colour}, in which the colour matrix is contracted between amplitudes with different helicities of the subset (\cref{subsubsection_polarization_density}). An application is demonstrated in \cref{subsection_quantum_info}.
The second is the colour- and spin-correlated loop-induced Born needed for the \acr{NLO} corrections to loop-induced processes (\cref{subsection_loop_induced}).
Since the density matrix requires the amplitudes for all the helicities of the subset, the caching of the tensor integrals across helicities described above is what keeps its cost under control.

\paragraph{Interference with tree-level amplitudes}
A loop-induced signal often has a tree-level background with the same
external particles. The two amplitudes then interfere, and the interference
can be as large as the signal itself. The classic example is a heavy scalar
$H'$ produced in gluon fusion and decaying to a top-quark pair: its amplitude
interferes with the \acr{QCD} amplitude of $gg\to t\bar t$ and turns the resonance
into a peak--dip structure~\cite{Gaemers:1984sj,Dicus:1994bm,Frederix:2007gi,Hespel:2016qaf}.
A new feature of \mg{} makes this computation straightforward: the user specifies the loop-induced process and the tree-level
process it interferes with, each with its own constraints, so that for
instance an $s$-channel requirement on the heavy scalar applies to the loop
amplitudes only.\footnote{For the example above,
  \texttt{generate g g > h > t t\textasciitilde{} [LIxtree=QCD] g g > t t\textasciitilde{}}, with the
  loop-induced process on the left of the bracket and the tree-level one on its
  right; without a right-hand process, the tree-level amplitudes with the same
  external particles are used.}
\madloop{} evaluates the tree amplitudes together with the loop ones and
returns their interference, $2\,\mathrm{Re}(\mathcal{M}_{\rm loop}\mathcal{M}_{\rm tree}^*)$,
together with the loop-squared and tree-squared terms. \madevent{} integrates
the interference into events with signed weights.

\begin{figure}[htbp]
  \centering
  \includegraphics[width=0.55\textwidth]{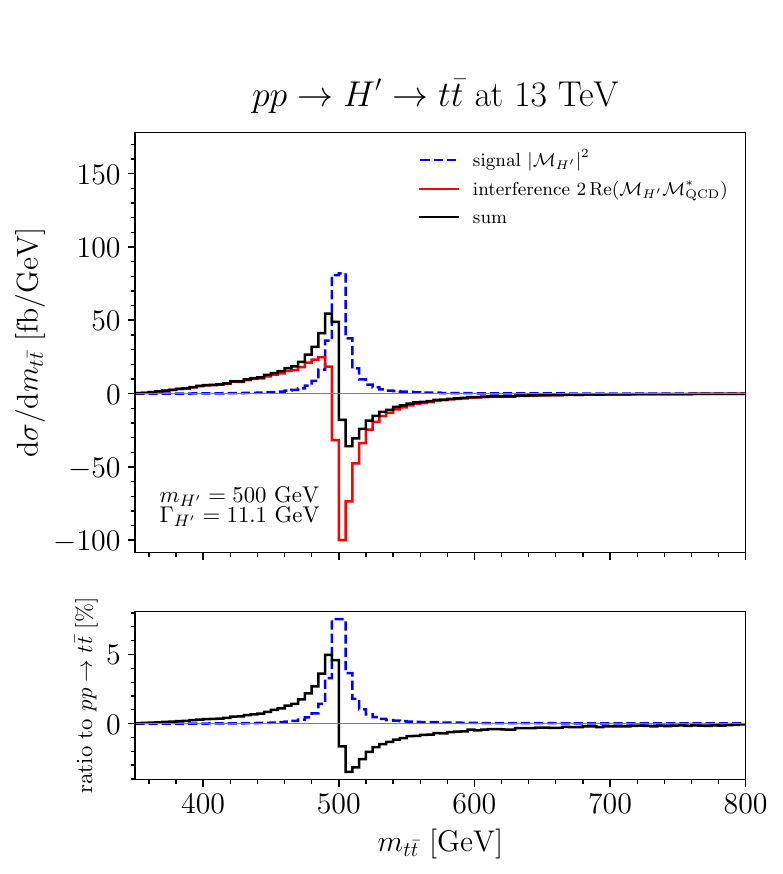}
  \caption{Invariant mass of the top-quark pair in $pp\to H'\to t\bar t$ at
    $13\,\mathrm{TeV}$ and \acr{LO}, for a scalar of mass $500\,\mathrm{GeV}$,
    with the setup given in the text.
    Upper panel: loop-induced
    signal $|\mathcal{M}_{H'}|^2$ (dashed), its interference with the \acr{QCD}
    amplitude of $gg\to t\bar t$ (red),
    and their sum (black), with bands for the statistical uncertainty. Lower
    panel: signal and sum relative to the \acr{LO} $pp\to t\bar t$ cross section
    (380\,pb).}
  \label{fig_loop_heavy_scalar}
\end{figure}

\Cref{fig_loop_heavy_scalar} shows the example above for
$m_{H'}=500\,\mathrm{GeV}$, at $13\,\mathrm{TeV}$ and \acr{LO}, with the
\nnpdf{}4.0 \acr{LO} parton densities and the renormalisation and
factorisation scales set to $\HT/2$. The scalar couples
only to top quarks, with the Yukawa coupling of the \acr{SM} Higgs boson, so
that its width is its \acr{LO} $t\bar t$ partial width,
$\Gamma_{H'}=11.1\,\mathrm{GeV}$. The
interference is positive below about $496\,\mathrm{GeV}$, slightly below
$m_{H'}$, and negative above. Integrated, it
amounts to $-0.97\,\mathrm{pb}$, against a signal cross section of $1.68\,\mathrm{pb}$
(statistical uncertainties of $0.1\%$ and $0.03\%$), so that it cancels more
than half of the resonant excess.
The sum of signal and interference shows a peak just below $m_{H'}$ and a dip
above it, of $+5.0\%$ and $-3.5\%$ of the $pp\to t\bar t$ cross section in
$5\,\mathrm{GeV}$ bins, whereas the signal alone would give a peak of $7.6\%$ at $m_{H'}$.

\paragraph{Integrand reduction with \ninjaall}
\ninjaall~\cite{Hirschi:2016mdz} implements reduction through
Laurent expansion~\cite{Mastrolia:2012bu,Peraro:2014cba}: on a multiple cut,
the numerator is expanded in a remaining free parameter of the cut solution.
Polynomial division by the uncut denominators then yields the terms from
which the required residue coefficients are extracted.
Contributions from higher-point residues are accounted for through corrections
at the coefficient level. This reduces the amount of numerical sampling and
subtraction needed in the reconstruction.

In the \madloop\ interface, these Laurent coefficients are obtained by
contracting the numerator coefficients of \cref{eq_loop_polynomial} with
projectors determined by the cut kinematics~\cite{Hirschi:2016mdz}, so that no
process-specific analytic expansion has to be supplied. The benchmark of
ref.~\cite{Hirschi:2016mdz} found gains in both speed and stability over the
integrand-reduction tools of the time, for \acr{QCD} and electroweak
corrections and for higher-rank effective interactions; the gain concerns the
reduction step, not the complete event generation.

\paragraph{Tensor-integral reduction with \tirust{}}
Like \iregi{}~\cite{Alwall:2014hca} and \collier{}~\cite{Denner:2016kdg}, \tirust{} implements tensor-integral
reduction~\cite{Passarino:1978jh,Davydychev:1991va,Denner:2005nn,Tarasov:1996br,Duplancic:2003tv}: it reduces
the tensor integrals of a loop to scalar one-loop integrals and evaluates these with the
\oneloopmaster{} library. The number of propagators and the tensor rank have no
fixed ceiling in practice (the implementation admits up to 64 propagators and can handle ranks larger than 100, and is limited
otherwise by memory and by the precision reached).\footnote{Families of up to 17 propagators and tadpoles of
rank 36 have been checked.} Like \iregi{}, \tirust{} also reduces integrals
with raised propagator powers, as well as integrals in shifted dimensions; such integrals could be
useful in future \acr{NLO} developments for quarkonium processes.
In \madloop{}, the resulting tensor coefficients, with their \acr{UV} and \acr{IR}
poles kept apart, are contracted with the numerator coefficients of \cref{eq_loop_polynomial},
and the tensor integrals of a phase-space point are computed once and reused
across helicities and coupling-order contributions.

\paragraph{Comparison of the reduction tools}
\ninjars{}, \ninja{}, \collier{}, \cuttools{} and \tirust{} are compared in standalone \madloop{} on nine processes with up to
four final-state particles (\acr{QCD} and electroweak corrections, two
loop-induced processes and one effective vertex of rank $n+1$, $n$ being the
number of loop lines), with one thousand phase-space points each (50 for $gg\to t\bar tgg$). The points are drawn with \texttt{RAMBO}~\cite{Kleiss:1985gy} without cuts and evaluated without the stability test, at $\sqrt{\hat s}=1\,\mathrm{TeV}$, or $500\,\mathrm{GeV}$ for the processes with Higgs bosons. In double
precision (\cref{tab_loop_reducers_accuracy}), \ninjars{} agrees with its own
256-bit evaluation to a median relative precision between $10^{-15}$ and
$10^{-11}$, as \ninja{}, \collier{} and \tirust{} do. The largest deviation of
\tirust{} over all points, $2\times10^{-8}$, is comparable to that of \collier{}. The larger maxima of the other tools stay below $10^{-3}$, the threshold of the stability test, except those of \cuttools{} for $u\bar d\to W^+gg$ ($2\times10^{-2}$) and $gg\to t\bar tgg$ ($2\times10^{-3}$), at points that this test flags and rescues (see below).

The time per phase-space point is given in \cref{tab_loop_reducers_timing}. It is measured on one core of an AMD EPYC 7763 used exclusively: the five tools and a build that skips the reduction calls run in turn on the same pinned core, in five rounds of rotated order over $1\,000$ points (20 for $gg\to t\bar tgg$), and each entry is the median of the five rounds, which differ by at most 4\% (6\% for \tirust{} in $gg\to t\bar tgg$). The
reduction step of \ninjars{} is up to 24\% faster than that of \ninja{}, and as
fast within 2\% for $gg\to t\bar t$, $gg\to t\bar tg$ and $d\bar d\to W^+W^-$,
which shortens the evaluation of the virtual by at most 11\%, since the
reduction accounts for between 1.5\% and 82\% of the time.
For the two loop-induced processes, \collier{} is 2.3 to 3.5 times and
\tirust{} 3.2 to 5.0 times faster than \ninjars{} in the reduction, which makes
the evaluation of the virtual 2.2 to 2.3 times faster with \tirust{}. For the
processes with a Born amplitude, the reduction of \tirust{} is between 1.2 and
3.3 times slower than that of \ninjars{}, which makes the virtual between 3\%
and 36\% slower. The numerator ranks of $n+2$ that only \ninjars{} supports do
not occur in the processes presented here.

\begin{table}[t]
\centering
\small
\begin{tabular}{l?rrrrr}
\toprule
process & \ninjars{} & \ninja{} & \collier{} & \cuttools{} & \tirust{} \\
\midrule
$gg\to t\bar t$ & $-15\,(-12)$ & $-14\,(-11)$ & $-15\,(-9)$ & $-13\,(-11)$ & $-15\,(-10)$ \\
$gg\to t\bar tg$ & $-13\,(-6)$ & $-13\,(-6)$ & $-13\,(-8)$ & $-9\,(-5)$ & $-13\,(-8)$ \\
$gg\to t\bar tgg$ & $-11\,(-4)$ & $-11\,(-4)$ & $-11\,(-9)$ & $-8\,(-3)$ & $-11\,(-9)$ \\
$u\bar d\to W^+gg$ & $-13\,(-3)$ & $-13\,(-4)$ & $-13\,(-8)$ & $-12\,(-2)$ & $-13\,(-8)$ \\
$e^+e^-\to t\bar tg$ & $-14\,(-7)$ & $-14\,(-6)$ & $-14\,(-8)$ & $-13\,(-9)$ & $-14\,(-8)$ \\
$d\bar d\to W^+W^-$ (\acr{EW}) & $-12\,(-8)$ & $-12\,(-10)$ & $-12\,(-7)$ & $-11\,(-8)$ & $-12\,(-9)$ \\
$gg\to HH$ (HEFT) & $-15\,(-14)$ & $-15\,(-12)$ & $-15\,(-14)$ & $-11\,(-10)$ & $-15\,(-15)$ \\
$gg\to HH$ (LI) & $-14\,(-9)$ & $-14\,(-10)$ & $-14\,(-7)$ & $-11\,(-9)$ & $-14\,(-9)$ \\
$gg\to Hg$ (LI) & $-14\,(-11)$ & $-14\,(-9)$ & $-14\,(-12)$ & $-11\,(-8)$ & $-14\,(-13)$ \\
\bottomrule
\end{tabular}
\caption{Double-precision agreement of the reduction tools of \madloop{} with the 256-bit evaluation of \ninjars{}: $\log_{10}$, rounded to the nearest integer, of the median (maximum) over the phase-space points of the relative difference, the largest of those of the finite part and of the coefficients of $1/\epsilon$ and $1/\epsilon^2$ (relative to the finite part for the loop-induced (LI) processes, whose poles vanish). The HEFT process uses the effective $ggH$ and $ggHH$ vertices of the model of refs.~\cite{Chen:2019lzz,Chen:2019fhs}, without top-quark loops.}
\label{tab_loop_reducers_accuracy}
\end{table}

\begin{table}[t]
\centering
\small
\begin{tabular}{l?rrrrr}
\toprule
 & \multicolumn{5}{c}{time per point [ms]} \\
\cmidrule(l){2-6}
process & \ninjars{} & \ninja{} & \collier{} & \cuttools{} & \tirust{} \\
\midrule
$gg\to t\bar t$ & 0.712 & 0.710 & 1.48 & 1.13 & 0.783 \\
$gg\to t\bar tg$ & 52.6 & 52.5 & 68.6 & 59.3 & 55.8 \\
$gg\to t\bar tgg$ & 4\,060 & 4\,056 & 4\,509 & 4\,187 & 4\,521 \\
$u\bar d\to W^+gg$ & 5.20 & 5.35 & 11.5 & 7.77 & 6.71 \\
$e^+e^-\to t\bar tg$ & 1.45 & 1.46 & 1.93 & 1.68 & 1.50 \\
$d\bar d\to W^+W^-$ (\acr{EW}) & 2.80 & 2.81 & 4.81 & 3.85 & 2.92 \\
$gg\to HH$ (HEFT) & 0.0445 & 0.0464 & 0.107 & 0.119 & 0.0612 \\
$gg\to HH$ (LI) & 1.12 & 1.22 & 0.607 & 3.06 & 0.500 \\
$gg\to Hg$ (LI) & 2.55 & 2.87 & 1.27 & 7.03 & 1.11 \\
\midrule
 & \multicolumn{1}{r?}{reduction} & \multicolumn{4}{c}{reduction ratio to \ninjars{}} \\
\cmidrule(lr){2-2}\cmidrule(l){3-6}
process & \multicolumn{1}{r?}{share} & \ninja{} & \collier{} & \cuttools{} & \tirust{} \\
\midrule
$gg\to t\bar t$ & \multicolumn{1}{r?}{25\%} & 0.99 & 5.22 & 3.29 & 1.39 \\
$gg\to t\bar tg$ & \multicolumn{1}{r?}{6\%} & 0.98 & 5.87 & 3.05 & 1.97 \\
$gg\to t\bar tgg$ & \multicolumn{1}{r?}{1.5\%} & -- & -- & -- & -- \\
$u\bar d\to W^+gg$ & \multicolumn{1}{r?}{15\%} & 1.24 & 10.46 & 4.83 & 3.26 \\
$e^+e^-\to t\bar tg$ & \multicolumn{1}{r?}{9\%} & 1.08 & 4.75 & 2.79 & -- \\
$d\bar d\to W^+W^-$ (\acr{EW}) & \multicolumn{1}{r?}{24\%} & 1.02 & 4.08 & 2.61 & 1.18 \\
$gg\to HH$ (HEFT) & \multicolumn{1}{r?}{29\%} & 1.19 & 6.40 & 7.36 & 2.38 \\
$gg\to HH$ (LI) & \multicolumn{1}{r?}{82\%} & 1.12 & 0.43 & 3.15 & 0.32 \\
$gg\to Hg$ (LI) & \multicolumn{1}{r?}{74\%} & 1.18 & 0.29 & 3.50 & 0.20 \\
\bottomrule
\end{tabular}
\caption{Time per phase-space point in double precision for the processes of \cref{tab_loop_reducers_accuracy}, helicity-summed virtual without stability test. Reduction share: fraction of the \ninja{} time spent in the reduction, from a build that skips the reduction calls. Reduction ratio: reduction time of the tool divided by that of \ninjars{} (above one: \ninjars{} faster), median over the five rounds; not given where the five values spread by more than $\pm10\%$ around it: for $gg\to t\bar tgg$, whose reduction takes 1.5\% of the time, and for \tirust{} in $e^+e^-\to t\bar tg$.}
\label{tab_loop_reducers_timing}
\end{table}

\paragraph{Numerical stability}
Efficient reduction must be accompanied by reliable detection of numerically unstable
phase-space points. Small Gram determinants, threshold configurations and
cancellations between large intermediate contributions can each degrade the
accuracy of a one-loop result. The stability framework already described in
ref.~\cite{Alwall:2014hca} combines consistency tests with a rescue procedure.
The later interfaces expand the choice of reduction methods available for
these checks~\cite{Hirschi:2016mdz,Frixione:2019fxg}.
Checks based on equivalent kinematic configurations, such as spatially rotated
momenta, test the complete matrix element and complement diagnostics internal
to a reduction library. Failed checks can trigger a different reduction or,
where supported, a higher-precision evaluation. Raising the precision of the
numerator as well as of the
reduction is essential when the loss of accuracy occurs before the integrals
are evaluated.

The reduction tools differ in what this higher-precision evaluation is.
\cuttools{} and \ninja{} repeat the reduction in quadruple precision, \ninjars{}
first in compensated double precision and then in 256-bit arithmetic, and
\tirust{} in 256- or 512-bit arithmetic, while \collier{} has no
higher-precision mode. In addition, the reduction of \tirust{} checks the conditioning of each step. When the double-precision evaluation of a tensor does not pass that check, as for small Gram determinants, \tirust{} evaluates it again from the same double-precision inputs in double-double or, where its conditioning requires it, 256- or 512-bit arithmetic before returning it. A numerically difficult integral therefore does not require the whole phase-space point to be recomputed.
On the processes and points of the comparison above, the stability test of \madloop{} flags at most nine points in a thousand as unstable with \ninja{} and \ninjars{} and at most twenty-six with \cuttools{}, all of which are rescued, and none with \collier{} and \tirust{}.

\paragraph{Fermion flow}
Since ref.~\cite{Frixione:2019fxg}, \madloop{} has supported interaction vertices
that violate the fermion flow, which occur, for example, in supersymmetric
amplitudes with Majorana fermions. The recursive construction tracks the
fermion flow independently of the particle/antiparticle labels. When two flows
clash, it uses the charge-conjugated fermionic wavefunctions and vertex
routines to maintain a consistent orientation along the fermion
chain~\cite{Alwall:2011uj}.

\paragraph{Outlook}
The cost per loop evaluation has to be weighed against the integration
strategy: the virt-trick of \cref{subsection_virt_trick} integrates a cheap
surrogate of the virtual contribution, built from the Born and the colour-linked Borns, with high
statistics and samples the exact remainder less frequently, without any
physics approximation. Its gain is more process dependent for electroweak
corrections and absent for loop-induced processes, which have no Born
amplitude. A neural surrogate of the virtual contribution
(\cref{section_ml}) is the next step in this direction.

Further gains remain possible through algebraic optimisations, including the
on-the-fly reduction and merging strategies developed in
\openloops~\cite{Buccioni:2017yxi,Buccioni:2019sur} and the recursive construction of the loop numerators of \texttt{Recola}~\cite{Actis:2016mpe}. Beyond such improvements,
a promising direction for \madloop\ is vectorisation and execution on \acrpl{GPU}
and other hardware accelerators. An effective implementation would address
all three stages of the calculation: construction of numerator coefficients,
\acr{OPP}-style or tensor-integral reduction, and evaluation of scalar master
integrals. Accelerating only the first stage would leave the remaining
stages as potential bottlenecks. Batching independent phase-space points and
helicities offers parallel work, but must be reconciled with data movement,
the different integral topologies and selective high-precision rescue of
unstable points.

%% file: section_lo_generation.tex
\section{LO event generation}
\label{section_lo_generation}
\label{subsection_lo_intro}

Leading-order event generation in \mg{} relies on two integrators.
The default one is \madspace{} (\cref{subsection_madspace}), a \cpp{} library that runs on \acrpl{CPU} and \acrpl{GPU} and evaluates the matrix elements of \madmatrix{} (\cref{subsection_madmatrix}) and \pyamplicol{} (\cref{subsection_recursion}), but not the \fortran{} ones.
It can use the neural importance sampling of \madnis{} (\cref{subsection_madnis}), which supports the same matrix-element codes.
The second one is \madevent{} (\cref{appendix_madevent_ps}), the \acr{LO} phase-space integrator and event generator of \mgamc{}, which \mg{} retains as its \fortran{} code and which integrates the \fortran{} matrix elements only.
It has been updated to support most of the matrix-element optimisations of \cref{section_matrix_elements}, such as the merging of flavours into a single matrix element (\cref{subsubsection_madmatrix_flavour}) and the crossing symmetry (\cref{subsubsection_madmatrix_crossing}).
It will soon be deprecated in favour of the \madspace{} (\cpp{}) mode, the current default.
This introduction presents what the two integrators have in common: Monte Carlo integration with phase-space mappings, the multi-channel decomposition, adaptive sampling, the unweighting of the events, the choice of the nominal weight, and the effective size of the resulting sample.

\paragraph{Monte Carlo integration}
The cross section is the integral of the fully differential cross section $f(\mathbf{p}_n)$, i.e.\ the integrand of \cref{eq_matrix_elements_xsec} times the selection cuts, over the phase-space points $\mathbf{p}_n$ of the $n$-particle final state, with the measure $\mathrm{d}\Phi_n$ of \cref{eq_matrix_elements_dphi}.
In hadron collisions, $\mathbf{p}_n$ also includes the momentum fractions, so that $\mathrm{d}\Phi_n$ stands for $\mathrm{d}\Phi_n\,\mathrm{d}x_1\,\mathrm{d}x_2$ of \cref{eq_matrix_elements_xsec}.
We compute this integral with Monte Carlo techniques, through an invertible mapping $G$ of random numbers $x$ from the unit hypercube onto phase-space points,
\begin{equation}
  x \in [0,1]^D \quad
  \xleftrightarrow[\quad \leftarrow G^{-1}(\mathbf{p}_n)\quad]{G(x)\rightarrow}
  \quad \mathbf{p}_n\,,
  \label{eq_lo_intro_mapping}
\end{equation}
where $D$ is the number of integration variables: $3n-4$ for a $2\to n$ process at fixed partonic centre-of-mass energy, and two more for the momentum fractions in hadron collisions.
The mapping induces a normalised sampling density, given by its Jacobian determinant,
\begin{equation}
  g(\mathbf{p}_n) = \left|\frac{\partial G^{-1}(\mathbf{p}_n)}{\partial \mathbf{p}_n}\right|
  \qquad \text{with} \qquad
  \int \mathrm{d}\Phi_n \, g(\mathbf{p}_n) = 1\,,
  \label{eq_lo_intro_density}
\end{equation}
and the integral becomes an integral over the unit hypercube,
\begin{equation}
  I = \int \mathrm{d}\Phi_n \, f(\mathbf{p}_n)
  = \int_{[0,1]^D} \mathrm{d}x \, w(x)
  \qquad \text{with} \qquad
  w(x) = \left.\frac{f(\mathbf{p}_n)}{g(\mathbf{p}_n)}\right|_{\mathbf{p}_n=G(x)}\,.
  \label{eq_lo_intro_importance_sampling}
\end{equation}
For $N$ points $x_k$ drawn with the uniform distribution, the mean of the event weights $w_k=w(x_k)$ estimates $I$ with a statistical uncertainty $\sigma_w/\sqrt{N}$, where $\sigma_w$ is the standard deviation of the weights.
Efficient integration and event generation therefore require a density $g$ that follows $f$ as closely as possible over the whole phase space, which reduces $\sigma_w$.

\paragraph{Multi-channel integration}
The matrix element peaks along the propagators of the individual diagrams, and different diagrams peak in different regions of phase space (\cref{section_matrix_elements}), so that no single mapping captures all the features of the integrand.
Multi-channel integration~\cite{Kleiss:1994qy} splits the integrand into $N_{\rm ch}$ channels with local, phase-space-dependent channel weights $\alpha_i$,
\begin{equation}
  I = \sum_{i=1}^{N_{\rm ch}} \int \mathrm{d}\Phi_n \, \alpha_i(\mathbf{p}_n) \, f(\mathbf{p}_n)
  \qquad \text{with} \qquad
  \sum_{i=1}^{N_{\rm ch}} \alpha_i(\mathbf{p}_n) = 1\,, \quad \alpha_i(\mathbf{p}_n) \geq 0\,,
  \label{eq_lo_intro_decomposition}
\end{equation}
and maps out each channel with a dedicated mapping $G_i$ and density $g_i$,
\begin{equation}
  I = \sum_{i=1}^{N_{\rm ch}} \int_{[0,1]^D} \mathrm{d}x \, \alpha_i(\mathbf{p}_n) \left.\frac{f(\mathbf{p}_n)}{g_i(\mathbf{p}_n)}\right|_{\mathbf{p}_n=G_i(x)}\,.
  \label{eq_lo_intro_multichannel}
\end{equation}
In \mgplain{}, the channels follow the \acr{SDE} method of \madevent{}~\cite{Maltoni:2002qb}.
Each channel is associated with a Feynman diagram, its mapping $G_i$ follows the propagator structure of that diagram (\cref{subsection_madspace}), and its weight $\alpha_i$ enhances that diagram, so that $\alpha_i f$ keeps only the peaks that $G_i$ is built to follow.
The channel weights are constructed either from the per-diagram amplitudes~\cite{Maltoni:2002qb},
\begin{equation}
  \alpha_i(\mathbf{p}_n) = \frac{|\mathcal{M}_i(\mathbf{p}_n)|^2}{\sum_j |\mathcal{M}_j(\mathbf{p}_n)|^2}\,,
  \label{eq_lo_intro_alpha_amplitude}
\end{equation}
or from products of propagator denominators~\cite{Mattelaer:2021xdr},
\begin{equation}
  \alpha_i(\mathbf{p}_n) = \frac{P_i(\mathbf{p}_n)}{\sum_j P_j(\mathbf{p}_n)}
  \qquad \text{with} \qquad
  P_i(\mathbf{p}_n) = \prod_{k \in {\rm prop}} \frac{1}{|p_k^2 - m_k^2 - \mathrm{i}\,m_k\Gamma_k|^2}\,,
  \label{eq_lo_intro_alpha_propagator}
\end{equation}
where $\mathcal{M}_i$ is the amplitude of diagram $i$ and the product runs over its propagators.
Either construction gives the channel weights of \mgamc{}, which we denote $\alpha_i^{\rm MG}$ when they serve as a prior for trained channel weights (\cref{subsection_madnis}).

\paragraph{Adaptive sampling}
The analytic mappings $G_i$ alone are not sufficient for efficient event generation.
They are therefore combined with adaptive mappings, trained on the weighted events of the channel to reduce the variance of its weights.
The factorised grid of \texttt{VEGAS}~\cite{Lepage:1977sw,Lepage:1980dq,Lepage:2020tgj} adapts the density of each integration variable separately and is used by both \madevent{} and \madspace{}.
The normalising flows of \madnis{} (\cref{subsection_madnis}) also capture the correlations between the variables.

\paragraph{Unweighting}
Event generation turns the weighted points into unweighted events, which are distributed according to $f$ and all carry the same weight.
Each point is accepted with probability $w_k/w_{\rm nom}$, for a nominal weight $w_{\rm nom}$, and the accepted events are all given the weight $w_{\rm nom}$.\footnote{The normalisation of the weights in the \acr{LHE} file is not fixed by a convention: the weights can either be normalised to one, to the cross section, or to the cross section per event. We leave this overall normalisation implicit.}
For $w_{\rm nom}$ above all the weights, the unweighting efficiency is the fraction of accepted points among those for which the matrix element is evaluated,
\begin{equation}
  \epsilon_{\rm unw} = \frac{\langle w \rangle}{w_{\rm nom}}\,,
  \label{eq_lo_intro_unweighting_efficiency}
\end{equation}
the average running over these points; the points rejected by the cuts beforehand are not counted. Each unweighted event then costs on average $1/\epsilon_{\rm unw}$ evaluations of the matrix element.
The speed of an event generator is quoted in this section as its event throughput, the number of unweighted events generated per second, where the time, \acr{CPU} time of one core or wall time of a complete run, is specified with each measurement.
It differs from the matrix-element throughput of \cref{subsection_madmatrix}, which counts the evaluations of the matrix element per second.

\paragraph{Nominal weight and overweight events}
With $w_{\rm nom}$ set to the largest weight of the sample, the unweighted events all carry the nominal weight, but a single large weight then lowers $\epsilon_{\rm unw}$ for all the events.
In practice, $w_{\rm nom}$ is therefore set below the largest weights.
The points with $w_k > w_{\rm nom}$, the overweight events, are always accepted and keep their weight $w_k$.
The sample thus remains unbiased, for the cross section and for every differential distribution, at the cost of a small fraction of events with weights above the nominal one.
The nominal weight is determined from the weights of a weighted sample, either as a quantile of their distribution or from a fixed overweight fraction, the share of the total weight carried by the overweight events,
\begin{equation}
  \frac{\sum_{w_k > w_{\rm nom}} w_k}{\sum_k w_k}\,.
  \label{eq_lo_intro_truncation}
\end{equation}
We quantify the statistical power of a sample of $N$ events with weights $w_k$ by its effective size $N_{\rm eff}$ and its Kish factor $N_{\rm eff}/N$,
\begin{equation}
  N_{\rm eff} = \frac{\left(\sum_k w_k\right)^2}{\sum_k w_k^2}\,, \qquad \frac{N_{\rm eff}}{N} \le 1\,,
  \label{eq_lo_intro_kish}
\end{equation}
which equals one for a sample of identical weights and which the overweight events lower below one, by an amount that the choice of $w_{\rm nom}$ controls.

%% file: sub_madspace.tex
\subsection{MadSpace: phase-space integrator}
\label{subsection_madspace}
\label{subsection_phase_space}
\contributors{Theo Heimel, Olivier Mattelaer, Ramon Winterhalder}

\madspace{}~\cite{Heimel:2026hgp} is a modular library for phase-space sampling and event generation written in \cpp{} with native \acr{GPU} support via CUDA and HIP.
It supports the recursive multi-channel phase space of \mgamc{}, the mapping along a colour ordering of \pyamplicol{} (\cref{subsection_recursion}), further alternative mappings, and two adaptive mappings: \texttt{VEGAS} grids and the rational-quadratic spline flows~\cite{durkan2019neural} of \madnis{}.
The flows are implemented natively, without the overhead of a \python{} deep-learning framework.
By performing all computations on batches of events and implementing an end-to-end on-device workflow, \madspace{} uses the hardware-accelerated matrix elements of \madmatrix{} and \pyamplicol{}, and the \acr{ML}-based sampling of \madnis{}, to their full potential.
\madspace{} is at the core of \acr{LO} event generation in \mg{} and is designed to be extended to \acr{NLO} event generation in the future.

\paragraph{Multi-channel integration}
\madspace{} implements the multi-channel integration of \cref{subsection_lo_intro}, with both constructions of the channel weights (\cref{eq_lo_intro_alpha_amplitude,eq_lo_intro_alpha_propagator}).
One mapping per Feynman diagram would give hundreds of channels for a multi-jet process, far more than needed to map out the structure of the integrand, at a cost in memory and in training time.
The number of channels is therefore reduced in several steps.
Subprocesses that \madmatrix{} merges by flavour (\cref{subsubsection_madmatrix_flavour}), such as $u\bar u\to W^+W^-$ and $d\bar d\to W^+W^-$, share one set of channels whenever their diagrams have the same propagators.
At run time, if more than a configurable number of channels remain (20 per subprocess by default), the channels with non-resonant \acr{QCD} $s$-channel propagators are removed, starting from those with the most such propagators, except where they are needed to cover a flavour configuration, and so are the channels whose resonant region is excluded entirely by the cuts.
This selection uses only the diagrams and the cuts, unlike the channel dropping during the \madnis{} training (\cref{subsection_madnis}).
The channel weights of \cref{eq_lo_intro_alpha_amplitude,eq_lo_intro_alpha_propagator} are then normalised over the retained channels.

\paragraph{Recursive phase-space decomposition}
The mapping of a channel follows the topology of its diagram, as in \madevent{}~\cite{Maltoni:2002qb}.
The phase space is built recursively from the invariants $s_i$ of the $s$-channel propagators, the momentum transfers $t_i$ of the $t$-channel exchanges and a sequence of building blocks, $1\to2$ decays in the angles $(\phi,\theta)$ and $t$-channel exchanges in $(\phi,t)$.
\madspace{} adds $1\to3$ decays and, for the colour-ordered generation of \pyamplicol{} (\cref{subsection_recursion}), $2\to3$ steps in the invariant of a pair of adjacent partons and a momentum transfer, $(\tilde s,t)$~\cite{Byckling:1969luw,Frederix:2024uvy}.
Altogether, the $n$-particle phase space reads
\begin{equation}
\begin{split}
\int \mathrm{d} \Phi_n(x)
&=
\overbrace{
\underbrace{\left[ \prod_i \int \frac{\mathrm{d} s_i}{2\pi} \right]}_{\text{invariant masses}}\times
\underbrace{\left[ \prod_j \int \mathrm{d} \Phi^{(\phi,t)}_{2,j}(x) \right]}_{t\text{-channel exchanges}}\times
\underbrace{\left[ \prod_k \int \mathrm{d} \Phi^{(\phi,\theta)}_{2,k}(x) \right]}_{1\to2\text{ decays}}
}^{\text{as in \madevent{}}} \\
&\phantom{=}\times
\underbrace{\left[ \prod_l \int \mathrm{d} \Phi_{3,l}(x) \right]}_{1\to3\text{ decays}}\times
\underbrace{\left[ \prod_m \int \mathrm{d} \Phi^{(\tilde s,t)}_{2,m}(x) \right]}_{2\to3\text{ steps}}
\,,
\end{split}
\label{eq_madspace_ps_decomposition}
\end{equation}
with the measure normalised as in \cref{eq_matrix_elements_dphi} and $x$ the random numbers of \cref{eq_lo_intro_mapping}.
Each invariant $s_i$ is generated with a Breit--Wigner mapping when it belongs to a resonance of finite width, and otherwise with a power-law mapping, $g(s_i)\propto 1/(s_i-m^2)^{\nu}$ with $m$ the mass of the propagator and $\nu=0.7$ by default.
Invariants without any pronounced structure in the integrand can also be sampled uniformly.
In hadron collisions, the momentum fractions follow from the partonic energy, $x_1=\tau^{r}$ and $x_2=\tau^{1-r}$ with $\tau=\hat s/s$ the ratio of the partonic to the hadronic squared centre-of-mass energy and $r$ uniform in $[0,1]$.
The mappings and their normalisations are given in ref.~\cite{Heimel:2026hgp}.

Beyond the two new building blocks, \madspace{} differs from \madevent{} in two respects.
First, every mapping is implemented together with its inverse, so that the density $g_i$ of \cref{eq_lo_intro_density} is available at any phase-space point, whichever channel generated it.
Second, the order in which the invariants of a topology are generated is not fixed by the diagram: an $s$-channel chain with several possible on-shell configurations is given one sub-channel per ordering, weighted by the denominators of the on-shell propagators, and the $t$-channel chains are integrated in the order that prioritises the most singular propagators~\cite{Mattelaer:2021xdr}.

\paragraph{Single-channel mappings}

As an alternative to the recursive mappings, \madspace{} also supports two generic mappings for single-channel integration.
\texttt{RamboOnDiet}~\cite{Platzer:2013esa}, like \texttt{HICOM}~\cite{vanHameren:2003pr}, generates flat phase space as a sequence of isotropic $1\to2$ decays.
The invariant masses of the intermediate systems follow from the random numbers through a function that has to be inverted numerically.
Our \texttt{FastRambo} variant replaces this function with a fitted rational-quadratic one that has an analytic inverse, which keeps the mapping approximately flat.
We introduce masses through the reweighting proposed in ref.~\cite{Platzer:2013esa}, which avoids the numerical solution of the reshuffling condition of \texttt{RAMBO}~\cite{Kleiss:1985gy}.
\texttt{Chili}~\cite{Bothmann:2023siu,Bothmann:2023gew}, close to the parametrisation of \alpgen~\cite{Mangano:2002ea}, generates multi-parton final states directly in the transverse momenta, rapidities and azimuthal angles of the first $n-1$ partons, the last one being fixed by recoil up to its rapidity, and reconstructs the momentum fractions from the final state.
\alpgen{} uses the same variables, but samples the momentum fractions first and fixes the last two rapidities by energy and longitudinal-momentum conservation.

\paragraph{Interfacing with \madspace{}}

\madspace{} calls the matrix elements of \madmatrix{} and \pyamplicol{} through the \textbf{U}nified \textbf{MA}trix ele\textbf{M}ent \textbf{I}nterface (\umami{}), a small set of functions with C calling conventions that evaluates batches of events, on \acrpl{GPU} without explicit host--device transfers.
Each call selects its inputs, such as the momenta, the running $\alpha_s$ and the random numbers for the helicity or colour selection, and its outputs, such as the multi-channel weights returned alongside the matrix element,
instead of requiring a fixed set of inputs and outputs that might not be applicable to every process.
New inputs and outputs, for instance the \acr{FKS} sector and the counterterms of an \acr{NLO} computation, extend the interface without breaking binary compatibility.
The same interface accepts user-defined parton densities, cuts, scales and biasing functions.
\madspace{} is also usable outside \mg{}, as a modular library with \python{} bindings compatible with \numpy{} and \pytorch{}.

\paragraph{\acr{PDF} interpolation}

To simplify installation and deployment, we design \madspace{} to be independent of external libraries. To this end, we provide a built-in \acr{PDF} interpolator that is compatible with the \lhapdf{}~\cite{Buckley:2014ana} grid format.
The interpolator is implemented for both \acrpl{CPU} and \acrpl{GPU}, enabling end-to-end on-device workflows without the overhead of host--device data transfers.
Its numerical output agrees with that of \lhapdf{} within 64-bit floating-point precision.
In addition to the built-in interpolator, we support external \acr{PDF} interpolators through \umami{}.

\paragraph{Unweighting and event output}

\begin{figure}[t!]
    \centering
    \begin{tikzpicture}[font=\small]
        \usetikzlibrary{arrows, shapes.geometric, arrows.meta, shapes, decorations.pathreplacing, fit, patterns, patterns.meta, positioning, calc, fadings}
        \definecolor{Rcolor}{HTML}{E99595}
        \definecolor{Gcolor}{HTML}{C5E0B4}
        \definecolor{Bcolor}{HTML}{9DC3E6}
        \definecolor{Ycolor}{HTML}{FFE699}
        \definecolor{Vcolor}{HTML}{CFB4E0}
        \node (gen_main) [minimum height=0.5cm] {Main thread};
        \node (gen_control1) [rectangle, rounded corners, fill=Ycolor, minimum width=4.3cm, minimum height=0.9cm, align=center, below=0.25cm of gen_main] {fill job queue,\\wait for results};
        \node (gen_control2) [rectangle, rounded corners, fill=Ycolor, minimum width=4.3cm, minimum height=0.9cm, align=center, below=0.25cm of gen_control1] {update integral\\and nominal weight};
        \node (gen_control3) [rectangle, rounded corners, fill=Ycolor, minimum width=4.3cm, minimum height=0.9cm, align=center, below=0.25cm of gen_control2] {unweight and write events\\to intermediate file};
        \node (gen_control4) [rectangle, rounded corners, fill=Ycolor, minimum width=4.3cm, minimum height=0.9cm, align=center, below=0.25cm of gen_control3] {final unweighting step};
        \node (gen_control5) [rectangle, rounded corners, fill=Ycolor, minimum width=4.3cm, minimum height=0.9cm, align=center, below=0.25cm of gen_control4] {complete LHE data\\write final output};
        \draw [-Latex] (gen_control1.south) -- (gen_control2.north);
        \draw [-Latex] (gen_control2.south) -- (gen_control3.north);
        \draw [-Latex] (gen_control3.south) -- (gen_control4.north);
        \draw [-Latex] (gen_control4.south) -- (gen_control5.north);
        \draw [-Latex, thick] (gen_control3.west) -- ([xshift=-0.35cm]gen_control3.west) -- ([xshift=-0.35cm]gen_control1.west) -- (gen_control1.west);
        \draw [-Latex, thick] (gen_control4.west) -- ([xshift=-0.35cm]gen_control4.west) -- node[midway, sloped, above]{if more events needed} ([xshift=-0.35cm]gen_control1.west) -- (gen_control1.west);

        \node (gen_box1) [
          draw,
          rounded corners,
          line width=1pt,
          fill=none,
          inner xsep=25pt,
          inner ysep=5pt,
          fit=(gen_main) (gen_control1) (gen_control2) (gen_control3) (gen_control4) (gen_control5)] {};

        \node (gen_pool) [minimum height=0.5cm, right=3.0cm of gen_main, minimum width=6cm] {CPU thread pool or GPU};
        \node (gen_job11) [rectangle, rounded corners, fill=Gcolor, minimum width=3cm, minimum height=2cm, align=center, below=0.2cm of gen_pool, xshift=-1.6cm] {Generate events};
        \node (gen_job12) [rectangle, rounded corners, fill=Bcolor, minimum width=3cm, minimum height=1cm, align=center, below=0.2cm of gen_job11] {Unweight\\(+ copy to CPU)};
        \node (gen_job21) [rectangle, rounded corners, fill=Gcolor, minimum width=3cm, minimum height=2cm, align=center, below=0.2cm of gen_pool, xshift=1.6cm] {Generate events};
        \node (gen_job22) [rectangle, rounded corners, fill=Bcolor, minimum width=3cm, minimum height=1cm, align=center, below=0.2cm of gen_job21] {Unweight\\(+ copy to CPU)};
        \node (gen_box2) [
          draw,
          rounded corners,
          line width=1pt,
          fill=none,
          inner sep=5pt,
          fit=(gen_pool) (gen_job11) (gen_job12) (gen_job21) (gen_job22)] {};

        \node (gen_pool2) [minimum height=0.5cm, right=3.0cm of gen_main, yshift=-4.8cm, minimum width=6cm] {CPU thread pool};
        \node (gen_job13) [rectangle, rounded corners, fill=Rcolor, minimum width=3cm, minimum height=1cm, align=center, below=0.2cm of gen_pool2, xshift=-1.6cm] {generate LHE\\file content};
        \node (gen_job23) [rectangle, rounded corners, fill=Rcolor, minimum width=3cm, minimum height=1cm, align=center, below=0.2cm of gen_pool2, xshift=1.6cm] {generate LHE\\file content};
        \node (gen_box3) [
          draw,
          rounded corners,
          line width=1pt,
          fill=none,
          inner sep=5pt,
          fit=(gen_pool2) (gen_job13) (gen_job23)] {};

        \draw [-Latex, thick] ([yshift=-0.15cm]gen_control1.east) -- ([yshift=-0.15cm]gen_control1.east -| gen_box2.west);
        \draw [-Latex, thick] ([yshift=0.15cm]gen_control1.east -| gen_box2.west) -- ([yshift=0.15cm]gen_control1.east);

        \draw [-Latex, thick] ([yshift=-0.15cm]gen_control3.east) -- ([yshift=-0.15cm]gen_control3.east -| gen_box2.west);
        \draw [-Latex, thick] ([yshift=0.15cm]gen_control3.east -| gen_box2.west) -- ([yshift=0.15cm]gen_control3.east);

        \draw [-Latex, thick] ([yshift=-0.15cm]gen_control5.east) -- ([yshift=-0.15cm]gen_control5.east -| gen_box3.west);
        \draw [-Latex, thick] ([yshift=0.15cm]gen_control5.east -| gen_box3.west) -- ([yshift=0.15cm]gen_control5.east);
    \end{tikzpicture}%
    \caption{Illustration of the full event-generation workflow.}
    \label{fig_madspace_event_gen}
\end{figure}
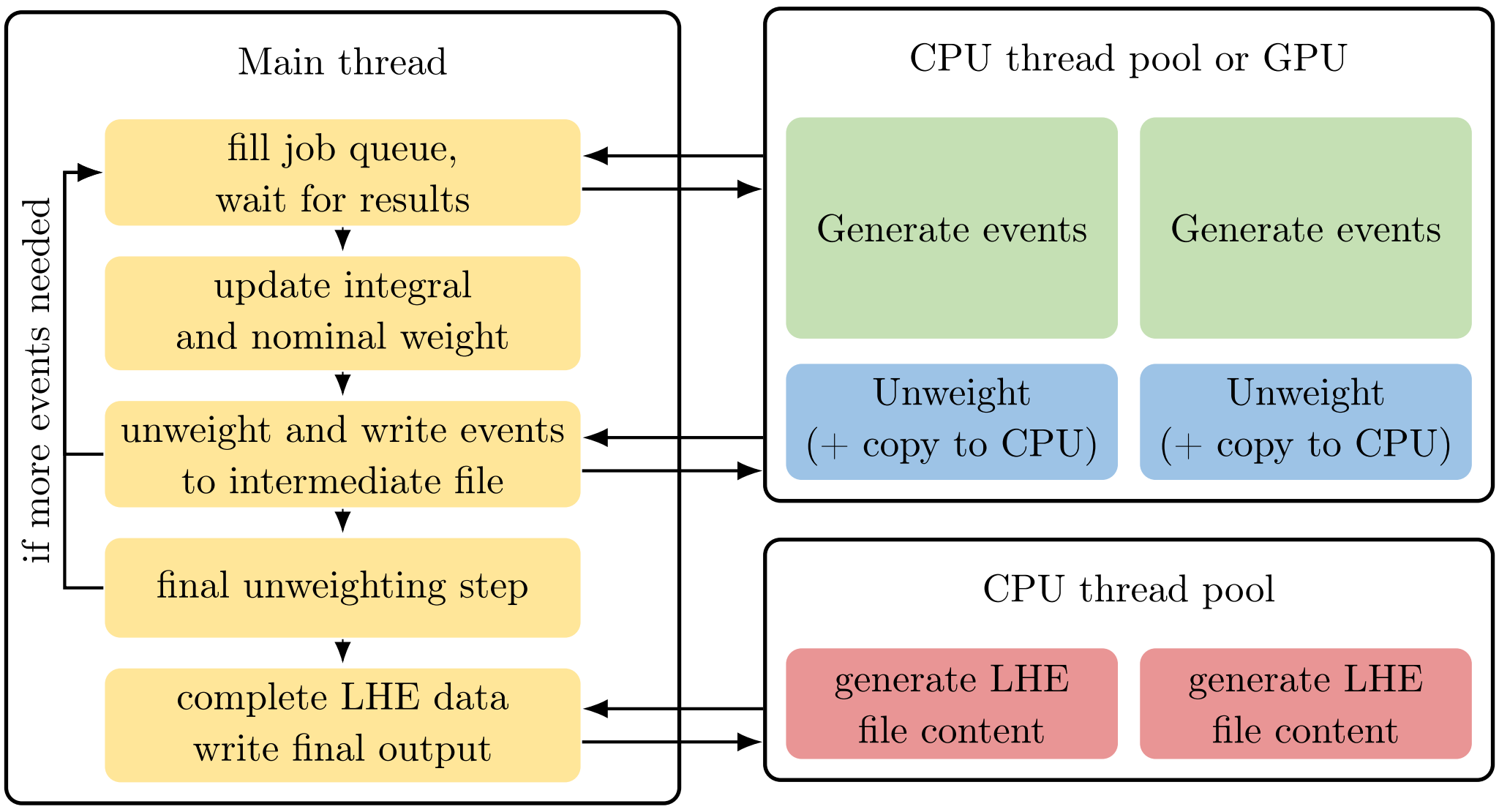

Event generation in \madspace{}, illustrated in \cref{fig_madspace_event_gen}, is controlled by a main thread that schedules integrand evaluations, keeps track of the channel-wise integrals and nominal weights for unweighting, and outputs unweighted events to temporary files.
The actual event generation and unweighting are submitted to a pool of worker threads for \acr{CPU} generation, or to the \acr{GPU}.
In regular runs, the nominal weight is determined on the fly during event generation.
For gridpack runs, it can alternatively be determined ahead of time and kept fixed during generation.
Events generated with an on-the-fly nominal weight are not fully unweighted and therefore undergo a final unweighting pass once the estimated number of unweighted events reaches the target count.
By default, the nominal weight of each channel is set such that the overweight events carry only $0.1\%$ of the total weight of the channel (\cref{eq_lo_intro_truncation}).
Finally, we combine contributions from different channels and write the final \acr{LHE} event file.

In the last step, we also determine the additional information needed for the \acr{LHE} output and compute the scale and \acr{PDF} variation weights of the events.
The scale and \acr{PDF} uncertainty tool has been fully rewritten with respect to \mgamc{}: it is no longer a post-processing tool but is part of \madspace{}.
For $10^5$ events with the $3\times3$ grid of scale factors and 101 \acr{PDF} replicas, the weights add about one second to the writing of the events, 8 to 13 times less than the systematics step of \mgamc{} run as 18 parallel jobs on the same machine, for $pp\to t\bar t+2j$ and $pp\to\ell^+\ell^-+2j$.

\paragraph{Cuts and histograms}
\mgamc{} supports a fixed set of cuts, each with its own run-card parameter.\footnote{Any other cut has to be coded by the user as a \fortran{} function.}
\madspace{} replaces it with a composable definition of observables: a cut first selects a set of particles, by identity and optionally by their ordering in an observable (the leading jet, for instance), then computes an observable of one momentum, of a pair, of the sum of the selected momenta or of the whole event, or a sum of such observables like $\HT$, and bounds it from below or above, for at least one or for all of the selected objects.
Cuts beyond this grammar enter through \umami{}.
The same definition of observables serves the histograms that \madspace{} fills directly from the weighted events during the integration, before any unweighting, and that \madboard{} (\cref{subsection_madboard}) displays live during the run.

\paragraph{Reproducibility} We use the \texttt{MIXMAX}~\cite{Savvidy:1988py,Savvidy:2014ana,Savvidy:2015jva} random-number generator on both \acr{CPU} and \acr{GPU} whenever random numbers are required, including sampling phase-space points, unweighting events and initialising neural-network weights. It is the $N=17$ generator, with a period of about $10^{294}$, whose seeding scheme assigns to each 128-bit seed a non-overlapping sequence of more than $10^{100}$ numbers. The user specifies a 64-bit seed; the remaining bits are used internally to re-seed the generator for every batch of events submitted to the worker-thread pool, which makes the runs reproducible without race conditions in multi-threaded and multi-channel setups. Runs are fully reproducible only if they use the same device type (\acr{CPU} or \acr{GPU}). Individual components such as the phase-space mapping or the matrix element can still be cross-validated between device types event by event, whereas cross-section integrals and differential distributions match only within Monte Carlo uncertainties.

\paragraph{Gridpacks} To facilitate large-scale deployment of \mg{} runs on computing clusters, processes can be exported as self-contained packages. These include the matrix element as source code and/or compiled binaries, metadata describing the phase-space mappings for each integration channel, weights of the trained \madnis{} networks or \texttt{VEGAS} grids, and optionally a source or binary distribution of \madspace{} itself. A typical distributed run consists of a training phase in which the gridpack is generated, optionally parallelised at the subprocess level, followed by a generation phase that runs independently across many cluster nodes. Finally, the generated \acr{LHE} files are combined.
\Cref{tab_madspace_gridpack} compares \madspace{} gridpacks with \madevent{} ones for three processes; the \madevent{} gridpacks are made with \mgamc{}~3.5.17, the release closest to the one the CMS experiment uses in production.
All runs are for $pp$ collisions at 13\,TeV with the \nnpdf{}4.0 \acr{LO} set~\cite{NNPDF:2021njg} and the default cuts.
For $pp\to t\bar t+2j$, the top quarks are stable and $\muR=\muF=\HT/2$.
The two \mlm{}-matched samples (\cref{subsection_mlm}) use the automatic matching setup of each code, with $Q_{\rm cut}^{\rm ME}=30\,\mathrm{GeV}$ and, for Drell--Yan production, $m_{\ell\ell}>50\,\mathrm{GeV}$ with $\ell=e,\mu$.
On \acr{CPU}, the matrix elements run AVX-512 instructions.
The gridpacks are created on 16 \acr{CPU} cores and one \acr{GPU} for \madspace{} and on 32 cores of an AMD EPYC 7452 node for \madevent{}, and they are run on one AMD EPYC 9355 node with NVIDIA H200 NVL \acrpl{GPU}.
The unpacking time is the median of three measurements on a local disk.
As all the subprocesses related by crossing share a single compiled library, a \madspace{} gridpack consists of only 34 to 48 files, 14 of which belong to the bundled \madspace{} package.
A \madevent{} gridpack ships between 1\,770 and 16\,428 files, and unpacking them puts a heavy load on the file system of a cluster; the \madspace{} gridpacks remove this long-standing problem of \mgamc{}.
With \texttt{VEGAS} grids, the \madspace{} gridpacks are two to five times smaller than the \madevent{} ones and unpack three to five times faster.
The trained \madnis{} networks make the gridpack larger, up to about 0.6\,GB for Drell--Yan production with up to four jets, where one network is trained for each of the 51 subprocesses.
In exchange, \madnis{} raises the unweighting efficiency of a gridpack run by a factor 8 to 27 with respect to \texttt{VEGAS}, and by a factor 7 to 13 with respect to \madevent{}, although the efficiencies of \mgamc{} and \madspace{} are not directly comparable because of the more conservative handling of overweight events in \madspace{}, see \cref{appendix_madevent_ps}.
On eight cores, a \madspace{} gridpack run with \madnis{} produces 30 to 230 times more events per second than \madevent{} for the three processes.
On one \acr{GPU}, the \madnis{} gridpack runs another three to six times faster than on eight \acr{CPU} cores.
The creation time of a \madnis{} gridpack is dominated by the training of the networks (\cref{subsection_madnis}).

\begin{table}
  \centering
  \small
  \input{plots/madspace_gridpack/tab_gridpack.tex}
  \caption{Gridpacks of \madevent{} (\mgamc{}~3.5.17) and \madspace{} (with \texttt{VEGAS} grids, or with \madnis{} networks trained with $5\times10^4$ batches per subprocess) for $pp$ collisions at 13\,TeV.
  Files are counted after unpacking.
  The \madspace{} gridpacks hold the matrix elements compiled for both \acr{CPU} and \acr{GPU}.
  The creation time is the wall time to create the gridpack.
  Events per second are measured over the full wall time of the run, start-up included, for $8\times10^4$ events on eight \acr{CPU} cores and $10^6$ events on one \acr{GPU}.}
  \label{tab_madspace_gridpack}
\end{table}

\paragraph{Validation}
We validate the \madspace{} mappings with three checks of increasing strength, collected in \cref{tab_madspace_validation}.
The first is the phase-space volume: the average of the Jacobian $J(x)$ of the forward mapping $G$ over uniform random numbers must reproduce $\int\mathrm{d}\Phi_n$, which we compute in closed form for massless particles and by a one-dimensional recursion over the two-body volume for massive ones, and integrate over $x_1$ and $x_2$ for hadron collisions.
The second is the invertibility of the mapping, $x = G^{-1}(G(x))$, together with the consistency $J(x)\,g(G(x)) = 1$ of the Jacobian of the forward mapping with the density returned by the inverse one.
The third checks the Jacobian point by point and independently of the code: we compare $J(x)$ with $|\det\partial y/\partial x|\,\rho(y)$, obtained by finite differences in coordinates $y$ with a known measure $\mathrm{d}\Phi_n = \rho(y)\,\mathrm{d}y$, namely the three-momenta of the first $n-2$ particles and the direction of the next one in the rest frame of the last pair.
The volume check uses $10^6$ uniform points ($10^6$ points for the mixtures discussed below, or $5\times10^5$ for a process with all its channels in the mixture), the inverse check $10^6$ points ($10^5$ per channel), and the Jacobian check $10^4$ points ($2\times10^3$ per channel) with fourth-order finite differences of step $10^{-5}$.

All the mappings pass, and three points of \cref{tab_madspace_validation} deserve a comment.
First, without cuts, \texttt{Chili} reconstructs momentum fractions above one for $8\%$ of the points with four massless particles and for $70$--$75\%$ with heavy ones at $\sqrt{s}=1\,\mathrm{TeV}$.
These points lie outside the physical phase space and are rejected with $J=0$.
Under the same conditions, the single-channel Jacobians of the multi-channel mappings have a heavy tail.
The volumes of these mappings are therefore estimated from a mixture with a flat \texttt{FastRambo} channel, weighted by $1/\sum_i a_i g_i$, with $a_i$ the fraction of the points drawn from channel $i$, which bounds the weights. Each of the 93 channel densities, not shown in the table, integrates to its fraction of physical points within at most $2.7$ standard deviations.
Second, the colour-ordered mapping is inverted less precisely than the other recursive mappings, to $2\times10^{-9}$ in $x$ and $10^{-8}$ in the Jacobian for massless particles.
Its inverse reads the invariant masses of the chains off the squares of momentum sums, which lose relative precision for nearly collinear particles.
Among $10^6$ points, a few such configurations deviate by up to $10^{-6}$ in $x$ and $10^{-4}$ in the Jacobian.
Third, the finite-difference Jacobian of the process channels is only accurate to $6\times10^{-5}$ for $99\%$ of the points, the finite differences themselves losing accuracy at the singular edges of the massless propagators.
The unweighted distributions have been validated as well, against the weighted histograms and against \madevent{}.
This comparison is presented in \cref{subsection_madnis}, together with a \madnis{} sample.

\begin{table}
  \centering
  \small
  \setlength{\tabcolsep}{3pt}
\begin{tabular}{@{}ll r rr rr@{}}
\toprule
 & & $V_{\rm MC}/V-1$ & \multicolumn{2}{c}{inverse, $99.99\%$} & \multicolumn{2}{c}{Jacobian} \\
\cmidrule(lr){4-5}\cmidrule(l){6-7}
mapping & final state & [$10^{-3}$] & $|\Delta x|$ & $|J\,g-1|$ & $\delta_{\rm FD}^{50\%}$ & $\delta_{\rm FD}^{99\%}$ \\
\midrule
\multicolumn{7}{@{}l}{\textit{building blocks (decays of $m_0=1000$ into $173,80.419$ and $173,80.419,5$; $\sqrt{s}\in[10,1000]$)}} \\
$1\to2$ decay ($\phi,\theta$) & & $<10^{-8}$ & $10^{-16}$ & $3\times10^{-16}$ & $5\times10^{-12}$ & $2\times10^{-11}$ \\
$1\to3$ decay & & $-0.18\pm0.40$ & $10^{-12}$ & $5\times10^{-12}$ & $2\times10^{-11}$ & $10^{-9}$ \\
Breit--Wigner & & $<10^{-8}$ & $10^{-15}$ & $2\times10^{-16}$ & $10^{-11}$ & $10^{-10}$ \\
power law, $\nu=0.7$ & & $<10^{-8}$ & $3\times10^{-16}$ & $2\times10^{-16}$ & $2\times10^{-12}$ & $10^{-11}$ \\
\midrule
\multicolumn{7}{@{}l}{\textit{$2\to4$ at $\sqrt{s}=1\,\mathrm{TeV}$ (\texttt{Chili}: $pp$ at $\sqrt{s}=1\,\mathrm{TeV}$)}} \\
recursive ($\phi,t$) & $4\times$ massless & $-2.02\pm2.58$ & $9\times10^{-11}$ & $2\times10^{-10}$ & $4\times10^{-11}$ & $2\times10^{-8}$ \\
 & $t\bar t+2$ massless & $+0.82\pm1.80$ & $9\times10^{-11}$ & $2\times10^{-10}$ & $5\times10^{-11}$ & $3\times10^{-8}$ \\
 & $4W$ & $+0.22\pm1.43$ & $2\times10^{-12}$ & $5\times10^{-12}$ & $3\times10^{-11}$ & $3\times10^{-9}$ \\
\texttt{FastRambo} & $4\times$ massless & $-0.04\pm0.04$ & $2\times10^{-13}$ & $2\times10^{-14}$ & $3\times10^{-11}$ & $10^{-9}$ \\
 & $t\bar t+2$ massless & $+0.23\pm0.38$ & $4\times10^{-13}$ & $10^{-13}$ & $3\times10^{-11}$ & $10^{-9}$ \\
 & $4W$ & $+0.29\pm0.35$ & $3\times10^{-15}$ & $9\times10^{-14}$ & $2\times10^{-11}$ & $10^{-9}$ \\
colour-ordered ($\tilde s,t$) & $4\times$ massless & $+0.52\pm3.22$ & $2\times10^{-9}$ & $10^{-8}$ & $5\times10^{-11}$ & $9\times10^{-8}$ \\
 & $t\bar t+2$ massless & $+0.68\pm2.23$ & $5\times10^{-11}$ & $5\times10^{-9}$ & $5\times10^{-11}$ & $7\times10^{-8}$ \\
 & $4W$ & $-0.54\pm1.72$ & $3\times10^{-12}$ & $3\times10^{-11}$ & $3\times10^{-11}$ & $10^{-9}$ \\
\texttt{Chili} & $4\times$ massless & $+0.3\pm2.2$\,\textsuperscript{m} & $5\times10^{-15}$ & $8\times10^{-14}$ & $2\times10^{-10}$ & $10^{-7}$ \\
 & $t\bar t+2$ massless & $-0.3\pm2.2$\,\textsuperscript{m} & $2\times10^{-13}$ & $4\times10^{-14}$ & $2\times10^{-10}$ & $4\times10^{-8}$ \\
 & $4W$ & $-1.2\pm1.8$\,\textsuperscript{m} & $3\times10^{-13}$ & $2\times10^{-14}$ & $3\times10^{-11}$ & $10^{-9}$ \\
\midrule
\multicolumn{7}{@{}l}{\textit{all channels of a process, $pp$ at $\sqrt{s}=13\,\mathrm{TeV}$ (inverse, Jacobian: worst channel)}} \\
60 channels & $gg\to t\bar tgg$ & $-0.4\pm4.2$\,\textsuperscript{m} & $2\times10^{-7}$ & $5\times10^{-7}$ & $2\times10^{-7}$ & $6\times10^{-5}$ \\
10 channels & $u\bar u\to e^+e^-gg$ & $-0.1\pm4.4$\,\textsuperscript{m} & $2\times10^{-7}$ & $10^{-6}$ & $10^{-8}$ & $3\times10^{-5}$ \\
21 channels & $pp\to W^+W^++2j$ & $+3.1\pm3.1$\,\textsuperscript{m} & $2\times10^{-8}$ & $4\times10^{-7}$ & $9\times10^{-11}$ & $2\times10^{-7}$ \\
2 channels & $pp\to e^+\nu_e j$ & $+7.4\pm3.3$\,\textsuperscript{m} & $2\times10^{-10}$ & $8\times10^{-10}$ & $2\times10^{-8}$ & $10^{-5}$ \\
\bottomrule
\end{tabular}
  \caption{Validation of the \madspace{} mappings. Volume: average Jacobian over uniform points relative to the exact volume, with its statistical uncertainty, or an upper bound on the deviation where it is negligible.
  The rows marked m use points from the mixture with \texttt{FastRambo} described in the text.
  Inverse: $99.99\%$ quantiles of $\max_j|x_j-G^{-1}(G(x))_j|$ and of $|J\,g-1|$, with $g$
  the density returned by the inverse mapping.
  Jacobian: median and $99\%$ quantile of $|J_{\rm FD}/J-1|$, with $J_{\rm FD}$ from finite differences.
  Masses in GeV, $m_t=173$ and $m_W=80.419$, Breit--Wigner mappings with $m_Z$ and $\Gamma_Z$, and power law with $\nu=0.7$, as everywhere in the table.
  The channels of $gg\to t\bar tgg$ are those of the \madspace{} test suite, the other
  ones those of \mg{} for the first subprocess, all without cuts.}
  \label{tab_madspace_validation}
\end{table}

\paragraph{Performance}
We compare \madspace{} with \madevent{} (MG7), the \fortran{} \madevent{} output mode that \mg{} retains from \mgamc{}, on the integration itself in \cref{tab_madspace_performance}.
We use this version and not the latest \mgamc{} release because the unweighted samples of \mgamc{} under-populate the tails of the distributions, while those of \madevent{} (MG7) do not. \Cref{appendix_madevent_ps} describes the origin of this bias and the changes that remove it.
The comparison covers $u\bar u\to e^+e^-gg$, $pp\to e^+\nu_e j$, $pp\to W^+W^++2j$ at order $\alpha^4$ with $m_{jj}>150\,\mathrm{GeV}$ and $pp\to t\bar t+2j$, the first three also being studied in the appendix, with $10^5$ unweighted events on a single \acr{CPU} core, \texttt{VEGAS} as the only adaptive mapping on both sides and the defaults of each integrator otherwise.
The cut on the invariant mass of the jet pair, $m_{jj}>150\,\mathrm{GeV}$, removes the region where the two jets come from the decay of a third $W$ boson, whose propagator carries no width since the $W$ bosons are also external states (\cref{subsection_gauge}).
The two codes evaluate the same $|\mathcal{M}|^2$ with different implementations, \madmatrix{} and the \fortran{} code, so we time the matrix-element call in both and subtract it: what remains is everything else the integrator does for a point, from the random numbers to the event storage.
Both codes run on one core of an AMD EPYC 9355: \madspace{} runs its \acr{SIMD} kernels and the \madmatrix{} matrix elements with 512-bit vectors, while \madevent{} is compiled with \texttt{-O}.
The throughputs of the last three columns, in phase-space points or unweighted events per second, are computed from the \acr{CPU} time of the integration, without the compilation and without the final combination of the events.
The cross sections agree, and the weights of \madspace{} have a smaller spread per evaluation.
\madspace{} nevertheless spends more evaluations per unweighted event, except for $pp\to W^+W^++2j$, because its nominal weight leaves only $0.1\%$ of the cross section in overweight events, against $0.9$--$1.5\%$ for \madevent{} (MG7), whose samples carry weights up to $19$ times the nominal one.
Without the matrix element, \madspace{} handles a point $3.8$ to $16$ times faster and an unweighted event $5.8$ to $33$ times faster.
Part of the \madevent{} (MG7) time, up to about $50\%$ for $pp\to e^+\nu_e j$, is the start-up of its $120$--$260$ jobs.
With the matrix elements included, the gain per unweighted event is a factor $5.2$ to $29$.

\begin{table}
  \centering
  \small
  \setlength{\tabcolsep}{3.5pt}
  \input{plots/madspace_validation/tab_performance.tex}
  \caption{Integration with \madevent{} (MG7) and \madspace{} on one \acr{CPU} core, \texttt{VEGAS} only, $10^5$ unweighted events, $pp$ at $13\,\mathrm{TeV}$ with the
  settings of \cref{tab_madevent_ps_steps}, default settings of each integrator otherwise and
  systematics off.
  ``pts/s'' stands for points per second. $N_{\rm pts}$ are the drawn phase-space points, including those failing the cuts, and
  $N_{\rm ME}$ the matrix-element evaluations.
  Both include the initial exploration of the channels and the adaptation of the grids.
  Spread: $\sqrt{N_{\rm ME}}\,\delta\sigma/\sigma$, the relative spread of the weights per evaluation.
  $N_{\rm eff}/N$ (\cref{eq_lo_intro_kish}) and ow, the share of the cross section in
  overweight events, are those of the unweighted sample.
  The gain row is the ratio in favour of \madspace{}: \madevent{} over \madspace{} for the
  numbers of points and evaluations and for the spread, \madspace{} over \madevent{} for
  the throughputs.}
  \label{tab_madspace_performance}
\end{table}

%% file: plots/madspace_gridpack/tab_gridpack.tex
\setlength{\tabcolsep}{4pt}
\begin{tabular}{l rrrr r rr}
\toprule
 & & \multicolumn{2}{c}{size [MB]} & unpacking & creation & \multicolumn{2}{c}{events/s} \\
\cmidrule(lr){3-4}\cmidrule(lr){7-8}
gridpack & files & packed & unpacked & [s] & [min] & 8 \acr{CPU} & 1 \acr{GPU} \\
\midrule
\multicolumn{8}{l}{$pp\to t\bar t+2j$} \\
\madevent{} (3.5.17) & 1\,770 & 68 & 235 & 1.02 & 2.1 & 274 & -- \\
\madspace{} \texttt{VEGAS} & 34 & 25 & 69 & 0.29 & 1.2 & 10\,421 & 26\,558 \\
\madspace{} \madnis{} & 34 & 49 & 94 & 0.42 & 41 & 48\,632 & 155\,231 \\
\midrule
\multicolumn{8}{l}{$pp\to t\bar t+0$--$3j$ (\mlm{})} \\
\madevent{} (3.5.17) & 7\,183 & 106 & 462 & 1.92 & 196 & 49 & -- \\
\madspace{} \texttt{VEGAS} & 48 & 46 & 138 & 0.57 & 9.3 & 659 & 2\,176 \\
\madspace{} \madnis{} & 48 & 174 & 274 & 1.26 & 143 & 11\,310 & 50\,700 \\
\midrule
\multicolumn{8}{l}{$pp\to \ell^+\ell^-+0$--$4j$ (\mlm{})} \\
\madevent{} (3.5.17) & 16\,428 & 242 & 1\,370 & 4.94 & 678 & 280 & -- \\
\madspace{} \texttt{VEGAS} & 46 & 69 & 253 & 0.92 & 44 & 974 & 3\,880 \\
\madspace{} \madnis{} & 46 & 553 & 690 & 3.36 & 338 & 8\,439 & 47\,642 \\
\bottomrule
\end{tabular}

%% file: plots/madspace_validation/tab_performance.tex
\begin{tabular}{@{}l r rr r rr rr r@{}}
\toprule
 & & \multicolumn{2}{c}{\makebox[0pt]{per unweighted}} & & \multicolumn{2}{c}{unweighted} & \multicolumn{2}{c}{without matrix} & \\
 & & \multicolumn{2}{c}{event} & & \multicolumn{2}{c}{sample} & \multicolumn{2}{c}{element} & total \\
\cmidrule(lr){3-4}\cmidrule(lr){6-7}\cmidrule(lr){8-9}\cmidrule(l){10-10}
integrator & $\sigma$ [pb] & $N_{\rm pts}$ & $N_{\rm ME}$ & spread & $N_{\rm eff}/N$ & ow & [$10^3$\,pts/s] & [events/s] & [events/s] \\
\midrule
\multicolumn{10}{@{}l}{$u\bar u\to e^+e^-gg$} \\
\enspace \madevent{} & 1.7201(23) & 306 & 23 & 2.07 & 0.987 & 0.98\% & 300 & 980 & 891 \\
\enspace \madspace{} & 1.7193(13) & 156 & 62 & 1.93 & 1.000 & 0.10\% & 1\,138 & 7\,311 & 6\,360 \\
\enspace gain &  & $\times2.0$ & $\times0.4$ & $\times1.1$ &  &  & $\times3.8$ & $\times7.5$ & $\times7.1$ \\
\midrule
\multicolumn{10}{@{}l}{$pp\to e^+\nu_e j$} \\
\enspace \madevent{} & 1\,570.0(22) & 54 & 18 & 1.89 & 0.995 & 1.48\% & 158 & 2\,943 & 2\,883 \\
\enspace \madspace{} & 1\,567.5(15) & 26 & 20 & 1.32 & 1.000 & 0.10\% & 2\,535 & 96\,214 & 83\,500 \\
\enspace gain &  & $\times2.0$ & $\times0.9$ & $\times1.4$ &  &  & $\times16$ & $\times33$ & $\times29$ \\
\midrule
\multicolumn{10}{@{}l}{$pp\to W^+W^++2j$ (QCD=0)} \\
\enspace \madevent{} & 0.21502(19) & 846 & 293 & 4.74 & 0.994 & 1.24\% & 74 & 87 & 65 \\
\enspace \madspace{} & 0.21520(15) & 301 & 262 & 3.50 & 0.998 & 0.12\% & 607 & 2\,015 & 1\,153 \\
\enspace gain &  & $\times2.8$ & $\times1.1$ & $\times1.4$ &  &  & $\times8.2$ & $\times23$ & $\times18$ \\
\midrule
\multicolumn{10}{@{}l}{$pp\to t\bar t+2j$} \\
\enspace \madevent{} & 503.87(59) & 189 & 73 & 3.18 & 0.990 & 0.89\% & 163 & 864 & 288 \\
\enspace \madspace{} & 504.00(36) & 186 & 139 & 2.64 & 1.000 & 0.09\% & 926 & 4\,979 & 1\,508 \\
\enspace gain &  & $\times1.0$ & $\times0.5$ & $\times1.2$ &  &  & $\times5.7$ & $\times5.8$ & $\times5.2$ \\
\bottomrule
\end{tabular}

%% file: sub_madnis.tex
\subsection{MadNIS}
\label{subsection_madnis}
\contributors{Theo Heimel, Olivier Mattelaer, Tilman Plehn, Ramon Winterhalder}

The combination of importance sampling with machine learning has proven an effective way of improving the performance of the integrator and the unweighting efficiency.
It was first explored with boosted decision trees and neural networks~\cite{Bendavid:2017zhk,Klimek:2018mza,Chen:2020nfb}, and is now based on normalising flows~\cite{Bothmann:2020ywa,Gao:2020vdv,Gao:2020zvv,Stienen:2020gns,Deutschmann:2024lml,Bothmann:2025lwg,Bothmann:2026dar}.
Recent work couples them to the \texttt{Pepper} parton-level event generator in an end-to-end \acr{GPU} workflow~\cite{Bothmann:2023gew,Bothmann:2026yzp} and extends them to \acr{NNLO} phase space~\cite{Janssen:2025zke}.
\madnis{}~\cite{Heimel:2022wyj,Heimel:2023ngj,Heimel:2024wph,Heimel:2026uiv} is the implementation of neural importance sampling in \mg{}.
A multi-channel integrator has to make two choices: how it splits the integrand into channels and how each channel maps the unit hypercube onto phase space.
Traditionally, the first is fixed a priori and the second adapted with a simple algorithm.
\madnis{} learns both, simultaneously.

\paragraph{Method}
The multi-channel decomposition of \cref{eq_lo_intro_decomposition,eq_lo_intro_multichannel} is used, with the \acr{SDE} channels of \mgamc{}~\cite{Maltoni:2002qb,Mattelaer:2021xdr}.
\madspace{}~\cite{Heimel:2026hgp} provides each channel with an analytic mapping $G_i$, built from the propagator structure and the topology of the corresponding diagram, along with its density $g_i$.
This density is absorbed into a reweighted channel integrand,
\begin{equation}
    \bar{f}_i(x) = \frac{f(\mathbf{p}_n)}{g_i(\mathbf{p}_n)} \bigg|_{\mathbf{p}_n = G_i(x)}\,,
    \label{eq_madnis_fbar}
\end{equation}
which turns \cref{eq_lo_intro_multichannel} into a sum of integrals of $\alpha_i(G_i(x))\,\bar{f}_i(x)$ over the unit hypercube.
Only the generation direction of the mappings appears, so that their inverse is never needed.

\madnis{} uses two networks, one correcting the channel weights $\alpha_i$ and a normalising flow refining each mapping $G_i$.

\paragraph{Channel weights}
In order to exploit the physics knowledge encoded in the \acr{SDE} prior $\alpha_i^{\rm MG}$ of \cref{eq_lo_intro_alpha_amplitude,eq_lo_intro_alpha_propagator}, the channel weights are not learned from scratch but as a correction to it,
\begin{equation}
    \alpha_{i,\xi}(\mathbf{p}_n) = \frac{\alpha_i^{\rm MG}(\mathbf{p}_n)\,
     K_{i,\xi}(\mathbf{p}_n)}{\sum_j \left[ \alpha_j^{\rm MG}(\mathbf{p}_n)\,
    K_{j,\xi}(\mathbf{p}_n) \right]}\,.
    \label{eq_madnis_cwnet}
\end{equation}
Here, $K_{i,\xi}>0$ is the correction factor parametrised by a network with parameters $\xi$, initialised such that the untrained network reproduces the \acr{SDE} channel weights exactly.

The trained weights can then be interpreted in terms of the physics of the channels.
Inspecting the contribution of each channel to the total cross section, $I_i/I$ with $I_i$ the integral of channel $i$ and $I=\sum_i I_i$, one finds that \madnis{} concentrates the integrand on fewer channels than initially provided. For instance, for $gg\to t\bar t ggg$, \madspace{} first removes the non-resonant $s$-channel configurations, which reduces the $119$ channels of \mgamc{} to $10$, and only four of these remain active after the \madnis{} training.

\paragraph{Neural importance sampling}
For the mappings, $G_i$ is composed with a normalising flow $H_{i,\theta}$, with parameters $\theta$ and sampling density $h_{i,\theta}$, so the full chain reads
\begin{equation}
z \in [0,1]^D
\xleftrightarrow[\quad H_{i,\theta}(z)\rightarrow\quad]{\leftarrow\overline{H}_{i,\theta}(x)}
x \in [0,1]^D
\xleftrightarrow[\hspace{1.5cm}]{\text{analytic}}
\mathbf{p}_n\,.
\label{eq_madnis_chain}
\end{equation}
The uniform numbers of \cref{eq_lo_intro_mapping} are now $z$, and $x$, the input of the analytic mapping, is distributed with the density $h_{i,\theta}$ of the flow, whose inverse is $\overline{H}_{i,\theta}$.
Events are generated by drawing $z$ uniformly and running the chain from left to right.
The flow replaces the factorised \texttt{VEGAS} grid~\cite{Lepage:1977sw,Lepage:1980dq,Lepage:2020tgj} and captures correlations between the integration variables, which \texttt{VEGAS} cannot.
The architecture is dictated by one requirement: event generation needs the mapping to be fast in both directions, so the flow is built from spline coupling blocks.

\paragraph{Variance loss}
Both networks are trained on a single objective.
When channel $i$ is sampled with $N_i$ points, the squared uncertainty on the total integral is the sum of the independent channel variances,
\begin{equation}
    \Delta_N^2 = \sum_{i=1}^{N_{\rm ch}} \frac{\sigma_i^2}{N_i}
    \qquad \text{with} \qquad
    \sigma_i^2 \equiv \sigma^2 \! \left[ \frac{\alpha_{i,\xi} \bar{f}_i}{h_{i,\theta}} \right]\,,
    \label{eq_madnis_variance}
\end{equation}
where $N_{\rm ch}$ is the number of channels and $\sigma^2[u]$ the variance of $u$ for $x$ drawn from $h_{i,\theta}$.
The number of points per channel is chosen by minimising \cref{eq_madnis_variance} at fixed total $N = \sum_i N_i$, which gives the classic stratified-sampling result
\begin{equation}
    N_i = N \, \frac{\sigma_i}{\sum_j \sigma_j}\,,
    \label{eq_madnis_stratified}
\end{equation}
and substituting it back collapses the sum of variances into a single squared sum of standard deviations,
\begin{equation}
    \mathcal{L}_\madnis{} = \frac{\left[ \sum_{i=1}^{N_{\rm ch}} \sigma_i \right]^2}{\left[ \sum_{i=1}^{N_{\rm ch}} I_i^{\rm abs} \right]^2}
    \qquad \text{with} \qquad
    I_i^{\rm abs} = \int \mathrm{d}x \, \left| \alpha_{i,\xi}(G_i(x)) \, \bar{f}_i(x) \right|\,.
    \label{eq_madnis_loss}
\end{equation}
The normalisation makes the loss a relative uncertainty, independent of the overall scale of the cross section.
An $f$-divergence between $h_{i,\theta}$ and the target density of a channel needs the channel integral for its normalisation, and that integral changes during the training.
The variance is therefore minimised directly.

A variance loss is dominated by its largest event weights, and a few outliers can produce gradients that dominate the batch.
The weights entering the loss are therefore soft-clipped by default.
With $w$ the event weight normalised to its absolute channel integral (see \cref{eq_madnis_loss}), the replacement
\begin{equation}
    w \; \longrightarrow \; c \, \operatorname{arcsinh} \frac{w}{c}\,,
    \label{eq_madnis_softclip}
\end{equation}
is applied with a threshold $c$ of order a few tens.
The map is linear for $w \ll c$ and only logarithmic above, so typical events are untouched while extreme weights are compressed rather than discarded.
It is smooth and odd, so it stays differentiable everywhere and treats negative weights symmetrically, which matters beyond \acr{LO}.
The clipping enters the training objective only.
The integration itself always uses the true event weight, because clipping there would bias the cross section.

\paragraph{\texttt{VEGAS} initialisation}
The flow is not started from a random initialisation but from \texttt{VEGAS}.
For approximately factorising integrands, \texttt{VEGAS} is extremely efficient and converges much faster than a neural network, so a short \texttt{VEGAS} pre-training is run first and the converged grid is embedded into the flow.
This works because a \texttt{VEGAS} grid is itself a spline, with bins of equal probability but different widths, so that the widths, heights and edge derivatives of a rational-quadratic spline block can be read directly from it~\cite{Heimel:2023ngj}.
Rational-quadratic splines are more expressive and need far fewer bins, so adjacent bins of similar slope are merged before the result is written into the bias of the final sub-network layer, which makes the block reproduce the merged grid at the start of training.
The flow therefore starts from the \texttt{VEGAS} result and improves on it, rather than having to rediscover it.

\paragraph{Sampling discrete degrees of freedom}
The integrand does not only depend on the momenta.
\madmatrix{} sums over helicities and colours, so these are not sampled, but two discrete labels remain and \madnis{} samples both.
The first is the momentum ordering inside a channel.
Diagrams that share a topology but differ by a permutation of the final-state particles are grouped, and one permutation has to be picked once the mapping is evaluated.
Uniform sampling is optimal only if this grouping is an exact symmetry, which the trainable channel weights and the more flexible grouping below break.
The second is the flavour configuration, since \madmatrix{} merges partonic processes with similar physics into a single integral.
The parton densities dominate this dependence and give a cheap prior, on top of which a network learns the residual dependence of the matrix element, from flavour-dependent couplings or simply from the number of contributing diagrams.
Both labels join the continuous sampling in an autoregressive factorisation,
\begin{equation}
    h_\theta(x,r,a) = h_\theta(x) \, h_\theta(r|x) \, h_\theta(a|x,r)\,,
    \label{eq_madnis_autoregressive}
\end{equation}
with $r$ and $a$ the symmetry and flavour indices.
The small networks predicting the discrete probabilities do not have to be invertible, which makes this more expressive than conditioning the flow on the labels.
The same construction extends directly to helicity sampling, to colour sampling as in \amplicol{}~\cite{Frederix:2024uvy,Frederix:2026ejl}, and to the \acr{FKS} sectors of the neural \acr{NLO} sampler of \cref{section_ml}.

\paragraph{Online and buffered training}
Every training step needs the integrand, and the matrix-element call is its expensive part.
\madnis{} therefore alternates two modes.
Online steps draw new points, evaluate the integrand once and update the networks.
Buffered steps reuse points from earlier online steps and re-evaluate only the flow and the channel-weight networks, at the cost of a single flow pass and no matrix-element call.
Both modes give unbiased estimators of the same variance, because the loss is evaluated on points drawn from a proposal density $q_i$ kept distinct from the trained density $h_{i,\theta}$, namely the flow density with the current parameters for an online point and with the parameters at generation time for a buffered one,
\begin{equation}
    q_i(x) = h_{i,\theta^*}(x) \big|_{\rm no\mbox{-}grad}
    \qquad \text{with} \qquad
    \theta^* =
    \begin{cases}
        \theta & \text{online} \\
        \theta_{\rm gen} & \text{buffered}
    \end{cases}\,,
    \label{eq_madnis_proposal}
\end{equation}
so the two modes can be interleaved freely up to a target fraction of buffered steps.
The proposal is evaluated without gradients, because differentiating through the sampling would require $\nabla_x \bar{f}_i(x)$, which is not available for a generic matrix element.
Four details are essential in practice.
The buffer has a fixed size and overwrites its oldest entries, so buffered points never drift far from the current network.
The points per channel follow running estimates of the channel variances, with a fixed fraction spread evenly over the channels, so that no channel is starved by the cuts.
Storing the channel-weight priors does not scale naively, because the softmax normalisation of \cref{eq_madnis_cwnet} couples all $N_{\rm ch}$ channels.
For $\mathcal{O}(10^6)$ buffered points and $\mathcal{O}(10^3)$ channels this amounts to several gigabytes, so only the $m \ll N_{\rm ch}$ largest priors per point are kept, always including the channel the point was generated in, with the normalisation adjusted to leave the estimator unbiased.
Finally, buffering weighted events, as in ref.~\cite{Heimel:2023ngj}, destabilises the training of complex processes once the effective sample size (\cref{eq_lo_intro_kish}) of the buffer drops, so the events are partially unweighted before storing, with a per-channel nominal weight and a rescaling of the stored densities that keeps the buffered batches compatible with the variance loss.

\paragraph{Merging channels and subprocesses}
Neural importance sampling shifts the optimal number of channels.
A \texttt{VEGAS} grid converges quickly but has little expressivity, which favours many channels.
A flow is far more expressive but trains more slowly, which favours few.
Two observations support the latter choice.
A multi-channel training itself drops a large fraction of the channels anyway~\cite{Heimel:2023ngj}, and the training is least stable early on, when all channels are still active.
Fewer channels are therefore built from the start.
Channels of similar topology are merged.
Entire subprocesses can also be merged at the level of the phase space (run-card option \texttt{merge\_subprocesses}, off by default), with the distinction recovered through the flavour sampling described above.
The related merging of matrix-element implementations serves the vectorised execution model rather than the sampler, and is discussed in \cref{subsection_madmatrix}.

\paragraph{Defaults}
From the user's point of view, the most important change is a different one.
Until now, \madnis{} has been a research prototype, with hyperparameters tuned by hand for a few benchmark processes.
In \mg{}, the code decides by itself whether to train, and sets the learning rate, the network size and the batch size, from the requested number of events, the type of process and the outcome of a first short integration, which estimates the cross section and the contribution of each channel.
Neural importance sampling thereby becomes a default rather than an expert option, a prerequisite for its use in the production workflows of experiments.

\begin{figure}[htbp]
    \centering
    \includegraphics[height=0.42\textwidth]{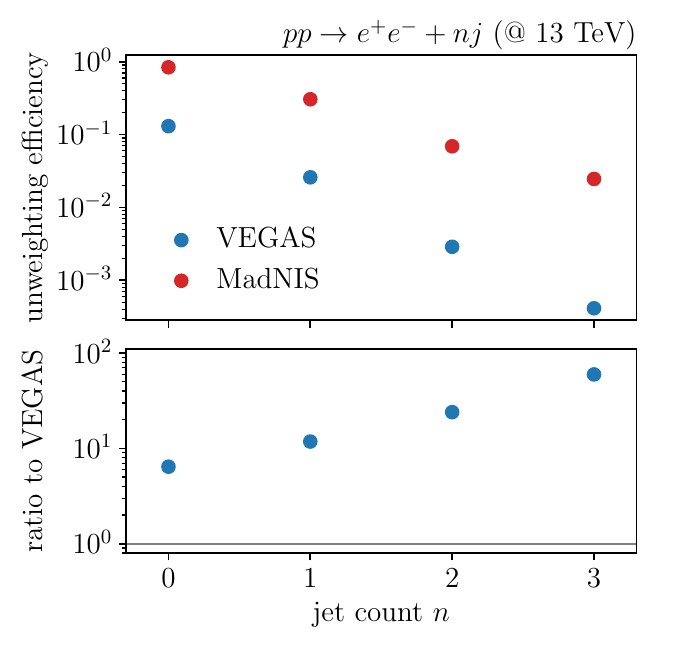}
    \hfill
    \includegraphics[height=0.42\textwidth]{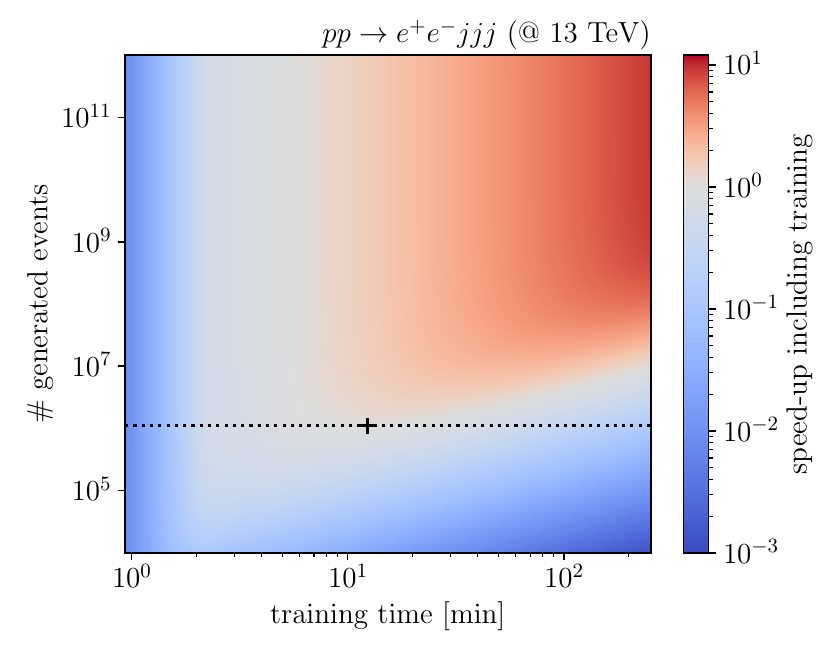}
    \caption{\madnis{} performance with merged subprocesses and otherwise default settings for $pp\to e^+ e^-+nj$ at $13\,\mathrm{TeV}$, \nnpdf{}4.0 \acr{LO}, $\muR=\muF=\HT/2$, default cuts.
    Left panel: unweighting efficiency of \madnis{} and \texttt{VEGAS} (top) and their ratio (bottom) for $n=0,1,2,3$.
    Right panel: speed-up in event throughput including the training time for $pp\to e^+e^-+3j$, as a function of the training time and the number of generated events.
    The cross marks the minimal number of events for which \madnis{} breaks even with \texttt{VEGAS}.}
    \label{fig_madnis_performance}
\end{figure}

\paragraph{Performance}
The results of this paragraph use \mg{} with merged subprocesses and otherwise default settings, without process-specific tuning, and compare \madnis{} with \texttt{VEGAS} on the same hardware, an AMD MI300A \acr{GPU} for \cref{fig_madnis_performance}, and with otherwise identical settings~\cite{Heimel:2026uiv}.
This isolates the contribution of the sampler, while \cref{subsection_gpu_benchmark} gives the end-to-end comparison against \madevent{} (MG7), which also contains the gains of \cref{subsection_madmatrix,subsection_madspace}.
As a hardware-independent measure of the sampler, the gain in unweighting efficiency is used (\cref{eq_lo_intro_unweighting_efficiency}),
\begin{equation}
    \frac{\epsilon_{\rm unw}^{\rm MadNIS}}{\epsilon_{\rm unw}^{\rm VEGAS}}\,.
    \label{eq_madnis_eff_gain}
\end{equation}
The left panel of \cref{fig_madnis_performance} shows both unweighting efficiencies and their ratio for $pp\to e^+e^-+nj$ with $n=0,1,2,3$.
From zero to three additional jets, the unweighting efficiency of \texttt{VEGAS} drops from 0.13 to 0.0004, while that of \madnis{} drops only from 0.83 to 0.024.
For high multiplicities, the integrand on the unit hypercube becomes increasingly correlated, which the factorised \texttt{VEGAS} grid cannot capture.
The gain therefore grows with the multiplicity, from 6.4 to 12, 24 and 60.

Every change of process, cuts or model parameters requires a new training, so the training time adds to the cost of event generation.
With the event throughputs $\dot{N}_{\rm MadNIS}$ and $\dot{N}_{\rm VEGAS}$, generating $N$ unweighted events takes
\begin{equation}
    T_{\rm MadNIS}(N,t_{\rm train}) = t_{\rm train} + \frac{N}{\dot{N}_{\rm MadNIS}(t_{\rm train})}
    \qquad \text{and} \qquad
    T_{\rm VEGAS}(N) = \frac{N}{\dot{N}_{\rm VEGAS}}\,,
    \label{eq_madnis_time}
\end{equation}
which defines the speed-up including the training time,
\begin{equation}
    \kappa(N,t_{\rm train}) = \frac{T_{\rm VEGAS}(N)}{T_{\rm MadNIS}(N,t_{\rm train})}\,.
    \label{eq_madnis_speedup_train}
\end{equation}
The right panel of \cref{fig_madnis_performance} shows $\kappa(N,t_{\rm train})$ for $pp\to e^+e^-+3j$.
\madnis{} breaks even with \texttt{VEGAS} at $1.1 \times 10^6$ events after 12\,min of training, and for large samples and long trainings the speed-up approaches $10$.
Because of the relatively cheap matrix element for this process, the \madnis{} sampling adds a significant cost and the speed-up in event throughput is lower than the improvement in unweighting efficiency.
Beyond the break-even point, the optimal training time grows with $N$, so the training length has to follow the requested number of events.
For results on a broader set of \acr{LHC} processes and a validation of the generated distributions, we refer to ref.~\cite{Heimel:2026uiv}.
Faster sampling complements, rather than replaces, faster amplitudes.
The same events are generated with fewer matrix-element calls, so the two gains multiply, and the end-to-end benchmark of \cref{subsection_gpu_benchmark} combines both.

For low multiplicities, \texttt{VEGAS} combined with the analytic mappings of \madspace{} is already efficient, and only large samples profit from neural importance sampling.
For very high multiplicities, the evaluation of full-colour matrix elements becomes the bottleneck, which is addressed in a complementary way by \acr{LC} event generation with \amplicol{} (\cref{subsection_amplicol}).

\begin{figure}
  \centering
  \begin{subfigure}{0.49\textwidth}
    \includegraphics[width=\textwidth]{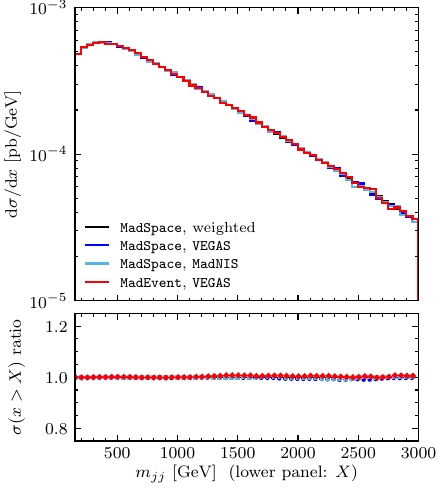}
  \end{subfigure}
  \begin{subfigure}{0.49\textwidth}
    \includegraphics[width=\textwidth]{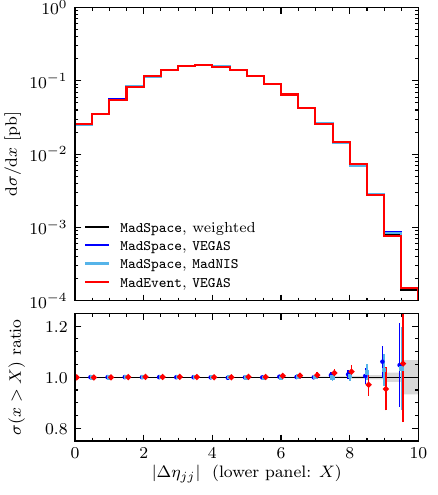}
  \end{subfigure}
  \begin{subfigure}{0.49\textwidth}
    \includegraphics[width=\textwidth]{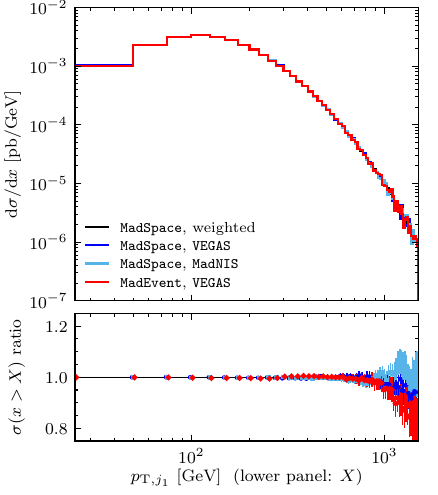}
  \end{subfigure}
  \begin{subfigure}{0.49\textwidth}
    \includegraphics[width=\textwidth]{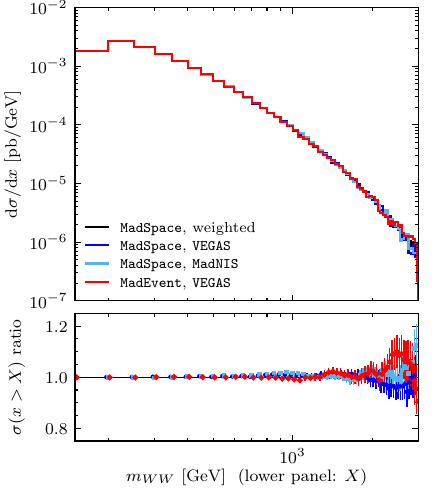}
  \end{subfigure}
  \caption{Dijet invariant mass, pseudorapidity separation of the two jets, transverse
  momentum of the leading jet and $W^+W^-$ invariant mass in $pp\to W^+W^-+2j$ at order
  $\alpha^4$ with $m_{jj}>150\,\mathrm{GeV}$, for the setup given in the text: unweighted events from \madspace{} with \texttt{VEGAS} only
  ($4\times10^5$, blue), from \madspace{} with \madnis{} ($4\times10^5$, light blue) and from
  \madevent{} (MG7) with \texttt{VEGAS} only ($2\times10^5$, red), two seeds each, against the
  weighted \madspace{} histograms of the \texttt{VEGAS} integrations (black, grey band).
  Lower panels: ratio of the cross section above $X$ to that of the weighted histograms.}
  \label{fig_madnis_wwjj}
\end{figure}

\paragraph{Distributions}
As in \cref{subsection_madspace}, we compare with \madevent{} (MG7) and not with the latest \mgamc{} release, whose unweighted samples under-populate the tails of the distributions (see \cref{appendix_madevent_ps}).
As an end-to-end check, including the unweighting, unweighted samples are compared for $pp\to W^+W^-+2j$ at order $\alpha^4$, generated with \madspace{} ($4\times10^5$ events) and with \madevent{} (MG7) ($2\times10^5$ events), each from two runs with different seeds and with \texttt{VEGAS} only (\cref{fig_madnis_wwjj}).
The runs are for $pp$ collisions at $13\,\mathrm{TeV}$ with the \nnpdf{}4.0 \acr{LO} set~\cite{NNPDF:2021njg}, $\muR=\muF=m_Z$, stable $W$ bosons, and the default cuts supplemented by $m_{jj}>150\,\mathrm{GeV}$ (see \cref{subsection_madspace}).
These runs, like those of \cref{subsection_madspace,subsection_gpu_benchmark}, keep the subprocesses separate.
The samples are compared with the weighted \madspace{} histograms filled during the same integrations.
The cross sections agree within $0.1\%$.
The \madspace{} sample has a Kish factor of $0.9992$ and a largest weight $5.7$ times the nominal one, and it reproduces the weighted distributions bin by bin, up to the TeV tails of $m_{jj}$, of $m_{WW}$ and of the transverse momentum of the leading jet.
So does the \madevent{} (MG7) sample, with a Kish factor of $0.978$ and weights up to $50$ times the nominal one.
Over the bins of the four distributions with at least ten events, the two samples agree with the weighted histograms with $\chi^2=149$ for $194$ bins and $\chi^2=145$ for $187$ bins respectively, where the statistical uncertainties of the unweighted sample and of the weighted histogram are combined in quadrature.
For the \madspace{} sample, drawn from the same integration runs as the weighted histograms, the two are positively correlated, so that the quadrature sum overestimates the uncertainty on the difference and the quoted $\chi^2$ is a lower bound, while the \madevent{} (MG7) sample is an independent check.
In the cross sections above a threshold $X$, shown in the lower panels, the largest deviation is $(10\pm5)\%$, for \madevent{} (MG7) above $1.1\,\mathrm{TeV}$ in the transverse momentum of the leading jet.
With \madnis{}, from the same two seeds and $4\times10^5$ events, \madspace{} needs $36$ times fewer matrix-element evaluations for the generation, $5.6\times10^6$ instead of $2.0\times10^8$, with a Kish factor of $0.9996$ and weights up to $5.6$ times the nominal one, after $37$\,min of training on $12$ threads, against $14$\,min for the complete \texttt{VEGAS} generation, so that the training pays off only for larger samples.
Its sample agrees with the weighted histograms with $\chi^2=198$ for $194$ bins.

%% file: sub_gpu_benchmark.tex
\subsection{Benchmark and validation of MadMatrix, MadSpace and MadNIS}
\label{subsection_gpu_benchmark}
\contributors{Theo Heimel, Daniele Massaro, Olivier Mattelaer, Ramon Winterhalder}

The components introduced so far, the matrix elements of \madmatrix{} (\cref{subsection_madmatrix}), the phase-space sampling of \madspace{} (\cref{subsection_madspace}) and the neural importance sampling of \madnis{} (\cref{subsection_madnis}), together form the default \acr{LO} event-generation chain of \mg{}, which runs on \acrpl{GPU} and on \acr{SIMD}-enabled \acrpl{CPU}.
This subsection validates this chain against \madevent{} (MG7) and measures the total speed-up of combining them.

\paragraph{Benchmark setup}
All the measurements are performed on the following hardware:
\begin{itemize}
    \item \acr{CPU} AVX-512 runs: an AMD EPYC 9655 processor, which supports the AVX-512 instruction set (\cref{subsubsection_madmatrix_simd}), with 96 cores, of which 95 are available to the runs, one core being left to the operating system;
    \item \acr{GPU} CUDA runs: an NVIDIA H100 NVL \acr{GPU} with 94\,GiB of memory, associated with an AMD EPYC 9654 processor, of which 23 cores are available to the runs.
\end{itemize}

The tested processes are listed in \cref{tab_gpu_benchmark_processes}. They include in particular the \acr{SM} processes heavily simulated by the \acr{LHC} experiments.
\begin{table}[t]
\centering
\small
\relpenalty=10000 \binoppenalty=10000
\begin{tabularx}{\textwidth}{@{}l>{\raggedright\arraybackslash}X@{}}
\toprule
class & processes \\
\midrule
multi-jet & $pp\to 2j$, \ $pp\to 3j$, \ $pp\to 4j$ \\
Drell--Yan and jets & $pp\to \ell^+\ell^-$, \ $pp\to \ell^+\ell^- j$, \ $pp\to \ell^+\ell^- + 2j$, \ $pp\to \ell^+\ell^- + 3j$ \\
$W$ and jets & $pp\to W^\pm j$, \ $pp\to W^\pm + 2j$, \ $pp\to W^\pm + 3j$ \\
top quarks & $pp\to t\bar t$, \ $pp\to t\bar t j$, \ $pp\to t\bar t + 2j$, \ $pp\to t\bar t + 3j$, \ $pp\to t\bar t t\bar t$, \ $pp\to t\bar t \to b\bar b\ell^+\ell^-\nu\bar\nu$ \\
Higgs (associated) & $pp\to t\bar t H$, \ $pp\to W^\pm H$ \\
Higgs (\acr{VBF}) & $pp\to H+2j$ (\acr{QCD}=0), \ $pp\to HH+2j$ (\acr{QCD}=0) \\
electroweak & $pp\to W^+W^-+2j$ (\acr{QCD}=0), \ $pp\to W^+W^-W^+$ \\
lepton collider & $e^+e^-\to ZH$ \\
\bottomrule
\end{tabularx}
\caption{Processes of the benchmark and validation of \mg{}, grouped by class. The notation \acr{QCD}=0 marks the purely electroweak contribution.}
\label{tab_gpu_benchmark_processes}
\end{table}

The reference is \madevent{} (MG7), the \fortran{} \madevent{} output mode that \mg{} retains from \mgamc{}.
It is preferred to \mgamc{} itself because it is the more demanding reference, as shown in \cref{appendix_madevent_ps}.
Its phase-space generation removes the under-sampling that \mgamc{} shows in the tails of the distributions.
Its gridpack runs are also faster than those of \mgamc{} 3.8.1, with a median ratio of the wall times of $0.61$ over the 23 processes considered here (\cref{fig_madevent_ps_time}).
In both generators, during the unweighting procedure, the nominal weight is fixed by an overweight fraction, \cref{eq_lo_intro_truncation}, of $10^{-2}$, which \madevent{} enforces in every channel as \mg{} does, see \cref{appendix_madevent_ps}.
The centre-of-mass energy for proton--proton collisions is set to $\sqrt{s}=13\,\mathrm{TeV}$, except for the lepton collider process, where $\sqrt{s} = 240\,\mathrm{GeV}$.
The \acr{PDF} set is \nnpdf{}4.0 \acr{LO} with $\alpha_s(m_Z)=0.118$~\cite{NNPDF:2021njg}, provided by \lhapdf{}~\cite{Buckley:2014ana}, and the dynamical scales are set to $\muF=\muR=\HT/2$.
The phase-space cuts applied are:
\begin{alignat}{3}
  p_{T,j} &> 20\,\mathrm{GeV}\,, &\quad
  p_{T,\ell} &> 10\,\mathrm{GeV}\,, \quad \notag\\
  |\eta_j| &< 5\,, &\quad
  |\eta_\ell| &< 2.5\,, \qquad
  \Delta R_{jj},\, \Delta R_{\ell\ell},\, \Delta R_{j\ell} > 0.4\,.
\end{alignat}
The \acr{VBS} process $pp\to W^+W^-+2j$ has an additional cut on the invariant mass of the jet pair, $m_{jj} > 150\,\mathrm{GeV}$, for the reason given in \cref{subsection_madspace}.

\paragraph{Measurement}
Run times are measured on the execution of a gridpack, both for \madspace{} (\cref{subsection_madspace}) and for \madevent{} (MG7).
Each timed execution covers the event generation proper, the combination of the events into a single \acr{LHE} file and its compression.
The event throughput, in unweighted events per second, is then calculated by dividing the number of obtained events by the wall time of the whole run.

The creation of the gridpacks, which for \mg{} includes the training of the \madnis{} networks, is not part of the run times, as this operation is done once per process: the same gridpack is reused to generate the events obtained for this study.

The gridpacks of \mg{} are created with CUDA on the same hardware used for the \acr{GPU} runs, with the same numbers of \acr{CPU} threads.
To maximise the throughput, the \madnis{} networks are trained for $2\times10^5$ steps per subprocess, four times more than for the gridpacks introduced in \cref{tab_madspace_gridpack}.
The creation time, dominated by the \madnis{} training, varies among the processes: from 10\,min for $pp\to t\bar t$, $pp\to\ell^+\ell^-$, $pp\to W^\pm H$ and $e^+e^-\to ZH$, to less than 1\,h for 11 further processes, and less than 6\,h for all but four of the others. The processes $pp\to W^+W^-+2j$, $pp\to 4j$ and $pp\to\ell^+\ell^-+3j$ take up to 11\,h, while $pp\to W^\pm+3j$ reaches around 15\,h.
A shorter training reduces this one-off cost at the price of a lower unweighting efficiency, as discussed in \cref{subsection_madnis}.

Every gridpack is then run on the two \emph{devices}, \acr{CPU} AVX-512 and \acr{GPU} CUDA.
On the \acr{CPU}, the event generation, the event combination and the compression of the output, done with \texttt{pigz}~\cite{Adler:2023pigz}, use all the available cores.
On the \acr{GPU}, the event generation is driven by a pool of 4 threads, the value found to give the largest throughput, the event combination uses all the available cores, and the output is compressed on the \acr{GPU} with nvCOMP v5~\cite{NVIDIA:2026nvcomp}.

\begin{figure}[t]
    \centering
    \includegraphics[width=\textwidth]{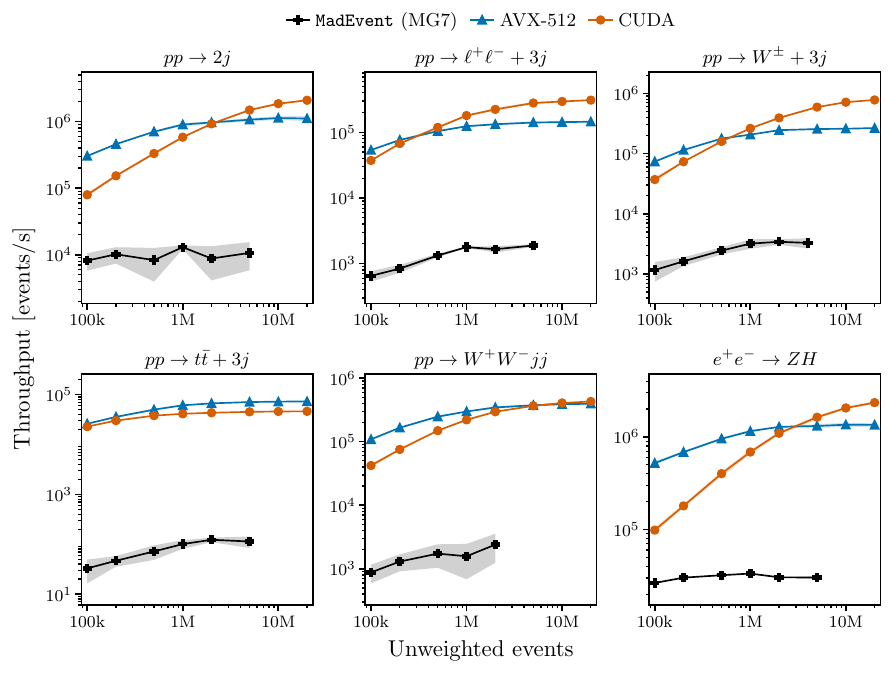}
    \caption{Throughput of \mg{}, with AVX-512 and CUDA, and \madevent{} (MG7), as a function of the number of unweighted events, for six processes, with the hardware and the definition of the throughput given in the paragraphs on the benchmark setup and on the measurement. The lines are the means over five seeds and the bands their standard deviation.}
    \label{fig_gpu_benchmark_scaling}
\end{figure}

The throughput of both generators depends on the size of the sample, as shown in \cref{fig_gpu_benchmark_scaling}, and each generator is therefore timed at a sample size chosen in its favour.
The \mg{} runs generate $2\times10^7$ unweighted events, the largest sample of that figure, where their throughput is close to saturation.
\madevent{} (MG7) is run with $2\times10^6$ requested events, where its throughput is close to its largest in that figure.\footnote{$4\times10^6$ events for $pp\to\ell^+\ell^-+2j$ and $5\times10^6$ for $pp\to 4j$. For $pp\to\ell^+\ell^-+3j$, $pp\to W^\pm+3j$, $pp\to t\bar t+3j$, $pp\to W^+W^-+2j$ and $pp\to 4j$, the gridpack delivers fewer events than requested, between 39\% and 100\% depending on the process and the seed; the throughput counts the events obtained.}
Each configuration of the two generators is run with ten random seeds, five in the scan of the sample size, and the figures show the arithmetic means over the seeds.
At each sample size, the \acr{GPU} runs use the batch size with the highest mean throughput among those tested.

\begin{figure}[t]
    \centering
    \includegraphics[width=\textwidth]{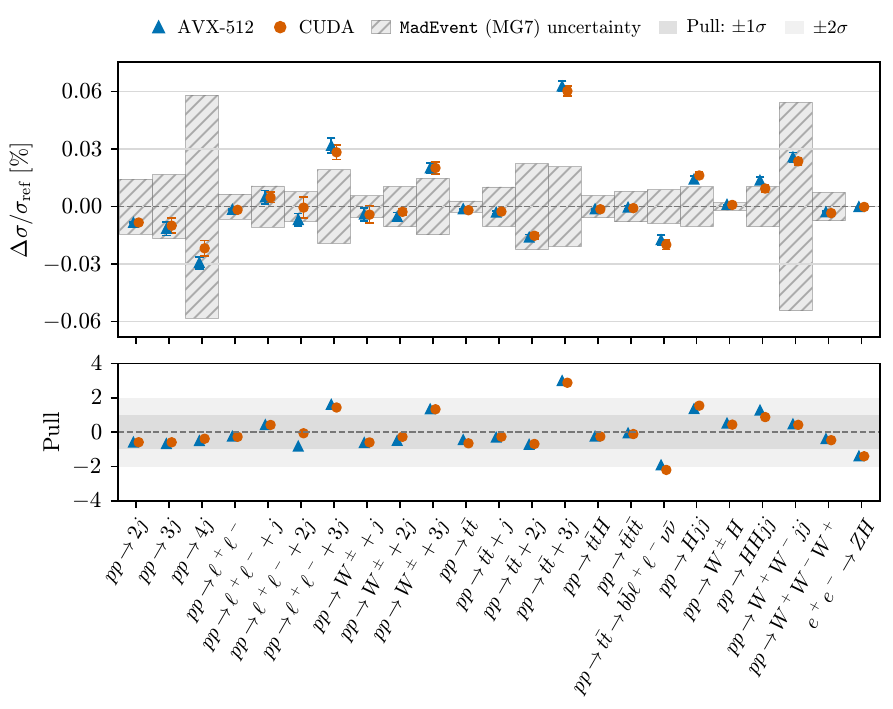}
    \caption{Cross sections of \mg{}, with AVX-512 on the \acr{CPU} and CUDA on the \acr{GPU}, compared with those of \madevent{} (MG7), $\sigma_{\mathrm{ref}}$. Each cross section is the mean over ten seeds, and $u_{\mathrm{\mg{}}}$ and $u_{\mathrm{ref}}$ are the statistical uncertainties of these means, as defined in the text. Upper panel: relative difference $\Delta\sigma/\sigma_{\mathrm{ref}}$, with $\Delta\sigma=\sigma_{\mathrm{\mg{}}}-\sigma_{\mathrm{ref}}$. The error bars give $u_{\mathrm{\mg{}}}$ and the hatched boxes $u_{\mathrm{ref}}$. Lower panel: pulls $P=\Delta\sigma/\sqrt{u_{\mathrm{\mg{}}}^2+u_{\mathrm{ref}}^2}$; the grey bands mark $|P|\leq1$ and $|P|\leq2$.}
    \label{fig_gpu_benchmark_cross_sections}
\end{figure}

\paragraph{Validation}
\Cref{fig_gpu_benchmark_cross_sections} compares the cross sections of \mg{} with those of \madevent{} (MG7).
The cross section of each generator is the mean over its ten seeds. Its uncertainty is the larger of two estimates: the one propagated from the uncertainties reported by the runs, and the standard error of the mean obtained from the spread of the seeds.
The two estimates agree within the precision expected from ten seeds: the ratio of the second to the first has a median of $0.96$, and lies between $0.6$ and $1.6$ for \mg{} and between $0.4$ and $1.8$ for the reference.
The pull of a process is the difference of the two cross sections divided by their uncertainties added in quadrature.
Both devices are compared with the same reference, whose uncertainty dominates; their pulls are therefore close to each other.
The cross sections of \mg{} agree with those of the reference within $0.1\%$ for all processes, with a median difference below $0.01\%$.
Even if the pulls are compatible with statistical fluctuations, the largest pull for $pp\to t\bar t+3j$, and that of $pp\to\ell^+\ell^-+3j$, point to a bias of the \madevent{} (MG7) reference for these two processes.\footnote{For $pp\to t\bar t+3j$, the difference is traced to the $qg\to t\bar t ggq$ subprocesses. For $ug\to t\bar t ggu$, a dedicated run with the matrix elements of \pyamplicol{}, integrated with \texttt{VEGAS} in \madspace{}, confirms the cross section of \mg{} at the $2\times10^{-4}$ level. For the full process, \madspace{} with \texttt{VEGAS} in place of \madnis{} confirms it at the $1\times10^{-4}$ level.}
When the reference is not run in gridpack mode, it gives cross sections larger by $0.040\%$ for $pp\to t\bar t+3j$ and $0.059\%$ for $pp\to\ell^+\ell^-+3j$, with uncertainties of $0.022\%$ and $0.025\%$.
Against these values, the four pulls range from $-1.9$ up to $2.5$.
Without these two processes, $\chi^2/\mathrm{dof}=15.0/21$ for AVX-512 and $14.8/21$ for CUDA.
Combining these pulls with those of the other processes leads to $\chi^2/\mathrm{dof}=24.1/23$ ($p=0.40$) for AVX-512 and $23.4/23$ ($p=0.44$) for CUDA.
The AVX-512 and CUDA cross sections agree with each other within $0.008\%$ for all processes, as expected from their statistical uncertainties ($\chi^2/\mathrm{dof}=21.6/23$).

\begin{figure}[tp]
    \centering
    \includegraphics[width=0.88\textwidth]{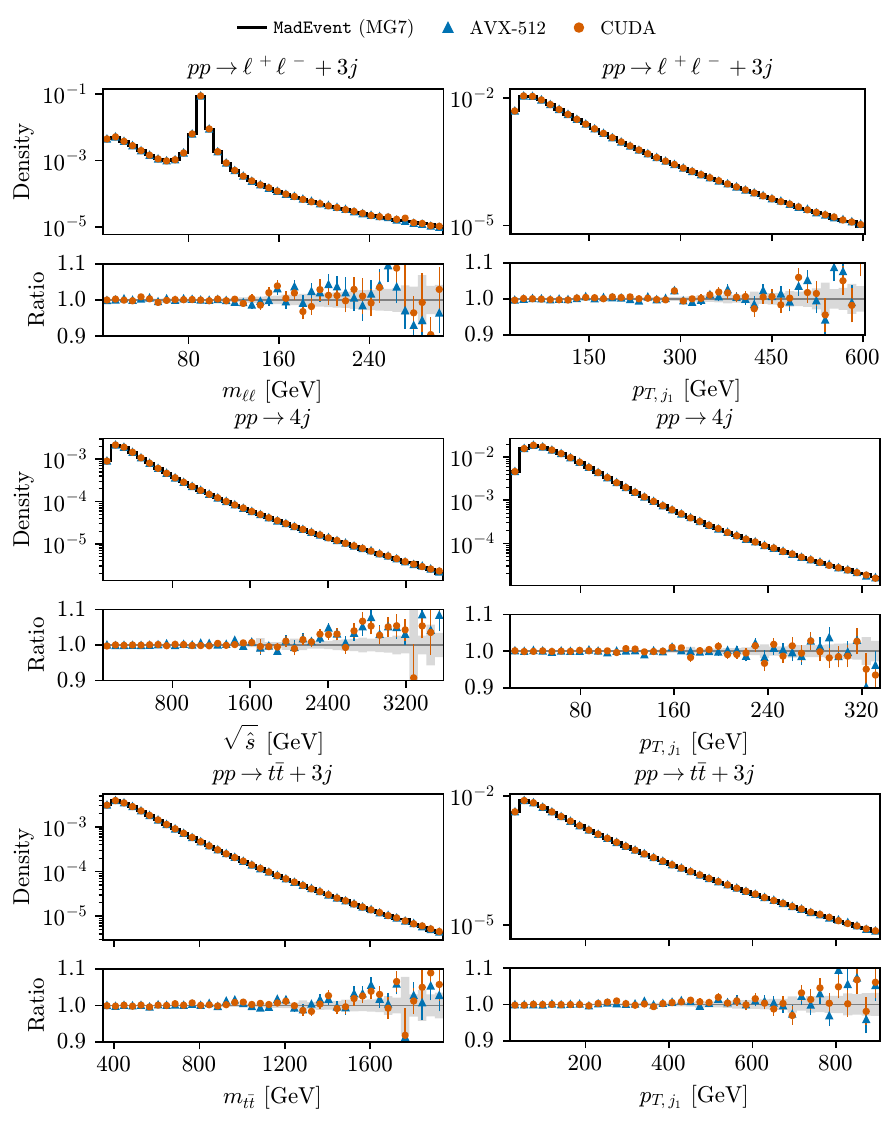}
    \caption{Normalised distributions of two observables in each of three processes, for \mg{} with AVX-512 and CUDA, from $10^7$ events each, and for \madevent{} (MG7): the invariant mass of the lepton pair and the transverse momentum of the leading jet in $pp\to\ell^+\ell^-+3j$, the partonic centre-of-mass energy and the transverse momentum of the leading jet in $pp\to 4j$, and the invariant mass of the $t\bar t$ pair and the transverse momentum of the leading jet in $pp\to t\bar t+3j$. The \madevent{} (MG7) samples have $8.6\times10^6$ events for $pp\to\ell^+\ell^-+3j$, $1.4\times10^7$ for $pp\to 4j$ and $7.2\times10^6$ for $pp\to t\bar t+3j$. The 40 bins span the \madevent{} (MG7) sample up to its $99.9\%$ quantile, and the distributions are normalised to unit area within them. The lower panels show the ratios to \madevent{} (MG7), with its statistical uncertainty as the shaded band.}
    \label{fig_gpu_benchmark_distributions}
\end{figure}

The normalised distributions agree as well.
A $\chi^{2}$ test performed on 120 distributions of the tested processes, using 30 bins with equal \madevent{} (MG7) population, gives a median $\chi^2/\mathrm{dof}$ of $1.00$ for AVX-512 and $0.97$ for CUDA, against $0.98$ expected for 29 degrees of freedom.
\Cref{fig_gpu_benchmark_distributions} shows two distributions for each of $pp\to\ell^+\ell^-+3j$, $pp\to 4j$ and $pp\to t\bar t+3j$.
The ratios are flat within the statistical uncertainties, except in the tails of $\sqrt{\hat s}$ in $pp\to 4j$ and of $m_{t\bar t}$ in $pp\to t\bar t+3j$, where \mg{} is above \madevent{} (MG7) by up to about $5\%$, one to two standard deviations of the single bins.
This can be either a pure statistical fluctuation or the indication of a further bias in the tails of \madevent{} (MG7), beyond those corrected in \cref{appendix_madevent_ps}.

\paragraph{Performance}
\Cref{fig_gpu_benchmark_scaling} shows how the throughput depends on the size of the sample, for six processes.
On the \acr{CPU}, \mg{} reaches its plateau at a few million events, while on the \acr{GPU} it keeps growing up to $2\times 10^7$ events.

\begin{figure}[t]
    \centering
    \includegraphics[width=\textwidth]{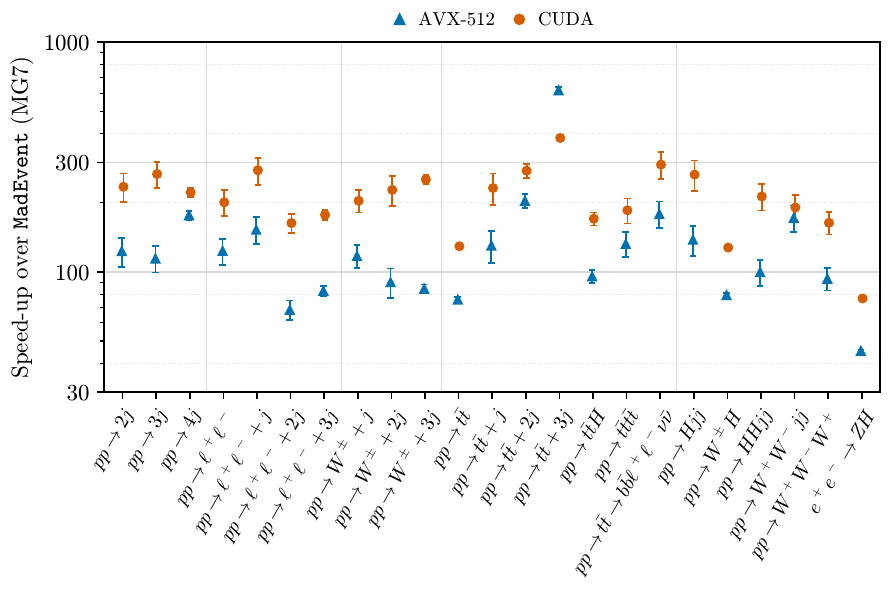}
    \caption{Ratio of the throughput of \mg{}, with AVX-512 on a \acr{CPU} node and with CUDA on one \acr{GPU}, to that of \madevent{} (MG7) on an identical \acr{CPU} node. The hardware, the sample sizes and the definition of the throughput are given in the text. Means over ten seeds; the error bars combine the standard errors of the two means in quadrature.}
    \label{fig_gpu_benchmark_speedup}
\end{figure}

\Cref{fig_gpu_benchmark_speedup} shows the ratio of the throughput of \mg{} to that of \madevent{} (MG7).
On the tested hardware, \mg{} with AVX-512 is $45$ to $180$ times faster than this reference for 21 processes, $200$ times faster for $pp\to t\bar t+2j$, and $620$ times faster for $pp\to t\bar t+3j$.
The largest gain is thus at the highest multiplicity, where the matrix elements are the most expensive and \madnis{} improves the most on the unweighting efficiency of \texttt{VEGAS} (\cref{subsection_madmatrix,subsection_madnis}), although $pp\to\ell^+\ell^-+3j$ and $pp\to W^\pm+3j$, with gains of $83$ and $84$, show that the multiplicity alone does not determine the gain.
With a single H100 \acr{GPU}, the gain is $77$ to $290$ for all processes but $pp\to t\bar t+3j$, for which it is $380$.
The \acr{GPU} is faster than the 95 \acr{CPU} cores for all processes but $pp\to t\bar t+3j$, by a factor $1.1$ to $3.0$, while it is $38\%$ slower for that process.
Work in progress shows a further gain of a factor four in the \acr{GPU} throughput. It is under validation and will be delivered with version 1.1 of \mg{}.
The two devices are compared as available on the two nodes, one \acr{GPU} with 23 host cores against 95 \acr{CPU} cores, without a normalisation to their cost or power consumption.

%% file: sub_amplicol.tex
\subsection{Event generation with the AmpliCol method}
\label{subsection_amplicol}
\contributors{Rikkert Frederix, Theo Heimel, Timea Vitos}

At high multiplicity, event generation slows down for two reasons: the
full-colour matrix element is expensive to evaluate, and it is hard to
integrate, since its peaks follow the propagators of factorially many
diagrams and colour flows, which a set of phase-space channels can
only approximate (\cref{subsection_lo_intro}).
\amplicol{}~\cite{Frederix:2024uvy,Frederix:2026ejl} separates the two
problems in a two-step event generation. Unweighted events are first
generated with the \acr{LC} approximation of the matrix
element, which is fast to evaluate and simple enough to be integrated
efficiently, and are then reweighted to full colour, with a secondary
unweighting if events of equal weight are needed. Since the \acr{LC}
approximation follows the full-colour matrix element closely over the
whole phase space, the full-colour matrix element has to be evaluated
for less than twice as many phase-space points as there are events.

\paragraph{\acr{LC} integration}
At \acr{LC}, the colour sum of \cref{eq_matrix_elements_coloursum} in the
trace basis keeps only its diagonal terms,
\begin{equation}
  \sum_{\sigma,\sigma'}\mathcal{A}_\sigma^{*}\,C_{\sigma\sigma'}\,\mathcal{A}_{\sigma'}
  \;\longrightarrow\;
  \sum_{\sigma}  C^{\rm LC}_{\sigma\sigma}\,|\mathcal{A}_\sigma|^2\,,
  \label{eq_amplicol_lc}
\end{equation}
where $C^{\rm LC}_{\sigma\sigma}$ is the leading term of $C_{\sigma\sigma}$ in $1/N_c$.
Each term is integrated as a separate channel, the colour ordering
taking the place of the diagram in the multi-channel decomposition of
\cref{eq_lo_intro_decomposition}.\footnote{For two or more quark lines
of different flavours, all the diagonal terms are kept, although half
of them start only at \acr{NLC}~\cite{Frederix:2021wdv}.}
The sum over the colour orderings is thus performed by the Monte Carlo integration itself, a phase-space point being evaluated for one ordering only: this is what is called colour sampling in this paper.
Channels related by the exchange of identical final-state particles
have the same integral, so that the number of channels to be
integrated grows only polynomially with the
multiplicity~\cite{Frederix:2021wdv}.  Each channel is fast to
evaluate: the amplitude of one colour ordering is computed recursively
(\cref{subsection_recursion}) and summed explicitly over the
helicities, which at these multiplicities gives a smaller variance
than helicity sampling. Its peaks follow the antenna structure of the
colour-ordered amplitude, i.e.\ the invariants of the pairs of
particles that are adjacent in the colour ordering, as is explicit in
the Parke--Taylor form of the maximally helicity-violating
amplitudes~\cite{Parke:1986gb}. The phase space of a channel is
therefore generated sequentially along its colour ordering, with
$2\to3$ building blocks that take these invariants, together with the
momentum transfers to the incoming partons, as integration
variables~\cite{Byckling:1969luw}: the $(\tilde s,t)$ mapping
of \madspace{} (\cref{subsection_madspace}). For massless \acr{QCD}
processes, this gives primary unweighting efficiencies,
\cref{eq_lo_intro_unweighting_efficiency}, from the per cent level for
$2\to4$ to the per mille level for $2\to7$, with at most $10^{-3}$ of
the cross section in overweight events,
\cref{eq_lo_intro_truncation}~\cite{Frederix:2024uvy,Frederix:2026ejl}.
Each unweighted event is then assigned one helicity configuration,
with a probability proportional to its contribution to the \acr{LC} matrix
element.

\paragraph{Reweighting to full colour}
The \acr{LC} events are reweighted with
\begin{equation}
  r_{\rm LC\to FC}=
  \frac{\sum_{\sigma,\sigma'}\mathcal{A}_\sigma^{*}\,C_{\sigma\sigma'}\,\mathcal{A}_{\sigma'}}
       {\sum_{\sigma}C^{\rm LC}_{\sigma\sigma}\,|\mathcal{A}_\sigma|^2}\,,
  \label{eq_amplicol_reweight}
\end{equation}
evaluated at the momenta and for the helicity configuration of the
event, with all the colour orderings in both the numerator and the
denominator. The numerator requires all the partial amplitudes at
fixed helicity and the full colour sum. These factors have a small
spread. The secondary unweighting, which accepts an event with
probability $r_{\rm LC\to
  FC}/r_{\rm max}$, with $r_{\rm max}$ the largest factor of the
sample, keeps 40 to 95\% of the events for processes with at least
four coloured particles, the lowest fractions being found at the highest multiplicities. If the weighted events are kept instead,
their Kish factor, \cref{eq_lo_intro_kish}, stays above 0.975 for all
the processes considered here. The reweighting could
also proceed in two steps, first to \acr{NLC} and
then to full colour, which reduces the number of full-colour
evaluations when these dominate~\cite{Frederix:2024uvy}.

\paragraph{Integration into \mg{}}
\pyamplicol{} exposes the \acr{LC} and full-colour matrix elements to \madspace{} through the
\umami{} interface, the same C interface through which \madspace{} loads
the \madmatrix{} matrix elements. The
phase-space sampling, the \madnis{} training, the unweighting and the
gridpacks are therefore shared by both kinds of matrix elements.
Their main difference is in the phase-space construction, where \amplicol{} processes build one integration channel per colour ordering using the $(\tilde s,t)$ mapping implemented in \madspace{}, and in the second re- or unweighting step.
\pyamplicol{} builds two \umami{} libraries that are shared by all flavours of a process. The first one wraps the evaluation of the helicity-summed \acr{LC} matrix element. The reweighting to full colour,
\cref{eq_amplicol_reweight}, is a second \umami{} library which returns
$r_{\rm LC\to FC}$ for the momenta, flavours and helicity of an event.
In \mg{}, the \acr{LC}-unweighted events are kept in memory, and the reweighting and
secondary unweighting run as a second pass once a sufficient batch size is reached.

\paragraph{Performance}
\begin{figure}[t]
\centering
    \includegraphics[width=\linewidth]{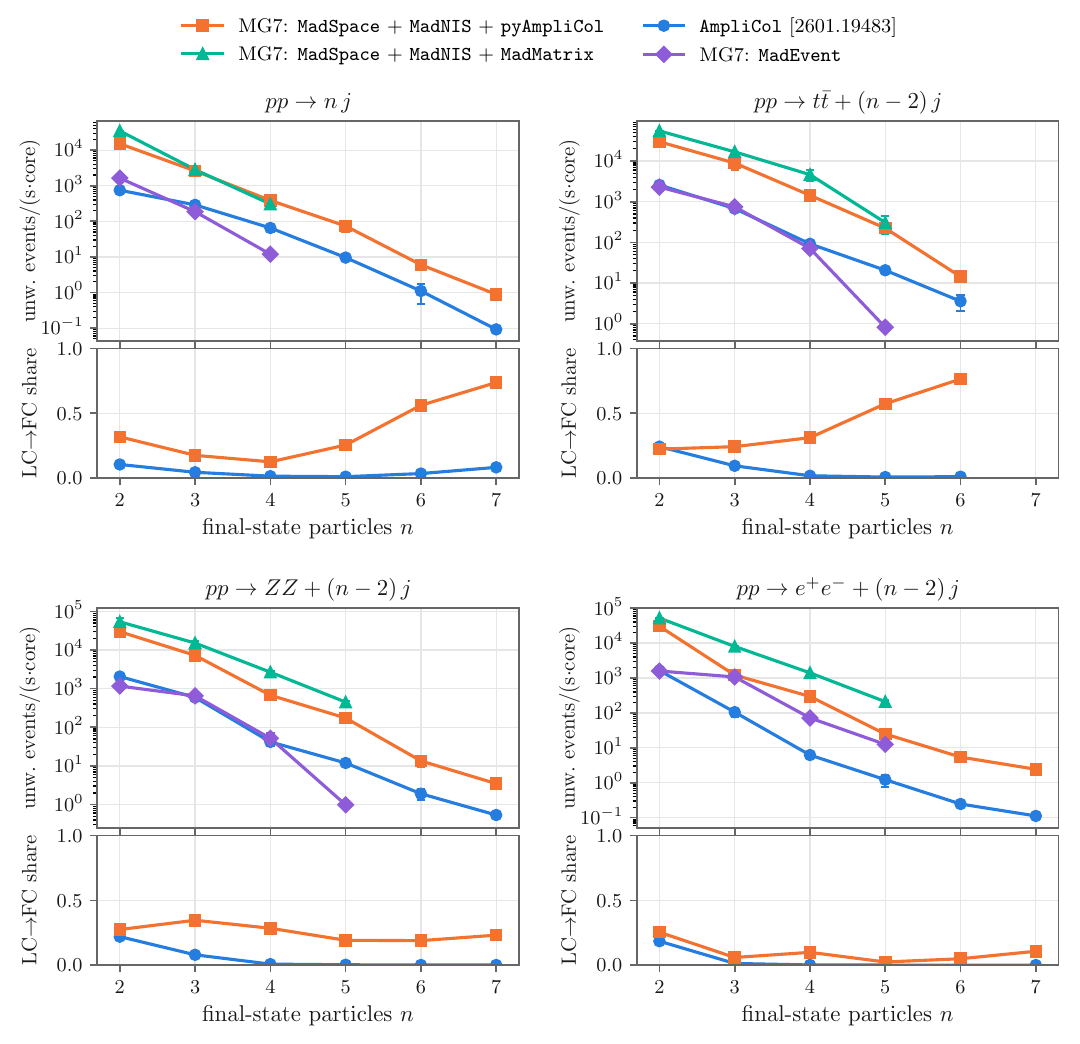}
    \caption{Throughput of unweighted full-colour events on a single \acr{CPU} core, as a function of the number of
      final-state particles $n$, for multi-jet (top left), $t\bar t$+jets
      (top right), $ZZ$+jets (bottom left) and $e^+e^-$+jets (bottom
      right) production at $\sqrt{s}=13\,\mathrm{TeV}$. The original \fortran{}
      implementation of \amplicol{} is compared with its implementation in
      \mg{} based on \pyamplicol{}, \madspace{}, and \madnis{}, and with the \mg{} event generation with full-colour
      \madmatrix{} matrix elements.
      As a baseline, we show the event generation with \madevent{}, run on
      a single core from a pre-generated gridpack.
      Upper panels: events per second,
      including the \acr{LC} generation, the reweighting to full colour
      and the secondary unweighting for \amplicol{}. Lower panels: fraction
      of the run time spent in the reweighting and the secondary
      unweighting. The error bars, where visible, show the standard deviation of five runs.}
    \label{fig_amplicol_performance}
\end{figure}

We compare three ways of generating unweighted full-colour events:
the original \fortran{} implementation of
\amplicol{}~\cite{Frederix:2024uvy,Frederix:2026ejl}, its implementation
in \mg{} described above, and the default \mg{} event
generation with the full-colour matrix elements of \madmatrix{}. The latter two
are both based on \madspace{} and use \madnis{} to improve their unweighting efficiencies.
As a baseline, we also show the event generation with \madevent{} (MG7), using
full-colour matrix elements, for the same processes as \madmatrix{}. We allow for an overweight
fraction, \cref{eq_lo_intro_truncation}, of up to 1\% for the \madevent{} runs, see \cref{appendix_madevent_ps},
while the other event generators keep a smaller fraction of the cross section in overweight events.
\Cref{fig_amplicol_performance} shows the event throughput, i.e.\ the number
of unweighted full-colour events generated per second on a single core,
for multi-jet, $t\bar t$+jets, $ZZ$+jets and $e^+e^-$+jets production
at the \acr{LHC} at $\sqrt{s}=13\,\mathrm{TeV}$, as a function of the number $n$
of final-state particles. All results use the
\texttt{NNPDF23\_lo\_as\_0130\_qed} \acr{PDF} set~\cite{Ball:2012cx,Ball:2013hta}, with renormalisation
and factorisation scales equal to half the sum of the transverse masses
of the final-state particles. Jets have $p_T>20\,\mathrm{GeV}$, $|\eta|<5$ and
$\Delta R_{jj}>0.4$. Charged leptons have $p_T>10\,\mathrm{GeV}$, $|\eta|<2.5$,
$\Delta R_{\ell\ell}>0.4$ and $\Delta R_{j\ell}>0.4$. The top quarks and
$Z$ bosons are not decayed.
We restrict the processes to flavour configurations with two or fewer quark lines.
All timings are recorded on a single core of an
AMD EPYC 7452 \acr{CPU} and are averaged over five runs; the error bars of
\cref{fig_amplicol_performance}, where visible, show the standard deviation of these runs. The timings include the \acr{LC} generation, the reweighting and
the secondary unweighting. The throughput counts the events that
survive the secondary unweighting. The lower panels of
\cref{fig_amplicol_performance} show the fraction of the run time spent
in the reweighting and the secondary unweighting. Both \mg{} and \madevent{} are run in their gridpack mode, the five runs executing the same gridpack, while the \fortran{} implementation of \amplicol{} has no such mode.
The \mg{} gridpacks are created with \madnis{} trainings of $10^5$ iterations. We compute the throughputs from samples of $10^5$ events, or
$2\times10^4$ for high-multiplicity processes where the generation time would be prohibitive for a single-core benchmark.

With both implementations of \amplicol{}, the throughput drops roughly exponentially, by a
similar factor of about 5--7 per additional particle on average, much more mildly than the factorial growth of
the full-colour matrix element would suggest.
The \madevent{} throughput lies about one order of magnitude below that of \mg{} with \amplicol{} at $n=2$.
It falls faster with the
multiplicity, so that at $n=5$ the gap grows to a factor 180 for
$ZZ+3j$ and 270 for $t\bar t+3j$.
For $e^+e^-$+jets the gap stays smaller, and vanishes at $n=3$. This comparatively high throughput of \madevent{} is likely an artefact of the larger overweight truncation allowed for its runs, which is nevertheless representative of the way \madevent{} is run in practice.
\mg{} generates \acr{LC} events 7--50 times faster than the \fortran{} implementation of \amplicol{},
owing to the \madnis{} integration which
reaches primary unweighting efficiencies from 72--96\% for $n=2$ down to
0.5\% for $pp\to7j$. Because of the fast vectorised matrix elements from \pyamplicol{},
the neural network evaluation for the \madnis{} sampling becomes the dominant per-event cost
for \acr{LC} generation, resulting in lower weighted-event throughput but higher unweighted-event throughput.
The higher \acr{LC} throughput in \mg{} increases the \acr{CPU}-time share of the second unweighting pass.
In addition, the \fortran{} code reuses redundant parts of the \acr{LC} and full-colour computation during the reweighting
pass more efficiently, defining a handle for future improvements of the second pass in the \mg{} implementation.
The overall throughput of \mg{} is 7.7 times
higher than that of the \fortran{} code for $pp\to5j$ and 9.6 times higher
for $pp\to7j$, where \mg{} generates 0.89 events per second on a single
core, compared with 0.092 for the \fortran{} code.
With \madmatrix{}, the
throughput is higher than with \amplicol{} by a factor 1.4--8 at almost all
multiplicities we could train.
The two exceptions are $pp\to3j$, where the two throughputs are equal within 10\%,
and $pp\to4j$, where the throughput with \madmatrix{} is 20\% lower. The higher throughput with \madmatrix{} is a consequence of the \madnis{} sampling cost that dominates
the fast \acr{LC} matrix element at low multiplicities, and of the reduction in
overall unweighting efficiency due to the loss of up to 60\% of the events in the second
unweighting pass. The break-even point where the cost of the full-colour matrix element becomes dominant is reached
at $pp\to4j$ and $pp\to t\bar t+3j$, and both event generation and \madnis{} training cost quickly
become prohibitive beyond that point.
The two implementations of leading-order event generation in \mg{} are therefore complementary.

\paragraph{Outlook}
The initial release of \mg{} already contains a fully functional
implementation of \amplicol{}, and several improvements will follow.
These include a more efficient evaluation of the full-colour matrix elements and a lower overhead per event in computing the reweighting factor, which will result in additional speed-ups for high multiplicities, where reweighting takes most of the run time. On the phase-space sampling side, subprocesses with more than two
quark lines are not yet handled efficiently in the \acr{LC} generation, and the up-front \madnis{} training cost will be
lowered by sharing the network weights more effectively between
integration channels. Furthermore, we will add more extensive
support for \acr{BSM} processes and validate them. Finally, the exact
reweighting can be replaced by neural surrogates of the reweighting
factors~\cite{Villadamigo:2025our}, so that the full-colour matrix
element needs to be evaluated for a smaller fraction of the events.

%% file: sub_mlm.tex
\subsection{MLM merging}
\label{subsection_mlm}
\contributors{Rikkert Frederix, Theo Heimel, Olivier Mattelaer}

The cross section computed from a leading-order matrix element with $n$
resolved final-state partons is \emph{inclusive} with respect to further \acr{QCD}
radiation: it does not include the probability that no additional resolved
emission takes place, and collinear initial-state radiation is summed over in
the evolution of the parton densities. It therefore approximates the cross
section of $n$ \emph{or more} jets, rather than that of exactly $n$ jets. The
parton shower makes that radiation
explicit without changing the cross section, which it spreads over final
states with $n$, $n+1$, \ldots\ jets. When samples of different parton
multiplicities are showered and added, the same final state is therefore
reached from several samples and is counted more than once: after the
shower, an event with exactly one jet can originate from the sample of zero
partons with a single emission from the shower, or from the sample of one
parton with no emission from the shower.
Multi-jet merging removes this overlap with a resolution scale, the merging
scale $Q_{\rm cut}$: jets above it are described by the matrix elements and
radiation below it by the shower, and every sample but the one of highest
multiplicity is made \emph{exclusive}, i.e.\ free of additional jets above
$Q_{\rm cut}$, by a Sudakov suppression. These jets are defined by the merging
prescription itself, through its resolution measure and $Q_{\rm cut}$, and are
in principle independent of the jet definition used in the analysis of the
merged sample, which can be chosen freely.

{\emergencystretch=2em
Several prescriptions achieve this at leading order.
\acr{CKKW}~\cite{Catani:2001cc,Krauss:2002up} reweights the matrix-element events by
analytic Sudakov form factors, while
CKKW-L~\cite{Lonnblad:2001iq,Lavesson:2005xu,Lonnblad:2011xx} and the
pseudo-shower approach~\cite{Mrenna:2003if} obtain the Sudakov suppression from
trial showers. The \mlm{} prescription~\cite{Mangano:2002ea,Mangano:2006rw} needs
no trial showers: the events are showered once, and those whose jets do not
match the matrix-element partons are rejected. A comparison for $W$+jets
production~\cite{Alwall:2007fs} found the differences between these
prescriptions to be at the level expected from tree-level matrix elements
merged with leading-logarithmic showers. A detailed comparison of the
algorithms, for the $\mathcal{O}(\alpha_s)$ correction to $e^+e^-\to q\bar q$,
can be found in ref.~\cite{Lavesson:2007uu}. These prescriptions have been
extended to \acr{NLO}, notably in \fxfx~\cite{Frederix:2012ps}
(\cref{subsection_fxfx}), MEPS@NLO~\cite{Hoeche:2012yf} and
UNLOPS~\cite{Lonnblad:2012ix}.
\par}

For leading-order predictions, \mg\ provides the \mlm{} prescription in the
$k_T$-jet variant introduced in \madevent{}~\cite{Alwall:2007fs} and available
in \mgamc~\cite{Alwall:2014hca}, fully re-implemented in \madspace{}.
It proceeds in three steps: the clustering of the matrix-element event into a
shower-like history; the correction of the matrix element for the scales of
that history, which enters the event generation itself; and, after the shower,
the matching of the jets to the matrix-element partons, whose rejection rate
supplies the Sudakov suppression.
Prescriptions implemented entirely within the shower, such as the CKKW-L
merging of \pythia{}8, are supported as well: \mg{} applies the corresponding
merging-scale cut at the generation and writes the standard event file they
require.

\paragraph{Clustering and scale corrections}
Samples are generated for the core process with $n=0,\ldots,N$ additional
\acr{QCD} partons, separated by at least the generation cut $Q_{\rm cut}^{\rm ME}$ in
the $k_T$ measure~\cite{Catani:1993hr,Ellis:1993tq}.
Each matrix-element event is clustered backwards into a shower-like history,
by merging at each step the pair with the smallest $k_T$ distance, resonances
first, down to the $2\to2$ core process. Only the pairs that correspond to a
propagator of a Feynman diagram of the process can be merged, so that the
history is one the process could have produced.
The light partons emitted at the \acr{QCD} branchings of this history are the
\emph{merging jets}, those that the matching after the shower will look for;
the quarks of a $W$ decay or the tagging jets of vector-boson fusion are not
among them.
The event is then reweighted with the scales of this history,
so that its dependence on $\alpha_s$ and on the parton densities matches the
one the shower would produce for the same branchings. Each \acr{QCD} branching
contributes one power of $\alpha_s$ evaluated at its own scale (or all of them
at the geometric mean of the branching scales, a difference of higher order),
and the parton densities are re-evaluated along the initial-state branchings
of each beam.
The correction multiplies the matrix element in the integrand, so that the
events are unweighted as usual, and an event in which a merging jet is emitted
below $Q_{\rm cut}^{\rm ME}$ is discarded.
Both \mgamc{} and \mg{} apply this test to the merging jets only, so a parton produced at
an electroweak vertex, such as a tagging jet of vector-boson fusion, is never
vetoed.

\paragraph{Jet matching}
Each outgoing parton is written in the event file with the scale of the hardest
branching along its parton line, the scale at which that line was produced, and
\pythia{}8~\cite{Bierlich:2022pfr}, the shower supported at present, starts its
radiation at that scale.
After the shower, the final-state partons are clustered with the $k_T$
algorithm at the merging scale $Q_{\rm cut}$.
This scale lies strictly above $Q_{\rm cut}^{\rm ME}$, since the shower changes the momenta of the jets through recoil and through radiation that leaks out of them.
The event is kept only if the jets and the merging jets match one to
one; for $n=N$, additional jets softer than the softest parton are allowed.
The samples with $n<N$ are thus exclusive above $Q_{\rm cut}$, the sample with
$n=N$ inclusive, and the merged prediction is independent of
$Q_{\rm cut}^{\rm ME}$, provided that $Q_{\rm cut}$ lies sufficiently above it.
The rejection supplies the Sudakov suppression: restricting ourselves to
final-state radiation, an event with $n<N$ partons is accepted with probability
\begin{equation}
  P_{\rm acc} \simeq \prod_{\ell\,\in\,{\rm external}}
  \Delta_{f_\ell}(t_\ell,Q_{\rm cut})\,,
  \quad
  \Delta_f(t_1,t_0) = \exp\left[-\int_{t_0^2}^{t_1^2}\frac{\mathrm{d}q^2}{q^2}
  \int\mathrm{d}z\;\frac{\alpha_s(q)}{2\pi}\sum_{b,c}P_{f\to bc}(z)\right]\,,
  \label{eq_mlm_sudakov}
\end{equation}
where $\Delta_f(t_1,t_0)$, the Sudakov form factor, is the probability that a
parton of type $f$ does not branch between the scales $t_1$ and $t_0$, the
integration over the momentum fraction $z$ being restricted to the resolvable
emissions, $P_{f\to bc}$ are the splitting functions and $t_\ell$ is the production scale of the external parton $\ell$.
The radius $R$ of the clustering measure (\texttt{jet\_radius}, set to 1 for the results below) is passed on to
\pythia{}8 as \texttt{JetMatching:coneRadius}, so that the showered jets are
matched with the measure the events were clustered with.

\paragraph{Implementation}
In \mgamc{}, the clustering and the scale corrections are \fortran{} routines
called for every event from the integrand of \madevent{}, which read the
resonance structure and the diagram to follow off the integration channel.
In \mg{}, they are part of \madspace{}: the propagator content of all the
diagrams of a subprocess is compiled once into a state machine, which is walked
for every event in the same batched form and on the same backend, \acr{CPU} or
\acr{GPU}, as the matrix element.
The set of diagrams compatible with the history shrinks at every step, so that
the history and the diagrams it belongs to are known at the end without any
reference to the integration channel, and the merging no longer ties the
phase-space sampling to the clustering.
The conventions that were hard-coded in \madevent{} (e.g.\ the clustering distance of
a pair with one massive parton and the
scales of the core process) are now options, and two sets of them define two
modes.\footnote{The mode is selected with \texttt{set mlm madevent} or
\texttt{set mlm mg7} at the launch question; \texttt{mg7} is the default.}

\paragraph{\madevent{} mode}
This mode reproduces the construction of \mgamc{} step by step.
The distance of a massless--massive pair is the transverse mass of the massless
parton. The history is built over all the diagrams, unless the diagram drawn
with probability $|\mathcal{M}_i|^2/\sum_j|\mathcal{M}_j|^2$
(\cref{eq_lo_intro_alpha_amplitude}) gives a different number of merging
jets, in which case the event is reclustered along that diagram alone, as
\madevent{} reclusters along its integration channel. The scales of the
core process follow the parton line of each beam, with one factorisation scale
per beam, read off the last clusterings of its parton line, and $\muR$ the
geometric mean of these scales.
The per-diagram weights come with the evaluation of the matrix element.
When every diagram carries the same power of $\alpha_s$, the weight at the
scales of the chosen history follows from that evaluation through the ratios
of $\alpha_s$ and of the parton densities, so the matrix element is evaluated
once per event. Only a process that mixes powers of $\alpha_s$, such as gluon
fusion together with vector-boson fusion, needs a second evaluation.

\paragraph{\texttt{mg7} mode}
This mode differs from the \madevent{} mode in three choices.
The distance of a massless--massive pair is the clustering scale of the
\fxfx{} implementation (\cref{subsection_fxfx}), so that the \acr{LO} and
\acr{NLO} mergings share one measure.
The diagram along which an event is reclustered, when it gives a different
number of merging jets than the history built over all the diagrams, is drawn
from the momenta alone instead of the squared amplitudes. Its probability is
proportional to the product over its propagators of
$(|p^2|+m^2)/[(p^2-m^2)^2+m^2\Gamma^2]$, where $p$, $m$ and $\Gamma$ are the
momentum, the mass and the width of the propagator. A diagram in which a gluon, a photon, a $Z$ or a Higgs
boson would join two external fermions of different flavour is never drawn.
Nothing is then required from the matrix element but its value, so that the
same clustering can also run with the colour-ordered amplitudes of \amplicol{}
(\cref{subsection_amplicol}), which are not organised by diagram. This support
is under validation.
The renormalisation scale of the core process is read off the whole history
rather than off the beam lines, in the spirit of the \fxfx{} merging: $\muR$ is
the geometric mean of all the
clustering scales, the electroweak ones replaced by the largest of all the clustering scales of the history, while $\muF$
and the parton densities of each beam follow its own parton line as in the
\madevent{} mode.

Both modes assume that an internal line is the same particle in all the
diagrams of a subprocess. When it is not, as for $H$+jets with gluon-fusion and
vector-boson-fusion diagrams generated together, \mg{} warns the user and
clusters each event along a single drawn diagram.

\paragraph{Validation}

\begin{figure}[htbp]
    \centering
    \includegraphics[width=0.49\textwidth]{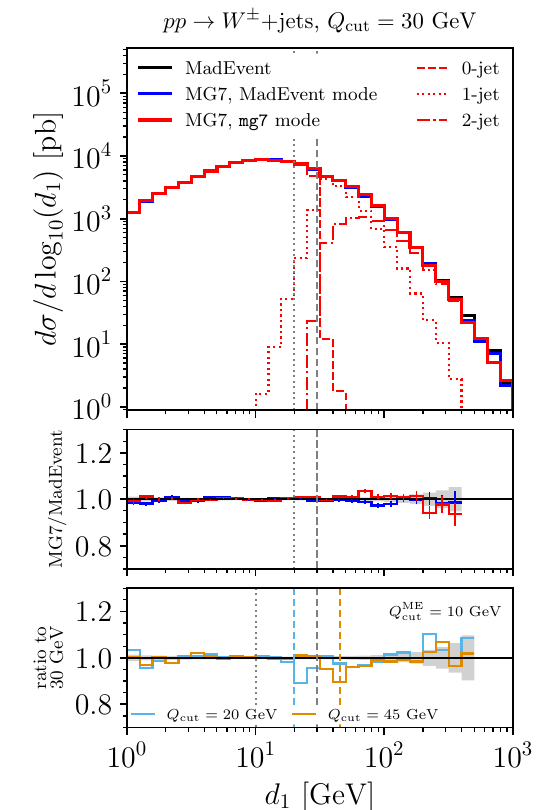}\hfill
    \includegraphics[width=0.49\textwidth]{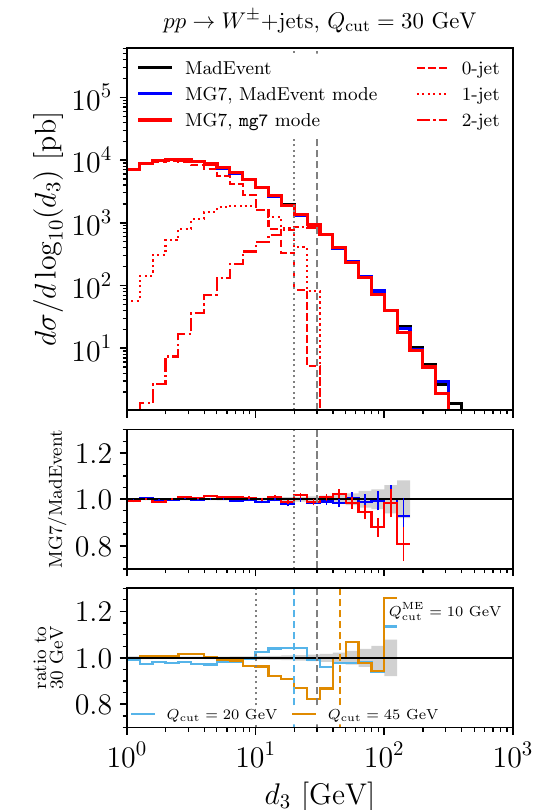}
    \caption{Differential jet rates $d_1$ and $d_3$ for
    $pp\to W^\pm(\to e\nu)$+jets at $\sqrt{s}=13\,\mathrm{TeV}$ with up to two additional
    partons and \mlm{} merging  ($Q_{\rm cut}=30\,\mathrm{GeV}$), showered with \pythia{}8.
    Upper panels: \madevent{} (black), \mg{} in its \madevent{} mode (blue) and
    in its \texttt{mg7} mode, the default (red); the dashed, dotted and dash-dotted
    lines show the contributions to the prediction of the \texttt{mg7} mode of the
    samples with zero, one and two additional partons.
    First ratio panel: the two \mg{} modes over \madevent{}.
    Second ratio panel: the \texttt{mg7} mode with $Q_{\rm cut}=20$ and
    $45\,\mathrm{GeV}$ over $Q_{\rm cut}=30\,\mathrm{GeV}$, for a dedicated matrix-element
    sample generated at $Q_{\rm cut}^{\rm ME}=10\,\mathrm{GeV}$ and showered with each $Q_{\rm cut}$.
    The grey bands show the statistical uncertainty of the reference of each
    ratio panel, and the error bars of the first ratio panel that of the numerator.
    The vertical dashed (dotted) lines indicate the merging scales (the generation cut).}
    \label{fig_mlm_wjets}
\end{figure}

The standard diagnostic of the procedure is the set of differential jet
rates, the distributions of the $k_T$ scale $d_i$, i.e.\ the square root of the $k_T$
distance, at which the showered event passes from $i$
to $i-1$ jets. The merged prediction must be smooth across $Q_{\rm cut}$.
\Cref{fig_mlm_wjets} shows the differential jet rates $d_1$ and $d_3$ for
$W$+jets production at the \acr{LHC}, with the matrix-element samples generated by
\madevent{} (MG7), the \fortran{} \madevent{} output mode of \mg{}, and by \mg{} in its two modes, with the same cuts and parton densities and showered identically. The samples hold $10^6$ events each, generated with $Q_{\rm cut}^{\rm ME}=20\,\mathrm{GeV}$ and the \nnpdf{}2.3 \acr{LO} parton densities, and are showered with \pythia{}8.317, with hadronisation and multiple interactions switched off, and merged with $Q_{\rm cut}=30\,\mathrm{GeV}$ and $R=1$. A ratio is shown only in the bins where both samples have at least 100 effective entries. For the \madevent{} mode, the cross sections after the matching agree
within $0.2\%$, and the ratios of the differential jet rates are compatible with
unity within the statistical uncertainties, with a $\chi^2$ of 23, 31 and 12 for
the 26, 25 and 22 bins of $d_1$, $d_2$ and $d_3$ ($d_2$ is not shown).
This validates the new implementation of the clustering and of the
scale corrections. The generation times of merged samples with \mg{} and with \madevent{} (\mgamc{}~3.5.17) are compared in \cref{tab_madspace_gridpack}.

\begin{figure}[htbp]
    \centering
    \includegraphics[width=0.49\textwidth]{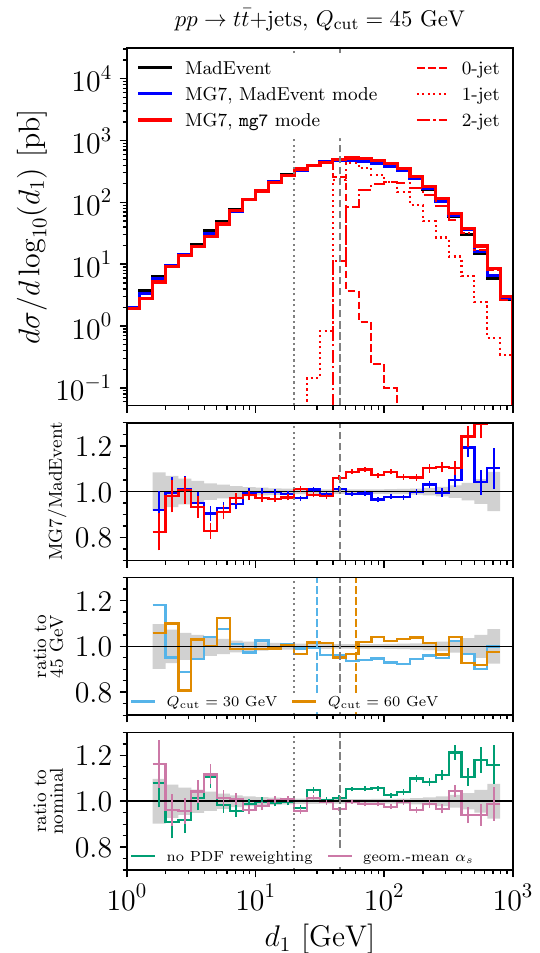}\hfill
    \includegraphics[width=0.49\textwidth]{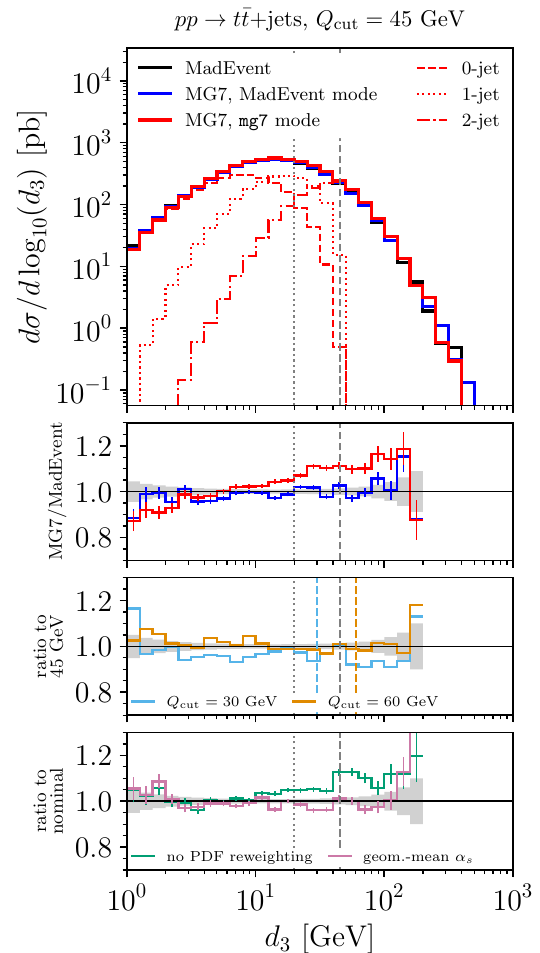}
    \caption{As \cref{fig_mlm_wjets} for $pp\to t\bar t$+jets
    ($Q_{\rm cut}^{\rm ME}=20\,\mathrm{GeV}$, $Q_{\rm cut}=45\,\mathrm{GeV}$,
    $5\times10^5$ events per sample, top quarks undecayed).
    Second ratio panel: the \texttt{mg7} mode with $Q_{\rm cut}=30$ and
    $60\,\mathrm{GeV}$ over $Q_{\rm cut}=45\,\mathrm{GeV}$, showers of the same
    matrix-element events.
    Third ratio panel: the \texttt{mg7} mode without the reweighting of the parton
    densities, and with the strong coupling evaluated at the geometric mean of
    the branching scales instead of node by node, over the nominal \texttt{mg7} mode;
    its error bars show the statistical uncertainty of the numerator.}
    \label{fig_mlm_ttbar}
\end{figure}

The same comparison for $t\bar t$+jets production with
$Q_{\rm cut}=45\,\mathrm{GeV}$, where the core process itself carries two powers
of $\alpha_s$, is shown in \cref{fig_mlm_ttbar}. \mg{} in its \madevent{} mode
agrees with \madevent{} within $0.3\%$ at the matrix-element level and is
$(0.9\pm0.4)\%$ lower after the matching; the differential jet rates agree
within about $2\%$, except for $d_1$ above about $300\,\mathrm{GeV}$, where the \madevent{} mode
is $(9\pm3)\%$ higher.

The same comparisons are made for the \texttt{mg7} mode. For $W$+jets
production (\cref{fig_mlm_wjets}), its cross section after the matching agrees
with that of \madevent{} within $0.2\%$; the contribution of the sample with one additional
parton is $2\%$ higher and that of the sample with two additional partons $2\%$
lower. The differential jet rates agree within about $2\%$, except in
the tails of $d_2$ above $79\,\mathrm{GeV}$ and of $d_3$ above $50\,\mathrm{GeV}$, where the
\texttt{mg7} mode is $(5\pm2)\%$ lower.
For $t\bar t$+jets production (\cref{fig_mlm_ttbar}), the \texttt{mg7} mode is
higher than \madevent{} by $11\%$ at
the matrix-element level, by $4\%$ after the matching and by $9$--$11\%$ in the
differential jet rates above the merging scale. This difference comes from the
renormalisation scale of the core process: the geometric mean of all the
clustering scales is lower than the scale read off the beam lines, so that the
two powers of $\alpha_s$ of the core process are larger. The two choices differ
by terms of higher order in $\alpha_s$.

The dependence on the merging scale is shown in the second ratio panel of
\cref{fig_mlm_wjets} for
$W$+jets production in the \texttt{mg7} mode, with a dedicated sample of matrix-element events
generated at $Q_{\rm cut}^{\rm ME}=10\,\mathrm{GeV}$ and showered with
$Q_{\rm cut}=20$, $30$ and $45\,\mathrm{GeV}$. The cross
section after the matching changes by $-1.4\%$ and $-0.9\%$ with respect to
$Q_{\rm cut}=30\,\mathrm{GeV}$, and agrees with that of \madevent{} within
$0.4\%$ at each of the three merging scales. The differential jet rates change by
up to about $30\%$ in the bins between the merging scales compared and by a few
per cent elsewhere. For $t\bar t$+jets production (second ratio panel of
\cref{fig_mlm_ttbar}), the cross section after the
matching changes by $-3.7\%$ and $+0.4\%$ when $Q_{\rm cut}$ is moved from
$45\,\mathrm{GeV}$ to $30$ and $60\,\mathrm{GeV}$.

The last ratio panel of \cref{fig_mlm_ttbar} illustrates, for the same process in the \texttt{mg7}
mode, the effect of the two ingredients of the scale
corrections. Switching off the reweighting of the parton densities
raises the cross section after the matching by about $4\%$. The differential jet
rates change by at most $2\%$ below the generation cut, where the shower is
responsible for the emissions, and are higher by $6$--$11\%$ above the merging
scale, where the matrix elements are. The choice between the node-by-node and the
geometric-mean evaluation of $\alpha_s$ changes the cross section after the matching by
about $1\%$ and the shapes of the differential jet rates by less than $2\%$, as
expected for a difference of higher order in
$\alpha_s$.

%% file: section_nlo_qcd.tex
\section{NLO QCD and event generation}
\label{section_nlo_qcd}
\label{subsection_nlo_intro}

At \acr{NLO} in \acr{QCD}, \mg, like \mgamc, computes cross sections in two modes: fixed order and matched to parton showers (\acr{NLO}+\acr{PS}) with the \mcatnlo{} method~\cite{Frixione:2002ik}.
At fixed order, it integrates the \acr{NLO} cross section and fills, on the fly, parton-level histograms of infrared-safe observables. These are \acr{NLO} accurate when they are already non-trivial at the Born level; an observable that requires the real emission, such as the transverse momentum of the Born final state as a whole, is described at \acr{LO} only.
With the \mcatnlo{} method, it generates events that can be showered and hadronised: infrared-safe observables keep this accuracy, and the shower adds the resummation of soft and collinear emissions at its own logarithmic accuracy.
Both modes rely on the \acr{FKS} subtraction~\cite{Frixione:1995ms,Frixione:1997np}, as automated in \madfks{}~\cite{Frederix:2009yq}, and on the one-loop amplitudes of \madloop{} (\cref{subsection_loop}).
The extension of the \acr{FKS} method to \acr{NLO} electroweak corrections is presented in \cref{sub_ew_cnlo}.

\paragraph{Born, virtual and real contributions}
For a process with $n$ final-state particles whose Born cross section is of order $\alpha_s^b$, the \acr{NLO} \acr{QCD} corrections are of order $\alpha_s^{b+1}$.
They consist of a virtual contribution, with the same $n$-body kinematics as the Born, and of a real-emission contribution, with one more parton in the final state.
With the notation of \cref{eq_matrix_elements_xsec}, and leaving the sum over the partonic channels implicit, we write
\begin{equation}
\begin{split}
  B(\mathbf{p}_B) &= f_a(x_1,\muF)\, f_b(x_2,\muF)\, \frac{1}{2\hat s}\, \overline{\lvert\mathcal{M}^{(0)}_{n}\rvert^2}\,, \\
  V(\mathbf{p}_B) &= f_a(x_1,\muF)\, f_b(x_2,\muF)\, \frac{1}{2\hat s}\, \overline{2\,\mathrm{Re}\big(\mathcal{M}^{(0)*}_{n}\,\mathcal{M}^{(1)}_{n}\big)}\,, \\
  R(\mathbf{p}_B,\mathbf{p}_{\rm rad}) &= f_a(x_1,\muF)\, f_b(x_2,\muF)\, \frac{1}{2\hat s}\, \overline{\lvert\mathcal{M}^{(0)}_{n+1}\rvert^2}\,,
\end{split}
\label{eq_nlo_intro_bvr}
\end{equation}
where $\mathcal{M}^{(0)}_n$ and $\mathcal{M}^{(0)}_{n+1}$ are the tree-level amplitudes with $n$ and $n+1$ final-state particles and $\mathcal{M}^{(1)}_n$ is the ultraviolet-renormalised one-loop amplitude, all of them evaluated at the renormalisation scale $\muR$, with $x_1$, $x_2$ and $\hat s$ those of the configuration at hand.
Here $\mathbf{p}_B$ is a point of the Born phase space of \cref{eq_matrix_elements_xsec}, with the measure $\mathrm{d}\Phi_B=\mathrm{d}\Phi_n\,\mathrm{d}x_1\,\mathrm{d}x_2$.
The real-emission phase space is parametrised in terms of an underlying Born configuration $\mathbf{p}_B$ and of three radiation variables $\mathbf{p}_{\rm rad}$, with $\mathrm{d}\Phi_{n+1}\,\mathrm{d}x_1\,\mathrm{d}x_2=\mathrm{d}\Phi_B\,\mathrm{d}\Phi_{\rm rad}$.
In \acr{FKS}, these variables are defined in the partonic centre-of-mass frame: the energy $\xi$ of the emitted parton in units of half the centre-of-mass energy, the cosine $y$ of the angle between the emitted parton and the parton it can be collinear to, and the azimuthal angle $\varphi$ of the emitted parton.
Both the virtual contribution $V$ and the integral of $R$ over $\mathbf{p}_{\rm rad}$ are infrared divergent: in dimensional regularisation, $V$ has poles in $1/\epsilon^2$ and $1/\epsilon$, and $R$ diverges when the emitted parton becomes soft ($\xi\to0$) or collinear to another one ($y\to1$).
Their sum is nevertheless finite for infrared-safe observables: the soft and final-state collinear singularities cancel between $V$ and $R$, as guaranteed by the Kinoshita--Lee--Nauenberg theorem~\cite{Kinoshita:1962ur,Lee:1964is}, while the initial-state collinear singularities are absorbed into the \acrpl{PDF}.

\paragraph{Fixed-order \acr{NLO}: subtraction counterterms}
A subtraction method makes the two contributions separately finite, by subtracting from $R$ local counterterms $C$ with the same soft and collinear limits, and by adding back their integral (the integrated counterterm $I$),
\begin{equation}
  \sigma^{\rm NLO} = \int \mathrm{d}\Phi_B \, \big[ B + V + I \big](\mathbf{p}_B)
  + \int \mathrm{d}\Phi_B\, \mathrm{d}\Phi_{\rm rad} \, \big[ R - C \big](\mathbf{p}_B,\mathbf{p}_{\rm rad})\,.
  \label{eq_nlo_intro_fixed_order}
\end{equation}
In \acr{FKS}, the real emission is first split into sectors, each with at most one soft and one collinear singularity, and $C$ is the sum of the soft, collinear and soft-collinear counterterms of each sector, obtained from the corresponding limits of $R$. These counterterms are built from three Born-level objects,
\begin{equation}
  \mathcal{B} = \overline{\lvert\mathcal{M}^{(0)}_n\rvert^2}\,, \qquad
  \mathcal{B}_{kl} = \overline{\big\langle \mathcal{M}^{(0)}_n \big|\, \mathbf{T}_k\cdot\mathbf{T}_l \,\big| \mathcal{M}^{(0)}_n \big\rangle}\,, \qquad
  \tilde{\mathcal{B}} = \overline{\mathcal{M}^{(0)\,\mu}_n\,\mathcal{M}^{(0)\,\nu *}_n}\; \hat k_{\perp\mu}\,\hat k_{\perp\nu}\,.
  \label{eq_nlo_intro_born_blocks}
\end{equation}
The Born $\mathcal{B}$ is the matrix element of $B$ in \cref{eq_nlo_intro_bvr}.
The colour-linked Borns $\mathcal{B}_{kl}$, one for each pair of coloured legs $k$ and $l$, insert the colour charge operators $\mathbf{T}_k\cdot\mathbf{T}_l$ between the Born amplitude and its conjugate; they multiply the eikonal factors of the soft counterterm and of its integral.
The spin-correlated Born $\tilde{\mathcal{B}}$ enters the collinear counterterm of a splitting gluon: the polarisation vector of that gluon is stripped from the Born amplitude, $\mathcal{M}^{(0)}_n=\varepsilon_\mu\mathcal{M}^{(0)\,\mu}_n$, and the open indices are contracted with the unit transverse momentum $\hat k_\perp$ of the splitting with respect to the direction of the parent parton, which gives the azimuthal correlation of the collinear limit. The kernels multiplying these objects are given in ref.~\cite{Frederix:2009yq},\footnote{The kernels of ref.~\cite{Frederix:2009yq} are written for its own conventions: its colour-linked Born, which also includes the flux factor, is $-(2-\delta_{kl})$ times $\mathcal{B}_{kl}$, and its spin-correlated term is expressed through the interference of the two helicity amplitudes of the splitting gluon instead of the contraction with $\hat k_\perp$.} and their evaluation in \mg{} is the subject of \cref{subsection_fks_born}.
The integrated counterterms $I$ collect the integral of $C$ over $\mathbf{p}_{\rm rad}$, whose soft and collinear poles are extracted analytically in $d=4-2\epsilon$ dimensions, and the collinear counterterms of the \acrpl{PDF}.
Their poles cancel those of $V$, so that both integrals of \cref{eq_nlo_intro_fixed_order} are finite in four dimensions and can be computed with Monte Carlo methods.
In the second integral, $R$ is evaluated at the phase-space point of the event, whereas $C$ is evaluated at the points of its soft and collinear limits, the ``counterevents'', whose kinematics differ. Close to a singularity, the event and its counterevents acquire large weights of opposite signs, which cancel not point by point but once they fall in the same histogram bin, as they do for infrared-safe observables.
When the event and its counterevents fall on either side of a bin edge, the cancellation is incomplete (mis-binning); they are filled as a group, which gives the correct statistical uncertainty of each bin.

\paragraph{\acr{NLO}+\acr{PS}: \acr{MC} counterterms and $\mathbb{S}$ and $\mathbb{H}$ events}
Showering Born configurations already generates an approximation of the real emission, which would be double counted if $R$ were simply added. While different matching mechanisms are possible~\cite{Nason:2004rx,Frixione:2007vw,Alioli:2010xd,Jadach:2015mza,Nason:2021xke,vanBeekveld:2025lpz}, \mg{} uses the \mcatnlo{} method, which removes this double counting with an additional counterterm, the \acr{MC} counterterm $K^{(\rm MC)}(\mathbf{p}_B,\mathbf{p}_{\rm rad})$: the first emission generated by the shower from $B(\mathbf{p}_B)$, expanded at order $\alpha_s$, written in the variables and splitting kernels of the shower, and limited by its starting scale.
Following ref.~\cite{Alwall:2014hca}, we write $\mathrm{d}\sigma^{(\rm NLO,E)} = R\,\mathrm{d}\Phi_B\,\mathrm{d}\Phi_{\rm rad}$ for the real-emission contribution and $\mathrm{d}\sigma^{(\rm MC)} = K^{(\rm MC)}\,\mathrm{d}\Phi_B\,\mathrm{d}\Phi_{\rm rad}$ for the \acr{MC} counterterm.
Adding and subtracting it in \cref{eq_nlo_intro_fixed_order} splits the cross section into two kinds of events,
\begin{align}
  \mathrm{d}\sigma^{(\mathbb{H})} &= \mathrm{d}\sigma^{(\rm NLO,E)} - \mathrm{d}\sigma^{(\rm MC)}
  = \big[ R - K^{(\rm MC)} \big]\,\mathrm{d}\Phi_B\,\mathrm{d}\Phi_{\rm rad}\,,
  \label{eq_nlo_intro_H} \\
  \mathrm{d}\sigma^{(\mathbb{S})} &= \big[ B + V + I \big]\,\mathrm{d}\Phi_B
  + \big[ K^{(\rm MC)} - C \big]\,\mathrm{d}\Phi_B\,\mathrm{d}\Phi_{\rm rad}\,.
  \label{eq_nlo_intro_S}
\end{align}
The $\mathbb{H}$ events have the real-emission kinematics, with $n+1$ final-state particles, while the $\mathbb{S}$ events have the Born kinematics, their integrand being integrated over $\mathbf{p}_{\rm rad}$ at fixed $\mathbf{p}_B$.
The counterterm $K^{(\rm MC)}$ has the same collinear limits as $R$ and $C$; in the soft limit, where the shower does not reproduce $R$ exactly, it is smoothly interpolated to the soft counterterm of $C$~\cite{Frixione:2002ik,Alwall:2014hca}.
Both integrands are therefore finite, and the events
can be unweighted up to the sign.
Negative weights arise where $K^{(\rm MC)}$ exceeds $R$ for the $\mathbb{H}$ events, and where the virtual and counterterm contributions overcome the Born for the $\mathbb{S}$ events.
Every event is then showered, from a starting scale consistent with the one of $K^{(\rm MC)}$.
At order $\alpha_s$, the shower of the $\mathbb{S}$ events generates the emissions described by $K^{(\rm MC)}$, which compensates their subtraction from the $\mathbb{H}$ events, while the shower of the $\mathbb{H}$ events only contributes beyond \acr{NLO}.
The showered sample therefore has the same accuracy as the fixed-order calculation for infrared-safe observables, and differs from it by terms beyond \acr{NLO}, which include the logarithms resummed by the shower.
Since $K^{(\rm MC)}$ is specific to the shower, an \mcatnlo{} sample must be showered with the parton shower for which it was generated.

\paragraph{Folding}
The integrand of the $\mathbb{S}$ events in \cref{eq_nlo_intro_S} is integrated over $\mathbf{p}_{\rm rad}$ at fixed $\mathbf{p}_B$.
A single point $\mathbf{p}_{\rm rad}$ gives an unbiased estimate of this integral, but a poor one: $K^{(\rm MC)}-C$ varies strongly over the radiation variables, while $B+V+I$ does not depend on them.
Folding, first implemented in the \powheg{} framework~\cite{Nason:2007vt,Alioli:2010xd} and available in \mgamc{}~\cite{Frederix:2020trv}, evaluates the radiative term at $n_\xi\times n_y\times n_\varphi$ points $\mathbf{p}_{\rm rad}$ for the same $\mathbf{p}_B$ and averages them.
The weight of an $\mathbb{S}$ event is then the Born-level contribution plus an average of the radiative term, whose fluctuations decrease with the number of folds, and with them the fraction of events in which the radiative term overcomes the positive Born, i.e.\ the fraction of negative $\mathbb{S}$ weights.
The price is a run time that grows with the number of folds. More advanced methods, which reshape the $\mathbb{S}$ and $\mathbb{H}$ integrands instead of sampling them repeatedly, are described in \cref{subsection_negative_weights}.

\paragraph{A standalone reference for \acr{FKS}}
A change in an \acr{NLO} code is best validated ingredient by ingredient, at identical kinematics, before integrated predictions are compared: small numerical differences are amplified by the cancellation between event and counterevent weights and can then change the adaptive integration grids.

For this purpose, \mg{} provides a standalone \acr{FKS} output.
\madfks{}~\cite{Frederix:2009yq} was written as an extension of \mgplain{}-\madevent{} version~4~\cite{Alwall:2007st} and became an internal component of \mgamc{}, which gave the user no interface to evaluate the counterterms or to check the soft and collinear limits.
The standalone output gives this access, on a deterministic set of phase-space points, and can run the same test of the soft and collinear limits as the one that starts every \acr{NLO} run.
It exposes the Born building blocks of \cref{subsection_fks_born} and their inputs, and the optimisations of the following subsections were validated in this mode.
The corresponding routines are written by the same \acr{FKS} exporter as for a production run.
This provides a compact reference for changes to amplitude storage and vector evaluation, without requiring a complete event-generation run at every step.

%% file: sub_fks_born.tex
\subsection{The colour-linked and spin-correlated Borns}
\label{subsection_fks_born}
\contributors{Rikkert Frederix, Olivier Mattelaer, Andrea Valassi}

The \acr{FKS} counterterms are built from the three Born-level objects of \cref{eq_nlo_intro_born_blocks}: the Born $\mathcal{B}$, the spin-correlated Born $\tilde{\mathcal{B}}$ of the collinear counterterms and the colour-linked Borns $\mathcal{B}_{kl}$ of the soft counterterm and of its integral.
In \mgamc{}~\cite{Alwall:2014hca}, these building blocks are computed by \madfks{}~\cite{Frederix:2009yq}.
In that framework, acting with $\mathbf{T}_k\cdot\mathbf{T}_l$ on the colour structures $F_\sigma$ of the Born (\cref{eq_matrix_elements_colourdecomposition}) gives colour structures outside the Born basis, so that each colour link is written in a basis of its own, with $N'_{\rm col}$ elements.
For every helicity configuration, the code rebuilds the $N_{\rm col}$ colour-ordered amplitudes $\mathcal{A}_\sigma(h)$ of the Born and the $N'_{\rm col}\geq N_{\rm col}$ ones of the link from the $N_{\rm diag}$ diagram amplitudes saved by the Born, and contracts them with a rectangular colour matrix.
For a Born with $N_{\rm hel}$ helicity configurations and $N_{\rm link}$ colour links, the links thus cost $N_{\rm link}N_{\rm hel}(N_{\rm col}N'_{\rm col}+N_{\rm diag})$ operations, each link costing more than the colour sum of the Born.

\paragraph{Colour density}
\mg{} writes all colour links in the colour basis of the Born, $C^{kl}_{\sigma\sigma'}=\langle F_\sigma|\mathbf{T}_k\cdot\mathbf{T}_l|F_{\sigma'}\rangle$, computed in exact arithmetic when the code is generated, so that $\mathcal{B}_{kl}=(\mathcal{S}N_{\rm avg})^{-1}\sum_h\sum_{\sigma,\sigma'}\mathcal{A}^*_\sigma(h)\,C^{kl}_{\sigma\sigma'}\,\mathcal{A}_{\sigma'}(h)$ with the colour-ordered amplitudes $\mathcal{A}_\sigma(h)$ of the Born (\cref{eq_matrix_elements_colourdecomposition}), $N_{\rm avg}$ the initial-state average and $\mathcal{S}$ the symmetry factor of \cref{eq_matrix_elements_average}.
All links then share the same amplitudes and differ only by a real symmetric colour matrix.
Since these matrices do not depend on the helicities, the helicity sum can be carried out once, before any colour contraction:
\begin{equation}
  \rho^{c}_{\sigma\sigma'}=\sum_h \mathrm{Re}\big(\mathcal{A}^*_\sigma(h)\,\mathcal{A}_{\sigma'}(h)\big)\,, \qquad
  \mathcal{B}_{kl}=\frac{\sum_{\sigma,\sigma'}C^{kl}_{\sigma\sigma'}\,\rho^{c}_{\sigma\sigma'}}{\mathcal{S}\,N_{\rm avg}}\,,
\label{eq_fks_born_rho}
\end{equation}
with one density per coupling order of the squared matrix element. The colour density $\rho^{c}$ is a density matrix in colour space, summed over the helicities, and is not the spin-density matrix of \cref{eq_polarization_density_colour}, which is a density matrix in helicity space, summed over the colours.
The density is accumulated in the helicity loop of the Born, next to the colour sum of each helicity configuration, which the Born keeps, and each link is then a single contraction, so that the cost of the colour links goes from
\begin{equation}
  \underbrace{N_{\rm link}\,N_{\rm hel}\,\big(N_{\rm col}N'_{\rm col}+N_{\rm diag}\big)}_{\text{\mgamc{}}}
  \quad\to\quad
  \underbrace{N_{\rm link}\,N_{\rm hel}\,\frac{N_{\rm col}^2}{2}}_{\text{Born basis}}
  \quad\to\quad
  \underbrace{N_{\rm link}\,\frac{N_{\rm col}^2}{2}}_{\text{density}}\,,
\label{eq_fks_born_scaling}
\end{equation}
and the colour sums of the Born and of all its links together cost $(2N_{\rm hel}+N_{\rm link})N_{\rm col}^2/2$ operations.
The result is exact: for the Borns of \cref{tab_fks_born_links}, the links agree with those of \mgamc{} up to double-precision rounding (relative differences below $2\times10^{-15}$).
Only $\tilde{\mathcal{B}}$, which involves the interference between the two helicities of the splitting gluon, keeps one contraction per pair of helicity configurations, and the helicity choice of the \mcatnlo{} events still uses the saved diagram amplitudes.
The colour matrices of the links take 2.5 times less storage than with one basis per link (5\,100 instead of 12\,624 numbers for $gg\to t\bar tgg$), and the colour-ordered amplitudes of each link are no longer needed.
The same contractions give the colour sums of the integrated soft counterterm.
Computed from the density, all the links of a Born cost 3 to 8\% of the Born itself, against 13\% to 2.6 times the Born in \mgamc{} (\cref{tab_fks_born_links}). The times are \acr{CPU} times on one core of an Apple~M5~Pro, best of seven repetitions, with \mgamc{}~3.8.1 and \mg{} run back to back on the same \rambo{} points, for \acr{NLO} outputs of the \texttt{loop\_sm} model (massive $b$ quark) compiled with \texttt{gfortran}~16.

\begin{table}[t]
\centering
\small
\begin{tabular}{l?rrr r?rr}
\toprule
 & & & & & \multicolumn{2}{c}{colour links [$\mu$s]} \\
\cmidrule(lr){6-7}
Born & $N_{\rm col}$ & $N_{\rm link}$ & $N_{\rm hel}$ & Born [$\mu$s]
 & \mgamc{} & density \\
\midrule
$u\bar u \to e^+e^- g$        &  1 &  3 &  8 &   2.7 &    0.34 &  0.22 \\
$e^+e^- \to b\bar b b\bar b$ &  2 & 10 & 32 &  17.5 &    7.8  &  0.90 \\
$g g \to t\bar t g$            &  6 & 12 & 32 &  20.0 &   23.5  &  1.4  \\
$g g \to g g g$                 & 24 & 10 & 32 &  72.1 &  155    &  3.3  \\
$g g \to t\bar t g g$          & 24 & 17 & 64 & 277   &  709    &  8.0  \\
\bottomrule
\end{tabular}
\caption{Time of one Born evaluation and of all its colour-linked Borns at one phase-space point, with one colour basis per link (\mgamc{}) and with the colour density of \cref{eq_fks_born_rho}. The Born is that of \mg{} at a new phase-space point; the one of \mgamc{} agrees with it within the spread of the timings (about 10\%). $N_{\rm hel}$ is the number of helicity configurations.}
\label{tab_fks_born_links}
\end{table}

\paragraph{Fewer Born evaluations}
In \mgamc{}, each routine that uses the Born at a phase-space point calls it, about nine times per point. The colour sums are redone at each call, and the cached amplitudes are discarded, as a precaution, at each update of $\alpha_s$ and around the collinear counterterms of the \acrpl{PDF}, even at unchanged momenta and couplings.
\mg{} instead records the momenta and the couplings of the stored amplitudes and recomputes them only when one of these inputs has changed: a call with the same momenta and couplings returns the stored result, or only redoes the colour sums for another \acr{FKS} configuration.\footnote{The removal of these redundant evaluations and the rescaling with $\alpha_s$ of the next paragraph were first introduced in \madvfold{}~\cite{Valassi:2026pgd}.}

\paragraph{Rescaling with $\alpha_s$}
With a dynamical scale, $\alpha_s$ is computed from the momenta of the contribution that uses the Born, so that the Born is needed at each phase-space point with several values of $\alpha_s$.
In \mcatnlo{}, the Born, virtual and counterterm contributions take $\alpha_s$ from the Born momenta, whereas the \acr{MC} counterterms take it from the real-emission momenta, while using the Born at its own momenta. At fixed order, the collinear counterevent and the real emission bring further values.
Every change of coupling used to recompute all the amplitudes.
Folding~\cite{Frederix:2020trv} (see \cref{subsection_nlo_intro,subsection_negative_weights}) repeats this in each of its folds, although they share the same Born momenta.
Since each amplitude scales as $g_s^{n_d}$, $n_d$ its \acr{QCD} order, the stored amplitudes are instead rescaled by $(g_s'/g_s)^{n_d}$ and only the colour sums are redone, also for Borns with mixed \acr{QCD} and electroweak orders.
Whether a Born can be rescaled is decided when the code is generated, from the expressions of its couplings in the \acr{UFO} model, and the code checks at each call, without tolerance, that every coupling divided by its power of $g_s$ is unchanged; otherwise it recomputes the amplitudes.
The rescaled amplitudes stay in the cache from one fold to the next.
A Born after a change of $\alpha_s$ then costs 18 to 47\% of a full evaluation. The gain does not grow without bound with the number of folds, since the colour sums are still redone at each value of $\alpha_s$.
This matters above all in \mcatnlo{} with folding, little at fixed order, and not for a fixed scale or a Born without $\alpha_s$.
For a Born that depends on $\alpha_s$, it reduces the time of the Born-related parts by a further factor 1.6 to 3.3 in \mcatnlo{} and 1.8 to 10 with folding, and that of the runs taken as a whole, from launch to end, by up to a factor 1.2 and 1.5, respectively, in real time (less-Born and gscale columns of \cref{tab_fks_born_speed}).

\Cref{tab_fks_born_speed} shows the resulting speed-up of whole runs, on a 32-core node. It was measured with the code versions in which these changes were introduced, before they were gathered in the Born library and before the optimisations of the virtual, of the \acr{MC} counterterms and of the real emission presented in \cref{subsection_virt_trick,subsection_nlo_acceleration,subsection_mc_counterterm}, which none of its columns includes.
The colour density alone changes the run times by at most 16\%, or 24\% for $pp\to t\bar t+2j$ in \mcatnlo{}, since the colour links are only a small part of a run; the gain comes from the reduced Born evaluations and the rescaling with $\alpha_s$. Overall, the Born-related parts (Born, multi-channel weights, counterterms, integrated and \acr{MC} counterterms), which take 24 to 64\% of the \acr{CPU} time of a run in \mgamc{}, are reduced by a factor 1.8 to 13 and take 6 to 24\% of it with all the changes. Whole runs are faster by a factor 1.1 to 1.2 at fixed order, up to 1.8 in \mcatnlo{} and up to 2.1 with folding. The remaining time is spent in the virtual contribution (see the improvement in \cref{subsection_virt_trick}), the real emission (see \cref{subsection_nlo_acceleration}), the phase-space generation (see \cref{section_ml}) and the bookkeeping of each phase-space point.

\begin{table}[t]
\centering
\small
\setlength{\tabcolsep}{2.5pt}
\begin{tabular}{@{}l?rrrr?r@{}}
\toprule
process & \mgamc{} & colour density & less Born & gscale & neg.\ weights \\
\midrule
&\multicolumn{5}{c}{\emph{fixed order}} \\
\midrule
$pp\to e^+e^-$ & 49\,s & 48\,s (1.0$\times$$^\dagger$) & 44\,s (1.1$\times$) & 44\,s (1.1$\times$) & -- \\
$pp\to e^+e^- j$ & 1\,min\,28\,s & 1\,min\,23\,s (1.1$\times$$^\dagger$) & 1\,min\,17\,s (1.1$\times$$^\dagger$) & 1\,min\,14\,s (1.2$\times$) & -- \\
$e^+e^- \to b\bar b b\bar b$ & 10\,min\,52\,s & 10\,min\,22\,s (1.0$\times$$^\dagger$) & 10\,min\,2\,s (1.1$\times$) & 9\,min\,22\,s (1.2$\times$) & -- \\
$pp\to t\bar t j$ & 1\,min\,34\,s & 1\,min\,27\,s (1.1$\times$$^\dagger$) & 1\,min\,18\,s (1.2$\times$) & 1\,min\,16\,s (1.2$\times$$^\dagger$) & -- \\
$pp\to t\bar t+2j$ & 5\,min\,30\,s & 5\,min\,0\,s (1.1$\times$) & 4\,min\,54\,s (1.1$\times$) & 4\,min\,52\,s (1.1$\times$) & -- \\
\midrule
&\multicolumn{5}{c}{\emph{\mcatnlo{}}} \\
\midrule
$pp\to e^+e^-$ & 17\,s & 18\,s (0.95$\times$$^\dagger$) & 16\,s (1.0$\times$$^\dagger$) & 16\,s (1.0$\times$$^\dagger$) & 6.83\,$\pm$\,0.03\% \\
$pp\to e^+e^- j$ & 52\,s & 50\,s (1.0$\times$$^\dagger$) & 47\,s (1.1$\times$$^\dagger$) & 42\,s (1.2$\times$) & 29.3\,$\pm$\,0.2\% \\
$e^+e^- \to b\bar b b\bar b$ & 1\,min\,23\,s & 1\,min\,20\,s (1.0$\times$$^\dagger$) & 1\,min\,20\,s (1.0$\times$$^\dagger$) & 1\,min\,7\,s (1.3$\times$) & 32.6\,$\pm$\,0.3\% \\
$pp\to t\bar t j$ & 2\,min\,50\,s & 2\,min\,38\,s (1.1$\times$$^\dagger$) & 2\,min\,8\,s (1.3$\times$) & 1\,min\,47\,s (1.6$\times$) & 38.1\,$\pm$\,0.3\% \\
$pp\to t\bar t+2j$ & 4\,h\,32\,min & 3\,h\,39\,min (1.2$\times$) & 3\,h\,3\,min (1.5$\times$) & 2\,h\,34\,min (1.8$\times$) & 39\,$\pm$\,2\% \\
\midrule
&\multicolumn{5}{c}{\emph{\mcatnlo{} with $8\times4\times1$ folding}} \\
\midrule
$pp\to e^+e^-$ & 1\,min\,19\,s & 1\,min\,16\,s (1.0$\times$$^\dagger$) & 1\,min\,6\,s (1.2$\times$) & 1\,min\,4\,s (1.2$\times$) & 3.22\,$\pm$\,0.06\% \\
$pp\to e^+e^- j$ & 11\,min\,14\,s & 10\,min\,57\,s (1.0$\times$$^\dagger$) & 9\,min\,14\,s (1.2$\times$) & 8\,min\,17\,s (1.4$\times$) & 22.2\,$\pm$\,0.3\% \\
$e^+e^- \to b\bar b b\bar b$ & 8\,min\,32\,s & 7\,min\,58\,s (1.1$\times$) & 7\,min\,44\,s (1.1$\times$) & 5\,min\,12\,s (1.6$\times$) & 28.1\,$\pm$\,0.3\% \\
$pp\to t\bar t j$ & 24\,min\,6\,s & 20\,min\,48\,s (1.2$\times$) & 15\,min\,49\,s (1.5$\times$) & 11\,min\,24\,s (2.1$\times$) & 35.4\,$\pm$\,0.5\% \\
\bottomrule
\end{tabular}
\caption{Effect of the changes of this section alone, measured on \mgamc{} (see the text). Real time of whole \acr{NLO} \acr{QCD} runs (fixed order, and \mcatnlo{} without and with $8\times4\times1$ folding, without shower) with the \mgamc{} code and after adding in turn the colour density, the reduced Born evaluations (less Born) and the rescaling with $\alpha_s$ (gscale), with the speed-up over \mgamc{} in parentheses. Median of five to eight runs; a dagger marks a speed-up within the spread of the runs. The last column gives the fraction of events with a negative weight. All runs at $\sqrt{s}=13\,\mathrm{TeV}$ ($e^+e^-$: $1\,\mathrm{TeV}$) with $\muR=\muF=\HT/2$ and the default cuts of the \acr{NLO} run card.}
\label{tab_fks_born_speed}
\end{table}

\paragraph{Implementation}
In an \acr{NLO} output of \mg{}, all the Borns are compiled into one shared library, with one implementation for each distinct Born, which the \acr{FKS} code calls through a single interface.
The two new matrix-element generators of \mg{}, \madmatrix{} (\cref{subsection_madmatrix}) and \pyamplicol{} (\cref{subsection_recursion}), can provide these objects as well, although the \acr{NLO} event generation does not yet use either of them for this purpose.
\pyamplicol{} can evaluate them in higher than double precision, which helps to resolve the cancellations between real-emission matrix elements and their local counterterms close to the singular limits~\cite{Frederix:2026lml}.

%% file: sub_virt_trick.tex
\subsection{Virt-trick}
\label{subsection_virt_trick}
\contributors{Rikkert Frederix, Olivier Mattelaer}

At \acr{NLO}, the one-loop virtual contribution is often the most expensive single ingredient of the calculation.
The virt-trick of \mgamc{}~\cite{Alwall:2014hca} evaluates it only at a fraction of the phase-space points.
Let $\mathcal{V}$ be the finite part of the virtual matrix element at the Ellis--Sexton scale $Q_{\rm ES}$~\cite{Ellis:1985er}, i.e.\ what is left of $V$ in \cref{eq_nlo_intro_bvr} once its poles have cancelled against those of the integrated counterterms $I$.
The trick replaces it, at each phase-space point, by
\begin{equation}
  \mathcal{V} \;\to\; \mathcal{V}_{\rm surr} + \frac{\Theta(r-u)}{r}\,\big(\mathcal{V}-\mathcal{V}_{\rm surr}\big)\,, \qquad u \in [0,1] \text{ uniform}\,,
  \label{eq_virt_trick_trick}
\end{equation}
where $\mathcal{V}_{\rm surr}$ is a cheap surrogate of $\mathcal{V}$ built from the Born, and $r$ the fraction of the points at which the loop is evaluated.
The expectation value over $u$ is $\mathcal{V}$ for any surrogate and any $r\in(0,1]$ that do not depend on $u$: the trick is unbiased at any sample size, and the surrogate only sets the variance of the residual term.
We have checked this explicitly for the surrogates described below: the cross sections obtained agree within the statistical uncertainties.
In \mgamc{}, $r$ is adapted per integration channel from the share of the integration error due to the residual, and the surrogate is $\mathcal{V}_{\rm surr}=\bar a(\mathbf{p}_B)\,\mathcal{B}$, with $\bar a$ the average of $\mathcal{V}/\mathcal{B}$ on a grid in the Born variables of the channel.
An optional alternative fits the ratio $\mathcal{V}/\mathcal{B}$ of each channel by weighted least squares with one polynomial per Born variable, whose degree is chosen by a statistical test, and combines them additively: the surrogate is the average of the ratio plus the deviation from it of each one-dimensional fit.
It follows a smooth dependence on each variable better than the bins of the grid, but, as a sum of one-dimensional functions, it cannot describe the correlations between the variables, its memory and its grid files grow with the number of loop evaluations, since all of them are kept, and its fit costs more than the grid. It is not used by default.
In \mcatnlo{} event generation, the residual term of \cref{eq_virt_trick_trick} is integrated with its own upper bound and generated as separate events, the virt events, which carry the sign of $\mathcal{V}-\mathcal{V}_{\rm surr}$.
Since a least-squares surrogate leaves a residual centred on zero, a sizeable fraction of the virt events, around $50\%$ in practice, are negative, whatever the quality of the surrogate; their number in the final sample, however, decreases with the size of the residual.
A closer surrogate thus reduces at the same time the number of loop evaluations, the fixed-order variance and the negative weights of the sample.

\paragraph{A surrogate from the infrared structure}
The singular part of a one-loop amplitude is fixed by its infrared structure~\cite{Catani:1996vz,Catani:2000ef}.
Once the poles are subtracted at $Q_{\rm ES}$, the finite remainder keeps, for each pair of coloured partons $k$ and $l$, the logarithms of $|2p_k\cdot p_l|/Q_{\rm ES}^2$ multiplied by the colour-linked Born $\mathcal{B}_{kl}$ of \cref{eq_nlo_intro_born_blocks}, and mass logarithms multiplied by the self-links $\mathcal{B}_{kk}=C_k\mathcal{B}$ of the massive partons, with $C_k$ the quadratic Casimir of parton $k$.
The grid surrogate follows these logarithms only where its bins happen to line up with them.
\mg{} instead fits, per integration channel, a surrogate built on them,
\begin{equation}
\begin{split}
  \mathcal{V}_{\rm surr} = \theta_1\,\mathcal{B}
  &+ \alpha_s(\muR) \Big[ \theta_2 \sum_{k<l} \mathcal{B}_{kl}\,L_{kl}
  + \theta_3 \sum_{k<l} \mathcal{B}_{kl}\,L_{kl}^2
  + \theta_4 \sum_{k\ \rm massive} \mathcal{B}_{kk} \Big] \\
  &+ \mathcal{B} \sum_{k<l} \big( \alpha_{kl}\,L_{kl} + \beta_{kl}\,L_{kl}^2 \big)\,,
\end{split}
\label{eq_virt_trick_surrogate}
\end{equation}
with $L_{kl} = \ln\big(|2p_k\cdot p_l|/Q_{\rm ES}^2\big)$, where the sums over $k<l$ of the second and third terms run over the pairs of coloured Born partons, that of the last term over all pairs of Born particles, colourless ones included, and $\theta_4$ multiplies the self-links of the massive partons.
Since $\mathcal{B}_{kk}=C_k\mathcal{B}$, this term is the Born times $\alpha_s(\muR)$ and a constant of the process, which is independent of the first term when the renormalisation scale is dynamical.
The last term follows the angular dependence of the non-factorisable one-loop terms, which the colour structure alone cannot describe when the Born has few coloured legs.
The colour-linked Borns, summed over the helicities like $\mathcal{B}$, are computed anyway for the integrated soft counterterm (\cref{subsection_fks_born}), so that the surrogate costs nothing beyond a few products. Its $4+N(N-1)$ coefficients for $N$ Born particles (16 for a $2\to2$ process)\footnote{These coefficients are not all independent, e.g.\ the $\theta_4$ term is proportional to $\mathcal{B}$ when the renormalisation scale is fixed. The least-squares system is solved with a small ridge term.} are determined by weighted least squares on the points at which the loop is evaluated during the grid setup.
The weight of each point is $c_i^2$, with $c_i$ the factor that turns its matrix element into an integrand weight (Jacobian, flux, \acrpl{PDF} and couplings), so that the fit minimises the variance of the residual integrand, which sets the fixed-order error. The number of virt events follows the integral of the absolute value of the residual, which the fit reduces only indirectly.
The coefficients are refitted at the end of each iteration and frozen during the next one, which satisfies the condition of exactness of \cref{eq_virt_trick_trick}, and they are stored with the integration grids for the event generation.

The grid surrogate of \mgamc{} remains available as a per-channel fallback, and so does the polynomial fit when it is enabled: each channel keeps the fitted surrogate or its fallback, whichever performs better on the points evaluated after the fit.
In event generation the criterion is the weight of the negative residual, $\sum_i |c_i| \max(0,\mathcal{V}_{{\rm surr},i}-\mathcal{V}_i)$, which counts the negative virt events; at fixed order the residual variance decides.
This sign-aware criterion is preferred to the variance alone, which can select a surrogate producing more negative virt events, as observed for the $W^+Z$ case.

\paragraph{Results}
We quantify the trick by two numbers.
The first is the contribution of the trick to the negative fraction $f$ of the sample, i.e.\ the fraction of its events with a negative weight.
Let $f_{\mathbb{SH}}$ be the negative fraction of the $\mathbb{S}$ and $\mathbb{H}$ events, and $f_V$ that of the separate virt events, which make up a share $V_{\rm ev}$ of all events, so that $f=(1-V_{\rm ev})\,f_{\mathbb{SH}}+V_{\rm ev}\,f_V$.
The trick's contribution is
\begin{equation}
  E \equiv f - f_{\mathbb{SH}} = V_{\rm ev}\,(f_V - f_{\mathbb{SH}})\,,
  \label{eq_virt_trick_E}
\end{equation}
i.e.\ by how much the virt events raise the negative fraction above that of the $\mathbb{S}$ and $\mathbb{H}$ events alone.
The second is the cost, the number of \madloop{} calls of the event-generation step per unweighted event; the grid setup and the upper-bound envelope are excluded, since their cost is fixed per run and does not grow with the sample size.
The samples are \mcatnlo{} events with the \acr{MC} counterterms of \pythia{}8, not showered. The proton collisions are at $13\,\mathrm{TeV}$ with the four-flavour \nnpdf{}4.0 \acr{NLO} \acr{PDF} set~\cite{NNPDF:2021njg} and its $\alpha_s$, $\alpha_s(m_Z)=0.1126$, and the $e^+e^-$ collisions of the $b\bar bb\bar b$ process at $1\,\mathrm{TeV}$ with $\alpha_s(m_Z)=0.118$. The scales $\muR$, $\muF$ and $Q_{\rm ES}$ are all equal to the dynamical scale $\HT/2$.
The top quarks and the $W$ and $Z$ bosons are not decayed, and the only cuts are $m_{e^+e^-}>30\,\mathrm{GeV}$ and those on the jets, anti-$k_T$ jets of $R=0.4$ and $p_T>30\,\mathrm{GeV}$ for $Z+2j$, $e^+\nu_e j$ and $e^+\nu_e+2j$ and $k_T$ jets of $R=0.7$ and $p_T>10\,\mathrm{GeV}$ for $e^+e^- j$ and $t\bar t j$, without rapidity cut.
\Cref{tab_virt_trick_results} compares the grid surrogate of \mgamc{}, its polynomial alternative and the fitted one of \cref{eq_virt_trick_surrogate} on ten processes at \acr{NLO} in \acr{QCD}.\footnote{Samples: three seeds of $50\,000$ events for $t\bar t$, $W^+Z$, $b\bar b$, $e^+\nu_e$ and $e^+\nu_e j$, two of $10\,000$ for $e^+e^- j$, $t\bar t j$ and $b\bar bb\bar b$, two of $20\,000$ for $e^+\nu_e+2j$, one run of $2\,000$ for $Z+2j$. The statistical errors on $E$ are $0.01$ to $0.19$ for the $50\,000$-event samples, $0.05$ to $0.22$ for the others and $0.22$ to $0.26$ for $Z+2j$.}
Without the trick, the loop is evaluated at every point and the event generation needs about 10 to 100 times more calls than with the fitted surrogate, and about three thousand times more for $pp\to e^+\nu_e$, discussed below.
The reduction of the number of loop evaluations depends on the process. With respect to the grid, the fitted surrogate needs up to six times fewer calls, apart from $pp\to e^+\nu_e$, the reduction being significant for six of the ten processes. For $e^+e^- j$ it is only $5\%$: the fit passes its validation in about half of the channels and the grid is used in the others. For $t\bar t$, $b\bar b$ and $e^+\nu_e j$ the two surrogates need the same number of calls within the spread between the seeds, and in the single run of $Z+2j$, where the fit is kept in a third of the channels, the fitted surrogate needs more calls than the grid. The fitted surrogate has significantly fewer negative events than the polynomial fit for $t\bar t j$, $b\bar bb\bar b$ and $e^+\nu_e$, the two being compatible within the errors elsewhere, and fewer calls on five of the processes. With respect to the grid it reduces the negative events by a factor 2.5 for $W^+Z$, about five for $t\bar t j$ and four for $b\bar bb\bar b$, and never increases them beyond the statistical error.

For $pp\to e^+\nu_e$ the fitted surrogate is nearly exact: with a single colour dipole, the incoming $q\bar q'$ pair, the finite virtual is $\alpha_s(\muR)\,\mathcal{B}$ times a quadratic polynomial in $\ln(\hat s/Q_{\rm ES}^2)$, which is the form of \cref{eq_virt_trick_surrogate} up to the running of $\alpha_s$. The residual therefore nearly vanishes, the virt events nearly disappear ($V_{\rm ev}$ falls from $2.0\%$ to below $0.01\%$) and \madloop{} is called $0.0009$ times per unweighted event. This is several hundred times less than with the grid, which averages $\mathcal{V}/\mathcal{B}$ in eight bins per Born variable and cannot follow this dependence.
The gain shrinks as jets are added, since $\mathcal{V}/\mathcal{B}$ then depends on more of the kinematics and the $\mathbb{H}$ events dominate the negative fraction.

\begin{table}[t]
\centering
\small\setlength{\tabcolsep}{5pt}
\begin{tabular}{l?rrl?rrl}
\toprule
 & \multicolumn{3}{c?}{$E$ [\%]} & \multicolumn{3}{c}{\madloop{} calls per event} \\
\cmidrule(lr){2-4}\cmidrule(lr){5-7}
process & grid & polynomial & fitted & grid & polynomial & fitted \\
\midrule
$pp\to t\bar t$              & 0.47 & 0.23 & 0.21 ($\times1.02$) & 0.155 & 0.098 & 0.117 ($\div1.3\pm0.3$) \\
$pp\to e^+e^- j$              & 0.42 & 0.46 & 0.45 ($\times1.00$) & 0.401 & 0.441 & 0.383 ($\div1.05\pm0.01$) \\
$pp\to t\bar t j$             & 1.22 & 1.47 & 0.26 ($\times1.14$) & 5.05 & 2.99 & 1.79 ($\div2.8\pm0.3$) \\
$e^+e^-\to b\bar bb\bar b$   & 1.37 & 1.28 & 0.37 ($\times1.11$) & 2.61 & 1.69 & 0.523 ($\div5.0\pm0.9$) \\
$pp\to W^+Z$                 & 1.91 & 1.00 & 0.76 ($\times1.06$) & 1.89 & 0.858 & 0.293 ($\div6.4\pm1.9$) \\
$pp\to Z+2j$                  & 0.56 & 0.61 & 0.27 ($\times1.04$) & 1.82 & 1.07 & 3.2 ($\div0.6$) \\
$pp\to b\bar b$              & 0.43 & 0.33 & 0.40 ($\times1.00$) & 0.269 & 0.254 & 0.364 ($\div0.7\pm0.2$) \\
$pp\to e^+\nu_e$             & 0.82 & 0.26 & 0.00 ($\times1.04$) & 0.574 & 0.062 & 0.0009 ($\div620\pm250$) \\
$pp\to e^+\nu_e j$            & 0.39 & 0.33 & 0.34 ($\times1.00$) & 0.311 & 0.219 & 0.228 ($\div1.4\pm0.2$) \\
$pp\to e^+\nu_e+2j$           & 0.21 & 0.47 & 0.31 ($\times0.99$) & 2.29 & 1.17 & 1.41 ($\div1.62\pm0.04$) \\
\bottomrule
\end{tabular}
\caption{Negative events due to the virt-trick, \cref{eq_virt_trick_E}, in per cent of all events, and \madloop{} calls of the event-generation step per unweighted event (the fixed costs of the grid setup and of the upper-bound envelope excluded), for the grid surrogate of \mgamc{}, its polynomial alternative and the fitted surrogate of \mg{}, the default, with the grid as per-channel fallback, in \mcatnlo{} runs without folding. In parentheses, for the fitted surrogate: the gain in effective statistics with respect to the grid, $N_{\rm eff}^{\rm fitted}/N_{\rm eff}^{\rm grid}$ at equal sample size, computed from the change of $E$, and the reduction of the \madloop{} calls, grid divided by fitted, with the uncertainty from the spread between the seeds (a single run for $Z+2j$).}
\label{tab_virt_trick_results}
\end{table}

%% file: sub_mc_counterterm.tex
\subsection{MC counterterms and shower starting scales}
\label{subsection_mc_counterterm}
\contributors{Rikkert Frederix, Paolo Torrielli}

The \acr{MC} counterterm $K^{(\rm MC)}$ of \cref{eq_nlo_intro_H,eq_nlo_intro_S} is, together with the shower starting scale, the only ingredient of an
\mcatnlo{} calculation that depends on the parton shower. It must reproduce, at
$\mathcal{O}(\alpha_s)$, the first emission that the shower would generate from a Born
configuration, with the evolution variable, splitting kernels, kinematic map, colour
assignment and starting scale of that shower. \acr{MC} counterterms have been constructed for the
angular-ordered and virtuality- or transverse-momentum-ordered showers of \texttt{Herwig6}, \pythia{}6,
\herwig{} and \pythia{}8~\cite{Frixione:2002ik,Torrielli:2010aw,Frixione:2010ra,Alwall:2014hca}.
The range of showers is, however, growing. Dipole and antenna showers use recoil schemes
different from those of $1\to2$ branching algorithms. New showers are designed to reach
\acr{NLL} accuracy~\cite{Dasgupta:2020fwr,Herren:2022jej}, and
others include subleading-colour effects or \acr{QED} and \acr{EW} radiation. Each of them
requires its own $K^{(\rm MC)}$. Moreover, an \mcatnlo{} sample inherits the logarithmic
accuracy of the shower only if $K^{(\rm MC)}$ is the exact first-order expansion of what the
shower does, including its recoil and its choice of colour partners. To prepare for such
showers, and to make the shower starting scales consistent with $K^{(\rm MC)}$ however the
radiation phase space is integrated, we have reformulated the construction of the \acr{MC}
counterterms~\cite{Frederix:2026qsf}. The new construction is fully integrated in \mg{},
which provides its first release. We summarise its physics content in what follows, and
refer to ref.~\cite{Frederix:2026qsf} for its derivation and for a detailed study of its effects.

\paragraph{Shower histories and \acr{FKS} sectors}
The first shower emission is the sum of its histories,
$K^{(\rm MC)}=\sum_{(k,l)}K^{(\rm MC)}_{kl}$, where $K^{(\rm MC)}_{kl}$ describes the shower
branching in which parton $k$ is emitted from parton $l$, and $(k,l)$ runs over the same pairs
as the \acr{FKS} sectors. The
real-emission contribution is partitioned with the \acr{FKS} sector functions $\mathcal{S}_{ij}$, with
$\sum_{(i,j)}\mathcal{S}_{ij}=1$, each of which damps all singularities except those
associated with parton $i$ becoming soft or collinear to parton $j$. In \mgamc{}, and by default in \mg{}, the counterterm is instead partitioned by history~\cite{Alwall:2014hca}: in sector $(i,j)$ the $\mathbb{H}$-event integrand of \cref{eq_nlo_intro_H} is $\mathcal{S}_{ij}R-K^{(\rm MC)}_{ij}$. The history $(k,l)=(i,j)$ is written in shower variables that are in one-to-one correspondence with the \acr{FKS} variables $(\xi,y)$, and $K^{(\rm MC)}_{ij}$ is not multiplied by $\mathcal{S}_{ij}$. This keeps the Jacobian between the shower
variables and $(\xi,y)$ analytic, but it has two drawbacks. The real emission and the counterterm are damped differently
away from the singularities of the sector, which enhances the fraction of negative weights.
In addition, a shower whose branchings do not map onto single \acr{FKS} pairs is difficult to
include. As an option of the new construction, the complete counterterm is
partitioned in the same way as the real emission, as anticipated in
ref.~\cite{Alwall:2014hca}:
\begin{equation}
  \mathrm{d}\sigma^{(\mathbb{H})}=\sum_{(i,j)}\mathcal{S}_{ij}
  \Big(R-\sum_{(k,l)}K^{(\rm MC)}_{kl}\Big)\,\mathrm{d}\Phi_B\,\mathrm{d}\Phi_{\rm rad}\,.
  \label{eq_mc_counterterm_hevents}
\end{equation}
Each history $(k,l)$ is evaluated in its own variables. The real-emission configuration is
projected onto the Born configuration and radiation variables of that history with the
inverse of its kinematic map, and the result is converted to the measure of sector $(i,j)$.
The Jacobian between the shower variables and $(\xi,y)$ is therefore only needed within each
history, where it stays analytic, and no numerical derivatives are required. The $\mathbb{S}$ events
keep the counterterm of each history in its own variables. Since $\mathbb{S}$ events are integrated
over $\mathbf{p}_{\rm rad}$ at fixed Born kinematics, this yields the same total. In this
formulation, adding a shower amounts to providing, for each type of history, its splitting
kernels, its evolution variable and its kinematic map, independently of how the phase
space is partitioned into \acr{FKS} sectors. This formulation requires the damping of each history to be a
known function of its own Born configuration, which the starting scales described below
guarantee~\cite{Frederix:2026qsf}.

\paragraph{Colour}
Most showers are formulated at \acr{LC}, and they read the colour partners of each parton
from the colour flow of the event. Instead of the sum over planar colour configurations that defines $K^{(\rm MC)}$~\cite{Alwall:2014hca}, the counterterm is now evaluated, by default, at a single \acr{LC} colour flow. This flow is sampled at each Born configuration, for all \acr{FKS} sectors, with probability
proportional to its contribution to the Born, and it is the one written to the event record.
The colour lines that enter $K^{(\rm MC)}$, its dead zones and the shower starting scales thus
coincide event by event with those the shower will use, rather than only on average. The
explicit sum over flows is retained as an option.

\paragraph{Starting scales and damping}
The hardness of the shower is limited by a starting scale, and $K^{(\rm MC)}$ is damped
accordingly by a smooth function $D(q)$ of the shower evolution variable $q$, which
equals one below $\kappa_1\mskip1.5mu\mu_{\rm ref}$, vanishes above $\kappa_2\mskip1.5mu\mu_{\rm ref}$ and interpolates between the
two~\cite{Alwall:2014hca}. Here $\mu_{\rm ref}$ is a reference scale of the Born configuration (in
\mgamc{}, $\HT/2$), and $\kappa_1=0.1$ and $\kappa_2=1$ by default.
Whichever way the radiation phase space of the $\mathbb{S}$ events is integrated (with or without
folding and Born spreading, \cref{subsection_negative_weights}), the shower generates from them
the emissions that $K^{(\rm MC)}$ subtracts from the $\mathbb{H}$ events only if the starting
scale $Q$ and the colour flow depend on the Born configuration alone, and if $Q$ exceeds $q$
with probability $D(q)$~\cite{Frederix:2026qsf}. In \mgamc{}, the starting scale of an $\mathbb{S}$
event also depended on the sampled real-emission configuration, e.g.\ on whether it lay in a
dead zone of the shower. This spoiled the consistency of the matching at intermediate
hardness, and it prevented the release of Born spreading. In \mg{}, $\mu_{\rm ref}$ is instead
the smallest scale of the clustering history of the Born configuration used in \fxfx{}
(\cref{subsection_fxfx}), i.e.\ the hardness of the softest jet, or that of the core
process for processes without light partons at the Born level. The scale $Q$ is drawn accordingly
at the Born level, before the radiation variables are sampled, and written to the event record.
\pythia{}8 and \herwig{} accept a single starting scale and then apply their own kinematic
limits dipole by dipole. For an emission from parton $l$ in the dipole that it forms with a
colour partner $b$ in the sampled colour flow, with evolution variable $q_{lb}$, this limit,
$Q^{\rm kin}_{lb}$, enters $K^{(\rm MC)}$ as a separate veto, in addition to the damping:
\begin{equation}
  K^{(\rm MC)}_{kl}=\sum_{b}D\big(q_{lb}\big)\,\Theta\big(Q^{\rm kin}_{lb}-q_{lb}\big)\,K^{(\rm MC,0)}_{kl,b}\,,
  \label{eq_mc_counterterm_damping}
\end{equation}
where the sum runs over the colour partners $b$ of $l$, and $K^{(\rm MC,0)}_{kl,b}$ is the
undamped contribution of the dipole $(l,b)$. The $\mathbb{S}$ events thus start the
shower exactly where $K^{(\rm MC)}$ assumed it would. In \fxfx{}, $Q$ is instead set to
$\mu_{\rm ref}$, the lowest scale of the Sudakov reweighting, and $K^{(\rm MC)}$ is damped
sharply above it~\cite{Frederix:2026qsf}. The $\mathbb{H}$ events start from the larger of
their own dipole scale and the scale of the underlying $\mathbb{S}$ event, so that soft and collinear
emissions inherit the latter. In the soft limit, where the counterterm is interpolated towards the soft \acr{FKS}
counterterm (\cref{subsection_nlo_intro}), this interpolation is now damped together with
$K^{(\rm MC)}$, so that it switches off at the boundary of the shower phase space.

\paragraph{Kinematic maps}
The \acr{MC} counterterm $K^{(\rm MC)}$ is evaluated with the Born and radiation variables of the
map that generates the real-emission kinematics from a Born configuration. All such maps
coincide in the soft and collinear limits, but away from them $K^{(\rm MC)}$ reproduces the
first shower emission more closely when the map distributes the recoil as the shower does.
For initial-state emissions, only the momentum fraction of the emitting
parton is now changed, as in the \pythia{}8 shower, instead of distributing the recoil over
both incoming partons~\cite{Frederix:2026qsf}. For final-state emissions from the decay products of a resonance,
the recoil is absorbed within the decay system, so that the resonance
mass is preserved in the real emission, in the \acr{FKS} counterterms and in $K^{(\rm MC)}$. Both
choices bring the matched calculation closer to what the shower actually does. For the
latter, \mgamc{} used a numerical inversion of the resonance mass~\cite{Frederix:2016rdc}, which is now replaced by the
analytic map of ref.~\cite{Jezo:2015aia}, used consistently in all terms. A proof-of-concept
matching to the local recoil of \pythia{}8 has been presented for $t$-channel single-top
production~\cite{2612.15090}. \acr{MC} counterterms for the \acr{QED} shower of
\pythia{}8 are also in preparation. They would allow \acr{NLO} \acr{EW} corrections to be matched
with \acr{QED} radiation in the shower.

\paragraph{Link with negative weights}
The history structure of \cref{eq_mc_counterterm_hevents} carries over directly to
\mcatnlo{}-$\Delta$~\cite{Frederix:2020trv}, in which the $\mathbb{H}$ events are suppressed by
a no-emission probability of the shower and the remainder is moved to the $\mathbb{S}$ events
(\cref{subsection_negative_weights}). The suppression factor becomes the no-emission probability of each
history, $\Delta_{kl}$, so that the $\mathbb{H}$ events read
$\sum_{(i,j)}\mathcal{S}_{ij}\sum_{(k,l)}\Delta_{kl}\big(\mathcal{S}_{kl}R-K^{(\rm MC)}_{kl}\big)$.
The complementary terms are transferred, history by history, to the $\mathbb{S}$ events. The
no-emission probabilities start from the dipole scales $\min(Q,Q^{\rm kin}_{lb})$ of the same
draw of $Q$, which are written to the event record, so that the
$\mathbb{S}$ events are showered in the same way as without $\Delta$~\cite{Frederix:2026qsf}. Partitioning
the counterterm with the same $\mathcal{S}_{ij}$ as the real emission reduces
the fraction of negative weights. By default, \mg{} also sums all \acr{FKS} sectors
at each Born configuration before the $\mathbb{S}$ events are unweighted. This lets the
contributions of different sectors cancel before their sign is taken, which complements
folding and Born spreading (\cref{subsection_negative_weights}). The effect of these options on
the fraction of negative weights and on the \acr{CPU} time is studied in
ref.~\cite{Frederix:2026qsf}.

\begin{figure}[t]
\centering
\begin{subfigure}{0.45\textwidth}
  \centering
  \includegraphics[width=\textwidth]{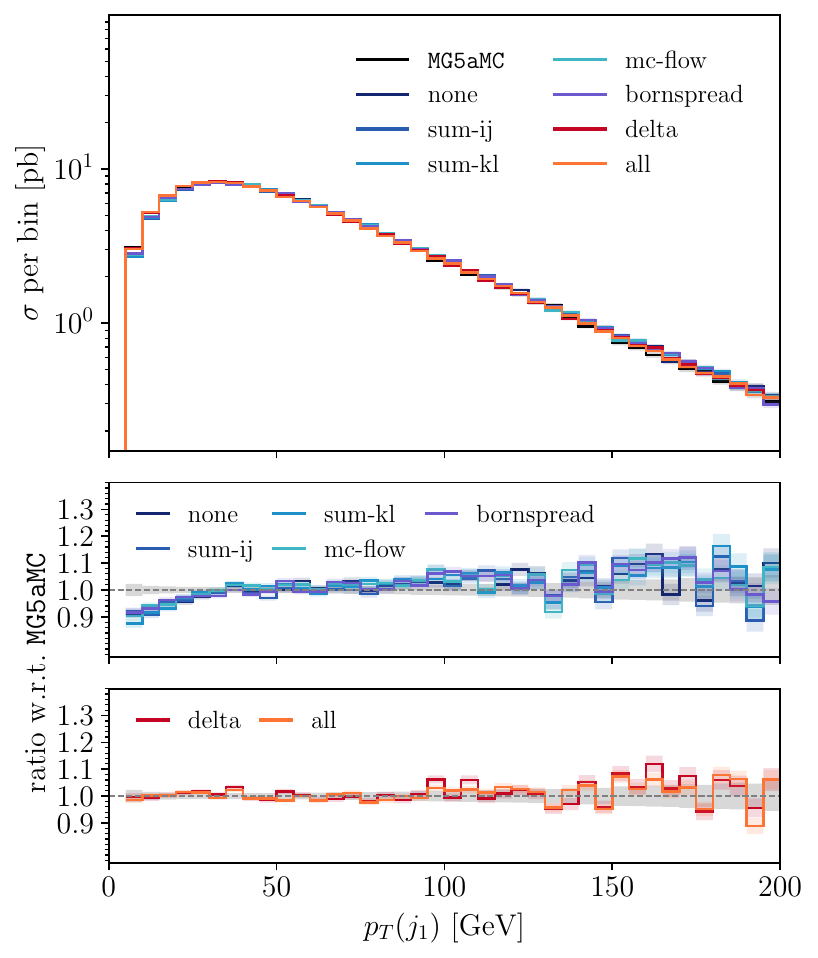}
  \caption{}
  \label{fig_mc_counterterm_singletop_ptj1}
\end{subfigure}
\hspace{0.05\textwidth}
\begin{subfigure}{0.45\textwidth}
  \centering
  \includegraphics[width=\textwidth]{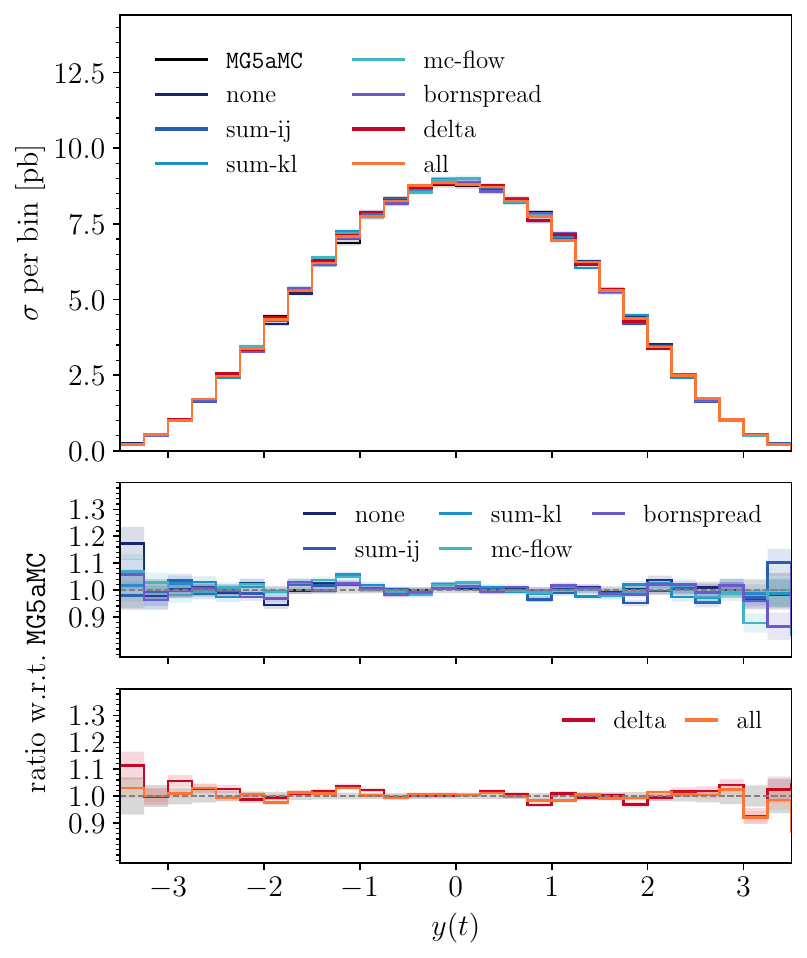}
  \caption{}
  \label{fig_mc_counterterm_singletop_yt}
\end{subfigure}
\caption{Transverse momentum of the hardest jet (a) and rapidity of the
top quark (b) in $t$-channel single-top production at the \acr{LHC} at
$13\,\mathrm{TeV}$, after the \pythia{}8 shower, with the setup of \cref{subsection_negative_weights}, for the former \mcatnlo{} implementation of \mgamc{},
without \mcatnlo{}-$\Delta$ (\mgamc{}), and for the new construction: with all the options
turned off (\texttt{none}); with the sum over histories of \cref{eq_mc_counterterm_hevents} (\texttt{sum-kl});
with the sum over \acr{FKS} sectors before the $\mathbb{S}$ events are unweighted (\texttt{sum-ij});
with the \acr{MC} counterterms evaluated at the sampled colour flow (\texttt{mc-flow}); with Born
spreading (\texttt{bornspread}); with \mcatnlo{}-$\Delta$ (\texttt{delta}); and with all of them (\texttt{all}). The
default of \mg{} corresponds to \texttt{sum-ij} and \texttt{mc-flow} switched on together. Jets are
reconstructed with the $k_T$ algorithm with $R=0.7$ and $p_T>5\,\mathrm{GeV}$. Upper panels: cross
section per bin; middle and lower panels: ratios to \mgamc{} of the variants without and with \mcatnlo{}-$\Delta$, respectively. The bands show the
statistical uncertainties.}
\label{fig_mc_counterterm_singletop}
\end{figure}

\paragraph{Effect on distributions}
\Cref{fig_mc_counterterm_singletop} shows the transverse momentum of the hardest jet, $p_T(j_1)$, and the rapidity of the top quark, $y(t)$, in $t$-channel single-top production after the \pythia{}8 shower. The new construction is shown with all the options turned off (\texttt{none}), with each of the options of this section, Born spreading and \mcatnlo{}-$\Delta$ (\cref{subsection_negative_weights}) switched on separately, and with all of them combined. It is compared with the former \mcatnlo{} implementation of \mgamc{}, without \mcatnlo{}-$\Delta$ (labelled \mgamc{}).
This process is not among those of ref.~\cite{Frederix:2026qsf} and, unlike them, it has a
light parton at the Born level. Since it is
finite without any cut on that parton, $p_T(j_1)$ can be followed down to well below its
peak, and jets are reconstructed with a low threshold, $p_T>5\,\mathrm{GeV}$.
The options other than \mcatnlo{}-$\Delta$ only reorganise the
calculation and do not change the predictions of the new construction
at \acr{NLO}: the corresponding variants (middle panels) agree with each
other within the statistical uncertainties. The new construction
itself, common to all variants, does change the predictions with
respect to \mgamc{}, beyond \acr{NLO}, in particular through the different
assignment of the shower starting scales described above: the variants
agree with \mgamc{} for $y(t)$, but differ from it by up to about 10\%
at small $p_T(j_1)$ and 4\% at large $p_T(j_1)$. \mcatnlo{}-$\Delta$
(lower panels) also changes the predictions only beyond \acr{NLO}: with
respect to the \texttt{none} variant, it increases the cross section by about
9\% for $p_T(j_1)$ below $15\,\mathrm{GeV}$, decreases it by about 2\% above
$100\,\mathrm{GeV}$, and leaves $y(t)$ unchanged. For this process, the two
effects largely cancel, so that the \texttt{delta} and \texttt{all} variants agree with
each other and with \mgamc{} within the statistical uncertainties.

%% file: sub_nlo_acceleration.tex
\subsection{NLO hardware acceleration}
\label{subsection_nlo_acceleration}
\contributors{Rikkert Frederix, Daniele Massaro, Olivier Mattelaer, Zenny Wettersten, Marco Zaro}

As stated in \cref{subsection_fks_born}, most of the building blocks of an \acr{NLO} computation are tree-level objects of the kind handled by \madmatrix{} (\cref{subsection_madmatrix}), and can therefore benefit from the same data-parallel techniques as the \acr{LO} matrix elements, on \acr{SIMD} \acrpl{CPU} and on \acrpl{GPU} (\cref{subsubsection_madmatrix_simd}).

As a starting point towards a full \acr{GPU} port, we limit ourselves to the real-emission matrix elements, which are evaluated by \madmatrix{} with \acr{CPU} vector instructions.
This is a natural first target: the real-emission amplitude has one more external particle, which makes it \acr{CPU} expensive while keeping a tree-level structure.
All the other building blocks (phase-space generation, \acrpl{PDF}, Born and virtual evaluation, subtraction, unweighting, \dots) are still computed in \fortran{}, without a \acr{SIMD} port.
However, this first step still requires substantial changes to how the \acr{NLO} code organises amplitudes and phase-space points.

Evaluating the real emission on a \acr{GPU} is also supported, but it is not yet worthwhile: by Amdahl's law, the speed-up of the complete run is bounded by the share of the time spent in the real-emission matrix elements, which does not justify the cost and the energy consumption of a \acr{GPU}.
We therefore report results for \acr{SIMD} only.

\paragraph{From sequential evaluation to event batches}
The multi-event interface developed previously in ref.~\cite{Frederix:2026dyl}, a proof of concept that was not merged into \mgamc{}, provides the basis for the batched evaluation of the real emission.
In the original \acr{NLO} execution, amplitude evaluation is interleaved with phase-space construction, scale updates and subtraction bookkeeping, with much of the intermediate information held in writable global state.
If several events were evaluated concurrently, one event would consequently overwrite momenta, couplings or cached amplitudes still needed by another.
The multi-event refactoring addresses these dependencies by separating preparation of the kinematics and running couplings, evaluation of the tree amplitudes, and accumulation of the \acr{NLO} contributions.
In that implementation, amplitudes become explicit inputs, and the quantities that vary from event to event acquire an event index.

In \mg{}, each batch entry retains its own \acr{FKS} selection, running coupling and contribution weights.
The adaptation also preserves the integration-grid information and virtual caches belonging to each entry, including when radiation variables are folded, and handles incomplete final batches without adding integration points.
These changes are essential for data parallelism such as \acr{SIMD}: independence between events must hold throughout their preparation and subsequent accumulation.

The \acr{NLO} output generates a \madmatrix{} implementation alongside each distinct \fortran{} real matrix element, connected to the \acr{NLO} driver through the \umami{} interface.
For each \acr{FKS} configuration, the active phase-space points are collected into one batch, whose events share the same real matrix element and can be evaluated in lockstep in the \acr{SIMD} lanes. The interface returns the squared matrix element split by coupling order, as the \acr{FKS} code needs.

\begin{table}[t]
\centering
\small\setlength{\tabcolsep}{5pt}
\begin{tabular}{llrcccrc}
\toprule
 & & \mcatnlo & \multicolumn{3}{c}{speed-up of the complete run} & \multicolumn{2}{c}{real emission} \\
\cmidrule(lr){4-6}\cmidrule(lr){7-8}
 & & time &   batches of 8  & \multicolumn{2}{c}{\madmatrix{} for the real}  & share & limit \\
\cmidrule(lr){5-6}
\acr{NLO} process & \acr{CPU} & [s] && AVX2 & AVX-512 & $f$ & $1/(1-f)$ \\
\midrule
$pp\to e^+e^-$   & core & 19.9 & 0.84 & 0.86 & 0.87 & 12\% & 1.13 \\
$pp\to e^+e^- j$  & core & 473  & 0.92 & 1.02 & 1.12 & 34\% & 1.52 \\
$pp\to e^+e^-+2j$ & node & 1\,431 & 0.93 & 1.29 & 1.43 & 59\% & 2.41 \\
\midrule
$pp\to t\bar t$   & core & 28.0  & 0.91 & 1.11 & 1.14 & 28\% & 1.38 \\
$pp\to t\bar t j$  & core & 2\,263  & 0.95 & 1.61 & 1.77 & 57\% & 2.31 \\
$pp\to t\bar t+2j$ & node & 13\,568 & 0.99 & 1.74 & 2.19 & 69\% & 3.23 \\
\bottomrule
\end{tabular}
\caption{Wall time of an \mcatnlo{} run, from the training of the integration grids to the unweighted \mcatnlo{} events before the shower, in double precision, either on one core (core) or on all 64 threads of a 32-core node (node).
The third column gives the time, in seconds, when the real-emission matrix elements are evaluated point by point by the \fortran{} code of \mg{}.
The next three columns give the speed-up of the same run when they are evaluated by the \fortran{} code on batches of eight phase-space points, and by \madmatrix{} with AVX2 (batches of four) and with AVX-512 (batches of eight); values below one mean a slower run.
The last two columns give the share $f$ of the time of the \fortran{} run that is spent in the real-emission matrix elements, summed over all threads for the node runs, and the largest speed-up, $1/(1-f)$, that their acceleration alone could bring.
All numbers are medians over five random seeds.}
\label{tab_nlo_acceleration_full_run}
\end{table}

\paragraph{\acr{CPU} performance}
\Cref{tab_nlo_acceleration_full_run} shows the wall time of \mcatnlo{} runs for six processes, with the real-emission matrix elements evaluated by the \fortran{} code of \mg{}, or by \madmatrix{} with AVX2 and with AVX-512.
Each run goes from the training of the integration grids to the unweighted \mcatnlo{} events, before the shower, in double precision. The four processes with at most one jet are run on a single core of an AMD EPYC 9655 processor, and the two processes with two jets, whose runs are much longer, on all 64 threads of a node with a 32-core AMD EPYC 9355 processor, on which hyper-threading is enabled.
The runs produce $10^4$ events for $pp\to e^+e^-$ and $pp\to t\bar t$, $5\times10^3$ for $pp\to e^+e^- j$, $pp\to e^+e^-+2j$ and $pp\to t\bar t j$, and $10^3$ for $pp\to t\bar t+2j$.
The processes are generated for proton collisions at $\sqrt{s}=13\,\mathrm{TeV}$ with five massless flavours, the \nnpdf{}3.1 \acr{NLO} parton densities~\cite{NNPDF:2017mvq} and $\muR=\muF=\HT/2$.
Jets are reconstructed with the anti-$k_T$ algorithm with $R=0.4$ and must satisfy $p_T>30\,\mathrm{GeV}$, $|\eta|<4.5$.
Leptons must satisfy $p_T>20\,\mathrm{GeV}$, $|\eta|<2.5$, $m_{e^+e^-}>66\,\mathrm{GeV}$.
The top quarks are stable.
The cross sections of all configurations agree with those of the \fortran{} runs within statistical fluctuations.

Collecting the phase-space points into batches has a cost of its own: on batches of eight points, the \fortran{} run takes up to 19\% longer than point by point.
For the simplest processes, where the real emission is a small part of the run, AVX-512 therefore brings no significant gain, and it even slows down $pp\to e^+e^-$.
The speed-up improves with the complexity of the process, and exceeds a factor two for $pp\to t\bar t+2j$, because the share $f$ of the run that is spent in the real-emission matrix elements increases: accelerating them alone cannot bring more than a factor $1/(1-f)$, given in the last column of the table.
The rest of the time is spent in the parts that remain in \fortran{}, which we examine next.

\begin{figure}[t]
\centering
\includegraphics[width=\textwidth]{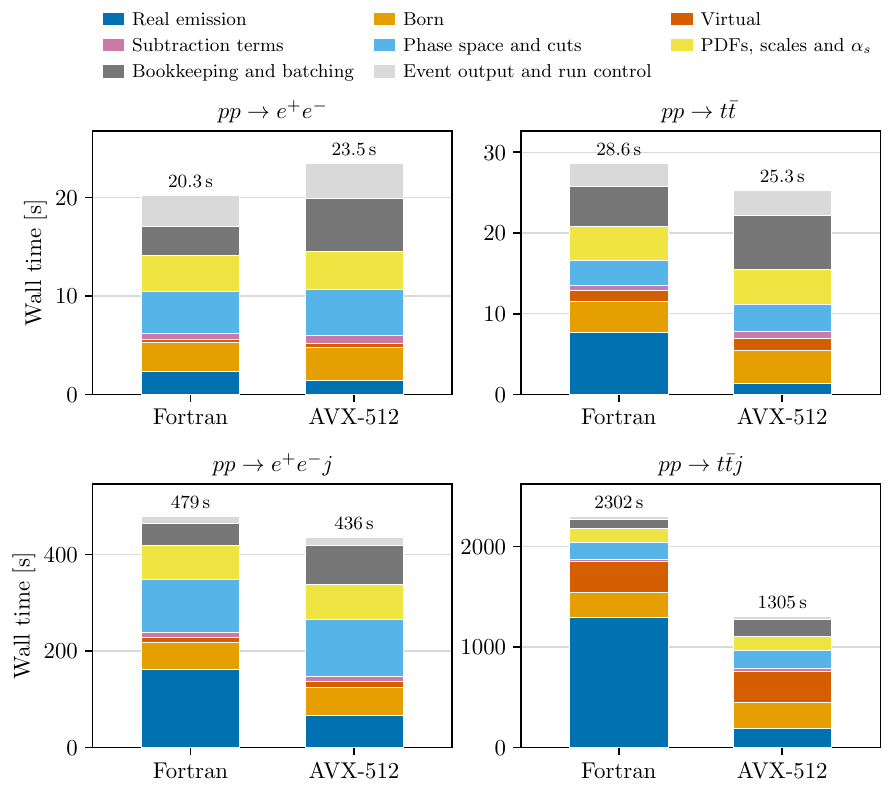}
\caption{Wall time of the single-core \mcatnlo{} runs of \cref{tab_nlo_acceleration_full_run}, split into the parts described in the text, with the real-emission matrix elements evaluated point by point by the \fortran{} code of \mg{} and by \madmatrix{} with AVX-512 on batches of eight points.
Medians over three random seeds; the full wall time of the run is indicated on top of each bar.}
\label{fig_nlo_acceleration_profile}
\end{figure}

With the real-emission amplitudes accelerated, the time of a single run is now distributed differently across its components.
To identify the next possible target for acceleration, each of the four single-core processes is profiled with \texttt{perf}~\cite{Linux:perf}, using the same settings, executables and hardware, for both the non-batched \fortran{} and the AVX-512 configurations.
The results are shown in \cref{fig_nlo_acceleration_profile}, for the following eight categories:
\begin{itemize}
    \item the three kinds of matrix elements, namely the real emission, the Born (including the colour-linked and spin-correlated Born) and the virtual;
    \item the subtraction terms, i.e.\ the \acr{FKS} and \mcatnlo{} counterterms, without the Born matrix elements they require;
    \item the phase space, including the \acr{FKS} sector functions, the adaptive integration grids and the cuts;
    \item the \acrpl{PDF}, the scales and the strong coupling;
    \item the bookkeeping of each phase-space point, which assembles its weights and handles the batches of points;
    \item and the output of the events and any remaining overhead.
\end{itemize}

With AVX-512, the share of the real emission drops significantly.
The remaining time is spread over several categories, none of which takes more than 27\% of a run.
Among them, the Born matrix elements represent 14 to 20\% of the run, and the virtual matrix elements up to 24\%.
In light of these results, the remaining tree-level matrix elements and the numerators of the one-loop amplitudes are the low-hanging fruit for further acceleration.
Both types of acceleration have been investigated and proved beneficial in \madvfold{}~\cite{Valassi:2026pgd}, a proof-of-concept project based on \mgamc{}.

The gain of such developments will still be limited by Amdahl's law, which makes them ill-advised for a \acr{GPU} port.
To reach the level of parallelism of a \acr{GPU}, the paradigm of the phase-space integrator has to change.
This change will be made through the interface to \madspace{}, for the phase-space generation and the subtraction, and to \madnis{}, for the adaptive sampling.

%% file: sub_fxfx.tex
\subsection{FxFx}
\label{subsection_fxfx}
\contributors{Rikkert Frederix, Stefano Frixione}

\fxfx{}~\cite{Frederix:2012ps} extends the multi-jet merging of
\cref{subsection_mlm} to \acr{NLO}: the samples of the core process $X$
with $n=0,\ldots,N$ additional partons are each computed at \acr{NLO} in \acr{QCD}
and matched to the parton shower with \mcatnlo{}
(\cref{subsection_nlo_intro}), so that observables with up to $N$
resolved jets are \acr{NLO} accurate, and those with $N+1$ jets \acr{LO} accurate.
Unlike at \acr{LO}, the samples overlap already at the matrix-element level:
the tree-level matrix element of $X$ plus $n$ partons is the Born $B$
of the $n$-parton sample and the real emission $R$ of the
$(n-1)$-parton sample. The merging has to remove this overlap without
spoiling, within each sample, the cancellations between $R$ and the
counterterms $C$ and $K^{(\rm MC)}$ of
\cref{eq_nlo_intro_H,eq_nlo_intro_S}.
\fxfx{} is one of the central functionalities of \mgamc{}. \mg{} keeps
its algorithm, which is presented here for the completeness of the \acr{NLO}
description, but changes its implementation in a few respects described
below.

\paragraph{Merging conditions}
Let $d_n$ be the scale at which the partons of an event pass from $n$
to $n-1$ jets with the exclusive $k_T$ algorithm~\cite{Catani:1993hr}
of radius $R=1$, i.e.\ the parton-level analogue of the differential
jet rates of \cref{subsection_mlm}, computed with either the Born
kinematics $\mathbf{p}_B$ or the real-emission kinematics
$(\mathbf{p}_B,\mathbf{p}_{\rm rad})$. With the merging scale $Q_{\rm cut}$, the cross sections of the
$\mathbb{S}$ and $\mathbb{H}$ events of the $n$-parton sample,
\cref{eq_nlo_intro_S,eq_nlo_intro_H}, become
\begin{align}
  \mathrm{d}\sigma^{(\mathbb{S})}_n &= \Big\{ \big[ B + V + I \big]\,\mathrm{d}\Phi_B
  + \big[ K^{(\rm MC)}\,\Theta_{n+1} - C \big]\,\mathrm{d}\Phi_B\,\mathrm{d}\Phi_{\rm rad} \Big\}\,
  \Theta\big(d_n(\mathbf{p}_B)-Q_{\rm cut}\big)\,,
  \label{eq_fxfx_S} \\
  \mathrm{d}\sigma^{(\mathbb{H})}_n &= \Big[ R\,\Theta\big(d_n(\mathbf{p}_B,\mathbf{p}_{\rm rad})-Q_{\rm cut}\big)
  - K^{(\rm MC)}\,\Theta\big(d_n(\mathbf{p}_B)-Q_{\rm cut}\big) \Big]
  \nonumber \\
  &\quad\times\Theta_{n+1}\,\mathrm{d}\Phi_B\,\mathrm{d}\Phi_{\rm rad}\,,
  \label{eq_fxfx_H}
\end{align}
where $\Theta_{n+1}=\Theta\big(Q_{\rm cut}-d_{n+1}(\mathbf{p}_B,\mathbf{p}_{\rm rad})\big)$
for $n<N$ and $\Theta_{N+1}=1$. The $n$ Born-level jets are thus
resolved above $Q_{\rm cut}$, and the real emission of the $n$-parton
sample is restricted to $d_{n+1}<Q_{\rm cut}$, except for the largest
multiplicity: above $Q_{\rm cut}$ the same matrix element is the Born
of the $(n+1)$-parton sample, so that it is counted once at each
phase-space point. As in \mlm{}, the samples with $n<N$ are exclusive
and the one with $n=N$ is inclusive. Since the \acr{MC} counterterm is
restricted in the same way, the shower of the $\mathbb{S}$ events must
not populate the region removed from the $\mathbb{H}$ events either;
this is enforced by the veto described below.

\paragraph{Sudakov reweighting and shower veto}
As in \acr{CKKW}~\cite{Catani:2001cc,Krauss:2002up}, the events are further reweighted
by Sudakov factors along their most probable shower history,
reconstructed from the Born kinematics for the $\mathbb{S}$ events and
from the real-emission kinematics, without its softest clustering, for
the $\mathbb{H}$ events, so that both are treated as $n$-parton
configurations. The $\mathcal{O}(\alpha_s)$ term of these factors is
subtracted from the $\mathbb{S}$ events, which leaves the \acr{NLO} expansion
of each sample unchanged. Above the softest clustering scale, the
Sudakov factors are computed analytically at \acr{NLL}. Between that scale
and $Q_{\rm cut}$ they are supplied by the shower itself, through an
\mlm{}-type veto that also enforces \cref{eq_fxfx_S,eq_fxfx_H} on the
showered events: an event of the $n$-parton sample is kept only if it
has exactly $n$ jets above $Q_{\rm cut}$ (at least $N$ for $n=N$),
matched to the jets of the matrix-element partons. The cuts on the
matrix-element partons are therefore imposed at a generation cut
$Q_{\rm cut}^{\rm ME}<Q_{\rm cut}$, as for \mlm{}. The renormalisation
scale is set as in MiNLO~\cite{Hamilton:2012np}, to the geometric mean
of the hard scale of $X$, with a weight equal to the power of
$\alpha_s$ of the zero-parton Born, and of the $n$ clustering scales;
the factorisation scale is the softest clustering scale. \fxfx{} is
not unitary: the inclusive rate is not constrained to coincide with
that of the zero-parton sample, and its residual dependence on
$Q_{\rm cut}$ is part of the merging systematics, to be assessed by
varying $Q_{\rm cut}$.

\paragraph{Changes with respect to \mgamc{}}
The shower of the $\mathbb{S}$ events now starts at their softest clustering scale, where the
Sudakov reweighting stops, with $K^{(\rm MC)}$ damped sharply above it
(\cref{subsection_mc_counterterm}). In \mgamc{}, this starting scale was often lower, so that
emissions between the two scales were suppressed neither by the Sudakov factors nor by the
shower~\cite{Frederix:2026qsf}. Since the scale depends on the Born configuration only, Born
spreading (\cref{subsection_negative_weights}) can now be used with \fxfx{}, whereas
\mcatnlo{}-$\Delta$ is not yet available with it. With \pythia{}8, the exponents of the
Sudakov factors also include the finite terms of the \pythia{}8 splitting kernels of massless
partons, integrated over the momentum fraction up to the bound set by its global-recoil phase
space. The same terms enter the $\mathcal{O}(\alpha_s)$ term subtracted from the $\mathbb{S}$
events, so that the \acr{NLO} accuracy is unaffected, while the Sudakov factors come closer to the
no-emission probability of the shower. Finally, the clustering, which dominated the \acr{CPU}
time, is much faster: the diagram topologies compatible with the clusterings performed so far
are tracked with bit masks, so that checking a candidate clustering takes a single bitwise
operation. For $W^+$ production with up to two jets at \acr{NLO}~\cite{Frederix:2026qsf}, the samples
are generated six times faster than with \mgamc{}, Born spreading lowers the fraction of
negative weights after merging by about three percentage points without changing the
predictions, and the new starting scale and finite terms change the merged distributions by up
to 12--14\% around the merging scale, comparable to their merging-scale dependence there.

\paragraph{Electroweak jets}
\fxfx{} also distinguishes the light partons that do not stem from
\acr{QCD} branchings~\cite{Frederix:2021agh}. In processes with $W$ or $Z$ bosons, a light parton can be attached to the rest of the process through a \acr{QCD} vertex, in which case it is a \acr{QCD} jet $j_{\rm QCD}$, or through an electroweak one, in which case it is an \acr{EW} jet $j_{\rm EW}$ (the weak jets of ref.~\cite{Frederix:2021agh}). The latter is a quark that has emitted the boson, $q\to q'W$, or that has exchanged it in the $t$ channel, like the tagging jets of vector-boson fusion. The two are unambiguously
distinguished in the soft and (quasi-)collinear limits; elsewhere the
classification is set by the clustering of the event, which, as for
\mlm{} (\cref{subsection_mlm}), follows all the propagators of the
diagrams, \acr{EW} ones included: a light parton emitted at a vertex that is
not a \acr{QCD} branching is a $j_{\rm EW}$. The shower generates the
$j_{\rm QCD}$ emissions, but not the $j_{\rm EW}$ ones, whose region
of low transverse momentum is regulated by the boson mass instead of
being logarithmically enhanced. Treated as merging jets, the
$j_{\rm EW}$ would be described at \acr{LO} below $Q_{\rm cut}$, as real
emission of the lower multiplicity, and at \acr{NLO} above it, as Born of
the higher one. Where they make up a large part of the cross section,
as in $t\bar tW$ production, in which they come with the $qg$ channel
that opens at \acr{NLO}, this results in discontinuities at $Q_{\rm cut}$
in the jet-resolution and jet transverse-momentum distributions, and
in a spurious dependence of the inclusive rate on
$Q_{\rm cut}$~\cite{Frederix:2021agh}.

The $j_{\rm EW}$ are therefore treated as part of the core process.
They do not enter the jet resolutions $d_n$ of
\cref{eq_fxfx_S,eq_fxfx_H}, their emission is not Sudakov suppressed,
and they are flagged in the event file, so that the veto in
\pythia{}8~\cite{Bierlich:2022pfr} neither requires them to match a
jet nor counts the jets they give rise to. This treatment is presently
available with \pythia{}8 only. An event with a $j_{\rm EW}$ is taken
from the sample in which this parton belongs to the Born, which
describes it at \acr{NLO} and over its full phase space, and is removed from
the next-lower multiplicity, where it would be a real emission. The
$j_{\rm QCD}$ are merged as above, and in the \mlm{} merging of
\cref{subsection_mlm} the $j_{\rm EW}$ are likewise not merging jets.
Away from the limits the classification is a convention, whose effect,
like that of $Q_{\rm cut}$, belongs to the merging systematics. With
this treatment, the jet-resolution distributions of $t\bar tW$
production are continuous across $Q_{\rm cut}$ and the inclusive rate
is stable under variations of $Q_{\rm cut}$. The merged rate is about 30\% above the \acr{NLO} \acr{QCD}
one~\cite{Frederix:2021agh} and consistent with the \acr{NNLO} \acr{QCD}
prediction that became available later~\cite{Buonocore:2023ljm}.

\begin{figure}[htbp]
    \centering
    \begin{subfigure}{0.49\textwidth}
        \centering
        \includegraphics[width=\textwidth]{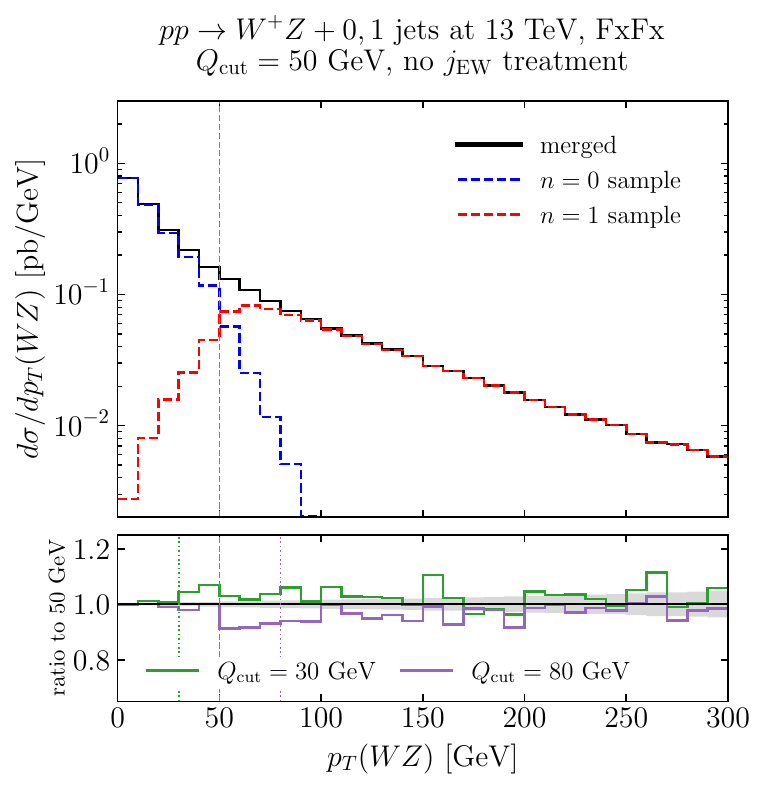}
        \caption{}
        \label{fig_fxfx_wz_ptwz_noewjet}
    \end{subfigure}
    \hfill
    \begin{subfigure}{0.49\textwidth}
        \centering
        \includegraphics[width=\textwidth]{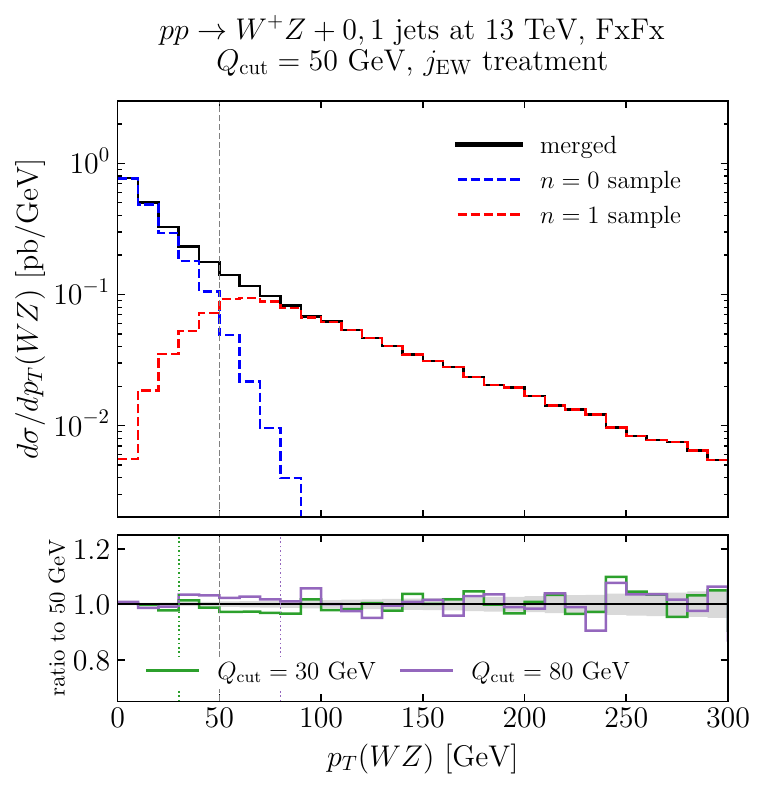}
        \caption{}
        \label{fig_fxfx_wz_ptwz_ewjet}
    \end{subfigure}
    \\[1ex]
    \begin{subfigure}{0.49\textwidth}
        \centering
        \includegraphics[width=\textwidth]{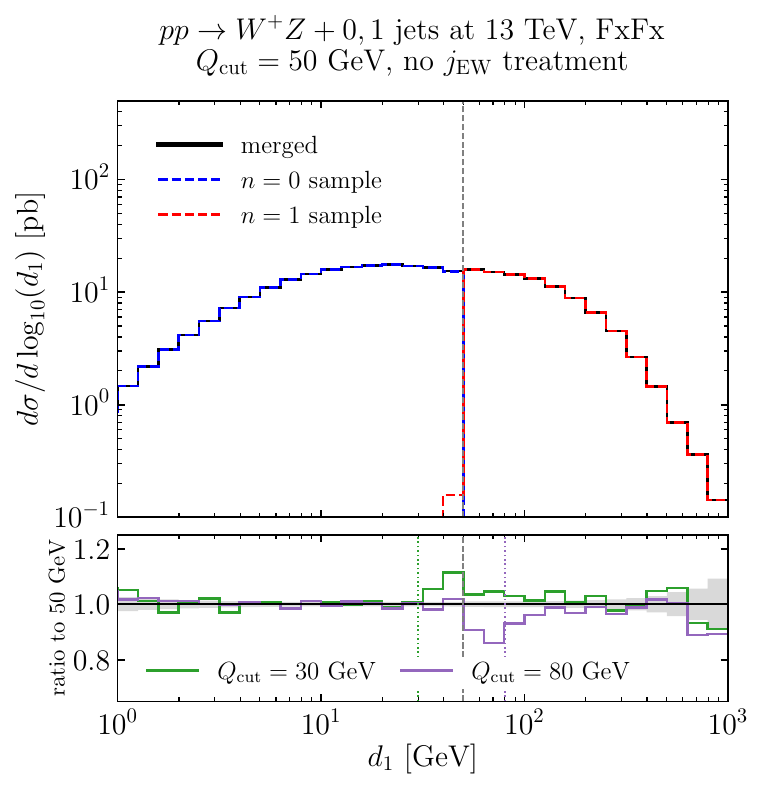}
        \caption{}
        \label{fig_fxfx_wz_d1_noewjet}
    \end{subfigure}
    \hfill
    \begin{subfigure}{0.49\textwidth}
        \centering
        \includegraphics[width=\textwidth]{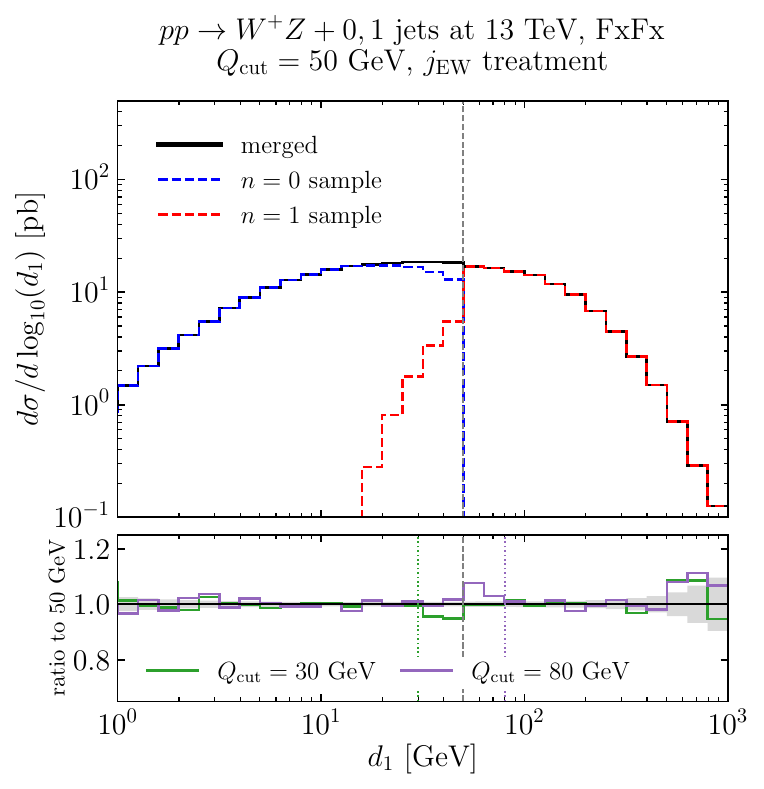}
        \caption{}
        \label{fig_fxfx_wz_d1_ewjet}
    \end{subfigure}
    \caption{Transverse momentum of the $W^+Z$ pair (top) and
    differential jet rate $d_1$ (bottom) in $pp\to W^+Z$ at
    $\sqrt{s}=13\,\mathrm{TeV}$, with \fxfx{} merging of the $n=0$ and $n=1$
    samples at \acr{NLO}: without the $j_{\rm EW}$
    treatment, i.e.\ with all light partons treated as merging jets
    (left), and with it (right). Upper panels: merged
    result (solid black) and contributions of the $n=0$ (dashed blue)
    and $n=1$ (dashed red) samples for $Q_{\rm cut}=50\,\mathrm{GeV}$
    (vertical dashed line); the bin of $d_1$ that contains
    $Q_{\rm cut}$ receives both. Lower panels: merged result for
    $Q_{\rm cut}=30$ (green) and $80\,\mathrm{GeV}$ (purple) over
    the one for $50\,\mathrm{GeV}$, whose statistical uncertainty is the grey band.
    The vertical dotted lines mark these two values of $Q_{\rm cut}$.}
    \label{fig_fxfx_wz}
\end{figure}

\paragraph{Electroweak jets in $WZ$ production}
The $j_{\rm EW}$ are not specific to $t\bar tW$ production. In $WZ$
production the Born, $q\bar q'\to WZ$, has no gluon-initiated channel
and is suppressed by an approximate radiation zero, which the real
emission breaks, so that the \acr{NLO} corrections are large, with a $K$-factor of about 1.8
at $13\,\mathrm{TeV}$~\cite{Grazzini:2016swo}. In the $qg$ channel, the $W$ or the
$Z$ boson can be emitted by the outgoing quark of $Z$+jet or $W$+jet
production, whose cross sections are much larger: these
configurations, which are at the origin of the large corrections at
high transverse momentum~\cite{Rubin:2010xp,Campanario:2012fk},
contain $j_{\rm EW}$. \Cref{fig_fxfx_wz} shows the merging of the
$n=0$ and $n=1$ samples at \acr{NLO} for $pp\to W^+Z$ at $13\,\mathrm{TeV}$, with
$Q_{\rm cut}=50\,\mathrm{GeV}$, without the $j_{\rm EW}$ treatment, i.e.\ with
all light partons treated as merging jets (left), and with it
(right). The samples are generated with five flavours and $m_b=0$, with the
\nnpdf{}2.3 \acr{NLO} (\acr{QED}) parton densities and $\alpha_s(m_Z)=0.119$, also in the
shower, with the \fxfx{} scales and a generation cut
$Q_{\rm cut}^{\rm ME}=10\,\mathrm{GeV}$, and comprise $10^6$ events each. They are
showered with \pythia{}8.317 with stable $W$ and $Z$ bosons, without hadronisation
or multiple interactions, and $d_1$ is computed from the partons after the shower.
Without the treatment, the $n=1$ sample starts only at
$Q_{\rm cut}$ in the differential jet rate $d_1$; below it, the
$j_{\rm EW}$ are described by the real emission of the $n=0$ sample
alone, and the merged distribution shows a dip just below $Q_{\rm cut}$
(\cref{fig_fxfx_wz_d1_noewjet}). With the treatment, the $n=1$ sample
extends well below $Q_{\rm cut}$, where its $j_{\rm EW}$ make up a sizeable
part of the merged result, the $n=0$ sample is reduced correspondingly,
and the merged distribution is smooth across $Q_{\rm cut}$
(\cref{fig_fxfx_wz_d1_ewjet}). In $p_T(WZ)$, where the shower smears the
transition between the two samples, the $n=1$ sample takes over at lower
transverse momenta
(\cref{fig_fxfx_wz_ptwz_noewjet,fig_fxfx_wz_ptwz_ewjet}). Since the
$j_{\rm EW}$ below $Q_{\rm cut}$ are now described at \acr{NLO} by the $n=1$
sample instead of at \acr{LO} by the $n=0$ one, the merged rate increases by a
few per cent; the increase is concentrated at intermediate values of $d_1$
and $p_T(WZ)$, while their tails are hardly affected.

The lower panel of each plot of \cref{fig_fxfx_wz} shows the dependence on the merging scale,
for $Q_{\rm cut}=30$ and $80\,\mathrm{GeV}$. Since $Q_{\rm cut}$ enters
\cref{eq_fxfx_S,eq_fxfx_H} only through the shower veto, these predictions are
obtained by showering the same parton-level events. Without the treatment, the
$j_{\rm EW}$ with $d_1$ between the two values of $Q_{\rm cut}$ pass from the Born
of the $n=1$ sample, at \acr{NLO}, to the real emission of the $n=0$ sample, at \acr{LO}, when
$Q_{\rm cut}$ increases. The merged rate therefore decreases steadily with
$Q_{\rm cut}$, by about 4\% between 30 and $80\,\mathrm{GeV}$, and both distributions
change visibly between the merging scales. With the treatment, the merged rate
changes by only about 1\%, as for $t\bar tW$ production, the dependence of $d_1$
around the merging scales is about halved, and $p_T(WZ)$ changes by a few per cent at
most.

%% file: sub_negative_weights.tex
\subsection{Reduction of negative weights}
\label{subsection_negative_weights}
\contributors{Rikkert Frederix, Stefano Frixione, Paolo Torrielli, Andrea Valassi, Marco Zaro}

The \mcatnlo{}~\cite{Frixione:2002ik} cross sections of
\cref{eq_nlo_intro_H,eq_nlo_intro_S} are not positive definite, and a fraction $f$ of the unweighted events
carries a negative weight: $\mathbb{H}$ events where $K^{(\rm MC)}$
exceeds $R$, $\mathbb{S}$ events where the virtual and counterterm
contributions overcome the Born, and the separate virt events of the virt-trick where the virtual lies below its surrogate, $\mathcal{V}<\mathcal{V}_{\rm surr}$
(\cref{subsection_virt_trick}). Negative weights do not bias the
predictions, but they reduce the statistical power of a sample: for
$N$ events with weights $\pm w$, the Kish effective size of
\cref{eq_lo_intro_kish} is $N_{\rm eff}=(1-2f)^2N$, so that the number
of events needed for a given statistical precision grows as
$(1-2f)^{-2}$, and with it the cost of generating, showering and
simulating the detector response for them. This is a global measure:
the fraction of negative weights, and with it the effective
statistics, varies over the phase space, so that a given bin of a
distribution can be penalised more than the sample as a whole.
In the \powheg{} method~\cite{Nason:2004rx,Frixione:2007vw}, the
hardest emission is generated with the exponentiated real-emission
matrix element rather than by the shower. The fraction of negative
weights is then much smaller, but the predictions contain terms beyond
\acr{NLO} that originate from the real-emission matrix element, whereas in
\mcatnlo{} all of them come from the shower~\cite{Frederix:2020trv}.
Folding~\cite{Nason:2007vt,Alioli:2010xd,Frederix:2020trv}
(\cref{subsection_nlo_intro}) reduces the negative $\mathbb{S}$
weights by evaluating the radiative part of their integrand at several
points per event. \mg{} offers two methods that modify the integrands
instead, without affecting the \acr{NLO} accuracy of the predictions:
\mcatnlo{}-$\Delta$~\cite{Frederix:2020trv}, for the $\mathbb{H}$ events,
which has been available since version 3.5.0 of \mgamc{}~\cite{Alwall:2014hca}, and Born
spreading~\cite{Frederix:2023hom,Frederix:2026qsf}, for the $\mathbb{S}$ events, which
was never released in \mgamc{} and is new in \mg{}.\footnote{They are switched on with \texttt{mcatnlo\_delta} and \texttt{born\_spreading} in the run card.}
They can be combined with each other and with folding. Efforts
to reduce negative weights have also been pursued in the \mcatnlo{}
implementations of \sherpa{}~\cite{Danziger:2021xvr} and
\herwig{}~\cite{Whitehead:2025ffi}, by redistributing exactly the
contributions of the generation paths that lead to the same
event~\cite{Shyamsundar:2025nzn}, and by reweighting unweighted Born
events with large folding~\cite{ElFarkh:2026wtx}. Matching
schemes that are positive definite by construction avoid them
altogether~\cite{Jadach:2015mza,Sarmah:2024hdk,Nason:2021xke,vanBeekveld:2025lpz,Sarmah:2025vnb,Assi:2026mzp}.
Negative weights can also be removed after the generation, at the price
of a controlled bias, by resampling or reweighting the events with their
neighbours in phase
space~\cite{Andersen:2020sjs,Andersen:2021mvw,Andersen:2023cku,Nachman:2020fff,Nachman:2025lid},
which is complementary to the methods of this section.

\paragraph{\mcatnlo{}-$\Delta$}
Most negative $\mathbb{H}$ weights come from soft and collinear
emissions, where the shower of the $\mathbb{S}$ events already
describes the radiation. \mcatnlo{}-$\Delta$~\cite{Frederix:2020trv}
suppresses the $\mathbb{H}$ events in this region by a factor
$\Delta$, and moves the remainder to the $\mathbb{S}$ events,
\begin{align}
  \mathrm{d}\sigma^{(\mathbb{H})}_{\Delta} &= \Delta\,\big[ R - K^{(\rm MC)} \big]\,\mathrm{d}\Phi_B\,\mathrm{d}\Phi_{\rm rad}\,,
  \label{eq_negative_weights_H} \\
  \mathrm{d}\sigma^{(\mathbb{S})}_{\Delta} &= \big[ B + V + I \big]\,\mathrm{d}\Phi_B
  + \big[ \Delta\,K^{(\rm MC)} + (1-\Delta)\,R - C \big]\,\mathrm{d}\Phi_B\,\mathrm{d}\Phi_{\rm rad}\,,
  \label{eq_negative_weights_S}
\end{align}
whose sum is the \acr{NLO} cross section for any
$\Delta(\mathbf{p}_B,\mathbf{p}_{\rm rad})$. In \mcatnlo{}-$\Delta$, $\Delta$ is the
probability that the shower, started from the Born configuration,
emits nothing harder than the real emission. This amounts to the
product, over the Born partons, of the no-emission probabilities of the
shower, given by Sudakov form factors like that of
\cref{eq_mlm_sudakov}, from the starting scale of each colour
connection down to the value of the shower evolution variable for the
real emission. It equals one where the latter is in a dead zone of
the shower. Hence
$0\le\Delta\le1$ and $\Delta=1+\mathcal{O}(\alpha_s)$, so that
\cref{eq_negative_weights_H,eq_negative_weights_S} differ from
\cref{eq_nlo_intro_H,eq_nlo_intro_S} only beyond \acr{NLO}, and the
logarithmic accuracy of the shower is kept. For hard emissions,
$\Delta\to1$, and the $\mathbb{H}$ events, which give the \acr{NLO} accuracy
there, are unchanged. In the soft and collinear limits, $\Delta\to0$,
and the $\mathbb{H}$ contribution, including most of the region where
$K^{(\rm MC)}$ exceeds $R$, is moved to the $\mathbb{S}$ events, whose
integrand is dominated by the positive Born. The fraction of negative
$\mathbb{H}$ events thus decreases strongly, while that of the
$\mathbb{S}$ events increases slightly, which makes folding more
effective with \mcatnlo{}-$\Delta$ than with \mcatnlo{}. The predictions
of the two agree within the matching
uncertainties~\cite{Frederix:2020trv}. Since $\Delta$ must follow the
no-emission probability of the shower, \mg{} reproduces the evolution variable and the dead zones
of \pythia{}8~\cite{Bierlich:2022pfr} for each real-emission
configuration, and interpolates Sudakov form factors tabulated with
\pythia{}8 before the integration~\cite{Frederix:2020trv};
\mcatnlo{}-$\Delta$ is therefore
available for \pythia{}8 only. Unlike \mgamc{}, where the event generation had to be linked to \pythia{}8 for this purpose, \mg{} needs no \pythia{}8 installation to generate \mcatnlo{}-$\Delta$ events: the tables are shipped with the code. The formulation of \mcatnlo{}-$\Delta$ along the shower
histories of the \acr{MC} counterterms is discussed in
\cref{subsection_mc_counterterm}.

\paragraph{Born spreading}
In \cref{eq_nlo_intro_S}, the Born-level term $B+V+I$ does not depend
on $\mathbf{p}_{\rm rad}$, and is thus spread uniformly over the radiation
phase space in the integration, whereas $K^{(\rm MC)}-C$ is large, and
of either sign, close to the soft and collinear limits. The
$\mathbb{S}$ integrand is therefore negative where $K^{(\rm MC)}-C$ is
negative and larger in size than the Born-level term. Born
spreading~\cite{Frederix:2023hom} distributes the Born non-uniformly,
\begin{equation}
  \mathrm{d}\sigma^{(\mathbb{S})} = \bigg[ B\,G + \frac{V+I}{\int\mathrm{d}\Phi_{\rm rad}}
  + K^{(\rm MC)} - C \bigg]\,\mathrm{d}\Phi_B\,\mathrm{d}\Phi_{\rm rad}\,,
  \qquad \int\mathrm{d}\Phi_{\rm rad}\,G(\mathbf{p}_B,\mathbf{p}_{\rm rad}) = 1\,,
  \label{eq_negative_weights_spreading}
\end{equation}
which reduces to \cref{eq_nlo_intro_S} for
$G=1/\int\mathrm{d}\Phi_{\rm rad}$. Since the $\mathbb{S}$ events have
the Born kinematics, their distributions depend only on the integral of
\cref{eq_negative_weights_spreading} over $\mathbf{p}_{\rm rad}$, which is the
same for any normalised spreading function $G$. Born spreading
therefore introduces no bias, provided that the shower starting scales
of the $\mathbb{S}$ events depend on $\mathbf{p}_B$
only~\cite{Frederix:2023hom}, as they do in \mg{} (\cref{subsection_mc_counterterm}). The function $G$ is
chosen to concentrate the Born where the rest of the integrand is
negative.
Ref.~\cite{Frederix:2023hom} took it proportional to the negative part
of the other terms of the integrand, divided by $B$ and averaged over
$\mathbf{p}_B$. In \mg{}, $G$ is instead a table of $40\times40$ bins in the
radiation variables $\xi$ and $y$ for each \acr{FKS} sector, independent of
$\varphi$. At the start of the grid setup, it is fitted on
$8\times10^5$ phase-space points, by minimising the sum of the negative
parts of the integrand of \cref{eq_negative_weights_spreading} under
the normalisation condition, and it is kept only if it reduces this sum
significantly on $2\times10^5$ independent points. The integration grids
are then adapted to the spread integrand. The overhead is thus a fixed
cost of the grid setup, independent of the number of events, whereas
folding multiplies the evaluations of the radiative part of the integrand
for every event by the number of folds. Folding with many
folds can remove more negative $\mathbb{S}$ weights, but at a much
higher cost~\cite{Frederix:2023hom}.

\begin{table}[t]
\centering
\small\setlength{\tabcolsep}{2.4pt}
\begin{tabular}{lrrrrrrrrr}
\toprule
& \multicolumn{3}{c}{baseline} & \multicolumn{3}{c}{Born spreading} & \multicolumn{3}{c}{\mcatnlo{}-$\Delta$} \\
\cmidrule(lr){2-4}\cmidrule(lr){5-7}\cmidrule(lr){8-10}
process & \acr{CPU} time & $f$ & $N/N_{\rm eff}$ & \acr{CPU} time & $f$ & $N/N_{\rm eff}$ & \acr{CPU} time & $f$ & $N/N_{\rm eff}$ \\
\midrule
$pp\to e^+e^-$ & 10\,min\,47\,s & 7.0\% & 1.35 & 25\,min\,10\,s & 3.3\% & 1.14 & 11\,min\,10\,s & 5.4\% & 1.26 \\
$pp\to H$ & 16\,min\,17\,s & 5.9\% & 1.28 & 24\,min\,19\,s & 3.8\% & 1.17 & 18\,min\,27\,s & 3.1\% & 1.14 \\
$pp\to t j$ ($t$-ch.) & 41\,min\,4\,s & 29.1\% & 5.70 & 52\,min\,57\,s & 27.6\% & 5.00 & 47\,min\,16\,s & 23.5\% & 3.56 \\
$pp\to t\bar t$ & 41\,min\,11\,s & 21.4\% & 3.06 & 1\,h\,3\,min & 19.3\% & 2.65 & 46\,min\,47\,s & 13.1\% & 1.84 \\
$pp\to t\bar tW^+$ & 2\,h\,23\,min & 14.4\% & 1.97 & 2\,h\,36\,min & 14.1\% & 1.93 & 2\,h\,7\,min & 9.6\% & 1.53 \\
\bottomrule
\end{tabular}
\caption{Fraction $f$ of the events with a negative weight, ratio $N/N_{\rm eff}=(1-2f)^{-2}$ of the number of events to the Kish effective size of \cref{eq_lo_intro_kish}, i.e.\ the factor by which the number of events needed for a given statistical precision grows, and total \acr{CPU} time of the event generation, summed over all jobs and without the shower: with neither Born spreading nor \mcatnlo{}-$\Delta$ (baseline), with Born spreading, and with \mcatnlo{}-$\Delta$. Samples of $10^6$ events for the \acr{LHC} at $13\,\mathrm{TeV}$, with the setup given in the text.}
\label{tab_negative_weights_results}
\end{table}

\paragraph{Performance}
\Cref{tab_negative_weights_results} compares the fraction $f$ and the
\acr{CPU} time of the baseline, where both methods are switched off, with those obtained
with Born spreading and with \mcatnlo{}-$\Delta$, for five processes.
The samples are generated with \mg{} in the five-flavour scheme with the \acr{MC} counterterms of \pythia{}8, the \nnpdf{}4.0 \acr{NLO} parton densities with $\alpha_s(m_Z)=0.118$~\cite{NNPDF:2021njg}, $\muR=\muF=\HT/2$, and no cuts apart from $m_{e^+e^-}>30\,\mathrm{GeV}$ for Drell--Yan. The top quarks and the $W$ boson are stable, and $pp\to H$ is computed in the Higgs effective theory.
The \acr{CPU} times are measured on a workstation with an AMD Ryzen Threadripper 3990X processor, each run using 32 of its 64 cores, with at most two runs at a time.
Born spreading
halves $f$ for Drell--Yan and lowers it by a third for $pp\to H$, but lowers
it by less than three percentage points for the processes with top
quarks. \mcatnlo{}-$\Delta$ lowers $f$ by 1.6 to 5.6 percentage points,
and by 8.3 for $t\bar t$ production, from 21.4\% to 13.1\%. For $t\bar t$,
the number of events needed for a given statistical precision is then
1.7 times smaller, for a 14\% longer run, i.e.\ about 30\% less \acr{CPU}
time per effective event, and the saving is larger
when the shower and the detector simulation of the events are
included. The gain of each method depends on how the negative weights
are shared between $\mathbb{S}$ and $\mathbb{H}$ events, which differs
from process to process; for $t$-channel single-top production,
neither method brings $f$ below 23\%. The extra \acr{CPU} time of Born
spreading, 10 to 55\% except for Drell--Yan, comes mainly from the fit
of $G$ and the second grid adaptation, a fixed cost that is large
compared with the short Drell--Yan baseline run, and whose share
decreases for larger samples.

\paragraph{Outlook}
Recently, a variant of the Born spreading method based on \acr{ML} techniques has been proposed~\cite{Beccatini:2026jdh}, with promising results obtained with either decision trees~\cite{Breiman:2017lcz,Quinlan:1986gsq,Quinlan:1993c45} or normalising flows~\cite{Tabak:2013cnz,
Rippel:2013density,Dinh:2014mzt,
Rezende:2015ocs,Papamakarios:2019fms}.
An implementation in \mg{} is foreseen, together with the neural control variate approach discussed in \cref{section_ml}.
Folding, for its part, has been shown to profit from hardware acceleration in \madvfold{}~\cite{Valassi:2026pgd}; \mg{} will follow once the vectorisation of the real emission (\cref{subsection_nlo_acceleration}) is extended to the Born-like amplitudes, at which point the interest of folding will be reassessed.

\mcatnlo{}-$\Delta$ reduces the number of negative $\mathbb{H}$ events, but does
not remove them. The multiplicative-accumulative matching (MAcNLOPS)
proposed in ref.~\cite{Nason:2021xke} does: where $K^{(\rm MC)}>R$,
the $\mathbb{H}$ events are discarded, and the $\mathbb{S}$ events
whose first shower emission falls there are kept only with probability
$R/K^{(\rm MC)}$, which compensates them up to terms beyond \acr{NLO}. A
first implementation, for $pp\to ZZ$ with \mgamc{} and \pythia{}8,
removes all the negative $\mathbb{H}$ weights at a negligible cost and
agrees with \mcatnlo{} up to power-suppressed
effects~\cite{Che:2026mep}. Its extension to final-state radiation
requires the shower history of the first emission to be identified; the
formulation of the \acr{MC} counterterms of \cref{subsection_mc_counterterm},
history by history, provides the basis for this.

%% file: sub_polarization_nlo.tex
\subsection{QCD corrections for polarised samples}
\label{subsection_nlo_polarization}
\contributors{Olivier Mattelaer, Richard Ruiz}

Compared with \mgamc{}, \mg{} adds the possibility of generating samples
at \acr{NLO} in \acr{QCD} for polarised heavy states,
for processes generated automatically from the user's input.
This complements the dedicated calculations and implementations
for polarised weak bosons in other tools,
at fixed order up to \acr{NNLO} in \acr{QCD}~\cite{Denner:2020bcz,Poncelet:2021jmj,Pellen:2021vpi,Carrivale:2025mjy,Denner:2026phn},
matched to parton showers~\cite{Pelliccioli:2023zpd,Haisch:2025jqr},
and with approximate \acr{NLO} corrections~\cite{Hoppe:2023uux}.

As at \acr{LO} accuracy
(\cref{subsection_polarization}),
polarised predictions at \acr{NLO}
are not Lorentz invariant.
They require a reference frame,
for which \mg{} provides a process-dependent default.
On the technical side,
in addition to the boost of the momenta,
some \mcatnlo{} counterterms~\cite{Frixione:2002ik} had to be rewritten so that they
do not depend on a specific reference frame.

\begin{table}[htbp]
  \centering
  \small
  \begin{tabular}{lccc}
  \toprule
  & $\sigma_{\rm LO}$ [pb] & $\sigma_{\rm NLO}$ [pb] & $K$ \\
  \midrule
  \multicolumn{4}{l}{$pp \to Z j$ ($Z$ rest frame)} \\
  $Z_0$ (longitudinal) & $1\,556.3 \pm 1.7$ & $2\,163.6 \pm 3.9$ & $1.390 \pm 0.003$ \\
  $Z_T$ (transverse) & $5\,242.5 \pm 6.9$ & $7\,141.2 \pm 15.3$ & $1.362 \pm 0.003$ \\
  \cmidrule{2-2}\cmidrule{3-3}
  sum, $\sum_\lambda\sigma_\lambda$ & $6\,798.8 \pm 7.1$ & $9\,304.9 \pm 15.8$ & $1.369 \pm 0.003$ \\
  unpolarised & $6\,802.2 \pm 8.4$ & $9\,323.1 \pm 27.7$ & $1.371 \pm 0.004$ \\
  \midrule
  \multicolumn{4}{l}{$pp \to t\bar t$ ($t\bar t$ rest frame)} \\
  $t_+\bar t_+$ & $141.9 \pm 0.2$ & $207.0 \pm 0.4$ & $1.459 \pm 0.004$ \\
  $t_+\bar t_-$ & $72.3 \pm 0.1$ & $105.7 \pm 0.2$ & $1.461 \pm 0.004$ \\
  $t_-\bar t_+$ & $72.3 \pm 0.1$ & $105.7 \pm 0.2$ & $1.461 \pm 0.003$ \\
  $t_-\bar t_-$ & $141.9 \pm 0.2$ & $207.0 \pm 0.4$ & $1.459 \pm 0.004$ \\
   \cmidrule{2-2}\cmidrule{3-3}
  sum, $\sum_\lambda\sigma_\lambda$ & $428.4 \pm 0.4$ & $625.4 \pm 0.6$ & $1.460 \pm 0.002$ \\
  unpolarised & $429.6 \pm 0.6$ & $625.7 \pm 1.0$ & $1.457 \pm 0.003$ \\
  \midrule
  \multicolumn{4}{l}{$pp \to ZZ$ ($ZZ$ rest frame)} \\
  $Z_0Z_0$ & $0.667 \pm 0.002$ & $0.867 \pm 0.002$ & $1.301 \pm 0.005$ \\
  $Z_0Z_T$ & $2.646 \pm 0.011$ & $3.644 \pm 0.008$ & $1.377 \pm 0.006$ \\
  $Z_TZ_T$ & $8.162 \pm 0.013$ & $10.078 \pm 0.020$ & $1.235 \pm 0.003$ \\
   \cmidrule{2-2}\cmidrule{3-3}
  sum, $\sum_\lambda\sigma_\lambda$ & $11.475 \pm 0.017$ & $14.590 \pm 0.022$ & $1.271 \pm 0.003$ \\
  unpolarised & $11.488 \pm 0.026$ & $14.636 \pm 0.032$ & $1.274 \pm 0.004$ \\
  \bottomrule
  \end{tabular}
  \caption{Polarised and unpolarised cross sections at \acr{LO} and \acr{NLO} in \acr{QCD} at $\sqrt{s} = 13\,\mathrm{TeV}$,
  for $pp \to Z j$ (top)
    with the polarisation of the $Z$ defined in its own rest frame, as well as
    $pp \to t\bar t$ (middle) and
    $pp \to ZZ$ (bottom)
    with the helicities defined in the rest
    frame of the pair. $Z_0Z_T$ includes both assignments of the two
    polarisations to the identical bosons. Uncertainties are Monte
    Carlo only. See the text for details on the technical setup.}
  \label{tab_polarization_closure}
\end{table}

\paragraph{Closure and $K$-factors}
\Cref{tab_polarization_closure} collects the polarised and unpolarised cross
sections at $\sqrt{s}=13\,\mathrm{TeV}$
for $pp\to Z j$,
$pp\to t\bar t$
and $pp\to ZZ$
at \acr{LO} and \acr{NLO} in \acr{QCD}.
For $pp \to Z j$, the polarisation is defined
in the rest frame of the $Z$,
reached by a boost along the beam followed by a transverse one,
with the $z$ axis of that frame,
the Collins--Soper axis~\cite{Collins:1977iv},
as quantisation axis.
For the other two processes,
it is the helicity of each particle
in the rest frame of the heavy pair.
To make the Born cross section of the $Z j$ process finite,
we impose the generator-level cuts
\begin{align}
\label{eq_polarization_nlo_cuts_zj}
 p_T(j) > 30\,\mathrm{GeV} \quad\text{and}\quad
 |\eta_j| < 4.0\,.
\end{align}

The table also gives the \acr{NLO} $K$-factor,
$K=\sigma_{\rm NLO}/\sigma_{\rm LO}$,
and the incoherent sum of the polarised cross sections,
$\sum_\lambda\sigma_\lambda$.
The renormalisation and factorisation scales are set to $\muR = \muF = \HT/2$,
and the four-flavour \nnpdf{}4.0~\acr{NLO} set~\cite{NNPDF:2021njg}
is used at both orders.

\begin{figure}[!t]
\centering
\includegraphics[width=0.55\textwidth]{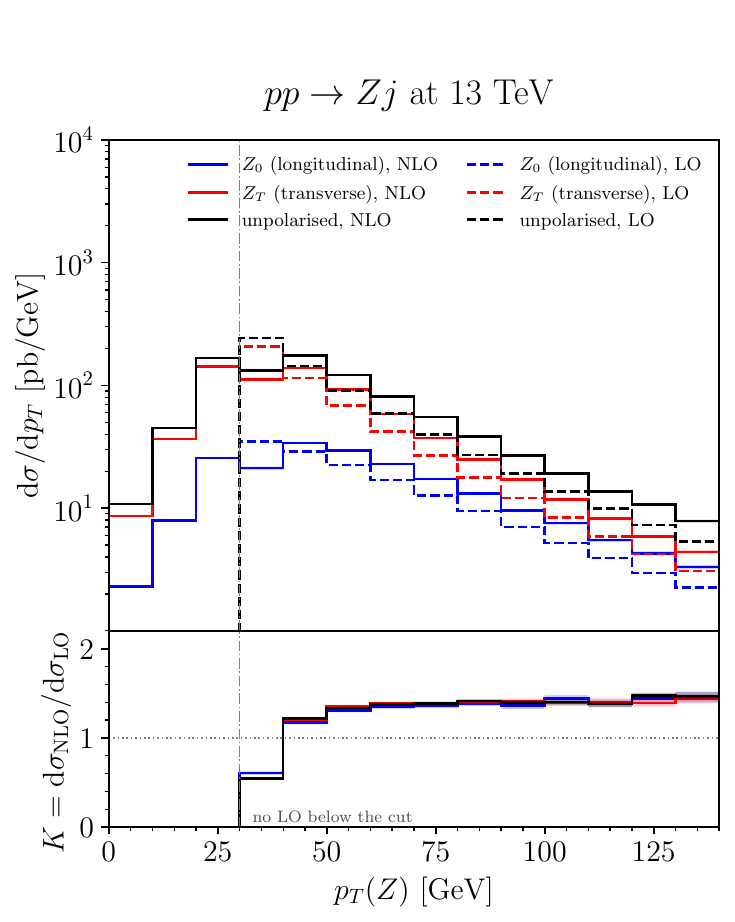}
\caption{Upper panel: the $p_T(Z)$ spectrum
for $pp \to Z j$ at \acr{NLO} in \acr{QCD} (solid) and \acr{LO} (dashed),
separated into longitudinal and transverse polarisations
defined in the $Z$ rest frame,
with the setup of \cref{tab_polarization_closure}.
The unpolarised spectrum (black) is shown for reference.
A vertical line at $p_T(Z)=30\,\mathrm{GeV}$
marks the $p_T(j)$ cut of \cref{eq_polarization_nlo_cuts_zj}.
Lower panel: the differential \acr{NLO} $K$-factors.
Bands denote Monte Carlo uncertainties.}
\label{fig_polarization_kfactor}
\end{figure}

For each process, the sum of the polarised cross sections agrees
with the unpolarised one at both orders,
within the Monte Carlo uncertainties.
The $K$-factors are not
identical for the polarisation states.
For $pp\to ZZ$, they range from $1.23$ for $Z_TZ_T$
to $1.38$ for $Z_0Z_T$.
These differences reflect the spin correlations of the pair
and the opening of new spin configurations
beyond \acr{LO}.\footnote{For example,
in inclusive $pp\to W^\pm$ or $Z$ production with massless quarks,
the boson is purely transverse at \acr{LO},
its spin being aligned with the beam axis.
The longitudinal state first appears with the emission of a jet,
so that the \acr{NLO} prediction for $pp\to W_{0}$ or $Z_{0}$
is only of \acr{LO} accuracy and no $K$-factor can be defined.}
For $pp\to t\bar t$, by contrast, the $K$-factor is the same,
$K\approx1.46$, for the four helicity configurations.
For $pp\to Z j$, the difference is small,
$K\approx1.39$ for the longitudinal case
against $K\approx1.36$ for the transverse one, and comes from
the region around the $p_T(j)$ threshold, below $p_T(Z)=50\,\mathrm{GeV}$,
where the $K$-factor is larger for the longitudinal
than for the transverse cross section:
above $p_T(Z)=50\,\mathrm{GeV}$ the two $K$-factors agree within their uncertainties
(\cref{fig_polarization_kfactor}).
Differences in the size of \acr{QCD} corrections
between polarisation configurations
are the driving motivation for
polarised predictions at \acr{NLO}:
in general, a polarised \acr{LO} prediction cannot be brought
to \acr{NLO} accuracy by a naive
rescaling with the $K$-factor
of unpolarised production.

\Cref{fig_polarization_kfactor}
shows that such a rescaling can nevertheless be a good approximation
for a specific observable in a restricted kinematic region.
The differential $K$-factors, defined as
$K =
(\mathrm{d}\sigma_{\rm NLO}/\mathrm{d}p_T)/(\mathrm{d}\sigma_{\rm LO}/\mathrm{d}p_T)$,
range from being ill-defined
for $p_T(Z)$ below the $p_T(j)=30\,\mathrm{GeV}$ threshold,
to being below unity just beyond the $p_T(j)$ threshold,
to reaching $K\approx1.35$
for $p_T(Z)$ above $50\,\mathrm{GeV}$
and rising slowly to about $1.45$ at $140\,\mathrm{GeV}$.
The longitudinal, transverse and unpolarised $K$-factors
agree within their uncertainties,
the longitudinal one being slightly lower
between $50$ and $80\,\mathrm{GeV}$.
The first two features are fixed-order artefacts
of the edge of the Born phase space at $p_T(Z)=p_T(j)$:
the region below it is populated only by real emissions,
and just above it the jet cut restricts the real emission,
so that the negative virtual correction
is not compensated~\cite{Catani:1997xc}.

\begin{table}[!t]
\centering
\small
\begin{tabular}{lcccc}
\toprule
frame & $\sigma_{\rm LO}$ [pb] & $\sigma_{\rm NLO}$ [pb]
& $f^{00}_{\mathrm{LO}}$ & $f^{00}_{\mathrm{NLO}}$ \\
\midrule
$W^+$ rest frame & $2.786 \pm 0.003$ & $3.913 \pm 0.007$ & $0.0965 \pm 0.0002$ & $0.1022 \pm 0.0003$ \\
$W^-$ rest frame & $2.632 \pm 0.005$ & $3.685 \pm 0.008$ & $0.0911 \pm 0.0002$ & $0.0963 \pm 0.0003$ \\
$W^+W^-$ rest frame & $1.224 \pm 0.002$ & $1.790 \pm 0.004$ & $0.0424 \pm 0.0001$ & $0.0468 \pm 0.0002$ \\
\midrule
unpolarised $W^+ W^- j$ & $28.882 \pm 0.031$ & $38.280 \pm 0.086$ & & \\
\bottomrule
\end{tabular}
\caption{Cross sections and polarisation fractions $f^{00}$,
the ratios of the polarised to the unpolarised cross sections,
for $pp \to W^+_0 W^-_0 j$ at $\sqrt{s} = 13\,\mathrm{TeV}$
at \acr{LO} and \acr{NLO} in \acr{QCD},
for three choices of the frame in which the polarisation is defined.
The last row gives the cross section of the unpolarised
process $pp \to W^+ W^- j$.
Setup as in \cref{tab_polarization_closure}.
Uncertainties are Monte Carlo only.}
\label{tab_polarization_frame}
\end{table}

\paragraph{Dependence on the reference frame}
\Cref{tab_polarization_frame} illustrates
how the size of \acr{QCD} corrections
to polarised processes depends on
the choice of reference frame,
for the doubly polarised process
$pp \to W^+_0 W^-_0 j$
with the polarisation defined in
the rest frame of the $W^+$,
in that of the $W^-$,
and in that of the $W^+W^-$ pair.
The cuts are those of \cref{eq_polarization_nlo_cuts_zj}.

Although the process is the same,
the polarised cross sections
computed in the $W^+W^-$ frame are about half
of those computed in either $W^\pm$ frame, at both orders.
The same holds for the polarisation fractions $f^{00}$,
which are normalised by the
frame-independent unpolarised rate.
The \acr{QCD} corrections increase $f^{00}$
by about $10\%$ in the $W^+W^-$ frame,
and by only $6\%$ in either $W^\pm$ frame.

The difference between the $W^+$ and $W^-$ frames reflects
the charge asymmetry of $pp$ collisions: the two bosons are produced
with different rapidity and momentum distributions,
so that the two frames are not equivalent.
Each choice of frame is equally valid.
The \acr{QCD} corrections to polarised processes, however, differ from one frame to another,
which is another limitation of the naive application
of \acr{NLO} $K$-factors to polarised processes.

\begin{figure}[!t]
\centering
\begin{subfigure}{0.49\textwidth}
  \includegraphics[width=\textwidth]{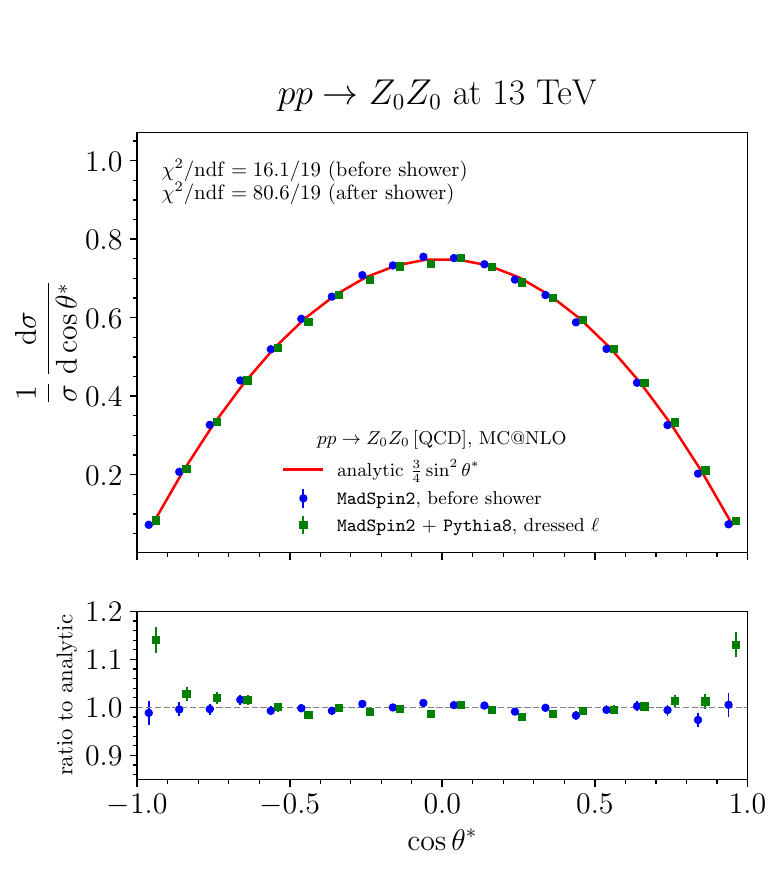}
\end{subfigure}
\begin{subfigure}{0.49\textwidth}
  \includegraphics[width=\textwidth]{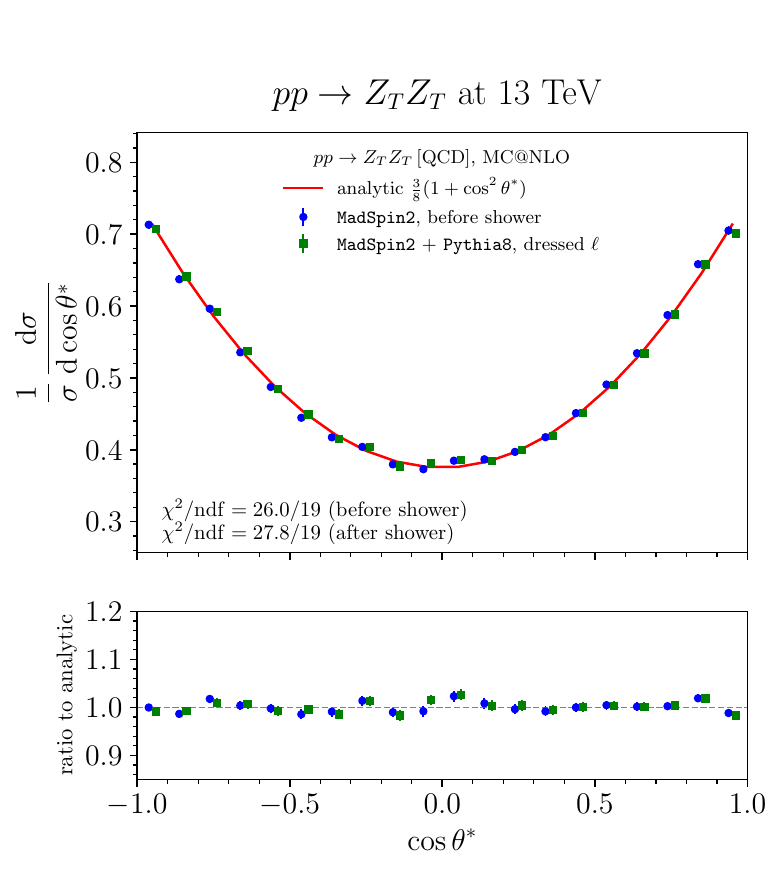}
\end{subfigure}
\caption{Upper panels: normalised distribution of the lepton
decay angle $\theta^*$ (defined in the text)
for the polarised \acr{NLO} samples
$pp \to Z_0Z_0$ (left) and $pp \to Z_TZ_T$ (right)
at $\sqrt{s}=13\,\mathrm{TeV}$,
decayed to the $e^+e^-\mu^+\mu^-$ final state
by {\newms}, before (circles) and after (squares)
the \pythia{}8 shower,
with the setup described in the text,
and the analytic expectations (solid line).
Uncertainties are Monte Carlo only.
Lower panels: ratios of the \mg{}+\newms{} results
to the analytic expectations.}
\label{fig_polarization_madspin}
\end{figure}

\paragraph{Decays with \newms{}}
In {\mg}, polarised events at \acr{NLO} in \acr{QCD}
involve undecayed final-state particles.
The polarisation can be assigned to colourless particles
and to massive coloured final-state particles such as the top quark,
but not to gluons, light quarks or initial-state partons.
The decays of these particles are delegated
to {\newms} (\cref{subsection_madspin}).
\Cref{fig_polarization_madspin}
shows a closure test for the $pp \to Z_\lambda Z_{\lambda'}$
process at \acr{NLO} in \acr{QCD},
with polarisations defined in the $ZZ$ rest frame
and the $ZZ$ pair decayed to $e^+e^-\mu^+\mu^-$.
The \mcatnlo{} events are generated with the scales and the parton densities
of \cref{tab_polarization_closure}.
{\newms} decays each $Z$ boson to $e^+e^-$ or $\mu^+\mu^-$
in the frame in which the polarisations are defined,
and the decayed events are then showered and hadronised
by \pythia{}8~\cite{Bierlich:2022pfr} with \mcatnlo{} matching,
including the \acr{QED} radiation and without the underlying event.
The leptons are the prompt leptons from the $Z$ decays,
dressed with the photons within $\Delta R<0.1$.
Only the $e^+e^-\mu^+\mu^-$ events, for which the flavours fix the pairing, are kept,
with $66 < m_{\ell\ell} < 116\,\mathrm{GeV}$ required for both di-lepton pairs.
Of the $3\times10^5$ events generated per polarised sample,
about $1.43\times10^5$ pass this selection after the shower,
and $1.47\times10^5$ before it.

The decay angle $\theta^*$ of \cref{fig_polarization_madspin} is the angle between
(i) the negatively charged lepton ($e^-$ or $\mu^-$),
in the rest frame of its parent $Z$ reached by a pure boost
from the $ZZ$ rest frame, and
(ii) the direction of that $Z$ in the $ZZ$ rest frame,
i.e.\ the helicity basis of the polarised matrix element.
Both bosons of an event enter the same distribution.
The distributions expected
for a longitudinal and for a transverse boson are
$\tfrac{3}{4}\sin^2\theta^*$ and
$\tfrac{3}{8}(1+\cos^2\theta^*)$~\cite{Bern:2011ie,Stirling:2012zt}.
Before the shower,
$\chi^2$ tests of the two distributions give
$\chi^2/\mathrm{dof}=16.1/19\approx0.85$ and
$26.0/19\approx1.37$,
consistent, within the Monte Carlo uncertainties,
with the polarisation of each boson
being preserved through the \acr{FKS} mapping
and the Lorentz transformation of the decay kinematics.
After the shower, the $Z_TZ_T$ distribution still agrees
with the analytic expectation ($27.8/19\approx1.46$),
while the $Z_0Z_0$ one ($80.6/19\approx4.24$)
exceeds it by about $14\%$ in the two outermost bins,
where $\sin^2\theta^*$ vanishes.
Most of this excess comes from the way \pythia{}8 handles resonance decays:
initial-state radiation moves the $ZZ$ pair by a single Lorentz transformation,
but the decay leptons of each $Z$ are then attached
with the pure boost from its old to its new momentum.
The two differ by a Wigner rotation of a few degrees,
which smears $\cos\theta^*$ and lowers the longitudinal fraction
of the $Z_0Z_0$ sample by $0.013$;
photons radiated outside the dressing cone lower it by a further $0.005$.

%% file: sub_loop_induced.tex
\subsection{NLO loop-induced processes}
\label{subsection_loop_induced}
\contributors{Valentin Hirschi}

Loop-induced channels contribute to both Higgs signals and their backgrounds,
and probe the particles circulating in the loops. We use LI@NLO
(Loop-Induced at \acr{NLO}) to denote \acr{NLO} accuracy for the loop-induced channel
itself and distinguish it from traditional \acr{NLO} corrections to processes with a tree-level Born
amplitude. Some of the computational differences are already apparent at
leading order. As discussed in ref.~\cite{Hirschi:2015iia} and
\cref{subsection_loop}, the absence of a tree-level amplitude prevents its
contraction with the loop numerator before loop-integral reduction. Integrand-level reduction of the \acr{OPP} type must therefore act at the amplitude
level, whereas \acr{TIR} can cache helicity-independent
tensor integrals for reuse across numerator contractions. This makes \acr{TIR}
particularly attractive for the calculation of loop-induced squared amplitudes when summing over helicity configurations.

\paragraph{Existing calculations}
The published calculations give a useful indication of what can already be
achieved with existing ingredients. At the amplitude level, analytic and numerical
methods have delivered two-loop results for a growing range of loop-induced
reactions, often with support for exact internal
masses but mostly limited to $2\rightarrow2$ processes~\cite{Gehrmann:2013vga,Caola:2015ila,vonManteuffel:2015msa,Bronnum-Hansen:2020mzk,Chen:2020gae,Becchetti:2021axs,AH:2023ewe,Davies:2025out}.
At the cross-section level, complete LI@NLO calculations have combined such
amplitudes with real radiation and subtraction. These have yielded predictions for Higgs and electroweak-boson
production in several collider settings, including parton-shower matching in some
cases~\cite{Spira:1995rr,Mantler:2015vba,Jones:2018hbb,Borowka:2016ehy,Heinrich:2017kxx,Jones:2017giv,Chen:2022rua,Davies:2026uxl,Bern:2002jx,Maltoni:2018zvp,Caola:2015psa,Caola:2015rqy,Grazzini:2018owa,Alioli:2021wpn,Agarwal:2024pod,Badger:2021ohm,AH:2023kor,Bonetti:2026cih,Sang:2017vph,Bi:2023bnq}.
These examples cover a wide range of partonic channels and approximations, and demonstrate both the maturity and the relevance of LI@NLO: specialised
multi-loop results have been turned into phenomenological predictions, including in cases where retaining the exact mass
dependence is particularly demanding. We distinguish these results from adding a loop-induced channel only at \acr{LO} to
an otherwise \acr{NLO} or \acr{NNLO} prediction, which does not give the same accuracy.

\paragraph{Virtual amplitudes through form factors}
Much of the organisation of an LI@NLO calculation is familiar from ordinary
\acr{NLO} \acr{QCD}. In \mg, the \acr{FKS} subtraction and
the \mcatnlo{} shower-matching construction described in \cref{subsection_nlo_intro}
can be retained, with a one-loop factorised Born amplitude in place of the tree amplitude.
The difficulty lies in the virtual contribution, which now requires the interference
of the one-loop amplitude with a two-loop amplitude. Analytic and numerical methods for such two-loop amplitudes have progressed considerably, but there is still no broadly
applicable automated evaluator similar to what is available at one loop~\cite{Lange:2026ihb}. For the processes where two-loop results are
available, an interface to their existing implementations is therefore a
natural starting point.

For this purpose, a two-loop off-shell amplitude $\mathcal{M}^{(2)}$ with open indices (elided below) can be represented schematically as
\begin{equation}
    \mathcal{M}^{(2)}=\sum_{i,j}F^{(2)}_{ij}(\{p\})\,
    C_i\,L_j(\{p\},\{J\})\,,
    \label{eq_loop_induced_form_factors}
\end{equation}
where $C_i$ denote colour tensors, $L_j$ are Lorentz
structures contracted with the external momenta $\{p\}$ and currents $\{J\}$, and $F^{(2)}_{ij}$ scalar
form factors. This matches the generic structure of a vertex in the \acr{UFO}
format~\cite{Degrande:2011ua,Darme:2023jdn}, except that the complicated kinematics-dependent form factors $F^{(2)}_{ij}(\{p\})$ are evaluated by an external library, the form-factor provider. The \acr{UFO} model thus provides a
common interface through which the same multi-loop off-shell result can be reused across multiple processes, and be embedded directly in the \mg\ conventions and computational pipeline, for interferences with both tree-level and one-loop amplitudes.
This representation of a multi-loop effective vertex does not necessarily imply any approximation: the form factors can be implemented so as to encode the full amplitude. Once the vertex is inserted in diagrams, the existing
tree-level machinery of \mg\ supplies the decay currents, spin correlations and
interferences.
The numerical form-factor providers can also make use of validated grids.
For instance, the full-top-mass Higgs-pair calculation matched to parton showers in
ref.~\cite{Heinrich:2017kxx} demonstrates that a tabulated
virtual contribution can make an expensive two-loop result usable within a Monte Carlo
event generator.

This route was demonstrated in the past within \mgamc{}, for the two-loop $gg\to V_1^*V_2^*$ vertex built from the massless-quark amplitudes of ref.~\cite{vonManteuffel:2015msa} and for the light-quark mixed \acr{QCD}--\acr{EW} amplitudes of $gg\to Hg$~\cite{Becchetti:2021axs}.
These implementations are not deployed in \mg{}, where LI@NLO remains a prospect.
A current example of a form-factor provider is the \texttt{pp\_hj} library~\cite{Becchetti:2026pphj}, which serves the one- and two-loop \acr{QCD} amplitudes of Higgs-plus-jet production with exact top- and bottom-quark masses, as well as the two-loop mixed \acr{QCD}--\acr{EW} ones, without relying on a computer-algebra system.
Such a library is what the effective vertex of \cref{eq_loop_induced_form_factors} calls for its form factors.

Care is nevertheless needed in specifying the two-loop finite remainder returned by
the provider. The locally subtracted real-emission contribution can be integrated in four dimensions, so its factorised
loop-induced Born can be evaluated at $\epsilon=0$, where $d=4-2\epsilon$.
For the virtual contribution, a related result is useful. Ref.~\cite{Weinzierl:2011uz} showed
that an \acr{NNLO} calculation can avoid the $\mathcal O(\epsilon)$ and
$\mathcal O(\epsilon^2)$ terms of one-loop amplitudes provided that the definition of the two-loop finite remainder follows particular conventions.
The analogous organisation applies to LI@NLO. Once the virtual,
integrated-subtraction and \acr{PDF}-factorisation terms are combined in a consistent
convention, the contribution on Born kinematics requires no amplitude
information beyond the four-dimensional loop-induced Born and the matching
two-loop finite remainder.
The Higgs calculation in ref.~\cite{Becchetti:2020wof} provides a concrete
example. Eq.~(21) of ref.~\cite{Becchetti:2020wof} converts between the finite remainder supplied by the
amplitude calculation and that used by the subtraction framework.

\paragraph{Subtraction, integration and event generation}
The same Higgs calculation also demonstrates that existing local subtraction
can handle a particularly demanding multi-loop integrand. Its light-quark
mixed \acr{QCD}--\acr{EW} contribution starts with a two-loop amplitude and requires
three-loop virtual and two-loop real-emission amplitudes for the \acr{NLO} \acr{QCD}
correction~\cite{Becchetti:2020wof}. The authors customised \mgamc{}'s generated
\acr{NLO} Higgs-effective-theory output and used \madfks\ for real-emission
subtraction and Monte Carlo integration, validating the result with an
independent local-subtraction calculation. The result concerns a specific
interference contribution, rather than the square of a two-loop amplitude.
It nevertheless provides a working example of how the existing \mg\ framework can be retained when its matrix elements are
replaced by much more expensive amplitudes.

For a general LI@NLO implementation, another approach is the reweighting strategy used for multiple Higgs production~\cite{Maltoni:2014eza}. Even so, it must also account for the colour- and spin-correlated
one-loop Born matrix elements entering subtraction and matching. This is now
possible\footnote{Note that this possibility of computing correlated loop matrix elements is generically implemented in \madloop\ and not restricted to loop-induced processes.  It is enabled using the option \texttt{set loop\_color\_flows True}.} using the colour- and helicity-resolved loop amplitudes of
\cref{subsection_loop}, from which these correlators can be
constructed, provided that coherent helicities are retained
and the appropriate colour charges are inserted. The kinematic mappings and much
of the integration machinery can remain unchanged. Depending on the observable,
however, the integration may probe unresolved limits where the one-loop real
amplitudes must cancel very accurately against the counterterms.
\madloop's stability tests and quadruple-precision rescue are important in
these regions.

There is also a practical reason to pursue reweighting alongside direct
integration. If unweighted events can first be generated from a cheap
approximation that covers the target phase space and follows its main
structures, the expensive amplitudes are evaluated on an already useful
sample. Adaptation and unweighting are then carried out with the inexpensive
prior, which can improve the sampling efficiency of the (multi-)loop calculation.
The reweighting module of \mg\ provides a natural starting point for this
approach. Its \acr{NLO}-accurate formulation~\cite{Mattelaer:2016gcx} has been improved in \mg{} (\cref{subsection_reweighting}) so that it no longer relies on a single ratio of colour-summed Born matrix elements, which allows
the expensive loop contributions to be evaluated on samples generated from a suitable prior.
Reweighting tree-induced Born samples into \mcatnlo{} events on Born kinematics,
with hard events generated separately, has likewise been demonstrated in
ref.~\cite{ElFarkh:2026wtx}, which provides a foundation on which an LI@NLO implementation could build.

The calculations discussed above show that the necessary ingredients can be
brought together for selected processes. Extending their coverage and making
them routinely available requires further progress in two-loop providers,
subtraction performance and phase-space sampling, as well as in the speed
and stability of one-loop matrix elements. As these improve, we envisage
LI@NLO becoming a mode supported by default in \mg, with the flexibility of
ordinary \acr{NLO} event generation and specialised multi-loop providers supplying
the process-dependent amplitudes.

%% file: section_nlo_ew.tex
\section{NLO EW and mixed QCD--EW corrections}
\label{section_nlo_ew}
\label{subsection_full_ew}

The automation of \acr{NLO} \acr{EW} corrections has been a key milestone for collider physics~\cite{Kallweit:2014xda,Kallweit:2015dum,Biedermann:2017yoi,Schonherr:2017qcj,Frederix:2018nkq,Denner:2026phn,Actis:2016mpe}. On the
one hand it greatly benefited from process-agnostic techniques developed for the \acr{NLO} \acr{QCD} corrections,
such as those for local subtraction~\cite{Frixione:1995ms,Catani:1996jh,Catani:1996vz}
and loop evaluation~\cite{Passarino:1978jh,Ossola:2006us,Ossola:2007ax, Cascioli:2011va,Peraro:2014cba,Denner:2016kdg,  Buccioni:2017yxi, Buccioni:2019sur}. On the other hand, it presented some novel technical
challenges to be overcome. These are i) the need to perform a multi-coupling expansion of the cross section, since, in general, \acr{EW} corrections cannot be ascribed to \acr{EW}-only effects; and ii) the necessity to systematically
evaluate loop integrals with complex masses for intermediate resonances.

Although the coupling hierarchy, $\alpha \sim \alphas^2$, suggests that \acr{EW} corrections are subdominant with respect to \acr{QCD} ones, their enhancements, universal, such as the Sudakov logarithms at large energy scales or the effects of photon radiation, or process-specific, make them as large as, or larger than, the \acr{QCD} corrections in many cases. At a lepton collider such as the \acr{FCCee} their inclusion is only a first step towards the accuracy target.

We first review in \cref{sub_ew_cnlo} the structure of the perturbative expansion when both \acr{QCD} and \acr{EW} corrections are considered, and comment
on the kind of predictions that can be obtained with \mg{} for the \acr{LHC}.
In \cref{sub_ew_schemes} we discuss the
different renormalisation schemes that can be employed when computing \acr{EW} corrections, and we review the complex-mass scheme, which deals with intermediate resonant particles.
In \cref{subsection_sudakov} we discuss the high-energy approximation of \acr{EW} corrections, and how it can be employed to extend the field of applications with respect to the exact computation.
Most of the features presented in this section have already been available in \mgamc{} for some years. Therefore we keep the discussion as concise as possible; more details can be found in the cited works.

\subsection{Multi-coupling expansion, and the complete-NLO accuracy}
\contributors{Rikkert Frederix, Stefano Frixione, Valentin Hirschi, Davide Pagani, Hua-Sheng Shao, Marco Zaro}
\label{sub_ew_cnlo}
Let $\mathrm{d}\sigma$ be the differential cross section for a generic scattering process at a collider, in the \acr{SM}.\footnote{The following discussion can also be extended to \acr{BSM} scenarios or to multiple coupling orders (see \cref{subsection_bsm_orders} for a discussion at \acr{LO}), if the relevant theoretical ingredients for \acr{NLO} computations are available in the model.}
Perturbation theory
makes it possible to expand it as
\begin{equation}
    \mathrm{d}\sigma = \sum_{m\ge m_0,\, n\ge n_0,\, n+m\ge l_0} \mathrm{d}\sigma_{m,n}\,, \qquad \textrm{with }  \mathrm{d}\sigma_{m,n}=\mathcal{O}(\alphas^m \alpha^n)
    \label{eq_full_ew_multicoupling}
\end{equation}
for some (process-dependent and non-negative) integers $m_0$, $n_0$ and $l_0$. The contributions $\mathrm{d}\sigma_{m,n}$ can be organised into
\acr{LO}, \acr{NLO}, etc. In particular, those entering the \acr{LO} are the ones with $n+m=l_0$, with the smallest possible $l_0$; those entering at \acr{NLO}
have $n+m=l_0+1$, those at \acr{NNLO} $n+m=l_0+2$, and so on.
For a typical process, what is called ``the \acr{LO} prediction'' usually includes only the \acr{LO} contribution with the largest value of $m$,
i.e.\ with the largest power of the strong coupling, $\mathrm{d}\sigma_{l_0-n_0, n_0}$. This is justified when the hierarchy induced by the couplings is respected in the cross sections.
It is common to organise the \acr{LO} contributions by decreasing power of $\alphas$, for example calling
\begin{eqnarray}
\mathrm{d}\sigma_{\rm LO_1} & \equiv& \mathrm{d}\sigma_{l_0-n_0, n_0}\,, \nonumber\\
\mathrm{d}\sigma_{\rm LO_2} & \equiv& \mathrm{d}\sigma_{l_0-n_0-1, n_0+1}\,,\nonumber\\
&&\ldots\nonumber\\
\mathrm{d}\sigma_{{\rm LO}_{l_0-m_0-n_0+1}} & \equiv& \mathrm{d}\sigma_{m_0, l_0-m_0}\,,
\label{eq_full_ew_lo_orders}
\end{eqnarray}
meaning that there exist $l_0-m_0-n_0+1$ different contributions at \acr{LO}. In this notation, the \acr{LO} prediction usually coincides with \acr{LO}$_1$.

Similarly, \acr{NLO} \acr{QCD} corrections are the \acr{NLO} contributions with the largest value of $m$, $\mathrm{d}\sigma_{\rm NLO_1}\equiv\mathrm{d}\sigma_{l_0-n_0+1, n_0}$, which can be obtained
by dressing $\mathrm{d}\sigma_{l_0-n_0, n_0}$
with (real or virtual) splittings of \acr{QCD} origin. The situation is more involved for the \acr{EW} corrections, which correspond
to the second \acr{NLO} contribution, $\mathrm{d}\sigma_{\rm NLO_2}\equiv\mathrm{d}\sigma_{l_0-n_0, n_0+1}$. The corresponding coupling combination can be obtained both
from \acr{EW} effects on top of $\mathrm{d}\sigma_{\rm LO_1}$ and from \acr{QCD} effects on top of $\mathrm{d}\sigma_{\rm LO_2}$. The two classes of effects
are not separable, as the inclusion of both is necessary to make the cross section finite. This remains true for all but the two extremal
\acr{NLO} contributions, \acr{NLO}$_1$ and \acr{NLO}$_{l_0-m_0-n_0+2}$, which consist only of \acr{QCD} effects on top of \acr{LO}$_1$ and of \acr{EW} effects on top of \acr{LO}$_{l_0-m_0-n_0+1}$, respectively.
All this is pictorially represented in \cref{fig_full_ew_blobs}. The automation of mixed \acr{QCD}--\acr{EW} corrections has made it possible to compute any (subset of the) \acr{NLO}$_i$
contribution(s). When all \acr{LO} and \acr{NLO} contributions are calculated, the corresponding prediction is dubbed ``complete \acr{NLO}''.
In \mg{}, predictions that include the exact \acr{NLO} \acr{EW} corrections are at fixed order only. Their matching to parton showers requires \acr{MC} counterterms for the \acr{QED} shower, which are in preparation (\cref{subsection_mc_counterterm}).

\input{fig_full_ew_blobs}

From the technical point of view, the extension of the \acr{FKS} subtraction~\cite{Frixione:1995ms}, originally conceived and automated in the case of \acr{QCD} corrections~\cite{Frederix:2009yq},
to the case of \acr{EW}, or more generally mixed corrections, can be achieved as follows:
\begin{itemize}
    \item Identify the kind of singular emission associated with the \acr{FKS} sector and with the coupling combination at hand. The type can be unambiguously identified as \acr{QCD} or \acr{QED}.
        Since the emission involves just one extra particle, a gluon or a photon identifies the splitting type directly. In the
        case of $\gamma \to q\bar q$ or $g \to q\bar q$ this remains true, since the interference of the matrix elements, when not vanishing, is never singular.
    \item For emissions of \acr{QCD} type, nothing changes with respect to the original formulation.
    \item For emissions of \acr{QED} type, one replaces $\alphas\to\alpha$ and the colour factors as follows:
        \begin{equation}
            C_F \to Q_i^2\,, \quad C_A \to 0\,, \quad T_F \to Q_i^2 N_i\,,
        \end{equation}
        where $Q_i$ and $N_i$ are the electric charge, in units of the positron charge, and the number of colours of particle $i$. This includes
        replacing in the colour-linked Born matrix elements the colour charges with the electric ones (which enter as a trivial proportionality factor on top of the
        Born matrix element).
\end{itemize}

The possibility of computing \acr{EW} and complete-\acr{NLO} corrections automatically, as documented in ref.~\cite{Frederix:2018nkq}, has led to
various phenomenological applications for \acr{SM} processes. For the \acr{LHC} or a future hadron collider,
applications encompass most of the key processes: top-quark pair production~\cite{Pagani:2016caq}, the production of a top-quark pair in association with
bosons~\cite{Frixione:2014qaa,Frixione:2015zaa,Frederix:2017wme}, multi-top production~\cite{Frederix:2017wme, Durieux:2026kus},
single-top production (possibly in association with vector bosons)~\cite{Frederix:2019ubd,Pagani:2020mov} and dijet production~\cite{Frederix:2016ost}. More
recently, the computation of \acr{EW} corrections has also been applied to the case of quantum observables in the production of a vector-boson pair~\cite{DelGratta:2025qyp,DelGratta:2025xjp, DelGratta:2026sbw}. In the case of top-pair, top-pair in association with a Higgs boson, and four-top production,
complete-\acr{NLO} corrections computed with \mgamc{} have been combined with \acr{NNLO} predictions and/or predictions including resummation
in \acr{QCD} computed by other groups~\cite{Czakon:2017wor,Czakon:2017lgo,Czakon:2019bcq,Czakon:2019txp,Broggio:2019ewu,Kulesza:2020nfh,Balsach:2025jcw,vanBeekveld:2022hty,vanBeekveld:2025ghw}. For all these processes, the $G_\mu$ scheme with massless fermions (with
the exception of the top quark) has been the scheme
of choice. Two other cases are worth reporting separately: the production of the Higgs boson in association with a bottom-quark pair,
computed at complete-\acr{NLO} accuracy in the four-flavour scheme (4FS), i.e.\ retaining the bottom mass $m_b$~\cite{Pagani:2020rsg}, and the
production of a top-quark pair in association with one or two resolved photons~\cite{Pagani:2021iwa}.
In the former case, this was the first realisation of the 4FS within the \acr{CM} scheme at \acr{NLO} \acr{EW} accuracy in \mgamc{}, employing
the trajectory method to connect different Riemann sheets in the case of complex functions with branch cuts. This
has led to the possibility of having not only a massive bottom quark, but also a massive charm quark or a massive $\tau$ lepton in the model.
In the latter case, a mixed renormalisation employing the $G_\mu$ scheme together with the $\alpha(0)$ one for the tagged photons has been developed
and implemented, as described in \cref{sub_ew_schemes}.

For the case of future lepton
colliders, more details, applications, and novel results will be given in \cref{subsection_lepton}.
Results exist both for an electron--positron collider~\cite{Bertone:2022ktl} and for a multi-TeV muon collider~\cite{Ma:2024ayr,Frixione:2025guf,Frixione:2025wsv}. Finally, for examples of the computation of \acr{EW} and complete-\acr{NLO}
corrections in the context of a simplified treatment of resonances appearing at \acr{NLO}, we point the reader to \cref{subsection_madstr}.

Besides these phenomenological applications, \mg{}, like \mgamc{}, can also be employed to generate fast interpolation grids
for cross sections and differential distributions in conjunction with \texttt{PineAPPL}~\cite{Carrazza:2020gss,Jezo:2026adf}.

\subsection{EW renormalisation schemes, and the complex-mass scheme in MadGraph7}
\contributors{Valentin Hirschi, Davide Pagani, Hua-Sheng Shao}
\label{sub_ew_schemes}
Three different renormalisation schemes for the \acr{EW} sector are used in \mg{}: $\alpha(0)$, $\alpha(m_Z)$ and $G_{\mu}$,
where the masses are renormalised on shell, or at the complex pole in the complex-mass scheme described below.\footnote{When \acr{EW} corrections are involved, masses and Yukawa interactions cannot be treated independently, unless the modifications of the latter are induced by a gauge-invariant term, such as in the \acr{SMEFT}. Thus, unlike in \acr{QCD}, Yukawa couplings and masses have to be renormalised in the same scheme, which can lead to non-trivial features in some cases such as $Hb\bar b$~\cite{Pagani:2020rsg}.}

The \acr{UV} counterterms of the three schemes share the same \acr{UV} poles. However, while for the $\alpha(m_Z)$ and $G_{\mu}$ schemes the differences consist of only finite terms and no other poles are present in the counterterms, the $\alpha(0)$ scheme does involve \acr{IR} divergences.
The $\alpha(m_Z)$ and $G_\mu$ schemes are each encoded in their own \acr{UFO} model, and the $\alpha(0)$ scheme enters only through the mixed $G_\mu$--$\alpha(0)$ model described below.

Since the \acr{IR} structures are not equal, different physical objects have to be considered for the different schemes, and vice versa. In practice, the $\alpha(0)$ scheme is only used for
 the couplings of external on-shell
photons, i.e.~isolated photons in the final state and quasi-real photons in
the initial state, as in ultra-peripheral collisions or exclusive processes
with intact protons (see~\cref{subsection_upc}). In fact, for a process whose \acr{LO} squared amplitude is $\mathcal O (\alphas^m\alpha^n)$, with $p$ isolated photons (possibly in addition to other particles) in the final state ($p\le n$), a mixed renormalisation scheme has to be employed: $p$ of the $n$ powers of $\alpha$ are renormalised in the $\alpha(0)$ scheme and the remaining $n-p$ in either the $\alpha(m_Z)$ or $G_{\mu}$ scheme, depending on the model employed (currently, this is possible only for the $G_\mu$ scheme, but it can also be extended to the $\alpha(m_Z)$ one). This procedure is handled automatically by \mg{} when the corresponding model is loaded. The photon is no longer treated as a parton, which can split into fermion pairs and can be clustered into \acr{EW} democratic jets~\cite{Frederix:2016ost}, but as a proper \emph{tagged photon},\footnote{In the syntax used for generating the process in \mg{} it is denoted as \code{!a!}, unlike the photon as a parton, which is simply denoted as \code{a}.} which is a physical object and therefore cannot split. More details can be found in ref.~\cite{Pagani:2021iwa}.\footnote{The $\alpha(0)$ scheme could be avoided altogether by employing the fragmentation function of the photon, as a parton, into the photon, as the physical object. See also section~4 of ref.~\cite{Frederix:2018nkq}. }

The input parameters of the $\alpha(0)$ and $\alpha(m_Z)$ schemes are the same:
\begin{equation}
\alpha\,, \qquad m_W\,, \qquad m_Z\,,
\end{equation}
but they differ in the definition of $\alpha$. The former is defined by requiring that $\alpha$ is the quantity measured in Thomson scattering, i.e.\ the elastic scattering of a photon on an electron in the limit of zero momentum transfer. The quantity  $\alpha(m_Z)$ is instead derived from $\alpha(0)$, by adding the difference of the fermionic contribution (without the top) to the vacuum polarisation at the scales $m_Z$ and $0$. This procedure precisely removes the \acr{IR} divergences of the \acr{UV} counterterm of $\alpha(0)$, allowing the $\alpha(m_Z)$ scheme to be used for calculations at the \acr{EW} scale. The model implementing the $\alpha(m_Z)$ scheme in \mg{} is \code{loop\_qcd\_qed\_sm}. No model is available in the pure $\alpha(0)$ scheme.

In the $G_{\mu}$ scheme, instead, the input parameters are
\begin{equation}
G_{\mu}\,, \qquad m_W\,, \qquad m_Z\,,
\end{equation}
with $G_{\mu}$ corresponding to $G_{F}$, the Fermi constant, measured in the decay of the muon.
It can be shown~\cite{Denner:1991kt} that the difference between the $\alpha(m_Z)$ and $G_{\mu}$ schemes consists of the universal corrections to the $\rho$ parameter, absorbed in the $G_{\mu}$ scheme, and of a non-universal remainder $\Delta r_{\rm rem}$. The $G_{\mu}$ scheme is therefore preferred for processes that involve weak interactions.
The model implementing the $G_\mu$ scheme in \mg{} is \code{loop\_qcd\_qed\_sm\_Gmu}, and it comes with the possibility of employing a mixed $G_\mu$--$\alpha(0)$ scheme for processes with tagged photons (\code{loop\_qcd\_qed\_sm\_Gmu-a0}).

It is in principle possible to implement additional renormalisation schemes, e.g.\ using $\msb$ input parameters or $s_W$ instead of $m_W$  (see ref.~\cite{Chiesa:2024qzd} for a recent discussion), possibly with the help of \feynrules. However, if not only the finite terms but also the \acr{IR} structure is modified in a new scheme, the splittings from real radiation and the corresponding \acr{FKS} structure have to be modified accordingly to obtain physical predictions. As an example, and as mentioned above, while the splittings of photons into fermions are omitted with final-state isolated  photons in the $\alpha(0)$ scheme, they are kept in the $\alpha(m_Z)$ or $G_\mu$ schemes when  jets are considered. Moreover, jets themselves should be formed by clustering the photons too (see e.g.\ ref.~\cite{Frederix:2016ost}).\footnote{
The treatment of the splittings may be modified also for other reasons, which are not directly related to the \acr{IR} structure of the \acr{UV} counterterm. For instance,  as in \acr{QCD} for the gluon, splittings of the photon into massive bottom quarks in the four-flavour scheme are not dealt with by \acr{FKS}.}

More technical details on the structure of the three renormalisation schemes, and on how their
renormalisation conditions are related to one another, can be found in refs.~\cite{Denner:1991kt,Bohm:2001yx,Ciccolini:2003jy}.

\medskip

We now turn to discussing the complex-mass scheme. Unstable particles appearing as intermediate states cannot be described by their fixed-order propagator, which diverges when the virtuality $p^2$ approaches the squared mass.
The Dyson summation~\cite{Dyson:1949ha} of the self-energy insertions regularises the resonance,
\begin{equation}
G_D(p^2)=-i\left[p^2-M_0^2+\Sigma(p^2)\right]^{-1}\,,\label{eq_full_ew_GD1}
\end{equation}
where $M_0$ is the bare mass and $\Sigma(p^2)$ the two-point one-particle-irreducible function, whose imaginary part keeps the propagator finite for real $p^2$.
This resummation, however, mixes different orders of perturbation theory: it includes a subset of higher-order terms in the propagators only, while the vertices are kept at fixed order.
The Ward identities, which ensure the cancellation of the unphysical degrees of freedom, rely on exact relations between the masses and the couplings (e.g.\ $m_W=c_Wm_Z$, or the relation between the Goldstone couplings and the gauge-boson masses).
Once the pole of the propagator differs from the Lagrangian mass parameter, these relations no longer hold and gauge invariance is violated~\cite{Stuart:1991xk,Argyres:1995ym}.
The violation is formally of higher order, but it is enhanced wherever the amplitude relies on large gauge cancellations, such as in high-energy vector-boson scattering or for longitudinally polarised bosons, where it can lead to predictions that are wrong by orders of magnitude.
The very definition of the mass is affected: the \acr{OS} mass becomes gauge dependent at two loops, whereas the position of the complex pole of the propagator is gauge independent to all orders~\cite{Sirlin:1991rt,Gambino:1999ai}.

The \acr{CM} scheme~\cite{Denner:1999gp,Denner:2005fg} (see also ref.~\cite{Shao:2025fwd} for a review) solves this problem by analytically continuing the mass parameters of the unstable particles to the complex pole in the whole Lagrangian, i.e.\ in the propagators \emph{and} in the couplings.
Since the Ward identities are algebraic relations between the Lagrangian parameters, they remain exactly satisfied with complex parameters, and gauge invariance is preserved to all orders.
The Lagrangian is no longer Hermitian, but the resulting violation of unitarity is beyond the accuracy of the calculation, so that perturbative unitarity is preserved~\cite{Denner:2014zga}.
The \acr{CM} scheme does not alter the theory: it only rearranges its perturbative expansion, the resummed self-energy contributions being compensated by complex counterterms such that no double counting occurs.

Off-shell effects are not \acr{NLO} \acr{EW} corrections, but a simple power counting shows why they are required at that level of accuracy.
In the \acr{SM}, all short-lived particles, namely the $W^\pm$ and $Z$ bosons and the top quark, have a width-to-mass ratio $\Gamma/M\sim\mathcal{O}(\alpha)$.\footnote{The Higgs boson is a special case: its leading decay, into a $b\bar b$ pair, is of $\mathcal{O}(\alpha)$ too, but with an additional Yukawa suppression $m_b^2/m_W^2$, so that channels such as $H\to WW^*$ and $H\to gg$ contribute sizeably to its width.}
The narrow-width approximation, which factorises a resonance into the production and the decay of an on-shell particle, neglects off-shell, non-resonant and non-factorisable contributions suppressed by $\Gamma/M$. These are therefore of the same size as the \acr{NLO} \acr{EW} corrections themselves, and they are further enhanced away from the resonance peaks, e.g.\ in kinematic edges and tails of distributions.
A prediction with genuine \acr{NLO} \acr{EW} accuracy must thus go beyond the narrow-width approximation and include the full off-shell process, with widths in the propagators, which in turn calls for a gauge-invariant treatment of the unstable particles.\footnote{\acr{NLO} \acr{EW} corrections can be computed within a stated on-shell or narrow-width approximation, but the result then carries the accuracy of that approximation, not that of the full off-shell calculation.}
In the \acr{CM} scheme, \acr{NLO} calculations deliver accurate results across the entire phase space, i.e.\ in both on-shell and off-shell regions, provided that the decay widths are at least \acr{NLO} accurate.
Therefore, the \acr{CM} scheme is the strategy of choice in \mg{} for dealing with unstable particles.
The accuracy of such a prediction rests on three separate ingredients: the perturbative order of the calculation, since the unitarity-violating terms introduced by the complex parameters are of the next order~\cite{Denner:2014zga}; the accuracy and the consistency of the width that sets the complex pole; and, for a broad resonance, the validity of a fixed-order description of the lineshape, which is no longer guaranteed when $\Gamma/M$ becomes large, as can occur beyond the \acr{SM}. In that case the full momentum dependence of the self-energy, and in general a dedicated treatment of the lineshape, becomes necessary~\cite{Passarino:2010qk,Goria:2011wa}, or alternatively a systematic expansion around the resonance such as the unstable-particle effective theory of refs.~\cite{Beneke:2003xh,Beneke:2004km}.

In practice, the complex pole $\bar{p}^2$ of \cref{eq_full_ew_GD1} defines the pole mass $\bar{M}$ and the pole width $\bar{\Gamma}$,
\begin{equation}
\bar{p}^2-M_0^2+\Sigma(\bar{p}^2)=0 \quad \Longrightarrow \quad \bar{p}^2=\bar{M}^2-i\bar{\Gamma}\bar{M}\equiv m^2\,,\label{eq_full_ew_polemass1}
\end{equation}
and $m$ is the complex mass of the particle.
For the $W^\pm$ and $Z$ bosons, the pole mass differs from the \acr{OS} mass $M$ by $M^2=\bar{M}^2+\bar{\Gamma}^2+\mathcal{O}(\alpha^3)$, and the conversion from the \acr{OS} mass and width $\Gamma$ reads, for a constant width~\cite{Stuart:1991xk,Sirlin:1991fd},
\begin{equation}
\bar{M}=\frac{M}{\sqrt{1+\frac{\Gamma^2}{M^2}}}\,,\quad \bar{\Gamma}=\frac{\Gamma}{\sqrt{1+\frac{\Gamma^2}{M^2}}}\,.\label{eq_full_ew_polemasswidthfromOS}
\end{equation}
All derived parameters are expressed in terms of the complex masses and of the other input parameters, and can thereby acquire an imaginary part; in the \acr{SM}, these include $s_W$, $c_W$, the Yukawa couplings, and $G_\mu$ in the $\alpha(m_Z)$ scheme or $\alpha_{G_\mu}$ in the $G_\mu$ scheme.
At \acr{NLO}, the mass and field renormalisation constants are obtained from the unrenormalised one-loop self-energy $\Sigma_{\rm U}$ evaluated at the complex pole,
\begin{equation}
\delta m^2=\Sigma_{\rm U}(m^2)\,,\quad
\delta z=-\left.\frac{\partial\Sigma_{\rm U}(p^2)}{\partial p^2}\right|_{p^2=m^2}\,,\quad
\Sigma_{\rm R}^{({\rm CM})}(p^2)=\Sigma_{\rm U}(p^2)-\delta m^2+(p^2-m^2)\,\delta z\,,
\label{eq_full_ew_cmsrenorm}
\end{equation}
so that the renormalised self-energy and its derivative vanish at $p^2=m^2$.
These conditions, together with those for the couplings, mirror the \acr{OS} ones with the \acr{OS} masses replaced by the complex masses and without the operator $\tilde{\Re}$, which in the \acr{OS} scheme takes the real part of the loop integrals (but not of the possibly complex couplings).
The implementation in \mg{} follows section~5 of ref.~\cite{Frederix:2018nkq}, which we summarise in the following.

\Cref{eq_full_ew_cmsrenorm} requires the self-energies of massive particles at the complex momentum $p^2=m^2$.
Since the self-energy is defined on the first Riemann sheet, for $\Im{p^2}>0$, while the complex pole lies on the second one, the analytic continuation of logarithms and other multi-valued functions to $p^2=m^2$ is non-trivial, even for the one-loop two-point function.
The customary solution in the literature (see e.g.\ ref.~\cite{Denner:2019vbn}) is to Taylor-expand $\Sigma_{\rm U}(m^2)$ around $p^2=\bar{M}^2+i0^+$. This is consistent at \acr{NLO} for the \acr{SM}, but it requires the manual addition of the terms missed at branch points located at $p^2=\bar{M}^2$ (e.g.\ when a photon is emitted from a $W$ boson), and it fails in general for particles with large widths, as may occur beyond the \acr{SM}.
\mg{} instead uses the \emph{trajectory method} of ref.~\cite{Frederix:2018nkq}, a general analytic continuation of two-point functions for arbitrary complex momenta and masses based on trajectories in the complex plane.

The complex renormalisation can also induce an imaginary part in the electric charge, which spoils the cancellation of \acr{IR} singularities at \acr{NLO}.
In the $\alpha(0)$ scheme, this imaginary part is spurious and of two-loop order, since the charge renormalisation constant only involves self-energies at zero momentum transfer, which have no imaginary part for real internal masses. It can thus be set to zero consistently at \acr{NLO}, and the same holds in the $\alpha(m_Z)$ scheme, whose charge counterterm differs by the real quantity $\Delta\alpha(m_Z)$.
In the $G_\mu$ scheme, the possible prescriptions to remove the spurious $\mathcal{O}(\alpha)$ imaginary part of $\alpha_{G_\mu}$ (absolute value, real part, real masses, or a complex $G_\mu$) differ only beyond \acr{NLO}, some of them at the price of spoiling gauge relations through higher-order terms. The $\overline{G}_\mu^{(G_\mu)}$ scheme of ref.~\cite{Frederix:2018nkq} solves this problem at \acr{NLO} and might offer a systematic solution at higher orders, where the imaginary part of the charge can no longer be neglected. This scheme, which is the one employed in both \mgamc{} and \mg{}, is defined by the requirement that a real value of $\alpha$ emerges from the usual relation
\begin{equation}
\overline{G}_\mu^{(G_\mu)} = \alpha\frac{\pi m_Z^2}{\sqrt2 m_W^2(m_Z^2-m_W^2)}\,.
\end{equation}
Finally, \acr{OS} renormalisation conditions can still be imposed on unstable particles that only appear in the final state, provided that their mass and field renormalisation does not mix at \acr{NLO} \acr{EW} accuracy with that of intermediate resonances that may go on shell (e.g.\ the $W^\pm$ and $Z$ bosons in the \acr{SM}). This relies on a careful treatment of the operator $\tilde{\Re}$ and of complex conjugation, for which we refer to ref.~\cite{Frederix:2018nkq}.

%% file: fig_full_ew_blobs.tex
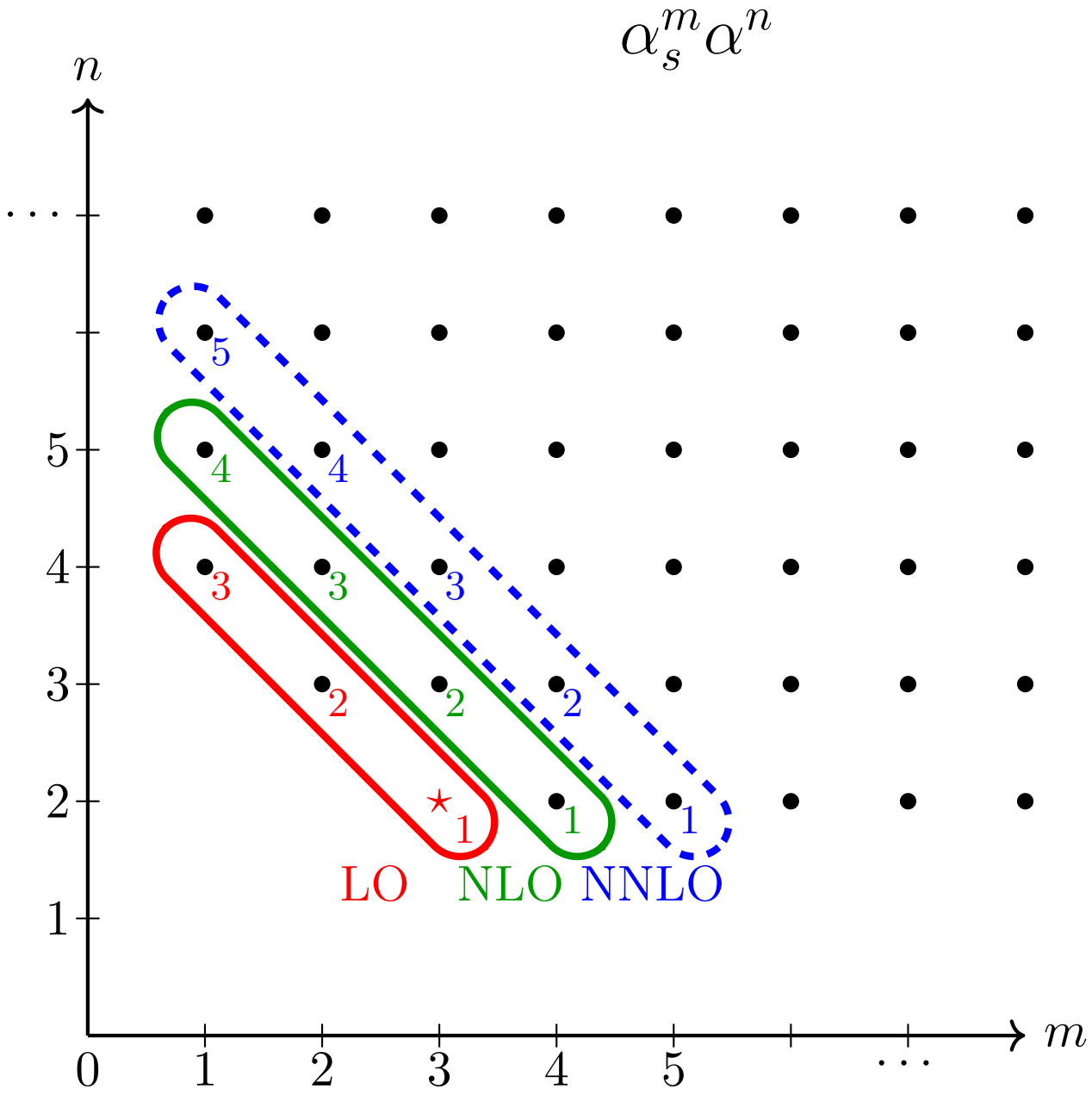
\begin{figure}[htbp]
\centering

\begin{tikzpicture}[scale=0.9]

\draw[->,thick] (0,0) -- (8,0) node[right] {$m$};
\draw[->,thick] (0,0) -- (0,8) node[above] {$n$};

\foreach \x in {1,...,7}
    \draw (\x,0.1)--(\x,-0.1);

\foreach \y in {1,...,7}
    \draw (0.1,\y)--(-0.1,\y);

\node[left] at (0,1) {$1$};
\node[left] at (0,2) {$2$};
\node[left] at (0,3) {$3$};
\node[left] at (0,4) {$4$};
\node[left] at (0,5) {$5$};
\node[left] at (0,7) {$\cdots$};

\node[below] at (0,0) {$0$};
\node[below] at (1,0) {$1$};
\node[below] at (2,0) {$2$};
\node[below] at (3,0) {$3$};
\node[below] at (4,0) {$4$};
\node[below] at (5,0) {$5$};
\node[below] at (7,0) {$\cdots$};

\node at (5.2,8.5)
{\Large $\alpha_s^{m}\alpha^{n}$};

\foreach \x in {1,...,8}{
    \foreach \y in {2,...,7}{
        \ifnum\numexpr\x+\y\relax<5
        \else
            \ifnum\x=3
                \ifnum\y=2
                \else
                    \fill (\x,\y) circle (2pt);
                \fi
            \else
                \fill (\x,\y) circle (2pt);
            \fi
        \fi
    }
}

\fill (3,2) node {$\color{red}\Large \star$};

\draw[red,ultra thick,rounded corners=8pt,
rotate around={45:(3,2)}]
(2.7,1.45) rectangle (3.3,5.3);

\draw[green!60!black,ultra thick,rounded corners=8pt,
rotate around={45:(4,2)}]
(3.7,1.45) rectangle (4.3,6.7);

\draw[blue,ultra thick,dashed,rounded corners=8pt,
rotate around={45:(5,2)}]
(4.7,1.45) rectangle (5.3,8.1);

\node[red,font=\footnotesize,below right=3pt,inner sep=0pt] at (3,2) {$1$};
\foreach \i/\x/\y in {2/2/3, 3/1/4}
    \node[red,font=\footnotesize,below right=1pt,inner sep=0pt] at (\x,\y) {$\i$};
\foreach \i/\x/\y in {1/4/2, 2/3/3, 3/2/4, 4/1/5}
    \node[green!60!black,font=\footnotesize,below right=1pt,inner sep=0pt] at (\x,\y) {$\i$};
\foreach \i/\x/\y in {1/5/2, 2/4/3, 3/3/4, 4/2/5, 5/1/6}
    \node[blue,font=\footnotesize,below right=1pt,inner sep=0pt] at (\x,\y) {$\i$};

\node[red,right] at (2.0,1.3) {LO};
\node[green!60!black,right] at (3.0,1.3) {NLO};
\node[blue,right] at (4.05,1.3) {NNLO};

\end{tikzpicture}

\caption{The multi-coupling expansion of a cross section as in \cref{eq_full_ew_multicoupling}. In the case displayed, we have $m_0=1$, $n_0=2$, $l_0=5$. The red star
at (3,2) shows the \acr{LO}$_1$ contribution; the index next to each point numbers the contributions of a given order by decreasing power of $\alphas$, as in \cref{eq_full_ew_lo_orders}.}
\label{fig_full_ew_blobs}

\end{figure}

%% file: sub_sudakov.tex
\subsection{Electroweak Sudakov logarithms}
\label{subsection_sudakov}
\contributors{Rikkert Frederix, Lenart Jerala, Davide Pagani, Timea Vitos, Marco Zaro}

\acr{EW} corrections strongly depend on the kinematics and on the helicities of the external particles. Also, the naive estimate of their relative impact based on the argument ${\rm N}^k$\acr{LO} \acr{EW}$\sim\mathcal{O}(\alpha^k)\sim\mathcal{O}((1\%)^k)$ can easily be violated. The origin of this violation can be either process- or observable-specific~\cite{Hollik:2011ps,Baglio:2013toa,Biedermann:2016yds,Biedermann:2017bss,Frederix:2017wme,Denner:2019tmn,Grossi:2024jae,Denner:2020zit,DelGratta:2025qyp,DelGratta:2025xjp,Durieux:2026kus}, or related to two different effects that are universal. One is the \acr{FSR} of photons off light fermions, an effect of \acr{QED} origin that is simulated by modern \acr{PS} programs, such as \pythia{}8~\cite{Bierlich:2022pfr}, \herwig{}~\cite{Bellm:2025pcw,Hamilton:2006xz} and \sherpa{}~\cite{Sherpa:2024mfk,Schonherr:2008av,Hoeche:2009xc}. Most notably, it distorts the Breit--Wigner distribution of the decay products of the $Z$ boson.

The other effect, which is the main subject of this section, is induced by the \acr{EWSL}. These logarithms are of the form $\alpha^n\log^k(s/m_W^2)$ with $k\le2n$ and are mainly of weak origin. They become relevant at high energies, $s\gg m_W^2$. As an extreme example, at a possible future multi-TeV muon collider, the one-loop ($n=1$) \acr{EWSL} can be negative and very large, even exceeding 100\% of the \acr{LO} in absolute value at energies above $10\,\mathrm{TeV}$~\cite{Ma:2024ayr,Frixione:2025guf}, so that their resummation is necessary for sensible predictions (see e.g.\ ref.~\cite{Denner:2024yut}, also for the literature on the resummation of \acr{EWSL}). The relevance of \acr{EWSL} is not limited to future colliders. For several years, their one-loop effects have been included in \acr{LHC} analyses whenever \acr{NLO} \acr{EW} corrections are taken into account, and their two-loop effects through dedicated calculations (see e.g.\ ref.~\cite{Lindert:2017olm}). In the high-$p_T$ tails they can reach tens of per cent of the \acr{LO}, and they cannot be ignored without the risk of misinterpreting the experimental data~\cite{Banerjee:2024eyo}.

An algorithmic procedure for the calculation of \acr{EWSL} at one~\cite{Denner:2000jv,Denner:2001gw} and two loops~\cite{Denner:2003wi,Denner:2004iz,Denner:2006jr,Denner:2008yn} has been available for more than twenty years: the so-called \acr{DP} algorithm. However, apart from an early implementation in \alpgen{} for $Z$+jets production~\cite{Chiesa:2013yma}, it has been automated at one loop in Monte Carlo generators only recently~\cite{Bothmann:2020sxm,Pagani:2021vyk,Bothmann:2021led}.
 It was then implemented also in \openloops{}~\cite{Buccioni:2019sur,Lindert:2023fcu}, and partly at two loops in ref.~\cite{Lindert:2026ief}.

Before briefly describing the implementation in \mg{} -- inherited from the \mgamc{} implementation~\cite{Pagani:2021vyk}, where more details are available -- it is important to stress why the effort of automating the calculation of a subclass of the exact \acr{NLO} \acr{EW} corrections, which were already available, was made. First, the calculation of \acr{EWSL} involves only logarithms, \acr{EW} couplings and quantum numbers, and \emph{tree-level} amplitudes with the same number of external legs as those at \acr{LO}. No loops have to be calculated, and no interplay between real and virtual contributions with \acr{IR} regularisation has to be handled. The calculation is therefore much faster and numerically stable, and \emph{at high energies} it typically captures the dominant contributions up to terms at the per cent level.\footnote{In refs.~\cite{Pagani:2021vyk,Ma:2024ayr} the conditions for the validity of the Sudakov approximation are also discussed at length, and supported by dedicated comparisons with the exact \acr{NLO} \acr{EW} calculations for specific processes and observables.} Second, the matching to \acr{QCD} parton showers, whose general formulation is not yet available for the exact \acr{NLO} \acr{EW} corrections (by general we mean for processes with more than one \acr{LO} contribution; see refs.~\cite{Barze:2012tt,Barze:2013fru,Kallweit:2015dum,Muck:2016pko,Granata:2017iod,Gutschow:2018tuk,Chiesa:2019ulk,Chiesa:2020ttl,Brauer:2020kfv,Bothmann:2021led,Lindert:2022qdd,Flower:2026lui} for specific processes and frameworks), is possible~\cite{Pagani:2023wgc}, also with multi-jet merging~\cite{Bothmann:2021led} and for decaying resonances~\cite{Jerala:2026lip}. Third, under certain conditions,\footnote{As discussed at length in ref.~\cite{ElFaham:2024egs}, a necessary condition for the applicability of the \acr{DP} algorithm (the \acr{LO} tree-level amplitude not being mass-suppressed in the $m_W^2/s$ expansion) is very often not satisfied for all the helicity configurations of a process in the \acr{SMEFT}, unlike the \acr{SM} case.} the \acr{DP} algorithm considerably simplifies the calculation of \acr{EW} corrections also for \acr{BSM} extensions of the \acr{SM}, as discussed in ref.~\cite{ElFaham:2024egs} for four-fermion operators in the \acr{SMEFT}.

\paragraph{The revisited \acr{DP} algorithm}
The main features of the revisited algorithm are the following. At one loop, \acr{EWSL} consist of logarithms of the form $\alpha\log^k(s/m_W^2)$ with $k\le2$. The terms with $k=2$ are the so-called \acr{DL}, while those with $k=1$ are the \acr{SL}. \acr{DL} are of \acr{IR} origin, while \acr{SL} can be of both \acr{IR} and \acr{UV} origin. The algorithm assumes that all the invariants $r_{kl}\equiv(p_k+p_l)^2$ of pairs of external momenta, taken as incoming, are much larger than $m_W^2$ in absolute value, and of the order of $s$. At variance with its original formulation, photons and light fermions are kept massless and the \acr{IR} divergences are regularised dimensionally, retaining only the logarithmic component of the finite part, without the poles. For each helicity configuration, the algorithm gives the logarithmic approximation $\delta\mathcal{M}_n$ of the one-loop amplitude in terms of tree-level amplitudes, and the code returns its interference with the tree-level amplitude, normalised to the Born,
\begin{equation}
  \delta_{\rm EW}=\frac{\overline{2\,\mathrm{Re}\big(\mathcal{M}^{(0)*}_n\,\delta\mathcal{M}_n\big)}}{\overline{\lvert\mathcal{M}^{(0)}_n\rvert^2}}\,,
  \label{eq_sudakov_deltaew}
\end{equation}
with the notation of \cref{eq_nlo_intro_bvr}. Such a quantity is the equivalent, at exact \acr{NLO} \acr{EW} accuracy, of the interference of the finite part of the one-loop amplitude with the tree-level one, i.e.\ of the virtual contribution $V$ relative to the Born $B$ in \cref{eq_nlo_intro_bvr}. It is not physical, but it can be directly compared with the exact \acr{NLO} \acr{EW} virtual corrections, in particular at fixed phase-space points. The \acr{EWSL} calculated in this way, the logarithms of the virtual corrections alone, are denoted SDK, for Sudakov, in what follows. When the \acr{LO} receives contributions of several orders in $\alpha_s$ and $\alpha$, the \acr{NLO} \acr{EW} corrections also contain \acr{QCD} loops on top of the subleading \acr{LO} contribution (\cref{sub_ew_cnlo}), whose logarithms are also provided.

The code can also provide predictions that can be directly employed for physical observables, approximating the \acr{NLO} \acr{EW} corrections, and which are therefore \acr{IR} finite. Two schemes are available, ${\rm SDK}_0$ and ${\rm SDK}_{\rm weak}$, which differ in the treatment of the logarithms of \acr{QED} origin, those that an exact calculation cancels against the real photon emission. In ${\rm SDK}_0$, which corresponds to what had typically been done in the literature, all the \acr{IR}-sensitive terms are removed from the formulae of the \acr{DP} algorithm. ${\rm SDK}_{\rm weak}$ follows a different logic: it removes the logarithms of \acr{QED} origin, except those from the renormalisation of the \acr{EW} parameters, and retains the purely weak ones. It approximates an \acr{NLO} \acr{EW} calculation where real photon emission is taken into account and clustered with \emph{any} electrically charged particle, cancelling the divergences. It has been shown~\cite{Pagani:2021vyk} that ${\rm SDK}_{\rm weak}$ is superior to ${\rm SDK}_0$ and better approximates the exact \acr{NLO} \acr{EW} corrections.

A phenomenological improvement to the original \acr{DP} algorithm is the contribution denoted as $s\to r_{kl}$. In practice, it originates from retaining the logarithms of the ratios $|r_{kl}|/s$ that do not multiply $\log(s/m_W^2)$, which are instead discarded in the original \acr{DP} algorithm. It has been shown that, especially for angular distributions, such terms dramatically improve the approximation of the \acr{NLO} \acr{EW} corrections. They can be turned on or off when using the code.\footnote{Since the \acr{DP} algorithm formally assumes that all the invariants $|r_{kl}|$ are of the order of $s$, it consistently discards the logarithms of their ratios. When they are retained, a subset of the logarithms of this form is definitely taken into account, but there is no formal proof that all of them are.}

\paragraph{Matching to parton showers}

\begin{figure}[htbp]
  \centering
  \includegraphics[width=0.45\textwidth]{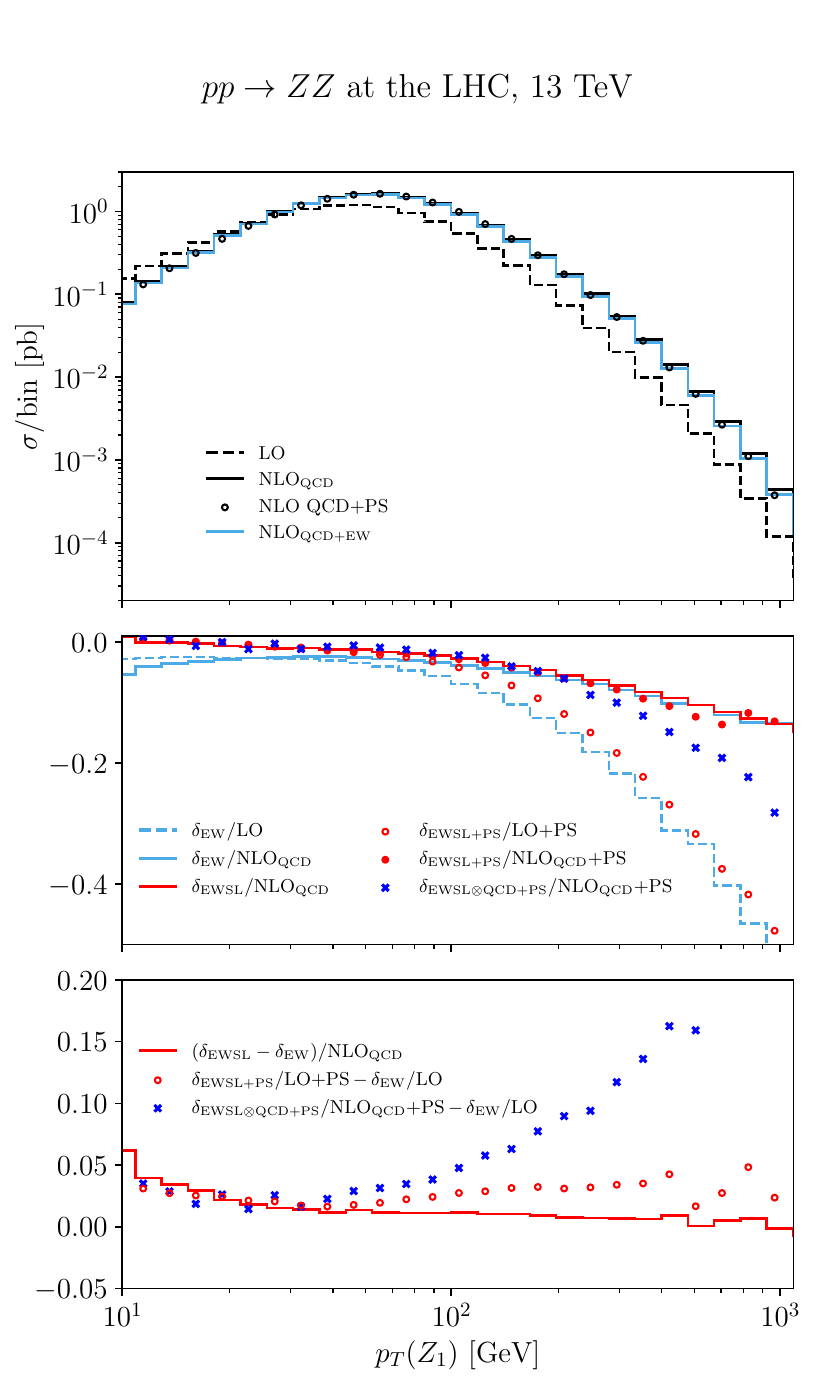}
  \includegraphics[width=0.45\textwidth]{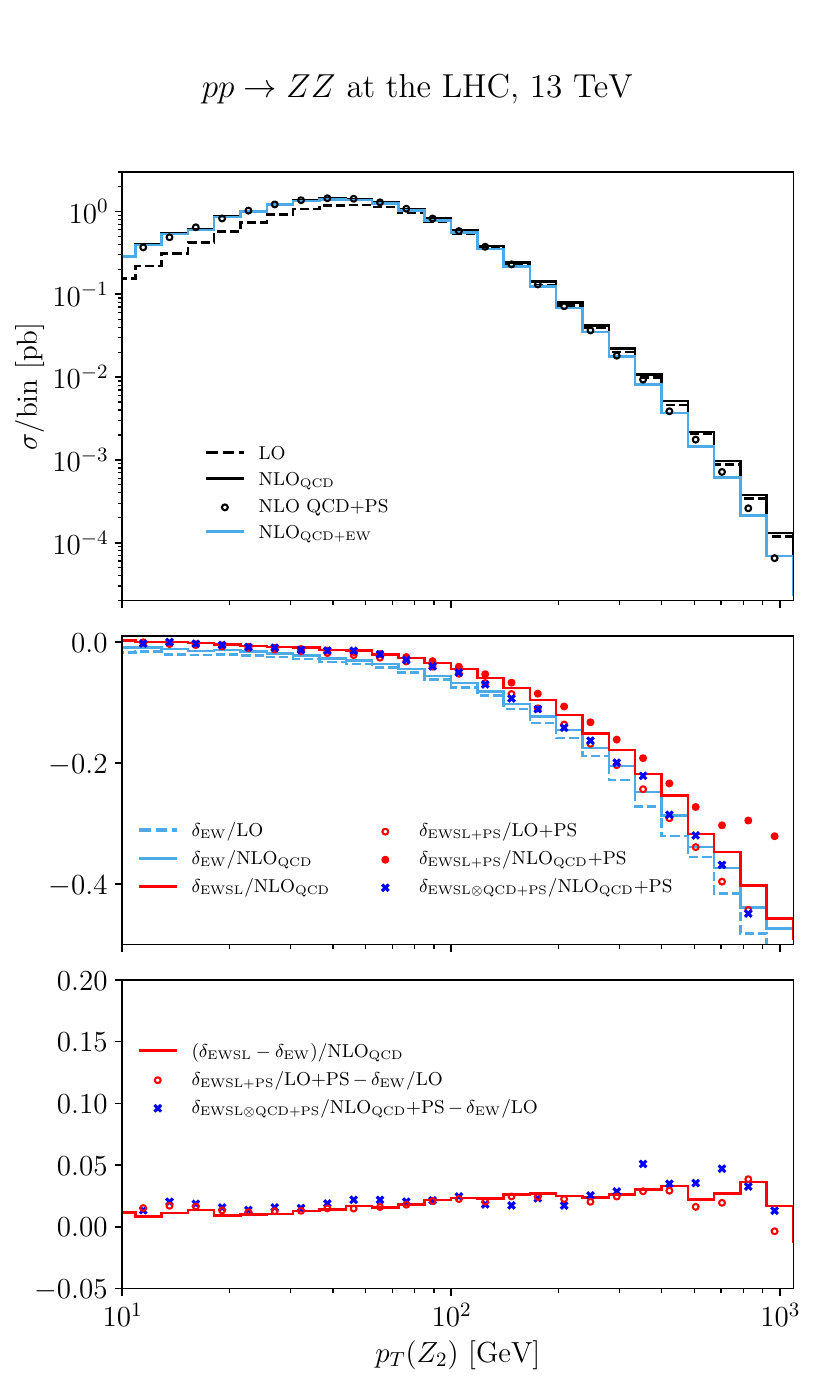}
  \caption{Leading (left) and trailing (right) $Z$-boson transverse momentum in $ZZ$ production at the \acr{LHC}, in different approximations of the \acr{EW} corrections. The main frames show the \acr{LO} (black dashed), \acr{NLO} \acr{QCD} (black solid), \acr{NLO} \acr{QCD}+\acr{PS} (open black circles), and \acr{NLO} \acr{QCD}+\acr{EW} (exact, light-blue solid) predictions. The first insets show the \acr{EW} corrections relative to the \acr{LO} (dashed line, open circles) or to the \acr{NLO} \acr{QCD} prediction (solid lines, full circles, crosses): exact (light blue), in the Sudakov approximation at fixed order (red line), and in the Sudakov approximation matched to \acr{PS}, relative to the predictions matched to \acr{PS}, either with \acr{EWSL} only on top of the Born (EWSL+\acr{PS}, red circles), or with \acr{EWSL} on top of the Born and the real emission (EWSL$\otimes$\acr{QCD}+\acr{PS}, blue crosses). The second insets show differences between ratios displayed in the first insets, comparing approximated \acr{EWSL}-based predictions with those based on exact \acr{EW} corrections.}
  \label{fig_sudakov_ptz}
\end{figure}
Thanks to the simpler structure of the \acr{EWSL} with respect to the exact \acr{NLO} \acr{EW} corrections, simulations can be performed not only at fixed order but also matched to \acr{PS}. Through the classic reweighting module of \cref{subsection_reweighting}, the events of an \acr{NLO} \acr{QCD} sample generated with the \mcatnlo{} method (\cref{subsection_nlo_intro}) are ``dressed'' with the \acr{EWSL} and then passed to the \acr{PS}~\cite{Pagani:2023wgc}: their weights are multiplied by $1+\delta_{\rm EW}$, evaluated in the ${\rm SDK}_{\rm weak}$ scheme, on the Born kinematics for the $\mathbb{S}$ events and on the real-emission kinematics for the $\mathbb{H}$ events. If one of the invariants $|r_{kl}|$ of an $\mathbb{H}$ event is below $m_W^2$, its underlying Born configuration, obtained by merging the pair with the smallest invariant, is used instead. This makes the corrections of the two classes of events coincide in the soft and collinear limits, as required by the cancellation of the \acr{MC} counterterm between \cref{eq_nlo_intro_H,eq_nlo_intro_S}. Since $\delta_{\rm EW}$ is of $\mathcal{O}(\alpha)$, the \acr{QCD} accuracy of the sample is unchanged, whereas its product with the \acr{QCD} corrections and with the shower generates mixed terms of $\mathcal{O}(\alpha\alpha_s^n)$, which estimate mixed \acr{QCD}--\acr{EW} effects beyond the accuracy of the calculation. It is worth stressing that the other universal large effect from \acr{EW} corrections mentioned at the beginning of this section, \acr{FSR}, is automatically simulated by modern \acr{PS} programs. Thus, via this procedure, corrections from both \acr{EWSL} and \acr{FSR} can be taken into account. For this purpose the ${\rm SDK}_{\rm weak}$ scheme is particularly convenient: as the name suggests, it takes into account only the purely weak part of the \acr{EWSL}, while the \acr{QED} component is provided by the \acr{PS}, avoiding in this way a double counting.

A simple example of combining the \acr{EWSL} with \acr{PS} is shown in \cref{fig_sudakov_ptz} for the case of $ZZ$ production at the \acr{LHC} at $\sqrt{s}=13\,\mathrm{TeV}$. For simplicity, no decay of the $Z$ bosons is considered (it can easily be achieved with \madspin{}, or with the spin-density-matrix method described below).
 The \nnpdf{}3.1 \acr{PDF} set with \acr{NNLO} \acr{QCD} evolution and with initial-state photons \emph{\`a la} LUXqed~\cite{Manohar:2016nzj,Manohar:2017eqh} is employed~\cite{NNPDF:2017mvq,Bertone:2017bme}, and the renormalisation and factorisation scales are set to $\muR=\muF=\HT/2$.
The figure shows the transverse-momentum distribution of the leading and trailing $Z$ bosons, $p_T(Z_1)$ and $p_T(Z_2)$, in the inclusive phase space. The predictions matched to the \acr{PS} (\pythia{}8 is employed) include the \acr{EWSL} either only on top of the Born (EWSL+\acr{PS}), or on top of the Born and the real emission (EWSL$\otimes$\acr{QCD}+\acr{PS}). The behaviour of the two observables is quite different. Indeed, a hard leading $Z$ boson is typically recoiling against a hard parton, which probes kinematic configurations with large \acr{NLO} \acr{QCD} corrections (with or without the \acr{PS}), and  where the \acr{EWSL} and
\acr{NLO} \acr{QCD} corrections do not factorise. When such a factorisation happens, one expects that the EWSL$\otimes$\acr{QCD}+\acr{PS} corrections can be approximated by the product of the \acr{EWSL} and \acr{NLO} \acr{QCD}+\acr{PS}  corrections, leading to $\frac{\rm EWSL\otimes QCD+PS}{\rm NLO\,QCD+PS}\simeq\frac{\rm EWSL}{\rm LO}\simeq\frac{\rm EW}{\rm LO}$. This is indeed what happens for the trailing $Z$ boson (see the blue crosses in the second inset), which by definition must recoil against a harder $Z$ boson, limiting the phase space available for \acr{QCD} radiation.  Conversely, when the factorisation does not happen, the EWSL$\otimes$\acr{QCD}+\acr{PS} approach
provides more accurate predictions. Indeed, it consistently takes into account approximate \acr{EW} corrections on the real emission of \acr{QCD} partons.

\paragraph{Multi-jet merging}
The procedure described above evaluates the \acr{EWSL} either on the event itself or, for an $\mathbb{H}$ event, on its underlying Born configuration: it removes at most one parton. This is not sufficient for the samples merged with \fxfx{} (\cref{subsection_fxfx}), whose events can contain several matrix-element partons, nor when the decay products of a resonance are generated in the matrix element: in both cases several invariants $|r_{kl}|$ can be of the order of the \acr{EW} scale or below, and the \acr{EWSL} have to be evaluated on a configuration in which the corresponding pairs of particles have been replaced by their parents, e.g.\ with a $W$ boson in place of its decay products. The reweighting in \mg{} therefore evaluates the \acr{EWSL} on a Born-like configuration reconstructed from the clustering history that \fxfx{} assigns to each event for its Sudakov factors and scales~\cite{Jerala:2026lip}, which includes all the particles of the process, not only the \acr{QCD} partons (\cref{subsection_fxfx}). Starting from the event before the shower, this history is retraced, each step replacing two particles by their parent on its mass shell, down to the first configuration $\hat{\mathbf{p}}_B$ that satisfies
\begin{equation}
  \min_{k,l}\,\lvert r_{kl}\rvert\ \ge\ \xi_{\rm clust}\,m_W^2\,,
  \label{eq_sudakov_clustering}
\end{equation}
where the minimum runs over the pairs of external particles of the configuration and $\xi_{\rm clust}\gtrsim1$ is a parameter of the reweighting. The event weight is then multiplied by $1+\delta_{\rm EW}(\hat{\mathbf{p}}_B)$; if no configuration of the history satisfies \cref{eq_sudakov_clustering}, the event keeps its weight. For an \mcatnlo{} sample without merging and without decay products in the matrix element, the history of an $\mathbb{H}$ event consists of a single step, to its underlying Born configuration, and the procedure reduces, up to the choice of the pair that is clustered, to the one above. Since the same correction is applied just below and just above the merging scale $Q_{\rm cut}$, the reweighting does not alter the dependence of the merged prediction on $Q_{\rm cut}$.

\paragraph{Decaying resonances}
If the reconstructed configuration contains an unstable resonance, a top quark or a $W$ or $Z$ boson, the polarisation-summed correction $1+\delta_{\rm EW}$ misses the helicity dependence of the \acr{EWSL}: it preserves the production--decay spin correlations already present in the event, but does not modify them. This is how decays were treated in the original implementation, where the \acr{EWSL} were computed for the undecayed process, which is then decayed with \madspin{}. In \mg{}, the correction is instead applied~\cite{Jerala:2026lip} to the production spin-density matrix of the resonances~\cite{Durupt:2025wuk} (\cref{subsubsection_polarization_density}), which is then contracted with the decay matrices, as in \newms{}~\cite{Argyropoulos:2026qnd}. With $\lambda$ the helicities of the resonances, $h$ those of the other external particles, and $\rho^{\rm prod}$ and $\rho^{\rm dec}$ the production and decay matrices of \cref{eq_madspin_density}, the factor that multiplies the event weight becomes
\begin{equation}
  w=1+\frac{\sum_{\lambda,\lambda'}\delta\rho^{\rm prod}_{\lambda\lambda'}\,\rho^{\rm dec}_{\lambda\lambda'}}{\sum_{\lambda,\lambda'}\rho^{\rm prod}_{\lambda\lambda'}\,\rho^{\rm dec}_{\lambda\lambda'}}\,,
  \qquad
  \delta\rho^{\rm prod}_{\lambda\lambda'}=\sum_h\Big(\delta\mathcal{M}_{\lambda h}\,\mathcal{M}^{(0)*}_{\lambda' h}+\mathcal{M}^{(0)}_{\lambda h}\,\delta\mathcal{M}^{*}_{\lambda' h}\Big)\,,
  \label{eq_sudakov_density}
\end{equation}
where the production amplitudes are evaluated on $\hat{\mathbf{p}}_B$, the sums over the colours and the normalisation of $\rho^{\rm prod}$ are understood, and, for several resonances, $\rho^{\rm dec}$ is the product of their decay matrices. The matrix $\delta\rho^{\rm prod}$ is the correction of $\mathcal{O}(\alpha)$ induced by the \acr{EWSL} on every entry of $\rho^{\rm prod}$: on the diagonal ones, i.e.\ the polarised matrix elements, as well as on the off-diagonal ones, i.e.\ the interferences between different helicities of the resonances. For observables inclusive in the decays, $\rho^{\rm dec}$ integrates to a multiple of the identity and $w$ reduces to $1+\delta_{\rm EW}$. The resonance can be reconstructed from decay products generated in the matrix element, which the clustering history assigns to a $W$, $Z$ or top-quark pole (an assignment to a $\gamma^*$ or to a \acr{QCD} parent keeps the weight $1+\delta_{\rm EW}$), or be produced on shell and decayed with \newms{} in the narrow-width approximation (\cref{subsection_madspin}), in which case its recorded decay chain is undone before the rest of the history is retraced.

\Cref{eq_sudakov_density} lifts an approximation of ref.~\cite{Jerala:2026lip}, where, to simplify the implementation, the correction was factorised as
\begin{equation}
  \delta\rho^{\rm prod}_{\lambda\lambda'}\simeq\big(\Delta_\lambda+\Delta^*_{\lambda'}\big)\,\rho^{\rm prod}_{\lambda\lambda'}\,,
  \qquad
  \Delta_\lambda=\frac{\sum_h\mathcal{M}^{(0)*}_{\lambda h}\,\delta\mathcal{M}_{\lambda h}}{\sum_h\lvert\mathcal{M}^{(0)}_{\lambda h}\rvert^2}\,,
  \label{eq_sudakov_density_avg}
\end{equation}
with $\Delta_\lambda$ the relative correction to the amplitudes averaged, with the Born weights, over the helicities $h$. This reproduces the diagonal entries of $\delta\rho^{\rm prod}$, but its off-diagonal ones, in general, only if the relative correction $\delta\mathcal{M}_{\lambda h}/\mathcal{M}^{(0)}_{\lambda h}$ does not depend on $h$. In \mg{} this average is no longer taken.

\begin{figure}[htbp]
  \centering
  \includegraphics[width=0.95\textwidth]{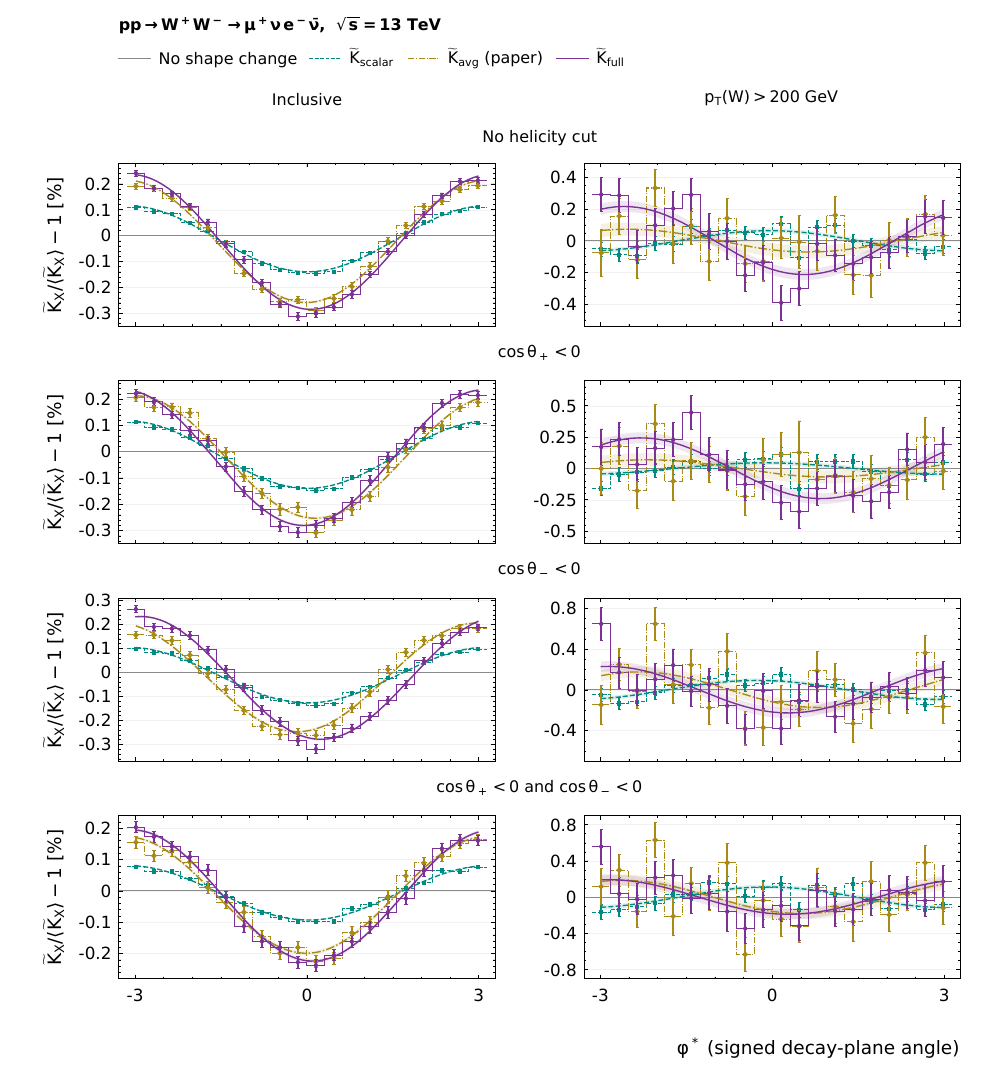}
  \caption{Relative change of the normalised distribution of the signed decay-plane angle $\varphi^*$ induced by the \acr{EWSL} reweighting, $\widetilde K_X/\langle\widetilde K_X\rangle-1$ in per cent, for $pp\to W^+W^-\to\mu^+\nu_\mu\,e^-\bar\nu_e$ at $\sqrt{s}=13\,\mathrm{TeV}$ and \acr{NLO} \acr{QCD} matched to \acr{PS}, in the same setup as in ref.~\cite{Jerala:2026lip}: polarisation-summed correction ($X={\rm scalar}$; teal, dashed), density-matrix correction averaged over the helicities of the other external particles, \cref{eq_sudakov_density_avg}, as in ref.~\cite{Jerala:2026lip} ($X={\rm avg}$, ``paper'' in the legend; dark yellow, dash-dotted), and full density-matrix correction of \cref{eq_sudakov_density} ($X={\rm full}$; purple, solid). The left column is inclusive, the right one requires $p_T(W)>200\,\mathrm{GeV}$ for at least one of the $W$ bosons; from top to bottom: no cut on the helicity angles $\theta_\pm$ of the charged leptons, $\cos\theta_+<0$, $\cos\theta_-<0$, and both cuts. The error bars are statistical, and the vertical range differs from panel to panel. The smooth curves, with their $\pm1\sigma$ bands, are fits of the form $a_0+a_1\cos\varphi^*+b_1\sin\varphi^*$, which guide the eye.}
  \label{fig_sudakov_phistar}
\end{figure}

The three treatments of the decays are compared in \cref{fig_sudakov_phistar} for $pp\to W^+W^-\to\mu^+\nu_\mu\,e^-\bar\nu_e$ at $\sqrt{s}=13\,\mathrm{TeV}$, in the setup of ref.~\cite{Jerala:2026lip}: the $W$ bosons are produced on shell at \acr{NLO} \acr{QCD}, decayed with \newms{} retaining their spin correlations, and showered. The observable is the signed angle $\varphi^*$ between the decay planes of the two $W$ bosons in the $W^+W^-$ rest frame. Its distribution would be flat without spin correlations between the two bosons, and it is therefore sensitive to the off-diagonal entries of $\rho^{\rm prod}$. The figure shows the change of its normalised shape induced by the reweighting, $\widetilde K_X/\langle\widetilde K_X\rangle-1$, where $\widetilde K_X$ is the ratio of the reweighted to the unreweighted distribution and $\langle\widetilde K_X\rangle$ the same ratio for the cross section within the cuts, for the polarisation-summed correction $1+\delta_{\rm EW}$ ($X={\rm scalar}$), for the averaged one of \cref{eq_sudakov_density_avg} ($X={\rm avg}$) and for the full one of \cref{eq_sudakov_density} ($X={\rm full}$). This is done inclusively and for $p_T(W)>200\,\mathrm{GeV}$, without and with cuts on the helicity angles $\theta_\pm$ of the charged leptons, defined in the $W^\pm$ rest frames with respect to the directions of flight of the $W^\pm$ bosons in the $W^+W^-$ rest frame.

In all cases the shape changes at the per mille level only, since a correction common to all the helicity configurations cancels in this ratio. The polarisation-summed correction affects $\varphi^*$ only through its correlation with the production kinematics, and already generates a modulation proportional to $\cos\varphi^*$. The two density-matrix corrections, which carry the helicity dependence of the \acr{EWSL}, double its amplitude, and they are close to each other: inclusively, the averaged correction gives about $90\%$ of the modulation of the full one, a difference of a few times $10^{-4}$ on the distribution, and the same holds when the helicity angles are restricted. Where the two visibly part is the component odd in $\varphi^*$, proportional to $\sin\varphi^*$, to which only the imaginary parts of the \acr{EWSL} contribute: when one of the two cuts $\cos\theta_\pm<0$ is applied, the averaged correction shifts the minimum of the modulation in the direction opposite to that of the full one. For $p_T(W)>200\,\mathrm{GeV}$, where the statistical uncertainties are larger, the full correction keeps a modulation of a few per mille, which the averaged one tends to underestimate. All these effects are very small for this process, in line with the findings of refs.~\cite{Lindert:2023fcu,Jerala:2026lip}. What the density-matrix reweighting is meant to capture, however, is the difference between the full and the polarisation-summed corrections, and of that difference the averaging misses up to $20\%$ in the $\cos\varphi^*$ modulation.

\paragraph{Limitations}
By construction, since the \acr{EWSL} are the leading corrections in the limit $m_W^2/s\to0$, corrections of $\mathcal{O}(m_W^2/s)$ are not under control. In fact, the terms of $\mathcal{O}(\alpha)$ that are not logarithmically enhanced are in general not under control either. This has two consequences. First, per cent accuracy cannot be obtained, and the exact \acr{NLO} \acr{EW} corrections of \cref{sub_ew_cnlo} are unavoidable for that. Second, the approximation holds only at high energies, and not only $s$ but every invariant $r_{kl}$ has to be much larger than $m_W^2$ in absolute value; the $s\to r_{kl}$ terms mentioned above relax the further assumption that all the invariants are of the order of $s$, but not this condition. As a consequence, the \acr{EWSL} can never be evaluated directly on the decay products of an on-shell resonance: the undecayed process has to be considered first, the \acr{EWSL} have to be calculated for it, and the decay has to be combined afterwards. For showered samples, the reweighting described above performs these steps automatically, retaining the full helicity dependence of the correction through \cref{eq_sudakov_density}. Moreover, the reweighted sample contains only the partonic channels of the original one: photon-initiated contributions, such as $\gamma\gamma\to W^+W^-$, which is of the same order as $q\bar q\to W^+W^-$ and partly compensates the Sudakov suppression in the tails~\cite{Bierweiler:2012kw,Baglio:2013toa,Billoni:2013aba,Jerala:2026lip}, are not included. The reweighted samples therefore provide a \acr{QED}-subtracted approximation of the virtual weak corrections, not an exact \acr{NLO} \acr{EW} prediction. Since both the \acr{EWSL} and the exact \acr{NLO} \acr{EW} corrections can be computed at fixed order in \mg{}, the two should be compared before the approximation is employed in a phenomenological study.

%% file: sub_lepton.tex
\section{Lepton collisions}
\label{subsection_lepton}

The role of \acr{EW} corrections, so far discussed at hadron colliders, will be even more prominent at
a future lepton collider, the likely next step after the \acr{LHC}. The clean environment provided by such a collider will require
an unprecedented accuracy from theoretical predictions, of which \acr{NLO} is only the first component.
Cross sections at lepton colliders are computed here in a collinear-factorisation
approach. Other approaches exist, such as the one by \acr{YFS}, based on soft resummation~\cite{Yennie:1961ad,
Jadach:1988gb,Jadach:1995sp,Jadach:2001mp,Krauss:2022ajk} and implemented, among others, in \texttt{KKMC}~\cite{Jadach:1999vf} and \sherpa{}~\cite{Krauss:2022ajk}, or the \acr{QED} parton shower of \texttt{BabaYaga}~\cite{CarloniCalame:2000pz,Balossini:2006wc}, but
will not be discussed in what follows. Within a collinear-based picture, also adopted e.g.\ in \texttt{WHIZARD}~\cite{Kilian:2007gr} or \sherpa{}~\cite{Sherpa:2024mfk}, one obtains a description very similar to the one
at hadron colliders, where the cross section is factorised in terms of partonic densities
and partonic cross sections. Such an approach
makes it possible to include to all orders the potentially large logarithms
of the form $\log(Q^2/m_e^2)$, $Q$ being the typical hard scale of the process and $m_e$ the electron mass.
Indeed, the collinearly factorised cross section in $e^+e^-$ collisions can be written as (see e.g.\ ref.~\cite{Frixione:2022ofv}):
\begin{equation}
    \sigma_{e^+e^-}(p_{e^+},p_{e^-}) = \sum_{ij}\int \mathrm{d}x_1\mathrm{d}x_2 \Gamma_{i/e^+}(x_1, \muF^2)\Gamma_{j/e^-}(x_2, \muF^2)
        \hat\sigma_{ij}(x_1p_{e^+},x_2p_{e^-})\,.
        \label{eq_lepton_collfact}
\end{equation}
This equation states that the particle-level cross section $\sigma$ can be written as a convolution of a parton-level cross section $\hat\sigma$
and of the parton-in-particle densities $\Gamma$, also known as \acr{ISR} structure functions. In this case, the electron and the positron play the role of both particle and parton.
Beam-dynamics effects (beamstrahlung), relevant mostly at linear colliders, are discussed further below.
At variance with hadron colliders, at lepton ones
the parton densities can be computed entirely perturbatively. Specifically, one needs to compute the
initial conditions at a given perturbative order and evolve them via the \acr{DGLAP} evolution kernels at the same order.
During the last decade, initial conditions at \acr{NLO} accuracy have been computed for the electron-in-electron and photon-in-electron
densities~\cite{Frixione:2019lga}, leading to the first determination of the electron structure function at \acr{NLL} accuracy~\cite{Bertone:2019hks}.
Furthermore, the issue of introducing novel factorisation schemes has been raised, since the structure functions in the $\msb$ scheme have a pathological
logarithmic behaviour for $x\to 1$, inherited from the initial conditions. Indeed, it has been shown that by working in a suitable, \acr{DIS}-inspired scheme (called $\Delta$)~\cite{Frixione:2021wzh},
the pathological terms can be removed from the electron structure functions, leading to better-behaved results. Finally, although this is not directly relevant for the work presented here, the \acr{NNLO}-accurate initial conditions for the electron
structure functions, first computed in refs.~\cite{Blumlein:2011mi,Ablinger:2020qvo}, have recently been confirmed with independent methods~\cite{Stahlhofen:2025hqd,Schnubel:2025ejl} and evolved~\cite{Frixione:2026rii}.

From a technical point of view the implementation of \cref{eq_lepton_collfact} in a numerical integrator requires
some attention because of the specific form of the partonic densities $\Gamma(x)$. Indeed, these functions
have the opposite behaviour with respect to their counterparts at hadron colliders, the quark and gluon \acrpl{PDF}. While the latter
are generally suppressed at $x\to 1$, one has
\begin{equation}
    \Gamma(x,\mu^2) \sim \frac{1}{(1-x)^{1-\beta}}\,, \qquad \text{with} \qquad
    \beta = \frac{\alpha}{\pi}\left(\log\frac{\mu^2}{m_e^2} - 1 \right)\,.
\end{equation}
This gives an unbounded but integrable function in the region $x\to 1$,\footnote{
For a scale $\mu=100\,\mathrm{GeV}$ one has $\beta \simeq 0.05$.} which requires changing the integration mapping
for the generation of the momentum fractions~\cite{Frixione:2021zdp}. The momentum mappings needed to construct
local counterterms at \acr{NLO} must be adapted as well, so as not to spoil the local subtraction and to keep the integration efficient~\cite{Bertone:2022ktl}.

For very energetic lepton colliders, such as the \acr{CLIC} or a future multi-TeV muon collider, the impact of initial-state \acr{QED} radiation
grows considerably. Other partons in the electron, besides the electron and the photon, become relevant, leading to the appearance of quark- and gluon-initiated channels~\cite{Frixione:2023gmf}. The weak bosons themselves can be treated as partons, as discussed at the end of this section. As smaller values of the momentum fraction $x$ become relevant, small-$x$ resummation also has to be included (see ref.~\cite{Bonvini:2026cxp} for recent results in the hadronic case).

\subsection{Beamstrahlung}
\label{subsection_lepton_beam}
\contributors{Stefano Frixione, Olivier Mattelaer, Marco Zaro}
When beam-dynamics effects (beamstrahlung) are relevant, as is mostly the case at linear colliders,
the particle-level cross section should be further convoluted with the beam function $B$ to yield the beam-level cross section $\Sigma$:
\begin{equation}
    \Sigma_{E^+E^-}(P_{E^+},P_{E^-}) = \sum_{ij} \int \mathrm{d}y_1\mathrm{d}y_2 B_{ij}(y_1,y_2)\, \sigma_{ij}(y_1P_{E^+},y_2P_{E^-})\,.
        \label{eq_lepton_bs}
\end{equation}
The simulation of beamstrahlung depends on the specific parameters of the considered collider.
In \mg{}, as in \mgamc{}, the functions $B_{ij}$ are pre-convoluted with the \acr{ISR} structure functions for a set of specific scenarios. Their
parametrisations are fits to \texttt{GuineaPig}~\cite{Schulte:1999tx} simulations, with deliberately different functional forms for
circular and linear machines. Since such a pre-convoluted density combines beamstrahlung with \acr{ISR}, the momentum fraction carried by the
incoming lepton is the product $x = x_{\rm BS}\,x_{\rm ISR}$. \mg{} samples that splitting event by event (exactly, the density
being a Mellin convolution of the two) and records $x_{\rm BS1,2}$ in the event file through a dedicated per-event element, so that
a shower can access the beam energy that was actually available at the collision.

Recording these fractions removes an obstacle to showering such events that was present in \mgamc{}. \mg{} ships a dedicated \pythia{} main program which reads the recorded
fractions and degrades each beam to $x_{\rm BS}\,p$ before the event is processed, so that the space-like shower backward-evolves
$x_{\rm ISR}$ alone.\footnote{Two technical points are worth recording. The \texttt{Beams:allowVariableEnergy} switch is silently inert
with Les Houches input, being read only for \texttt{frameType}~$<4$, so the degradation proceeds through
\texttt{Beams:allowMomentumSpread} with a custom \texttt{BeamShape}. In addition, \pythia{} never boosts an incoming Les Houches event inward, so
the main program also boosts each event into its post-beamstrahlung centre-of-mass frame, without which most events are rejected as
having $x>1$.}

\begin{figure}
    \centering
    \includegraphics[width=0.6\textwidth]{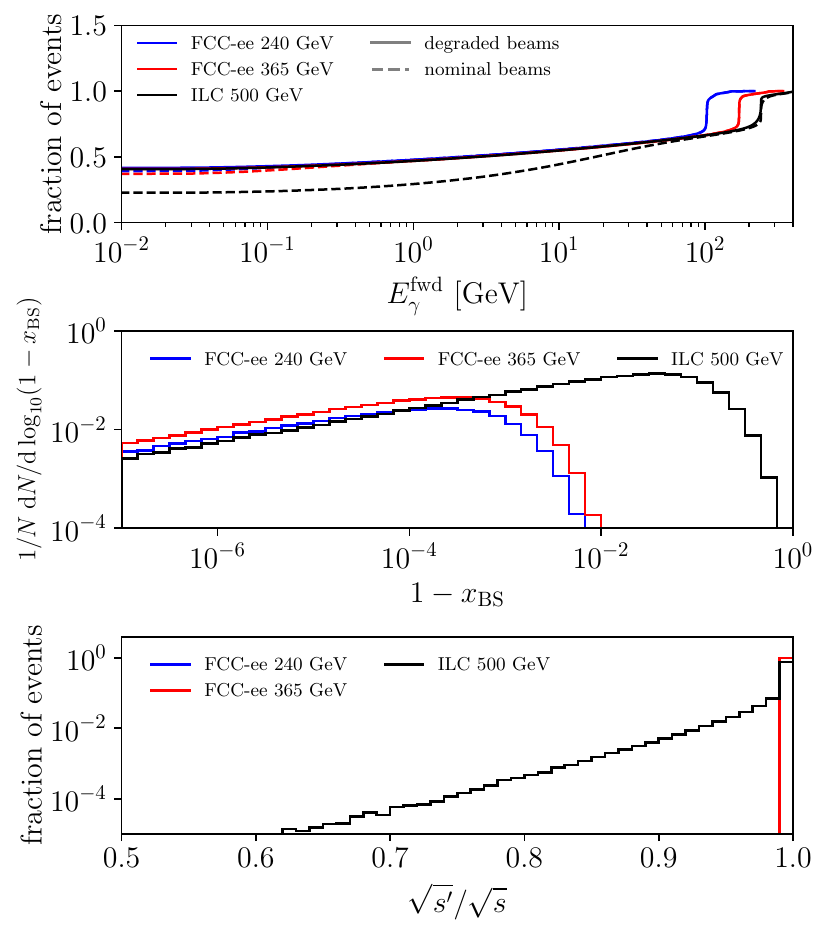}
    \caption{\label{fig_lepton_beamstrahlung} Interplay between beamstrahlung, \acr{ISR} and the parton shower for
    $e^+e^-\to\mu^-\mu^+$, at two of the \acr{FCCee} operating points and at the ILC at $500\,\mathrm{GeV}$ as a linear-collider reference. The colour
    denotes the machine and the line style the beam treatment. Upper panel: the cumulative distribution of $E_\gamma^{\rm fwd}$, the summed
    energy of final-state photons emitted within $|p_z|/E>0.999$ of either beam, restricted to events in which at least one beam
    radiated, with the shower run on the degraded beams (solid curves) and on the beams left at their nominal energy (dashed curves). Middle panel: the
    beamstrahlung spectra. Lower panel: the collision energy left after beamstrahlung, $\sqrt{s'}/\sqrt{s}=\sqrt{x_{\rm BS1}x_{\rm BS2}}$.}
\end{figure}

The interplay between beamstrahlung, \acr{ISR} and the parton shower is illustrated with the process $e^+e^-\to\mu^-\mu^+$, generated at \acr{LO}
with the beamstrahlung-convoluted lepton densities of ref.~\cite{Frixione:2021zdp}. The samples cover two of the \acr{FCCee} operating points, the $ZH$ run at
$\sqrt{s}=240\,\mathrm{GeV}$ and the $t\bar t$ run at $\sqrt{s}=365\,\mathrm{GeV}$, together with the \acr{ILC} at $\sqrt{s}=500\,\mathrm{GeV}$ as a linear-collider
reference. The beams are unpolarised and the factorisation scale of the densities is set event by event to the invariant mass of the muon pair (the renormalisation scale is immaterial at this order, $\alpha$ being fixed). The muons satisfy $p_T>10\,\mathrm{GeV}$, $|\eta|<2.5$ and $\Delta R_{\mu\mu}>0.4$, with no cut on $m(\mu^-\mu^+)$. The cross sections are $\sigma=3.872(1)\,\mathrm{pb}$ at $240\,\mathrm{GeV}$,
$\sigma=1.5177(4)\,\mathrm{pb}$ at $365\,\mathrm{GeV}$ and $\sigma=0.7657(2)\,\mathrm{pb}$ at $500\,\mathrm{GeV}$.\footnote{The samples contain $10^6$
unweighted events at each energy.} Events are showered with \pythia{}8.318~\cite{Bierlich:2022pfr} through the main program described above, with \acr{QED} radiation off leptons enabled in the shower and the
lepton densities switched on; multi-parton interactions and hadronisation are switched off, being irrelevant here.

The middle and lower panels of \cref{fig_lepton_beamstrahlung} show how different the two types of machine are. At the \acr{FCCee}, few of the incoming leptons radiate before the collision ($7\%$ at $240\,\mathrm{GeV}$, $11\%$ at $365\,\mathrm{GeV}$) and the energy they lose is very small, so that the collision energy stays within a per mille of the nominal one in more than $99\%$ of the events. At the \acr{ILC}, $31\%$ of the beams radiate, the energy loss averaged over all beams is $1\%$ of the beam energy, and $38\%$ of the events collide below $99.9\%$ of the nominal energy. At a circular collider, the beam parameters are chosen to keep the beamstrahlung emitted at each crossing small, and the energy lost over a turn is restored by the radio-frequency system before the next one. In contrast, the high luminosity of a linear collider relies on extremely strong focusing at the interaction point, which enhances beamstrahlung and leads to a sizeable low-energy tail in the luminosity spectrum~\cite{Boscolo:2023grv,Adolphsen:2013jya}. The upper panel, restricted to the events in which at least one beam radiated, shows the consequence for the parton shower, which builds the \acr{ISR} backwards from the beam energy it is given. At the \acr{FCCee}, the forward radiation is almost the same whether the beams are degraded by beamstrahlung or left at their nominal energy. At the \acr{ILC}, the two treatments separate clearly: with the beams left at their nominal energy, the shower attributes to \acr{ISR} the $10\,\mathrm{GeV}$ that beamstrahlung had in fact carried away before the collision, and radiates on average $7\,\mathrm{GeV}$ more in the forward direction. The fraction of events without any forward photon falls from $41\%$ to $23\%$.

\subsection{NLO corrections}
\label{subsection_lepton_nlo}
\contributors{Stefano Frixione, Marco Zaro}
As in \mgamc{}, lepton collisions with \acr{ISR} effects can be simulated at \acr{NLO} in \mg{}. The user can choose to employ
either the internal, tabulated structure functions at \acr{LL} accuracy, or those
of external tools such as \texttt{eMELA}~\cite{Bertone:2022ktl}, which offer different accuracies and factorisation and renormalisation schemes. Because of the functional form of the lepton densities, and to perform the numerical integration efficiently, \acr{NLO} computations rely on specific phase-space mappings for the subtraction of initial-state singularities. Some of these mappings have been documented in ref.~\cite{Bertone:2022ktl}, but others are new in \mg{}, specifically those applied in the case of an $s$-channel resonance. The latter make it possible to tackle a new class of processes, e.g.\ those related to predictions at the $Z$ pole. The new mappings are discussed first, followed by some phenomenological results.

\paragraph{Initial-state radiation and $s$-channel resonances}
With lepton densities, the real-emission phase space is parametrised at fixed Bjorken $x$'s~\cite{Bertone:2022ktl}, i.e.\ the real emission and all its counterterms have the same centre-of-mass energy $\hat s=x_1x_2s$. This improves the efficiency, given the steep behaviour of the \acr{ISR} densities as $x\to 1$. When the
Born contains an $s$-channel resonance of mass $M$ and width $\Gamma$, as in $e^+e^-\to\mu^+\mu^-$ or $e^+e^-\to\nu\bar\nu$, such a mapping alone is inefficient, because the cross section includes the Breit--Wigner factor
\begin{equation}
    \mathrm{BW}(Q^2) = \frac{1}{(Q^2-M^2)^2+M^2\Gamma^2}\,.
\end{equation}
A mis-cancellation between the resolved real emission and the counterevents then occurs. In the real emission, the hard system carries a virtuality
$Q^2=(1-\xi)\hat s$, whereas the soft and
soft-collinear counterterms, and the soft parts of the integrated collinear ones, are evaluated at $\xi=0$, i.e.\ at $Q^2=\hat s$.
For $\hat s>M^2$
the cancellation is then no longer local inside the subtraction region $\xi<\xi^S_{\rm cut}$. This was a limitation of \mgamc{}, which could not
compute \acr{EW} corrections for lepton collisions in the presence of $s$-channel resonances that can be reached by radiative return.
\mg{} removes this limitation as follows:
\begin{itemize}
\item in the cases at hand, two integration channels are present, one with importance sampling towards $\tau\to1$ and the other towards $\tau\to M^2/s$, where $\tau=x_1x_2$, and in both
    cases the Bjorken $x$'s of the event and the counterevents are kept the same;
\item every $\xi=0$ counterterm is reweighted by $r(\xi)=\mathrm{BW}((1-\xi)\hat s)/\mathrm{BW}(\hat s)$, so that it follows the real emission across the peak, hence preserving the cancellation;
\item the difference that the previous point induces is added back analytically on the same counterevents, via the integrals
    \begin{equation}
     \int_0^\Xi\frac{\mathrm{d}\xi}{\xi}(r-1) = -\frac{1}{a}\,\mathrm{Im}\Big[(\hat s-M^2+ia)\,\log\frac{(1-\Xi)\hat s-c}{\hat s-c}\Big]\,,
    \end{equation}
    and
    \begin{equation}
       \int_0^\Xi \mathrm{d}\xi\,\frac{\log\xi}{\xi}(r-1) = -\frac{1}{a}\,\mathrm{Im}\Big[(\hat s-M^2+ia)\Big(\log \Xi\,\log\frac{(1-\Xi)\hat s-c}{\hat s-c} + \mathrm{Li}_2\frac{
       \Xi \hat s}{\hat s-c}\Big)\Big]\,,
    \end{equation}
    where $\Xi=\min(\xi_{\rm max},\xi^S_{\rm cut})$ is the upper limit beyond which the soft counterterm is not included, $a=M\Gamma$, $c = M^2+ia$ and $\mathrm{Li}_2(z) = -\int_0^z \frac{\log(1-u)}{u}\,\mathrm{d}u$ is the complex dilogarithm.\footnote{Principal branches are understood for both $\log$ and $\mathrm{Li}_2$, i.e.\ $\mathrm{Li}_2$ is analytic in $\mathbb{C}\setminus[1,\infty)$ and the integral runs along the segment from $0$ to $z$. The branch cuts are never reached: since $\Gamma>0$, $z=\Xi\hat s/(\hat s-c)$ has $\mathrm{Im}\,z>0$, and the argument of the logarithm, $((1-\Xi)\hat s-c)/(\hat s-c)=1-z$, has $\mathrm{Im}(1-z)<0$.} Here $\xi_{\rm max}$ is the largest value of $\xi$ allowed by the kinematics, while $\xi^S_{\rm cut}$ is a technical parameter on which physical cross sections must not depend (see the results below). This rearrangement is exact, so the result is unchanged and only the variance is reduced.
\end{itemize}
The procedure is active only when the resonance can be reached by hard initial-state radiation (radiative return). Processes such as on-shell $e^+e^-\to ZH$, hadronic
collisions and final-state radiation are left untouched.

\paragraph{Phenomenological results}
Two \acr{NLO}-accurate predictions illustrate the phenomenological capabilities of the framework: the total cross section for the production of a muon pair, which employs the new mapping for processes featuring resonances, and differential results for Higgs-boson production at the \acr{FCCee}.

\begin{figure}
    \centering
    \includegraphics[width=0.72\textwidth]{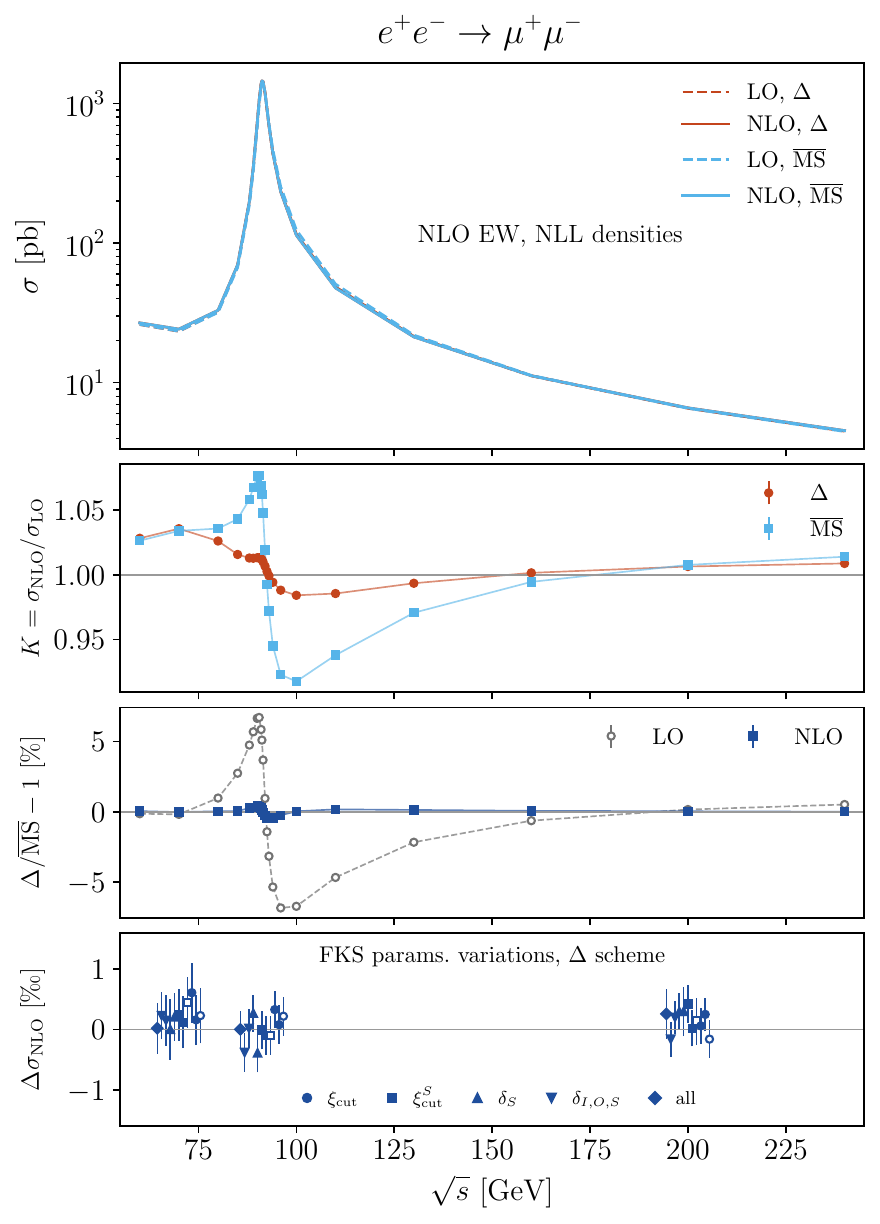}
        \caption{\label{fig_lepton_isr_resonance} $e^+e^-\to\mu^+\mu^-$ at \acr{NLO} \acr{EW} across the $Z$ resonance, with \acr{NLL} lepton densities.
    Upper panel: \acr{LO} and \acr{NLO} cross sections in the $\Delta$ and $\msb$ factorisation schemes. Second panel: $K$-factors. Third panel:
    $\sigma_\Delta/\sigma_{\msb}-1$ at \acr{LO} and \acr{NLO}. Lower panel: relative change of the \acr{NLO} cross section ($\Delta$ scheme) when
    the \acr{FKS} parameters are varied ($\xi_{\rm cut}$, $\xi^S_{\rm cut}$, $\delta_S$, $\delta_I=\delta_O=\delta_S$, or all of them) to $0.3$, $0.1$ or
    $10^{-2}$ (filled symbols) and $10^{-3}$ (open symbols), at $\sqrt s=70$, $91.2$ and $200\,\mathrm{GeV}$; points are slightly displaced
    horizontally for readability.}
\end{figure}

\subparagraph{$e^+ e^- \to \mu^+\mu^-$}
\Cref{fig_lepton_isr_resonance} and \cref{tab_lepton_isr_resonance} show the total cross section for $e^+e^-\to\mu^+\mu^-$ at \acr{NLO} in the \acr{EW} theory as a function of the collider energy $\sqrt s$. The computation is performed using the $\gmu$ renormalisation scheme in the complex-mass scheme, both described in \cref{sub_ew_schemes}. Particle masses are set to $m_W=80.419\,\mathrm{GeV}$, $m_Z=91.188\,\mathrm{GeV}$, $m_H=125\,\mathrm{GeV}$ and $m_t=173.3\,\mathrm{GeV}$, while their widths are
$\Gamma_W=2.09291\,\mathrm{GeV}$, $\Gamma_Z=2.49877\,\mathrm{GeV}$, $\Gamma_H=0.00407468\,\mathrm{GeV}$ and $\Gamma_t=1.37758\,\mathrm{GeV}$.
Predictions are obtained with \acr{NLL} densities of \texttt{eMELA}~\cite{Bertone:2022ktl} in
the $\Delta$ and $\msb$ factorisation schemes, with
the renormalisation and factorisation scales fixed to the collider energy, $\mu_{\rm R}=\muF=\sqrt s$. For simplicity, the photon-initiated channels are set to zero. The only cut is on the final-state leptons: after recombination with photons (if a photon is present in a cone of radius $\Delta R=0.1$ around the muon momentum, the momentum of the photon is added to that of the muon, and the photon is removed from the event), an invariant-mass cut $m_{\mu\mu}>50\,\mathrm{GeV}$ is imposed on the di-muon system.

\begin{table}
    \centering
    \begin{tabular}{rcccc}
    \toprule
    $\sqrt s$ & \multicolumn{2}{c}{$\Delta$ scheme} & \multicolumn{2}{c}{$\msb$ scheme} \\
    \cmidrule(lr){2-3}\cmidrule(lr){4-5}
    $[$GeV$]$ & $\sigma_{\rm LO}$ [pb] & $\sigma_{\rm NLO}$ [pb] & $\sigma_{\rm LO}$ [pb] & $\sigma_{\rm NLO}$ [pb] \\
    \midrule
    70   & 23.341(6)  & 24.172(8)  & 23.384(5)  & 24.177(5)  \\
    90.5 & 1\,043.0(1)  & 1\,056.8(2)  & 977.5(3)   & 1\,052.6(4)  \\
    91.2 & 1\,437.3(2)  & 1\,454.1(3)  & 1\,367.5(3)  & 1\,452.1(4)  \\
    94   & 441.26(6)  & 438.7(1)   & 466.2(2)   & 440.6(2)   \\
    100  & 115.75(2)  & 113.91(3)  & 124.09(2)  & 113.87(3)  \\
    200  & 6.5581(6)  & 6.600(1)   & 6.5476(8)  & 6.598(1)   \\
    240  & 4.4945(4)  & 4.534(1)   & 4.4713(3)  & 4.5336(5)  \\
    \bottomrule
    \end{tabular}
    \caption{\label{tab_lepton_isr_resonance} \acr{LO} and \acr{NLO} cross sections for $e^+e^-\to\mu^+\mu^-$ in the setup of
    \cref{fig_lepton_isr_resonance}, with the \acr{NLL} densities in the $\Delta$ and $\msb$ factorisation schemes. The number
    in parentheses is the statistical uncertainty on the last digit.}
\end{table}

In the $\Delta$ scheme the $K$-factor deviates from unity by $-2\%$ to $+4\%$, while in the $\msb$ one the deviation ranges from $-8\%$ to $+8\%$
and is largest just below and just above the peak. This is due to the $x\to1$ behaviour of the $\msb$ densities,
which at \acr{LO} shifts the cross section by up to $\pm7\%$ with respect to the $\Delta$ scheme. At \acr{NLO} the hard-scattering cross
section compensates for it, and the two schemes agree within $0.45\%$ over the whole range, and within $0.2\%$ outside
$88$--$96\,\mathrm{GeV}$. The lower panel shows that the \acr{NLO} cross section is independent of the subtraction
parameters $\xi_{\rm cut}$, $\xi^S_{\rm cut}$ and $\delta_{I,O,S}$, varied between $0.3$ and $10^{-3}$, at the per mille level.\footnote{The parameter $\delta_S$
defines the angular regions, $1-y<\delta_S$, where the collinear counterterms are subtracted, with $y=\cos \theta$, $\theta$ being the angle between the \acr{FKS} particle and its sister. Similarly, $\xi^S_{\rm cut}$ defines the energy region $\xi < \xi^S_{\rm cut}$ where the soft counterterms are subtracted, with $\xi = 2 E/\sqrt {\hat s}$, where $E$ is the energy of the \acr{FKS} particle. The parameters $\delta_I$ and $\delta_O$ enter the angular distributions of the integrated initial- and final-state collinear counterterms, and $\xi_{\rm cut}$ the energy distributions of both the integrated soft and collinear counterterms. The differences with $\delta_S$ for the former two, and with $\xi^S_{\rm cut}$ for the latter, are compensated analytically. Physical results must be independent of all of them. For details, see ref.~\cite{Frederix:2009yq}.}

\subparagraph{$e^+ e^- \to Z H$}
The second example is Higgs production in association with a $Z$ boson, the dominant production mode of the Higgs boson at the \acr{FCCee}, at a centre-of-mass energy $\sqrt{s}=240\,\mathrm{GeV}$. The decay of the $Z$ boson is included, either into a neutrino pair or into a charged-lepton pair,
i.e.\ the processes $e^+e^- \to H \nu_\ell \bar\nu_\ell$ and
$e^+e^- \to H \ell^+\ell^-$ are considered. In both cases all three lepton flavours, $\ell = e, \mu,\tau$, are included. In the case $\ell \ne e$, only
the $ZH$ associated mode contributes, while when $\ell = e$ one has also the \acr{VBF} mode and its interference with the $ZH$ one.
As for $e^+ e^- \to \mu^+ \mu^-$, results are computed at \acr{LO} and \acr{NLO} in the $\gmu$ scheme within the complex-mass scheme, with the same values of the particle masses and widths.
The lepton densities are again \acr{NLL}-accurate, and the results for these two processes are compared in the $\msb$ and $\Delta$ factorisation schemes. The photon-initiated channels are retained for these processes. They enter only as real emissions, and their contribution to the cross section is at the per mille level.
No cuts are imposed for $e^+e^- \to H \nu_\ell \bar\nu_\ell$, while for $e^+e^- \to H \ell^+\ell^-$ the two same-flavour, opposite-charge leptons
are required to have a minimum transverse momentum, $p_T(\ell)>10\,\mathrm{GeV}$.\footnote{\label{foot_lep_splittings}When photons from the lepton beams are included, real-emission processes such as $\gamma e^+ \to H \mu^+\mu^-e^+$ and $\gamma e^+ \to H e^+e^+e^-$ appear. The former case is unambiguous. In the latter, two of the three electrons/positrons are required to pass the $p_T$ cut (and the other lepton cuts of the \code{run\_card}, if any), regardless of their charge. This is the default behaviour of the code.} Such a cut is imposed on recombined leptons, with the same procedure as outlined before for $e^+e^-\to \mu^+\mu^-$. The renormalisation and factorisation scales are fixed to the collider energy.

\acr{NLO} results for these processes are not new~\cite{Denner:2003yg,Denner:2003yq,Quach:2022rjy}, but they have never been computed with \acr{NLL} lepton densities.

 \begin{figure}
     \includegraphics[width=0.48\textwidth]{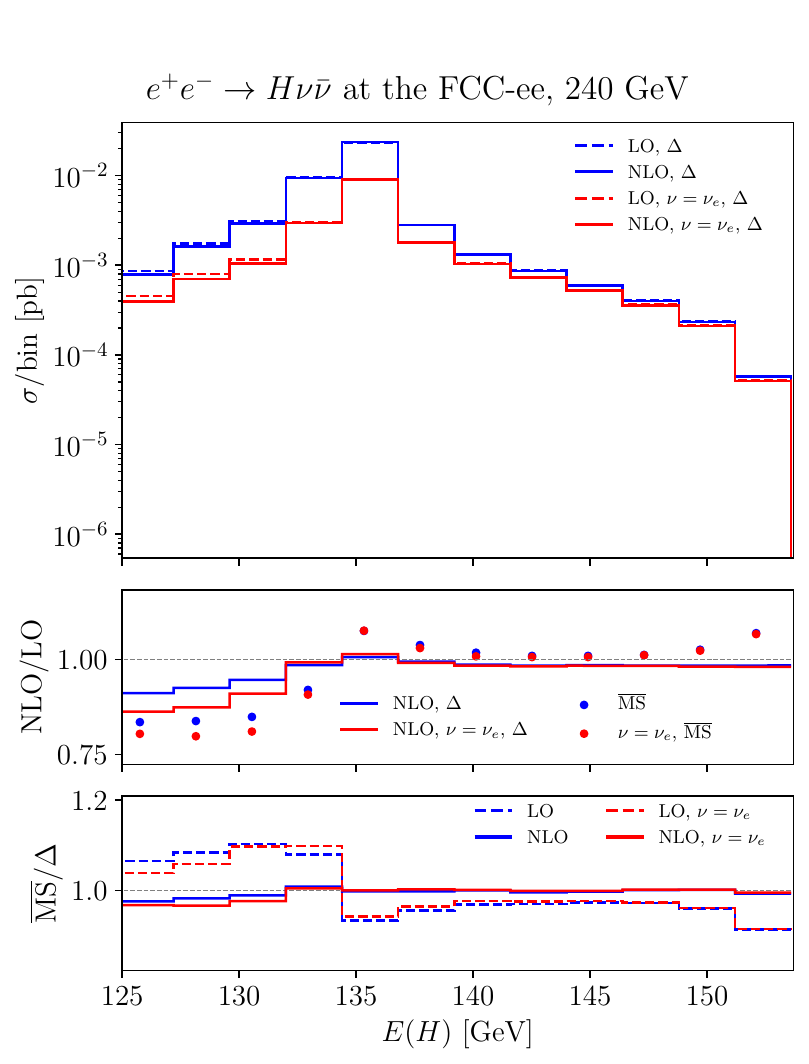}
     \includegraphics[width=0.48\textwidth]{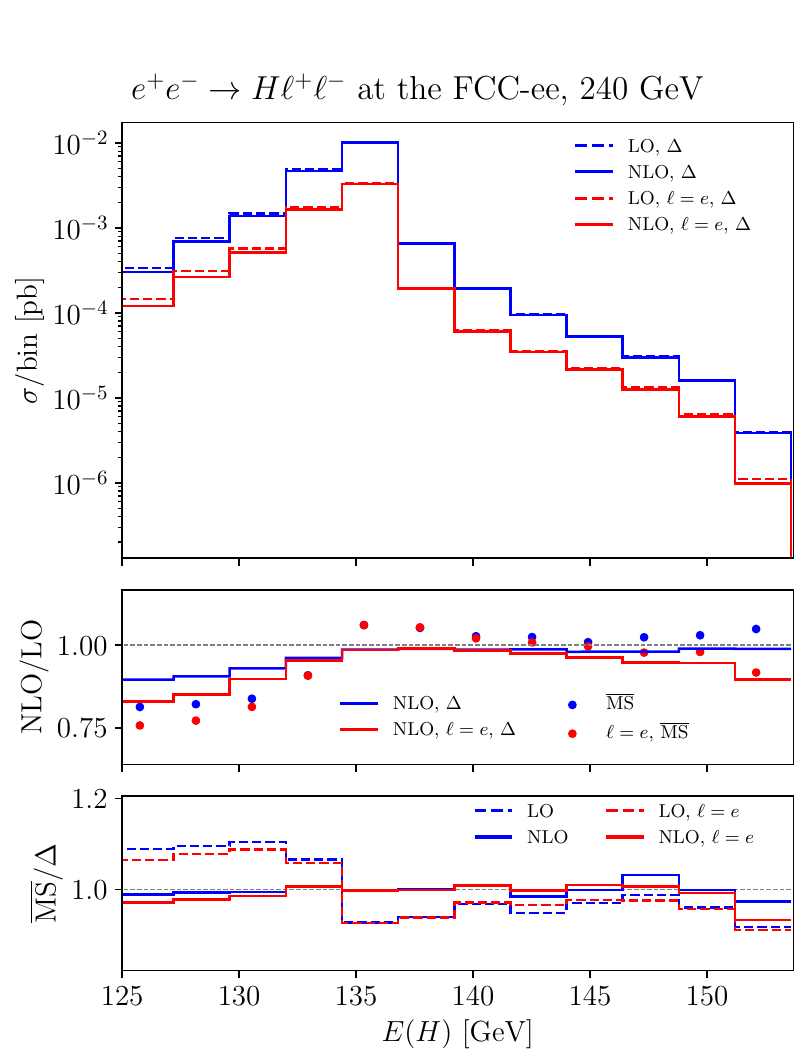}
     \caption{\label{fig_lepton_eh} \acr{NLO} predictions for $e^+e^-\to H \nu_\ell \bar \nu_\ell$ (left) and $e^+e^-\to H \ell^+\ell^-$ (right), for the Higgs-boson energy distribution in the laboratory frame. Upper panel: \acr{LO} (dashed) and \acr{NLO} (solid) predictions in the $\Delta$ scheme, summed over the three lepton flavours (blue) or restricted to $\ell=e$ (red). Middle panel: differential $K$-factors in the $\Delta$ scheme (lines) and in the $\msb$ one (symbols). Lower panel: ratio of the predictions in the two factorisation schemes, at \acr{LO} and at \acr{NLO}.}
 \end{figure}
 \begin{figure}
     \includegraphics[width=0.48\textwidth]{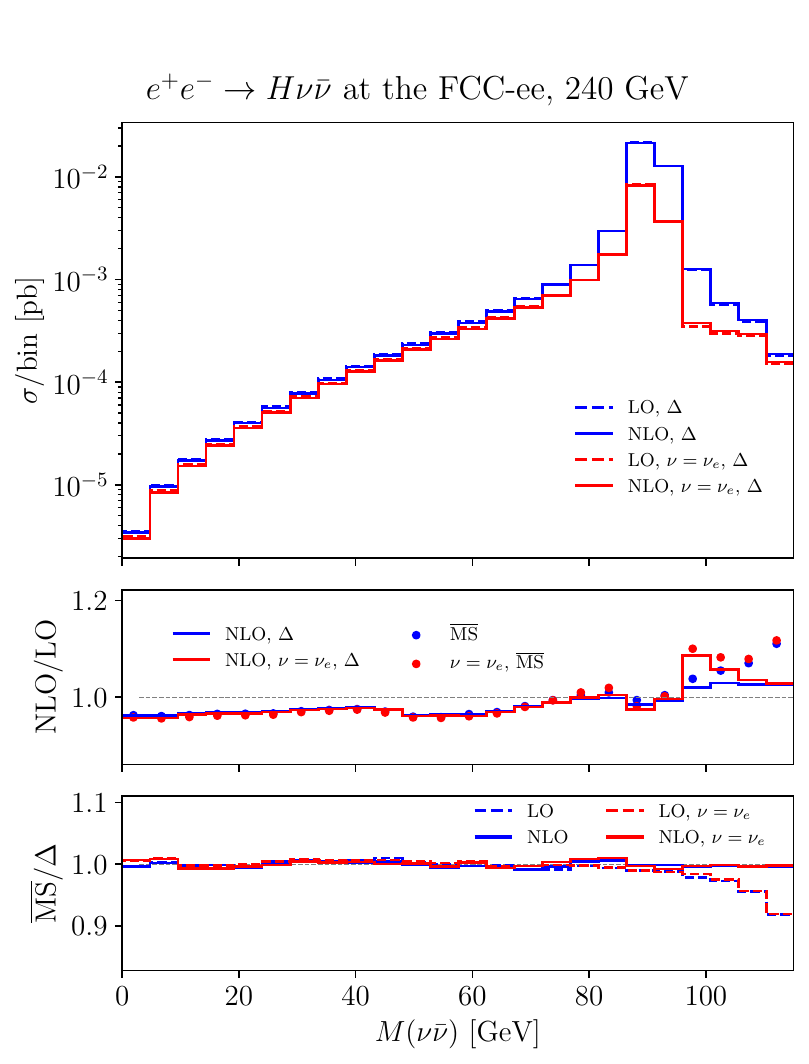}
     \includegraphics[width=0.48\textwidth]{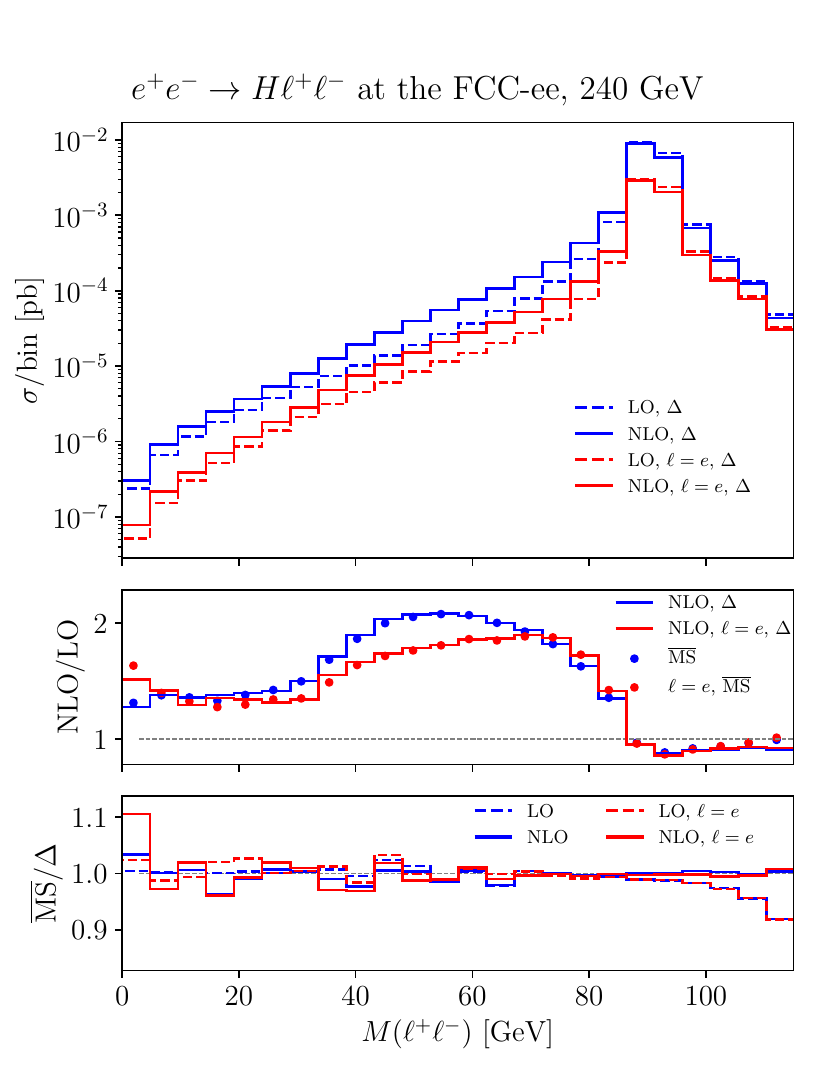}
     \caption{\label{fig_lepton_mz} \acr{NLO} predictions for $e^+e^-\to H \nu_\ell \bar \nu_\ell$ (left) and $e^+e^-\to H \ell^+\ell^-$ (right), for the invariant mass of the neutrino or charged-lepton pair. The panels are those of \cref{fig_lepton_eh}.}
 \end{figure}

\Cref{fig_lepton_eh} shows the energy of the Higgs boson for the two processes, and \cref{fig_lepton_mz}
the invariant mass of the neutrino or charged-lepton pair.\footnote{As discussed in footnote~\ref{foot_lep_splittings}, this observable is ambiguous when three same-flavour leptons are present. In this case, we consider the invariant mass of the two leptons with the largest $p_T$, regardless of their charge, consistently with what is done for the cuts.} Both are given for the sum over the three lepton flavours and for $\ell = e$ alone.\footnote{While this distinction is feasible in the case of $e^+e^-\to H \ell^+\ell^-$,
it should be regarded as purely academic for $e^+e^- \to H \nu_\ell \bar\nu_\ell$.}

The Higgs-energy distribution (\cref{fig_lepton_eh}) shows a pronounced
peak at $135\,\mathrm{GeV}$, precisely the value expected from the $2\to 2$ process $e^+e^- \to ZH$. \acr{ISR}, off-shell
effects and the \acr{VBF}-like configurations populate the rest of the spectrum. In particular, while off-shell effects contribute to both sides,
\acr{ISR} only contributes to the lower part of the spectrum, and \acr{VBF} mostly to the upper part. Strikingly, for $e^+e^- \to H \nu_\ell \bar\nu_\ell$,
in the upper part of the spectrum, the blue and the red curves are very close, while this does not happen for $e^+e^-\to H \ell^+\ell^-$.
This is due to how the couplings between vector bosons and left/right-handed fermions enter the \acr{VBF} matrix elements.
The middle panel shows that the $\Delta$ scheme leads to $K$-factors closer to unity than the $\msb$ one; the lower panel shows that the difference
between the two schemes decreases from \acr{LO} to \acr{NLO}.

\Cref{fig_lepton_mz} shows the invariant mass of the neutrino (or charged-lepton) pair.
In this case, the $Z$ peak is clearly visible, and off-shell effects and \acr{VBF} contributions populate the remaining part of the spectrum, which ends
at about $115\,\mathrm{GeV}$, when the lepton pair and the Higgs boson are produced at rest using all the collider energy.
In the middle panel, the $K$-factor grows large below the $Z$ peak for the case of charged leptons, because of the well-known effects of real photon radiation.
Moreover, a pronounced growth of the $K$-factor, reaching 1.1, is visible for $e^+e^-\to H\nu_\ell\bar\nu_\ell$ between 100 and $115\,\mathrm{GeV}$ in the case of the $\msb$ predictions. This is precisely the
$x\to 1$ region where the pathological effects of the $\msb$ distributions are compensated at \acr{NLO} by the hard-scattering cross section, while
in the $\Delta$ scheme no such compensation is needed. The same effect is also visible in the lower panel.

\subsection{Effective vector-boson approximation}
\label{subsection_eva}
\contributors{Fabio Maltoni, Olivier Mattelaer, Richard Ruiz}
At energies well above the \acr{EW} scale, the collinear emission $f\to f'V$ of a $W$ or $Z$ boson from a beam lepton becomes kinematically favoured, and the weak bosons can be treated as partons of the beam, in analogy to the photons of the \acr{WWA}~\cite{vonWeizsacker:1934nji,Williams:1934ad}. Because of their large mass, the weak-boson densities are not intrinsic but perturbatively generated~\cite{Chen:2016wkt,Han:2020uid}, like the bottom and top content of hadron beams. Unlike for \acr{QCD} densities, no all-orders proof of collinear factorisation exists for weak-boson densities at present~\cite{Ciafaloni:2000rp,Ciafaloni:2005fm,Chiu:2009mg,Manohar:2014vxa}, and the resummed densities~\cite{Han:2020uid,Garosi:2023bvq} assume factorisation as a starting point. The lowest-order densities, obtained from a single collinear emission, are known as the \acr{EVA}~\cite{Dawson:1984gx,Kane:1984bb,Kunszt:1987tk}. They contain the essential ingredients to explore high-energy phenomena qualitatively even though their domain of validity is quite limited. The \acr{EVA} reproduces the full matrix elements only for processes dominated by \acr{VBF} and when the invariant mass of the boson pair is far above the \acr{EW} scale, $2m_V \ll m(V_1V_2)\ll \sqrt{s}$~\cite{Ruiz:2021tdt,Dahlen:2025udl,Bigaran:2025rvb}; even there, the dependence on the factorisation scale ranges from tens of per cent to $\mathcal{O}(100\%)$~\cite{Ruiz:2021tdt,Dahlen:2025udl} and the agreement is subject to observable-dependent tuning~\cite{Frixione:2025wsv,Frixione:2025guf,Dahlen:2025udl}. Closer to threshold the approximation is not reliable, and any agreement with the exact computation must be considered accidental~\cite{Frixione:2025wsv}. Its use should therefore be validated process by process against the full matrix elements.

\mg{} provides built-in densities for on-shell, helicity-polarised $W^\pm$, $Z$ and $\gamma$ emitted from polarised or unpolarised electron and muon beams~\cite{Ruiz:2021tdt,Bigaran:2025rvb},\footnote{The photon density of the \acr{EVA} is based on the \acr{WWA} and neglects the power corrections proportional to the lepton masses that are kept by the improved \acr{WWA}~\cite{Frixione:1993yw}, also available in \mg{}.} with a cutoff applied either to the transverse momentum $q_T$ of the boson, at the \acr{LLA}, or to its virtuality $\sqrt{|q^2|}$, at the \acr{LLA} and beyond. The two choices can differ significantly, which is related to the large scale dependence of the approximation. Since the bosons are taken on shell, the momentum fraction $z=E_V/E_{\rm beam}$, with both energies in the laboratory frame, is restricted by default to $z>m_V/E_{\rm beam}$~\cite{Bigaran:2025rvb}, which avoids oversampling the configurations of $V_1V_2$ scattering where one boson is much softer than the other and overpopulating the large-$|y(V_1V_2)|$ region.

The \acr{EVA} densities in \mg{} are implemented at \acr{LO} and depend explicitly on $\muF$, the upper limit of the phase-space integral over $q_T$ or $\sqrt{|q^2|}$. In the absence of higher-order corrections, $\muF$ should be kept small compared with the energy of the boson, $\muF\ll E_V$, consistently with the collinear approximation.\footnote{This is to be distinguished from the $\muF$ of \acr{DGLAP}-evolved densities, such as the \acr{QCD} \acrpl{PDF}, which is formally a renormalisation scale and should be of the order of the scale of the hard process.} Setting $\muF\sim\sqrt{\hat s}$ in $V_1V_2$ scattering can overestimate the large-$m(V_1V_2)$ tail~\cite{Bigaran:2025rvb,Frixione:2025guf,Dahlen:2025udl}. The \acr{EVA} densities take the helicity as an argument, and the polarised density of each boson is linked directly to the polarised matrix elements when summing or sampling over the spin configurations (\cref{subsection_polarization}). Since \lhapdf{} does not yet support helicity-dependent densities, external polarised densities have to be interfaced case by case~\cite{Ghosh:2026wre}. The \acr{EVA} densities will also be available in \madspace{} from version~1.1 of \mg{}, where the polarised density of each incoming boson will be applied after the matrix element has sampled the helicity of the event. In a development version, this reproduces the \mgamc{} results and makes the event generation about ten times faster. Developments are under way to support off-shell contributions~\cite{Basu:2025zds}, densities for light \acr{BSM} particles~\cite{Asadi:2026kpt} and \acr{EW} parton showers.

%% file: section_tools.tex
\section{Tools and ultra-peripheral collisions}
\label{section_tools}

The physics of a prediction is only part of what a generator has to deliver.
Between the matrix elements of \cref{section_matrix_elements} and the plots of an analysis sit operations that every phenomenological or experimental workflow repeats: varying the inputs of a sample without regenerating it, decaying the resonances, connecting the generator to the showers, the detector simulations and the analysis frameworks, and many others.
\mg{} ships these operations as part of its infrastructure, developed and validated together with the core code, so that they are available for most of the processes and models the generator handles.
Their integration within the generator is what allows a user to go from a Lagrangian to an analysis-ready sample in a single environment.
A run can thus chain the generation of the events with their shower in \pythia{}8~\cite{Bierlich:2022pfr}, a detector simulation with \delphes{}~\cite{deFavereau:2013fsa} and an analysis with \ma{}~\cite{Conte:2012fm} or \rivet{}~\cite{Bierlich:2019rhm}.

The section also covers a collision mode in which the hard scattering is initiated not by the standard constituents of the beams but by the photons they radiate: in ultra-peripheral collisions of protons and ions (\cref{subsection_upc}), the colliding particles pass each other without strong interaction, and the photon fluxes, as well as the forward neutrons that the nuclei can emit, are described for these two-photon processes.

\label{subsection_plugin}
No single design can anticipate every use of a general-purpose generator, and \mg{} therefore exposes its own internal design as an extension point. A plugin is a self-contained directory dropped into the \texttt{PLUGIN} folder, whose \texttt{\_\_init\_\_.py} declares which of the framework's classes it replaces, together with the range of \mg{} versions against which it has been validated. At start-up the framework substitutes these classes for its own, so that the plugin extends or overrides existing behaviour without any modification of the code itself.
The entry points currently exposed are a new command interface, new output formats, a new reweighting module, new cluster backends, a new diagram-filtering algorithm and new tutorials.
They cover needs of rather different weight. A computing centre can provide the submission and monitoring class of a batch system that \mg{} does not support natively. The handling of a process can be customised, by filtering the diagrams or the loop contributions retained in an amplitude, or by supplying custom cuts, scales or analysis code. A new output mode can replace the standard matrix-element code by a different implementation, which is how \cudacpp{}~\cite{Valassi:2021ljk} delivered hardware-accelerated matrix elements before its capabilities were absorbed into \madmatrix{} (\cref{subsection_madmatrix}). Finally, a plugin may define an entirely new user interface, which inherits the whole \mg{} command language and is exposed as a standalone executable. The plugin then becomes a tool in its own right built on \mg{}, as are \maddm{}~\cite{Backovic:2013dpa,Ambrogi:2018jqj,Arina:2021gfn} and \maddump{}~\cite{Buonocore:2018xjk}, currently released as plugins of \mgamc{}.

%% file: sub_reweighting.tex
\subsection{Reweighting module}
\label{subsection_reweighting}
\contributors{Olivier Mattelaer, Zenny Wettersten}

While parton-level hard-scattering event samples are conventionally unweighted, the weights of a generated sample may be adapted to account for different hypotheses via event reweighting. This makes it possible to repurpose an existing sample for a different hard-scattering hypothesis, choice of scales, or choice of \acrpl{PDF}, without repeating the full event generation process. This subsection focuses on the reinterpretation under a different scattering theory. Scale and \acr{PDF} variations of an \acr{LO} sample are automatically computed by \madspace{} during generation (\cref{subsection_madspace}). The \madtrex{} module introduced below also provides them a posteriori with high throughput, for instance for another \acr{PDF} set or for a scan of the scales beyond the seven-point envelope.

\paragraph{Formulation}
For parton-level hard-scattering events generated at \acr{LO}, the weights $w_i$ are given by
\begin{equation}\label{eq_reweighting_weight}
    w_i = f_a(x_1, \muF)\, f_b(x_2, \muF)\; \frac{1}{2\hat s}\, \overline{\lvert\mathcal{M}_{ab\to X}(\muR)\rvert^2}\; \mathrm{d}\Phi_n\, \mathrm{d}x_1\, \mathrm{d}x_2\,,
\end{equation}
that is, the integrand of \cref{eq_matrix_elements_xsec} evaluated at the kinematics of the event, with the notation defined there. Here the phase-space element is the phase-space weight of the event, which includes the Jacobian of the multi-channel mapping used to generate it.

A modification of any one of the factors in \cref{eq_reweighting_weight} that preserves the event kinematics does not affect the other factors. Event samples can therefore be repurposed for alternative \acr{PDF} sets or hard-scattering theories solely through the re-evaluation of the relevant factor. For an alternative scattering amplitude $\mathcal{M}'$, provided e.g.\ by an alternative physics model, the resulting event weight can immediately be calculated as
\begin{equation}\label{eq_reweighting_factorised}
    w'_i = \frac{w'_i}{w_i} \;w_i = \frac{\overline{\lvert\mathcal{M}'_{ab\to X}(\muR)\rvert^2}}{\overline{\lvert\mathcal{M}_{ab\to X}(\muR)\rvert^2}} \; w_i\,,
\end{equation}
and similarly for \acr{PDF} reweighting. The cross section of the reweighted sample is obtained by summing the new weights, exactly as for the original generated sample.

The new weights are computed on the same set of events, and therefore the original and reweighted predictions are strongly correlated. Any uncertainty on differences or ratios between them must account for this event-by-event correlation. The statistical uncertainty on the reweighted sample also degrades as the two hypotheses move apart: the spread of the ratio $w'_i/w_i$ across the sample controls the effective number of events that survive the reweighting. A sample that is perfectly adequate for the original hypothesis may be statistically useless for a distant one due to a low Kish factor, \cref{eq_lo_intro_kish}.

In addition, the reweighting procedure is valid only as long as the new hypothesis populates no region of phase space that the original one left empty. Wherever $w_i$ vanishes, the ratio in \cref{eq_reweighting_factorised} is ill-defined, and no amount of reweighting can create events where none were generated. A hypothesis that opens up such a region is therefore not reachable from the existing sample, and a new sample has to be generated.\footnote{``Hypothesis'' here does not necessarily mean a particular \acr{QFT} model, but any function used to evaluate the event weight. As long as the condition above is satisfied, a sample can for instance be reweighted from \acr{LC} to full colour (as in \amplicol{}) or from lower to higher numerical precision.}

\paragraph{\acr{LO} reweighting}
The use case considered here is the reinterpretation of a sample under a different hard-scattering hypothesis, i.e.\ a different model or a different point in the parameter space of the same model. This procedure is commonly referred to as matrix-element reweighting, and is called parameter reweighting below. Two implementations of this method coexist in \mg{}:
the implementation inherited from \mgamc{}~\cite{Mattelaer:2016gcx}, referred to as the ``classic'' module, and \madtrex{}, a new implementation targeting high performance, which is therefore the recommended one for \acr{LO} samples.

\begin{figure}[htbp]
    \centering
    \begin{subfigure}{0.49\textwidth}
        \centering
        \includegraphics[width=\textwidth]{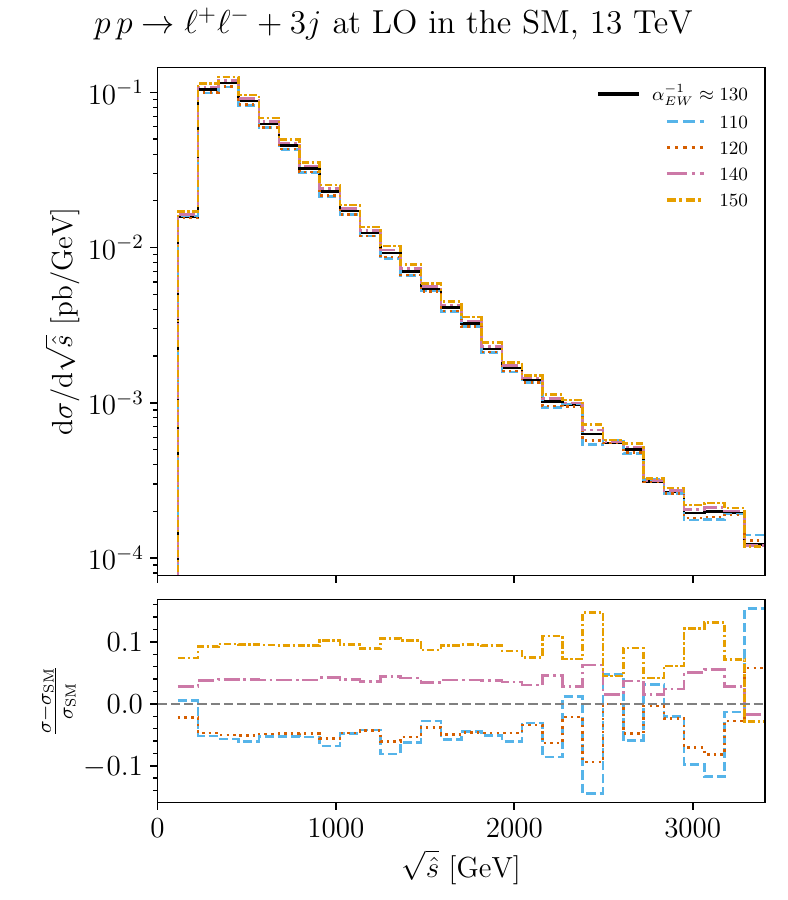}
        \caption{Partonic centre-of-mass energy.}
        \label{fig_reweighting_aEW}
    \end{subfigure}
    \hfill
    \begin{subfigure}{0.49\textwidth}
        \centering
        \includegraphics[width=\textwidth]{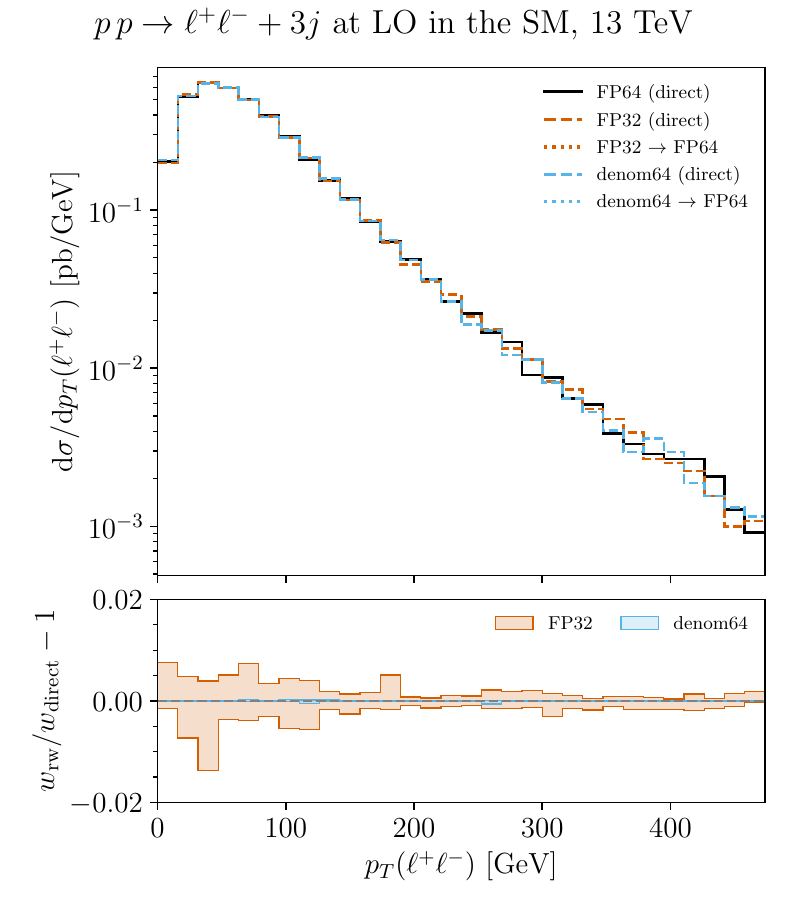}
        \caption{Transverse momentum of the lepton pair.}
        \label{fig_reweighting_FPTYPE}
    \end{subfigure}
    \caption{Examples of distributions obtained with \madtrex{} for the \acr{LO} \acr{SM} process $pp\to \ell^+\ell^- + 3j$ at $13\,\mathrm{TeV}$ from an unweighted sample of $100\,000$ events, generated with the CT18NLO parton densities~\cite{Hou:2019efy}, $\muR=\muF=\HT/2$, $p_T>20\,\mathrm{GeV}$ and $|\eta|<5$ for the jets, $p_T>10\,\mathrm{GeV}$ and $|\eta|<2.5$ for the leptons, $\Delta R>0.4$ between any two of them, and $m_{\ell^+\ell^-}>50\,\mathrm{GeV}$. \Cref{fig_reweighting_aEW} illustrates a parameter-space study, the variation of $\alpha_{\rm EW}$ in the \acr{SM}, for five values of $\alpha_{\rm EW}^{-1}$ between 110 and 150, with $G_\mu$ and $m_Z$ held fixed. In \cref{fig_reweighting_FPTYPE}, samples with identical configurations have been generated in the three precision modes of \madmatrix{} (\cref{subsubsection_madmatrix_validation}), and those not generated in double precision (\texttt{all64}, FP64 in the legend) have been reweighted to it. The lower panel shows the maximum and minimum variation of the weights per bin for the single-precision mode (\texttt{all32}, FP32) and the mixed-precision mode (\texttt{denom64}).}
    \label{fig_reweighting_parameter}
\end{figure}

\madtrex{} provides reweighting functionality through the \tearex{} library~\cite{Roiser:2025bsk}, like the plugin of the same name that preceded it. In line with \madspace{}, it provides process-agnostic reweighting routines: scattering amplitude libraries generated with \madmatrix{} are loaded and accessed through the \umami{} interface~\cite{Heimel:2026hgp}, before being passed into a \tearex{} reweighting object alongside relevant metadata to parse and sort event samples. Run-time library calls generalise the type of function \madtrex{} may use, beyond a mere change of physics parameters: \madmatrix{} libraries can be compiled for different \acr{FP} types, and reweighting between them is equally possible (the only caveat being that the libraries have to be compiled for each \acr{FP} type independently). Two examples of typical use cases are provided in \cref{fig_reweighting_parameter}, where the effects of varying the \acr{EW} coupling constant or the \acr{FP} type are studied. The latter illustrates that a sample reweighted from lower to higher precision is statistically identical to the original lower-precision sample. Significant weight fluctuations in a lower-precision sample reweighted to higher precision instead suggest numerical instability in the scattering amplitude evaluation, which may affect the physics interpretation of the sample. Reweighting the unweighted sample to higher precision and comparing the number of identical significant digits is therefore the basis for the optional precision validation of the lower-precision modes of \madmatrix{}. In \cref{fig_reweighting_FPTYPE}, the weights of the single-precision mode deviate from the double-precision ones at the per cent level, while the deviations of the mixed-precision mode are imperceptible.

Excluding any hardware acceleration, \madtrex{} is roughly 5 times faster than the classic module for the simplest processes, and the speed-up reaches asymptotically about a factor 10 for numerically complex ones, e.g.\ many-gluon amplitudes, reweighted to many parameter-space points. These speed-ups are measured on a consumer-grade \acr{CPU} (an AMD Ryzen~7 PRO 8840U) across various tree-level \acr{SM} and \acr{BSM} processes. In addition to this native speed-up, \tearex{} provides simple multi-threading and \madmatrix{} provides vectorisation and \acr{GPU} offloading. \madtrex{} takes advantage of both automatically, compiling the amplitude libraries against the fastest available backend and splitting the sample across the \acr{CPU} cores set in the \mg{} configuration. For the scale and \acr{PDF} reweighting, the throughput on a consumer-grade \acr{CPU} is of the order of four million weights (events $\times$ variations) per second on one core, while loading and interpolating a \acr{PDF} set takes roughly $20\,\mathrm{ms}$, the run time being linear in the number of events and in the number of \acr{PDF} sets: a sample of $100\,000$ events can be reweighted to the seven-point envelope for 100 different \acr{PDF} sets in approximately $18\,\mathrm{s}$ on a laptop.

An often overlooked point in reweighting is the treatment of helicities~\cite{Belvedere:2024nzh}. During generation, amplitudes are summed over external particle helicities, but the resulting events carry a definite helicity assignment (selected a posteriori with probabilities proportional to the relative weight of each helicity configuration). The ratio in \cref{eq_reweighting_factorised} can accordingly be built either from the helicity-summed scattering amplitudes or from the amplitudes evaluated only for the recorded helicity. Both are unbiased for inclusive observables, but they are not equivalent. The summed ratio is exact and adds no fluctuation to the weights, but leaves the recorded helicities distributed according to the original hypothesis. The per-helicity ratio reproduces the helicity distribution of the new hypothesis at the price of likely larger weight fluctuations, and it is unbiased only if the new hypothesis populates no helicity configuration that vanishes in the original one. The distinction matters whenever the helicity information is used downstream, for instance by \texttt{TAUOLA}~\cite{Davidson:2010rw} or by a \acr{PS} retaining spin correlations~\cite{Bellm:2015jjp,Bellm:2025pcw}. In both modules, helicity-specific reweighting is done by default.

\paragraph{\acr{NLO} reweighting}

\begin{figure}[htbp]
    \centering
    \begin{subfigure}{0.49\textwidth}
        \centering
        \includegraphics[width=\textwidth]{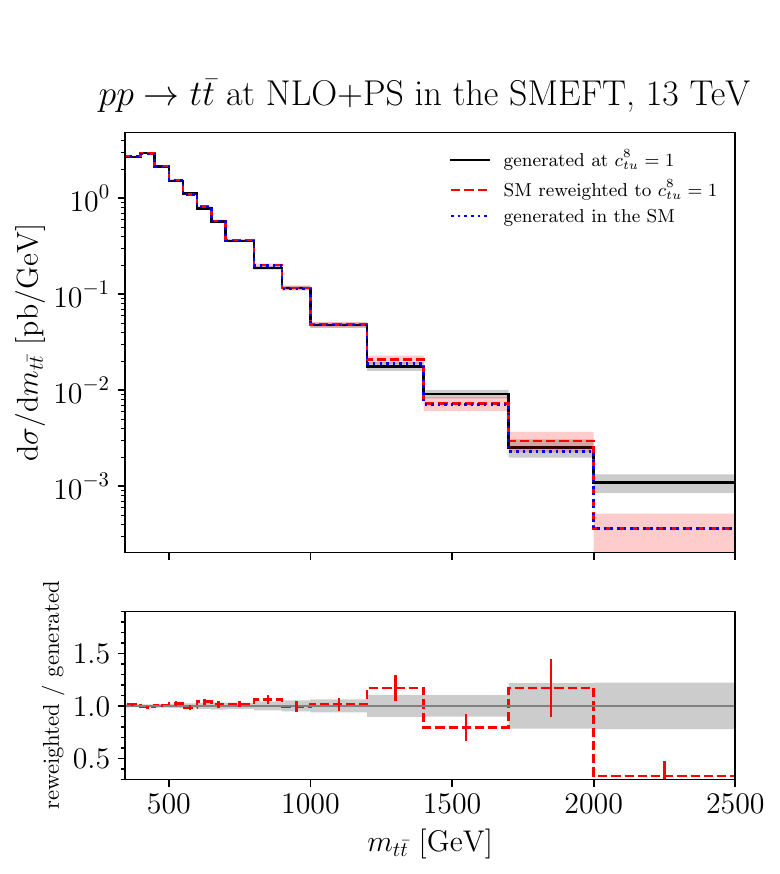}
        \caption{Invariant mass of the top pair.}
        \label{fig_reweighting_nlo_mtt}
    \end{subfigure}
    \hfill
    \begin{subfigure}{0.49\textwidth}
        \centering
        \includegraphics[width=\textwidth]{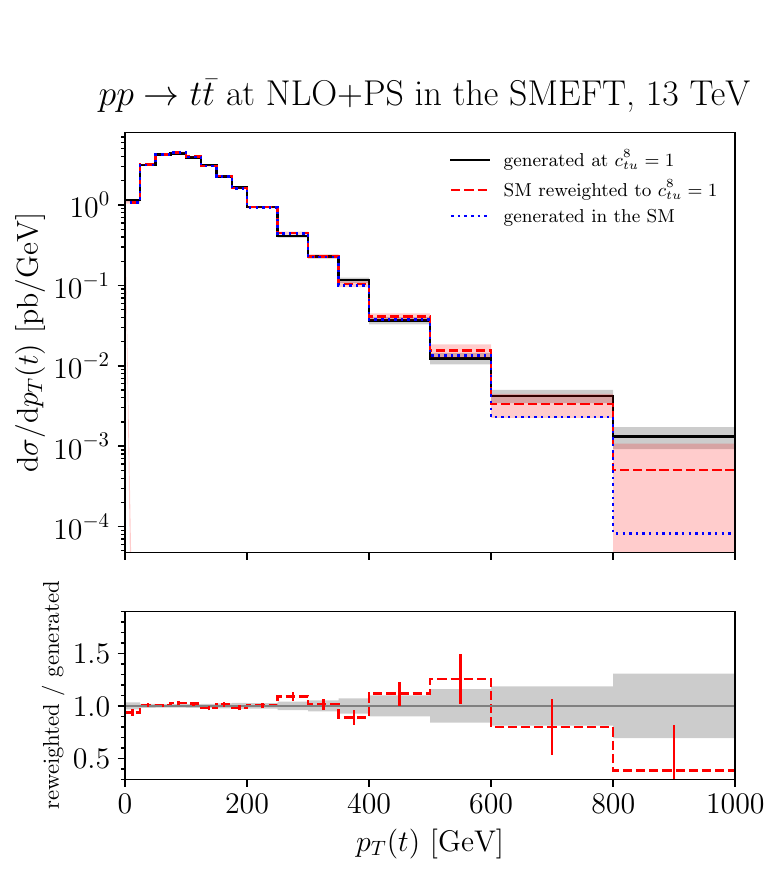}
        \caption{Transverse momentum of the top quark.}
        \label{fig_reweighting_nlo_pttop}
    \end{subfigure}
    \caption{Validation of the \acr{NLO} reweighting on $pp\to t\bar t$ at \acr{NLO} in \acr{QCD} in the \acr{SMEFT} (\texttt{SMEFT@NLO}, $\Lambda=1\,\mathrm{TeV}$), at $13\,\mathrm{TeV}$, after the \pythia{}8 \acr{PS} (final-state top quarks, without hadronisation): a sample generated at $c_{tu}^{8}=1$ (black), and a sample generated in the \acr{SM} (blue) and reweighted at \acr{NLO} to $c_{tu}^{8}=1$ (red), each of $80\,000$ events. The bands and the error bars give the statistical uncertainties. The lower panels show the ratio of the reweighted sample to the one generated at $c_{tu}^{8}=1$, with the statistical uncertainty of the latter as a grey band and of the former as error bars.}
    \label{fig_reweighting_nlo}
\end{figure}

At \acr{NLO}, an event is no longer in one-to-one correspondence with a single matrix element: the weight of an \mcatnlo{} event is the sum of the contributions of \cref{eq_nlo_intro_H,eq_nlo_intro_S} (Born, virtual, integrated counterterms, real emission, and \acr{FKS} and \acr{MC} counterterms), each evaluated at its own kinematic configuration, i.e.\ the event or one of its counterevents.
 \mg{} writes this decomposition into the event file -- for each contribution, the coefficients of its weight that do not depend on the hard process and the momenta of its configuration -- and rescales each contribution with the ratio of the matrix element it is proportional to.
 In \mg{}, two of these ratios differ from those used in \mgamc{}~\cite{Mattelaer:2016gcx}.

The first concerns the soft counterterms -- eikonal sums of the colour-linked Borns $\mathcal{B}_{kl}$ of \cref{eq_nlo_intro_born_blocks}. In ref.~\cite{Mattelaer:2016gcx} they were rescaled with the ratio of the Borns, which assumes that the two hypotheses give the same relative weights to the colour flows. This no longer holds as soon as the new amplitudes have a colour structure different from the original ones, e.g.\ for a colour-singlet four-fermion operator, whose interference with the \acr{QCD} amplitude vanishes at the Born level but not in the colour-linked Borns. The Born ratio then spoils, event by event, the cancellation between $R$ and its counterterms, leaves weights of either sign several orders of magnitude larger than the event weight, and breaks the \acr{NLO} accuracy.
In \mg{}, the soft counterterms are instead rescaled with the ratio of the soft counterterms themselves, computed from the colour-linked Borns of the new hypothesis.
In addition, the weights of the different squared coupling orders of a contribution are written separately, each proportional to the corresponding piece of its matrix element, so that the ratio of the summed matrix elements is exact.

The second concerns the virtual, evaluated with the virt-trick of \cref{eq_virt_trick_trick}. The sample carries the surrogate $\mathcal{V}_{\rm surr}$ at every phase-space point and the residual $(\mathcal{V}-\mathcal{V}_{\rm surr})/r$, with $r$ the fraction of the points at which the loop is evaluated, on the separate virt events. Only the sum of the two has the expectation value $\mathcal{V}$.
Ref.~\cite{Mattelaer:2016gcx} rescaled the Born, the surrogate and the residual together with $(\mathcal{B}'+\mathcal{V}')/(\mathcal{B}+\mathcal{V})$. This is exact in expectation, but $\mathcal{B}+\mathcal{V}$ is not positive definite -- for $t\bar t$ production, $\mathcal{V}$ is close to $-\mathcal{B}$ over large regions of the phase space -- and the ratio produces large weights wherever this denominator nearly vanishes.
The two virt-trick terms are now left unchanged, and the change of the virtual is added to the Born of the same phase-space point,
\begin{equation}
  w'_B = w_B\, \frac{\mathcal{B}' + \mathcal{V}' - \mathcal{V}}{\mathcal{B}}\,,
  \label{eq_reweighting_nlo_virtual}
\end{equation}
whose expectation value, together with the unchanged virt-trick terms, is $\mathcal{B}'+\mathcal{V}'$, with only the Born, a full squared matrix element, in the denominator.

\Cref{fig_reweighting_nlo} validates the procedure on $pp\to t\bar t$ at \acr{NLO} in \acr{QCD} in the \acr{SMEFT}, with the \texttt{SMEFT@NLO} model~\cite{Degrande:2020evl}: an \mcatnlo{} sample generated in the \acr{SM} is reweighted to the colour-octet four-fermion operator $c_{tu}^{8}=1$ (with $\Lambda=1\,\mathrm{TeV}$) and compared with a sample generated directly at $c_{tu}^{8}=1$.
Both samples use the \nnpdf{}3.0 \acr{NLO} parton densities~\cite{NNPDF:2014otw} and $\muR=\muF=\HT/2$, and the Wilson coefficient is defined at the fixed scale of $173\,\mathrm{GeV}$.
This process exercises the separation of the coupling orders and the treatment of the virtual: the Born and the virtual each mix three orders in the new-physics coupling. The octet operator has the colour structure of the \acr{QCD} amplitude, so that the rescaling of the soft counterterms is not tested here.
The operator raises the cross section by $0.7\%$, and the high-energy tails, where it grows with the energy, by up to a few tens of per cent.
Here, the comparison is made after parton showering with \pythia{}8 in both samples, the reweighted weight being carried through the shower with the other event weights.
The reweighted sample reproduces the direct one within the statistical uncertainties both for the cross section, $692.7\pm4.7\,\mathrm{pb}$ from the reweighted events against $692.3\pm0.9\,\mathrm{pb}$ from the integration of the direct sample, and for the shapes, with a $\chi^2$ of $13$ for the $15$ bins of $m_{t\bar t}$, of which $6$ from the last bin, and of $12$ for the $16$ bins of $p_T(t)$.
There is one significant deviation in the last bin of $m_{t\bar t}$, which comes from the absence of $q\bar q$-initiated events there in the \acr{SM} sample.
The $c_{tu}^{8}$ operator does not contribute to the $gg$ channel: it enters the $q\bar q$ channel, which it enhances by roughly an order of magnitude above $2\,\mathrm{TeV}$, to $40\%$ of the cross section, and the $qg$ one at \acr{NLO}.
In the \acr{SM}, the $q\bar q$ channel is small in this region, and the $37$ events of the \acr{SM} sample in that bin are all $gg$-initiated: the few $q\bar q$ events that would carry these large reweighting factors have not been generated.
The reweighted cross section of the bin then reduces to its $gg$ part, and its statistical uncertainty, estimated from the events present, misses the variance of the absent ones.
While the region is not empty, it is under-populated in the original sample. This is exactly the statistical limitation discussed at the beginning of this subsection: a reweighted sample is only as reliable as its population of the regions where the reweighting factors are large.

\paragraph{Outlook}
\mg{} supports event reweighting of generic event samples in both \acrpl{PDF} and scattering hypotheses, the latter at both \acr{LO} and \acr{NLO}. From the user perspective, all types of reweighting are supported through the same reweighting card, which has seen no significant changes, and the choice of module is handled by the backend interpreter, or selected explicitly.

For parameter reweighting, \madtrex{} natively supports only amplitude libraries generated with \madmatrix{}. Lifting this restriction requires little work on the amplitude side, as \madtrex{} already calls amplitudes through the generic \umami{} interface. It would, however, require a standardised format for passing process metadata, as the internal \madmatrix{} one is unlikely to work generally. Extending \madtrex{} beyond \acr{LO}, so that it also covers the \acr{NLO} case currently handled by the classic module, is a further natural development. It remains to be decided whether such work should start from the existing structure in the classic module, or whether it should focus on the application of \madmatrix{} code in an \acr{NLO} context.

%% file: sub_madstr.tex
\subsection{MadSTR}
\label{subsection_madstr}
\contributors{Marco Zaro}

The calculation of higher-order \acr{QCD} (\acr{EW}) corrections for processes with coloured (charged) final-state unstable particles requires
the decay width of these particles to be set to zero, in order to preserve gauge invariance and to ensure the cancellation of \acr{IR} singularities.
This procedure is not problematic unless the same particle appears also in a resonant propagator in the matrix element. The chief example in the \acr{SM},
and the guiding example in what follows,
is the production of a single top quark in association with a $W$ boson in a scheme with a massless bottom quark, which overlaps with top-pair production
at \acr{NLO}. Indeed, at \acr{LO} the process proceeds via the partonic scattering $ b g \to t W^-$; real-emission corrections involve the
partonic processes $b\bar b \to t W^- \bar b$ and $g g \to t W^- \bar b$, which include contributions that can be ascribed to $t\bar t$ production
with the subsequent decay $\bar t \to W^- \bar b$. In models with a richer spectrum of particles, such as supersymmetric extensions of the \acr{SM},
situations of this kind are ubiquitous. In the case at hand, the resonant $t\bar t$ contributions are troublesome for two reasons. Conceptually, they belong to a different process from the non-resonant one entering at \acr{LO}. In practice, their rate is much larger than the \acr{LO} one,
leading to very large \acr{NLO} corrections, which the real emission moreover describes only at \acr{LO} accuracy. This
is the well-known issue of resonance overlap at \acr{NLO}. Strictly speaking, the only consistent
way to perform this kind of computation is to consider only stable particles in the final state, and to simulate simultaneously $t\bar t$ and $tW^-$ production,
essentially treating them as the same process in two different phase-space regions.
To this aim, one must compute e.g.\ $pp \to e^- \mu^+ \nu \bar \nu b \bar b$ with a massive bottom quark in the complex-mass scheme at \acr{NLO}(+\acr{PS}),
a computation which is now possible~\cite{Frederix:2013gra,Cascioli:2013wga,Jezo:2016ujg} but computationally very demanding.\footnote{Very recently, the process $pp \to e^- \mu^+ \nu \bar \nu b \bar b H $ has also been computed at \acr{NLO}+\acr{PS} accuracy, with massive $b$ quarks, see ref.~\cite{Hurley:2026aby}.} Furthermore, because of the large final-state multiplicity,
the inclusion of beyond-\acr{NLO} corrections is not possible with current techniques.

A different approach, less rigorous from first principles but allowing a separate and more systematic improvement
of the non-resonant and of the resonant process, is to remove the resonant production from the \acr{NLO} corrections of the non-resonant process.
Different techniques have been developed for this purpose. Those suitable for fully differential computations fall under two broad classes,
the so-called \acr{DR} and \acr{DS}.
\begin{itemize}
    \item \acr{DR} techniques are conceptually the simplest, and they entail setting to zero diagrams which can be ascribed to the resonant process,
        either at the amplitude level (this removes both the squared-resonant contribution and the resonant/non-resonant interference)
        or at the squared-amplitude level (only the squared-resonant contribution is removed). The two options are usually referred to as DR1 and DR2, respectively.
        Let
        \begin{equation}
            \mathcal M = \mathcal M_{\rm res} + \mathcal M_{\rm non res}
        \end{equation}
        be the amplitude for the real-emission process at hand, some of whose diagrams contain the propagator of a resonance $A$ decaying as $A\to BC$.
        These and only these diagrams contribute to $\mathcal M_{\rm res}$, while the rest define $\mathcal M_{\rm non res}$. Then
        \begin{equation}
        |\mathcal M |^2_{\rm DR1} \equiv |\mathcal M_{\rm non res}|^2\,,
        \end{equation}
        and
        \begin{equation}
            |\mathcal M |^2_{\rm DR2} \equiv |\mathcal M_{\rm non res}|^2 + 2\Re\left(\mathcal M_{\rm res}\mathcal M^*_{\rm non res}\right)\,.
        \end{equation}
        Since the definition of $|\mathcal M |^2_{\rm DR2}$ still involves resonant contributions only through their
        interference with the non-resonant one, the cross section has a finite limit for $\Gamma_A\to 0$, and is insensitive to the small value of $\Gamma_A$ kept in $\mathcal M_{\rm res}$ for numerical stability.

        Since these procedures remove some diagrams from the amplitude, they can violate gauge invariance or unitarity when
        the invariant mass of the decay products grows large, $m(BC) \gg m_A$. Two remedies exist. The first, applied recently to three-top production~\cite{Durieux:2026kus}, stays within \acr{DR}: the removal of $|\mathcal M_{\rm res}|^2$ is restricted to a window $|m(BC) - m_A| < \Delta$ around the resonance, outside of which the full matrix element is kept,
        \begin{equation}
            |\mathcal M |^2_{\rm DR_W^\Delta} \equiv |\mathcal M_{\rm non res}|^2 + 2\Re\left(\mathcal M_{\rm res}\mathcal M^*_{\rm non res}\right)
                                            +|\mathcal M_{\rm res}|^2 \Theta(|m(BC) - m_A| - \Delta)\,.
        \end{equation}
        We refer to this scheme as DR$_W^\Delta$. Ref.~\cite{Durieux:2026kus} also argues that it makes the combination with predictions for the resonant process
        more straightforward. The second remedy is the \acr{DS} class.

    \item \acr{DS} techniques build a ``counterterm-like'' contribution
        which involves only amplitudes evaluated in the strict limit $m(BC) = m_A$, so that no diagram is dropped.
        In this case,
        \begin{equation}
            |\mathcal M |^2_{\rm DS} \equiv |\mathcal M|^2 - |\mathcal M_{\rm OS}|^2\,,
        \end{equation}
        with
        \begin{equation}
            |\mathcal M_{\rm OS} (p)|^2 = f(p, p_{\rm OS}) |\mathcal M_{\rm res}(p_{\rm OS})|^2\,.
            \label{eq_madstr_DS}
        \end{equation}
        The meaning of \cref{eq_madstr_DS} is the following. Given a phase-space point (i.e.\ a set of four-momenta) $p$, one builds, through a suitable
        reshuffling procedure, another set of momenta $p_{\rm OS}$ which satisfy $ (p_{\rm OS} (B) + p_{\rm OS} (C))^2 = m_A^2$. The only condition
        on the reshuffling procedure is that it must be continuous when  $(p(B) + p (C))^2 \equiv p_{BC}^2 \to m_A^2$. The factor $f (p, p_{\rm OS})$ is also arbitrary, provided
        that, in the same limit, $f (p, p_{\rm OS})\to 1$. A natural choice, which makes $|\mathcal M_{\rm OS} (p)|^2$ mimic the resonant shape, is a Breit--Wigner profile,
        \begin{equation}
            f(p, p_{\rm OS})= \Phi(p, p_{\rm OS})\frac{m_A^2 \Gamma_A^2}{(p_{BC}^2 - m_A^2)^2 + m_A^2 \Gamma_A^2}\,.
        \end{equation}
        As in the case of DR2, the subtracted cross section has a finite limit for $\Gamma_A\to 0$.
        The momentum mapping from $p$ to $p_{\rm OS}$ is not unique, and several choices can be made depending on the quantities that one wants to preserve. In the case of a mapping
        which affects initial-state particles, the factor $\Phi$ can compensate for the change in luminosity and/or flux.
\end{itemize}
These techniques have been employed for two decades in the case of $tW$ associated production~\cite{Frixione:2008yi, White:2009yt, Re:2010bp},
$tWH$~\cite{Demartin:2016axk}, the pair production of supersymmetric particles~\cite{Hollik:2012rc, Frixione:2019fxg},
and more recently for three-top production~\cite{Durieux:2026kus}.
 All these techniques, which provide a Simplified Treatment of Resonances, are included in the \madstr{} plugin, which is also capable of dealing with a mixed-coupling
 expansion. More details on this tool, including the possible options for \acr{DS}, can be found in ref.~\cite{Frixione:2019fxg}.

 Turning to phenomenological results, we show the application of \acr{DR} techniques in the case of $tW$ and $tWH$ production, providing, for the first time,
 complete-\acr{NLO} predictions for these processes. One-loop \acr{EW} corrections to $bg\to tW$ are known from refs.~\cite{Beccaria:2006dt,Beccaria:2007tc}. For simplicity, we do not consider \acr{DS} techniques. Using the notation introduced in \cref{sub_ew_cnlo}, the two processes
 have a similar structure, with two \acr{LO} coupling combinations: $\alpha_s \alpha$ at \acr{LO}$_1$ and $\alpha^2$ at \acr{LO}$_2$ for $tW$, $\alpha_s \alpha^2$ at \acr{LO}$_1$ and $\alpha^3$ at \acr{LO}$_2$ for $tWH$.
 At \acr{NLO}, three combinations arise: $\alpha_s^2 \alpha$ ($\alpha_s^2 \alpha^2$) at \acr{NLO}$_1$, $\alpha_s \alpha^2$ ($\alpha_s \alpha^3$) at \acr{NLO}$_2$, and $\alpha^3$ ($\alpha^4$) at \acr{NLO}$_3$ for $tW$ ($tWH$).

 Results are produced for the \acr{LHC} at a centre-of-mass energy of $13\,\mathrm{TeV}$.
 The \nnpdf{}3.1 \acr{PDF} set with \acr{NNLO} \acr{QCD} evolution and with initial-state photons \emph{\`a la} LUXqed~\cite{Manohar:2016nzj,Manohar:2017eqh} is employed~\cite{NNPDF:2017mvq,Bertone:2017bme}, and the renormalisation and factorisation scales are set to $\muR=\muF=\HT/4$.
 The computation employs the \texttt{loop\_qcd\_qed\_sm\_Gmu} model, where the \acr{EW} renormalisation is performed in the $G_\mu$ scheme (\cref{sub_ew_schemes}), with $G_\mu=1.16639\times10^{-5}\,\mathrm{GeV}^{-2}$.
 The values of the particle masses, in GeV, are $m_W = 80.419$, $m_Z = 91.188$, $m_H = 125$ and $m_t = 173.3$; the top width, which acts as a regulator only, is set to the \acr{SM} value $\Gamma_t= 1.37758\,\mathrm{GeV}$. In the case of DR$_W^\Delta$, the window is $\Delta=40\,\mathrm{GeV}$, as in ref.~\cite{Durieux:2026kus}.

\begin{figure}
     \includegraphics[width=0.48\textwidth]{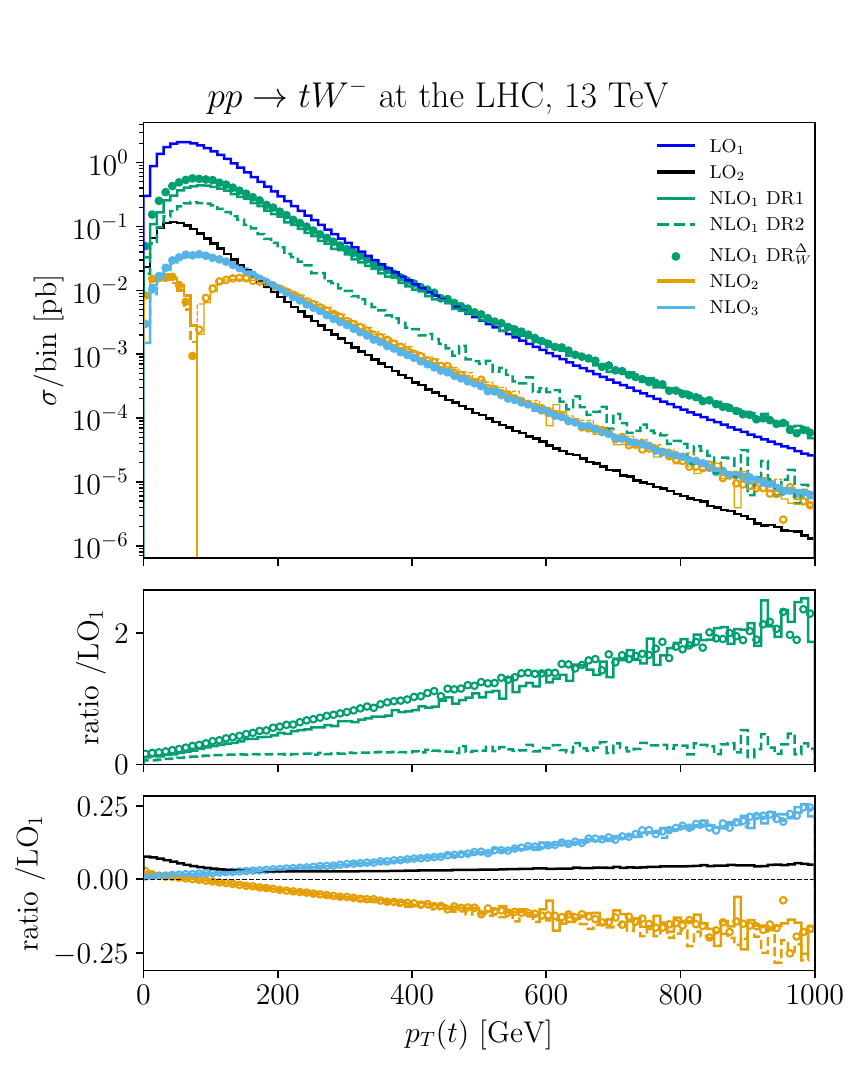}
     \includegraphics[width=0.48\textwidth]{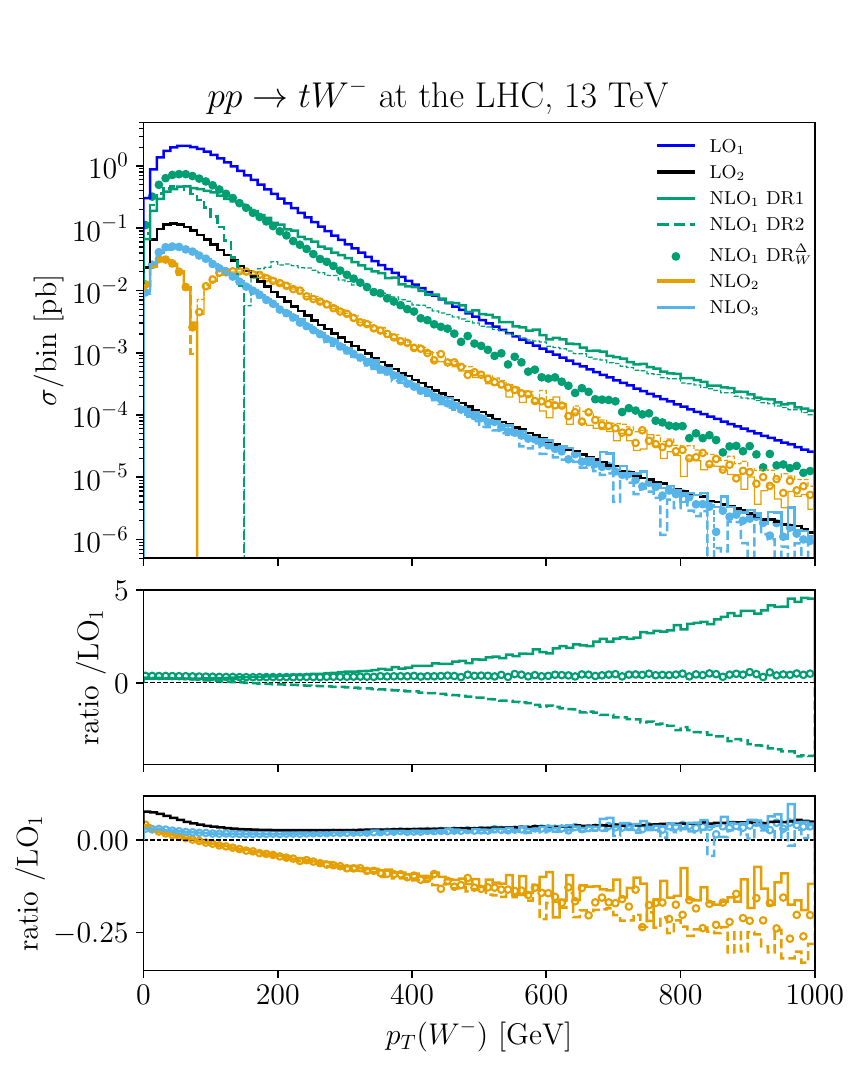}
     \caption{\label{fig_madstr_tw} Complete-\acr{NLO} predictions for $pp\to t W^-$, for the $p_T(t)$ (left) and $p_T(W^-)$ (right) distributions. The overlap with $t\bar t$ production is removed with \madstr{}. Upper panels: absolute predictions for each coupling order, with the \acr{NLO} contributions in the DR1 (solid), DR2 (dashed) and DR$_W^\Delta$ (symbols, $\Delta=40\,\mathrm{GeV}$) schemes. Thin lines and open symbols denote negative predictions. Middle panels: ratio of \acr{NLO}$_1$ to \acr{LO}$_1$. Lower panels: ratio of the other contributions to \acr{LO}$_1$.}
 \end{figure}

\begin{figure}
     \includegraphics[width=0.48\textwidth]{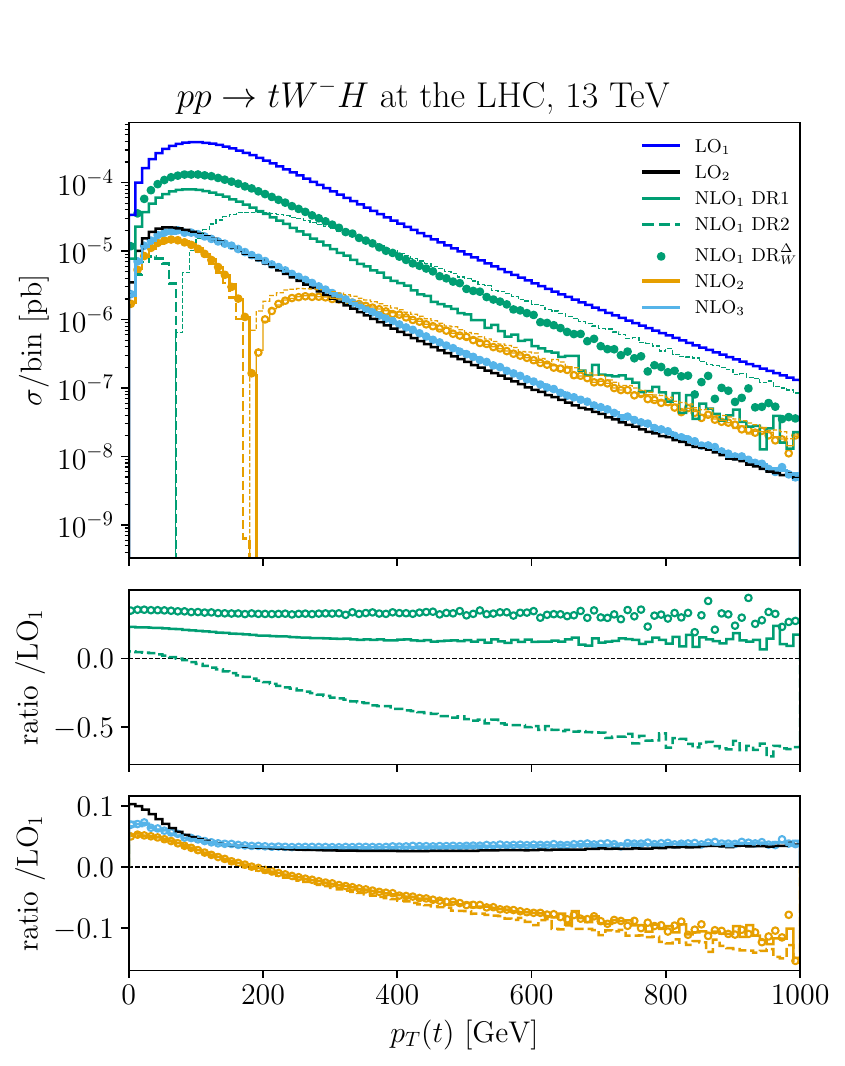}
     \includegraphics[width=0.48\textwidth]{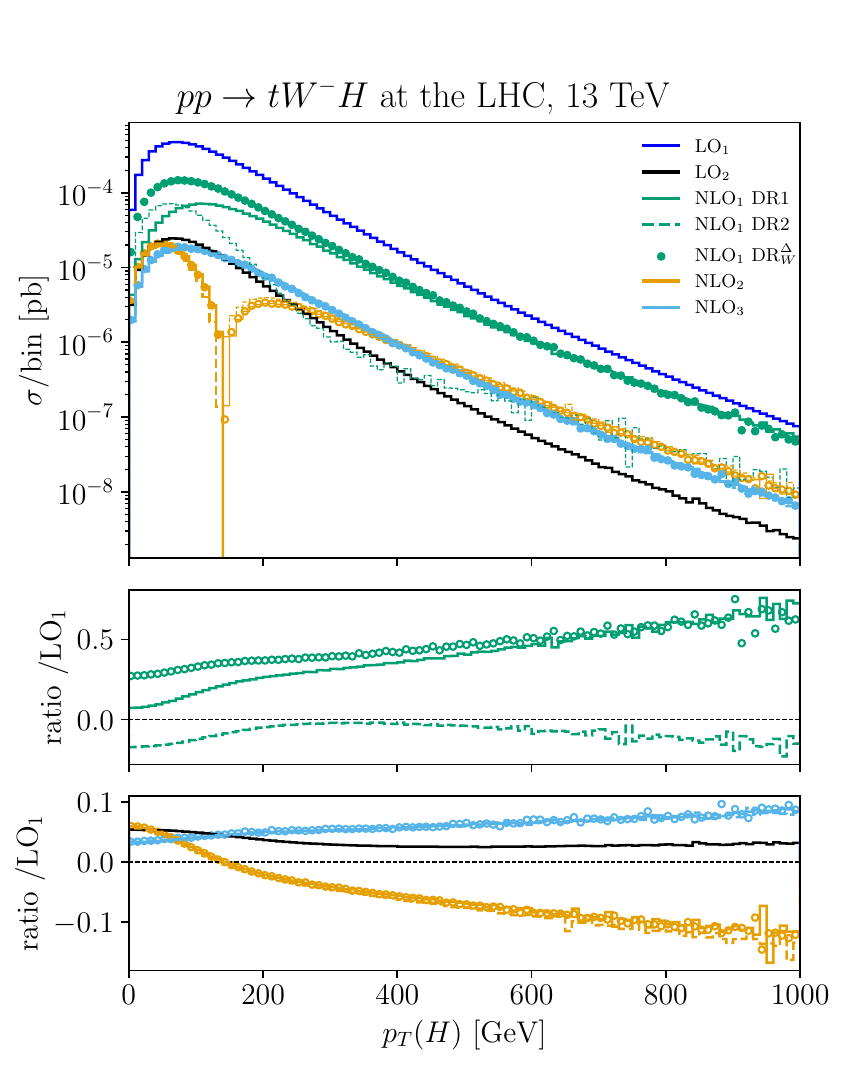}
     \caption{\label{fig_madstr_twh} Complete-\acr{NLO} predictions for $pp\to t W^- H$, for the $p_T(t)$ (left) and $p_T(H)$ (right) distributions. The overlap with $t\bar tH$ production is removed with \madstr{}. The panels and the line styles are those of \cref{fig_madstr_tw}.}
 \end{figure}

 Kinematic distributions are shown in \cref{fig_madstr_tw,fig_madstr_twh} for $tW^-$ and $tW^-H$, respectively: for $tW^-$ the transverse momentum of the top and of the $W$, for $tW^-H$ the transverse momentum of the top and of the Higgs.
 The difference between the \acr{DR} prescriptions is particularly striking in the case of \acr{NLO}$_1$, where it mostly stems from the $gg$-initiated real emission.
 Such a channel does not exist in the case of \acr{NLO}$_2$ and \acr{NLO}$_3$, where its counterparts are the $\gamma g$ and $\gamma\gamma$ ones, respectively.
 Given the rather large suppression of the photon luminosity, the on-shell contribution is much smaller than in \acr{NLO}$_1$, and the \acr{DR} prescriptions give quite similar results.
 The difference observed at \acr{NLO}$_1$ is not new, and it is due to the interference between resonant and non-resonant contributions in the real emission.

 Turning to \acr{NLO}$_2$ and \acr{NLO}$_3$, the former grows more negative towards large energy scales, as expected from the Sudakov enhancement, reaching a relative $20\%$ ($10\%$) with respect to \acr{LO}$_1$ at the end of the probed range, $1\,\mathrm{TeV}$, for $tW^-$ ($tW^-H$).
 \acr{NLO}$_3$ is instead positive across the whole range, with a different behaviour for different processes and observables.
 For the top-quark transverse momentum in $tW^-$, it mirrors \acr{NLO}$_2$; for $p_T(W)$ in the same process, it is instead quite flat at about $3\%$, with a mild increase towards large scales.
 For $tW^-H$, \acr{NLO}$_3$ is rather constant at about $5\%$ for the top transverse momentum, while for $p_T(H)$ it grows from about $4\%$ at low $p_T$ up to $8\%$ at $1\,\mathrm{TeV}$.

 In conclusion, the differences among the various procedures reflect the fact that processes of this kind are ill-defined per se: the ambiguity of their definition comes precisely from their interference with the corresponding doubly resonant process. The prescriptions that include the interference (DR2, DR$_W^{\Delta}$) are more apt to be combined additively with the doubly resonant process, supplementing the latter with the contribution from single-resonant configurations. On the other hand, it has been shown~\cite{Demartin:2016axk, Durieux:2026kus} that, when one manages to suppress the interference, e.g.\ via suitable phase-space cuts such as a hard $b$-jet veto, the different procedures all lead to much closer predictions.

%% file: sub_madspin.tex
\subsection{MadSpin2}
\label{subsection_madspin}
\contributors{Spyros Argyropoulos, Valentin Durupt, Olivier Mattelaer}

\madspin~\cite{Artoisenet:2012st} is a module of \mgamc\ that performs decays of heavy
resonances, retaining both spin-correlation and finite-width effects based on the \acr{FLMW}
method~\cite{Frixione:2007zp}. This method relies on the narrow-width approximation, neglects non-resonant diagrams, and employs an extra unweighting step that uses the tree-level amplitudes associated with the $\mathbb{H}/\mathbb{S}$ events to retain spin correlations between production and decay. \madspin\ takes a production event and generates a weighted decay event. The decay event is then merged with the production event and the momenta are reshuffled, so that the virtuality of the decaying resonance follows a Breit--Wigner distribution. The full event is then accepted or rejected with a probability proportional to the ratio of the squared amplitude of the full matrix element to the production one. Since that weight is bounded, an unweighted production
sample remains unweighted after the decay, and the method can be applied to both \acr{LO} and \acr{NLO} samples.

In \mg\ a rewritten version of the module, \newms{}, is incorporated; it is also distributed with \mgamc{}, and is described in detail, together with its validation, in
ref.~\cite{Argyropoulos:2026qnd}. The physics framework (\acr{FLMW}) is unchanged, but the
evaluation of the full (production and decay) matrix element is based on spin-density matrices. This
reorganisation is what lifts most of the historical limitations of the code and leads to a significant speed-up, especially for complicated processes.

To outline the computation, we consider a process $ab\to p_1\ldots p_n\,d_1d_2$ proceeding through an $s$-channel resonance $X$. The amplitude (here written for a spin-1 resonance) can be written, within the decay-chain approximation, as
\begin{equation}
    \mathcal{M}(ab\to p_1\ldots p_n\,d_1d_2)
    =\sum_{\lambda}\mathcal{M}^{\mu}_{\rm prod}
    \frac{\varepsilon_{\mu}^{*\lambda}\varepsilon_{\nu}^{\lambda}}{p^2-m^2+im\Gamma}
    \mathcal{M}^{\nu}_{\rm dec}\,,
    \label{eq_madspin_fact}
\end{equation}
so that the squared amplitude reduces to the contraction of two spin-density matrices,
\begin{equation}
    |\mathcal{M}|^2 = \frac{1}{(p^2-m^2)^2+m^2\Gamma^2}
    \sum_{\lambda,\lambda'}\rho^{\rm prod}_{\lambda\lambda'}\,\rho^{\rm dec}_{\lambda\lambda'}\,,
\end{equation}
with
\begin{equation}
    \rho^{\rm prod}_{\lambda\lambda'}\equiv
    \mathcal{M}_{\rm prod}^{\mu}\,\mathcal{M}_{\rm prod}^{*\nu}\,
    \varepsilon^{*\lambda}_{\mu}\,\varepsilon_{\nu}^{\lambda'}\,,
    \qquad
    \rho^{\rm dec}_{\lambda\lambda'}\equiv
    \mathcal{M}_{\rm dec}^{\mu}\,\mathcal{M}_{\rm dec}^{*\nu}\,
    \varepsilon^{\lambda}_{\mu}\,\varepsilon_{\nu}^{*\lambda'}\,.
    \label{eq_madspin_density}
\end{equation}
$\rho^{\rm prod}$ is the (unnormalised) spin-density matrix of
\cref{eq_polarization_density}, with the resonance as the only retained particle; $\rho^{\rm dec}$ is the same object for the decay, in which the resonance is incoming, hence the conjugate polarisation vectors.
The sums over the colours and over the helicities of all the other particles are understood, and the contraction of the two matrices runs over both indices element by element, $\sum_{\lambda\lambda'}\rho^{\rm prod}_{\lambda\lambda'}\rho^{\rm dec}_{\lambda\lambda'}=\mathrm{Tr}\big(\rho^{\rm prod}\,(\rho^{\rm dec})^{T}\big)$, and is not a matrix product.
The spin correlations between production and decay are carried by the full matrix $\rho$. \mg\ can export $\rho_{\lambda\lambda'}$ for an
arbitrary process (both in the legacy \fortran{} and in the \madmatrix{} mode) -- a capability that is also at the core of the
quantum-information observables discussed in \cref{subsection_quantum_info} -- and
\newms\ only needs to evaluate the production and decay spin-density matrices and not the
full $(n+2)$-body matrix element.\footnote{Since the \acr{FLMW} weight requires the density matrix at off-shell momenta, a
dedicated standalone syntax (a star appended to the particle name, e.g.\
\texttt{p p > h, h > z z*}) instructs \aloha/\helas{} to build spinors and polarisation
vectors from the reconstructed invariant mass rather than from the pole mass.}

In practice, $\rho^{\rm prod}$ and $\rho^{\rm dec}$ are evaluated separately, and \newms\ obtains the full matrix element by contracting them via fast \texttt{numpy} routines. Decay events are produced once, by the standard \mg\ event generator, and are then merged with the production events and unweighted according to the \acr{FLMW} algorithm.

This new approach also lifts many of the limitations of \madspin. Decay events are generated by the event generator itself (\madspace{} in \mg{}), so decays are no longer restricted to two bodies and $N$-body decays are handled. Loop-induced processes (\cref{subsection_loop}) are supported, the spin-density matrices being constructed from colour-decomposed one-loop helicity amplitudes, including the interference between different helicity states of the decaying resonances. Samples containing interference contributions between amplitudes can also be decayed, such as the \acr{SMEFT} interference terms that are linear in the \acr{EFT} Wilson coefficients.
A remaining limitation is that $\sqrt{\hat{s}}$ is kept fixed in the momentum reshuffling. Configurations whose resampled masses would require a larger partonic centre-of-mass energy are therefore not populated,
leading to a ``dead zone'' close to the production threshold. Work is in progress to limit the impact of this effect.

In addition, \newms\ provides two new capabilities.
First, a new method to model off-shell effects is implemented, based on the pole
approximation~\cite{Stuart:1991xk,Aeppli:1993rs,Carrivale:2025mjy}, in which matrix elements are evaluated
with on-shell momenta -- ensuring gauge invariance -- the off-shell behaviour
being restored by a Breit--Wigner smearing of the reshuffling.
This allows one to simulate the off-shell effects with two different approximations and thus to quantify the sensitivity of a prediction to their treatment. Since non-resonant contributions are neglected in both, the difference is not an estimate of the full $\mathcal{O}(\Gamma/m)$ uncertainty.
Second, \newms{} provides an on-the-fly decomposition of the spin-density matrices in helicity space, including the off-diagonal helicity-interference contributions, which can be stored as additional event weights, thus eliminating the need to produce separate samples
for each helicity configuration. This is complementary to the polarised-matrix-element approach, available at \acr{LO} (\cref{subsection_polarization}) and for \acr{NLO} \acr{QCD} samples (\cref{subsection_nlo_polarization}): there the polarisation is imposed on the hard process itself, whereas here a single unpolarised sample is decomposed after the fact.

\subsubsection*{An application: four tops in the di-lepton channel}

Four-top production is among the most demanding processes to which the density-matrix
formulation has been applied so far: the final state contains four resonances,
so that the production density matrix carries four pairs of helicity indices,
and the di-lepton signature is reached through a chain of eight decays. It is
also a process in which the spin correlations are far from trivial, since the
two leptons of an event need not come from a $t\bar t$ pair.
The process $pp\to t\bar t t\bar t$ is generated at $\sqrt{s}=13.6\,\mathrm{TeV}$ with \madspace{} and
\madnis{} (\cref{subsection_madspace,subsection_madnis}), with the four-flavour \nnpdf{}4.0 \acr{NLO} parton densities~\cite{NNPDF:2021njg} and
$\muR=\muF=\HT/4$. The sample is decayed with \newms\ in its default \texttt{madspin} mode, which keeps the spin correlations and the off-shell line shape of the resonances, into two
di-lepton categories with $\ell=e,\mu$, selected at the level of the decay card: \emph{same
sign}, $\ell^\pm\ell^\pm$, where both tops decay leptonically and both
antitops hadronically or the charge conjugate, and \emph{opposite sign},
$\ell^+\ell^-$, where one top and one antitop decay leptonically. With exactly two such leptons of $p_T>15\,\mathrm{GeV}$ and $|\eta|<2.5$,
the two categories, obtained from a single production sample, have
$\sigma(\ell^\pm\ell^\pm)=0.1954(2)\,\mathrm{fb}$ and $\sigma(\ell^+\ell^-)=0.3897(6)\,\mathrm{fb}$
out of $\sigma^{\rm prod}_{\rm LO}=6.934(2)\,\mathrm{fb}$. These rates count only the part of each Breit--Wigner distribution inside the generation window of $\pm15$ widths ($97.9\%$ per resonance), which for the eight resonances of the decay chain lowers them by $17\%$ with respect to $\sigma^{\rm prod}_{\rm LO}$ times the branching ratios.

\begin{figure}[htbp]
  \centering
  \includegraphics[width=0.49\textwidth]{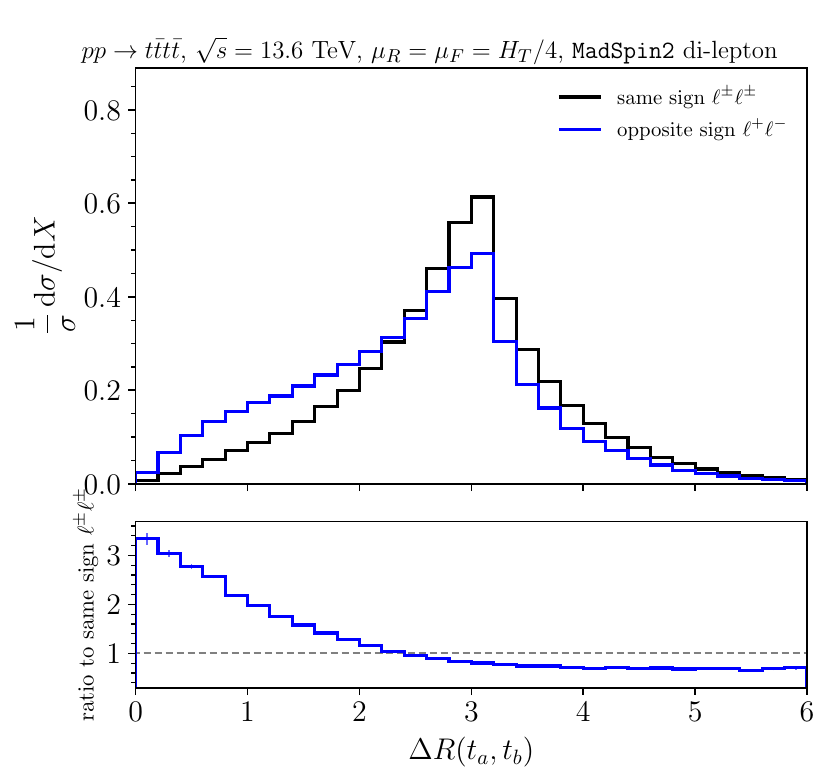}
  \includegraphics[width=0.49\textwidth]{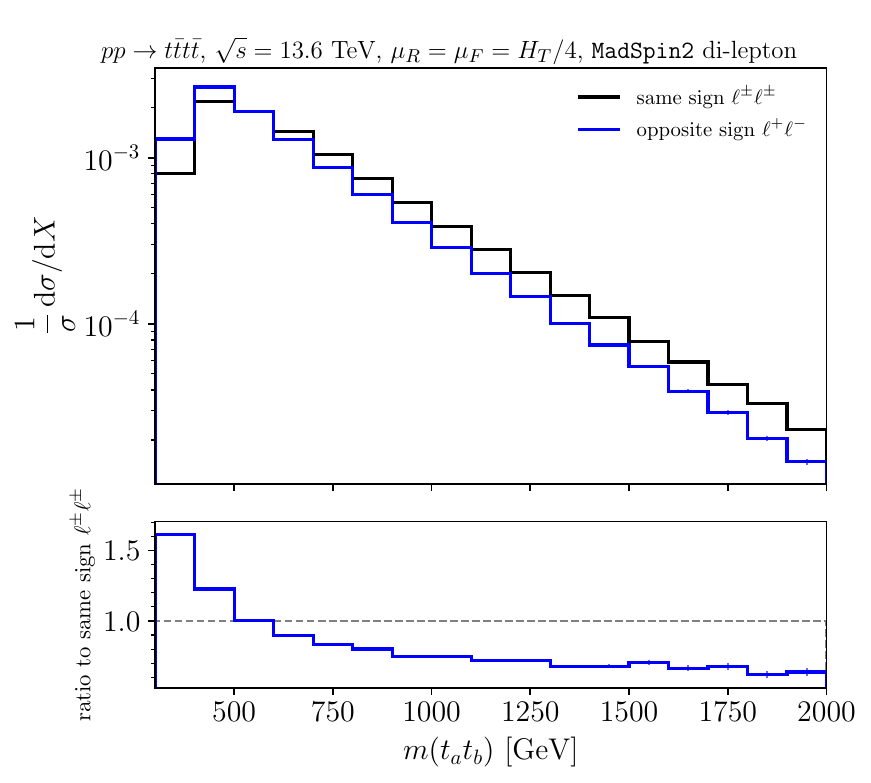}
  \caption{Angular separation (left) and invariant mass (right) of the two top
  quarks that produced the selected leptons, for the same-sign and
  opposite-sign categories. }
  \label{fig_madspin_tttt_kin}
\end{figure}

The two categories first differ in kinematics (\cref{fig_madspin_tttt_kin}). An
opposite-sign pair comes from a $t$ and a $\bar t$, which can originate from a
single gluon splitting and are therefore far more often collinear than two
same-sign tops. As a result, the angular separation $\Delta R(t_a,t_b)$ of the two
tops that produced the leptons differs by about a factor three in the first
bin, and their invariant mass $m(t_at_b)$ is more concentrated near threshold.

\begin{figure}[htbp]
  \centering
  \includegraphics[width=0.49\textwidth]{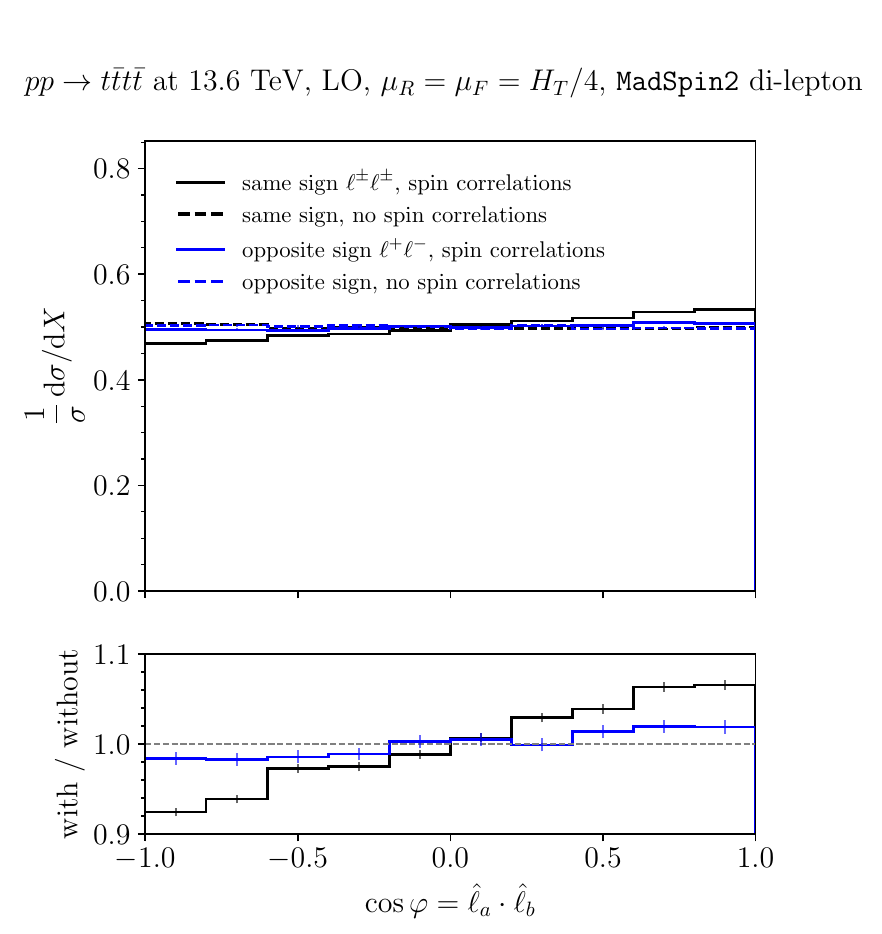}
  \includegraphics[width=0.49\textwidth]{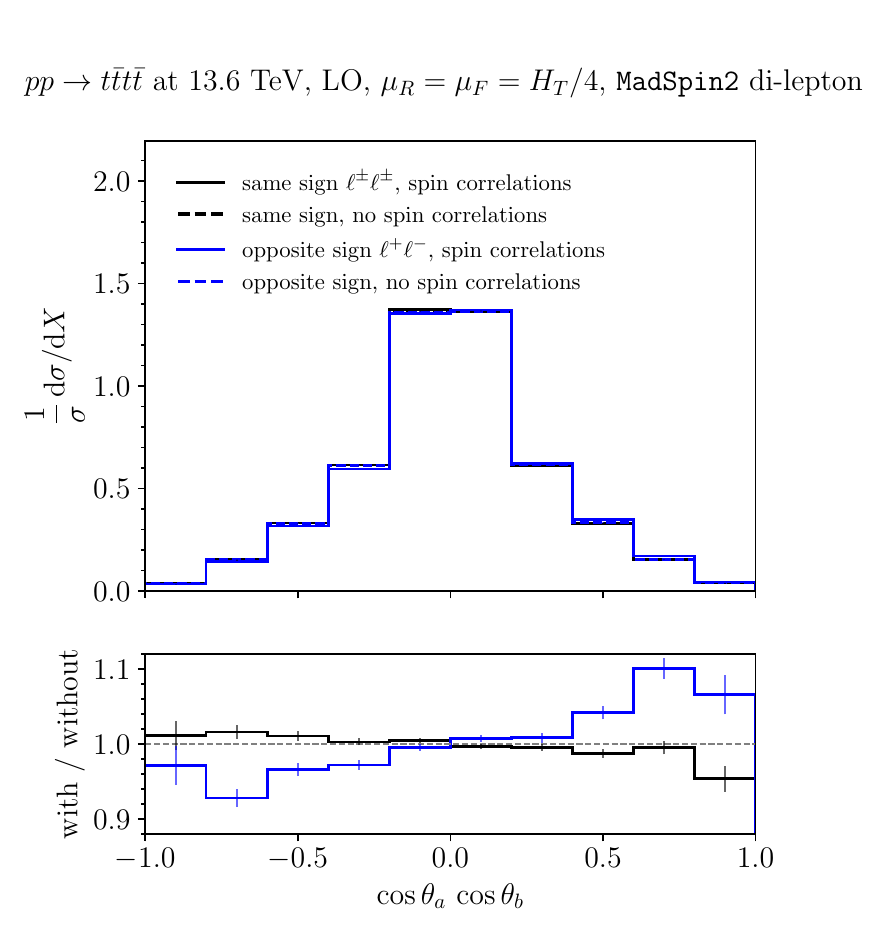}
  \caption{Spin-correlation observables of \cref{eq_madspin_spinobs} in
  $pp\to t\bar t t\bar t$ at $\sqrt{s}=13.6\,\mathrm{TeV}$ and \acr{LO}, after the lepton
  selection, for the same-sign (black) and opposite-sign (blue)
  categories, decayed with the spin density of \newms\ (solid) and, from the
  same production events, without spin correlations (\texttt{spinmode = none},
  dashed); normalised shapes, with their ratio in the lower panels.}
  \label{fig_madspin_tttt_spin_vs_none}
\end{figure}

The spin correlations are probed by
\begin{equation}
    \cos\varphi \equiv \hat{\ell}_a\cdot\hat{\ell}_b \,,
    \qquad
    \cos\theta_a\cos\theta_b\,,
    \label{eq_madspin_spinobs}
\end{equation}
where in $\cos\varphi$ each lepton direction is taken in the rest frame of its
own parent top, reached by a direct boost from the laboratory frame, while $\theta_{a,b}$ are the helicity angles, defined with
respect to the direction of the corresponding top in the $t_at_b$ rest frame.
For an opposite-sign pair $a$ denotes the top, for a same-sign pair the two
parents are of the same species and the angles are filled symmetrically.
\Cref{fig_madspin_tttt_spin_vs_none} compares, for both categories, the two
observables obtained with the spin density of \newms\ and, from the same
production events, with \texttt{spinmode = none}, which switches the spin
correlations off. The correlations are visible, and different for the two
categories: the same-sign pair is correlated in $\cos\varphi$, whose
distribution tilts by $\pm7\%$ across its range, and only weakly in
$\cos\theta_a\cos\theta_b$; the opposite-sign pair is correlated mainly in
$\cos\theta_a\cos\theta_b$, its $\cos\varphi$ correlation being four times
smaller than that of the same-sign pair.
In terms of means, $\langle\cos\varphi\rangle=+0.0244(7)$ for the same-sign
pair and $\langle\cos\theta_a\cos\theta_b\rangle=+0.0103(5)$ for the
opposite-sign one, against values seven to nine times smaller in magnitude without correlations. A
spin-averaged decay thus misses both effects, and an analysis that measures
only one of the two observables sees the correlation of one category and
misses that of the other. The small residual means without correlations are an
acceptance effect of the lepton $p_T$ cut, which gives each selected lepton
$\langle\cos\theta_a\rangle=+0.037$ with and without correlations; before the
cuts they vanish.

\begin{figure}[htbp]
  \centering
  \includegraphics[width=0.49\textwidth]{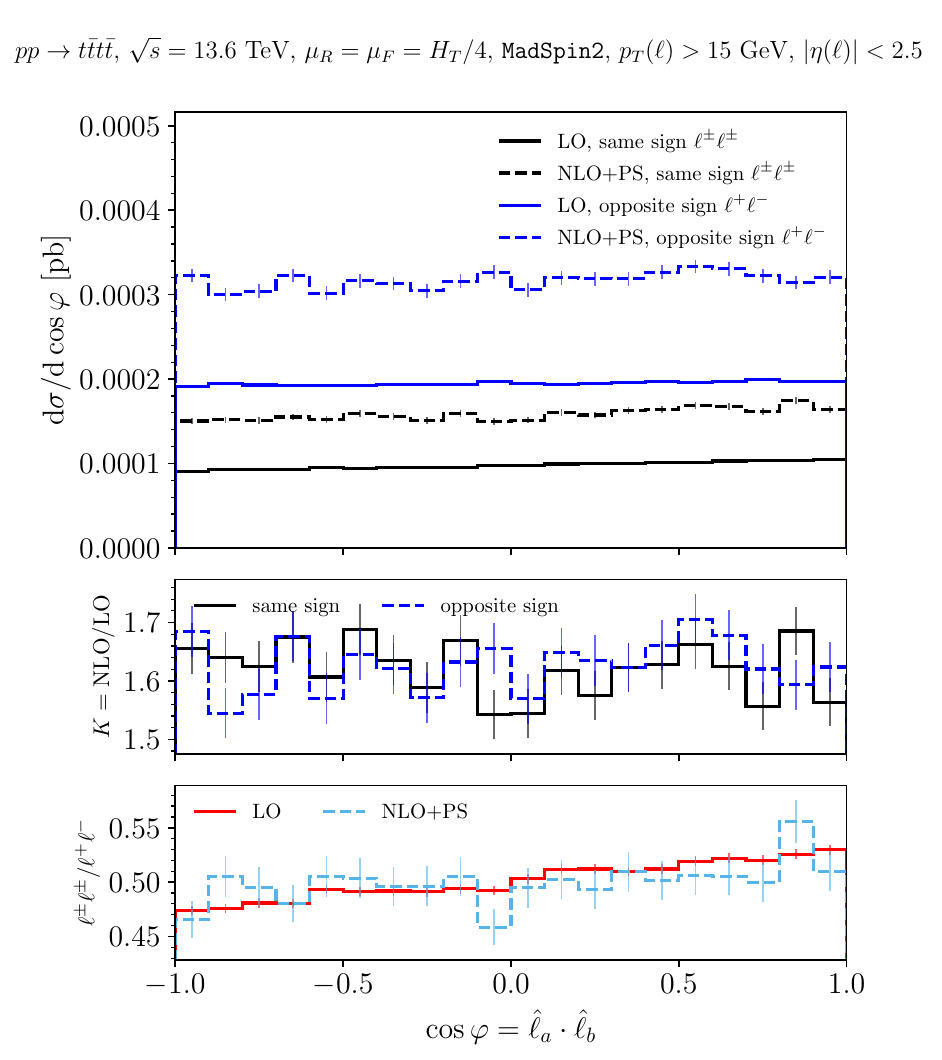}
  \includegraphics[width=0.49\textwidth]{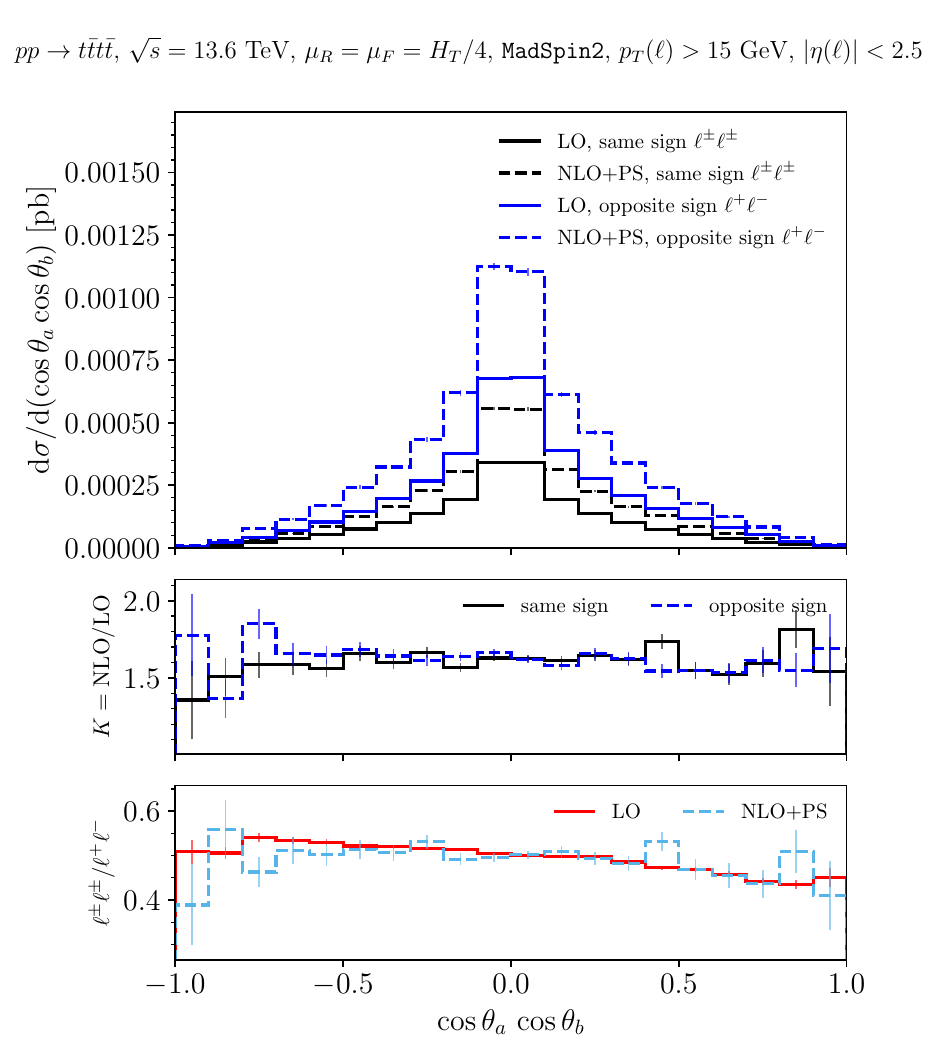}
  \caption{Spin-correlation observables in $pp\to t\bar t t\bar t$ at
  $\sqrt{s}=13.6\,\mathrm{TeV}$ decayed with \newms, after the lepton selection:
  $\cos\varphi$ (left) and $\cos\theta_a\cos\theta_b$ (right), for the
  same-sign (black) and opposite-sign (blue) di-lepton categories, at \acr{LO}
  (solid) and at \acr{NLO}+\acr{PS} (dashed). The middle panels show the differential
  $K$-factors and the lower panels the ratio between the two categories at \acr{LO} and
  at \acr{NLO}+\acr{PS}.}
  \label{fig_madspin_tttt_spin}
\end{figure}

\paragraph{\acr{NLO} corrections} The study has been repeated at \acr{NLO} in \acr{QCD} matched
to the \acr{PS}: the production is generated as
\texttt{p p > t t\textasciitilde{} t t\textasciitilde{} [QCD]} with the same scale and parton densities,
decayed with \newms\ with the same setup, and showered with \pythia{}8
without hadronisation or multiple parton interactions. The corrections raise
the cross section by a factor $K=1.66$ ($\sigma_{\rm NLO}=11.52(3)\,\mathrm{fb}$); within the statistical precision of the \acr{NLO} sample,
the spin correlations are compatible with the \acr{LO} ones. \Cref{fig_madspin_tttt_spin} shows that the
differential $K$-factors are flat in both observables, at $1.62$ for both
categories after the lepton selection, and that the ratio between the
same-sign and opposite-sign categories is unchanged. The means of the spin
observables before the cuts,
\begin{center}
\begin{tabular}{lcc}
  \toprule
   & same sign $\ell^\pm\ell^\pm$ & opposite sign $\ell^+\ell^-$ \\
  \midrule
  $\langle\cos\varphi\rangle$, \acr{LO}                      & $+0.0261(6)$  & $+0.0059(8)$ \\
  $\langle\cos\varphi\rangle$, \acr{NLO}+\acr{PS}                  & $+0.0234(29)$ & $+0.0096(29)$ \\
  $\langle\cos\theta_a\cos\theta_b\rangle$, \acr{LO}         & $-0.0021(3)$  & $+0.0086(5)$ \\
  $\langle\cos\theta_a\cos\theta_b\rangle$, \acr{NLO}+\acr{PS}     & $-0.0004(17)$ & $+0.0042(17)$ \\
  \bottomrule
\end{tabular}
\end{center}
agree with their \acr{LO} values within $1.2\sigma$, except for
$\langle\cos\theta_a\cos\theta_b\rangle$ in the opposite-sign category, which lies
$2.5\sigma$ below its \acr{LO} value. The \acr{NLO}
uncertainties are larger because the sample of $10^5$ events has an effective
size of about $2\times10^4$, the Kish factor of \cref{eq_lo_intro_kish}
being lowered by the negative weights. The $\cos\varphi$ correlation of the same-sign pair, at $8.1\sigma$ from zero, therefore persists under the \acr{NLO} \acr{QCD} corrections to the
production, the decays being kept at tree level. The smaller $\cos\theta_a\cos\theta_b$
correlation of the opposite-sign pair keeps its sign but is only $2.5\sigma$ from zero, and a larger
\acr{NLO} sample is needed to tell whether the corrections reduce it.

\subsubsection*{Computational performance}

Because the density-matrix contraction of \cref{eq_madspin_density} replaces the
evaluation of the full decayed matrix element, the cost of \newms\ grows much more slowly
with the complexity of the process than in the original implementation: for
$pp\to t\bar t t\bar t$ with decays, the speed-up with respect to the legacy \texttt{madspin}
mode exceeds an order of magnitude~\cite{Argyropoulos:2026qnd}. A second, independent gain
comes from the generation of the decay events themselves, delegated in \mg\ to the
\madspace/\madnis\ machinery (\cref{subsection_madspace,subsection_madnis}).

\Cref{tab_madspin_walltimes} separates the two gains by decaying the same production samples with three setups. Its first three columns give the median wall time needed to decay $10^4$ events: with the original \madspin{} algorithm as distributed in \mgamc{}~3.5.17, labelled \texttt{MadSpin1}, and with \newms{}, first with the \mgamc{} backend and then with the \mg{} backend. \newms{} unweights the decays of the resonances of an event one after the other, each conditioned on the decays already accepted (sequential unweighting), and runs with \texttt{nb\_core}~$=8$ throughout. All the runs are made on an Apple M5 Pro. In the rows marked ``dec.\ chain'' the $W$ bosons from the top decays are decayed as well ($t\to bW^+$, $W^+\to\ell^+\nu_\ell$); in the other rows they are left undecayed. The Higgs boson is decayed into $b\bar b$, the $Z$ bosons into charged leptons and the four $W$ bosons of the last row into jets. The last three columns are ratios of these times: $S_{\rm MS}$ compares \newms{} with \texttt{MadSpin1} for the same \mgamc{} backend, i.e.\ the gain of the new implementation; $S_{\rm MG}$ compares the two backends for \newms{}, i.e.\ the gain of the \mg{} backend, in the event generation and in the matrix elements; and $S_{\rm tot}=S_{\rm MS}\,S_{\rm MG}$ is the overall gain of \newms{} in \mg{} with respect to \texttt{MadSpin1} in \mgamc{}. A value below one is a slow-down. For the simplest processes ($WH$, $t\bar t$ and $ZZ$), \newms{} with the \mgamc{} backend is slower than \texttt{MadSpin1} ($S_{\rm MS}=0.5$--$0.7$): it generates the decays with a full phase-space integrator, which is more flexible but has a larger overhead, and this overhead dominates as long as the decayed matrix elements are cheap. The gain of the density-matrix contraction takes over for the more complex processes, up to a factor $25$ for $t\bar t t\bar t$. \mg\ achieves a speed-up of a factor $2.1$ to $3.2$ for all processes with respect to \mgamc. Besides the event generation, part of this gain comes from the matrix elements of \newms{} themselves: with the \mg\ backend the production and decay density matrices are evaluated by the optimised \cpp{} matrix elements of \madmatrix{}, which are also faster to generate and compile than the \fortran{} ones of \mgamc{} (4--6\,s instead of 9--12\,s per run). Together with the improved performance of \newms\ with respect to \texttt{MadSpin1}, this leads to an overall speed-up with respect to \mgamc{} of about a factor 60 for $t\bar t t\bar t$.\footnote{The \texttt{MadSpin1} time for $t\bar t t\bar t$ halves when the $W$ bosons are decayed as well because \texttt{MadSpin1} unweights with the full production-times-decay matrix element, whose cost is set by its number of non-vanishing helicity configurations: 5\,184 with four undecayed $W$ bosons (three polarisations each) against 64 once the $V\!-\!A$ decays fix the lepton helicities.}

\begin{table*}[htbp]
\centering
\small
\begin{tabular}{l?ccc?ccc}
\toprule
 & \multicolumn{2}{c}{\mgamc{} backend} & \mg{} backend & \multicolumn{3}{c}{speed-up} \\
\cmidrule(lr){2-3}\cmidrule(lr){4-4}\cmidrule(l){5-7}
process & \texttt{MadSpin1} & \newms{} & \newms{} & $S_{\rm MS}$ & $S_{\rm MG}$ & $S_{\rm tot}$ \\
\midrule
$WH$
  & 13.3 & 26.6 & 12.9
  & 0.5$\times$ & \textbf{2.1$\times$} & \textbf{1.0$\times$} \\

$t\bar t$
  & 17.3 & 30.3 & 14.6
  & 0.6$\times$ & \textbf{2.1$\times$} & \textbf{1.2$\times$} \\

$t\bar t\;(\mathrm{dec.\ chain})$
  & 21.4 & 31.7 & 14.9
  & 0.7$\times$ & \textbf{2.1$\times$} & \textbf{1.4$\times$} \\

$ZZ$
  & 17.2 & 29.5 & 12.7
  & 0.6$\times$ & \textbf{2.3$\times$} & \textbf{1.4$\times$} \\

$t\bar t Z$
  & 37.6 & 37.5 & 17.2
  & \textbf{1.0$\times$} & \textbf{2.2$\times$} & \textbf{2.2$\times$} \\

$t\bar t Z\;(\mathrm{dec.\ chain})$
  & 46.4 & 38.2 & 18.1
  & \textbf{1.2$\times$} & \textbf{2.1$\times$} & \textbf{2.6$\times$} \\

$t\bar t t\bar t$
  & 1\,138.9 & 45.5 & 18.4
  & \textbf{25$\times$} & \textbf{2.5$\times$} & \textbf{62$\times$} \\

$t\bar t t\bar t\;(\mathrm{dec.\ chain})$
  & 570.2 & 47.0 & 19.1
  & \textbf{12$\times$} & \textbf{2.5$\times$} & \textbf{30$\times$} \\

$W^+W^-W^+W^-$
  & 498.7 & 139.8 & 43.0
  & \textbf{3.6$\times$} & \textbf{3.2$\times$} & \textbf{12$\times$} \\
\bottomrule
\end{tabular}
\caption{Median total wall time in seconds (three runs per entry) for the decay of $10^4$ events with
\texttt{MadSpin1} and \newms{} with the \mgamc{} event-generation backend, and with \newms{} with the \mg{} backend, and the corresponding speed-ups $S_{\rm MS}$, $S_{\rm MG}$ and $S_{\rm tot}=S_{\rm MS}\,S_{\rm MG}$ defined in the text, in bold when not below one. All runs decay the same
\acr{LO} production events, generated with \madevent{} at $\sqrt{s}=13.6\,\mathrm{TeV}$.}
\label{tab_madspin_walltimes}
\end{table*}

%% file: sub_quantum_info.tex
\subsection{Quantum information}
\label{subsection_quantum_info}
\contributors{Valentin Durupt, Fabio Maltoni}

Concepts and methods from \acr{QI} have recently opened new
avenues for investigating the dynamics of fundamental
interactions at high-energy colliders. Observables
characterising the quantum state of particles produced in
scattering processes, such as entanglement, Bell non-locality,
discord and purity, provide information complementary to that
encoded in conventional collider observables, offering new
opportunities to probe \acr{SM} dynamics and to
discriminate among \acr{BSM} scenarios. ATLAS and CMS have recently observed entanglement in top-quark
pairs, near the production threshold~\cite{ATLAS:2023fsd,CMS:2024pts}
and at high $m_{t\bar t}$~\cite{CMS:2024zkc}, establishing
the experimental feasibility of such measurements.
For an overview of the current status of the field and the
prospects for exploiting \acr{QI} methods in future collider
physics programmes, see refs.~\cite{Afik:2025ejh,Barr:2024djo}.
The central object underlying these studies is the spin-density
matrix of the produced particles, whose automated computation
in \mg{} is described in this subsection.

\paragraph{Technical setup}
The computation of spin-density matrices in \mg{} builds on
the formalism introduced in \cref{subsubsection_polarization_density},
which is also employed to preserve spin correlations in particle
decays, as discussed in \cref{subsection_madspin}.
The implementation, recently made available in \mgamc{} as well,
exploits the existing reweighting infrastructure described in
\cref{subsection_reweighting}. Starting from a sample of unweighted
events, the ``classic'' reweighting module re-evaluates the helicity
amplitudes at each phase-space point and constructs the spin-density
matrix for the particles selected by the user, leaving the original
event weights unchanged. The resulting matrices are stored alongside
the corresponding events in the \acr{LHE} file~\cite{Andersen:2014efa}.\footnote{The spin-density matrix depends on the choice of reference
frame and spin basis, both of which can be specified by the user.}

Currently, \mg{} supports the same classes of processes as
\mgamc{}, namely those involving tree-level~\cite{Durupt:2025wuk}
and loop-induced~\cite{Argyropoulos:2026qnd} amplitudes.
We refer to these publications for a detailed validation
of the respective implementations and present here a new
phenomenological application involving loop-induced processes.
The remaining ingredient for extending the current implementation
to \acr{NLO} events is the computation of the spin-density matrix
associated with the virtual contribution, i.e.\ the interference between
the Born and the one-loop amplitudes with open helicities
(\cref{subsubsection_polarization_density}).
This extension is currently being validated and will be
released in a forthcoming version of \mg{}.

\mg{} also includes an updated version of the companion analysis
library, which reads the spin-density matrices from the \acr{LHE}
file, averages them within each bin and evaluates the corresponding
\acr{QI} observables, including the entanglement markers introduced
below. The library currently implements a total of 27 observables
across three classes of bipartite systems: qubit pairs,
qutrit pairs and qubit--qutrit systems. These include eight
entanglement markers: the negativity and logarithmic
negativity~\cite{Vidal:2002zz,Plenio:2005cwa}, the Peres--Horodecki
criterion~\cite{Peres:1996dw, Horodecki:1996nc}, the concurrence
and the entanglement of formation~\cite{Wootters:1997id},
the bounds on the concurrence~\cite{Mintert:2007pow, Zhang:2008ebu}
and the D-coefficients witness~\cite{Afik:2020onf, Aguilar-Saavedra:2022uye}.
The library also provides indicators of Bell non-locality
(\acr{CHSH}~\cite{Clauser:1969ny, Horodecki:2009zz}),
steering~\cite{Costa:2016pas} and quantum
discord~\cite{Lu:2011oxv, Afik:2022dgh}, as well as other
quantities characterising the quantum state, such as the purity,
the entropy, the magic~\cite{Bravyi:2004isx,Leone:2021rzd,Jain:2020pnj,White:2024nuc},
the polarisations and the spin correlations. The library can be easily
extended to include further observables.

\paragraph{Loop-induced process}
To illustrate the phenomenological capabilities of this tool,
we investigate the entanglement properties of $Z$-boson pairs
produced at the \acr{LHC}, comparing the quark- and gluon-initiated
production mechanisms. The latter, being loop-induced, enters
the $pp\to ZZ$ cross section formally as an \acr{NNLO} correction.
The two production mechanisms differ in their initial-state
spin structure and in the helicity structure of the underlying
scattering amplitudes. Their comparison therefore provides
a particularly interesting example of how \acr{QI} observables
can probe different production dynamics for the same final state.
For the dominant quark-initiated contribution, $q\bar q \to ZZ$,
the \acr{QI} observables have already been computed~\cite{Aoude:2023hxv},
including their \acr{NLO} \acr{QCD} and \acr{EW}
corrections~\cite{Grossi:2024jae,Goncalves:2025mvl}.
To the best of our knowledge, the entanglement properties of
the loop-induced contribution $gg\to ZZ$ have not yet
been investigated separately and are studied here for the
first time.

The computation of the spin-density matrices for the
gluon-initiated contribution is straightforward in \mg{}.
To characterise and compare the entanglement properties of
the two production mechanisms, we consider two \acr{QI}
observables: the logarithmic negativity~\cite{Plenio:2005cwa},
which is an entanglement monotone, and the lower bound on the
concurrence~\cite{Mintert:2007pow,Mintert:2005qvd}.
For both processes, the spin-density matrices are expressed
in the helicity basis of the $Z$-pair rest frame, with the
spin of each boson quantised along its momentum in that
frame~\cite{Durupt:2025wuk}.

The logarithmic negativity is defined as
\begin{align}
    &E_N[\bar\rho] \equiv \log_2||\bar\rho^{T_A}||  \; \textrm{with} \;\;||M|| \equiv \Tr \sqrt{M^\dagger M}\,,
\end{align}
where $\bar\rho^{T_A}$ denotes the partial transpose of the
spin-density matrix with respect to subsystem $A$. The choice
of subsystem is immaterial, since $\bar\rho^{T_B}$ is the
transpose of $\bar\rho^{T_A}$. The logarithmic negativity
vanishes if the partially transposed density matrix is
positive semi-definite and is strictly positive if at least
one of its eigenvalues is negative.
As an entanglement monotone, the logarithmic negativity
provides a quantitative characterisation of entanglement,
with non-zero values unambiguously signalling an entangled
state. Its vanishing, however, does not necessarily imply
separability: entangled states with a positive partial
transpose, known as \acr{PPT} entangled states, also have
zero logarithmic negativity. This follows from the fact that,
for qutrit--qutrit systems, the Peres--Horodecki criterion
provides a necessary but not sufficient condition for
separability.

For qutrit--qutrit systems, we can also compute a lower bound
on the concurrence,
\begin{equation}
    \mathcal{C}_{\textrm{LB}}^2 \equiv 2\max(0, \Tr[\bar\rho^2] - \Tr[\bar\rho_A^2], \Tr[\bar\rho^2] - \Tr[\bar\rho_B^2])\,,
\end{equation}
where $\bar\rho_A = \Tr_B[\bar\rho]$ and
$\bar\rho_B = \Tr_A[\bar\rho]$ are the reduced spin-density
matrices of subsystems $A$ and $B$, respectively, obtained
by tracing over the complementary subsystem.
A non-zero value of this bound certifies entanglement,
whereas a vanishing value does not allow one to establish
whether the system is separable or entangled.
Since $\Tr[\bar\rho^2]>\Tr[\bar\rho_A^2]$ implies that the
partial transpose is not positive semi-definite, the lower
bound on the concurrence can be non-zero only if the
logarithmic negativity is also non-zero. It therefore
provides a weaker criterion for detecting entanglement,
while offering a complementary quantitative characterisation
of the entangled states. A non-zero value of either observable
is sufficient to establish that the two $Z$ bosons are entangled.

These two observables allow us to characterise the entanglement
of the $Z$ pair across phase space and to compare the two
production mechanisms.
Both processes are computed using the \nnpdf{}4.0 \acr{LO}
\acr{PDF} set~\cite{NNPDF:2021njg} with $\alpha_s(m_Z)=0.118$
(\texttt{NNPDF40\_lo\_as\_01180}).
The renormalisation and factorisation scales are set to
the default dynamical scale of \mg{}, corresponding to
$\muR = \muF = m_{ZZ}$ for $gg\to ZZ$ and to the transverse
mass of a $Z$ boson,
$\muR = \muF = \sqrt{m_Z^2+p_{T,Z}^2}$, for $q\bar q\to ZZ$.

\begin{figure}
\centering
\begin{minipage}{.46\linewidth}
  \includegraphics[width=\linewidth]{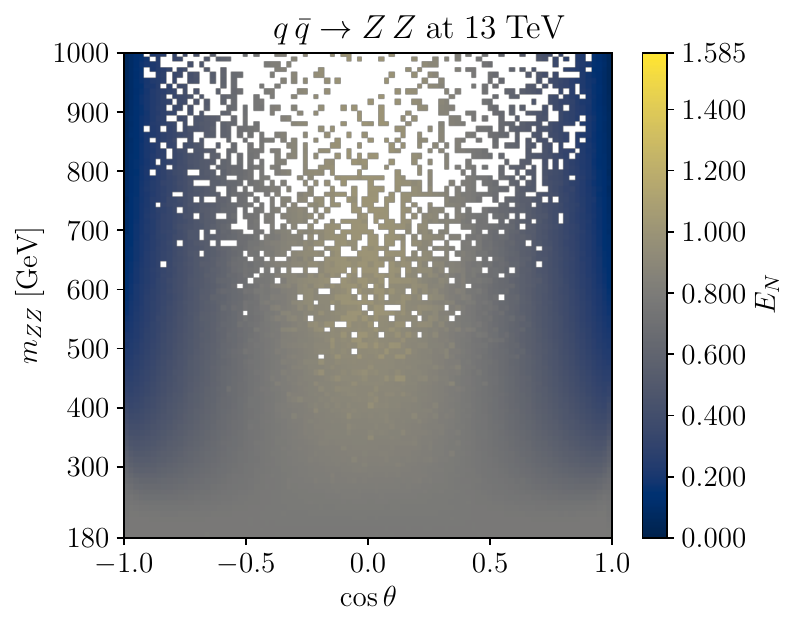}
\end{minipage}
\hspace{.05\linewidth}
\begin{minipage}{.46\linewidth}
  \includegraphics[width=\linewidth]{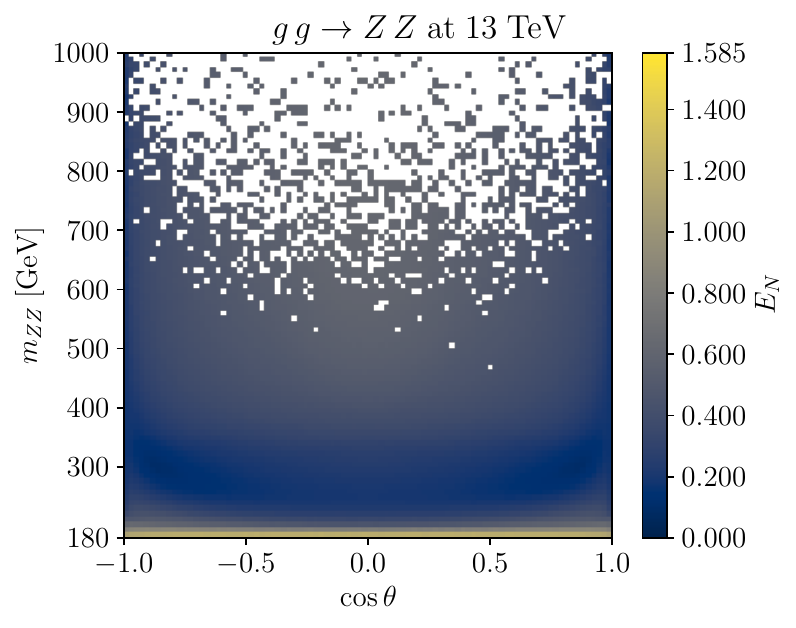}
\end{minipage}
\caption{Logarithmic negativity $E_N$ in the plane
$(\cos\theta, m_{ZZ})$ for the quark-initiated process
$q\bar q \to ZZ$ (left) and the gluon-initiated process
$gg\to ZZ$ (right) at $\sqrt{s} = 13\,\mathrm{TeV}$.
Each plot is based on a sample of $500\,000$ unweighted events.
The logarithmic negativity $E_N$ is computed in each bin from
the bin-averaged density matrix; white bins contain no generated
events. The statistical uncertainty in each bin, estimated using
the bootstrap method, is below $0.01$ for $90\%$ of the bins
with $m_{ZZ}<400\,\mathrm{GeV}$ and below $0.03$ for $90\%$
of the bins with $400<m_{ZZ}<600\,\mathrm{GeV}$
(below $0.025$ and $0.06$, respectively, for
$\mathcal{C}_{\textrm{LB}}$ in \cref{fig_quantum_info_conclb}).
In addition to the statistical uncertainty, sparsely populated
bins are subject to a finite-sample bias due to the non-linear
dependence of the entanglement observables on the density matrix.
For $q\bar q\to ZZ$, this effect leads to an overestimation of
$E_N$ by up to $0.05$ at high $m_{ZZ}$.}
\label{fig_quantum_info_logneg}
\end{figure}

\Cref{fig_quantum_info_logneg} shows the logarithmic negativity
as a function of two kinematic variables, $(\cos\theta, m_{ZZ})$,
where $\theta$ is the production angle (the angle of the first
$Z$ boson with respect to the beam axis in the $ZZ$ rest frame)
and $m_{ZZ}$ is the invariant mass of the $Z$-boson pair.
The left and right panels correspond to the quark-initiated
and gluon-initiated processes, respectively.

For the quark-initiated process, the logarithmic negativity
is strictly positive throughout the phase space considered,
establishing that the two bosons are entangled. In the threshold
region, the logarithmic negativity is $0.77\pm0.01$, independently
of the production angle, indicating substantial entanglement.
In the high-energy region for $\cos\theta \sim 0$, the logarithmic
negativity approaches $1$, the value corresponding to a maximally
entangled state involving two helicity states (the maximum for
a pair of qutrits being $\log_2 3$, reached by a qutrit Bell state).
This behaviour can be understood in terms of the suppression
of the longitudinal polarisation in this kinematic regime.

The gluon-initiated process exhibits a markedly different
entanglement pattern. Although the logarithmic negativity is
also non-zero throughout the phase space considered, its
dependence on $m_{ZZ}$ is much stronger, while its dependence
on the production angle $\theta$ is weaker than in the
quark-initiated channel. In the threshold region
($m_{ZZ} \lesssim 190\,\mathrm{GeV}$), the logarithmic negativity
reaches $1.18\pm0.01$, exceeding the value obtained for the
quark-initiated process. Since this value exceeds $1$, the state cannot be described
as a statistical mixture of states with Schmidt rank at most
two, thus establishing genuinely three-dimensional entanglement. Away from
threshold, the logarithmic negativity decreases rapidly,
reaching a minimum for $m_{ZZ} \approx 250$--$350\,\mathrm{GeV}$,
where the pair is only weakly entangled. It subsequently
increases with the invariant mass, reaching approximately
$0.6$ at $\cos\theta \sim 0$ for
$m_{ZZ} \gtrsim 500\,\mathrm{GeV}$, with smaller values
in the forward and backward regions.

The comparison thus reveals distinct entanglement patterns
for the two production mechanisms. Except in the threshold
region, the logarithmic negativity of the gluon-initiated
contribution is smaller than that of the quark-initiated one
over most of the phase space. The suppression of entanglement
in the intermediate invariant-mass region is reminiscent of
the behaviour observed in the process $gg\to t\bar t$~\cite{Afik:2020onf},
although the state remains entangled in the present case.

\begin{figure}[t]
\centering
\begin{minipage}{.46\linewidth}
  \includegraphics[width=\linewidth]{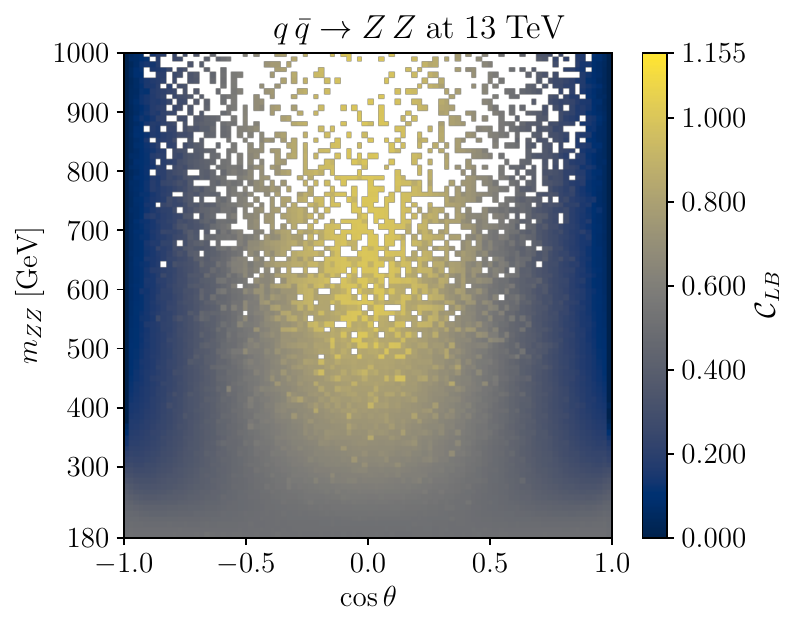}
\end{minipage}
\hspace{.05\linewidth}
\begin{minipage}{.46\linewidth}
  \includegraphics[width=\linewidth]{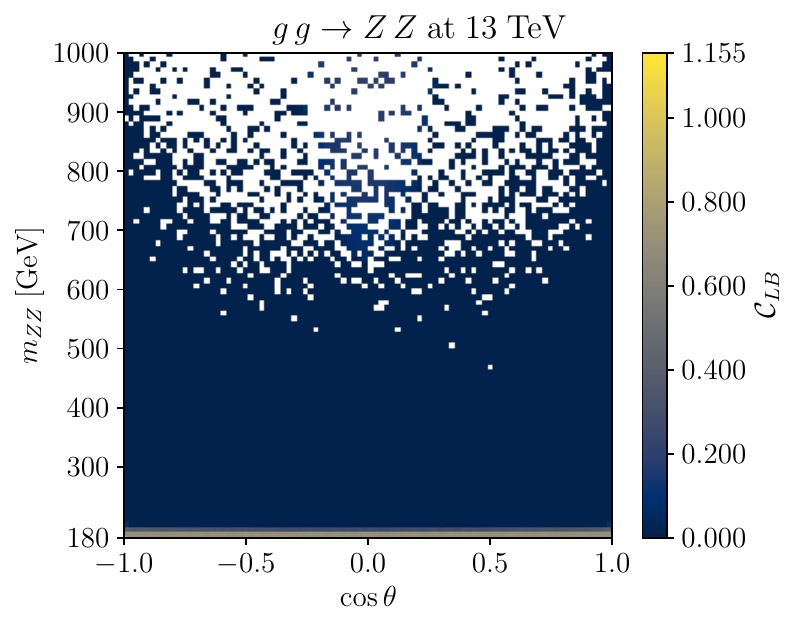}
\end{minipage}
\caption{Same as \cref{fig_quantum_info_logneg}, but for the
lower bound on the concurrence $\mathcal{C}_{\textrm{LB}}$
instead of the logarithmic negativity.}
\label{fig_quantum_info_conclb}
\end{figure}

\Cref{fig_quantum_info_conclb} shows the lower bound on the
concurrence over the same phase space. For the quark-initiated
contribution (left), the distribution exhibits a pattern similar
to that of the logarithmic negativity. For the gluon-initiated
contribution, however, the lower bound on the concurrence is
sizeable only in the threshold region, where it reaches
$0.71\pm0.01$ (compared with $0.50\pm0.01$ for the
quark-initiated process). Away from threshold, it vanishes
over most of the phase space, despite the non-zero values
of the logarithmic negativity. Above
$m_{ZZ}\approx650\,\mathrm{GeV}$, it becomes non-zero again
in a narrow central band, $|\cos\theta|\lesssim0.1$--$0.25$,
where it grows to about $0.2$ at $1\,\mathrm{TeV}$.
Although the band is sparsely populated, $\mathcal{C}_{\textrm{LB}}$ is non-zero in every populated bin,
with a bin-by-bin uncertainty below $0.003$.

Taken together, the two observables reveal markedly different
entanglement patterns for the quark- and gluon-initiated
production mechanisms. Both observables take smaller values
for the gluon-initiated contribution over most of the phase
space, with the notable exception of the threshold region,
where the opposite behaviour is observed.
Although the two production mechanisms cannot be separated
on an event-by-event basis experimentally, their distinct
entanglement patterns can affect the \acr{QI} observables
computed from the combined sample.

This example illustrates how \acr{QI} observables can expose
distinct features of the underlying scattering dynamics,
even for identical final states. Their automated computation
in \mg{} makes such investigations readily accessible for a
wide range of processes, opening new opportunities for the
phenomenological exploration of fundamental interactions.

%% file: sub_upc_pdf.tex
\subsection{Two-photon processes in ultra-peripheral proton and ion collisions}
\label{subsection_upc}
\contributors{Luca Maxia, Hua-Sheng Shao, Lukas Simon}

\paragraph{Motivation}

The study of two-photon ($\gamma\gamma$) processes at high-energy accelerators dates back more than fifty years~\cite{Morgan:1994ip,Whalley:2001mk,Przybycien:2008zz}. It is well established that the electromagnetic field of a relativistic charged particle can be interpreted as a flux of quasi-real photons~\cite{Brodsky:1971ud,Budnev:1975poe}, with photon energies $E_\gamma$ and number densities $N_{\gamma/{\rm Z}}$ scaling with the Lorentz factor $\gamma_{\rm L}$ and the squared charge of the beam particle, $\mathrm{Z}^2$, respectively. Thanks to the high energies and luminosities available at the \acr{BNL} \acr{RHIC}~\cite{Bertulani:2005ru} and the \acr{LHC}~\cite{Baltz:2007kq,deFavereaudeJeneret:2009db}, significant experimental and theoretical progress has been achieved in proton and ion collisions over the past two decades. In particular, studies of $\gamma\gamma$ processes in proton--proton ($pp$), proton--nucleus ($p\mathrm{A}$), and nucleus--nucleus ($\mathrm{AA}$) \acrpl{UPC} have substantially enriched the \acr{LHC} physics programme, contributing both to searches for \acr{BSM} phenomena and to precision tests of the \acr{SM}, for example through light-by-light scattering~\cite{ATLAS:2017fur,CMS:2018erd,ATLAS:2019azn}, $\gamma\gamma\to\tau^+\tau^-$~\cite{ATLAS:2022ryk,CMS:2024qjo,CMS:2026kdc} and photon-induced $W^+W^-$ production~\cite{ATLAS:2020iwi}; a more complete list can be found in ref.~\cite{Shao:2025bma}.

Due to this interest, two-photon processes have been automated in \mgamc{}: \acr{LO} event generation for both tree-level and loop-induced processes in ref.~\cite{Shao:2022cly}, subsequently extended to \acr{NLO} \acr{QCD} and \acr{EW} corrections in ref.~\cite{Shao:2025bma}. \mg\ inherits these features, and the photon fluxes of the \gammaupc\ library on which they rely (described below) can also be used with \madspace{} (\cref{subsection_madspace}). Since the effective photon--photon luminosity does not factorise into two beam densities, \madspace{} computes it once per beam setup with \gammaupc, tabulates it as a function of the momentum fractions of the two photons, and interpolates this table during the integration. With \gammaupc\ {\tt v2.0} (see below), the tabulation takes only a few seconds, also for nuclei. When no \madnis{} training is triggered, the event generation with \madspace{} is faster than with \madevent{} by a factor 1.2 to 4, depending on the process. The photon--photon fusion cross sections computed in refs.~\cite{Shao:2022cly,Shao:2025bma} are fully inclusive with respect to possible additional electromagnetic excitations of the colliding nuclei, which may result in subsequent nuclear de-excitations accompanied by very forward neutron emission. However, events with different neutron multiplicities can be experimentally distinguished using \acrpl{ZDC}~\cite{ALICE:1999edx,Adler:2000bd,Grachov:2006ke,White:2010zzd}, thereby helping to suppress non-exclusive backgrounds. This selection has been available at \acr{LO} since refs.~\cite{Crepet:2024dvv,Crepet:2026}, and its extension to \acr{NLO} is one of the new features presented here. Dedicated event generators for some processes at \acr{LO} also exist, such as \texttt{STARlight}~\cite{Klein:2016yzr} and \texttt{SuperChic}~\cite{Harland-Lang:2020veo}, and \acr{NLO} \acr{EW} corrections to two-photon processes in \acrpl{UPC} have recently been automated in \sherpa{} as well~\cite{Krauss:2026dnq}.

\paragraph{Formalism}

Under collinear factorisation and within the \acr{EPA}~\cite{Fermi:1924tc,vonWeizsacker:1934nji,Williams:1934ad}, the cross section for producing a final state $X$ via photon--photon fusion in a \acr{UPC} of hadrons A$_1$ and A$_2$, with charges $\mathrm{Z}_{1,2}$, in which hadron $\mathrm{A}_k$ ($k=1,2$) emits $i_k$ forward neutrons and is left in the state $\mathrm{A}_k^{(i_k{\rm n})}$ ($i_k$ may also denote an inclusive class, such as $\geq 1$), denoted as $\mathrm{A}_1\; \mathrm{A}_2\,\xrightarrow{\gamma\gamma} \mathrm{A}_1^{(i_1{\rm n})} \; X \; \mathrm{A}_2^{(i_2{\rm n})}$, factorises as
\begin{equation}
\sigma(\mathrm{A}_1\; \mathrm{A}_2\,\xrightarrow{\gamma\gamma} \mathrm{A}_1^{(i_1{\rm n})} \; X \; \mathrm{A}_2^{(i_2{\rm n})})=
\int \frac{\mathrm{d}E_{\gamma_1}}{E_{\gamma_1}} \frac{\mathrm{d}E_{\gamma_2}}{E_{\gamma_2}} \, \frac{\mathrm{d}^2N^{({\rm A}_1{\rm A}_2,i_1i_2)}_{\gamma_1/{\rm Z}_1,\gamma_2/{\rm Z}_2}}{\mathrm{d}E_{\gamma_1}\mathrm{d}E_{\gamma_2}} \sigma_{\gamma\gamma\to X}(W_{\gamma\gamma}=2\sqrt{E_{\gamma_1}E_{\gamma_2}})\,,
\label{eq_upc_pdf_two-photon}
\end{equation}
where $\sigma_{\gamma\gamma\to X}$ is the partonic cross section. The effective photon--photon luminosity,
\begin{equation}
\begin{aligned}
&\frac{\mathrm{d}^2N^{({\rm A}_1{\rm A}_2,i_1i_2)}_{\gamma_1/{\rm Z}_1,\gamma_2/{\rm Z}_2}}{\mathrm{d}E_{\gamma_1}\mathrm{d}E_{\gamma_2}}\\
&\quad =  \int{\mathrm{d}^2\pmb{b}_1\mathrm{d}^2\pmb{b}_2\,P_{i_1i_2}(|\pmb{b}_1-\pmb{b}_2|)\,P_{\rm no\,inel}(|\pmb{b}_1-\pmb{b}_2|)\,N_{\gamma_1/{\rm Z}_1}(E_{\gamma_1},|\pmb{b}_1|)N_{\gamma_2/{\rm Z}_2}(E_{\gamma_2},|\pmb{b}_2|)}\,,\label{eq_upc_pdf_2photonintegral}
\end{aligned}
\end{equation}
is obtained from the convolution of the photon number densities $N_{\gamma_1/{\rm Z}_1}(E_{\gamma_1},|\pmb{b}_1|)$ and $N_{\gamma_2/{\rm Z}_2}(E_{\gamma_2},|\pmb{b}_2|)$, the numbers of photons per unit transverse area and per unit $\ln E_\gamma$, evaluated at impact parameters $\pmb{b}_{1,2}$ relative to the centres of hadrons A$_1$ and A$_2$. With this normalisation, the left-hand side denotes, as in ref.~\cite{Shao:2022cly}, the luminosity per unit $\ln E_{\gamma_1}$ and $\ln E_{\gamma_2}$. The factor $P_{\rm no\,inel}(|\pmb{b}_1-\pmb{b}_2|)$ accounts for the probability of no inelastic hadronic interaction between the two hadrons, while $P_{i_1i_2}(|\pmb{b}_1-\pmb{b}_2|)$ denotes the probability of emitting $i_1$ and $i_2$ forward neutrons along the beam directions. This probability vanishes when $i_k$ exceeds the number of neutrons $\mathrm{A}_k-\mathrm{Z}_k$ of hadron $\mathrm{A}_k={}^{{\rm A}_k}_{{\rm Z}_k}\mathrm{X}_k$, since $\mathrm{A}_k^{(i_k{\rm n})}={}^{{\rm A}_k-i_k}_{~~~~{\rm Z}_k}\mathrm{X}_k+i_k\,{}^1_0\mathrm{n}$.

The \gammaupc\ code, a standalone library shipped with \mgamc\ since version 3.5.0 and with \mg, provides two types of elastic (coherent) photon fluxes as functions of the impact parameter, based on the \acr{EDFF} or on the \acr{ChFF}, for both protons and nuclei (eqs.~(11) and (13) of ref.~\cite{Shao:2022cly}). The \acr{ChFF} flux is generally preferred for at least two reasons. First, the \acr{EDFF} photon number density diverges at small impact parameters, requiring an arbitrary cutoff (typically $b=|\pmb{b}|\gtrsim R_{\rm A}$, where $R_{\rm A}$ is the nuclear radius) to regulate the integral in \cref{eq_upc_pdf_2photonintegral}. By contrast, the \acr{ChFF} flux remains finite for all values of $b$, making it more realistic. Second, cross sections computed with the \acr{ChFF} photon flux show better agreement with the measurements of di-lepton production, as shown for $\gamma\gamma\to e^+e^-$ in ref.~\cite{CMS:2024bnt} and for $\gamma\gamma\to \mu^+\mu^-$ in ref.~\cite{Shao:2024dmk}. For these reasons, the \acr{ChFF} flux is used throughout this section. The modelling of $P_{\rm no\,inel}(|\pmb{b}_1-\pmb{b}_2|)$ follows standard opacity (optical density) or eikonal formulations~\cite{Glauber:1970jm}.

Assuming that the two nuclear breakups occur independently, the probability for a photonuclear final state with neutron multiplicities $i_1$ and $i_2$ can be factorised as
\begin{equation}
P_{i_1i_2}(|\pmb{b}_1-\pmb{b}_2|)=P_{1,i_1{\rm n}}(|\pmb{b}_1-\pmb{b}_2|)P_{2,i_2{\rm n}}(|\pmb{b}_1-\pmb{b}_2|)\,.
\end{equation}
Multiple Coulomb excitations are treated as independent excitation processes and are therefore described by a Poisson distribution,
\begin{equation}
\mathcal{P}(n;\bar{n})=\frac{\bar{n}^n e^{-\bar{n}}}{n!}\,,
\end{equation}
where $\bar{n}$ denotes the mean number of excitation events. For hadron $\mathrm{A}_k$ at impact parameter $b$, this mean number, $\bar{n}_k(b)$, is the single-excitation probability, obtained by convolving the photon flux of the other hadron, $N_{\gamma/{\rm Z}_{3-k}}(E_\gamma,b)$, with the photon-absorption cross sections $\sigma_{\gamma {\rm A}_k\to {\rm A}_k^{(j{\rm n})}}(E_\gamma)$ for the emission of exactly $j\geq 1$ neutrons, which are determined from experimental data. The probability $P_{k,i_k{\rm n}}(b)$ of emitting exactly $i_k$ neutrons then follows from the corresponding compound Poisson distribution, which sums over all the combinations of excitations whose neutron numbers add up to $i_k$, while the probability of no emission, $P_{k,0{\rm n}}(b)=\exp[-\bar{n}_k(b)]$, is the analogue of the Sudakov form factor of \cref{eq_mlm_sudakov}. Summed over all $i_k\geq0$, the probabilities $P_{k,i_k{\rm n}}(b)$ add up to one, so that unitarity is explicitly satisfied; the full expressions can be found in ref.~\cite{Crepet:2026}. Since the photon-absorption cross sections must be taken from data, the non-inclusive treatment of neutron emissions has been implemented in \gammaupc\ since version {\tt v1.8}~\cite{Crepet:2026} for the nuclear species ${}^{208}_{~82}\mathrm{Pb}$, ${}^{197}_{~79}\mathrm{Au}$ and ${}^{16}_{~8}\mathrm{O}$ only, with the neutron-multiplicity channels $i_k\in \left\{\geq0,0,\geq 1, 1,2,3,4\right\}$, where $i_k$ cannot take the values $3$ or $4$ for $\mathrm{A}_k={}^{16}_{~8}\mathrm{O}$. For inclusive neutron emissions, on the other hand, $42$ nuclear species are implemented, which effectively cover all relevant cases in high-energy experiments.

A new feature of \mg\ is version {\tt v2.0} of \gammaupc, whose integration engine computes the effective photon--photon luminosity of \cref{eq_upc_pdf_2photonintegral} much faster and more precisely than {\tt v1.8}. In \gammaupc\ {\tt v1.8}, the luminosity is tabulated on a two-dimensional grid of photon energies, and the integral over the impact parameters is evaluated anew at each grid node by a fixed product quadrature. Every integration job of a run builds the same grid, which takes several minutes per job in nucleus--nucleus collisions, so that this tabulation dominates the run time. Version {\tt v2.0} exploits the fact that the hadronic factors $P_{i_1i_2}$ and $P_{\rm no\,inel}$ depend on the impact parameters only, and not on the photon energies. After the integration over the overall azimuthal angle, \cref{eq_upc_pdf_2photonintegral} takes the kernel-factorised form
\begin{equation}
\begin{aligned}
\frac{\mathrm{d}^2N^{({\rm A}_1{\rm A}_2,i_1i_2)}_{\gamma_1/{\rm Z}_1,\gamma_2/{\rm Z}_2}}{\mathrm{d}E_{\gamma_1}\mathrm{d}E_{\gamma_2}}&=2\pi\int\mathrm{d}\ln b_1\,\mathrm{d}\ln b_2\;W_1(E_{\gamma_1},b_1)\,\Phi_{i_1i_2}(b_1,b_2)\,W_2(E_{\gamma_2},b_2)\,,\\
\Phi_{i_1i_2}(b_1,b_2)&=\int_0^{2\pi}\mathrm{d}\phi\;P_{i_1i_2}(b_{12})\,P_{\rm no\,inel}(b_{12})\,,
\end{aligned}
\label{eq_upc_pdf_kernel}
\end{equation}
where $b_k=|\pmb{b}_k|$, $b_{12}=(b_1^2+b_2^2-2b_1b_2\cos\phi)^{1/2}$, and $W_k(E_{\gamma_k},b_k)=b_k^2\,N_{\gamma_k/{\rm Z}_k}(E_{\gamma_k},b_k)$. The kernel $\Phi_{i_1i_2}$ is computed only once per beam setup, with an adaptive quadrature that follows the edges of $P_{\rm no\,inel}$ and covers all impact parameters without truncation, and it is projected onto Lagrange polynomials on fixed grids in $\ln b_1$ and $\ln b_2$. The luminosity on the whole grid of photon energies then reduces to a product of three matrices, built from the kernel and from the photon number densities $W_k$ tabulated on the same grids, the \acr{ChFF} densities being computed exactly in impact-parameter space. For lead--lead collisions with the \acr{ChFF} flux, the grid is built in about $2\,\mathrm{s}$ instead of $530\,\mathrm{s}$ with {\tt v1.8}, and in less than half a second for protons. The neutron-tagged luminosities, through $P_{i_1i_2}$, and the proton--nucleus ones are computed by the same engine. At the same time, the luminosity becomes several orders of magnitude more precise: compared with an independent brute-force integration, the new engine agrees to better than $10^{-7}$ on the grid nodes in $pp$, $p\mathrm{A}$ and $\mathrm{AA}$ collisions, while the deviations of {\tt v1.8} reach about $1\%$ in lead--lead and $20\%$ in oxygen--oxygen collisions with the \acr{ChFF} flux. In addition, \gammaupc\ {\tt v2.0} comes with a new caching system: the first integration job of a run builds the grid and writes it to a file in the process directory, keyed by the beam setup, while the other jobs wait for this file and read it. The grid is thus built once per run instead of once per job, and it is reused by any later run with the same beams. \Cref{tab_upc_pdf_timing} compares the two versions at \acr{LO} for $\gamma\gamma\to\mu^+\mu^-$ and $\gamma\gamma\to\tau^+\tau^-$ in lead--lead collisions at a nucleon--nucleon centre-of-mass energy $\sqrt{s_{\rm NN}}=5.02\,\mathrm{TeV}$, and for $\gamma\gamma\to W^+W^-$ and $\gamma\gamma\to t\bar{t}$ in proton--proton collisions at $\sqrt{s}=13\,\mathrm{TeV}$. Each run generates $10^4$ unweighted events and is timed without the compilation on an Apple M3 laptop with 8 cores. The cross sections obtained with the two versions are compatible within the statistical uncertainties, while the run time is reduced by more than a factor 400 in lead--lead collisions, where a run with {\tt v2.0} takes only a few seconds instead of about 40\,min, and by about a factor 20 in proton--proton collisions.

\begin{table}[t]
\centering
\renewcommand{\arraystretch}{1.2}
\tabcolsep=2.2mm
\vspace{0.2cm}
\begin{tabular}{l?l?c?c?c?c?c}
\toprule
\multirow{2}{*}{collision} & \multirow{2}{*}{process} & \multicolumn{2}{c?}{$\sigma_{\rm LO}$} & \multicolumn{3}{c}{wall time} \\
 & & {\tt v1.8} & {\tt v2.0} & {\tt v1.8} & {\tt v2.0} & cached \\
\midrule
PbPb & $\gamma\gamma\to\mu^+\mu^-$ & $43.10(12)\,\mu\mathrm{b}$ & $43.07(13)\,\mu\mathrm{b}$ & $2\,451\,\mathrm{s}$ & $4.7\,\mathrm{s}$ & $2.9\,\mathrm{s}$ \\
$5.02\,\mathrm{TeV}$ & $\gamma\gamma\to\tau^+\tau^-$ & $1\,133.7(2.1)\,\mu\mathrm{b}$ & $1\,133.6(2.1)\,\mu\mathrm{b}$ & $2\,384\,\mathrm{s}$ & $5.5\,\mathrm{s}$ & $3.1\,\mathrm{s}$ \\
\midrule
$pp$ & $\gamma\gamma\to W^+W^-$ & $67.37(13)\,\mathrm{fb}$ & $67.40(13)\,\mathrm{fb}$ & $74.8\,\mathrm{s}$ & $3.8\,\mathrm{s}$ & $3.3\,\mathrm{s}$ \\
$13\,\mathrm{TeV}$ & $\gamma\gamma\to t\bar{t}$ & $0.22534(37)\,\mathrm{fb}$ & $0.22539(37)\,\mathrm{fb}$ & $71.9\,\mathrm{s}$ & $3.5\,\mathrm{s}$ & $3.1\,\mathrm{s}$ \\
\bottomrule
\end{tabular}
\caption{Comparison between \gammaupc\ {\tt v1.8} in \mgamc\ and {\tt v2.0} in \mg\ for four \acr{LO} processes in lead--lead collisions at $\sqrt{s_{\rm NN}}=5.02\,\mathrm{TeV}$ and in proton--proton collisions at $\sqrt{s}=13\,\mathrm{TeV}$, computed using the \acr{ChFF} $\gamma$ fluxes and the default parameters of the \texttt{sm} model. The muons are required to satisfy $p_T(\mu^\pm)>4\,\mathrm{GeV}$, $|\eta(\mu^\pm)|<2.4$ and $m_{\mu^+\mu^-}>10\,\mathrm{GeV}$, and no cut is applied to the other final states. The times are those of a run of $10^4$ unweighted events, excluding the compilation. The last column shows the time of a second run with {\tt v2.0}, which reads the grid cached by the first one. Numbers in parentheses indicate statistical uncertainties from the numerical integrations, which may affect the last decimal places.\label{tab_upc_pdf_timing}}
\end{table}

\paragraph{\acr{NLO} computations}

In \acr{NLO} \acr{EW} calculations, there are three main issues specific to two-photon \acr{UPC} processes that need to be addressed, in contrast to inclusive processes in proton--proton collisions~\cite{Frederix:2018nkq}. First, due to their very small virtualities, the initial photons should be treated as long-distance photons. This motivates the adoption of a hybrid $\alpha$ renormalisation scheme, similar to that used in ref.~\cite{Pagani:2021iwa} for isolated photons in final states. Second, since the initial-state particles can only be photons, the \acr{FKS} counterterms for the \acr{IR} divergences~\cite{Frixione:1995ms,Frixione:1997np,Frederix:2009yq} need to be modified to veto any initial-state splitting $f\to\gamma f$, through which an incoming massless charged fermion $f$ would provide the photon. Third, for processes containing at least one jet at \acr{LO}, a dedicated \acr{EW} \acr{PDF} counterterm (cf.\@ eq.~(2.4) of ref.~\cite{Shao:2025bma}) is introduced to cancel the initial-state collinear divergence associated with the splitting $\gamma\to f\bar{f}$. With these modifications, fixed-order \acr{NLO} calculations, both in \acr{QCD} and in \acr{EW}, are available for arbitrary $\gamma\gamma$ processes in \acrpl{UPC}, while \acr{NLO}+\acr{PS} simulations in \acr{QCD} are available for processes without jets at the Born level. The \acr{NLO} predictions of \gammaupc\ have already been confronted with data in the CMS measurement of $\gamma\gamma\to\tau^+\tau^-$ in PbPb \acrpl{UPC}~\cite{CMS:2026kdc}.

\paragraph{Illustrative results}

We consider the following two \acr{UPC} two-photon processes:
\begin{eqnarray}
{}^{208}_{~82}\mathrm{Pb}{}^{208}_{~82}\mathrm{Pb} &\xrightarrow{\gamma\gamma}& {}^{208}_{~82}\mathrm{Pb}^{(*)}\,\tau^+\tau^-\, {}^{208}_{~82}\mathrm{Pb}^{(*)}\,,\label{eq_upc_pdf_ditau}\\
pp &\xrightarrow{\gamma\gamma}& p\, \mu^+\mu^-\nu_\mu \bar{\nu}_\mu\,p\,,\label{eq_upc_pdf_WW}
\end{eqnarray}
where the superscript $(*)$ indicates that the lead nuclei may be left in an excited state that decays by emitting forward neutrons: ${}^{208}_{~82}\mathrm{Pb}^{(*)}$ stands for any ${}^{208}_{~82}\mathrm{Pb}^{(i_k{\rm n})}$ with $i_k\geq 0$, the neutron categories being selected through the choice of $(i_1,i_2)$ below.
The setup follows ref.~\cite{Shao:2025bma}: the hybrid $\alpha$ renormalisation scheme mentioned above, with $\alpha(0)=1/137.036$ for the couplings of the initial-state photons and $G_\mu=1.16639\times 10^{-5}\,\mathrm{GeV}^{-2}$ for the short-distance ones; $m_W=80.3692\,\mathrm{GeV}$, $m_Z=91.1880\,\mathrm{GeV}$, $m_H=125.20\,\mathrm{GeV}$, $m_t=172.57\,\mathrm{GeV}$ and $m_\tau=1.77693\,\mathrm{GeV}$, the electron and the muon being massless, as are the charm and bottom quarks in the second process; the renormalisation scale $\muR=\HT/2$, there being no factorisation-scale dependence for the two processes considered here; and the \acr{ChFF} photon fluxes of \gammaupc. The widths are set to zero, except for the second process, which is computed in the complex-mass scheme with $\Gamma_W=2.085\,\mathrm{GeV}$ and $\Gamma_Z=2.4955\,\mathrm{GeV}$.

\begin{figure}[htbp]
    \centering
    \begin{subfigure}{0.49\textwidth}
        \centering
        \includegraphics[width=\textwidth]{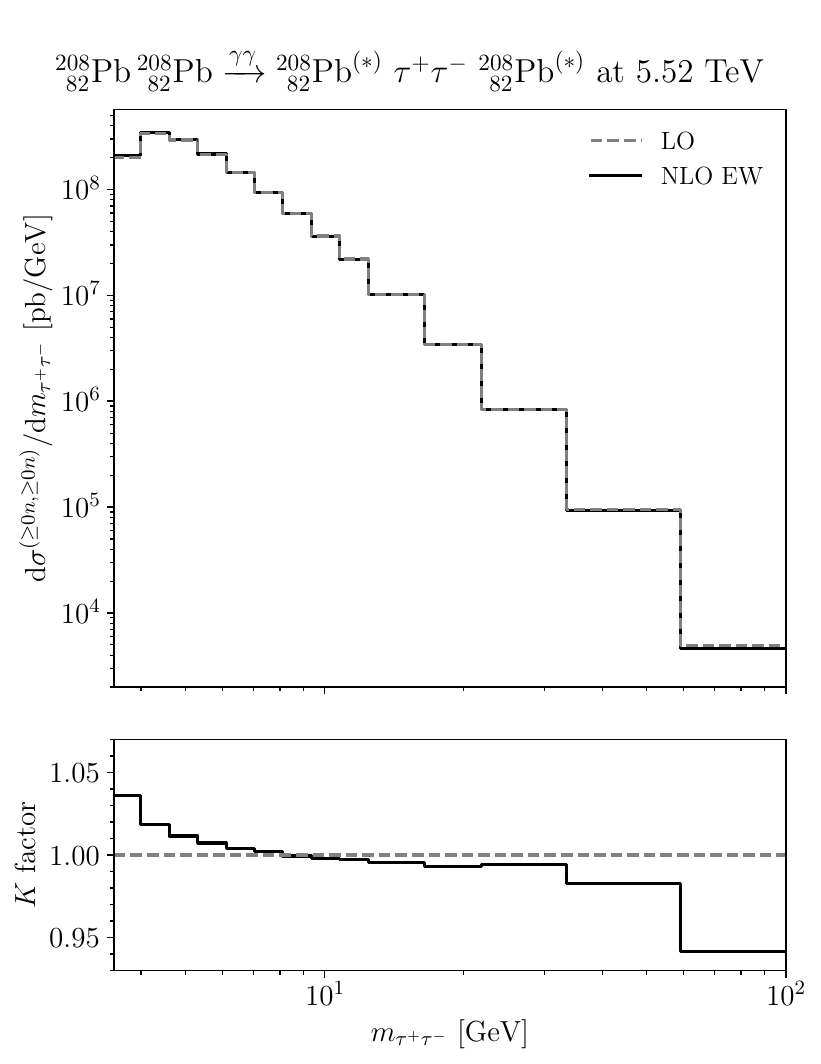}
        \caption{Di-tau invariant mass}
        \label{fig_upc_pdf_mll_1}
    \end{subfigure}
    \hfill
    \begin{subfigure}{0.49\textwidth}
        \centering
        \includegraphics[width=\textwidth]{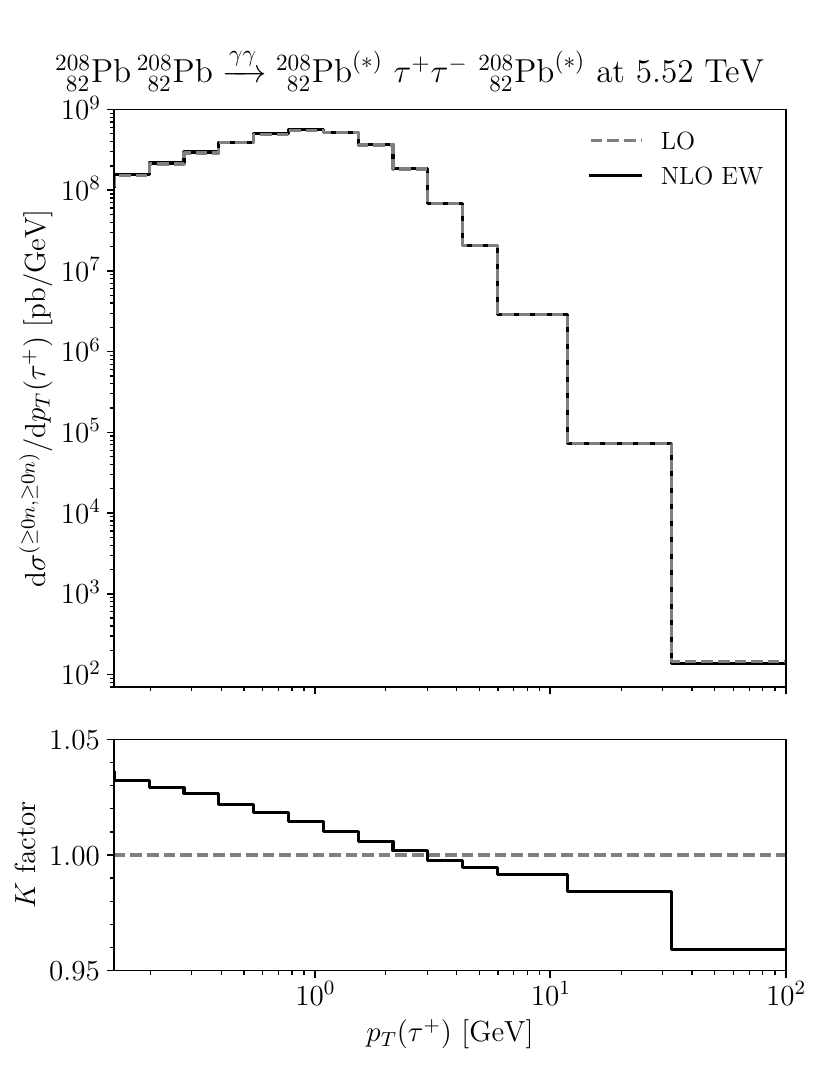}
        \caption{Transverse momentum of $\tau^+$}
        \label{fig_upc_pdf_pT_1}
    \end{subfigure}\\
    \begin{subfigure}{0.49\textwidth}
        \centering
        \includegraphics[width=\textwidth]{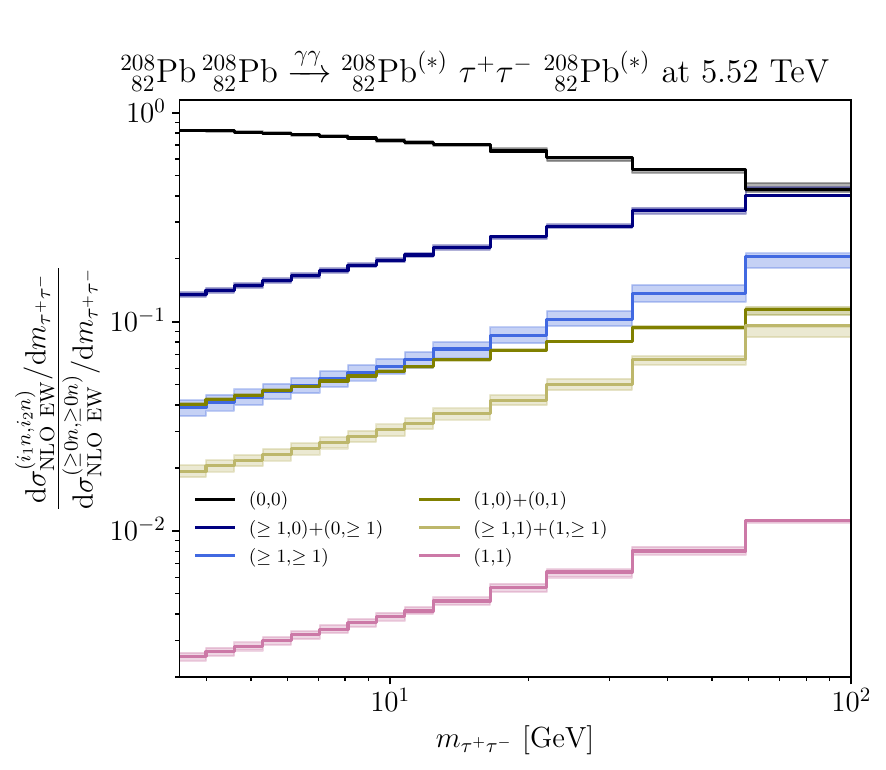}
        \caption{Di-tau invariant mass}
        \label{fig_upc_pdf_mll_2}
    \end{subfigure}
    \hfill
    \begin{subfigure}{0.49\textwidth}
        \centering
        \includegraphics[width=\textwidth]{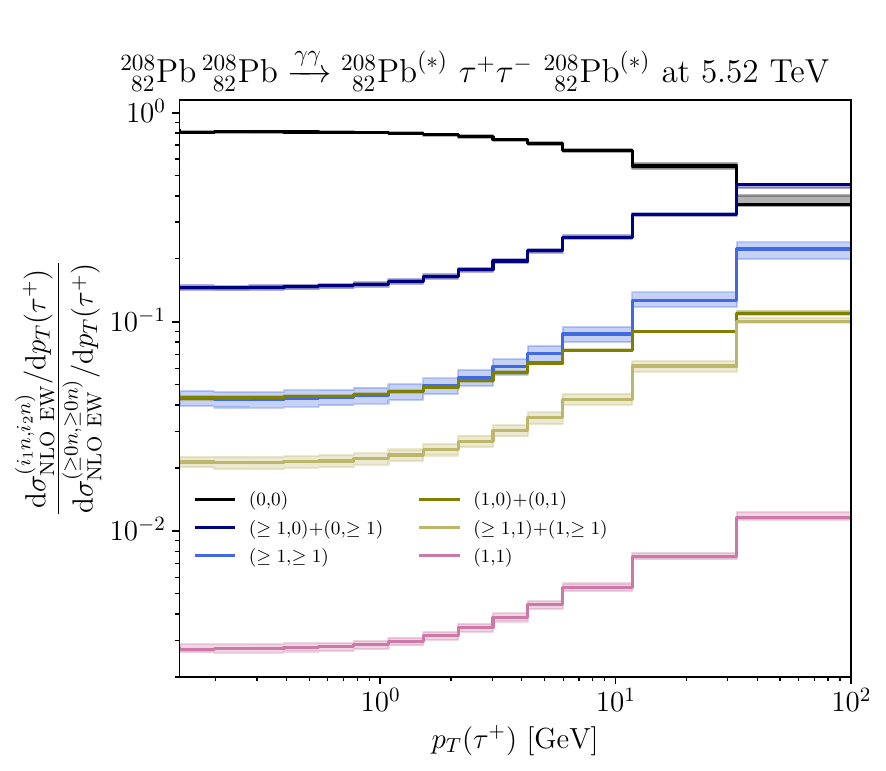}
        \caption{Transverse momentum of $\tau^+$}
        \label{fig_upc_pdf_pT_2}
    \end{subfigure}
    \caption{Distributions of the di-tau invariant mass (left) and the transverse momentum of $\tau^+$ (right) for the process ${}^{208}_{~82}\mathrm{Pb}{}^{208}_{~82}\mathrm{Pb} \xrightarrow{\gamma\gamma} {}^{208}_{~82}\mathrm{Pb}^{(*)}\,\tau^+\tau^-\, {}^{208}_{~82}\mathrm{Pb}^{(*)}$ at $\sqrt{s_{\rm NN}} = 5.52\,\mathrm{TeV}$. The upper panels show the absolute differential cross sections and $K$-factors for the $(i_1,i_2)=(\geq 0,\geq 0)$ selection, while the lower panels display the probabilities for the different neutron categories. The bands in the lower panels represent the uncertainties of the nuclear photon-absorption cross sections.}
    \label{fig_upc_pdf_lead}
\end{figure}

For di-tau production in lead--lead collisions, \cref{eq_upc_pdf_ditau}, we study the production rates in the non-inclusive neutron categories at the nominal \acr{LHC} energy $\sqrt{s_{\rm NN}}=5.52\,\mathrm{TeV}$. The tau lepton is defined as a bare lepton with its non-zero physical mass, and no kinematic cut is applied. The total cross sections for the seven neutron categories,
\begin{equation}
\begin{aligned}
(i_1,i_2)\in \bigg\{&(\geq 0,\geq 0), (0,0), (\geq 1,\geq 1), (\geq 1, 0)+(0, \geq 1),\\
&(1,1), (1,0)+(0,1), (1,\geq 1)+(\geq 1,1)\bigg\}\,,
\end{aligned}
\end{equation}
are reported in \cref{tab_upc_pdf_ditau}, where the sum of two categories denotes the sum of their cross sections, so that $(1,1)$ is counted twice in $(1,\geq 1)+(\geq 1,1)$.
The inclusive-neutron cross section, $(i_1,i_2)=(\geq 0,\geq 0)$, is above $1\,000\,\mu\mathrm{b}$; this inclusive case was computed in ref.~\cite{Shao:2025bma}, with $1\,162.8(4)\,\mu\mathrm{b}$ at \acr{LO} and $1\,174.2(4)\,\mu\mathrm{b}$ at \acr{NLO} \acr{EW}, in agreement with the present results within the statistical uncertainties. The large cross section in lead--lead collisions stems from the $\mathrm{Z}^4\approx 4.5\times 10^7$ enhancement factor of the coherent two-photon flux. Among the various neutron categories, the 0n0n ($(i_1,i_2)=(0,0)$) category accounts for $79\%$ of the total di-tau cross section, while Xn0n ($(i_1,i_2)=(\geq 1,0)+(0,\geq 1)$) contributes $16\%$, and XnXn ($(i_1,i_2)=(\geq 1,\geq 1)$) accounts for the remaining $5\%$. The $K$-factor is almost independent of the neutron category, as expected. The \acr{NLO} \acr{EW} corrections increase the \acr{LO} cross sections by around $1\%$. The quoted uncertainties in the table for $(i_1,i_2)\neq (\geq 0,\geq 0)$ originate from the uncertainties of the nuclear photon-absorption cross sections~\cite{Crepet:2026}. They range from about $1\%$ for the $(0,0)$ category to $9\%$ for the $(\geq1,\geq1)$ one. The \acr{LO} cross sections of \cref{tab_upc_pdf_ditau} are reproduced by \madspace{} within the statistical uncertainties in all seven neutron categories, which validates the port of the photon fluxes.
\Cref{fig_upc_pdf_lead} shows the distributions of the di-tau invariant mass and of the transverse momentum of $\tau^+$. Since the $K$-factors are almost independent of the neutron category, we only show the absolute differential cross sections and the $K$-factors for the inclusive neutron selection in the upper panels. The \acr{NLO} \acr{EW} corrections to the differential cross sections are at the per cent level and can reach around $-5\%$ in the tails of the distributions. The lower panels of \cref{fig_upc_pdf_lead} show the differential probabilities for the various neutron categories. The 0n0n probability decreases with $m(\tau^+\tau^-)$ and $p_T(\tau^+)$, while the probabilities for the other categories increase with these two quantities. This behaviour can be understood from the fact that lower-energy initial-state photons probe larger $|\pmb{b}_1-\pmb{b}_2|$ values, making nuclear excitation less likely.

\begin{figure}[htbp]
    \centering
    \begin{subfigure}{0.49\textwidth}
        \centering
        \includegraphics[width=\textwidth]{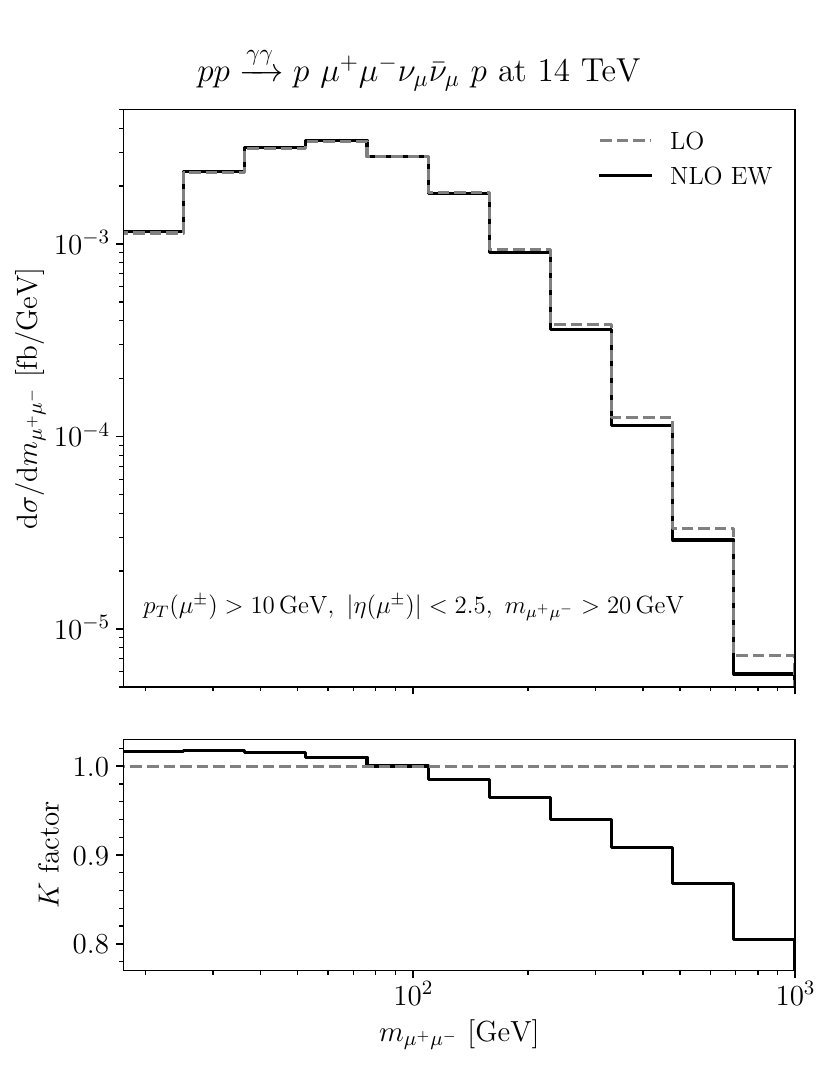}
        \caption{Di-muon invariant mass}
        \label{fig_upc_pdf_dimuondineutrino_plot1}
    \end{subfigure}
    \hfill
    \begin{subfigure}{0.49\textwidth}
        \centering
        \includegraphics[width=\textwidth]{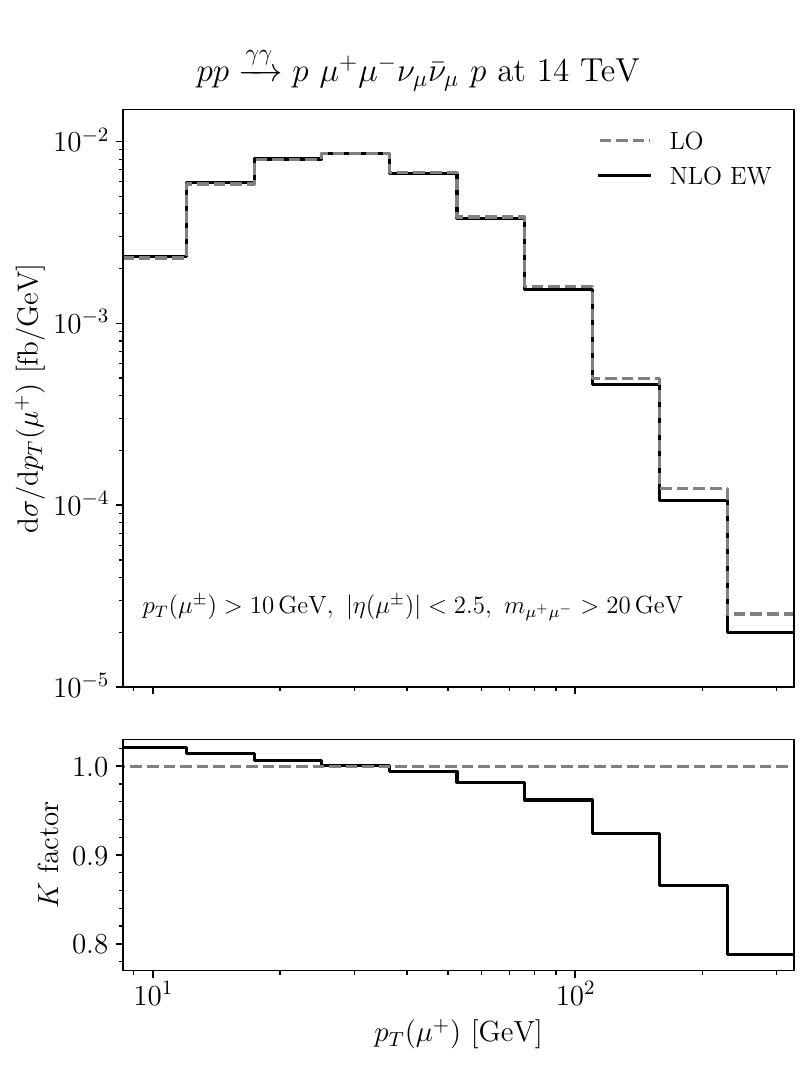}
        \caption{Transverse momentum of $\mu^+$}
        \label{fig_upc_pdf_dimuondineutrino_plot2}
    \end{subfigure}
    \caption{Distributions of the di-muon invariant mass (left) and the transverse momentum of $\mu^+$ (right) for the process $pp\xrightarrow{\gamma\gamma} p\, \mu^+\mu^-\nu_\mu \bar{\nu}_\mu\,p$ at $\sqrt{s} = 14\,\mathrm{TeV}$.}
    \label{fig_upc_pdf_dimuondineutrino}
\end{figure}

The second process, \cref{eq_upc_pdf_WW}, two-muon-two-neutrino production in proton--proton \acrpl{UPC}, is dominated by the production of two on-shell $W$ bosons, as is the muon-electron-two-neutrino final state studied in ref.~\cite{Shao:2025bma}. The same-flavour final state, however, receives additional contributions, such as single-$Z$-boson production, which interfere with the $W$-pair ones. To the best of our knowledge, its complete \acr{NLO} \acr{EW} cross section in \acrpl{UPC} is computed here for the first time, earlier calculations having considered the photon-initiated channel of inclusive $pp$ collisions~\cite{Kallweit:2017khh} or on-shell $W$-boson pairs with \acr{LO} decays in \acrpl{UPC}~\cite{Jiang:2026dei}. Since the muon mass is set to zero, fiducial cuts are imposed on the final-state particles: the muons are dressed with the photons within $\Delta R_{\mu\gamma}<0.1$, and the dressed muons are required to satisfy $p_T(\mu^\pm)>10\,\mathrm{GeV}$, $|\eta(\mu^\pm)|<2.5$, and $m_{\mu^+\mu^-}>20\,\mathrm{GeV}$. The fiducial phase-space-integrated cross sections at three \acr{LHC} energies, $\sqrt{s}=13$, $13.6$, and $14\,\mathrm{TeV}$, are presented in \cref{tab_upc_pdf_twomuontwoneutrinoxs}. The fiducial cross sections are somewhat smaller than their muon-electron-two-neutrino counterparts~\cite{Shao:2025bma}, which might be attributed to the same-flavour charged-lepton invariant-mass cut. The \acr{NLO} \acr{EW} corrections reduce the \acr{LO} cross sections by around $1.5\%$. The distributions of the di-muon invariant mass and of the transverse momentum of $\mu^+$ at $\sqrt{s}=14\,\mathrm{TeV}$ are shown in \cref{fig_upc_pdf_dimuondineutrino}. Negative \acr{EW} Sudakov effects are observed in the tails.

\begin{table}[t]
\centering
\renewcommand{\arraystretch}{1.4}
\vspace*{0.2cm}
\tabcolsep=3.5mm
\vspace{0.2cm}
\begin{tabular}{l?c?c?c}
\toprule
\multirow{2}{*}{$(i_1,i_2)$}
& \multicolumn{3}{c}{\gammaupc+\mg} \\
& $\sigma_{\rm LO}$ & $\sigma_{{\rm NLO}\ {\rm EW}}$ & $\sigma_{{\rm NLO}\ {\rm EW}}/\sigma_{\rm LO}$ \\
\midrule
$(\geq0,\geq0)$& $1\,163.1(4)\,\mu\mathrm{b}$& $1\,174.4(4)\,\mu\mathrm{b}$& $1.010(1)$ \\
$(0,0)$& $913.9(3)^{+9.7}_{-9.0}\,\mu\mathrm{b}$& $923.0(3)^{+9.9}_{-9.1}\,\mu\mathrm{b}$& $1.010(1)$ \\
$(\geq1,0)+(0,\geq1)$& $191.38(7)^{+4.47}_{-4.80}\,\mu\mathrm{b}$& $193.11(7)^{+4.52}_{-4.84}\,\mu\mathrm{b}$& $1.009(1)$ \\
$(\geq1,\geq1)$& $57.62(2)^{+5.06}_{-4.96}\,\mu\mathrm{b}$& $58.13(2)^{+5.10}_{-4.99}\,\mu\mathrm{b}$& $1.009(1)$ \\
$(1,0)+(0,1)$& $56.64(2)^{+0.76}_{-0.83}\,\mu\mathrm{b}$& $57.15(2)^{+0.76}_{-0.85}\,\mu\mathrm{b}$& $1.009(1)$ \\
$(1,\geq1)+(\geq1,1)$& $28.60(1)^{+1.79}_{-1.83}\,\mu\mathrm{b}$& $28.86(1)^{+1.81}_{-1.84}\,\mu\mathrm{b}$& $1.009(1)$ \\
$(1,1)$& $3.674(1)^{+0.158}_{-0.163}\,\mu\mathrm{b}$& $3.707(2)^{+0.160}_{-0.165}\,\mu\mathrm{b}$& $1.009(1)$ \\
\bottomrule
\end{tabular}
\caption{The total cross sections for ${}^{208}_{~82}\mathrm{Pb}{}^{208}_{~82}\mathrm{Pb}\xrightarrow{\gamma\gamma} {}^{208}_{~82}\mathrm{Pb}^{(*)}\, \tau^+\tau^-\,{}^{208}_{~82}\mathrm{Pb}^{(*)}$ at \acr{LO} and \acr{NLO} \acr{EW} accuracy at the nominal \acr{LHC} energy $\sqrt{s_{\rm NN}}=5.52\,\mathrm{TeV}$, computed using the \acr{ChFF} $\gamma$ fluxes available in \gammaupc. The last column also shows the corresponding $K$-factors. Numbers in parentheses indicate statistical uncertainties from the numerical integrations, which may affect the last decimal place; asymmetric uncertainties for $(i_1,i_2)\neq (\geq 0,\geq 0)$ originate from the uncertainties of the nuclear photon-absorption cross sections.\label{tab_upc_pdf_ditau}}
\end{table}

\begin{table}[t]
\centering
\renewcommand{\arraystretch}{1.2}
\tabcolsep=3.5mm
\vspace{0.2cm}
\begin{tabular}{l?c?c?c} \toprule
$pp\xrightarrow{\gamma\gamma} p\, \mu^+\mu^-\nu_\mu\bar{\nu}_\mu\,p$ & \multicolumn{3}{c}{\gammaupc+\mg} \\
c.m.\ energy & $\sigma_{\rm LO}$ & $\sigma_{{\rm NLO}\ {\rm EW}}$ & $\sigma_{{\rm NLO}\ {\rm EW}}/\sigma_{\rm LO}$ \\ \midrule
$13\,\mathrm{TeV}$ &  $0.4470(1)\,\mathrm{fb}$ &  $0.4407(1)\,\mathrm{fb}$ & 0.986(1) \\
$13.6\,\mathrm{TeV}$ &  $0.4709(1)\,\mathrm{fb}$ &  $0.4640(2)\,\mathrm{fb}$ & 0.985(1) \\
$14\,\mathrm{TeV}$ &  $0.4866(1)\,\mathrm{fb}$ &  $0.4795(1)\,\mathrm{fb}$ & 0.985(1) \\
\bottomrule
\end{tabular}
\caption{The integrated fiducial cross sections (within the fiducial cuts given in the text) for $pp\xrightarrow{\gamma\gamma} p\, \mu^+\mu^-\nu_\mu\bar{\nu}_\mu\,p$ at \acr{LO} and \acr{NLO} \acr{EW} accuracy at \acr{LHC} energies, computed using the \acr{ChFF} $\gamma$ fluxes available in \gammaupc. The last column also shows the corresponding $K$-factors. Numbers in parentheses indicate statistical uncertainties from the numerical integrations, which may affect the last decimal place.\label{tab_upc_pdf_twomuontwoneutrinoxs}}
\end{table}

%% file: sub_madboard.tex
\subsection{Advanced and agentic interfaces}
\label{subsection_madboard}
\contributors{Theo Heimel, Tilman Plehn, Olivier Mattelaer}

\mg{} can be operated through three complementary user interfaces, allowing users to choose the workflow that best matches their experience and use case: the command-line interface, the \madboard{} web interface, and full agentic support through \madagents{}.

\paragraph{Command-line interface} \mg{} retains the traditional command-line interface, which is largely compatible with the familiar \mgamc{} workflow and remains the preferred option for scripting, automation, and expert usage. It comes with a new set of tutorials, from which first-time users learn how to use it.

\begin{figure}[t]
    \centering
    \includegraphics[width=0.48\textwidth]{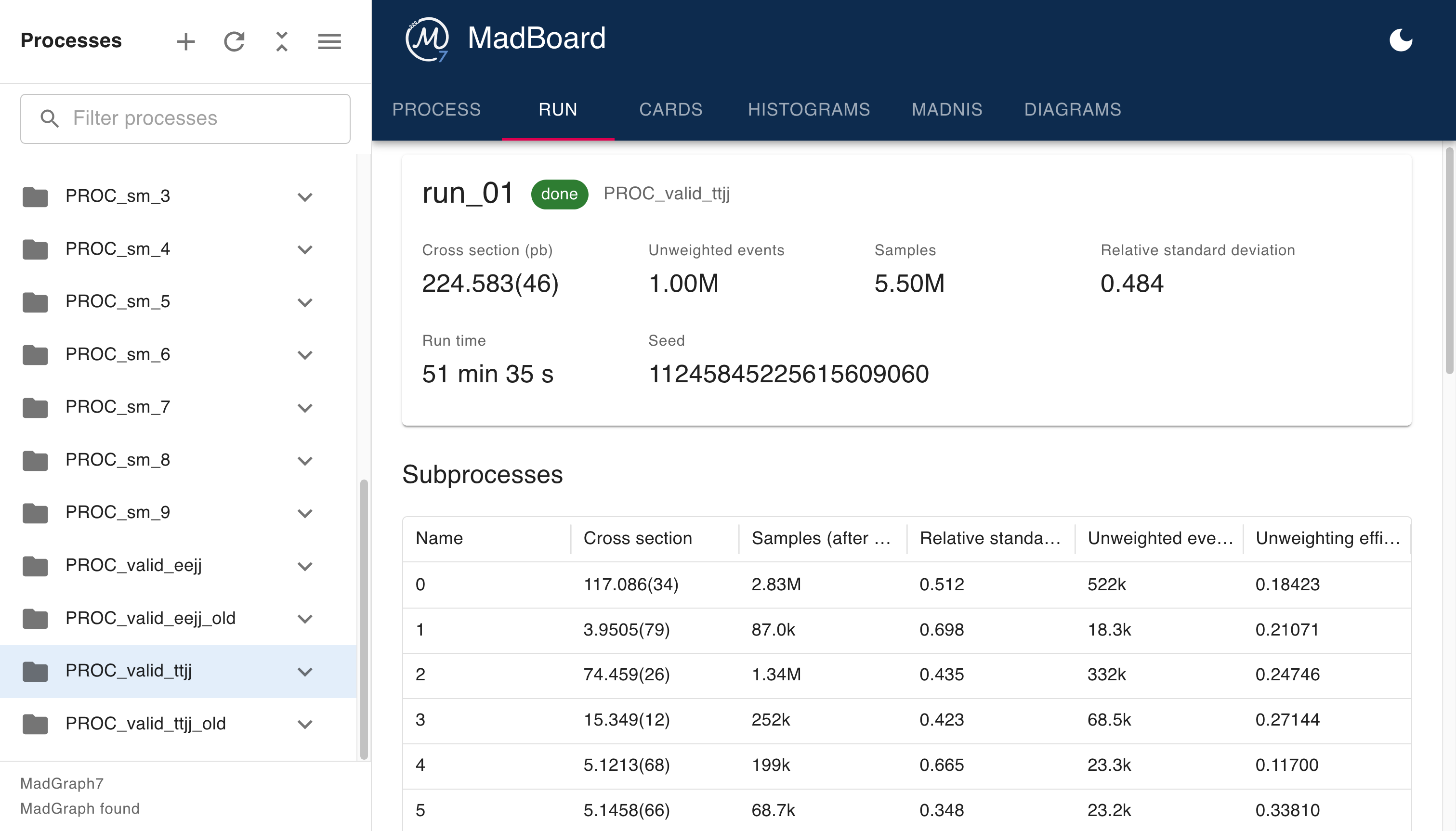}\hfill
    \includegraphics[width=0.48\textwidth]{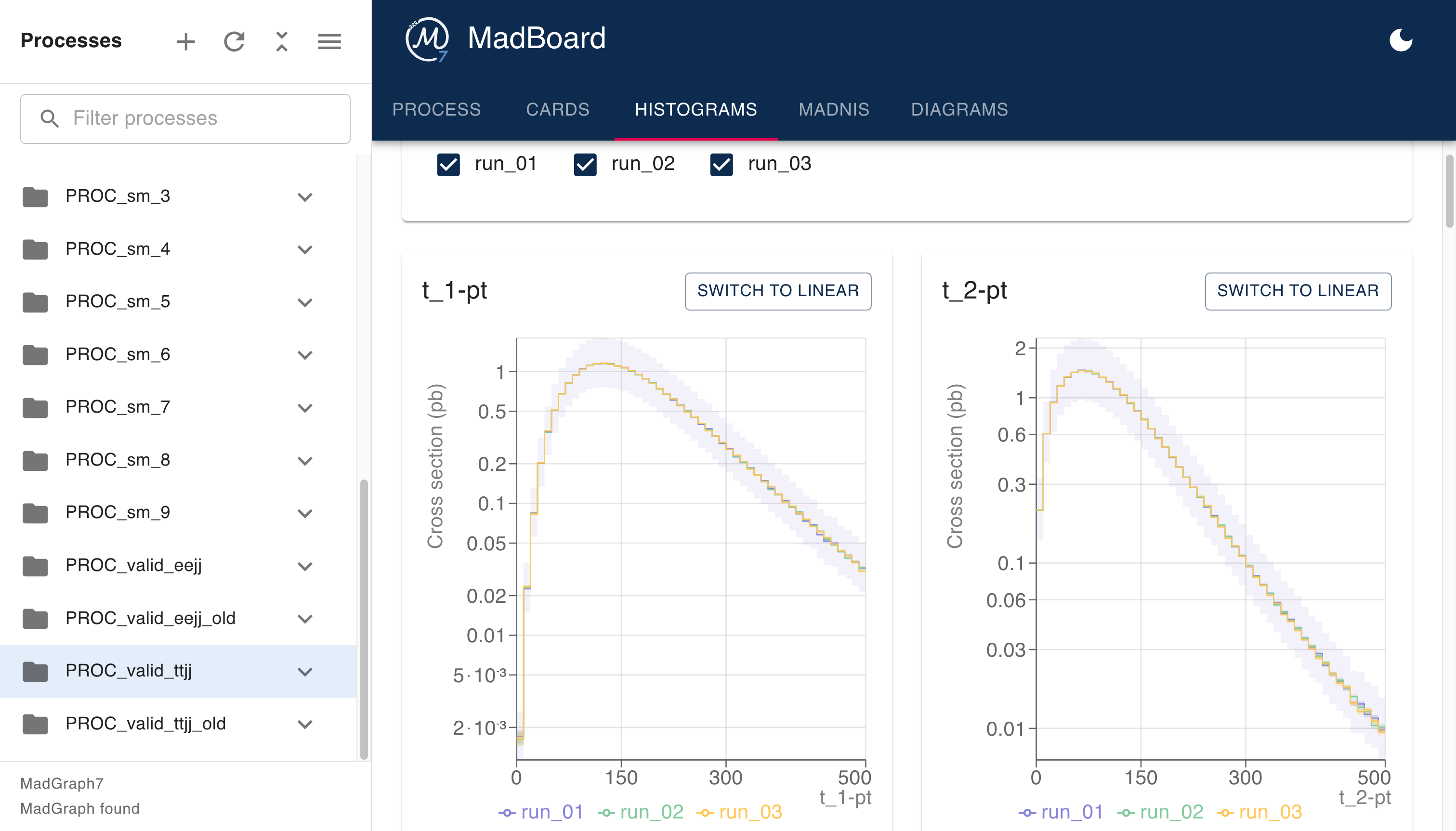}\\
    \vspace{1em}
    \includegraphics[width=0.48\textwidth]{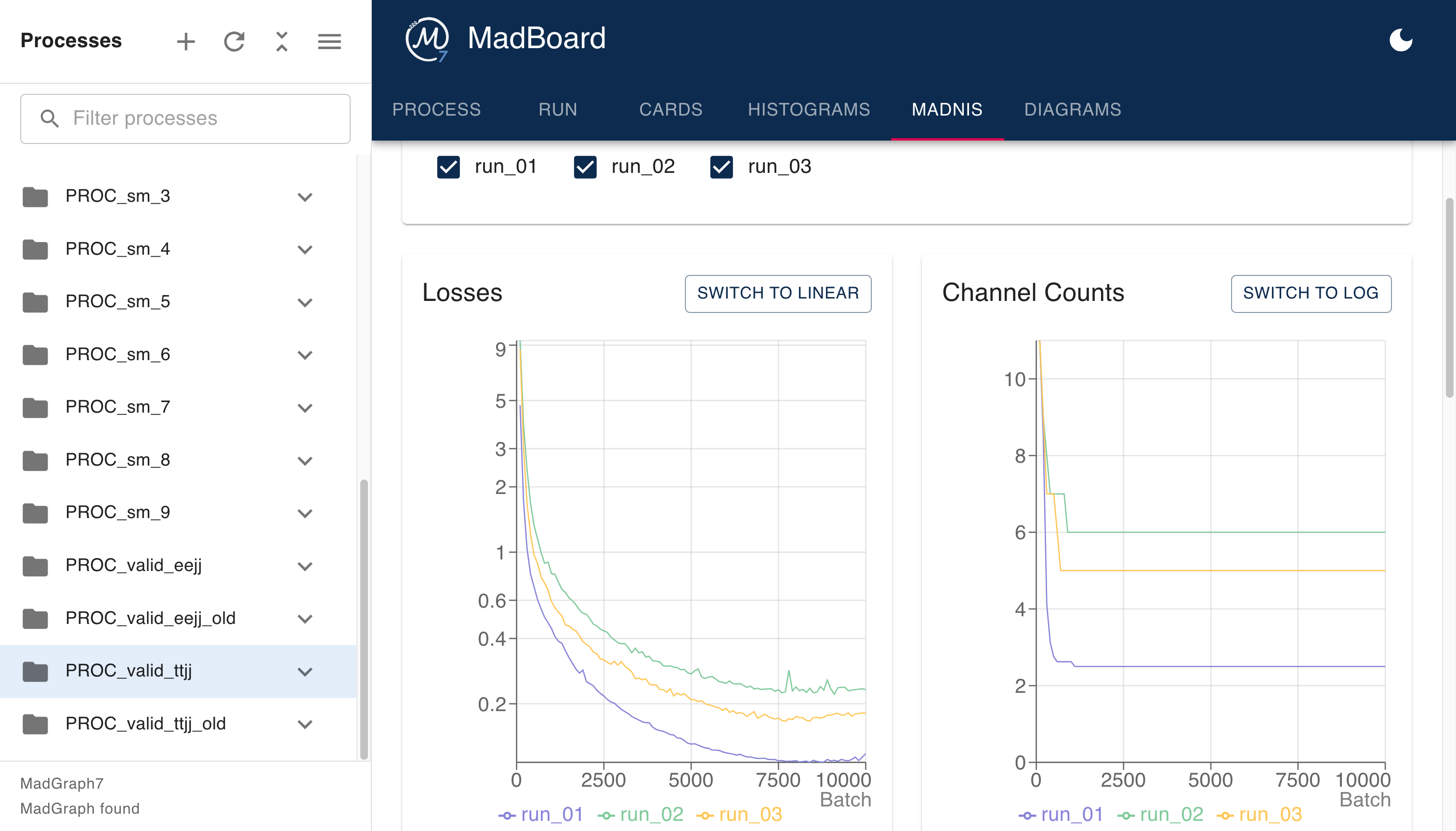}\hfill
    \includegraphics[width=0.48\textwidth]{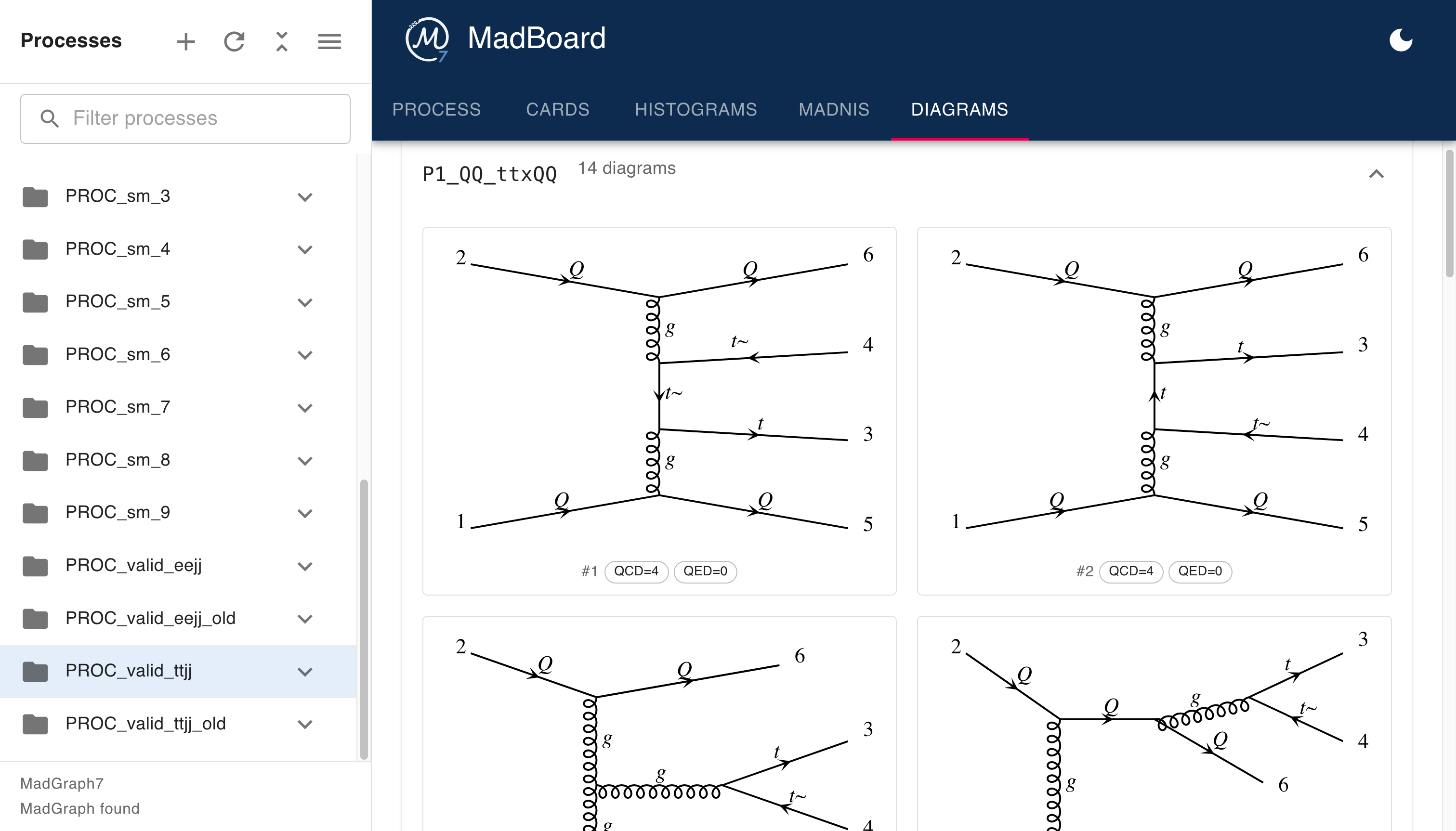}
    \caption{Screenshots of the \madboard{} web interface for a $pp\to t\bar t+2j$ generation: the summary of a run with its cross section, numbers of samples and unweighted events, run time and per-subprocess results (top left); the transverse-momentum histograms of the top quarks filled during the integration, for three runs (top right); the \madnis{} training losses and the number of surviving channels as a function of the training batch (bottom left); the Feynman diagrams of a subprocess with their coupling orders (bottom right).}
    \label{fig_madboard_screenshot}
\end{figure}

\paragraph{Graphical interface for \madspace{}} \madboard{} is an interactive web interface for \madspace{}-based runs in \mg{}. It replaces the static HTML output of \mgamc{} with a client--server architecture to enable interactive features such as generating new processes, starting runs, editing run cards and parameter cards, deleting processes and runs, live-updating results during event generation, and running directly on a worker node through SSH port forwarding. On the server side, \madboard{} is implemented in \python{} using the Flask framework. The front end is implemented in JavaScript using React. \madboard{} communicates with \mg{} through the command-line interface and the JSON metadata files that \madspace{} generates during event generation. Consequently, \madboard{} is only loosely coupled to \mg{} and is not restricted to a specific version. We therefore ship it as an independent \python{} package. The information, metrics, and figures available in \madboard{} include cross sections and event-generation performance metrics for processes, subprocesses, and integration channels; Feynman diagrams in SVG format; weighted histograms recorded during event generation; results of parameter scans; and metrics recorded during \madnis{} training. We show example screenshots in \cref{fig_madboard_screenshot}.

\paragraph{\madagents{}} Modern \acrpl{LLM} allow us to use physics software without having to learn the syntax of the command-line interface. \madagents{}~\cite{Plehn:2026gxv} support \mgplain{} users in four different ways:
\begin{enumerate}
\item Installation of the \mg{} software suite:\\
Installing public software is a classic \acr{LLM} application. For \mgplain{} this covers not only \mg{} itself but also the entire software suite, including \pythia{}8 and \rootx{}.

\item Support and training of inexperienced users:\\
Generating events for a physics analysis requires significant background knowledge of \acr{LHC} physics, simulations, and syntax. \madagents{} support new users through personalised tutorials and interactive guidance. These tutorials lead the users step by step to their simulation task and offer solid physics training.

\item Support of experienced users:\\
Choosing and validating ways to reach a required precision of the generated events can be a challenge even for experienced users. \madagents{} combine the \acr{LLM}-encoded state of the art in \acr{LHC} theory and their knowledge of the \mg{} code to help users develop and understand the optimal setup for their purpose interactively.

\item Autonomous event generation:\\
\madagents{} can autonomously reproduce simulations of a given publication. Missing information, including validation and documentation, can be found through a literature search. This autonomous mode can recast analyses with or without curated information (as in ref.~\cite{Costa:2026oew} for the analysis routines). In an interactive mode, autonomous generation confirms critical choices with the user and explains them, as shown for a global \acr{SMEFT} re-analysis~\cite{Diefenbacher:2026azr}.

\end{enumerate}
The input to \madagents{} consists of physics problems posed in plain language, leading to an interactive exchange with the user. This exchange ensures that users understand the \mg{} solution to their simulation problem. The key challenge of \madagents{} is to produce trustworthy and reliable results even in cases where widely available information might be absent, misleading, or even wrong.

\begin{figure}[t]
    \centering
    \includegraphics[width=0.90\textwidth]{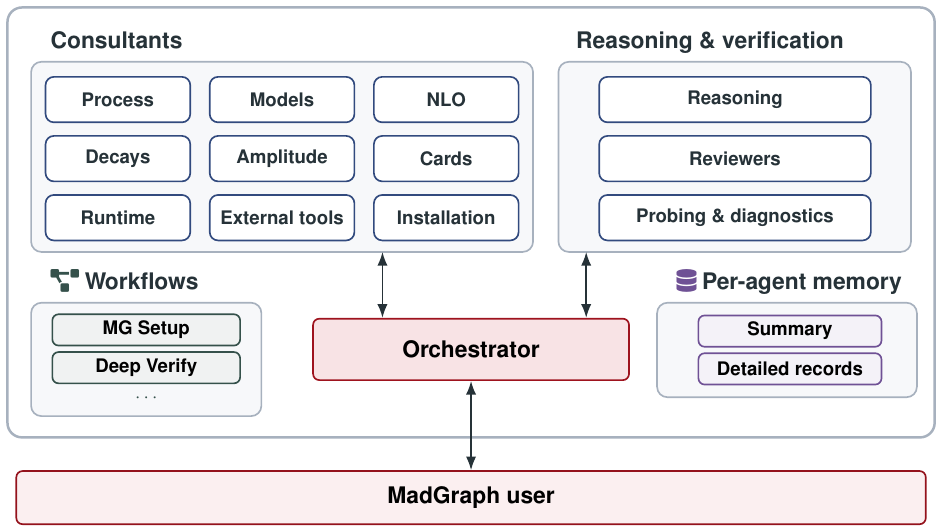}
    \caption{Orchestrator--consultant structure of \madagents.v3, now supporting \mg{}. Unlike worker agents, consulting agents only provide information.}
    \label{fig_madboard_madagents}
\end{figure}

The original \madagents.v1 features an orchestrator--worker architecture, requires OpenAI \acr{API} keys, and relies on knowledge encoded in the underlying \acr{LLM}~\cite{Plehn:2026gxv}. \madagents.v2 migrates the same architecture to Claude, with improvements made largely by Claude itself, and adds a self-improvement loop. The current \madagents.v3~\cite{Diefenbacher:2026azr} uses an orchestrator--consultant architecture (\cref{fig_madboard_madagents}), which consumes fewer tokens, and works with \mg{}. It introduces grounding in the installed \mgplain{} code, systematically expanded consultant records accessible to users, physics checks of simulation outcomes, confidence estimates of consultant claims, and adversarial review by the orchestrator. Finally, it provides first benchmarks on replacing frontier \acrpl{LLM} with open-weight models.

%% file: sub_ml.tex
\section{Machine learning in the future}
\label{section_ml}
\contributors{Theo Heimel, Olivier Mattelaer, Tilman Plehn, Ramon Winterhalder}

Modern machine learning (see refs.~\cite{Butter:2022rso,Plehn:2022ftl} for reviews of its applications to particle physics) can accelerate event generation, and it can bring within reach high-precision predictions that are currently too expensive to evaluate.
Here, it is critical that event generation always provides theory predictions, without compromising their first-principles nature.
As described in \cref{subsection_madnis}, \mg{} turns neural importance sampling from an expert option into the default sampler at \acr{LO}.
This provides a starting point for \acr{ML}-native event generation, opening several avenues for further acceleration of precision \acr{LHC} predictions.

\paragraph{Learned amplitudes}
Neural amplitude surrogates can be evaluated extremely fast~\cite{Bishara:2019iwh,Badger:2020uow,Aylett-Bullock:2021hmo,Bahl:2026jvt,Bahl:2026qaf} and in a parallelisable manner, making them the natural partner of the hardware acceleration of \cref{subsection_madmatrix}.
Since \mgamc{}~\cite{Alwall:2014hca}, classic amplitude surrogates built from the Born matrix element have been used in the integration of the virtual \acr{NLO} corrections, with the exact virtual amplitude evaluated only at a fraction of the points to correct for the difference (see \cref{subsection_virt_trick} for the improved surrogate of \mg{}).
Neural amplitude surrogates improve on this in two respects.
First, neural networks can in principle approximate the exact amplitude arbitrarily well.
Second, they can come with a learned local and calibrated uncertainty.

The required accuracy of neural amplitude surrogates can be achieved with physics-inspired representations~\cite{Aylett-Bullock:2021hmo,Maitre:2021uaa,Maitre:2023dqz,Beccatini:2025tpk}, including leading-colour reweighting~\cite{Villadamigo:2025our} and virtual-to-Born ratios~\cite{DeCrescenzo:2026tsp}, or with modern architectures, such as Lorentz-equivariant transformers~\cite{Brehmer:2024yqw,Favaro:2025pgz,Petitjean:2025zjf}. Since typical amplitudes have no structure below resonance widths, the smoothness built into neural networks acts as an inductive bias and maintains high accuracy even in low-statistics tails~\cite{Bahl:2026xpz}.

If the exact amplitude is evaluated to correct a residual or in a second unweighting stage~\cite{Danziger:2021eeg,Janssen:2023ahv,Herrmann:2025nnz}, the acceleration is limited by the number of full amplitude calls, which is chosen ad hoc.
Using the surrogate throughout requires a learned calibrated uncertainty, which has been obtained with Bayesian neural networks~\cite{Badger:2022hwf}, repulsive ensembles~\cite{Bahl:2024gyt}, evidential regression~\cite{Bahl:2025xvx} and conformal predictions~\cite{Dubey:2026cts}.
The learned uncertainty can also separate the statistical or reducible part, which more training data removes, from the systematic or irreducible part~\cite{Plehn:2022ftl,Haussmann:2026gbi}, which points to a non-optimal data representation, network architecture, network implementation, or training strategy~\cite{Bahl:2024gyt}.
If the uncertainties are calibrated, we can use them to improve network training~\cite{Badger:2022hwf,Bahl:2026qaf} and as a safety guard at evaluation time~\cite{Beccatini:2025tpk}.
Since a neural surrogate evaluates the squared matrix element, it could be shared through a standard interface, as one-loop providers already are.

\paragraph{Next-to-leading order}
For \acr{NLO} predictions, a first study~\cite{DeCrescenzo:2026tsp} has shown a significant acceleration in a setup that is not yet part of \mg{}: it combined \madnis{} sampling, conditioned on the \acr{FKS} sector, with neural amplitude surrogates.
For the virtual corrections, the surrogates learned the virtual-to-Born ratio, which is a smoother function than the virtual amplitude, so that they could be used everywhere in phase space with high accuracy.
For the real emission, they were used only outside the \acr{FKS} subtraction regions.
Extending them into these regions remains an open machine-learning problem, but not a pressing one, since the exact amplitudes of \mg{} are currently fast enough for the subtraction regions not to dominate the cost.
This proof of principle, validated for electron--positron annihilation into three and four jets at \acr{NLO}, reduced the variance and gave an acceleration by two orders of magnitude.
Realising this combined improvement within \mg{} is the obvious next step.

\paragraph{Negative weights}
In general, importance sampling reduces the integration variance and narrows the spread of event weights, but it cannot change their sign.
This means that negative weights appearing beyond \acr{LO} inflate the number of events needed for a given statistical precision.
In contrast, (neural) control variates reduce the integration variance and can absorb the negative part of the integrand.
They subtract a learned function $c_\theta$ from the integrand $f$ and add its integral back analytically,
\begin{equation}
    I[f] = I[f - c_\theta] + C_{+,\theta} - C_{-,\theta}
    \qquad \text{with} \qquad
    c_\theta = C_{+,\theta} \, p_{+,\theta} - C_{-,\theta} \, p_{-,\theta}\,,
    \label{eq_ml_controlvariate}
\end{equation}
such that only the residual $f - c_\theta$ has to be sampled.
Here $I$ is the integral over the phase-space variables $x$ on the unit hypercube, $p_{\pm,\theta}(x)$ are two normalising flows, normalised to one and sampled extremely fast, and $C_{\pm,\theta}\ge 0$ are two learned scalar normalisations.
For \acr{LO} event generation, the combination of neural control variates and \madnis{} has been shown to narrow the weight distribution and improve integration, as well as unweighting~\cite{Heimel:2026cxh}.
For \acr{NLO} integration, neural control variates also remove negative weights as learned finite subtraction terms~\cite{Heimel:2026cxh}.
They augment \acr{FKS} or Catani--Seymour dipole subtraction with a learned finite term of optimal form, complementing the \mcatnlo{}-$\Delta$~\cite{Frederix:2020trv} and Born spreading~\cite{Frederix:2023hom,Frederix:2026qsf} methods of \cref{subsection_negative_weights}.
The method of ref.~\cite{Beccatini:2026jdh}, a generalisation of Born spreading also discussed there, uses a variant of the same construction, with decision trees or normalising flows in the role of the control variate.
An implementation of both in \mg{} is foreseen.
Neural importance sampling and neural control variates leave the estimator unbiased whatever the network does, provided the sampling density covers the support of the integrand, because the network only picks the density we sample from or the function we subtract and add back.
Neural amplitude surrogates share this property when they are explicitly corrected by the exact amplitude or come with trustworthy and calibrated uncertainties.
In all cases, a poor approximation then costs computing time rather than correctness.

\paragraph{Differentiable generators}
Neural network components are differentiable by construction, so replacing modules of the event generator with networks gives us gradients at a small, fixed cost.
Networks are not the only route to a differentiable generator.
Forward-mode automatic differentiation with dual numbers~\cite{Clifford:1871} carries a value and its derivative through the same evaluation, and \mg{} already uses it for the P-wave projection in quarkonium production, as in \cref{subsection_quarkonia}.
The generic number types of \pyamplicol{}~\cite{Frederix:2026lml}, \ninjars{} and \tirust{}, used in \cref{subsection_recursion,subsection_loop} for the higher-precision evaluations, also support dual numbers.
Alternatively, the generator code can be written in a framework which differentiates it automatically~\cite{Baydin:2018autodiff}, as done with \texttt{JAX} and \pytorch{}~\cite{Heinrich:2022xfa,Heimel:2024wph}, and such tools are equally established for \cpp{} and \fortran{}~\cite{Hascoet:2013tapenade,Moses:2020enzyme}.
For the shower and the fragmentation, the discrete branchings and accept--reject steps require dedicated gradient estimators~\cite{Kagan:2023gxz,Heller:2024onk}.
If phase-space mapping, matrix element, parton densities, shower, and fragmentation are all differentiable and interoperable, we can propagate derivatives of the cross section with respect to any parameter through the entire generator.
The sampler can then be trained on gradient information rather than samples alone, which is a much denser training signal at fixed cost in matrix-element calls.
For physics, a differentiable generator makes the derivative of a prediction with respect to a parameter an object we compute directly rather than estimate by finite differences.
This can potentially transform generator tuning~\cite{Buckley:2009bj,Krishnamoorthy:2021nwv,AlKadhim:2025npf}, where first fits with event derivatives already exist~\cite{Nachman:2022jbj,Heller:2024onk}, and theory parameter inference~\cite{Brehmer:2018kdj,Brehmer:2019xox,Cranmer:2019eaq,Brehmer:2020cvb,Mastandrea:2024irf,ATLAS:2024jry,ATLAS:2025clx,Ghosh:2025fma}.

\paragraph{Guiding principle}
Modern machine learning improves the numerical performance of event generators by a large margin. However, it should not alter their first-principles foundation and should not affect the reliability of theory predictions through generated events.
This is a requirement for machine-learning concepts and network architectures, not an argument against building \acr{ML}-native generators~\cite{Kramer:2026eoq}.
Given the rapid progress in (scientific) machine learning, it is crucial that we embrace, adapt, benchmark, and deploy new concepts for \acr{LHC} event generation.

%% file: section_conclusion.tex
\section{Conclusions}
\label{section_conclusion}
\begin{center}
{\em The future ain't what it used to be} -- Y.~Berra after P.~Val\'ery
\end{center}

\noindent
The previous paper which comprehensively documented major changes in
the physics underpinning a code of the \mgplain{} family~\cite{Alwall:2014hca} was
published in 2014. It is worth reconsidering the basic tenets of
what that means: essentially, the automation of the supported
computational techniques, in a way which allows the non-expert
user to obtain physically meaningful predictions
through a set of minimal inputs, without any modifications of the
code; and at the same time the possibility for the expert user
to contribute to broadening the scope of those techniques through
auxiliary codes, which could be employed upon request. The defining
feature of the 2014 publication, in addition to those upon which
\mgplain{} had been historically based, was the capability of performing
computations at the \acr{NLO} in \acr{QCD}, both with and without matching and
merging with Monte Carlo parton-shower codes.

The present paper, which accompanies the release of \mg{}, aims at documenting the progress made since the 2014
paper, progress which builds upon and expands the characteristics
established at that time, but does not replace them. In other words,
it is important to stress that the core business (\acr{LO} and \acr{NLO} computations,
possibly matched and merged, for user-defined theories through imported
\acr{UFO} models) remains the same.

In the intervening years, advancements have been made in many different
directions. It is pointless to try to summarise here all of these,
given that this paper documents them at length, but it is perhaps
wise to underscore major lines of development, namely: \acr{NLO} \acr{EW}
computations have been automated; accurate $e^+e^-$ collision
results can be systematically obtained; a new generation of \acr{LO} techniques
has become available, which exploit machine-learning strategies
for phase-space sampling and new algorithms for matrix-element construction;
and the parallelisation of \acr{LO} computations has increased, which paves the
way to a systematic usage of \acr{GPU} computing power. Other features
are newer and still much under development, such as a vastly more
flexible \mcatnlo{} matching that will not require any analytical knowledge
of the parton showers one matches to, several applications of
machine-learning techniques, and the porting of parallelisation to
\acr{NLO} computations. All of these, as well as many other activities,
fit into the necessity for a community which will deal with the
outcomes of the High-Luminosity \acr{LHC} programme to reduce its computing
footprint, in order for its operations to be sustainable.

The short- and mid-term plan is therefore clear. Per the quote at
the beginning of this section, the longer-term future is much less so than it normally is, because, as we all know, recent \acr{AI}
developments inject a possibly unprecedented level of uncertainty
into our planning.

Under the modus operandi of preparing for the worst, but hoping for
the best, what we can say is the following. The present evidence
is that ten years from now no-one will write a single line
of code, and possibly \mgplain{}.X.Y will be rewritten overnight
by an \acr{AI} agent, in a flawless way.\footnote{In itself, this is not
a big deal, and entirely in line with how \mgplain{} was born: back
in the 1990s, the idea of a code writing another code would have
seemed alien to most of us. One ignores technological advances at one's own peril -- see e.g.~that Gutenberg chap.} However, this does not imply
that that same agent will be able to define which directions
of improvement are best pursued, and which ones can be abandoned.
In other words, we should be careful not to let \acr{AI} decide whether,
say, implementing MC@N$^k$LO is a better option than implementing
genetic algorithms to construct multi-loop surrogates -- this
is, and must remain, for us to decide. In that sense, we believe
that the present paper gives one a solid foundation for future
developments, regardless of whether such developments will be
literally implemented by us, or by a machine.

%% file: app_capabilities.tex
\section{Features of MadGraph7 with respect to MG5aMC}
\label{appendix_capabilities}

\Cref{tab_introduction_capabilities} lists the main features of \mg{}, their status with respect to \mgamc{} (inherited, extended, new or in progress), the section of this paper that describes them and their main restrictions.

\begingroup\small\setlength{\tabcolsep}{4pt}
\newcommand{\capgroup}[1]{\multicolumn{3}{l}{\textbf{#1}} \\*
  \noalign{\nobreak\vskip\aboverulesep\hrule height\lightrulewidth\nobreak\vskip\belowrulesep}}
\begin{longtable}{>{\raggedright\arraybackslash}p{0.46\textwidth}>{\raggedright\arraybackslash}p{0.17\textwidth}>{\raggedright\arraybackslash}p{0.31\textwidth}}
\caption{Status of the main features of \mg{} with respect to \mgamc{}: inherited, extended, new or in progress, with the section describing them and their main restrictions.}
\label{tab_introduction_capabilities}\\
\toprule
Feature & Status in \mg{} & Main restriction or note \\
\midrule
\endfirsthead
\toprule
Feature & Status in \mg{} & Main restriction or note \\
\midrule
\endhead
\bottomrule
\endlastfoot
\capgroup{Matrix-element evaluation}
Gauge choices (\acr{FD}, parton-shower gauge)~(\ref{subsection_gauge}) & inherited & gauge chosen dynamically, process by process \\
Zero width in the internal propagators of external particles~(\ref{subsection_gauge}) & new & tree level \\
Helicity recycling~(\ref{subsection_madmatrix}) & inherited & supported in \madmatrix{} \\
\acr{BSM} support~(\ref{subsection_bsm}) & inherited &  \\
Quarkonia and leptonia~(\ref{subsection_quarkonia}) & inherited & \fortran{} outputs only \\
One-loop amplitudes (\madloop{})~(\ref{subsection_loop}) & inherited & loop-induced processes only in the \madevent{} mode \\
Polarised amplitudes and spin-density matrices~(\ref{subsection_polarization}) & extended & polarised propagators in the unitary and \acr{FD} gauges \\
Coupling orders and \acr{EFT} expansions~(\ref{subsection_bsm}) & extended & direct interference of two processes \\
Automatic widths at \acr{NLO}; running couplings and parameters~(\ref{subsection_bsm}) & extended & two-body decays at \acr{NLO} \\
\madmatrix{} amplitude library (\acr{SIMD} \acrpl{CPU}, \acrpl{GPU}, run-time flavour, crossing)~(\ref{subsection_madmatrix}) & new & tree level; \acr{GPU} through CUDA and HIP \\
\pyamplicol{} recursive matrix elements~(\ref{subsection_recursion}) & new & tree level \\
\ninjars{}, \tirust{}, \oneloopmaster{} interfaces~(\ref{subsection_loop}) & new &  \\
Tree-level $\times$ loop-induced interference~(\ref{subsection_loop}) & new &  \\
\midrule
\capgroup{LO event generation}
\madevent{} \fortran{} mode~(\ref{appendix_madevent_ps}) & extended & fixing tails, and support of crossing/flavour (\cref{subsection_madmatrix}) \\
\madspace{} phase-space integrator~(\ref{subsection_madspace}) & new & \acr{LO} only, no loop-induced processes \\
\madspace{} gridpacks~(\ref{subsection_madspace}) & new &  \\
\madnis{} neural importance sampling~(\ref{subsection_madnis}) & new & training time; \acr{GPU} recommended \\
\amplicol{} event generation~(\ref{subsection_amplicol}) & new & high-multiplicity \acr{QCD} \\
\mlm{} merging~(\ref{subsection_mlm}) & new in \madspace{} &  \\
\midrule
\capgroup{NLO QCD and event generation}
Fixed-order \acr{NLO} and \acr{NLO}+\acr{PS} (\acr{FKS} subtraction, \mcatnlo{} matching)~(\ref{section_nlo_qcd}) & inherited &  \\
Folding~(\ref{subsection_negative_weights}) & inherited &  \\
\fxfx{} merging~(\ref{subsection_fxfx}) & inherited & significant speed-up\\
Virt-trick~(\ref{subsection_virt_trick}) & extended & surrogate based on \acr{IR} structure \\
\acr{MC} counterterms and shower starting scales~(\ref{subsection_mc_counterterm}) & extended &  \\
\mcatnlo{}-$\Delta$~(\ref{subsection_negative_weights}) & extended & no \pythia{}8 installation needed for event generation \\
Colour density for colour-linked Borns~(\ref{subsection_fks_born}) & new &  \\
\acr{NLO} hardware acceleration~(\ref{subsection_nlo_acceleration}) & new &  \\
Born spreading~(\ref{subsection_negative_weights}) & new &  \\
\acr{QCD} corrections for polarised samples~(\ref{subsection_nlo_polarization}) & new & undecayed final-state particles \\
\acr{MC} counterterms for the \acr{QED} shower of \pythia{}8~(\ref{subsection_mc_counterterm}) & in progress &  \\
\midrule
\capgroup{NLO EW and mixed QCD--EW corrections}
\acr{NLO} \acr{EW} and mixed corrections, complete \acr{NLO}~(\ref{section_nlo_ew}) & inherited & fixed order only \\
\acr{EW} Sudakov logarithms~(\ref{subsection_sudakov}) & extended & new for \fxfx{} and processes with \madspin{} decays\\
\midrule
\capgroup{Lepton collisions}
Structure functions, beamstrahlung, \acr{EVA}~(\ref{subsection_lepton}) & inherited & \acr{EVA} in \madspace{} from version~1.1 \\
Beamstrahlung with parton shower~(\ref{subsection_lepton}) & new & dedicated \pythia{}8 interface \\
\acr{NLO} lepton collisions with an $s$-channel resonance~(\ref{subsection_lepton}) & new &  \\
\midrule
\capgroup{Tools and ultra-peripheral collisions}
\madstr{}~(\ref{subsection_madstr}) & inherited &  \\
\newms{}~(\ref{subsection_madspin}) & inherited & interface to \madspace \\
Quantum-information observables~(\ref{subsection_quantum_info}) & inherited & \acr{NLO} in progress \\
Reweighting module at \acr{NLO}~(\ref{subsection_reweighting}) & extended &  \\
Two-photon processes in ultra-peripheral collisions~(\ref{subsection_upc}) & extended &  \\
Reweighting module (\madtrex)~(\ref{subsection_reweighting}) & new & tree level \\
\madboard{}~(\ref{subsection_madboard}) & new &  \\
\madagents{}~(\ref{subsection_madboard}) & new &  \\
\maddm{}~(\ref{section_tools}) & in progress & porting in progress \\
\end{longtable}
\endgroup

%% file: app_madevent_ps.tex
\section{Unbiased tails in MadEvent}
\label{appendix_madevent_ps}
\contributors{Olivier Mattelaer}

\begin{figure}
  \centering
  \begin{subfigure}{0.47\textwidth}
    \includegraphics[width=\textwidth]{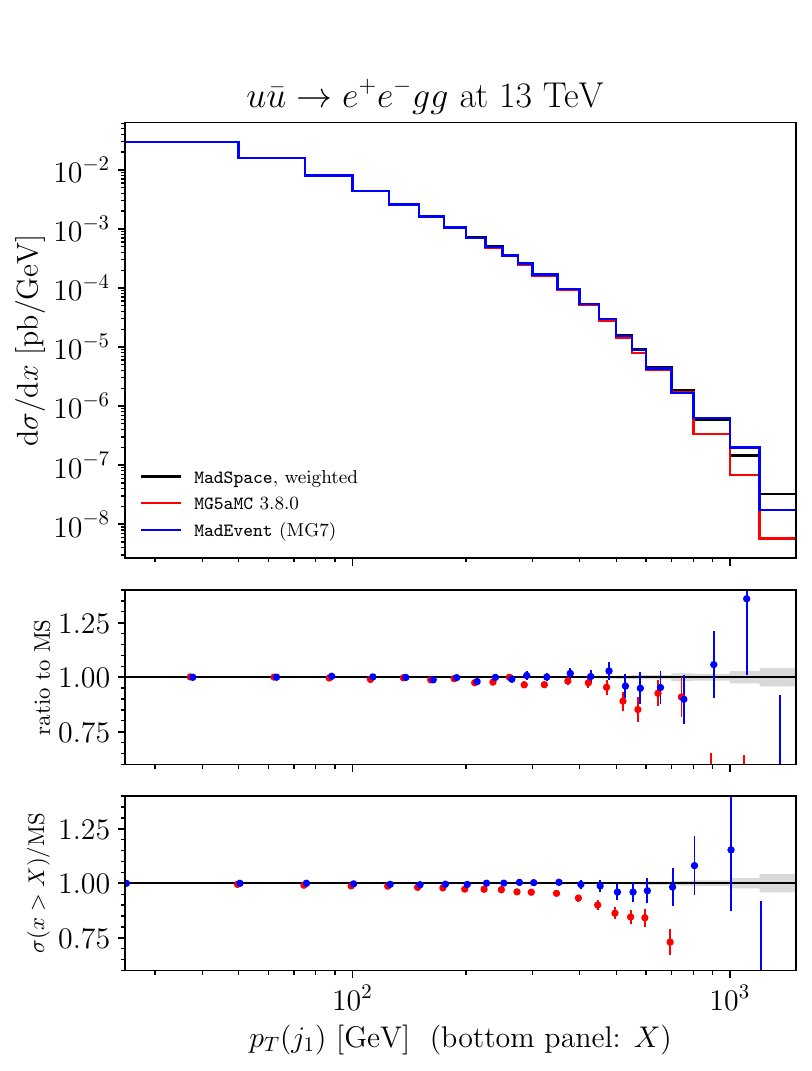}
  \end{subfigure}
  \begin{subfigure}{0.47\textwidth}
    \includegraphics[width=\textwidth]{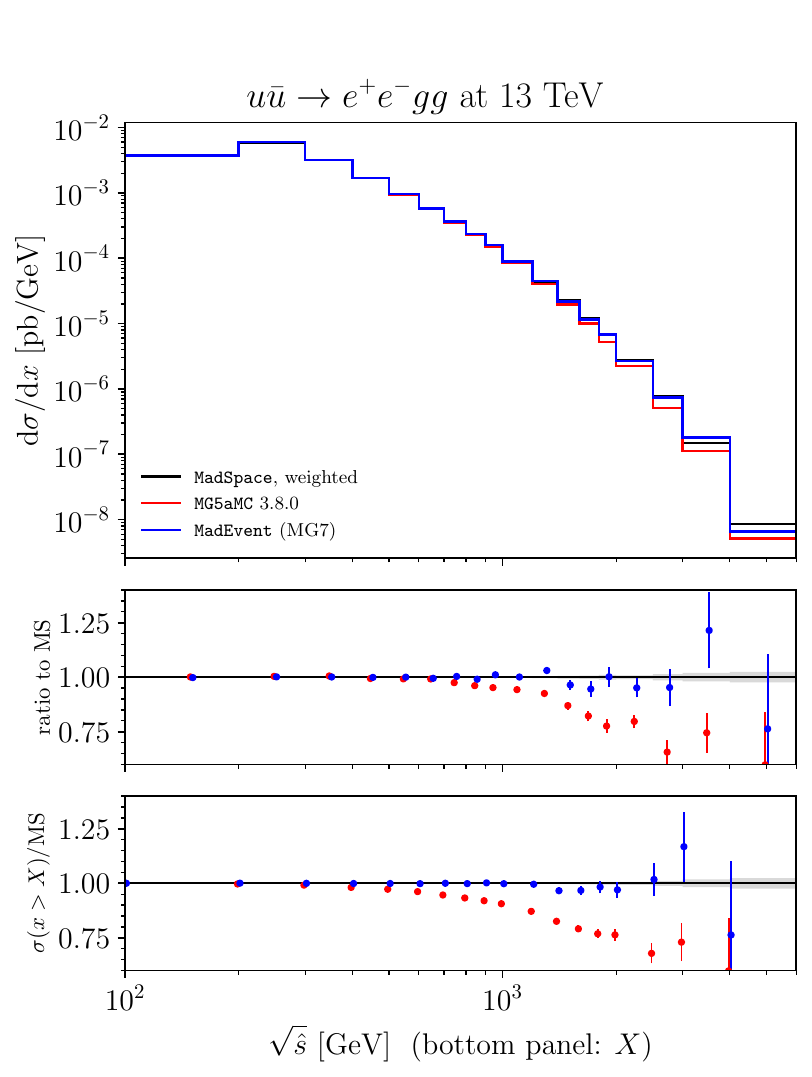}
  \end{subfigure}
  \begin{subfigure}{0.47\textwidth}
    \includegraphics[width=\textwidth]{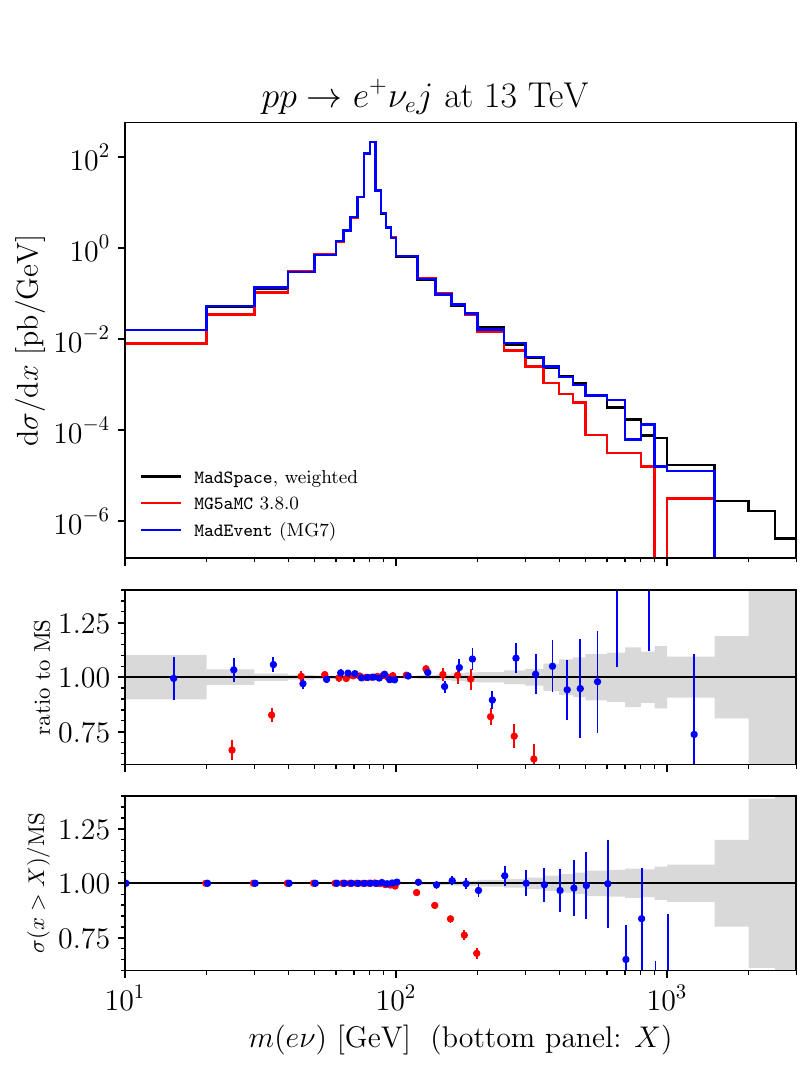}
  \end{subfigure}
  \begin{subfigure}{0.47\textwidth}
    \includegraphics[width=\textwidth]{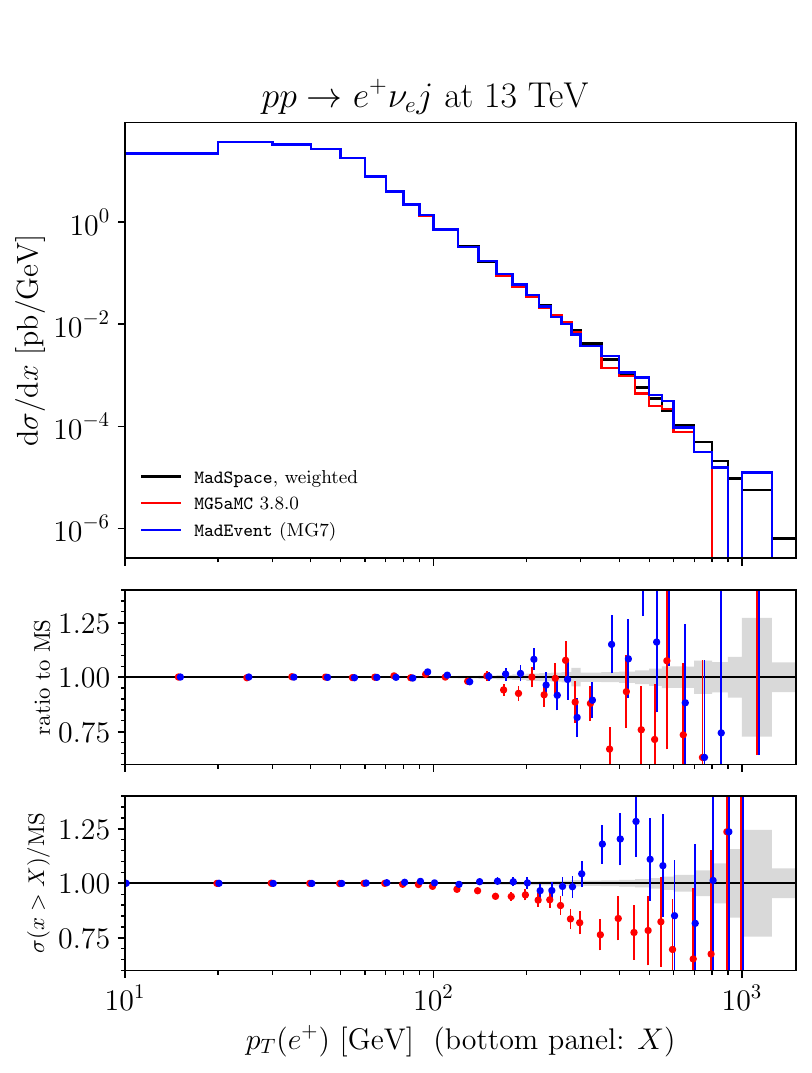}
  \end{subfigure}
  \caption{Transverse momentum of the leading jet and partonic centre-of-mass energy in $u\bar u\to e^+e^-gg$ (top row), invariant mass of the $e^+\nu_e$ pair and positron transverse momentum in $pp\to e^+\nu_e j$ (bottom row), for $10^6$ events at $13\,\mathrm{TeV}$ ($6.5\times10^5$ for the \mg{} sample of $u\bar u\to e^+e^-gg$, \cref{tab_madevent_ps_steps}), against the weighted \madspace{} histogram (black, grey band).
  In each plot, the middle panel shows the ratio per bin and the lower panel the ratio of the cross section above the value $X$ of the abscissa.}
  \label{fig_madevent_ps_cmp}
\end{figure}

The \fortran{} integrator \madevent{}~\cite{Maltoni:2002qb,Alwall:2014hca} uses the multi-channel decomposition of \cref{subsection_lo_intro} and the same recursive phase-space parametrisation as \madspace{} (\cref{subsection_madspace}), followed by one \texttt{VEGAS}~\cite{Lepage:1977sw} grid per channel.
Comparing its unweighted samples in \mgamc{} 3.8.0 with weighted \madspace{} histograms, we observed a bias in the tails of the distributions (\cref{fig_madevent_ps_cmp}, red).
While the total cross sections agree at the per mille level, the tails are under-populated: by about $20\%$ above $\sqrt{\hat s}=2\,\mathrm{TeV}$ in $u\bar u\to e^+e^-gg$, and by a factor two above $m(e\nu)=300\,\mathrm{GeV}$ in $pp\to e^+\nu_e j$.
The bias is always towards lower values, and it sits where large overweights appear, i.e.\ rare events with weights $10$ to $10^3$ times the typical one. We traced them to three analytic changes of variable where \texttt{VEGAS} cannot compensate, leaving rare points with very large weights.
\madnis{} (\cref{subsection_madnis}), whose normalising flows are continuous and learn the correlations between the variables, is therefore immune to this particular issue.
These large weights would only be an efficiency issue if the unweighting of \mgamc{} 3.8.0 did not also mishandle them, leading to an under-population of the tails where they typically sit. In \mg{}, both the changes of variable and the unweighting strategy of the \madevent{} mode have been corrected.

We tackled this bias in two complementary ways.
First, we changed the generation strategy to avoid the bias and to handle the overweights properly: they are kept with their weight instead of being discarded or truncated.
Second, we reduced the appearance of these overweights by tuning the analytic changes of variable of the channels at the three places where they arise: the Breit--Wigner tails, the large-$|t|$ edge and the mass threshold edge.
The new generation strategy and the tuned changes of variable are described in turn below. The cost of keeping the overweights is measured by the Kish factor of \cref{eq_lo_intro_kish}.

\paragraph{Generation strategy}
In \mgamc{} 3.8.0, each integration job iterates its \texttt{VEGAS} grid until the events of the current iteration are enough to provide the requested number of unweighted events, and only the events of that iteration are kept.
An iteration that encounters a rare large weight gets a larger nominal weight (the weight against which its events are unweighted), hence fewer unweighted events, and is
therefore more likely to be discarded in favour of the next one, leading to a bias.
The same selection also biases the cross section.
The cross section of an integration channel is the $1/\sigma^2$-weighted average of its iterations, which is biased low for heavy-tailed weights: an iteration that catches a large weight has a larger error estimate, hence a smaller weight in the average.

In the \madevent{} shipped within \mg{}, we rewrote the unweighting strategy to avoid such bias, with the following modifications:
\begin{itemize}
  \item Once one iteration sees that the requested number of events is within reach, the next iteration is the last one. It runs on the grid adapted so far with a fixed nominal weight $w_{\rm nom}$, the $99\%$ quantile of the weights of the previous iteration, and the job stops after it, whatever it contains. This quantile is the default; the tables and figures of this appendix instead fix the overweight fraction to $10^{-3}$ with the run-card parameter \texttt{max\_overweight\_truncation}.
  \item Its events are unweighted against $w_{\rm nom}$, and the overweight events keep their weight $w>w_{\rm nom}$.
  \item The cross section of the job is the plain mean of that iteration, which is also what its events are normalised to, and the jobs of a channel are combined with equal weights.
  \item Determining the nominal weight during the second-to-last iteration does not guarantee that the overweight fraction stays below the limit in the final sample, and we find that it can significantly overshoot for complicated processes. We add a run-card parameter, \texttt{enforce\_overweight\_limit}, that raises the nominal weight in the final combination stage according to the limit set with \texttt{max\_overweight\_truncation}, based on the results from all split jobs, and resubmits jobs if not enough events are generated after applying the stricter limit. This results in a treatment of overweights similar to that in \madspace{}. We do not enable this option by default because it can lead to significantly slower runs than \mgamc{} for some processes; the samples of this appendix are generated with it.
\end{itemize}
Keeping the overweights is what makes the acceptance step unbiased: an event of weight $w$ is accepted with probability $\min(1, w/w_{\rm nom})$ and written with weight $\max(w, w_{\rm nom})$, so that the expected weight of each generated point is $w$. The stopping rule and the equal-weight combination of the jobs then introduce no further selection.
Consequently, the overweight events of the resulting sample have much larger weights than in \mgamc{} 3.8.0, where the iteration selection removes the largest ones. A small fraction of the events have weights above the nominal one, by up to a factor of a few tens. They carry at most $10^{-3}$ of the cross section in the samples of \cref{tab_madevent_ps_steps}, where this fraction is enforced.\footnote{The amount can be steered with the run-card parameter \texttt{max\_overweight\_truncation}, with the overweight fraction of \cref{eq_lo_intro_truncation}, as in \madspace{}: $w_{\rm nom}$ is then the level above which the events of the previous iteration carry that fraction of its cross section.}

\paragraph{Breit--Wigner tails}
The squared invariant mass $s$ of an $s$-channel resonance of mass $m$ and width $\Gamma$ is generated with an arctan map, whose density $g(s)\propto 1/\left((s-m^2)^2+m^2\Gamma^2\right)$ extends over the full allowed range.
For a vector boson decaying to massless fermions, the integrand $f$ falls only like $1/s$ far from the pole, since the fermion current brings a factor $s$, so the weight $f/g$ grows linearly with $s$ in the off-shell tail.
The grid cannot correct this: with the arctan map, the region $m_{ee}>1\,\mathrm{TeV}$ of the $Z$ channel of $u\bar u\to e^+e^-gg$ occupies a fraction $7\times 10^{-5}$ of the unit interval, far below the width of a grid bin.
To fix this, we keep the arctan inside a window of $k=15$ widths around the pole and use a logarithmic map outside,
\begin{equation}
  g(s) \propto
  \begin{cases}
    \dfrac{1}{(s-m^2)^2+m^2\Gamma^2}\,, & |s-m^2| \le k m\Gamma\,, \\[2ex]
    \dfrac{c}{|s-m^2|}\,, \quad c = \dfrac{k}{m\Gamma\,(k^2+1)}\,, & |s-m^2| > k m\Gamma\,,
  \end{cases}
  \label{eq_madevent_ps_bw}
\end{equation}
where $c$ makes the density continuous at the boundaries of the window.
The map is inverted in closed form, so that the multi-channel weights are unchanged.
It is used only for resonances that are free to go off shell: a resonance forced by a decay chain, or required to be on shell, is cut outside its window and keeps the arctan map.

\paragraph{Large-$|t|$ edge}
A $t$-channel invariant is generated by the grid within the range allowed by the variables generated before it, and this range changes from point to point, so that the fixed bins of the grid cannot follow its edges.
In $u\bar u\to e^+e^-gg$, the large weights of the channels with both gluons emitted from the same quark line sit at the large-$|t|$ edge of that range, which corresponds to a hard gluon pair at wide angle.
We therefore act on the grid coordinate itself: within the interval of that coordinate which corresponds to the range allowed for this point, a uniform position $u\in[0,1]$ is mapped to the position $r$, $r=1$ being the large-$|t|$ edge, with the density
\begin{equation}
  \rho(r) = (1-a) + \frac{a}{2\sqrt{1-r}}\,, \qquad a = \frac{1}{2}\,, \qquad
  \sqrt{1-r} = \frac{-a+\sqrt{a^2+4(1-a)(1-u)}}{2(1-a)}\,.
  \label{eq_madevent_ps_tedge}
\end{equation}
The density integrates to one and never falls below $1-a$, so no region is depleted by more than a factor two, while the last per cent of the interval receives $5.5$ times more points.
Since the map acts before the bins of the grid are mapped to the invariant, these factors refer to the grid coordinate; they hold for the invariant itself only where the grid is flat.
In instrumented runs of $u\bar u\to e^+e^-gg$, the number of weights above $20$ times the running mean drops by a factor five.

\paragraph{Mass threshold edge}
Along a $t$-channel chain, the invariant mass of the system that recoils against the emissions already generated is sampled between its threshold and its maximum.
The threshold again moves with the other variables of the point.
In $pp\to W^+W^++2j$ at order $\alpha^4$ (\acr{QCD}=0, the purely electroweak contribution), the large weights of the dominant channels sit at that threshold.
The position $r$ of this invariant mass above the threshold, again in the grid coordinate, is generated with the mirror image of \cref{eq_madevent_ps_tedge}, $\rho(r)=(1-a)+a/(2\sqrt{r})$.
The largest effect of this map is on electroweak $pp\to H+2j$ (vector-boson fusion, whose single-diagram-enhanced channels are weighted by their propagators). For this process, the Kish factor of a sample of $10^6$ events generated with the default $99\%$ quantile can be as low as $0.33$ depending on the seed. With the edge, it rises above $0.9$ for every seed, and the largest weight drops by a factor four to nine.
With the overweight limit of $10^{-3}$ enforced as in \cref{tab_madevent_ps_steps}, every step gives a Kish factor above $0.99$ for this process, and the edge lowers the largest weight from $44$ to $25$ and the generation time by $18\%$.

\paragraph{Grid domain}
The \texttt{VEGAS} grids of \madevent{} were defined on $[-1,1]$, while every variable is generated in $[0,1]$.
When a grid is rebinned, its first bin extends from the lower end of the domain to the smallest value seen in the iteration, so the region between $0$ and that value receives almost no points, and the grid cannot recover from it in later iterations.
For $uq\to Zuq$ with $q=u,d$, whose channels are all pure $t$-channel chains, and $10^4$ events generated on the grid of the survey (refine jobs not split), the cross section came out $2.1\%$ low ($96.73\pm0.15\,\mathrm{pb}$, mean of twelve seeds), against $98.789\pm0.010\,\mathrm{pb}$ from \madspace{} ($4\times10^6$ events).
Unlike the issues above, which change the total cross section at the per mille level only, this bias affects it at the per cent level, and the spread between seeds was about twice the uncertainty quoted by each run.
In the \madevent{} shipped in \mg{} the grids are defined on $[0,1]$, which reduces the deficit to $0.5\%$ ($98.26\pm0.06\,\mathrm{pb}$), with a spread between seeds equal to the quoted uncertainty.
This remainder is no longer a defect of the grid but a finite-sample effect of the rare large weights. It sits entirely above $\sqrt{\hat s}=2\,\mathrm{TeV}$, a region that holds about $10\%$ of the cross section and where the sample is $6\%$ low. It shrinks to $0.2\%$ with $10^5$ events per run ($98.59\pm0.06\,\mathrm{pb}$) and vanishes when the overweight limit is enforced as for \cref{tab_madevent_ps_steps} ($98.77\pm0.02\,\mathrm{pb}$).
With the default splitting of the refine jobs, the cross section agrees with \madspace{} ($98.77\pm0.06\,\mathrm{pb}$ for $10^5$ events).

\paragraph{Validation}
\Cref{tab_madevent_ps_steps} adds the changes one at a time for four processes, and \cref{fig_madevent_ps_cmp} compares the final samples with weighted \madspace{} histograms for two of them: \mgamc{} 3.8.0 in red, and the full change, labelled \madevent{} (MG7), in blue.

The new generation strategy alone (S1) keeps the large weights that 3.8.0 discarded: with the enforced limit they carry $0.02$--$0.10\%$ of the cross section in every sample, below the allowance of $10^{-3}$, and leave the Kish factor above $0.99$.
The cross section moves by up to a few per mille, beyond the statistical uncertainty of the samples: this is the bias of the iteration selection and of the weighted average in 3.8.0.
Each new map then removes large weights at their origin.
With the overweight limit enforced, the Kish factor of \cref{tab_madevent_ps_steps} hardly changes between the steps, and the largest weight varies without a systematic trend. The gain of the maps shows instead in the cost of meeting the limit, which grows with the large weights that a channel leaves.
For $u\bar u\to e^+e^-gg$, S1 needs $103\,\mathrm{min}$ on 32 cores and still delivers only $2.4\times10^5$ events, as some channels do not reach their share. The Breit--Wigner tails bring this to $75\,\mathrm{min}$ and $4.2\times10^5$ events, and the large-$|t|$ edge to $4\,\mathrm{min}$, for $8.1\times10^5$ events in S3 and $6.5\times10^5$ in S4.
For $pp\to W^+W^++2j$, the mass threshold edge halves the generation time, from $159$ to $77\,\mathrm{min}$, and its benefit also shows in $pp\to H+2j$ (see the paragraph on the mass threshold edge).
A sample is left short when a channel does not reach its share after four rounds of refine jobs: this also happens for $pp\to H+2j$ in S1 and S2 ($9.5\times10^5$ events) and for $pp\to W^+W^++2j$ ($2.9$--$4.8\times10^5$ events).
The mass threshold edge does not act in $pp\to e^+\nu_e j$, whose $t$-channel chain has no intermediate mass.

The final samples (blue) reproduce the \madspace{} tails within their statistical uncertainties where 3.8.0 showed deficits of tens of per cent, up to a factor two in the $m(e\nu)$ tail of $pp\to e^+\nu_e j$. For $pp\to W^+W^++2j$ and $pp\to H+2j$ (not shown), the agreement holds over the full dijet-mass range.
With the overweight limit enforced, the loss in effective sample size is below half a per cent, while the tails become unbiased.

\begin{figure}
  \centering
  \includegraphics[width=\textwidth]{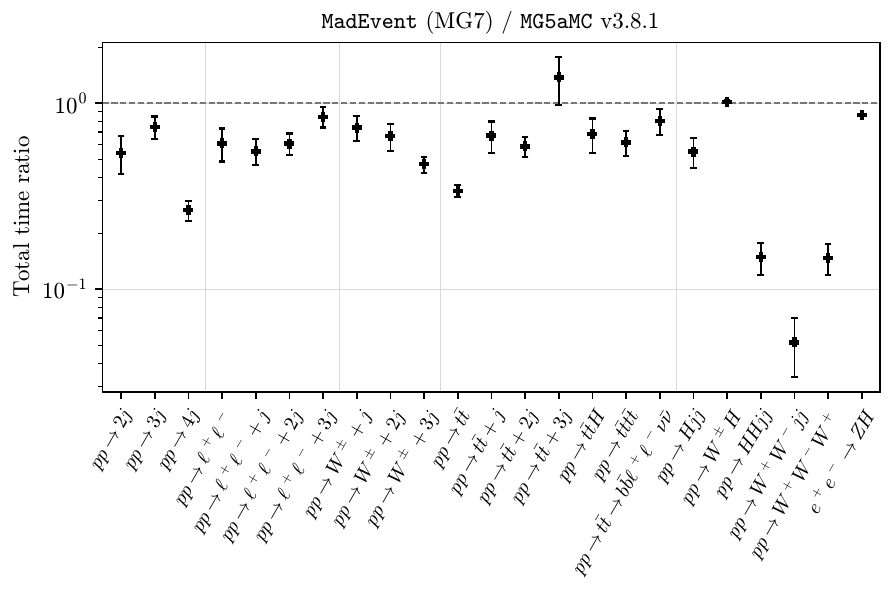}%
  \caption{Ratio of the wall time of the gridpack runs of \madevent{} (MG7), the \madevent{} mode of \mg{}, to that of \mgamc{} 3.8.1, for the processes of \cref{subsection_gpu_benchmark}. Each point is the ratio of the mean wall times over the same seeds; the error bars propagate the standard errors of the two means.}
  \label{fig_madevent_ps_time}
\end{figure}

\paragraph{Run time}
Besides removing these biases, the \madevent{} mode of \mg{}, labelled \madevent{} (MG7) as above, is also faster than \mgamc{} 3.8.1.
\Cref{fig_madevent_ps_time} shows the ratio of the wall times of the two generators for the generation of unweighted events, for the processes studied in \cref{subsection_gpu_benchmark}.
The gridpacks of the two generators are created from the same process definitions and run cards, and are run with $10^6$ requested events, or $10^5$ for $pp\to 4j$, $pp\to\ell^+\ell^-+3j$, $pp\to t\bar t+3j$ and $pp\to W^+W^-+2j$. The only difference is the overweight fraction of $10^{-2}$ that \madevent{} (MG7) enforces in every channel, which has no counterpart in \mgamc{}.
The runs use the \acr{CPU} node of \cref{subsection_gpu_benchmark}, an AMD EPYC 9655 processor with 95 of its 96 cores available to the runs.
The wall time covers the whole gridpack run: the event generation, the combination of the events into a single \acr{LHE} file and its compression.

\madevent{} (MG7) is faster for 21 of the 23 processes, with a median ratio of the wall times of $0.61$.
For 17 processes, the ratio lies between $0.34$, for $pp\to t\bar t$, and $0.87$, for $e^+e^-\to ZH$.
For most of these processes the event generation itself is slower, by up to a factor $2.2$, but this is more than compensated by the combination and the compression of the events, which are much faster in \madevent{} (MG7).
Of these 17 processes, only $pp\to\ell^+\ell^-+2j$ and $e^+e^-\to ZH$ also have a faster event generation, which takes about $30\%$ less time.
The gains are largest for $pp\to 4j$, $pp\to HH+2j$, $pp\to W^+W^-W^+$ and $pp\to W^+W^-+2j$, for which the event generation is also faster: \madevent{} (MG7) generates their events $4$ to $34$ times faster, and completes the whole run $4$ to $19$ times faster.
The two exceptions are $pp\to W^\pm H$, for which the run times agree within $2\%$, and $pp\to t\bar t+3j$, for which \madevent{} (MG7) takes $1.4\pm0.4$ times as long.
For the latter, the generation dominates both runs, and \madevent{} (MG7) delivers only $91\%$ of the requested events, since some channels do not reach their share within the overweight limit, as in \cref{tab_madevent_ps_steps}. Five other processes are short by up to $7\%$, so that per delivered event their ratios are larger by at most $8\%$.

\begin{table}
  \centering
  \input{plots/madevent_ps/tab_steps.tex}
  \caption{Cross section relative to \madspace{} (MS), Kish factor $N_{\rm eff}/N$ (\cref{eq_lo_intro_kish}), largest weight $w_{\rm max}$ in units of the nominal weight $w_{\rm nom}$, and share of the cross section carried by events with a weight above the nominal one (ow), for $10^6$ requested unweighted events and one seed. The samples are for $pp$ collisions at $13\,\mathrm{TeV}$ with the \nnpdf{}4.0 \acr{LO} \acrpl{PDF}, fixed renormalisation and factorisation scales of $91.188\,\mathrm{GeV}$ and the default cuts of \mg{}. The \mg{} samples are generated with an overweight allowance of $10^{-3}$ of the cross section, enforced on the combined sample, which leaves some samples short of the requested events (see the text).
  For $pp\to W^+W^++2j$, the invariant mass of the two jets is required to exceed $150\,\mathrm{GeV}$.
  The statistical uncertainty on the cross section is $0.01$--$0.05\%$ for each sample and $0.02$--$0.03\%$ for \madspace{}.
  S1 is the new generation strategy with the maps of \mgamc{} 3.8.0; S2--S4 add the Breit--Wigner tails (\cref{eq_madevent_ps_bw}), the large-$|t|$ edge (\cref{eq_madevent_ps_tedge}) and the mass threshold edge.}
  \label{tab_madevent_ps_steps}
\end{table}

%% file: plots/madevent_ps/tab_steps.tex
\begingroup\small\setlength{\tabcolsep}{3pt}%
\begin{tabular}{l?rrrr?rrrr}
\toprule
 & \multicolumn{4}{c?}{$u\bar u\to e^+e^-gg$} & \multicolumn{4}{c}{$pp\to e^+\nu_e j$} \\
 & $\sigma/\sigma_\text{MS}-1$ & $N_\text{eff}/N$ & $w_\text{max}$ & ow & $\sigma/\sigma_\text{MS}-1$ & $N_\text{eff}/N$ & $w_\text{max}$ & ow \\
\midrule
\mgamc{} 3.8.0 & $-0.21$\% & 1.000 & 1 & 0 & $-0.01$\% & 1.000 & 1 & 0 \\
S1: generation strategy & $-0.01$\% & 0.997 & 15 & 0.10\% & $+0.02$\% & 0.999 & 10 & 0.07\% \\
S2: + Breit--Wigner tails & $+0.01$\% & 0.998 & 16 & 0.08\% & $-0.02$\% & 1.000 & 8 & 0.05\% \\
S3: + large-$|t|$ edge & $-0.00$\% & 0.997 & 30 & 0.09\% & $+0.01$\% & 0.999 & 16 & 0.06\% \\
S4: + mass threshold edge & $+0.01$\% & 0.998 & 23 & 0.07\% & $+0.01$\% & 0.999 & 16 & 0.06\% \\
\midrule
 & \multicolumn{4}{c?}{$pp\to W^+W^++2j$ (QCD=0)} & \multicolumn{4}{c}{$pp\to H+2j$ (QCD=0)} \\
 & $\sigma/\sigma_\text{MS}-1$ & $N_\text{eff}/N$ & $w_\text{max}$ & ow & $\sigma/\sigma_\text{MS}-1$ & $N_\text{eff}/N$ & $w_\text{max}$ & ow \\
\midrule
\mgamc{} 3.8.0 & $-0.12$\% & 1.000 & 1 & 0 & $-0.09$\% & 1.000 & 1 & 0 \\
S1: generation strategy & $+0.01$\% & 0.999 & 22 & 0.02\% & $-0.02$\% & 0.997 & 29 & 0.09\% \\
S2: + Breit--Wigner tails & $+0.00$\% & 0.999 & 22 & 0.02\% & $-0.02$\% & 0.997 & 29 & 0.09\% \\
S3: + large-$|t|$ edge & $-0.01$\% & 1.000 & 8 & 0.02\% & $-0.00$\% & 0.997 & 44 & 0.10\% \\
S4: + mass threshold edge & $-0.02$\% & 1.000 & 10 & 0.02\% & $-0.00$\% & 0.998 & 25 & 0.10\% \\
\bottomrule
\end{tabular}
\endgroup

%% file: app_ci.tex
\section{Continuous integration and testing}
\label{appendix_ci}
\contributors{Daniele Massaro, Olivier Mattelaer}

A systematic validation is essential for a code base of the size of \mg{}, about 1.8 million lines of \python{}, \fortran{}, \rust{} and \cpp{} without its tests, its models and the third-party code, where a change in one component can affect another one that looks unrelated.
It matters even more now that part of the code is written with coding agents.
Every change of the \mg{} code is therefore tested by a \acr{CI} on GitHub Actions, run at each push to the main branch and on every pull request that is not a draft.

\paragraph{Infrastructure}
The tests run on three kinds of machines.
The GitHub-hosted runners provide Linux (Ubuntu 24.04, 8 virtual cores) and macOS (arm64 and x86-64) virtual machines; the macOS ones build and test the \madspace{} and \pyamplicol{} packages at each push to the main branch.
Twenty self-hosted AlmaLinux~10 virtual machines run the longer test suites: fifteen at CERN, five of them small (2 virtual cores, 2\,GB of memory and 8\,GB of scratch space) and ten large (4 virtual cores, 8\,GB of memory and 8\,GB of scratch space), and five large ones at UCLouvain (CISM).
Pull requests from forks of the repository run on the GitHub-hosted runners only.
The \acr{GPU} tests run on two \acr{HPC} clusters of UCLouvain and of the C\'ECI consortium, through their batch systems: a gateway runner submits a job that starts a runner on a \acr{GPU} node, which runs the tests and stops at the end.
The CUDA backend is tested on the NVIDIA \acrpl{GPU} of the manneback cluster, on the first one available among H200, A100, L40S and older models.
The HIP backend, which targets AMD hardware, is tested on the MI300A \acrpl{GPU} of the lemaitre4 cluster.
Both pipelines run after each push to the main branch.
A mirror of the GitHub repository on the CERN GitLab instance is planned: it will give access to additional \acr{CI} runners, and allow more extensive and deeper tests.

\paragraph{Tests per feature}
\Cref{tab_ci_tests} gives the number of tests run by the \acr{CI} on a pull request and at a push to the main branch, split by feature.
The \python{} test suite of \mg{} counts 6\,541 tests (5\,648 unit, 612 acceptance and 281 parallel tests), of which a pull request runs 6\,206 and a push to the main branch 6\,231, i.e.\ $95\%$ in both cases. The 25 tests run on the main branch only are long acceptance tests of the \acr{NLO} and loop code and the one that needs a \acr{GPU}.
The \madspace{} and \pyamplicol{} packages have test suites of their own. The 2\,258 tests of \madspace{} are run on Linux \acrpl{CPU} for each \acr{SIMD} mode and, at a push to the main branch, also on macOS and on \acrpl{GPU}. The full test suite of \pyamplicol{}, about 3\,950 \python{} and 1\,740 \rust{} tests, is run at each push to the main branch. A pull request runs a reduced set of about 800 \python{} tests (configuration \acr{API}, source and release contracts), and the full suite only when it changes \pyamplicol{} or the files it depends on.
In addition, 41 input--output tests compare the code written by the exporters with 49 reference directories.
Finally, 45 processes, from Drell--Yan production to multi-jet, top-quark and \acr{NLO} processes, are generated with $10^4$ events and their cross sections compared with references obtained with $10^6$ events. A deviation larger than $1\%$ plus three standard deviations of the Monte Carlo error fails the test.

\begin{table}[t]
\centering
\small
\begin{tabular}{l?rr}
\toprule
feature & pull request & main \\
\midrule
process generation, diagrams, colour, \helas{} objects & 467 & 467 \\
models, \acr{UFO}, parameter cards & 330 & 330 \\
\aloha{}, helicity routines, gauges & 250 & 250 \\
\fortran{} and \python{} exporters & 191 & 191 \\
\madevent{} \acr{LO} generation, \mlm{} merging, \gammaupc{} & 203 & 203 \\
\madmatrix{}: \cpp{}, \acr{SIMD}, \acr{GPU}, crossing, helicity recycling & 345 & 345 \\
\madspace{}, \madnis{}, gridpacks, cross-section regression & 455 & 455 \\
\acr{NLO}: \madfks{}, \mcatnlo{}, \fxfx{} & 743 & 760 \\
\acr{EW} Sudakov logarithms & 256 & 256 \\
\madloop{} and loop reduction & 681 & 687 \\
\madspin{}, decays and widths & 914 & 914 \\
reweighting and systematics & 226 & 227 \\
\pyamplicol{} interface & 68 & 68 \\
user interface, cards, event and \acr{PDF} tools & 1\,051 & 1\,052 \\
validation against \mgamc{} & 11 & 11 \\
test infrastructure & 15 & 15 \\
\midrule
\python{} test suite of \mg{} & 6\,206 & 6\,231 \\
\midrule
\madspace{} package & 2\,258 & 2\,258 \\
\pyamplicol{} package & $\approx 800$ & $\approx 5\,700$ \\
\bottomrule
\end{tabular}
\caption{Number of tests run by the \acr{CI} on a pull request (from a branch of the repository, not a draft) and at a push to the main branch: tests of the \python{} test suite of \mg{} per feature, and tests of the \madspace{} and \pyamplicol{} packages (\python{} and \rust{} tests for the latter; a pull request that changes \pyamplicol{} runs its full suite).}
\label{tab_ci_tests}
\end{table}

\paragraph{Consistency of the backends}
Several tests check that the backends of \madmatrix{} (\cref{subsection_madmatrix}) give the same matrix elements, each against a reference computed in the same job rather than stored in a file.
For nine processes, among them lepton scattering, \acr{VBF} production of $Z$, $H$ and $W^+W^-$, and $uq\to uq$, the standalone \fortran{} output serves as the reference, and the \mg{} \fortran{} code, with and without subprocess grouping and with the crossing fold of \cref{subsubsection_madmatrix_crossing}, and the \madmatrix{} \cpp{} code must reproduce it flavour by flavour, to a relative precision of $10^{-6}$ (leptons) and $10^{-5}$ (\acr{VBF}).
The \acr{SIMD} builds are compared with the scalar \texttt{all64} one in the \texttt{all64}, \texttt{denom64} and \texttt{all32} modes of \cref{subsubsection_madmatrix_validation}, to a relative precision of $10^{-12}$ in \texttt{all64} and $10^{-5}$ in the two others.
On the \acr{GPU} nodes, the CUDA and HIP builds are compared event by event with the scalar double-precision \acr{CPU} backend for eight processes, among them $pp\to t\bar t j$, $gg\to t\bar tZ$, $pp\to W^+ j$ and gluino-pair production, to a relative precision of $10^{-9}$ to $10^{-12}$, and the crossing fold is checked against the expanded subprocesses on $pp\to W^+ j$ and $W^++2j$.

\begin{figure}[htbp]
    \centering
    \includegraphics[width=0.7\textwidth]{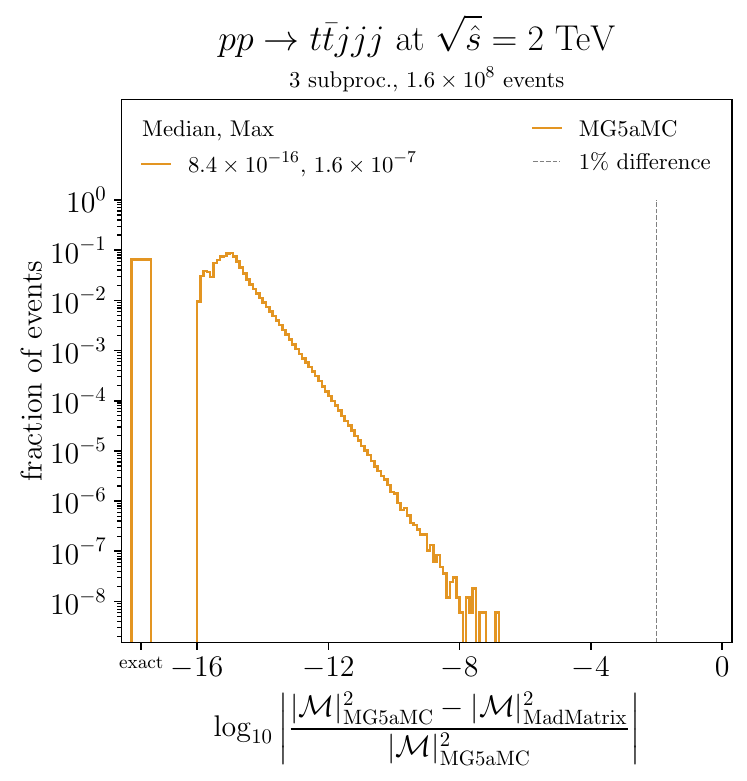}
    \caption{Example of a numerical-stability plot planned for the validation dashboard: relative difference between the $|\mathcal{M}|^2$ of \madmatrix{} and \mgamc{} for $pp\to t\bar t+3j$. Bitwise identical results are collected in the bin labelled ``exact''.}
    \label{fig_ci_dashboard_example}
\end{figure}

\paragraph{Numerical validation and planned dashboard}
We also plan to use the self-hosted runners, when they are idle, to feed a dashboard with numerical-stability plots and with histograms generated from gridpacks, for a high-accuracy validation of the \acr{LO} and \acr{NLO} event generation.
\Cref{fig_ci_dashboard_example} gives an example of such a numerical-stability plot. It is taken from the validation of \madmatrix{} against \mgamc{} on the four processes of \cref{subsubsection_madmatrix_validation}, and shows the distribution of the relative difference between the $|\mathcal{M}|^2$ of the two codes for $pp\to t\bar t+3j$, on a $\log_{10}$ scale.
Both codes are run in their standalone modes in double-precision arithmetic, with default compilation options otherwise, and evaluate identical phase-space points, generated by uniform sampling with \rambo{}~\cite{Kleiss:1985gy}.
The comparison is performed in the unitary gauge for one million points per partonic process, at a fixed partonic centre-of-mass energy of $\sqrt{\hat{s}} = 2\,\mathrm{TeV}$.
Both codes use the flavour grouping, described in \cref{subsubsection_madmatrix_flavour}, and evaluate each point once, for the same partonic process.
The comparison is purely \acr{CPU}-based, with \madmatrix{} using AVX2 instructions.
The smallest non-zero difference double precision can resolve is a single bit in the last place, which corresponds to a relative difference of about $10^{-16}$ (the double-precision unit round-off is $1.1 \times 10^{-16}$).
For all four processes, the distribution peaks below $10^{-14}$: for the majority of the points the two codes differ only in the last two to three of the approximately sixteen significant decimal digits of double precision.
In all cases the largest observed difference remains below $2.4\times10^{-7}$, four times the single-precision unit round-off of $6\times10^{-8}$.
For the electroweak processes, the comparison is repeated in the \acr{FD} gauge of \cref{subsection_gauge}, with the same level of agreement.
The three other processes behave alike and are not shown.

\paragraph{Caches and external tools}
The external tools needed by the tests (\lhapdf{}~\cite{Buckley:2014ana} and its \acr{PDF} sets, \pythia{}8~\cite{Bierlich:2022pfr}, \rivet{}~\cite{Bierlich:2019rhm} and \texttt{Contur}~\cite{Butterworth:2016sqg}, \texttt{eMELA}~\cite{Bertone:2022ktl}, the loop-reduction libraries of \cref{subsection_loop}, \rootx{}~\cite{Brun:1997pa} and \delphes{}~\cite{deFavereau:2013fsa}) and the builds of \madspace{}, \pyamplicol{} and \madtrex{} are not rebuilt by each job: they are kept in the cache of GitHub Actions, which a single workflow, run on the main branch only, is allowed to write, and which the test jobs only read.
This workflow installs each tool with the \texttt{install} command of \mg{} itself.
The command is therefore tested each time the caches are rebuilt, and the interfaces to these tools by the test jobs that use them. A weekly rebuild of the cache is planned, so that the \texttt{install} command is tested automatically.

\paragraph{Releases}
A release can only be published from a commit of the main branch for which the whole \acr{CI} is green.
When a release is created on GitHub, a workflow first checks that the ten test workflows have succeeded for the tagged commit; otherwise the release is put back to a draft.
Only then are the \madspace{} wheels built and published on PyPI, and the tarball of the code attached to the release.

\paragraph{Run time}
A push to the main branch starts about 130 jobs, twenty of them in the two \acr{GPU} pipelines.
Their summed run time is 23 to 30\,h, about two thirds of it on the GitHub-hosted runners; the \pyamplicol{} suite accounts for 6 to 13 of these hours, depending on whether its prepared models are found in the cache.
The results of all the other tests are available after about 1.5\,h, and those of \pyamplicol{} after about 3 to 6.5\,h. The \acr{GPU} tests take about 20\,min on the \acr{GPU} node, once the batch system has allocated it.
A pull request starts about 95 jobs and 14 to 17\,h of run time, without any macOS build, and its results are available after about 1.5\,h. One that changes \pyamplicol{} also runs its full test suite and the build of its Linux wheel, another 6 to 9\,h of run time and a duration of about 6.5\,h.
Over November 2026 the \acr{CI} ran about 86\,000 jobs and used $7.7\times10^5\,\mathrm{min}$ of run time, i.e.\ about $1.5$ years.

%% file: app_acronyms.tex
\section{Acronyms and symbols}
\label{appendix_acronyms}

The acronyms used in this paper are listed below in alphabetical order. Each is spelled out at its first occurrence in the text, whose page is given in the last column, with the exception of those formed from the names of their authors, which are spelled out only here, with their reference. In the text, every acronym links to its entry in this table.

\acronymtable

The following symbols are used throughout the paper without being defined again in each section; in the text, each links to its row.

\begin{center}
\begin{tabular}{l p{0.75\textwidth}}
\toprule Symbol & Meaning \\ \midrule
\symbolentry{muR} & Renormalisation scale \\
\symbolentry{muF} & Factorisation scale \\
\symbolentry{HT} & Scalar sum of the transverse masses of the final-state particles \\
\bottomrule
\end{tabular}
\end{center}

%% file: biblio.bib
@article{2612.15090,
    author = "Frederix, Rikkert and Torrielli, Paolo",
    title = "{MC@NLO matching to Pythia8 with local recoil: a proof of concept for t-channel single-top production}",
    eprint = "2612.15090",
    archivePrefix = "arXiv",
    primaryClass = "hep-ph",
    month = "12",
    year = "2026"
}

@article{AH:2023ewe,
    author = "A H, Ajjath and Chaubey, Ekta and Shao, Hua-Sheng",
    title = "{Two-loop massive QCD and QED helicity amplitudes for light-by-light scattering}",
    eprint = "2312.16966",
    archivePrefix = "arXiv",
    primaryClass = "hep-ph",
    doi = "10.1007/JHEP03(2024)121",
    journal = "JHEP",
    volume = "03",
    pages = "121",
    year = "2024"
}

@article{AH:2023kor,
    author = "A H, Ajjath and Chaubey, Ekta and Fraaije, Mathijs and Hirschi, Valentin and Shao, Hua-Sheng",
    title = "{Light-by-light scattering at next-to-leading order in QCD and QED}",
    eprint = "2312.16956",
    archivePrefix = "arXiv",
    primaryClass = "hep-ph",
    doi = "10.1016/j.physletb.2024.138555",
    journal = "Phys. Lett. B",
    volume = "851",
    pages = "138555",
    year = "2024"
}

@article{ALICE:1999edx,
    author = "Dellacasa, G. and others",
    collaboration = "ALICE",
    title = "{ALICE technical design report of the zero degree calorimeter (ZDC)}",
    reportNumber = "CERN-LHCC-99-05",
    month = "3",
    year = "1999"
}

@article{ATLAS:2017fur,
    author = "Aaboud, Morad and others",
    collaboration = "ATLAS",
    title = "{Evidence for light-by-light scattering in heavy-ion collisions with the ATLAS detector at the LHC}",
    eprint = "1702.01625",
    archivePrefix = "arXiv",
    primaryClass = "hep-ex",
    reportNumber = "CERN-EP-2016-316",
    doi = "10.1038/nphys4208",
    journal = "Nature Phys.",
    volume = "13",
    number = "9",
    pages = "852--858",
    year = "2017"
}

@article{ATLAS:2019azn,
    author = "Aad, Georges and others",
    collaboration = "ATLAS",
    title = "{Observation of light-by-light scattering in ultraperipheral Pb+Pb collisions with the ATLAS detector}",
    eprint = "1904.03536",
    archivePrefix = "arXiv",
    primaryClass = "hep-ex",
    reportNumber = "CERN-EP-2019-051",
    doi = "10.1103/PhysRevLett.123.052001",
    journal = "Phys. Rev. Lett.",
    volume = "123",
    number = "5",
    pages = "052001",
    year = "2019"
}

@article{ATLAS:2020iwi,
    author = "Aad, Georges and others",
    collaboration = "ATLAS",
    title = "{Observation of photon-induced $W^+W^-$ production in $pp$ collisions at $\sqrt{s}=13$ TeV using the ATLAS detector}",
    eprint = "2010.04019",
    archivePrefix = "arXiv",
    primaryClass = "hep-ex",
    reportNumber = "CERN-EP-2020-165",
    doi = "10.1016/j.physletb.2021.136190",
    journal = "Phys. Lett. B",
    volume = "816",
    pages = "136190",
    year = "2021"
}

@article{ATLAS:2022ryk,
    author = "Aad, Georges and others",
    collaboration = "ATLAS",
    title = "{Observation of the {\ensuremath{\gamma}}{\ensuremath{\gamma}}{\textrightarrow}{\ensuremath{\tau}}{\ensuremath{\tau}} Process in Pb+Pb Collisions and Constraints on the {\ensuremath{\tau}}-Lepton Anomalous Magnetic Moment with the ATLAS Detector}",
    eprint = "2204.13478",
    archivePrefix = "arXiv",
    primaryClass = "hep-ex",
    reportNumber = "CERN-EP-2022-079",
    doi = "10.1103/PhysRevLett.131.151802",
    journal = "Phys. Rev. Lett.",
    volume = "131",
    number = "15",
    pages = "151802",
    year = "2023"
}

@article{ATLAS:2023fsd,
    author = "Aad, Georges and others",
    collaboration = "ATLAS",
    title = "{Observation of quantum entanglement with top quarks at the ATLAS detector}",
    eprint = "2311.07288",
    archivePrefix = "arXiv",
    primaryClass = "hep-ex",
    reportNumber = "CERN-EP-2023-230",
    doi = "10.1038/s41586-024-07824-z",
    journal = "Nature",
    volume = "633",
    number = "8030",
    pages = "542--547",
    year = "2024"
}

@article{ATLAS:2024jry,
    author = "Aad, Georges and others",
    collaboration = "ATLAS",
    title = "{Measurement of off-shell Higgs boson production in the $H^*\rightarrow ZZ\rightarrow 4\ell$ decay channel using a neural simulation-based inference technique in 13{\,}TeV pp collisions with the ATLAS detector}",
    eprint = "2412.01548",
    archivePrefix = "arXiv",
    primaryClass = "hep-ex",
    reportNumber = "CERN-EP-2024-298",
    doi = "10.1088/1361-6633/adcd9a",
    journal = "Rept. Prog. Phys.",
    volume = "88",
    number = "5",
    pages = "057803",
    year = "2025"
}

@article{ATLAS:2025clx,
    author = "Aad, Georges and others",
    collaboration = "ATLAS",
    title = "{An implementation of neural simulation-based inference for parameter estimation in ATLAS}",
    eprint = "2412.01600",
    archivePrefix = "arXiv",
    primaryClass = "physics.data-an",
    reportNumber = "CERN-EP-2024-305",
    doi = "10.1088/1361-6633/add370",
    journal = "Rept. Prog. Phys.",
    volume = "88",
    number = "6",
    pages = "067801",
    year = "2025"
}

@article{Ablinger:2020qvo,
    author = {Ablinger, J. and Bl{\"u}mlein, J. and De Freitas, A. and Sch{\"o}nwald, K.},
    title = "{Subleading Logarithmic QED Initial State Corrections to $e^+e^- \rightarrow \gamma^*/{Z^{0}}^*$ to $O(\alpha^6 L^5)$}",
    eprint = "2004.04287",
    archivePrefix = "arXiv",
    primaryClass = "hep-ph",
    reportNumber = "DESY 19--231, DESY-19-231, DO-TH 19/32, TTP20--012, SAGEX 19--36",
    doi = "10.1016/j.nuclphysb.2020.115045",
    journal = "Nucl. Phys. B",
    volume = "955",
    pages = "115045",
    year = "2020"
}

@article{Actis:2016mpe,
    author = "Actis, Stefano and Denner, Ansgar and Hofer, Lars and Lang, Jean-Nicolas and Scharf, Andreas and Uccirati, Sandro",
    title = "{RECOLA: REcursive Computation of One-Loop Amplitudes}",
    eprint = "1605.01090",
    archivePrefix = "arXiv",
    primaryClass = "hep-ph",
    reportNumber = "ICCUB-16-020",
    doi = "10.1016/j.cpc.2017.01.004",
    journal = "Comput. Phys. Commun.",
    volume = "214",
    pages = "140--173",
    year = "2017"
}

@article{Adler:2000bd,
    author = "Adler, Clemens and Denisov, Alexei and Garcia, Edmundo and Murray, Michael J. and Strobele, Herbert and White, Sebastian N.",
    title = "{The RHIC zero degree calorimeter}",
    eprint = "nucl-ex/0008005",
    archivePrefix = "arXiv",
    doi = "10.1016/S0168-9002(01)00627-1",
    journal = "Nucl. Instrum. Meth. A",
    volume = "470",
    pages = "488--499",
    year = "2001"
}

@misc{Adler:2023pigz,
    author = "Adler, Mark",
    title = "{pigz}",
    howpublished = "\url{https://zlib.net/pigz/}, version 2.8",
    year = "2023"
}

@article{Adolphsen:2013jya,
    editor = "Adolphsen, Chris and others",
    title = "{The International Linear Collider Technical Design Report - Volume 3.I: Accelerator {\textbackslash}{\&} in the Technical Design Phase}",
    eprint = "1306.6353",
    archivePrefix = "arXiv",
    primaryClass = "physics.acc-ph",
    reportNumber = "ILC-REPORT-2013-040, ANL-HEP-TR-13-20, BNL-100603-2013-IR, IRFU-13-59, CERN-ATS-2013-037, COCKCROFT-13-10, CLNS-13-2085, DESY-13-062, FERMILAB-TM-2554, IHEP-AC-ILC-2013-001, INFN-13-04-LNF, JAI-2013-001, JINR-E9-2013-35, JLAB-R-2013-01, KEK-REPORT-2013-1, KNU-CHEP-ILC-2013-1, LLNL-TR-635539, SLAC-R-1004, ILC-HIGRADE-REPORT-2013-003",
    doi = "10.2172/1347941",
    month = "6",
    year = "2013"
}

@article{Aebischer:2018bkb,
    author = "Aebischer, Jason and Kumar, Jacky and Straub, David M.",
    title = "{Wilson: a Python package for the running and matching of Wilson coefficients above and below the electroweak scale}",
    eprint = "1804.05033",
    archivePrefix = "arXiv",
    primaryClass = "hep-ph",
    doi = "10.1140/epjc/s10052-018-6492-7",
    journal = "Eur. Phys. J. C",
    volume = "78",
    number = "12",
    pages = "1026",
    year = "2018"
}

@article{Aeppli:1993rs,
    author = "Aeppli, Andre and van Oldenborgh, Geert Jan and Wyler, Daniel",
    title = "{Unstable particles in one loop calculations}",
    eprint = "hep-ph/9312212",
    archivePrefix = "arXiv",
    reportNumber = "PSI-PR-93-22, ZU-TH-30-93, TTP-93-33",
    doi = "10.1016/0550-3213(94)90195-3",
    journal = "Nucl. Phys. B",
    volume = "428",
    pages = "126--146",
    year = "1994"
}

@article{Afik:2020onf,
    author = "Afik, Yoav and de Nova, Juan Ram{\'o}n Mu{\~n}oz",
    title = "{Entanglement and quantum tomography with top quarks at the LHC}",
    eprint = "2003.02280",
    archivePrefix = "arXiv",
    primaryClass = "quant-ph",
    doi = "10.1140/epjp/s13360-021-01902-1",
    journal = "Eur. Phys. J. Plus",
    volume = "136",
    number = "9",
    pages = "907",
    year = "2021"
}

@article{Afik:2022dgh,
    author = "Afik, Yoav and de Nova, Juan Ram{\'o}n Mu{\~n}oz",
    title = "{Quantum Discord and Steering in Top Quarks at the LHC}",
    eprint = "2209.03969",
    archivePrefix = "arXiv",
    primaryClass = "quant-ph",
    doi = "10.1103/PhysRevLett.130.221801",
    journal = "Phys. Rev. Lett.",
    volume = "130",
    number = "22",
    pages = "221801",
    year = "2023"
}

@article{Afik:2025ejh,
    author = "Afik, Yoav and others",
    title = "{Quantum information meets high-energy physics: input to the update of the European strategy for particle physics}",
    eprint = "2504.00086",
    archivePrefix = "arXiv",
    primaryClass = "hep-ph",
    doi = "10.1140/epjp/s13360-025-06752-9",
    journal = "Eur. Phys. J. Plus",
    volume = "140",
    number = "9",
    pages = "855",
    year = "2025"
}

@article{Agarwal:2024pod,
    author = "Agarwal, Bakul and Jones, Stephen and Kerner, Matthias and von Manteuffel, Andreas",
    title = "{Complete Next-to-Leading Order QCD Corrections to ZZ Production in Gluon Fusion}",
    eprint = "2404.05684",
    archivePrefix = "arXiv",
    primaryClass = "hep-ph",
    reportNumber = "IPPP/24/16, KA-TP-05-2024, MSUHEP-24-005, P3H-24-023",
    doi = "10.1103/PhysRevLett.134.031901",
    journal = "Phys. Rev. Lett.",
    volume = "134",
    number = "3",
    pages = "031901",
    year = "2025"
}

@article{Aguilar-Saavedra:2022uye,
    author = "Aguilar-Saavedra, J. A. and Casas, J. A.",
    title = "{Improved tests of entanglement and Bell inequalities with LHC tops}",
    eprint = "2205.00542",
    archivePrefix = "arXiv",
    primaryClass = "hep-ph",
    reportNumber = "IFT-UAM/CSIC-22-45",
    doi = "10.1140/epjc/s10052-022-10630-4",
    journal = "Eur. Phys. J. C",
    volume = "82",
    number = "8",
    pages = "666",
    year = "2022"
}

@article{Aiko:2023xui,
    author = "Aiko, Masashi and Kanemura, Shinya and Kikuchi, Mariko and Sakurai, Kodai and Yagyu, Kei",
    title = "{H-COUP Version 3: A program for one-loop corrected decays of any Higgs bosons in non-minimal Higgs models}",
    eprint = "2311.15892",
    archivePrefix = "arXiv",
    primaryClass = "hep-ph",
    reportNumber = "KEK-TH-2578, OU-HET 1201, NU-EHET 002, TU-1214",
    doi = "10.1016/j.cpc.2024.109231",
    journal = "Comput. Phys. Commun.",
    volume = "301",
    pages = "109231",
    year = "2024"
}

@article{AlKadhim:2025npf,
    author = "Al Kadhim, Ali and Prosper, Harrison B. and Mrenna, Stephen",
    title = "{Bayesian optimization of pythia8 tunes}",
    eprint = "2505.11675",
    archivePrefix = "arXiv",
    primaryClass = "hep-ph",
    reportNumber = "AAPM/123-QED, FERMILAB-PUB-25-0323-CSAID",
    doi = "10.1103/1hn2-hz4q",
    journal = "Phys. Rev. D",
    volume = "112",
    number = "5",
    pages = "056012",
    year = "2025"
}

@article{Alekhin:2017kpj,
    author = {Alekhin, S. and Bl{\"u}mlein, J. and Moch, S. and Placakyte, R.},
    title = "{Parton distribution functions, $\alpha_s$, and heavy-quark masses for LHC Run II}",
    eprint = "1701.05838",
    archivePrefix = "arXiv",
    primaryClass = "hep-ph",
    reportNumber = "DESY-16-179, DO-TH-16-13",
    doi = "10.1103/PhysRevD.96.014011",
    journal = "Phys. Rev. D",
    volume = "96",
    number = "1",
    pages = "014011",
    year = "2017"
}

@article{Alguero:2021dig,
    author = {Alguero, Ga{\"e}l and Heisig, Jan and Khosa, Charanjit K. and Kraml, Sabine and Kulkarni, Suchita and Lessa, Andre and Reyes-Gonz{\'a}lez, Humberto and Waltenberger, Wolfgang and Wongel, Alicia},
    title = "{Constraining new physics with SModelS version 2}",
    eprint = "2112.00769",
    archivePrefix = "arXiv",
    primaryClass = "hep-ph",
    reportNumber = "TTK-21-50",
    doi = "10.1007/JHEP08(2022)068",
    journal = "JHEP",
    volume = "08",
    pages = "068",
    year = "2022"
}

@article{Alioli:2010xd,
    author = "Alioli, Simone and Nason, Paolo and Oleari, Carlo and Re, Emanuele",
    title = "{A general framework for implementing NLO calculations in shower Monte Carlo programs: the POWHEG BOX}",
    eprint = "1002.2581",
    archivePrefix = "arXiv",
    primaryClass = "hep-ph",
    reportNumber = "DESY-10-018, SFB-CPP-10-22, IPPP-10-11, DCPT-10-22",
    doi = "10.1007/JHEP06(2010)043",
    journal = "JHEP",
    volume = "06",
    pages = "043",
    year = "2010"
}

@article{Alioli:2015toa,
    author = "Alioli, Simone and Bauer, Christian W. and Berggren, Calvin and Tackmann, Frank J. and Walsh, Jonathan R.",
    title = "{Drell-Yan production at NNLL'+NNLO matched to parton showers}",
    eprint = "1508.01475",
    archivePrefix = "arXiv",
    primaryClass = "hep-ph",
    reportNumber = "CERN-PH-TH-2015-185, DESY-15-136",
    doi = "10.1103/PhysRevD.92.094020",
    journal = "Phys. Rev. D",
    volume = "92",
    number = "9",
    pages = "094020",
    year = "2015"
}

@article{Alioli:2021wpn,
    author = {Alioli, Simone and Ferrario Ravasio, Silvia and Lindert, Jonas M. and R{\"o}ntsch, Raoul},
    title = "{Four-lepton production in gluon fusion at NLO matched to parton showers}",
    eprint = "2102.07783",
    archivePrefix = "arXiv",
    primaryClass = "hep-ph",
    reportNumber = "IPPP/20/79, CERN-TH-2021-022",
    doi = "10.1140/epjc/s10052-021-09470-5",
    journal = "Eur. Phys. J. C",
    volume = "81",
    number = "8",
    pages = "687",
    year = "2021"
}

@article{Alloul:2013bka,
    author = "Alloul, Adam and Christensen, Neil D. and Degrande, C{\'e}line and Duhr, Claude and Fuks, Benjamin",
    title = "{FeynRules  2.0 - A complete toolbox for tree-level phenomenology}",
    eprint = "1310.1921",
    archivePrefix = "arXiv",
    primaryClass = "hep-ph",
    reportNumber = "CERN-PH-TH-2013-239, MCNET-13-14, IPPP-13-71, DCPT-13-142, PITT-PACC-1308",
    doi = "10.1016/j.cpc.2014.04.012",
    journal = "Comput. Phys. Commun.",
    volume = "185",
    pages = "2250--2300",
    year = "2014"
}

@article{Alonso:2013hga,
    author = "Alonso, Rodrigo and Jenkins, Elizabeth E. and Manohar, Aneesh V. and Trott, Michael",
    title = "{Renormalization Group Evolution of the Standard Model Dimension Six Operators III: Gauge Coupling Dependence and Phenomenology}",
    eprint = "1312.2014",
    archivePrefix = "arXiv",
    primaryClass = "hep-ph",
    reportNumber = "CERN-PH-TH-2013-305, CERN-PH-TH/2013-305",
    doi = "10.1007/JHEP04(2014)159",
    journal = "JHEP",
    volume = "04",
    pages = "159",
    year = "2014"
}

@article{Altarelli:1977zs,
    author = "Altarelli, Guido and Parisi, G.",
    title = "{Asymptotic Freedom in Parton Language}",
    reportNumber = "LPTENS-77-6",
    doi = "10.1016/0550-3213(77)90384-4",
    journal = "Nucl. Phys. B",
    volume = "126",
    pages = "298--318",
    year = "1977"
}

@article{Alwall:2006yp,
    author = "Alwall, J. and others",
    title = "{A Standard format for Les Houches event files}",
    eprint = "hep-ph/0609017",
    archivePrefix = "arXiv",
    reportNumber = "FERMILAB-PUB-06-337-T, CERN-LCGAPP-2006-03",
    doi = "10.1016/j.cpc.2006.11.010",
    journal = "Comput. Phys. Commun.",
    volume = "176",
    pages = "300--304",
    year = "2007"
}

@article{Alwall:2007fs,
    author = "Alwall, Johan and others",
    title = "{Comparative study of various algorithms for the merging of parton showers and matrix elements in hadronic collisions}",
    eprint = "0706.2569",
    archivePrefix = "arXiv",
    primaryClass = "hep-ph",
    reportNumber = "SLAC-PUB-12604, CERN-PH-TH-2007-066, LU-TP-07-13, KA-TP-06-2007, DCPT-07-62, IPPP-07-31",
    doi = "10.1140/epjc/s10052-007-0490-5",
    journal = "Eur. Phys. J. C",
    volume = "53",
    pages = "473--500",
    year = "2008"
}

@article{Alwall:2007st,
    author = "Alwall, Johan and Demin, Pavel and de Visscher, Simon and Frederix, Rikkert and Herquet, Michel and Maltoni, Fabio and Plehn, Tilman and Rainwater, David L. and Stelzer, Tim",
    title = "{MadGraph/MadEvent v4: The New Web Generation}",
    eprint = "0706.2334",
    archivePrefix = "arXiv",
    primaryClass = "hep-ph",
    reportNumber = "SLAC-PUB-12603, CP3-07-17",
    doi = "10.1088/1126-6708/2007/09/028",
    journal = "JHEP",
    volume = "09",
    pages = "028",
    year = "2007"
}

@article{Alwall:2011uj,
    author = "Alwall, Johan and Herquet, Michel and Maltoni, Fabio and Mattelaer, Olivier and Stelzer, Tim",
    title = "{MadGraph 5 : Going Beyond}",
    eprint = "1106.0522",
    archivePrefix = "arXiv",
    primaryClass = "hep-ph",
    reportNumber = "FERMILAB-PUB-11-448-T",
    doi = "10.1007/JHEP06(2011)128",
    journal = "JHEP",
    volume = "06",
    pages = "128",
    year = "2011"
}

@article{Alwall:2014bza,
    author = {Alwall, Johan and Duhr, Claude and Fuks, Benjamin and Mattelaer, Olivier and {\"O}zt{\"u}rk, Deniz Gizem and Shen, Chia-Hsien},
    title = "{Computing decay rates for new physics theories with FeynRules  and MadGraph 5{\_}aMC@NLO}",
    eprint = "1402.1178",
    archivePrefix = "arXiv",
    primaryClass = "hep-ph",
    reportNumber = "CERN-PH-TH-2014-020, MCNET-14-03, IPPP-14-10, DCPT-14-20, CP3-14-11, CALT-68-2877, ZU-TH-02-14",
    doi = "10.1016/j.cpc.2015.08.031",
    journal = "Comput. Phys. Commun.",
    volume = "197",
    pages = "312--323",
    year = "2015"
}

@article{Alwall:2014hca,
    author = "Alwall, J. and Frederix, R. and Frixione, S. and Hirschi, V. and Maltoni, F. and Mattelaer, O. and Shao, H. -S. and Stelzer, T. and Torrielli, P. and Zaro, M.",
    title = "{The automated computation of tree-level and next-to-leading order differential cross sections, and their matching to parton shower simulations}",
    eprint = "1405.0301",
    archivePrefix = "arXiv",
    primaryClass = "hep-ph",
    reportNumber = "CERN-PH-TH-2014-064, CP3-14-18, LPN14-066, MCNET-14-09, ZU-TH-14-14",
    doi = "10.1007/JHEP07(2014)079",
    journal = "JHEP",
    volume = "07",
    pages = "079",
    year = "2014"
}

@article{Amati:1978by,
    author = "Amati, D. and Petronzio, R. and Veneziano, G.",
    title = "{Relating Hard QCD Processes Through Universality of Mass Singularities. 2.}",
    reportNumber = "CERN-TH-2527",
    doi = "10.1016/0550-3213(78)90430-3",
    journal = "Nucl. Phys. B",
    volume = "146",
    pages = "29--49",
    year = "1978"
}

@article{Amati:1978wx,
    author = "Amati, D. and Petronzio, R. and Veneziano, G.",
    title = "{Relating Hard QCD Processes Through Universality of Mass Singularities}",
    reportNumber = "CERN-TH-2470",
    doi = "10.1016/0550-3213(78)90313-9",
    journal = "Nucl. Phys. B",
    volume = "140",
    pages = "54--72",
    year = "1978"
}

@article{Ambrogi:2018jqj,
    author = "Ambrogi, Federico and Arina, Chiara and Backovic, Mihailo and Heisig, Jan and Maltoni, Fabio and Mantani, Luca and Mattelaer, Olivier and Mohlabeng, Gopolang",
    title = "{MadDM v.3.0: a Comprehensive Tool for Dark Matter Studies}",
    eprint = "1804.00044",
    archivePrefix = "arXiv",
    primaryClass = "hep-ph",
    reportNumber = "CP3-18-26, MCnet-18-07, MCNET-18-07",
    doi = "10.1016/j.dark.2018.11.009",
    journal = "Phys. Dark Univ.",
    volume = "24",
    pages = "100249",
    year = "2019"
}

@article{Andersen:2014efa,
    author = "Andersen, J. R. and others",
    title = "{Les Houches 2013: Physics at TeV Colliders: Standard Model Working Group Report}",
    eprint = "1405.1067",
    archivePrefix = "arXiv",
    primaryClass = "hep-ph",
    month = "5",
    year = "2014"
}

@article{Andersen:2020sjs,
    author = {Andersen, Jeppe R. and G{\"u}tschow, Christian and Maier, Andreas and Prestel, Stefan},
    title = "{A Positive Resampler for Monte Carlo events with negative weights}",
    eprint = "2005.09375",
    archivePrefix = "arXiv",
    primaryClass = "hep-ph",
    reportNumber = "DCPT/20/30, DESY-20-090, DESY 20-090, IPPP/20/15, LU-TP-20-21, MCNET-20-14, SAGEX-20-12, MCNET-20-14,
  SAGEX-20-12",
    doi = "10.1140/epjc/s10052-020-08548-w",
    journal = "Eur. Phys. J. C",
    volume = "80",
    number = "11",
    pages = "1007",
    year = "2020"
}

@article{Andersen:2021mvw,
    author = "Andersen, Jeppe R. and Maier, Andreas",
    title = "{Unbiased elimination of negative weights in Monte Carlo samples}",
    eprint = "2109.07851",
    archivePrefix = "arXiv",
    primaryClass = "hep-ph",
    reportNumber = "DCPT/21/54, DESY 21-135, IPPP/21/27, MCNET-21-14, SAGEX-21-29",
    doi = "10.1140/epjc/s10052-022-10372-3",
    journal = "Eur. Phys. J. C",
    volume = "82",
    number = "5",
    pages = "433",
    year = "2022"
}

@article{Andersen:2023cku,
    author = "Andersen, Jeppe R. and Maier, Andreas and Ma{\^\i}tre, Daniel",
    title = "{Efficient negative-weight elimination in large high-multiplicity Monte Carlo event samples}",
    eprint = "2303.15246",
    archivePrefix = "arXiv",
    primaryClass = "hep-ph",
    reportNumber = "IPPP/23/15, DCPT/23/30, DESY-23-037",
    doi = "10.1140/epjc/s10052-023-11905-0",
    journal = "Eur. Phys. J. C",
    volume = "83",
    number = "9",
    pages = "835",
    year = "2023"
}

@article{Andersson:1983ia,
    author = "Andersson, Bo and Gustafson, G. and Ingelman, G. and Sjostrand, T.",
    title = "{Parton Fragmentation and String Dynamics}",
    reportNumber = "LU-TP-83-10",
    doi = "10.1016/0370-1573(83)90080-7",
    journal = "Phys. Rept.",
    volume = "97",
    pages = "31--145",
    year = "1983"
}

@article{Aoude:2022aro,
    author = "Aoude, Rafael and Maltoni, Fabio and Mattelaer, Olivier and Severi, Claudio and Vryonidou, Eleni",
    title = "{Renormalisation group effects on SMEFT interpretations of LHC data}",
    eprint = "2212.05067",
    archivePrefix = "arXiv",
    primaryClass = "hep-ph",
    reportNumber = "IRMP-CP3-22-55",
    doi = "10.1007/JHEP09(2023)191",
    journal = "JHEP",
    volume = "09",
    pages = "191",
    year = "2023"
}

@article{Aoude:2023hxv,
    author = "Aoude, Rafael and Madge, Eric and Maltoni, Fabio and Mantani, Luca",
    title = "{Probing new physics through entanglement in diboson production}",
    eprint = "2307.09675",
    archivePrefix = "arXiv",
    primaryClass = "hep-ph",
    reportNumber = "IRMP-CP3-23-37",
    doi = "10.1007/JHEP12(2023)017",
    journal = "JHEP",
    volume = "12",
    pages = "017",
    year = "2023"
}

@article{Araz:2020lnp,
    author = "Araz, Jack Y. and Fuks, Benjamin and Polykratis, Georgios",
    title = "{Simplified fast detector simulation in MADANALYSIS 5}",
    eprint = "2006.09387",
    archivePrefix = "arXiv",
    primaryClass = "hep-ph",
    doi = "10.1140/epjc/s10052-021-09052-5",
    journal = "Eur. Phys. J. C",
    volume = "81",
    number = "4",
    pages = "329",
    year = "2021"
}

@article{Argyres:1995ym,
    author = "Argyres, Ernestos N. and Beenakker, Wim and van Oldenborgh, Geert Jan and Denner, Ansgar and Dittmaier, Stefan and Hoogland, Jiri and Kleiss, Ronald and Papadopoulos, Costas G. and Passarino, Giampiero",
    title = "{Stable calculations for unstable particles: Restoring gauge invariance}",
    eprint = "hep-ph/9507216",
    archivePrefix = "arXiv",
    reportNumber = "INLO-PUB-8-95",
    doi = "10.1016/0370-2693(95)01002-8",
    journal = "Phys. Lett. B",
    volume = "358",
    pages = "339--346",
    year = "1995"
}

@article{Argyropoulos:2026qnd,
    author = "Argyropoulos, Spyros and Durupt, Valentin and Mattelaer, Olivier",
    title = "{MadSpin2: automated spin-entangled decays of heavy resonances via the spin-density matrix formalism}",
    eprint = "2609.02794",
    archivePrefix = "arXiv",
    primaryClass = "hep-ph",
    reportNumber = "IRMP-CP3-26-28, COMETA-2026-33, MLQC4FC-2026-0003",
    month = "9",
    year = "2026"
}

@article{Arina:2021gfn,
    author = "Arina, Chiara and Heisig, Jan and Maltoni, Fabio and Massaro, Daniele and Mattelaer, Olivier",
    title = "{Indirect dark-matter detection with MadDM v3.2 {\textendash} Lines and Loops}",
    eprint = "2107.04598",
    archivePrefix = "arXiv",
    primaryClass = "hep-ph",
    reportNumber = "CP3-21-46, MCNET-21-09, TTK-21-25",
    doi = "10.1140/epjc/s10052-023-11377-2",
    journal = "Eur. Phys. J. C",
    volume = "83",
    number = "3",
    pages = "241",
    year = "2023"
}

@article{Artoisenet:2007qm,
    author = "Artoisenet, Pierre and Maltoni, Fabio and Stelzer, Tim",
    title = "{Automatic generation of quarkonium amplitudes in NRQCD}",
    eprint = "0712.2770",
    archivePrefix = "arXiv",
    primaryClass = "hep-ph",
    reportNumber = "CP3-07-31",
    doi = "10.1088/1126-6708/2008/02/102",
    journal = "JHEP",
    volume = "02",
    pages = "102",
    year = "2008"
}

@article{Artoisenet:2012st,
    author = "Artoisenet, Pierre and Frederix, Rikkert and Mattelaer, Olivier and Rietkerk, Robbert",
    title = "{Automatic spin-entangled decays of heavy resonances in Monte Carlo simulations}",
    eprint = "1212.3460",
    archivePrefix = "arXiv",
    primaryClass = "hep-ph",
    reportNumber = "NIKHEF-2012-021, CERN-PH-TH-2012-329",
    doi = "10.1007/JHEP03(2013)015",
    journal = "JHEP",
    volume = "03",
    pages = "015",
    year = "2013"
}

@article{Asadi:2026kpt,
    author = "Asadi, Pouya and Batz, Austin and Homiller, Samuel and Yu, Tien-Tien",
    title = "{On the Run from the Dark Side of the Muon}",
    eprint = "2602.16771",
    archivePrefix = "arXiv",
    primaryClass = "hep-ph",
    reportNumber = "PITT-PACC-2603",
    month = "2",
    year = "2026"
}

@article{Assi:2026mzp,
    author = "Assi, Beno{\^\i}t and Poncelet, Rene and Whitehead, James",
    title = "{Positive-weight moment matching at NNLO and beyond}",
    eprint = "2610.38712",
    archivePrefix = "arXiv",
    primaryClass = "hep-ph",
    reportNumber = "IFJPAN-IV-2026-23, MCNET-26-35",
    month = "10",
    year = "2026"
}

@article{Aylett-Bullock:2021hmo,
    author = "Aylett-Bullock, Joseph and Badger, Simon and Moodie, Ryan",
    title = "{Optimising simulations for diphoton production at hadron colliders using amplitude neural networks}",
    eprint = "2106.09474",
    archivePrefix = "arXiv",
    primaryClass = "hep-ph",
    doi = "10.1007/JHEP08(2021)066",
    journal = "JHEP",
    volume = "08",
    pages = "066",
    year = "2021"
}

@article{Backovic:2013dpa,
    author = "Backovic, Mihailo and Kong, Kyoungchul and McCaskey, Mathew",
    title = "{MadDM v.1.0: Computation of Dark Matter Relic Abundance Using MadGraph5}",
    eprint = "1308.4955",
    archivePrefix = "arXiv",
    primaryClass = "hep-ph",
    doi = "10.1016/j.dark.2014.04.001",
    journal = "Physics of the Dark Universe",
    volume = "5-6",
    pages = "18--28",
    year = "2014"
}

@article{Backovic:2015cra,
    author = "Backovi{\'c}, Mihailo and Martini, Antony and Mattelaer, Olivier and Kong, Kyoungchul and Mohlabeng, Gopolang",
    title = "{Direct Detection of Dark Matter with MadDM v.2.0}",
    eprint = "1505.04190",
    archivePrefix = "arXiv",
    primaryClass = "hep-ph",
    doi = "10.1016/j.dark.2015.09.001",
    journal = "Phys. Dark Univ.",
    volume = "9-10",
    pages = "37--50",
    month = "5",
    year = "2015"
}

@article{Badger:2012pg,
    author = "Badger, Simon and Biedermann, Benedikt and Uwer, Peter and Yundin, Valery",
    title = "{Numerical evaluation of virtual corrections to multi-jet production in massless QCD}",
    eprint = "1209.0100",
    archivePrefix = "arXiv",
    primaryClass = "hep-ph",
    reportNumber = "HU-EP-12-29",
    doi = "10.1016/j.cpc.2013.03.018",
    journal = "Comput. Phys. Commun.",
    volume = "184",
    pages = "1981--1998",
    year = "2013"
}

@article{Badger:2020uow,
    author = "Badger, Simon and Bullock, Joseph",
    title = "{Using neural networks for efficient evaluation of high multiplicity scattering amplitudes}",
    eprint = "2002.07516",
    archivePrefix = "arXiv",
    primaryClass = "hep-ph",
    reportNumber = "IPPP/20/5",
    doi = "10.1007/JHEP06(2020)114",
    journal = "JHEP",
    volume = "06",
    pages = "114",
    year = "2020"
}

@article{Badger:2021ohm,
    author = "Badger, Simon and Gehrmann, Thomas and Marcoli, Matteo and Moodie, Ryan",
    title = "{Next-to-leading order QCD corrections to diphoton-plus-jet production through gluon fusion at the LHC}",
    eprint = "2109.12003",
    archivePrefix = "arXiv",
    primaryClass = "hep-ph",
    reportNumber = "IPPP/21/31, ZU-TH 45/21",
    doi = "10.1016/j.physletb.2021.136802",
    journal = "Phys. Lett. B",
    volume = "824",
    pages = "136802",
    year = "2022"
}

@article{Badger:2022hwf,
    author = "Badger, Simon and Butter, Anja and Luchmann, Michel and Pitz, Sebastian and Plehn, Tilman",
    title = "{Loop amplitudes from precision networks}",
    eprint = "2206.14831",
    archivePrefix = "arXiv",
    primaryClass = "hep-ph",
    doi = "10.21468/SciPostPhysCore.6.2.034",
    journal = "SciPost Phys. Core",
    volume = "6",
    pages = "034",
    year = "2023"
}

@article{Badger:2023mgf,
    author = "Badger, Simon and Czakon, Micha{\l} and Hartanto, Heribertus Bayu and Moodie, Ryan and Peraro, Tiziano and Poncelet, Rene and Zoia, Simone",
    title = "{Isolated photon production in association with a jet pair through next-to-next-to-leading order in QCD}",
    eprint = "2304.06682",
    archivePrefix = "arXiv",
    primaryClass = "hep-ph",
    reportNumber = "Cavendish-HEP-23/02, P3H-23-022, TTK-23-09",
    doi = "10.1007/JHEP10(2023)071",
    journal = "JHEP",
    volume = "10",
    pages = "071",
    year = "2023"
}

@article{Baglio:2013iia,
    author = {Baglio, J. and Gr{\"o}ber, R. and M{\"u}hlleitner, M. and Nhung, D. T. and Rzehak, H. and Spira, M. and Streicher, J. and Walz, K.},
    title = "{NMSSMCALC: A Program Package for the Calculation of Loop-Corrected Higgs Boson Masses and Decay Widths in the (Complex) NMSSM}",
    eprint = "1312.4788",
    archivePrefix = "arXiv",
    primaryClass = "hep-ph",
    reportNumber = "FR-PHENO-2013-017, KA-TP-40-2013, PSI-PR-13-16, SFB-CPP-13-112",
    doi = "10.1016/j.cpc.2014.08.005",
    journal = "Comput. Phys. Commun.",
    volume = "185",
    number = "12",
    pages = "3372--3391",
    year = "2014"
}

@article{Baglio:2013toa,
    author = "Baglio, Julien and Ninh, Le Duc and Weber, Marcus M.",
    title = "{Massive gauge boson pair production at the LHC: a next-to-leading order story}",
    eprint = "1307.4331",
    archivePrefix = "arXiv",
    primaryClass = "hep-ph",
    reportNumber = "KA-TP-18-2013, SFB-CPP-13-47",
    doi = "10.1103/PhysRevD.94.099902",
    journal = "Phys. Rev. D",
    volume = "88",
    pages = "113005",
    year = "2013",
    note = "[Erratum: Phys.Rev.D 94, 099902 (2016)]"
}

@article{Bahl:2024gyt,
    author = "Bahl, Henning and Elmer, Nina and Favaro, Luigi and Haussmann, Manuel and Plehn, Tilman and Winterhalder, Ramon",
    title = "{Accurate surrogate amplitudes with calibrated uncertainties}",
    eprint = "2412.12069",
    archivePrefix = "arXiv",
    primaryClass = "hep-ph",
    doi = "10.21468/SciPostPhysCore.8.4.073",
    journal = "SciPost Phys. Core",
    volume = "8",
    pages = "073",
    year = "2025"
}

@article{Bahl:2025xvx,
    author = "Bahl, Henning and Elmer, Nina and Plehn, Tilman and Winterhalder, Ramon",
    title = "{Amplitude uncertainties everywhere all at once}",
    eprint = "2509.00155",
    archivePrefix = "arXiv",
    primaryClass = "hep-ph",
    reportNumber = "TIF-UNIMI-2025-17",
    doi = "10.21468/scipostphys.20.3.083",
    journal = "SciPost Phys.",
    volume = "20",
    number = "3",
    pages = "083",
    year = "2026"
}

@article{Bahl:2026jvt,
    author = "Bahl, Henning and Bres{\'o}-Pla, Victor and Butter, Anja and Ramirez, Joaqu{\'\i}n Iturriza",
    title = "{Scaling laws for amplitude surrogates}",
    eprint = "2601.13308",
    archivePrefix = "arXiv",
    primaryClass = "hep-ph",
    month = "1",
    year = "2026"
}

@article{Bahl:2026qaf,
    author = "Bahl, Henning and Braun, Jens and Heinrich, Gudrun and Plehn, Tilman and Revelli, Rebecca",
    title = "{How to trust learned loop amplitudes}",
    eprint = "2601.00950",
    archivePrefix = "arXiv",
    primaryClass = "hep-ph",
    doi = "10.21468/scipostphys.20.6.165",
    journal = "SciPost Phys.",
    volume = "20",
    number = "6",
    pages = "165",
    year = "2026"
}

@article{Bahl:2026xpz,
    author = "Bahl, Henning and Plehn, Tilman and Revelli, Rebecca",
    title = "{Generative Amplification with Surrogate Monte Carlo}",
    eprint = "2608.06450",
    archivePrefix = "arXiv",
    primaryClass = "hep-ph",
    month = "8",
    year = "2026"
}

@article{Bailey:2020ooq,
    author = "Bailey, S. and Cridge, T. and Harland-Lang, L. A. and Martin, A. D. and Thorne, R. S.",
    title = "{Parton distributions from LHC, HERA, Tevatron and fixed target data: MSHT20 PDFs}",
    eprint = "2012.04684",
    archivePrefix = "arXiv",
    primaryClass = "hep-ph",
    reportNumber = "IPPP/20/58",
    doi = "10.1140/epjc/s10052-021-09057-0",
    journal = "Eur. Phys. J. C",
    volume = "81",
    number = "4",
    pages = "341",
    year = "2021"
}

@article{Ball:2012cx,
    author = "Ball, Richard D. and others",
    title = "{Parton distributions with LHC data}",
    eprint = "1207.1303",
    archivePrefix = "arXiv",
    primaryClass = "hep-ph",
    reportNumber = "EDINBURGH-2012-08, IFUM-FT-997, FR-PHENO-2012-014, RWTH-TTK-12-25, CERN-PH-TH-2012-037, SFB-CPP-12-47",
    doi = "10.1016/j.nuclphysb.2012.10.003",
    journal = "Nucl. Phys. B",
    volume = "867",
    pages = "244--289",
    year = "2013"
}

@article{Ball:2013hta,
    author = "Ball, Richard D. and Bertone, Valerio and Carrazza, Stefano and Del Debbio, Luigi and Forte, Stefano and Guffanti, Alberto and Hartland, Nathan P. and Rojo, Juan",
    collaboration = "NNPDF",
    title = "{Parton distributions with QED corrections}",
    eprint = "1308.0598",
    archivePrefix = "arXiv",
    primaryClass = "hep-ph",
    reportNumber = "EDINBURGH-2013-20, FR-PHENO-2013-008, CERN-PH-TH-2013-075, Edinburgh 2013/20, IFUM-1014-FT, FR-PHENO-2013-008,
  CERN-PH-TH/2013-075",
    doi = "10.1016/j.nuclphysb.2013.10.010",
    journal = "Nucl. Phys. B",
    volume = "877",
    pages = "290--320",
    year = "2013"
}

@article{Ballestrero:2017bxn,
    author = "Ballestrero, Alessandro and Maina, Ezio and Pelliccioli, Giovanni",
    title = "{$W$ boson polarization in vector boson scattering at the LHC}",
    eprint = "1710.09339",
    archivePrefix = "arXiv",
    primaryClass = "hep-ph",
    reportNumber = "VBSCAN-PUB-02-17",
    doi = "10.1007/JHEP03(2018)170",
    journal = "JHEP",
    volume = "03",
    pages = "170",
    year = "2018"
}

@article{Balossini:2006wc,
    author = "Balossini, Giovanni and Carloni Calame, Carlo M. and Montagna, Guido and Nicrosini, Oreste and Piccinini, Fulvio",
    title = "{Matching perturbative and parton shower corrections to Bhabha process at flavour factories}",
    eprint = "hep-ph/0607181",
    archivePrefix = "arXiv",
    reportNumber = "FNT-T-2006-05",
    doi = "10.1016/j.nuclphysb.2006.09.022",
    journal = "Nucl. Phys. B",
    volume = "758",
    pages = "227--253",
    year = "2006"
}

@article{Balsach:2025jcw,
    author = "Balsach, Roger and others",
    title = "{State-of-the-art cross sections for $t\bar t H$: NNLO predictions matched with NNLL resummation and EW corrections}",
    eprint = "2503.15043",
    archivePrefix = "arXiv",
    primaryClass = "hep-ph",
    reportNumber = "LHCHWG-2025-001, IPPP/25/01, TUM-HEP-1549/25, UWThPh 2024-25, TTK-25-01, P3H-25-001, TIF-UNIMI-2025-3, MS-TP-25-02, PSI-PR-25-03, ZU-TH 08/25",
    doi = "10.21468/SciPostPhysCommRep.10",
    month = "3",
    year = "2025"
}

@article{Baltz:2007kq,
    author = "Baltz, A. J. and others",
    title = "{The Physics of Ultraperipheral Collisions at the LHC}",
    eprint = "0706.3356",
    archivePrefix = "arXiv",
    primaryClass = "nucl-ex",
    doi = "10.1016/j.physrep.2007.12.001",
    journal = "Phys. Rept.",
    volume = "458",
    pages = "1--171",
    year = "2008"
}

@article{Banerjee:2024eyo,
    author = "Banerjee, Shankha and Reichelt, Daniel and Spannowsky, Michael",
    title = "{Electroweak corrections and EFT operators in W+W- production at the LHC}",
    eprint = "2406.15640",
    archivePrefix = "arXiv",
    primaryClass = "hep-ph",
    reportNumber = "IPPP/24/34, MCNET-24-11, IPPP/24/34 MCNET-24-11",
    doi = "10.1103/PhysRevD.110.115012",
    journal = "Phys. Rev. D",
    volume = "110",
    number = "11",
    pages = "115012",
    year = "2024"
}

@article{Barr:2024djo,
    author = "Barr, Alan J. and Fabbrichesi, Marco and Floreanini, Roberto and Gabrielli, Emidio and Marzola, Luca",
    title = "{Quantum entanglement and Bell inequality violation at colliders}",
    eprint = "2402.07972",
    archivePrefix = "arXiv",
    primaryClass = "hep-ph",
    doi = "10.1016/j.ppnp.2024.104134",
    journal = "Prog. Part. Nucl. Phys.",
    volume = "139",
    pages = "104134",
    year = "2024"
}

@article{Barze:2012tt,
    author = "Barze, Luca and Montagna, Guido and Nason, Paolo and Nicrosini, Oreste and Piccinini, Fulvio",
    title = "{Implementation of electroweak corrections in the POWHEG BOX: single W production}",
    eprint = "1202.0465",
    archivePrefix = "arXiv",
    primaryClass = "hep-ph",
    reportNumber = "CERN-PH-TH-2012-025, FNT-2012-01, LPN12-031",
    doi = "10.1007/JHEP04(2012)037",
    journal = "JHEP",
    volume = "04",
    pages = "037",
    year = "2012"
}

@article{Barze:2013fru,
    author = "Barze, Luca and Montagna, Guido and Nason, Paolo and Nicrosini, Oreste and Piccinini, Fulvio and Vicini, Alessandro",
    title = "{Neutral current Drell-Yan with combined QCD and electroweak corrections in the POWHEG BOX}",
    eprint = "1302.4606",
    archivePrefix = "arXiv",
    primaryClass = "hep-ph",
    reportNumber = "CERN-PH-TH-2013-027, FNT-2013-01, IFUM-1007-FT, LPN13-018",
    doi = "10.1140/epjc/s10052-013-2474-y",
    journal = "Eur. Phys. J. C",
    volume = "73",
    number = "6",
    pages = "2474",
    year = "2013"
}

@article{Basu:2025zds,
    author = "Basu, Trina and Ruiz, Richard",
    title = "{The Four Polarizations of the $W$ at High Energies}",
    eprint = "2512.10015",
    archivePrefix = "arXiv",
    primaryClass = "hep-ph",
    reportNumber = "IFJPAN-IV-2025-23, COMETA-2025-45",
    month = "12",
    year = "2025"
}

@article{Basu:2026zmz,
    author = "Basu, Trina and Ruiz, Richard",
    title = "{Polarization interference in exclusive $V+$jets at all orders in $\alpha _s$}",
    eprint = "2606.28496",
    archivePrefix = "arXiv",
    primaryClass = "hep-ph",
    reportNumber = "IFJPAN-IV-2026-13, COMETA-2026-09",
    month = "6",
    year = "2026"
}

@article{Baydin:2018autodiff,
    author       = {Baydin, At{\i}l{\i}m G{\"u}ne{\c{s}} and Pearlmutter, Barak A. and Radul, Alexey Andreyevich and Siskind, Jeffrey Mark},
    title        = {Automatic Differentiation in Machine Learning: a Survey},
    journal      = {Journal of Machine Learning Research},
    volume       = {18},
    number       = {153},
    pages        = {1--43},
    year         = {2018},
    eprint       = {1502.05767},
    archivePrefix = {arXiv},
    primaryClass = {cs.SC}
}

@article{Beccaria:2006dt,
    author = "Beccaria, M. and Macorini, G. and Renard, F. M. and Verzegnassi, C.",
    title = "{Associated tW production at lhc: A Complete calculation of electroweak supersymmetric effects at one loop}",
    eprint = "hep-ph/0601175",
    archivePrefix = "arXiv",
    reportNumber = "PTA-06-2",
    doi = "10.1103/PhysRevD.73.093001",
    journal = "Phys. Rev. D",
    volume = "73",
    pages = "093001",
    year = "2006"
}

@article{Beccaria:2007tc,
    author = "Beccaria, M. and Carloni Calame, C. M. and Macorini, G. and Montagna, G. and Piccinini, F. and Renard, F. M. and Verzegnassi, C.",
    title = "{A Complete one-loop description of associated tW production at LHC and a search for possible genuine supersymmetric effects}",
    eprint = "0705.3101",
    archivePrefix = "arXiv",
    primaryClass = "hep-ph",
    reportNumber = "PTA-07-17, FNT-T-2007-02",
    doi = "10.1140/epjc/s10052-007-0452-y",
    journal = "Eur. Phys. J. C",
    volume = "53",
    pages = "257--265",
    year = "2008"
}

@article{Beccatini:2025tpk,
    author = "Beccatini, Luca and Maltoni, Fabio and Mattelaer, Olivier and Winterhalder, Ramon",
    title = "{Amplitude surrogates for multi-jet processes}",
    eprint = "2512.11036",
    archivePrefix = "arXiv",
    primaryClass = "hep-ph",
    reportNumber = "TIF-UNIMI-2025-26, IRMP-CP3-25-44",
    doi = "10.21468/scipostphys.20.6.154",
    journal = "SciPost Phys.",
    volume = "20",
    number = "6",
    pages = "154",
    year = "2026"
}

@article{Beccatini:2026jdh,
    author = "Beccatini, L. and Fossa, V. and Frixione, S. and Valassi, A. and Zaro, M.",
    title = "{On the reduction of negative-weight events in MC@NLO with Machine Learning techniques}",
    eprint = "2611.15541",
    archivePrefix = "arXiv",
    primaryClass = "hep-ph",
    reportNumber = "TIF{\textendash}UNIMI{\textendash}2025{\textendash}31",
    month = "11",
    year = "2026"
}

@article{Becchetti:2020wof,
    author = "Becchetti, Matteo and Bonciani, Roberto and Del Duca, Vittorio and Hirschi, Valentin and Moriello, Francesco and Schweitzer, Armin",
    title = "{Next-to-leading order corrections to light-quark mixed QCD-EW contributions to Higgs boson production}",
    eprint = "2010.09451",
    archivePrefix = "arXiv",
    primaryClass = "hep-ph",
    doi = "10.1103/PhysRevD.103.054037",
    journal = "Phys. Rev. D",
    volume = "103",
    number = "5",
    pages = "054037",
    year = "2021"
}

@article{Becchetti:2021axs,
    author = "Becchetti, Matteo and Moriello, Francesco and Schweitzer, Armin",
    title = "{Two-loop amplitude for mixed QCD-EW corrections to gg {\textrightarrow} Hg}",
    eprint = "2112.07578",
    archivePrefix = "arXiv",
    primaryClass = "hep-ph",
    doi = "10.1007/JHEP04(2022)139",
    journal = "JHEP",
    volume = "04",
    pages = "139",
    year = "2022"
}

@misc{Becchetti:2026pphj,
    author = "Becchetti, M. and Bonciani, R. and Del Duca, V. and Frellesvig, H. and Hidding, M. and Hirschi, V. and Moriello, F. and Salvatori, G. and Schweitzer, A. and Somogyi, G. and Tramontano, F.",
    title = "{pp\_hj}",
    howpublished = "\url{https://github.com/ValentinHirschi/pp_hj}, publication in preparation",
    year = "2026"
}

@article{Becher:2014aya,
    author = "Becher, Thomas and Frederix, Rikkert and Neubert, Matthias and Rothen, Lorena",
    title = "{Automated NNLL  $+$  NLO resummation for jet-veto cross sections}",
    eprint = "1412.8408",
    archivePrefix = "arXiv",
    primaryClass = "hep-ph",
    reportNumber = "CERN-PH-TH-2014-268, MITP-14-099",
    doi = "10.1140/epjc/s10052-015-3368-y",
    journal = "Eur. Phys. J. C",
    volume = "75",
    number = "4",
    pages = "154",
    year = "2015"
}

@article{Bellm:2015jjp,
    author = "Bellm, Johannes and others",
    title = "{Herwig 7.0/Herwig++ 3.0 release note}",
    eprint = "1512.01178",
    archivePrefix = "arXiv",
    primaryClass = "hep-ph",
    reportNumber = "CERN-PH-TH-2015-289, MAN-HEP-2015-15, IFJPAN-IV-2015-13, KA-TP-18-2015, DCPT-15-142, MCNET-15-28, IPPP-15-71, HERWIG-2015-01",
    doi = "10.1140/epjc/s10052-016-4018-8",
    journal = "Eur. Phys. J. C",
    volume = "76",
    number = "4",
    pages = "196",
    year = "2016"
}

@article{Bellm:2025pcw,
    author = "Bellm, J. and others",
    title = "{The Physics of Herwig 7}",
    eprint = "2512.16645",
    archivePrefix = "arXiv",
    primaryClass = "hep-ph",
    reportNumber = "CERN-TH-2025-252, IPPP-25-57, HERWIG-2025-01, KA-TP-36-2025, MCNET-25-31",
    month = "12",
    year = "2025"
}

@article{Belvedere:2024nzh,
    author = "Belvedere, Alberto and others",
    title = "{LHC EFT WG note: SMEFT predictions, event reweighting, and simulation}",
    eprint = "2406.14620",
    archivePrefix = "arXiv",
    primaryClass = "hep-ph",
    reportNumber = "CERN-LHCEFTWG-2024-001, CERN-LPCC-2024-001, CERN-LPCC-2024-001",
    doi = "10.21468/SciPostPhysCommRep.4",
    month = "6",
    year = "2024"
}

@article{Belyaev:2012qa,
    author = "Belyaev, Alexander and Christensen, Neil D. and Pukhov, Alexander",
    title = "{CalcHEP 3.4 for collider physics within and beyond the Standard Model}",
    eprint = "1207.6082",
    archivePrefix = "arXiv",
    primaryClass = "hep-ph",
    reportNumber = "PITT-PACC-1209",
    doi = "10.1016/j.cpc.2013.01.014",
    journal = "Comput. Phys. Commun.",
    volume = "184",
    pages = "1729--1769",
    year = "2013"
}

@article{Bendavid:2017zhk,
    author = "Bendavid, Joshua",
    title = "{Efficient Monte Carlo Integration Using Boosted Decision Trees and Generative Deep Neural Networks}",
    eprint = "1707.00028",
    archivePrefix = "arXiv",
    primaryClass = "hep-ph",
    month = "6",
    year = "2017"
}

@article{Beneke:2003xh,
    author = "Beneke, M. and Chapovsky, A. P. and Signer, A. and Zanderighi, G.",
    title = "{Effective Theory Approach to Unstable Particle Production}",
    eprint = "hep-ph/0312331",
    archivePrefix = "arXiv",
    reportNumber = "PITHA-03-13, IPPP-03-82, FERMILAB-PUB-03-407-T",
    doi = "10.1103/PhysRevLett.93.011602",
    journal = "Phys. Rev. Lett.",
    volume = "93",
    pages = "011602",
    year = "2004"
}

@article{Beneke:2004km,
    author = "Beneke, M. and Chapovsky, A. P. and Signer, A. and Zanderighi, G.",
    title = "{Effective Theory Calculation of Resonant High-Energy Scattering}",
    eprint = "hep-ph/0401002",
    archivePrefix = "arXiv",
    reportNumber = "FERMILAB-PUB-03-410-T, PITHA-03-14",
    doi = "10.1016/j.nuclphysb.2004.03.016",
    journal = "Nucl. Phys. B",
    volume = "686",
    pages = "205--247",
    year = "2004"
}

@article{Berends:1987me,
    author = "Berends, Frits A. and Giele, W. T.",
    title = "{Recursive Calculations for Processes with n Gluons}",
    reportNumber = "Print-88-0100 (LEIDEN)",
    doi = "10.1016/0550-3213(88)90442-7",
    journal = "Nucl. Phys. B",
    volume = "306",
    pages = "759--808",
    year = "1988"
}

@article{Berger:1980ni,
    author = "Berger, Edmond L. and Jones, Daniel L.",
    title = "{Inelastic Photoproduction of J/psi and Upsilon by Gluons}",
    reportNumber = "ANL-HEP-PR-80-72",
    doi = "10.1103/PhysRevD.23.1521",
    journal = "Phys. Rev. D",
    volume = "23",
    pages = "1521--1530",
    year = "1981"
}

@article{Berger:2008sj,
    author = "Berger, C. F. and Bern, Z. and Dixon, L. J. and Febres Cordero, F. and Forde, D. and Ita, H. and Kosower, D. A. and Maitre, D.",
    title = "{An Automated Implementation of On-Shell Methods for One-Loop Amplitudes}",
    eprint = "0803.4180",
    archivePrefix = "arXiv",
    primaryClass = "hep-ph",
    reportNumber = "SLAC-PUB-13161, UCLA-08-TEP-10, MIT-CTP-3937, NSF-KITP-08-48, SACLAY-IPHT-T08-054",
    doi = "10.1103/PhysRevD.78.036003",
    journal = "Phys. Rev. D",
    volume = "78",
    pages = "036003",
    year = "2008"
}

@article{Bern:2002jx,
    author = "Bern, Zvi and Dixon, Lance J. and Schmidt, Carl",
    title = "{Isolating a light Higgs boson from the diphoton background at the CERN LHC}",
    eprint = "hep-ph/0206194",
    archivePrefix = "arXiv",
    reportNumber = "SLAC-PUB-9198, UCLA-02-TEP-8, DAMTP-2002-41, MSUHEP-20522",
    doi = "10.1103/PhysRevD.66.074018",
    journal = "Phys. Rev. D",
    volume = "66",
    pages = "074018",
    year = "2002"
}

@article{Bern:2011ie,
    author = "Bern, Z. and others",
    title = "{Left-Handed W Bosons at the LHC}",
    eprint = "1103.5445",
    archivePrefix = "arXiv",
    primaryClass = "hep-ph",
    reportNumber = "SLAC-PUB-14409, CERN-PH-TH-2011-062, UCLA-11-TEP-10, SB-F-386-11, SACLAY-IPHT-T11-040, IPPP-11-15, NIKHEF-2011-006",
    doi = "10.1103/PhysRevD.84.034008",
    journal = "Phys. Rev. D",
    volume = "84",
    pages = "034008",
    year = "2011"
}

@article{Bertone:2014zva,
    author = "Bertone, Valerio and Frederix, Rikkert and Frixione, Stefano and Rojo, Juan and Sutton, Mark",
    title = "{aMCfast: automation of fast NLO computations for PDF fits}",
    eprint = "1406.7693",
    archivePrefix = "arXiv",
    primaryClass = "hep-ph",
    reportNumber = "CERN-PH-TH-2014-009, OUTP-14-10P",
    doi = "10.1007/JHEP08(2014)166",
    journal = "JHEP",
    volume = "08",
    pages = "166",
    year = "2014"
}

@article{Bertone:2017bme,
    author = "Bertone, Valerio and Carrazza, Stefano and Hartland, Nathan P. and Rojo, Juan",
    collaboration = "NNPDF",
    title = "{Illuminating the photon content of the proton within a global PDF analysis}",
    eprint = "1712.07053",
    archivePrefix = "arXiv",
    primaryClass = "hep-ph",
    reportNumber = "Nikhef/2017-064, CERN-TH-2017-235, NIKHEF-2017-064",
    doi = "10.21468/SciPostPhys.5.1.008",
    journal = "SciPost Phys.",
    volume = "5",
    number = "1",
    pages = "008",
    year = "2018"
}

@article{Bertone:2019hks,
    author = "Bertone, V. and Cacciari, M. and Frixione, S. and Stagnitto, G.",
    title = "{The partonic structure of the electron at the next-to-leading logarithmic accuracy in QED}",
    eprint = "1911.12040",
    archivePrefix = "arXiv",
    primaryClass = "hep-ph",
    doi = "10.1007/JHEP03(2020)135",
    journal = "JHEP",
    volume = "03",
    pages = "135",
    year = "2020",
    note = "[Erratum: JHEP 08, 108 (2022)]"
}

@article{Bertone:2022ktl,
    author = "Bertone, V. and Cacciari, M. and Frixione, S. and Stagnitto, G. and Zaro, M. and Zhao, X.",
    title = "{Improving methods and predictions at high-energy e$^{+}$e$^{-}$ colliders within collinear factorisation}",
    eprint = "2207.03265",
    archivePrefix = "arXiv",
    primaryClass = "hep-ph",
    reportNumber = "TIF-UNIMI-2022-10, ZU-TH 26/22",
    doi = "10.1007/JHEP10(2022)089",
    journal = "JHEP",
    volume = "10",
    pages = "089",
    year = "2022"
}

@article{Bertulani:2005ru,
    author = "Bertulani, Carlos A. and Klein, Spencer R. and Nystrand, Joakim",
    title = "{Physics of ultra-peripheral nuclear collisions}",
    eprint = "nucl-ex/0502005",
    archivePrefix = "arXiv",
    doi = "10.1146/annurev.nucl.55.090704.151526",
    journal = "Ann. Rev. Nucl. Part. Sci.",
    volume = "55",
    pages = "271--310",
    year = "2005"
}

@article{Bevilacqua:2011xh,
    author = "Bevilacqua, G. and Czakon, M. and Garzelli, M. V. and van Hameren, A. and Kardos, A. and Papadopoulos, C. G. and Pittau, R. and Worek, M.",
    title = "{HELAC-NLO}",
    eprint = "1110.1499",
    archivePrefix = "arXiv",
    primaryClass = "hep-ph",
    reportNumber = "DEMO-INP-HEPP-2011-4, WUB-11-13, TTK-11-43, IFJPAN-IV-2011-7",
    doi = "10.1016/j.cpc.2012.10.033",
    journal = "Comput. Phys. Commun.",
    volume = "184",
    pages = "986--997",
    year = "2013"
}

@article{Bewick:2023tfi,
    author = "Bewick, Gavin and others",
    title = "{Herwig 7.3 release note}",
    eprint = "2312.05175",
    archivePrefix = "arXiv",
    primaryClass = "hep-ph",
    reportNumber = "CERN-TH-2023-223, HERWIG-2023-01, KA-TP-28-2023, MCnet-23-19, IPPP/23/66",
    doi = "10.1140/epjc/s10052-024-13211-9",
    journal = "Eur. Phys. J. C",
    volume = "84",
    number = "10",
    pages = "1053",
    year = "2024"
}

@article{Bi:2023bnq,
    author = "Bi, Huan-Yu and Huang, Li-Hong and Huang, Rui-Jun and Ma, Yan-Qing and Yu, Huai-Min",
    title = "{Electroweak Corrections to Double Higgs Production at the LHC}",
    eprint = "2311.16963",
    archivePrefix = "arXiv",
    primaryClass = "hep-ph",
    doi = "10.22323/1.478.0120",
    journal = "Phys. Rev. Lett.",
    volume = "132",
    number = "23",
    pages = "231802",
    year = "2024"
}

@article{Biedermann:2016yds,
    author = "Biedermann, Benedikt and Denner, Ansgar and Pellen, Mathieu",
    title = "{Large electroweak corrections to vector-boson scattering at the Large Hadron Collider}",
    eprint = "1611.02951",
    archivePrefix = "arXiv",
    primaryClass = "hep-ph",
    doi = "10.1103/PhysRevLett.118.261801",
    journal = "Phys. Rev. Lett.",
    volume = "118",
    number = "26",
    pages = "261801",
    year = "2017"
}

@article{Biedermann:2017bss,
    author = "Biedermann, Benedikt and Denner, Ansgar and Pellen, Mathieu",
    title = "{Complete NLO corrections to W$^{+}$W$^{+}$ scattering and its irreducible background at the LHC}",
    eprint = "1708.00268",
    archivePrefix = "arXiv",
    primaryClass = "hep-ph",
    doi = "10.1007/JHEP10(2017)124",
    journal = "JHEP",
    volume = "10",
    pages = "124",
    year = "2017"
}

@article{Biedermann:2017yoi,
    author = {Biedermann, Benedikt and Br{\"a}uer, Stephan and Denner, Ansgar and Pellen, Mathieu and Schumann, Steffen and Thompson, Jennifer M.},
    title = "{Automation of NLO QCD and EW corrections with Sherpa and Recola}",
    eprint = "1704.05783",
    archivePrefix = "arXiv",
    primaryClass = "hep-ph",
    doi = "10.1140/epjc/s10052-017-5054-8",
    journal = "Eur. Phys. J. C",
    volume = "77",
    pages = "492",
    year = "2017"
}

@article{Bierlich:2019rhm,
    author = "Bierlich, Christian and others",
    title = "{Robust Independent Validation of Experiment and Theory: Rivet version 3}",
    eprint = "1912.05451",
    archivePrefix = "arXiv",
    primaryClass = "hep-ph",
    reportNumber = "MCnet-19-26",
    doi = "10.21468/SciPostPhys.8.2.026",
    journal = "SciPost Phys.",
    volume = "8",
    pages = "026",
    year = "2020"
}

@article{Bierlich:2022pfr,
    author = "Bierlich, Christian and others",
    title = "{A comprehensive guide to the physics and usage of PYTHIA 8.3}",
    eprint = "2203.11601",
    archivePrefix = "arXiv",
    primaryClass = "hep-ph",
    reportNumber = "LU-TP 22-16, MCNET-22-04, FERMILAB-PUB-22-227-SCD",
    doi = "10.21468/SciPostPhysCodeb.8",
    journal = "SciPost Phys. Codeb.",
    volume = "2022",
    pages = "8",
    year = "2022"
}

@article{Bierweiler:2012kw,
    author = {Bierweiler, Anastasiya and Kasprzik, Tobias and K{\"u}hn, Johann H. and Uccirati, Sandro},
    title = "{Electroweak corrections to W-boson pair production at the LHC}",
    eprint = "1208.3147",
    archivePrefix = "arXiv",
    primaryClass = "hep-ph",
    reportNumber = "SFB-CPP-12-58, TTP12-027, LPN12-088",
    doi = "10.1007/JHEP11(2012)093",
    journal = "JHEP",
    volume = "11",
    pages = "093",
    year = "2012"
}

@article{Bigaran:2025rvb,
    author = "Bigaran, Innes and Ruiz, Richard",
    title = "{Weak bosons as partons below 10~TeV partonic center of momentum}",
    eprint = "2502.07878",
    archivePrefix = "arXiv",
    primaryClass = "hep-ph",
    reportNumber = "IFJPAN-IV-2025-2, COMETA-2025-1, FERMILAB-PUB-25-0030-T",
    doi = "10.1103/2pqd-jg7c",
    journal = "Phys. Rev. D",
    volume = "113",
    number = "11",
    pages = "113006",
    year = "2026"
}

@article{Billoni:2013aba,
    author = {Billoni, M. and Dittmaier, S. and J{\"a}ger, B. and Speckner, C.},
    title = "{Next-to-leading order electroweak corrections to pp -{\ensuremath{>}} W+W- -{\ensuremath{>}} 4 leptons at the LHC in double-pole approximation}",
    eprint = "1310.1564",
    archivePrefix = "arXiv",
    primaryClass = "hep-ph",
    reportNumber = "FR-PHENO-2013-009, MITP-13-060",
    doi = "10.1007/JHEP12(2013)043",
    journal = "JHEP",
    volume = "12",
    pages = "043",
    year = "2013"
}

@article{Bishara:2019iwh,
    author = "Bishara, Fady and Montull, Marc",
    title = "{Machine learning amplitudes for faster event generation}",
    eprint = "1912.11055",
    archivePrefix = "arXiv",
    primaryClass = "hep-ph",
    reportNumber = "DESY 19-232, DESY-19-232",
    doi = "10.1103/PhysRevD.107.L071901",
    journal = "Phys. Rev. D",
    volume = "107",
    number = "7",
    pages = "L071901",
    year = "2023"
}

@article{Blumlein:2011mi,
    author = "Blumlein, Johannes and De Freitas, Abilio and van Neerven, Wilhelmus",
    title = "{Two-loop QED Operator Matrix Elements with Massive External Fermion Lines}",
    eprint = "1107.4638",
    archivePrefix = "arXiv",
    primaryClass = "hep-ph",
    reportNumber = "DESY-10-220, DO-TH-11-13, SFB-CPP-11-42, LPN-11-41",
    doi = "10.1016/j.nuclphysb.2011.10.009",
    journal = "Nucl. Phys. B",
    volume = "855",
    pages = "508--569",
    year = "2012"
}

@article{Bodwin:1994jh,
    author = "Bodwin, Geoffrey T. and Braaten, Eric and Lepage, G. Peter",
    title = "{Rigorous QCD analysis of inclusive annihilation and production of heavy quarkonium}",
    eprint = "hep-ph/9407339",
    archivePrefix = "arXiv",
    reportNumber = "ANL-HEP-PR-94-24, FERMILAB-PUB-94-073-T, NUHEP-TH-94-5",
    doi = "10.1103/PhysRevD.55.5853",
    journal = "Phys. Rev. D",
    volume = "51",
    pages = "1125--1171",
    year = "1995",
    note = "[Erratum: Phys.Rev.D 55, 5853 (1997)]"
}

@article{Boer:2010zf,
    author = "Boer, Daniel and Brodsky, Stanley J. and Mulders, Piet J. and Pisano, Cristian",
    title = "{Direct Probes of Linearly Polarized Gluons inside Unpolarized Hadrons}",
    eprint = "1011.4225",
    archivePrefix = "arXiv",
    primaryClass = "hep-ph",
    reportNumber = "SLAC-PUB-14294",
    doi = "10.1103/PhysRevLett.106.132001",
    journal = "Phys. Rev. Lett.",
    volume = "106",
    pages = "132001",
    year = "2011"
}

@article{Boer:2011kf,
    author = "Boer, Daniel and den Dunnen, Wilco J. and Pisano, Cristian and Schlegel, Marc and Vogelsang, Werner",
    title = "{Linearly Polarized Gluons and the Higgs Transverse Momentum Distribution}",
    eprint = "1109.1444",
    archivePrefix = "arXiv",
    primaryClass = "hep-ph",
    doi = "10.1103/PhysRevLett.108.032002",
    journal = "Phys. Rev. Lett.",
    volume = "108",
    pages = "032002",
    year = "2012"
}

@book{Bohm:2001yx,
    author = "Bohm, M. and Denner, Ansgar and Joos, H.",
    title = "{Gauge theories of the strong and electroweak interaction}",
    doi = "10.1007/978-3-322-80160-9",
    isbn = "978-3-519-23045-8, 978-3-322-80162-3, 978-3-322-80160-9",
    year = "2001"
}

@article{Bolinder:2025gbj,
    author = "Bolinder, Oskar and Frederix, Rikkert and Sjodahl, Malin",
    title = "{All-gluon amplitudes with off-shell recursion in multiplet bases}",
    eprint = "2507.22636",
    archivePrefix = "arXiv",
    primaryClass = "hep-ph",
    doi = "10.1007/JHEP10(2025)168",
    journal = "JHEP",
    volume = "10",
    pages = "168",
    year = "2025"
}

@article{Bonetti:2026cih,
    author = "Bonetti, Marco and Heinrich, Gudrun and Rendler, Philipp and Torres Bobadilla, William J.",
    title = "{NLO QCD corrections to the electroweak production of a Higgs boson pair in the quark-antiquark channel}",
    eprint = "2601.16924",
    archivePrefix = "arXiv",
    primaryClass = "hep-ph",
    reportNumber = "KA-TP-04-2026, P3H-26-008",
    doi = "10.1007/JHEP04(2026)131",
    journal = "JHEP",
    volume = "04",
    pages = "131",
    year = "2026"
}

@article{Bonvini:2026cxp,
    author = "Bonvini, Marco and Frixione, Stefano and Stagnitto, Giovanni",
    title = "{New results on small-x resummation for splitting functions}",
    eprint = "2603.02312",
    archivePrefix = "arXiv",
    primaryClass = "hep-ph",
    doi = "10.1007/JHEP08(2026)084",
    journal = "JHEP",
    volume = "08",
    pages = "084",
    year = "2026"
}

@article{Borowka:2016ehy,
    author = "Borowka, S. and Greiner, N. and Heinrich, G. and Jones, S. P. and Kerner, M. and Schlenk, J. and Schubert, U. and Zirke, T.",
    title = "{Higgs Boson Pair Production in Gluon Fusion at Next-to-Leading Order with Full Top-Quark Mass Dependence}",
    eprint = "1604.06447",
    archivePrefix = "arXiv",
    primaryClass = "hep-ph",
    reportNumber = "MPP-2016-80, NSF-KITP-16-040, ZH-TH-14-16",
    doi = "10.1103/PhysRevLett.117.079901",
    journal = "Phys. Rev. Lett.",
    volume = "117",
    number = "1",
    pages = "012001",
    year = "2016",
    note = "[Erratum: Phys.Rev.Lett. 117, 079901 (2016)]"
}

@article{Boscolo:2023grv,
    author = "Boscolo, Manuela and Ciarma, Andrea",
    title = "{Characterization of the beamstrahlung radiation at the future high-energy circular collider}",
    eprint = "2307.15597",
    archivePrefix = "arXiv",
    primaryClass = "hep-ex",
    doi = "10.1103/PhysRevAccelBeams.26.111002",
    journal = "Phys. Rev. Accel. Beams",
    volume = "26",
    number = "11",
    pages = "111002",
    year = "2023"
}

@article{Bothmann:2020sxm,
    author = "Bothmann, Enrico and Napoletano, Davide",
    title = "{Automated evaluation of electroweak Sudakov logarithms in Sherpa}",
    eprint = "2006.14635",
    archivePrefix = "arXiv",
    primaryClass = "hep-ph",
    doi = "10.1140/epjc/s10052-020-08596-2",
    journal = "Eur. Phys. J. C",
    volume = "80",
    number = "11",
    pages = "1024",
    year = "2020"
}

@article{Bothmann:2020ywa,
    author = "Bothmann, Enrico and Jan{\ss}en, Timo and Knobbe, Max and Schmale, Tobias and Schumann, Steffen",
    title = "{Exploring phase space with Neural Importance Sampling}",
    eprint = "2001.05478",
    archivePrefix = "arXiv",
    primaryClass = "hep-ph",
    reportNumber = "MCNET-20-02, MCNET-20-01",
    doi = "10.21468/SciPostPhys.8.4.069",
    journal = "SciPost Phys.",
    volume = "8",
    number = "4",
    pages = "069",
    year = "2020"
}

@article{Bothmann:2021led,
    author = {Bothmann, Enrico and Napoletano, Davide and Sch{\"o}nherr, Marek and Schumann, Steffen and Villani, Simon Luca},
    title = "{Higher-order EW corrections in ZZ and ZZj production at the LHC}",
    eprint = "2111.13453",
    archivePrefix = "arXiv",
    primaryClass = "hep-ph",
    reportNumber = "IPPP/21/51, MCNET-21-16",
    doi = "10.1007/JHEP06(2022)064",
    journal = "JHEP",
    volume = "06",
    pages = "064",
    year = "2022"
}

@article{Bothmann:2021nch,
    author = "Bothmann, Enrico and Giele, Walter and Hoeche, Stefan and Isaacson, Joshua and Knobbe, Max",
    title = "{Many-gluon tree amplitudes on modern GPUs: A case study for novel event generators}",
    eprint = "2106.06507",
    archivePrefix = "arXiv",
    primaryClass = "hep-ph",
    reportNumber = "FERMILAB-PUB-21-263-T",
    doi = "10.21468/SciPostPhysCodeb.3",
    journal = "SciPost Phys. Codeb.",
    volume = "2022",
    pages = "3",
    year = "2022"
}

@article{Bothmann:2023gew,
    author = {Bothmann, Enrico and Childers, Taylor and Giele, Walter and H{\"o}che, Stefan and Isaacson, Joshua and Knobbe, Max},
    title = "{A portable parton-level event generator for the high-luminosity LHC}",
    eprint = "2311.06198",
    archivePrefix = "arXiv",
    primaryClass = "hep-ph",
    reportNumber = "FERMILAB-PUB-23-641-T, MCNET-23-18",
    doi = "10.21468/SciPostPhys.17.3.081",
    journal = "SciPost Phys.",
    volume = "17",
    number = "3",
    pages = "081",
    year = "2024"
}

@article{Bothmann:2023siu,
    author = "Bothmann, Enrico and Childers, Taylor and Giele, Walter and Herren, Florian and Hoeche, Stefan and Isaacson, Joshua and Knobbe, Max and Wang, Rui",
    title = "{Efficient phase-space generation for hadron collider event simulation}",
    eprint = "2302.10449",
    archivePrefix = "arXiv",
    primaryClass = "hep-ph",
    reportNumber = "FERMILAB-PUB-23-032-T, MCnet-23-02",
    doi = "10.21468/SciPostPhys.15.4.169",
    journal = "SciPost Phys.",
    volume = "15",
    number = "4",
    pages = "169",
    year = "2023"
}

@article{Bothmann:2024hgq,
    author = {Bothmann, Enrico and Campbell, John M. and H{\"o}che, Stefan and Knobbe, Max},
    title = "{Algorithms for numerically stable scattering amplitudes}",
    eprint = "2406.07671",
    archivePrefix = "arXiv",
    primaryClass = "hep-ph",
    reportNumber = "FERMILAB-PUB-24-0272-T, MCNET-24-10",
    doi = "10.1103/PhysRevD.110.L071501",
    journal = "Phys. Rev. D",
    volume = "110",
    number = "7",
    pages = "L071501",
    year = "2024"
}

@article{Bothmann:2025lwg,
    author = "Bothmann, E. and Jan{\ss}en, T. and Knobbe, M. and Schmitzer, B. and Sinz, F.",
    title = "{Efficient many-jet event generation with flow matching}",
    eprint = "2506.18987",
    archivePrefix = "arXiv",
    primaryClass = "hep-ph",
    reportNumber = "FERMILAB-PUB-25-0304-T, MCNET-25-15",
    doi = "10.1103/j71d-h5w2",
    journal = "Phys. Rev. D",
    volume = "114",
    number = "3",
    pages = "034055",
    year = "2026"
}

@article{Bothmann:2026dar,
    author = "Bothmann, Enrico and Jan{\ss}en, Timo and Knobbe, Max and Schmitzer, Bernhard and Sinz, Fabian",
    title = "{Monte~Carlo Event Generation with Continuous Normalizing Flows}",
    eprint = "2604.03511",
    archivePrefix = "arXiv",
    primaryClass = "hep-ph",
    reportNumber = "FERMILAB-PUB-25-0468-T",
    doi = "10.1103/jt6y-h375",
    journal = "Phys. Rev. Lett.",
    volume = "137",
    number = "9",
    pages = "091902",
    year = "2026"
}

@article{Bothmann:2026yzp,
    author = "Bothmann, Enrico and Isaacson, Joshua and Krause, Claudius and L{\'o}pez-Zurita, Carla J. and Spannring, Maximilian and Wang, Daohan",
    title = "{Efficient Event Generation for High-Multiplicity LHC Processes: An End-to-End GPU Workflow with Normalizing Flows}",
    eprint = "2608.21338",
    archivePrefix = "arXiv",
    primaryClass = "hep-ph",
    reportNumber = "MBI-ML-26-04, MCNET-26-23, MSUHEP-26-012",
    month = "8",
    year = "2026"
}

@article{Boughezal:2015dva,
    author = "Boughezal, Radja and Focke, Christfried and Liu, Xiaohui and Petriello, Frank",
    title = "{$W$-boson production in association with a jet at next-to-next-to-leading order in perturbative QCD}",
    eprint = "1504.02131",
    archivePrefix = "arXiv",
    primaryClass = "hep-ph",
    doi = "10.1103/PhysRevLett.115.062002",
    journal = "Phys. Rev. Lett.",
    volume = "115",
    number = "6",
    pages = "062002",
    year = "2015"
}

@article{Brauer:2020kfv,
    author = {Br{\"a}uer, Stephan and Denner, Ansgar and Pellen, Mathieu and Sch{\"o}nherr, Marek and Schumann, Steffen},
    title = "{Fixed-order and merged parton-shower predictions for WW and WWj production at the LHC including NLO QCD and EW corrections}",
    eprint = "2005.12128",
    archivePrefix = "arXiv",
    primaryClass = "hep-ph",
    reportNumber = "Cavendish-HEP 20/05, IPPP/20/19, MCNET-20-14",
    doi = "10.1007/JHEP10(2020)159",
    journal = "JHEP",
    volume = "10",
    pages = "159",
    year = "2020"
}

@article{Bravyi:2004isx,
    author = "Bravyi, Sergei and Kitaev, Alexei",
    title = "{Universal quantum computation with ideal Clifford gates and noisy ancillas}",
    eprint = "quant-ph/0403025",
    archivePrefix = "arXiv",
    doi = "10.1103/PhysRevA.71.022316",
    journal = "Phys. Rev. A",
    volume = "71",
    number = "2",
    pages = "022316",
    year = "2005"
}

@article{Brehmer:2018kdj,
    author = "Brehmer, Johann and Cranmer, Kyle and Louppe, Gilles and Pavez, Juan",
    title = "{Constraining Effective Field Theories with Machine Learning}",
    eprint = "1805.00013",
    archivePrefix = "arXiv",
    primaryClass = "hep-ph",
    doi = "10.1103/PhysRevLett.121.111801",
    journal = "Phys. Rev. Lett.",
    volume = "121",
    number = "11",
    pages = "111801",
    year = "2018"
}

@article{Brehmer:2019xox,
    author = "Brehmer, Johann and Kling, Felix and Espejo, Irina and Cranmer, Kyle",
    title = "{MadMiner: Machine learning-based inference for particle physics}",
    eprint = "1907.10621",
    archivePrefix = "arXiv",
    primaryClass = "hep-ph",
    doi = "10.1007/s41781-020-0035-2",
    journal = "Comput. Softw. Big Sci.",
    volume = "4",
    number = "1",
    pages = "3",
    year = "2020"
}

@article{Brehmer:2020cvb,
    author = "Brehmer, Johann and Cranmer, Kyle",
    title = "{Simulation-based inference methods for particle physics}",
    eprint = "2010.06439",
    archivePrefix = "arXiv",
    primaryClass = "hep-ph",
    month = "10",
    year = "2020"
}

@article{Brehmer:2024yqw,
    author = "Brehmer, Johann and Bres{\'o}, V{\'\i}ctor and de Haan, Pim and Plehn, Tilman and Qu, Huilin and Spinner, Jonas and Thaler, Jesse",
    title = "{A Lorentz-equivariant transformer for all of the LHC}",
    eprint = "2411.00446",
    archivePrefix = "arXiv",
    primaryClass = "hep-ph",
    reportNumber = "MIT-CTP/5802",
    doi = "10.21468/SciPostPhys.19.4.108",
    journal = "SciPost Phys.",
    volume = "19",
    number = "4",
    pages = "108",
    year = "2025"
}

@book{Breiman:2017lcz,
    author = "Breiman, Leo and Friedman, Jerome and Olshen, R. A. and Stone, Charles J.",
    title = "{Classification and Regression Trees}",
    doi = "10.1201/9781315139470",
    isbn = "978-1-315-13947-0, 978-0-412-04841-8",
    publisher = "Chapman and Hall/CRC",
    month = "10",
    year = "2017"
}

@article{Brivio:2017btx,
    author = "Brivio, Ilaria and Jiang, Yun and Trott, Michael",
    title = "{The SMEFTsim package, theory and tools}",
    eprint = "1709.06492",
    archivePrefix = "arXiv",
    primaryClass = "hep-ph",
    doi = "10.1007/JHEP12(2017)070",
    journal = "JHEP",
    volume = "12",
    pages = "070",
    year = "2017"
}

@article{Brodsky:1971ud,
    author = "Brodsky, Stanley J. and Kinoshita, Toichiro and Terazawa, Hidezumi",
    title = "{Two Photon Mechanism of Particle Production by High-Energy Colliding Beams}",
    reportNumber = "SLAC-REPRINT-1971-007",
    doi = "10.1103/PhysRevD.4.1532",
    journal = "Phys. Rev. D",
    volume = "4",
    pages = "1532--1557",
    year = "1971"
}

@article{Broggio:2019ewu,
    author = "Broggio, Alessandro and Ferroglia, Andrea and Frederix, Rikkert and Pagani, Davide and Pecjak, Benjamin D. and Tsinikos, Ioannis",
    title = "{Top-quark pair hadroproduction in association with a heavy boson at NLO+NNLL including EW corrections}",
    eprint = "1907.04343",
    archivePrefix = "arXiv",
    primaryClass = "hep-ph",
    reportNumber = "TUM-HEP-1208/19, LU-TP 19-30, IPPP/19/57",
    doi = "10.1007/JHEP08(2019)039",
    journal = "JHEP",
    volume = "08",
    pages = "039",
    year = "2019"
}

@article{Bronnum-Hansen:2020mzk,
    author = "Br{\o}nnum-Hansen, Christian and Wang, Chen-Yu",
    title = "{Contribution of third generation quarks to two-loop helicity amplitudes for W boson pair production in gluon fusion}",
    eprint = "2009.03742",
    archivePrefix = "arXiv",
    primaryClass = "hep-ph",
    reportNumber = "TTP20-031, P3H-20-045",
    doi = "10.1007/JHEP01(2021)170",
    journal = "JHEP",
    volume = "01",
    pages = "170",
    year = "2021"
}

@article{Brun:1997pa,
    author = "Brun, Rene and Rademakers, Fons",
    editor = "Werlen, M. and Perret-Gallix, D.",
    title = "{ROOT {\textemdash} An object oriented data analysis framework}",
    doi = "10.1016/s0168-9002(97)00048-x",
    journal = "Nucl. Instrum. Meth. A",
    volume = "389",
    number = "1-2",
    pages = "81--86",
    year = "1997"
}

@article{BuarqueFranzosi:2019boy,
    author = "Buarque Franzosi, Diogo and Mattelaer, Olivier and Ruiz, Richard and Shil, Sujay",
    title = "{Automated predictions from polarized matrix elements}",
    eprint = "1912.01725",
    archivePrefix = "arXiv",
    primaryClass = "hep-ph",
    reportNumber = "CP3-19-52, VBSCan-PUB-09-19, MCnet-19-24, IP/BBSR/2019-10",
    doi = "10.1007/JHEP04(2020)082",
    journal = "JHEP",
    volume = "04",
    pages = "082",
    year = "2020"
}

@article{Buccioni:2017yxi,
    author = "Buccioni, Federico and Pozzorini, Stefano and Zoller, Max",
    title = "{On-the-fly reduction of open loops}",
    eprint = "1710.11452",
    archivePrefix = "arXiv",
    primaryClass = "hep-ph",
    reportNumber = "ZU-TH-29-17",
    doi = "10.1140/epjc/s10052-018-5562-1",
    journal = "Eur. Phys. J. C",
    volume = "78",
    number = "1",
    pages = "70",
    year = "2018"
}

@article{Buccioni:2019sur,
    author = {Buccioni, Federico and Lang, Jean-Nicolas and Lindert, Jonas M. and Maierh{\"o}fer, Philipp and Pozzorini, Stefano and Zhang, Hantian and Zoller, Max F.},
    title = "{OpenLoops 2}",
    eprint = "1907.13071",
    archivePrefix = "arXiv",
    primaryClass = "hep-ph",
    reportNumber = "IPPP/19/62, FR-PHENO-2019-12, PSI-PR-19-15, ZU-TH 37/19",
    doi = "10.1140/epjc/s10052-019-7306-2",
    journal = "Eur. Phys. J. C",
    volume = "79",
    number = "10",
    pages = "866",
    year = "2019"
}

@article{Buchmuller:1980su,
    author = "Buchmuller, W. and Tye, S. H. H.",
    title = "{Quarkonia and Quantum Chromodynamics}",
    reportNumber = "FERMILAB-PUB-80-094-T",
    doi = "10.1103/PhysRevD.24.132",
    journal = "Phys. Rev. D",
    volume = "24",
    pages = "132",
    year = "1981"
}

@article{Buckley:2009bj,
    author = "Buckley, Andy and Hoeth, Hendrik and Lacker, Heiko and Schulz, Holger and von Seggern, Jan Eike",
    title = "{Systematic event generator tuning for the LHC}",
    eprint = "0907.2973",
    archivePrefix = "arXiv",
    primaryClass = "hep-ph",
    reportNumber = "IPPP-09-52, DCPT-104-22, LU-TP-09-18, HU-EP-09-33, MCNET-09-14",
    doi = "10.1140/epjc/s10052-009-1196-7",
    journal = "Eur. Phys. J. C",
    volume = "65",
    pages = "331--357",
    year = "2010"
}

@article{Buckley:2011ms,
    author = "Buckley, Andy and others",
    title = "{General-purpose event generators for LHC physics}",
    eprint = "1101.2599",
    archivePrefix = "arXiv",
    primaryClass = "hep-ph",
    reportNumber = "CAVENDISH-HEP-10-21, CERN-PH-TH-2010-298, DCPT-10-202, IPPP-10-101, KA-TP-40-2010, LU-TP-10-28, MAN-HEP-2010-23, SLAC-PUB-14333, HD-THEP-10-24, MCNET-11-01",
    doi = "10.1016/j.physrep.2011.03.005",
    journal = "Phys. Rept.",
    volume = "504",
    pages = "145--233",
    year = "2011"
}

@article{Buckley:2014ana,
    author = {Buckley, Andy and Ferrando, James and Lloyd, Stephen and Nordstr{\"o}m, Karl and Page, Ben and R{\"u}fenacht, Martin and Sch{\"o}nherr, Marek and Watt, Graeme},
    title = "{LHAPDF6: parton density access in the LHC precision era}",
    eprint = "1412.7420",
    archivePrefix = "arXiv",
    primaryClass = "hep-ph",
    reportNumber = "GLAS-PPE-2014-05, MCNET-14-29, IPPP-14-111, DCPT-14-222",
    doi = "10.1140/epjc/s10052-015-3318-8",
    journal = "Eur. Phys. J. C",
    volume = "75",
    pages = "132",
    year = "2015"
}

@article{Buckley:2019xhk,
    author = {Buckley, Andy and Ilten, Philip and Konstantinov, Dmitri and L{\"o}nnblad, Leif and Monk, James and Pokorski, Witold and Przedzinski, Tomasz and Verbytskyi, Andrii},
    title = "{The HepMC3 event record library for Monte Carlo event generators}",
    eprint = "1912.08005",
    archivePrefix = "arXiv",
    primaryClass = "hep-ph",
    reportNumber = "MPP-2019-258, MCNET-19-27, LU-TP 19-58",
    doi = "10.1016/j.cpc.2020.107310",
    journal = "Comput. Phys. Commun.",
    volume = "260",
    pages = "107310",
    year = "2021"
}

@article{Budnev:1975poe,
    author = "Budnev, V. M. and Ginzburg, I. F. and Meledin, G. V. and Serbo, V. G.",
    title = "{The Two photon particle production mechanism. Physical problems. Applications. Equivalent photon approximation}",
    doi = "10.1016/0370-1573(75)90009-5",
    journal = "Phys. Rept.",
    volume = "15",
    pages = "181--281",
    year = "1975"
}

@article{Buonocore:2018xjk,
    author = "Buonocore, Luca and Frugiuele, Claudia and Maltoni, Fabio and Mattelaer, Olivier and Tramontano, Francesco",
    title = "{Event generation for beam dump experiments}",
    eprint = "1812.06771",
    archivePrefix = "arXiv",
    primaryClass = "hep-ph",
    reportNumber = "CP3-18-70, CP3--18--70",
    doi = "10.1007/JHEP05(2019)028",
    journal = "JHEP",
    volume = "05",
    pages = "028",
    year = "2019"
}

@article{Buonocore:2023ljm,
    author = "Buonocore, Luca and Devoto, Simone and Grazzini, Massimiliano and Kallweit, Stefan and Mazzitelli, Javier and Rottoli, Luca and Savoini, Chiara",
    title = "{Precise Predictions for the Associated Production of a W Boson with a Top-Antitop Quark Pair at the LHC}",
    eprint = "2306.16311",
    archivePrefix = "arXiv",
    primaryClass = "hep-ph",
    reportNumber = "ZU-TH 27/23, TIF-UNIMI-2023-12, PSI-PR-23-19",
    doi = "10.1103/PhysRevLett.131.231901",
    journal = "Phys. Rev. Lett.",
    volume = "131",
    number = "23",
    pages = "231901",
    year = "2023"
}

@article{Butter:2022rso,
    author = "Badger, Simon and others",
    editor = "Butter, Anja and Plehn, Tilman and Schumann, Steffen",
    title = "{Machine learning and LHC event generation}",
    eprint = "2203.07460",
    archivePrefix = "arXiv",
    primaryClass = "hep-ph",
    reportNumber = "FERMILAB-PUB-22-126-T",
    doi = "10.21468/SciPostPhys.14.4.079",
    journal = "SciPost Phys.",
    volume = "14",
    number = "4",
    pages = "079",
    year = "2023"
}

@inproceedings{Butterworth:2010ym,
    author = "Butterworth, J. M. and others",
    title = "{THE TOOLS AND MONTE CARLO WORKING GROUP Summary Report from the Les Houches 2009 Workshop on TeV Colliders}",
    booktitle = "{6th Les Houches Workshop on Physics at TeV Colliders}",
    eprint = "1003.1643",
    archivePrefix = "arXiv",
    primaryClass = "hep-ph",
    month = "3",
    year = "2010"
}

@article{Butterworth:2016sqg,
    author = {Butterworth, Jonathan M. and Grellscheid, David and Kr{\"a}mer, Michael and Sarrazin, Bj{\"o}rn and Yallup, David},
    collaboration = "CONTUR",
    title = "{Constraining new physics with collider measurements of Standard Model signatures}",
    eprint = "1606.05296",
    archivePrefix = "arXiv",
    primaryClass = "hep-ph",
    reportNumber = "IPPP-16-52, MCNET-16-21, TTK-16-22",
    doi = "10.1007/JHEP03(2017)078",
    journal = "JHEP",
    volume = "03",
    pages = "078",
    year = "2017"
}

@article{Byckling:1969luw,
    author = "Byckling, E. and Kajantie, K.",
    title = "{Reductions of the phase-space integral in terms of simpler processes}",
    doi = "10.1103/PhysRev.187.2008",
    journal = "Phys. Rev.",
    volume = "187",
    pages = "2008--2016",
    year = "1969"
}

@book{Byckling:1971vca,
    author = "Byckling, Eero and Kajantie, K.",
    title = "{Particle Kinematics}: {(Chapters I-VI, X)}",
    publisher = "University of Jyvaskyla",
    address = "Jyvaskyla, Finland",
    year = "1971"
}

@article{CMS:2018erd,
    author = "Sirunyan, Albert M and others",
    collaboration = "CMS",
    title = "{Evidence for light-by-light scattering and searches for axion-like particles in ultraperipheral PbPb collisions at $\sqrt{s_\mathrm{NN}} =$ 5.02 TeV}",
    eprint = "1810.04602",
    archivePrefix = "arXiv",
    primaryClass = "hep-ex",
    reportNumber = "CMS-FSQ-16-012, CERN-EP-2018-271",
    doi = "10.1016/j.physletb.2019.134826",
    journal = "Phys. Lett. B",
    volume = "797",
    pages = "134826",
    year = "2019"
}

@article{CMS:2024bnt,
    author = "Hayrapetyan, Aram and others",
    collaboration = "CMS",
    title = "{Measurement of light-by-light scattering and the Breit-Wheeler process, and search for axion-like particles in ultraperipheral PbPb collisions at $\sqrt{{s}_{\text{NN}}}$ = 5.02 TeV}",
    eprint = "2412.15413",
    archivePrefix = "arXiv",
    primaryClass = "nucl-ex",
    reportNumber = "CMS-HIN-21-015, CERN-EP-2024-284",
    doi = "10.1007/JHEP08(2025)006",
    journal = "JHEP",
    volume = "08",
    pages = "006",
    year = "2025"
}

@article{CMS:2024pts,
    author = "Hayrapetyan, Aram and others",
    collaboration = "CMS",
    title = "{Observation of quantum entanglement in top quark pair production in proton{\textendash}proton collisions at $\sqrt{s} = 13$ TeV}",
    eprint = "2406.03976",
    archivePrefix = "arXiv",
    primaryClass = "hep-ex",
    reportNumber = "CMS-TOP-23-001, CERN-EP-2024-137",
    doi = "10.1088/1361-6633/ad7e4d",
    journal = "Rept. Prog. Phys.",
    volume = "87",
    number = "11",
    pages = "117801",
    year = "2024"
}

@article{CMS:2024qjo,
    author = "Hayrapetyan, Aram and others",
    collaboration = "CMS",
    title = "{Observation of $\gamma\gamma\to\tau\tau$ in proton-proton collisions and limits on the anomalous electromagnetic moments of the $\tau$ lepton}",
    eprint = "2406.03975",
    archivePrefix = "arXiv",
    primaryClass = "hep-ex",
    reportNumber = "CMS-SMP-23-005, CERN-EP-2024-127",
    doi = "10.1088/1361-6633/ad6fcb",
    journal = "Rept. Prog. Phys.",
    volume = "87",
    number = "10",
    pages = "107801",
    year = "2024"
}

@article{CMS:2024zkc,
    author = "Hayrapetyan, Aram and others",
    collaboration = "CMS",
    title = "{Measurements of polarization and spin correlation and observation of entanglement in top quark pairs using lepton+jets events from proton-proton collisions at s=13{\,}{\,}TeV}",
    eprint = "2409.11067",
    archivePrefix = "arXiv",
    primaryClass = "hep-ex",
    reportNumber = "CMS-TOP-23-007, CERN-EP-2024-231",
    doi = "10.1103/PhysRevD.110.112016",
    journal = "Phys. Rev. D",
    volume = "110",
    number = "11",
    pages = "112016",
    year = "2024"
}

@article{CMS:2026kdc,
    author = "Belyaev, Andrey and others",
    collaboration = "CMS",
    title = "{Measurement of the $\gamma \gamma \to \tau \tau $ cross section and constraints on the anomalous magnetic moment of the $\tau $ lepton in ultraperipheral PbPb collisions at $\sqrt{s_\mathrm{NN}}$ = 5.02 TeV}",
    eprint = "2607.20148",
    archivePrefix = "arXiv",
    primaryClass = "nucl-ex",
    reportNumber = "CMS-HIN-24-011, CERN-EP-2026-160, CMS-HIN-24-011, CERN-EP-2026-160",
    month = "7",
    year = "2026"
}

@article{Cabibbo:1963yz,
    author = "Cabibbo, Nicola",
    title = "{Unitary Symmetry and Leptonic Decays}",
    doi = "10.1103/PhysRevLett.10.531",
    journal = "Phys. Rev. Lett.",
    volume = "10",
    pages = "531--533",
    year = "1963"
}

@article{Cacciari:2008gp,
    author = "Cacciari, Matteo and Salam, Gavin P. and Soyez, Gregory",
    title = "{The anti-$k_t$ jet clustering algorithm}",
    eprint = "0802.1189",
    archivePrefix = "arXiv",
    primaryClass = "hep-ph",
    reportNumber = "LPTHE-07-03",
    doi = "10.1088/1126-6708/2008/04/063",
    journal = "JHEP",
    volume = "04",
    pages = "063",
    year = "2008"
}

@article{Cacciari:2011ma,
    author = "Cacciari, Matteo and Salam, Gavin P. and Soyez, Gregory",
    title = "{FastJet User Manual}",
    eprint = "1111.6097",
    archivePrefix = "arXiv",
    primaryClass = "hep-ph",
    reportNumber = "CERN-PH-TH-2011-297",
    doi = "10.1140/epjc/s10052-012-1896-2",
    journal = "Eur. Phys. J. C",
    volume = "72",
    pages = "1896",
    year = "2012"
}

@article{Cafarella:2007pc,
    author = "Cafarella, Alessandro and Papadopoulos, Costas G. and Worek, Malgorzata",
    title = "{Helac-Phegas: A Generator for all parton level processes}",
    eprint = "0710.2427",
    archivePrefix = "arXiv",
    primaryClass = "hep-ph",
    doi = "10.1016/j.cpc.2009.04.023",
    journal = "Comput. Phys. Commun.",
    volume = "180",
    pages = "1941--1955",
    year = "2009"
}

@article{Campanario:2012fk,
    author = "Campanario, Francisco and Sapeta, Sebastian",
    title = "{WZ production beyond NLO for high-pT observables}",
    eprint = "1209.4595",
    archivePrefix = "arXiv",
    primaryClass = "hep-ph",
    reportNumber = "FTUV-12-0920, KA-TP-36-2012, LPN12-102, SFB-CPP-12-70, IPPP-12-70, DCPT-12-140",
    doi = "10.1016/j.physletb.2012.10.013",
    journal = "Phys. Lett. B",
    volume = "718",
    pages = "100--104",
    year = "2012"
}

@article{Campbell:2019dru,
    author = "Campbell, John and Neumann, Tobias",
    title = "{Precision Phenomenology with MCFM}",
    eprint = "1909.09117",
    archivePrefix = "arXiv",
    primaryClass = "hep-ph",
    reportNumber = "FERMILAB-PUB-19-477-T, IIT-CAPP-19-03",
    doi = "10.1007/JHEP12(2019)034",
    journal = "JHEP",
    volume = "12",
    pages = "034",
    year = "2019"
}

@article{Campbell:2022qmc,
    author = "Campbell, J. M. and others",
    title = "{Event generators for high-energy physics experiments}",
    eprint = "2203.11110",
    archivePrefix = "arXiv",
    primaryClass = "hep-ph",
    reportNumber = "CP3-22-12, DESY-22-042, FERMILAB-PUB-22-116-SCD-T, IPPP/21/51,
  JLAB-PHY-22-3576, IPPP/21/51, JLAB-PHY-22-3576, KA-TP-04-2022, LA-UR-22-22126, LU-TP-22-12, MCNET-22-04,
  OUTP-22-03P, MCNET-22-04, OUTP-22-03P, P3H-22-024, PITT-PACC 2207, UCI-TR-2022-02",
    doi = "10.21468/SciPostPhys.16.5.130",
    journal = "SciPost Phys.",
    volume = "16",
    number = "5",
    pages = "130",
    year = "2024"
}

@article{Caola:2015ila,
    author = "Caola, Fabrizio and Henn, Johannes M. and Melnikov, Kirill and Smirnov, Alexander V. and Smirnov, Vladimir A.",
    title = "{Two-loop helicity amplitudes for the production of two off-shell electroweak bosons in gluon fusion}",
    eprint = "1503.08759",
    archivePrefix = "arXiv",
    primaryClass = "hep-ph",
    reportNumber = "TTP15-013, CERN-PH-TH-2015-069",
    doi = "10.1007/JHEP06(2015)129",
    journal = "JHEP",
    volume = "06",
    pages = "129",
    year = "2015"
}

@article{Caola:2015psa,
    author = {Caola, Fabrizio and Melnikov, Kirill and R{\"o}ntsch, Raoul and Tancredi, Lorenzo},
    title = "{QCD corrections to ZZ production in gluon fusion at the LHC}",
    eprint = "1509.06734",
    archivePrefix = "arXiv",
    primaryClass = "hep-ph",
    reportNumber = "TTP15-035, CERN-PH-TH-2015-226, FERMILAB-PUB-15-398-T",
    doi = "10.1103/PhysRevD.92.094028",
    journal = "Phys. Rev. D",
    volume = "92",
    number = "9",
    pages = "094028",
    year = "2015"
}

@article{Caola:2015rqy,
    author = {Caola, Fabrizio and Melnikov, Kirill and R{\"o}ntsch, Raoul and Tancredi, Lorenzo},
    title = "{QCD corrections to $W^+W^-$ production through gluon fusion}",
    eprint = "1511.08617",
    archivePrefix = "arXiv",
    primaryClass = "hep-ph",
    reportNumber = "CERN-PH-TH-2015-276, TTP15-041",
    doi = "10.1016/j.physletb.2016.01.046",
    journal = "Phys. Lett. B",
    volume = "754",
    pages = "275--280",
    year = "2016"
}

@article{CarloniCalame:2000pz,
    author = "Carloni Calame, C. M. and Lunardini, C. and Montagna, G. and Nicrosini, O. and Piccinini, F.",
    title = "{Large angle Bhabha scattering and luminosity at flavor factories}",
    eprint = "hep-ph/0003268",
    archivePrefix = "arXiv",
    reportNumber = "FNT-T-2000-05, SISSA-28-2000-EP",
    doi = "10.1016/S0550-3213(00)00356-4",
    journal = "Nucl. Phys. B",
    volume = "584",
    pages = "459--479",
    year = "2000"
}

@article{Carrazza:2020gss,
    author = "Carrazza, S. and Nocera, E. R. and Schwan, C. and Zaro, M.",
    title = "{PineAPPL: combining EW and QCD corrections for fast evaluation of LHC processes}",
    eprint = "2008.12789",
    archivePrefix = "arXiv",
    primaryClass = "hep-ph",
    doi = "10.1007/JHEP12(2020)108",
    journal = "JHEP",
    volume = "12",
    pages = "108",
    year = "2020"
}

@article{Carrazza:2021gpx,
    author = "Carrazza, Stefano and Cruz-Martinez, Juan and Rossi, Marco and Zaro, Marco",
    title = "{MadFlow: automating Monte Carlo simulation on GPU for particle physics processes}",
    eprint = "2106.10279",
    archivePrefix = "arXiv",
    primaryClass = "physics.comp-ph",
    reportNumber = "TIF-UNIMI-2021-9",
    doi = "10.1140/epjc/s10052-021-09443-8",
    journal = "Eur. Phys. J. C",
    volume = "81",
    number = "7",
    pages = "656",
    year = "2021"
}

@article{Carrazza:2021zug,
    author = "Carrazza, Stefano and Cruz-Martinez, Juan and Rossi, Marco and Zaro, Marco",
    title = "{MadFlow: towards the automation of Monte Carlo simulation on GPU for particle physics processes}",
    eprint = "2105.10529",
    archivePrefix = "arXiv",
    primaryClass = "physics.comp-ph",
    reportNumber = "TIF-UNIMI-2021-3",
    doi = "10.1051/epjconf/202125103022",
    journal = "EPJ Web Conf.",
    volume = "251",
    pages = "03022",
    year = "2021"
}

@article{Carrivale:2025mjy,
    author = "Carrivale, Costanza and others",
    title = "{Precise standard-model predictions for polarised Z-boson pair production and decay at the LHC}",
    eprint = "2505.09686",
    archivePrefix = "arXiv",
    primaryClass = "hep-ph",
    reportNumber = "COMETA-2025-16, IFJPAN-IV-2025-10, IPPP/25/22, MCNET-25-07",
    doi = "10.1140/epjc/s10052-025-15069-x",
    journal = "Eur. Phys. J. C",
    volume = "85",
    number = "11",
    pages = "1342",
    year = "2025"
}

@article{Cascioli:2011va,
    author = "Cascioli, Fabio and Maierhofer, Philipp and Pozzorini, Stefano",
    title = "{Scattering Amplitudes with Open Loops}",
    eprint = "1111.5206",
    archivePrefix = "arXiv",
    primaryClass = "hep-ph",
    reportNumber = "ZU-TH-23-11, LPN11-66",
    doi = "10.1103/PhysRevLett.108.111601",
    journal = "Phys. Rev. Lett.",
    volume = "108",
    pages = "111601",
    year = "2012"
}

@article{Cascioli:2013wga,
    author = {Cascioli, F. and Kallweit, S. and Maierh{\"o}fer, P. and Pozzorini, S.},
    title = "{A unified NLO description of top-pair and associated Wt production}",
    eprint = "1312.0546",
    archivePrefix = "arXiv",
    primaryClass = "hep-ph",
    reportNumber = "ZU-TH-28-13, LPN13-108",
    doi = "10.1140/epjc/s10052-014-2783-9",
    journal = "Eur. Phys. J. C",
    volume = "74",
    number = "3",
    pages = "2783",
    year = "2014"
}

@article{Caswell:1985ui,
    author = "Caswell, W. E. and Lepage, G. P.",
    title = "{Effective Lagrangians for Bound State Problems in QED, QCD, and Other Field Theories}",
    reportNumber = "CLNS-85/641",
    doi = "10.1016/0370-2693(86)91297-9",
    journal = "Phys. Lett. B",
    volume = "167",
    pages = "437--442",
    year = "1986"
}

@article{Catani:1993hr,
    author = "Catani, S. and Dokshitzer, Yuri L. and Seymour, M. H. and Webber, B. R.",
    title = "{Longitudinally invariant $K_t$ clustering algorithms for hadron hadron collisions}",
    reportNumber = "CERN-TH-6775-93, LU-TP-93-2",
    doi = "10.1016/0550-3213(93)90166-M",
    journal = "Nucl. Phys. B",
    volume = "406",
    pages = "187--224",
    year = "1993"
}

@article{Catani:1996jh,
    author = "Catani, S. and Seymour, M. H.",
    title = "{The Dipole formalism for the calculation of QCD jet cross-sections at next-to-leading order}",
    eprint = "hep-ph/9602277",
    archivePrefix = "arXiv",
    reportNumber = "CERN-TH-96-28",
    doi = "10.1016/0370-2693(96)00425-X",
    journal = "Phys. Lett. B",
    volume = "378",
    pages = "287--301",
    year = "1996"
}

@article{Catani:1996vz,
    author = "Catani, S. and Seymour, M. H.",
    title = "{A General algorithm for calculating jet cross-sections in NLO QCD}",
    eprint = "hep-ph/9605323",
    archivePrefix = "arXiv",
    reportNumber = "CERN-TH-96-029, CERN-TH-96-29",
    doi = "10.1016/S0550-3213(96)00589-5",
    journal = "Nucl. Phys. B",
    volume = "485",
    pages = "291--419",
    year = "1997",
    note = "[Erratum: Nucl.Phys.B 510, 503--504 (1998)]"
}

@article{Catani:1997xc,
    author = "Catani, S. and Webber, B. R.",
    title = "{Infrared safe but infinite: Soft gluon divergences inside the physical region}",
    eprint = "hep-ph/9710333",
    archivePrefix = "arXiv",
    reportNumber = "CAVENDISH-HEP-97-10, LPTHE-ORSAY-97-39",
    doi = "10.1088/1126-6708/1997/10/005",
    journal = "JHEP",
    volume = "10",
    pages = "005",
    year = "1997"
}

@article{Catani:1999ss,
    author = "Catani, Stefano and Grazzini, Massimiliano",
    title = "{Infrared factorization of tree level QCD amplitudes at the next-to-next-to-leading order and beyond}",
    eprint = "hep-ph/9908523",
    archivePrefix = "arXiv",
    reportNumber = "CERN-TH-99-263, ETH-TH-99-22",
    doi = "10.1016/S0550-3213(99)00778-6",
    journal = "Nucl. Phys. B",
    volume = "570",
    pages = "287--325",
    year = "2000"
}

@article{Catani:2000ef,
    author = "Catani, Stefano and Dittmaier, Stefan and Trocsanyi, Zoltan",
    title = "{One loop singular behavior of QCD and SUSY QCD amplitudes with massive partons}",
    eprint = "hep-ph/0011222",
    archivePrefix = "arXiv",
    reportNumber = "CERN-TH-2000-336, BI-TP-2000-29",
    doi = "10.1016/S0370-2693(01)00065-X",
    journal = "Phys. Lett. B",
    volume = "500",
    pages = "149--160",
    year = "2001"
}

@article{Catani:2001cc,
    author = "Catani, S. and Krauss, F. and Kuhn, R. and Webber, B. R.",
    title = "{QCD matrix elements + parton showers}",
    eprint = "hep-ph/0109231",
    archivePrefix = "arXiv",
    reportNumber = "CERN-TH-2000-367, CAVENDISH-HEP-00-03",
    doi = "10.1088/1126-6708/2001/11/063",
    journal = "JHEP",
    volume = "11",
    pages = "063",
    year = "2001"
}

@article{Catani:2007vq,
    author = "Catani, Stefano and Grazzini, Massimiliano",
    title = "{An NNLO subtraction formalism in hadron collisions and its application to Higgs boson production at the LHC}",
    eprint = "hep-ph/0703012",
    archivePrefix = "arXiv",
    doi = "10.1103/PhysRevLett.98.222002",
    journal = "Phys. Rev. Lett.",
    volume = "98",
    pages = "222002",
    year = "2007"
}

@article{Catani:2010pd,
    author = "Catani, Stefano and Grazzini, Massimiliano",
    title = "{QCD transverse-momentum resummation in gluon fusion processes}",
    eprint = "1011.3918",
    archivePrefix = "arXiv",
    primaryClass = "hep-ph",
    doi = "10.1016/j.nuclphysb.2010.12.007",
    journal = "Nucl. Phys. B",
    volume = "845",
    pages = "297--323",
    year = "2011"
}

@article{Catani:2022mfv,
    author = "Catani, Stefano and Devoto, Simone and Grazzini, Massimiliano and Kallweit, Stefan and Mazzitelli, Javier and Savoini, Chiara",
    title = "{Higgs Boson Production in Association with a Top-Antitop Quark Pair in Next-to-Next-to-Leading Order QCD}",
    eprint = "2210.07846",
    archivePrefix = "arXiv",
    primaryClass = "hep-ph",
    reportNumber = "TIF-UNIMI-2022-15, ZU-TH 46/22, MPP-2022-128, PSI-PR-22-30",
    doi = "10.1103/PhysRevLett.130.111902",
    journal = "Phys. Rev. Lett.",
    volume = "130",
    number = "11",
    pages = "111902",
    year = "2023"
}

@article{Celis:2017hod,
    author = "Celis, Alejandro and Fuentes-Martin, Javier and Vicente, Avelino and Virto, Javier",
    title = "{DsixTools: The Standard Model Effective Field Theory Toolkit}",
    eprint = "1704.04504",
    archivePrefix = "arXiv",
    primaryClass = "hep-ph",
    reportNumber = "LMU-ASC-24-17, IFIC-17-18",
    doi = "10.1140/epjc/s10052-017-4967-6",
    journal = "Eur. Phys. J. C",
    volume = "77",
    number = "6",
    pages = "405",
    year = "2017"
}

@article{Chawdhry:2019bji,
    author = "Chawdhry, Herschel A. and Czakon, Micha L. and Mitov, Alexander and Poncelet, Rene",
    title = "{NNLO QCD corrections to three-photon production at the LHC}",
    eprint = "1911.00479",
    archivePrefix = "arXiv",
    primaryClass = "hep-ph",
    reportNumber = "Cavendish-HEP-19/17, TTK-19-45, P3H-19-041",
    doi = "10.1007/JHEP02(2020)057",
    journal = "JHEP",
    volume = "02",
    pages = "057",
    year = "2020"
}

@article{Chawdhry:2021hkp,
    author = "Chawdhry, Herschel A. and Czakon, Michal and Mitov, Alexander and Poncelet, Rene",
    title = "{NNLO QCD corrections to diphoton production with an additional jet at the LHC}",
    eprint = "2105.06940",
    archivePrefix = "arXiv",
    primaryClass = "hep-ph",
    reportNumber = "Cavendish-HEP-21/07, OUTP-21-13P, P3H-21-032",
    doi = "10.1007/JHEP09(2021)093",
    journal = "JHEP",
    volume = "09",
    pages = "093",
    year = "2021"
}

@article{Che:2026mep,
    author = "Che, Yuxiao and Frederix, Rikkert",
    title = "{MAcNLOPS for ZZ pair production at the LHC}",
    eprint = "2605.22108",
    archivePrefix = "arXiv",
    primaryClass = "hep-ph",
    doi = "10.1140/epjc/s10052-026-16152-7",
    journal = "Eur. Phys. J. C",
    volume = "86",
    number = "7",
    pages = "870",
    year = "2026"
}

@article{Chen:2016wkt,
    author = "Chen, Junmou and Han, Tao and Tweedie, Brock",
    title = "{Electroweak Splitting Functions and High Energy Showering}",
    eprint = "1611.00788",
    archivePrefix = "arXiv",
    primaryClass = "hep-ph",
    reportNumber = "PITT-PACC-1602",
    doi = "10.1007/JHEP11(2017)093",
    journal = "JHEP",
    volume = "11",
    pages = "093",
    year = "2017"
}

@article{Chen:2019fhs,
    author = "Chen, Long-Bin and Li, Hai Tao and Shao, Hua-Sheng and Wang, Jian",
    title = "{The gluon-fusion production of Higgs boson pair: N$^3$LO QCD corrections and top-quark mass effects}",
    eprint = "1912.13001",
    archivePrefix = "arXiv",
    primaryClass = "hep-ph",
    doi = "10.1007/JHEP03(2020)072",
    journal = "JHEP",
    volume = "03",
    pages = "072",
    year = "2020"
}

@article{Chen:2019lzz,
    author = "Chen, Long-Bin and Li, Hai Tao and Shao, Hua-Sheng and Wang, Jian",
    title = "{Higgs boson pair production via gluon fusion at N$^3$LO in QCD}",
    eprint = "1909.06808",
    archivePrefix = "arXiv",
    primaryClass = "hep-ph",
    doi = "10.1016/j.physletb.2020.135292",
    journal = "Phys. Lett. B",
    volume = "803",
    pages = "135292",
    year = "2020"
}

@article{Chen:2020gae,
    author = "Chen, Long and Heinrich, Gudrun and Jones, Stephen P. and Kerner, Matthias and Klappert, Jonas and Schlenk, Johannes",
    title = "{$ZH$ production in gluon fusion: two-loop amplitudes with full top quark mass dependence}",
    eprint = "2011.12325",
    archivePrefix = "arXiv",
    primaryClass = "hep-ph",
    reportNumber = "ZU-TH 45/20, CERN-TH-2020-199, IPPP/20/57, P3H-20-076,
  KA-TP-21-2020, P3H-20-076, KA-TP-21-2020, TTK-20-42, PSI-PR-20-21, PSI-PR-20-21 P3H-20-076{\textbackslash}{\textbackslash} KA-TP-21-2020{\textbackslash}{\textbackslash} TTK-20-42{\textbackslash}{\textbackslash} PSI-PR-20-21",
    doi = "10.1007/JHEP03(2021)125",
    journal = "JHEP",
    volume = "03",
    pages = "125",
    year = "2021"
}

@article{Chen:2020nfb,
    author = "Chen, I-Kai and Klimek, Matthew D. and Perelstein, Maxim",
    title = "{Improved neural network Monte Carlo simulation}",
    eprint = "2009.07819",
    archivePrefix = "arXiv",
    primaryClass = "hep-ph",
    doi = "10.21468/SciPostPhys.10.1.023",
    journal = "SciPost Phys.",
    volume = "10",
    number = "1",
    pages = "023",
    year = "2021"
}

@article{Chen:2022gxv,
    author = "Chen, Junmou and Hagiwara, Kaoru and Kanzaki, Junichi and Mawatari, Kentarou",
    title = "{Helicity amplitudes without gauge cancellation for electroweak processes}",
    eprint = "2203.10440",
    archivePrefix = "arXiv",
    primaryClass = "hep-ph",
    reportNumber = "KEK-TH-2403, IPMU22-0008",
    doi = "10.1140/epjc/s10052-023-12093-7",
    journal = "Eur. Phys. J. C",
    volume = "83",
    number = "10",
    pages = "922",
    year = "2023",
    note = "[Erratum: Eur.Phys.J.C 84, 97 (2024)]"
}

@article{Chen:2022rua,
    author = "Chen, Long and Davies, Joshua and Heinrich, Gudrun and Jones, Stephen P. and Kerner, Matthias and Mishima, Go and Schlenk, Johannes and Steinhauser, Matthias",
    title = "{ZH production in gluon fusion at NLO in QCD}",
    eprint = "2204.05225",
    archivePrefix = "arXiv",
    primaryClass = "hep-ph",
    reportNumber = "IPPP/22/19,P3H-22-038,KA-TP-08-2022,TTP22-024,TU-1147,PSI-PR-22-08",
    doi = "10.1007/JHEP08(2022)056",
    journal = "JHEP",
    volume = "08",
    pages = "056",
    year = "2022"
}

@article{Chen:2022xlg,
    author = "Chen, Junmou and Hagiwara, Kaoru and Kanzaki, Junichi and Mawatari, Kentarou and Zheng, Ya-Juan",
    title = "{Helicity amplitudes in light-cone and Feynman-diagram gauges}",
    eprint = "2211.14562",
    archivePrefix = "arXiv",
    primaryClass = "hep-ph",
    reportNumber = "KEK-TH-2471, IPMU22-0055",
    doi = "10.1140/epjp/s13360-024-05067-5",
    journal = "Eur. Phys. J. Plus",
    volume = "139",
    number = "4",
    pages = "332",
    year = "2024"
}

@article{Chiesa:2013yma,
    author = "Chiesa, Mauro and Montagna, Guido and Barz{\`e}, Luca and Moretti, Mauro and Nicrosini, Oreste and Piccinini, Fulvio and Tramontano, Francesco",
    title = "{Electroweak Sudakov Corrections to New Physics Searches at the LHC}",
    eprint = "1305.6837",
    archivePrefix = "arXiv",
    primaryClass = "hep-ph",
    reportNumber = "CERN-PH-TH-2013-110, FNT-2013-02, LPN13-033",
    doi = "10.1103/PhysRevLett.111.121801",
    journal = "Phys. Rev. Lett.",
    volume = "111",
    number = "12",
    pages = "121801",
    year = "2013"
}

@article{Chiesa:2019ulk,
    author = "Chiesa, Mauro and Denner, Ansgar and Lang, Jean-Nicolas and Pellen, Mathieu",
    title = "{An event generator for same-sign W-boson scattering at the LHC including electroweak corrections}",
    eprint = "1906.01863",
    archivePrefix = "arXiv",
    primaryClass = "hep-ph",
    reportNumber = "Cavendish-HEP-19/09, ZU-TH-28/19, VBSCAN-PUB-04-19",
    doi = "10.1140/epjc/s10052-019-7290-6",
    journal = "Eur. Phys. J. C",
    volume = "79",
    number = "9",
    pages = "788",
    year = "2019"
}

@article{Chiesa:2020ttl,
    author = "Chiesa, Mauro and Oleari, Carlo and Re, Emanuele",
    title = "{NLO QCD+NLO EW corrections to diboson production matched to parton shower}",
    eprint = "2005.12146",
    archivePrefix = "arXiv",
    primaryClass = "hep-ph",
    reportNumber = "LAPTH-025/20",
    doi = "10.1140/epjc/s10052-020-8419-3",
    journal = "Eur. Phys. J. C",
    volume = "80",
    number = "9",
    pages = "849",
    year = "2020"
}

@article{Chiesa:2024qzd,
    author = "Chiesa, Mauro and Del Pio, Clara Lavinia and Piccinini, Fulvio",
    title = "{On electroweak corrections to neutral current Drell{\textendash}Yan with the POWHEG BOX}",
    eprint = "2402.14659",
    archivePrefix = "arXiv",
    primaryClass = "hep-ph",
    doi = "10.1140/epjc/s10052-024-12908-1",
    journal = "Eur. Phys. J. C",
    volume = "84",
    number = "5",
    pages = "539",
    year = "2024"
}

@article{Chiu:2009mg,
    author = "Chiu, Jui-yu and Fuhrer, Andreas and Kelley, Randall and Manohar, Aneesh V.",
    title = "{Factorization Structure of Gauge Theory Amplitudes and Application to Hard Scattering Processes at the LHC}",
    eprint = "0909.0012",
    archivePrefix = "arXiv",
    primaryClass = "hep-ph",
    doi = "10.1103/PhysRevD.80.094013",
    journal = "Phys. Rev. D",
    volume = "80",
    pages = "094013",
    year = "2009"
}

@article{Christensen:2008py,
    author = "Christensen, Neil D. and Duhr, Claude",
    title = "{FeynRules - Feynman rules made easy}",
    eprint = "0806.4194",
    archivePrefix = "arXiv",
    primaryClass = "hep-ph",
    reportNumber = "MSUHEP-080616, CP3-08-20",
    doi = "10.1016/j.cpc.2009.02.018",
    journal = "Comput. Phys. Commun.",
    volume = "180",
    pages = "1614--1641",
    year = "2009"
}

@article{Christensen:2013aua,
    author = "Christensen, Neil D. and de Aquino, P. and Deutschmann, N. and Duhr, C. and Fuks, B. and Garcia-Cely, C. and Mattelaer, O. and Mawatari, K. and Oexl, B. and Takaesu, Y.",
    title = "{Simulating spin-$ \frac{3}{2}$ particles at colliders}",
    eprint = "1308.1668",
    archivePrefix = "arXiv",
    primaryClass = "hep-ph",
    reportNumber = "CERN-PH-TH-2013-187, IPPP-13-56, DCPT-13-172, MCNET-13-09, PITT-PACC-1307, KIAS-P13044, TUM-HEP-900-13",
    doi = "10.1140/epjc/s10052-013-2580-x",
    journal = "Eur. Phys. J. C",
    volume = "73",
    number = "10",
    pages = "2580",
    year = "2013"
}

@article{Ciafaloni:2000rp,
    author = "Ciafaloni, Marcello and Ciafaloni, Paolo and Comelli, Denis",
    title = "{Electroweak Bloch-Nordsieck violation at the TeV scale: 'Strong' weak interactions?}",
    eprint = "hep-ph/0004071",
    archivePrefix = "arXiv",
    doi = "10.1016/S0550-3213(00)00508-3",
    journal = "Nucl. Phys. B",
    volume = "589",
    pages = "359--380",
    year = "2000"
}

@article{Ciafaloni:2005fm,
    author = "Ciafaloni, Paolo and Comelli, Denis",
    title = "{Electroweak evolution equations}",
    eprint = "hep-ph/0505047",
    archivePrefix = "arXiv",
    doi = "10.1088/1126-6708/2005/11/022",
    journal = "JHEP",
    volume = "11",
    pages = "022",
    year = "2005"
}

@article{Ciccolini:2003jy,
    author = "Ciccolini, M. L. and Dittmaier, S. and Kramer, M.",
    title = "{Electroweak radiative corrections to associated WH and ZH production at hadron colliders}",
    eprint = "hep-ph/0306234",
    archivePrefix = "arXiv",
    reportNumber = "EDINBURGH-2003-05, MPI-PHT-2003-24",
    doi = "10.1103/PhysRevD.68.073003",
    journal = "Phys. Rev. D",
    volume = "68",
    pages = "073003",
    year = "2003"
}

@article{Clauser:1969ny,
    author = "Clauser, John F. and Horne, Michael A. and Shimony, Abner and Holt, Richard A.",
    title = "{Proposed experiment to test local hidden variable theories}",
    doi = "10.1103/PhysRevLett.23.880",
    journal = "Phys. Rev. Lett.",
    volume = "23",
    pages = "880--884",
    year = "1969"
}

@article{Clifford:1871,
    author = "Clifford, William Kingdon",
    title = "{Preliminary Sketch of Biquaternions}",
    journal = "Proc. Lond. Math. Soc.",
    volume = "s1-4",
    number = "1",
    pages = "381--395",
    doi = "10.1112/plms/s1-4.1.381",
    year = "1871"
}

@book{Coleman:2018mew,
    author = "Coleman, Sidney",
    editor = "Chen, Bryan Gin-ge and Derbes, David and Griffiths, David and Hill, Brian and Sohn, Richard and Ting, Yuan-Sen",
    title = "{Lectures of Sidney Coleman on Quantum Field Theory}",
    doi = "10.1142/9371",
    isbn = "978-981-4632-53-9, 978-981-4635-50-9",
    publisher = "WSP",
    address = "Hackensack",
    month = "12",
    year = "2018"
}

@article{Collins:1977iv,
    author = "Collins, John C. and Soper, Davison E.",
    title = "{Angular Distribution of Dileptons in High-Energy Hadron Collisions}",
    reportNumber = "Print-77-0288 (PRINCETON)",
    doi = "10.1103/PhysRevD.16.2219",
    journal = "Phys. Rev. D",
    volume = "16",
    pages = "2219",
    year = "1977"
}

@article{Collins:1989gx,
    author = "Collins, John C. and Soper, Davison E. and Sterman, George F.",
    title = "{Factorization of Hard Processes in QCD}",
    eprint = "hep-ph/0409313",
    archivePrefix = "arXiv",
    reportNumber = "ITP-SB-89-31",
    doi = "10.1142/9789814503266_0001",
    journal = "Adv. Ser. Direct. High Energy Phys.",
    volume = "5",
    pages = "1--91",
    year = "1989"
}

@article{ColpaniSerri:2025vdz,
    author = "Colpani Serri, Alice and Flett, Chris A. and Lansberg, Jean-Philippe and Mattelaer, Olivier and Shao, Hua-Sheng and Simon, Lukas",
    title = "{Automated event generation for S-wave quarkonium and leptonium production in NRQCD and NRQED}",
    eprint = "2510.26773",
    archivePrefix = "arXiv",
    primaryClass = "hep-ph",
    doi = "10.1007/JHEP02(2026)159",
    journal = "JHEP",
    volume = "02",
    pages = "159",
    year = "2026"
}

@inproceedings{ColpaniSerri:2026uax,
    author = "Colpani Serri, Alice and Flett, Chris A. and Lansberg, Jean-Philippe and Mattelaer, Olivier and Shao, Hua-Sheng and Simon, Lukas",
    title = "{Bound-state production in MadGraph5{\_}aMC@NLO}",
    booktitle = "{33rd International Workshop on Deep Inelastic Scattering and Related Subjects}",
    eprint = "2609.17337",
    archivePrefix = "arXiv",
    primaryClass = "hep-ph",
    month = "9",
    year = "2026"
}

@article{CompHEP:2004qpa,
    author = "Boos, E. and Bunichev, V. and Dubinin, M. and Dudko, L. and Ilyin, V. and Kryukov, A. and Edneral, V. and Savrin, V. and Semenov, A. and Sherstnev, A.",
    editor = "Kawabata, S. and Perret-Gallix, D.",
    collaboration = "CompHEP",
    title = "{CompHEP 4.4: Automatic computations from Lagrangians to events}",
    eprint = "hep-ph/0403113",
    archivePrefix = "arXiv",
    doi = "10.1016/j.nima.2004.07.096",
    journal = "Nucl. Instrum. Meth. A",
    volume = "534",
    pages = "250--259",
    year = "2004"
}

@article{Conte:2012fm,
    author = "Conte, Eric and Fuks, Benjamin and Serret, Guillaume",
    title = "{MadAnalysis 5, A User-Friendly Framework for Collider Phenomenology}",
    eprint = "1206.1599",
    archivePrefix = "arXiv",
    primaryClass = "hep-ph",
    reportNumber = "IPHC-PHENO-06",
    doi = "10.1016/j.cpc.2012.09.009",
    journal = "Comput. Phys. Commun.",
    volume = "184",
    pages = "222--256",
    year = "2013"
}

@article{Conte:2014zja,
    author = "Conte, Eric and Dumont, B{\'e}ranger and Fuks, Benjamin and Wymant, Chris",
    title = "{Designing and recasting LHC analyses with MadAnalysis 5}",
    eprint = "1405.3982",
    archivePrefix = "arXiv",
    primaryClass = "hep-ph",
    reportNumber = "CERN-PH-TH-2014-088, LPSC-14-079, LAPTH-033-14, MCNET-14-11",
    doi = "10.1140/epjc/s10052-014-3103-0",
    journal = "Eur. Phys. J. C",
    volume = "74",
    number = "10",
    pages = "3103",
    year = "2014"
}

@article{Conte:2018vmg,
    author = "Conte, Eric and Fuks, Benjamin",
    title = "{Confronting new physics theories to LHC data with MADANALYSIS 5}",
    eprint = "1808.00480",
    archivePrefix = "arXiv",
    primaryClass = "hep-ph",
    doi = "10.1142/S0217751X18300272",
    journal = "Int. J. Mod. Phys. A",
    volume = "33",
    number = "28",
    pages = "1830027",
    year = "2018"
}

@article{Costa:2016pas,
    author = "Costa, A. C. S. and Angelo, R. M.",
    title = "{Quantification of Einstein-Podolsky-Rosen steering for two-qubit states}",
    eprint = "1510.08030",
    archivePrefix = "arXiv",
    primaryClass = "quant-ph",
    doi = "10.1103/PhysRevA.93.020103",
    journal = "Phys. Rev. A",
    volume = "93",
    number = "2",
    pages = "020103",
    year = "2016"
}

@article{Costa:2026oew,
    author = {Costa, Antonio J. and Doglioni, Caterina and G{\"u}tschow, Christian and Pilkington, Andrew D. and Sinha, Sukanya},
    title = "{AgentRivet: an automated system for producing Rivet routines from journal publications}",
    eprint = "2606.13535",
    archivePrefix = "arXiv",
    primaryClass = "hep-ex",
    reportNumber = "MCNET-26-14",
    doi = "10.21468/SciPostPhysCodeb.88",
    month = "6",
    year = "2026"
}

@article{Cranmer:2019eaq,
    author = "Cranmer, Kyle and Brehmer, Johann and Louppe, Gilles",
    title = "{The frontier of simulation-based inference}",
    eprint = "1911.01429",
    archivePrefix = "arXiv",
    primaryClass = "stat.ML",
    doi = "10.1073/pnas.1912789117",
    journal = "Proc. Nat. Acad. Sci.",
    volume = "117",
    number = "48",
    pages = "30055--30062",
    year = "2020"
}

@article{Crepet:2024dvv,
    author = "Cr{\'e}pet, Nicolas and d'Enterria, David and Shao, Hua-Sheng",
    title = "{Improved modeling of photon-photon processes in ultraperipheral collisions at hadron colliders}",
    eprint = "2409.18485",
    archivePrefix = "arXiv",
    primaryClass = "hep-ph",
    doi = "10.22323/1.469.0124",
    journal = "PoS",
    volume = "DIS2024",
    pages = "124",
    year = "2025"
}

@misc{Crepet:2026,
    author = "Cr{\'e}pet, Nicolas and d'Enterria, David and Maxia, Luca and Shao, Hua-Sheng",
    title = "{Improved modeling of high-energy photon-photon collisions at hadron colliders}",
    howpublished = "in preparation",
    year = "2026"
}

@article{Cullen:2014yla,
    author = "Cullen, Gavin and others",
    collaboration = "GoSam",
    title = "{G$\scriptsize{O}$S$\scriptsize{AM}$-2.0: a tool for automated one-loop calculations within the Standard Model and beyond}",
    eprint = "1404.7096",
    archivePrefix = "arXiv",
    primaryClass = "hep-ph",
    reportNumber = "DESY-14-061, MPP-2014-145",
    doi = "10.1140/epjc/s10052-014-3001-5",
    journal = "Eur. Phys. J. C",
    volume = "74",
    number = "8",
    pages = "3001",
    year = "2014"
}

@article{Cvitanovic:1980bu,
    author = "Cvitanovic, P. and Lauwers, P. G. and Scharbach, P. N.",
    title = "{Gauge Invariance Structure of Quantum Chromodynamics}",
    reportNumber = "NORDITA-80-59",
    doi = "10.1016/0550-3213(81)90098-5",
    journal = "Nucl. Phys. B",
    volume = "186",
    pages = "165--186",
    year = "1981"
}

@article{Czakon:2010td,
    author = "Czakon, M.",
    title = "{A novel subtraction scheme for double-real radiation at NNLO}",
    eprint = "1005.0274",
    archivePrefix = "arXiv",
    primaryClass = "hep-ph",
    doi = "10.1016/j.physletb.2010.08.036",
    journal = "Phys. Lett. B",
    volume = "693",
    pages = "259--268",
    year = "2010"
}

@article{Czakon:2017lgo,
    author = "Czakon, Michal and Heymes, David and Mitov, Alexander and Pagani, Davide and Tsinikos, Ioannis and Zaro, Marco",
    title = "{Top-quark charge asymmetry at the LHC and Tevatron through NNLO QCD and NLO EW}",
    eprint = "1711.03945",
    archivePrefix = "arXiv",
    primaryClass = "hep-ph",
    reportNumber = "CAVENDISH-HEP-17-13, CP3-17-46, NIKHEF-2017-59, TUM-HEP-1109-17, TTK-17-37",
    doi = "10.1103/PhysRevD.98.014003",
    journal = "Phys. Rev. D",
    volume = "98",
    number = "1",
    pages = "014003",
    year = "2018"
}

@article{Czakon:2017wor,
    author = "Czakon, Michal and Heymes, David and Mitov, Alexander and Pagani, Davide and Tsinikos, Ioannis and Zaro, Marco",
    title = "{Top-pair production at the LHC through NNLO QCD and NLO EW}",
    eprint = "1705.04105",
    archivePrefix = "arXiv",
    primaryClass = "hep-ph",
    reportNumber = "CAVENDISH-HEP-17-07, CP3-17-12, TUM-HEP-1084-17, TTK-17-15",
    doi = "10.1007/JHEP10(2017)186",
    journal = "JHEP",
    volume = "10",
    pages = "186",
    year = "2017"
}

@inproceedings{Czakon:2019bcq,
    author = {Czakon, Michaa L. and G{\"u}tschow, Christian and Lindert, Jonas M. and Mitov, Alexander and Pagani, Davide and Papanastasiou, Andrew S. and Sch{\"o}nherr, Marek and Tsinikos, Ioannis and Zaro, Marco},
    title = "{NNLO versus NLO multi-jet merging for top-pair production including electroweak corrections}",
    booktitle = "{11th International Workshop on Top Quark Physics}",
    eprint = "1901.04442",
    archivePrefix = "arXiv",
    primaryClass = "hep-ph",
    reportNumber = "Cavendish-HEP-19/01, IPPP/19/3, NIKHEF/2019-001, TUM-HEP-1182/19, TTK-19-01",
    month = "1",
    year = "2019"
}

@article{Czakon:2019txp,
    author = "Czakon, Michaa L. and others",
    title = "{Top quark pair production at complete NLO accuracy with NNLO+NNLL' corrections in QCD}",
    eprint = "1901.08281",
    archivePrefix = "arXiv",
    primaryClass = "hep-ph",
    doi = "10.1088/1674-1137/44/8/083104",
    journal = "Chin. Phys. C",
    volume = "44",
    number = "8",
    pages = "083104",
    year = "2020"
}

@article{Czakon:2021mjy,
    author = "Czakon, Michal and Mitov, Alexander and Poncelet, Rene",
    title = "{Next-to-Next-to-Leading Order Study of Three-Jet Production at the LHC}",
    eprint = "2106.05331",
    archivePrefix = "arXiv",
    primaryClass = "hep-ph",
    reportNumber = "Cavendish-HEP-21/09, P3H-21-043, TTK-21-20",
    doi = "10.1103/PhysRevLett.127.152001",
    journal = "Phys. Rev. Lett.",
    volume = "127",
    number = "15",
    pages = "152001",
    year = "2021",
    note = "[Erratum: Phys.Rev.Lett. 129, 119901 (2022)]"
}

@article{Dahlen:2025udl,
    author = {Dahl{\'e}n, Benjamin and L{\"o}schner, Maximilian and M{\k{e}}ka{\l}a, Krzysztof and Reuter, J{\"u}rgen and Stylianou, Panagiotis},
    title = "{EVAluation of the Equivalent Vector boson Approximation at highest energy colliders}",
    eprint = "2507.19285",
    archivePrefix = "arXiv",
    primaryClass = "hep-ph",
    reportNumber = "DESY-25-104, COMETA-2025-29",
    doi = "10.1007/JHEP11(2025)002",
    journal = "JHEP",
    volume = "11",
    pages = "002",
    year = "2025"
}

@article{Danziger:2021eeg,
    author = "Danziger, Katharina and Jan{\ss}en, Timo and Schumann, Steffen and Siegert, Frank",
    title = "{Accelerating Monte Carlo event generation -- rejection sampling using neural network event-weight estimates}",
    eprint = "2109.11964",
    archivePrefix = "arXiv",
    primaryClass = "hep-ph",
    reportNumber = "MCNET-21-13",
    doi = "10.21468/SciPostPhys.12.5.164",
    journal = "SciPost Phys.",
    volume = "12",
    pages = "164",
    year = "2022"
}

@article{Danziger:2021xvr,
    author = {Danziger, Katharina and H{\"o}che, Stefan and Siegert, Frank},
    title = "{Reducing negative weights in Monte Carlo event generation with Sherpa}",
    eprint = "2110.15211",
    archivePrefix = "arXiv",
    primaryClass = "hep-ph",
    reportNumber = "MCNET-21-30, FERMILAB-PUB-21-536-T",
    month = "10",
    year = "2021"
}

@article{Darme:2023jdn,
    author = "Darm{\'e}, Luc and others",
    title = "{UFO 2.0: the {\textquoteleft}Universal Feynman Output{\textquoteright} format}",
    eprint = "2304.09883",
    archivePrefix = "arXiv",
    primaryClass = "hep-ph",
    reportNumber = "BONN-TH-2023-03, DESY-23-051, FERMILAB-PUB-23-138-T, KA-TP-06-2023,
  MCNET-23-06, P3H-23-023, TIF-UNIMI-2023-11",
    doi = "10.1140/epjc/s10052-023-11780-9",
    journal = "Eur. Phys. J. C",
    volume = "83",
    number = "7",
    pages = "631",
    year = "2023"
}

@article{Dasgupta:2020fwr,
    author = "Dasgupta, Mrinal and Dreyer, Fr{\'e}d{\'e}ric A. and Hamilton, Keith and Monni, Pier Francesco and Salam, Gavin P. and Soyez, Gregory",
    title = "{Parton showers beyond leading logarithmic accuracy}",
    eprint = "2002.11114",
    archivePrefix = "arXiv",
    primaryClass = "hep-ph",
    reportNumber = "CERN-TH-2020-026",
    doi = "10.1103/PhysRevLett.125.052002",
    journal = "Phys. Rev. Lett.",
    volume = "125",
    number = "5",
    pages = "052002",
    year = "2020"
}

@article{Davidson:2010rw,
    author = "Davidson, N. and Nanava, G. and Przedzinski, T. and Richter-Was, E. and Was, Z.",
    title = "{Universal Interface of TAUOLA Technical and Physics Documentation}",
    eprint = "1002.0543",
    archivePrefix = "arXiv",
    primaryClass = "hep-ph",
    reportNumber = "IFJPAN-IV-2009-10",
    doi = "10.1016/j.cpc.2011.12.009",
    journal = "Comput. Phys. Commun.",
    volume = "183",
    pages = "821--843",
    year = "2012"
}

@article{Davies:2025out,
    author = {Davies, Joshua and Grau, Dominik and Sch{\"o}nwald, Kay and Steinhauser, Matthias and Stremmer, Daniel and Vitti, Marco},
    title = "{Two-loop QCD corrections to ZH and off-shell Z boson pair production in gluon fusion}",
    eprint = "2509.07072",
    archivePrefix = "arXiv",
    primaryClass = "hep-ph",
    reportNumber = "P3H-25-060, TTP25-029, ZU-TH 56/25",
    doi = "10.1007/JHEP03(2026)200",
    journal = "JHEP",
    volume = "03",
    pages = "200",
    year = "2026"
}

@article{Davies:2026uxl,
    author = {Davies, Joshua and Sch{\"o}nwald, Kay and Steinhauser, Matthias and Stremmer, Daniel},
    title = "{gg {\textrightarrow} ZH at NLO matched to parton showers with ggxy and POWHEG}",
    eprint = "2603.15762",
    archivePrefix = "arXiv",
    primaryClass = "hep-ph",
    reportNumber = "CERN-TH-2026-051, P3H-26-019, TTP26-008",
    doi = "10.1007/JHEP07(2026)146",
    journal = "JHEP",
    volume = "07",
    pages = "146",
    year = "2026"
}

@article{Davydychev:1991va,
    author = "Davydychev, Andrei I.",
    title = "{A Simple formula for reducing Feynman diagrams to scalar integrals}",
    reportNumber = "MSU-91-10-214",
    doi = "10.1016/0370-2693(91)91715-8",
    journal = "Phys. Lett. B",
    volume = "263",
    pages = "107--111",
    year = "1991"
}

@article{Dawson:1984gx,
    author = "Dawson, Sally",
    title = "{The Effective W Approximation}",
    reportNumber = "LBL-17497",
    doi = "10.1016/0550-3213(85)90038-0",
    journal = "Nucl. Phys. B",
    volume = "249",
    pages = "42--60",
    year = "1985"
}

@article{Dawson:1990zj,
    author = "Dawson, S.",
    title = "{Radiative corrections to Higgs boson production}",
    reportNumber = "PRINT-91-0092 (BNL), BNL-45446",
    doi = "10.1016/0550-3213(91)90061-2",
    journal = "Nucl. Phys. B",
    volume = "359",
    pages = "283--300",
    year = "1991"
}

@article{DeCrescenzo:2026tsp,
    author = "De Crescenzo, Giovanni and Villadamigo, Javier Mari{\~n}o and Elmer, Nina and Heimel, Theo and Plehn, Tilman and Winterhalder, Ramon and Zaro, Marco",
    title = "{MadNIS at NLO}",
    eprint = "2603.22407",
    archivePrefix = "arXiv",
    primaryClass = "hep-ph",
    reportNumber = "TIF-UNIMI-2026-2, IRMP-CP3-26-06, MCNET-26-04",
    month = "3",
    year = "2026"
}

@article{Degrande:2011ua,
    author = "Degrande, Celine and Duhr, Claude and Fuks, Benjamin and Grellscheid, David and Mattelaer, Olivier and Reiter, Thomas",
    title = "{UFO - The Universal FeynRules Output}",
    eprint = "1108.2040",
    archivePrefix = "arXiv",
    primaryClass = "hep-ph",
    reportNumber = "CP3-11-25, IPHC-PHENO-11-04, IPPP-11-39, DCPT-11-78, MPP-2011-68",
    doi = "10.1016/j.cpc.2012.01.022",
    journal = "Comput. Phys. Commun.",
    volume = "183",
    pages = "1201--1214",
    year = "2012"
}

@article{Degrande:2014sta,
    author = "Degrande, C{\'e}line and Fuks, Benjamin and Hirschi, Valentin and Proudom, Josselin and Shao, Hua-Sheng",
    title = "{Automated next-to-leading order predictions for new physics at the LHC: the case of colored scalar pair production}",
    eprint = "1412.5589",
    archivePrefix = "arXiv",
    primaryClass = "hep-ph",
    reportNumber = "CERN-PH-TH-2014-217, DCPT-14-190, IPPP-14-95, LPSC-14-283, MCNET-14-34",
    doi = "10.1103/PhysRevD.91.094005",
    journal = "Phys. Rev. D",
    volume = "91",
    number = "9",
    pages = "094005",
    year = "2015"
}

@article{Degrande:2014vpa,
    author = "Degrande, Celine",
    title = "{Automatic evaluation of UV and R2 terms for beyond the Standard Model Lagrangians: a proof-of-principle}",
    eprint = "1406.3030",
    archivePrefix = "arXiv",
    primaryClass = "hep-ph",
    reportNumber = "IPPP-14-58, DCPT-14-116",
    doi = "10.1016/j.cpc.2015.08.015",
    journal = "Comput. Phys. Commun.",
    volume = "197",
    pages = "239--262",
    year = "2015"
}

@article{Degrande:2015vaa,
    author = "Degrande, Celine and Fuks, Benjamin and Hirschi, Valentin and Proudom, Josselin and Shao, Hua-Sheng",
    title = "{Matching next-to-leading order predictions to parton showers in supersymmetric QCD}",
    eprint = "1510.00391",
    archivePrefix = "arXiv",
    primaryClass = "hep-ph",
    reportNumber = "CERN-PH-TH-2015-224, DCPT-15-118, IPPP-15-59, LPSC-15-267, SLAC-PUB-16400, MCNET-15-27",
    doi = "10.1016/j.physletb.2016.01.067",
    journal = "Phys. Lett. B",
    volume = "755",
    pages = "82--87",
    year = "2016"
}

@article{Degrande:2016aje,
    author = "Degrande, Celine and Mattelaer, Olivier and Ruiz, Richard and Turner, Jessica",
    title = "{Fully-Automated Precision Predictions for Heavy Neutrino Production Mechanisms at Hadron Colliders}",
    eprint = "1602.06957",
    archivePrefix = "arXiv",
    primaryClass = "hep-ph",
    reportNumber = "IPPP-16-13, MCNET-16-05",
    doi = "10.1103/PhysRevD.94.053002",
    journal = "Phys. Rev. D",
    volume = "94",
    number = "5",
    pages = "053002",
    year = "2016"
}

@article{Degrande:2016dqg,
    author = "Degrande, Celine and Fuks, Benjamin and Mawatari, Kentarou and Mimasu, Ken and Sanz, Veronica",
    title = "{Electroweak Higgs boson production in the standard model effective field theory beyond leading order in QCD}",
    eprint = "1609.04833",
    archivePrefix = "arXiv",
    primaryClass = "hep-ph",
    reportNumber = "IPPP-16-80, LPSC16198",
    doi = "10.1140/epjc/s10052-017-4793-x",
    journal = "Eur. Phys. J. C",
    volume = "77",
    number = "4",
    pages = "262",
    year = "2017"
}

@article{Degrande:2020evl,
    author = "Degrande, C{\'e}line and Durieux, Gauthier and Maltoni, Fabio and Mimasu, Ken and Vryonidou, Eleni and Zhang, Cen",
    title = "{Automated one-loop computations in the standard model effective field theory}",
    eprint = "2008.11743",
    archivePrefix = "arXiv",
    primaryClass = "hep-ph",
    reportNumber = "CERN-TH-2020-140, CP3-20-42",
    doi = "10.1103/PhysRevD.103.096024",
    journal = "Phys. Rev. D",
    volume = "103",
    number = "9",
    pages = "096024",
    year = "2021"
}

@article{DelDuca:1999iql,
    author = "Del Duca, Vittorio and Frizzo, Alberto and Maltoni, Fabio",
    title = "{Factorization of tree QCD amplitudes in the high-energy limit and in the collinear limit}",
    eprint = "hep-ph/9909464",
    archivePrefix = "arXiv",
    reportNumber = "DFTT-45-99",
    doi = "10.1016/S0550-3213(99)00657-4",
    journal = "Nucl. Phys. B",
    volume = "568",
    pages = "211--262",
    year = "2000"
}

@article{DelDuca:1999rs,
    author = "Del Duca, Vittorio and Dixon, Lance J. and Maltoni, Fabio",
    title = "{New color decompositions for gauge amplitudes at tree and loop level}",
    eprint = "hep-ph/9910563",
    archivePrefix = "arXiv",
    reportNumber = "SLAC-PUB-8294, DFTT-53-99",
    doi = "10.1016/S0550-3213(99)00809-3",
    journal = "Nucl. Phys. B",
    volume = "571",
    pages = "51--70",
    year = "2000"
}

@article{DelGratta:2025qyp,
    author = "Del Gratta, Morgan and Fabbri, Federica and Lamba, Priyanka and Maltoni, Fabio and Pagani, Davide",
    title = "{Quantum properties of H {\textrightarrow} VV$^{*}$: precise predictions in the SM and sensitivity to new physics}",
    eprint = "2504.03841",
    archivePrefix = "arXiv",
    primaryClass = "hep-ph",
    doi = "10.1007/JHEP09(2025)013",
    journal = "JHEP",
    volume = "09",
    pages = "013",
    year = "2025"
}

@article{DelGratta:2025xjp,
    author = "Del Gratta, Morgan and Fabbri, Federica and Grossi, Michele and Maltoni, Fabio and Pagani, Davide and Pelliccioli, Giovanni and Vicini, Alessandro",
    title = "{Z-boson quantum tomography at next-to-leading order}",
    eprint = "2509.20456",
    archivePrefix = "arXiv",
    primaryClass = "hep-ph",
    reportNumber = "COMETA-2025-41",
    doi = "10.1007/JHEP02(2026)056",
    journal = "JHEP",
    volume = "02",
    pages = "056",
    year = "2026"
}

@article{DelGratta:2026sbw,
    author = "Del Gratta, Morgan and Maltoni, Fabio and Pagani, Davide and Pelliccioli, Giovanni",
    title = "{Limitations of quantum tomography in Higgs-boson decays to four leptons}",
    eprint = "2609.25217",
    archivePrefix = "arXiv",
    primaryClass = "hep-ph",
    reportNumber = "COMETA-2026-37",
    month = "9",
    year = "2026"
}

@article{Demartin:2016axk,
    author = "Demartin, Federico and Maier, Benedikt and Maltoni, Fabio and Mawatari, Kentarou and Zaro, Marco",
    title = "{tWH associated production at the LHC}",
    eprint = "1607.05862",
    archivePrefix = "arXiv",
    primaryClass = "hep-ph",
    reportNumber = "MCNET-16-30, CP3-16-40, LPSC16158",
    doi = "10.1140/epjc/s10052-017-4601-7",
    journal = "Eur. Phys. J. C",
    volume = "77",
    number = "1",
    pages = "34",
    year = "2017"
}

@article{Denner:1991kt,
    author = "Denner, Ansgar",
    title = "{Techniques for calculation of electroweak radiative corrections at the one loop level and results for W physics at LEP-200}",
    eprint = "0709.1075",
    archivePrefix = "arXiv",
    primaryClass = "hep-ph",
    reportNumber = "PRINT-91-0349 (WURZBURG)",
    doi = "10.1002/prop.2190410402",
    journal = "Fortsch. Phys.",
    volume = "41",
    pages = "307--420",
    year = "1993"
}

@article{Denner:1992vza,
    author = "Denner, Ansgar and Eck, H. and Hahn, O. and Kublbeck, J.",
    title = "{Feynman rules for fermion number violating interactions}",
    reportNumber = "CERN-TH-6549-92",
    doi = "10.1016/0550-3213(92)90169-C",
    journal = "Nucl. Phys. B",
    volume = "387",
    pages = "467--481",
    year = "1992"
}

@article{Denner:1999gp,
    author = "Denner, Ansgar and Dittmaier, S. and Roth, M. and Wackeroth, D.",
    title = "{Predictions for all processes e+ e- ---{\ensuremath{>}} 4 fermions + gamma}",
    eprint = "hep-ph/9904472",
    archivePrefix = "arXiv",
    reportNumber = "BI-TP-99-10, PSI-PR-99-12",
    doi = "10.1016/S0550-3213(99)00437-X",
    journal = "Nucl. Phys. B",
    volume = "560",
    pages = "33--65",
    year = "1999"
}

@article{Denner:2000jv,
    author = "Denner, Ansgar and Pozzorini, Stefano",
    title = "{One loop leading logarithms in electroweak radiative corrections. 1. Results}",
    eprint = "hep-ph/0010201",
    archivePrefix = "arXiv",
    reportNumber = "PSI-PR-00-15, ZU-TH-17-00",
    doi = "10.1007/s100520100551",
    journal = "Eur. Phys. J. C",
    volume = "18",
    pages = "461--480",
    year = "2001"
}

@article{Denner:2001gw,
    author = "Denner, Ansgar and Pozzorini, Stefano",
    title = "{One loop leading logarithms in electroweak radiative corrections. 2. Factorization of collinear singularities}",
    eprint = "hep-ph/0104127",
    archivePrefix = "arXiv",
    reportNumber = "PSI-PR-01-06, ZU-TH-13-01",
    doi = "10.1007/s100520100721",
    journal = "Eur. Phys. J. C",
    volume = "21",
    pages = "63--79",
    year = "2001"
}

@article{Denner:2003wi,
    author = "Denner, Ansgar and Melles, M. and Pozzorini, S.",
    title = "{Two loop electroweak angular dependent logarithms at high-energies}",
    eprint = "hep-ph/0301241",
    archivePrefix = "arXiv",
    reportNumber = "PSI-PR-03-01, TTP-03-03",
    doi = "10.1016/S0550-3213(03)00307-9",
    journal = "Nucl. Phys. B",
    volume = "662",
    pages = "299--333",
    year = "2003"
}

@article{Denner:2003yg,
    author = "Denner, Ansgar and Dittmaier, S. and Roth, M. and Weber, M. M.",
    title = "{Electroweak radiative corrections to single Higgs boson production in e+ e- annihilation}",
    eprint = "hep-ph/0301189",
    archivePrefix = "arXiv",
    reportNumber = "KA-TP-2-2003, MPI-PHT-2003-03, PSI-PR-03-03",
    doi = "10.1016/S0370-2693(03)00370-8",
    journal = "Phys. Lett. B",
    volume = "560",
    pages = "196--203",
    year = "2003"
}

@article{Denner:2003yq,
    author = "Denner, Ansgar and Dittmaier, S. and Roth, M. and Weber, M. M.",
    title = "{Electroweak corrections to e+ e- ---{\ensuremath{>}} nu anti-nu H and e+ e- ---{\ensuremath{>}} t anti-t H}",
    eprint = "hep-ph/0310183",
    archivePrefix = "arXiv",
    reportNumber = "MPP-2003-112",
    doi = "10.1140/epjcd/s2003-03-702-3",
    journal = "Eur. Phys. J. C",
    volume = "33",
    pages = "S635--S637",
    year = "2004"
}

@article{Denner:2004iz,
    author = "Denner, Ansgar and Pozzorini, S.",
    title = "{An Algorithm for the high-energy expansion of multi-loop diagrams to next-to-leading logarithmic accuracy}",
    eprint = "hep-ph/0408068",
    archivePrefix = "arXiv",
    reportNumber = "SFB-CPP-04-31, TTP04-17, PSI-PR-04-09",
    doi = "10.1016/j.nuclphysb.2005.03.036",
    journal = "Nucl. Phys. B",
    volume = "717",
    pages = "48--85",
    year = "2005"
}

@article{Denner:2005fg,
    author = "Denner, Ansgar and Dittmaier, S. and Roth, M. and Wieders, L. H.",
    title = "{Electroweak corrections to charged-current e+ e- ---{\ensuremath{>}} 4 fermion processes: Technical details and further results}",
    eprint = "hep-ph/0505042",
    archivePrefix = "arXiv",
    reportNumber = "MPP-2005-23, PSI-PR-05-05",
    doi = "10.1016/j.nuclphysb.2011.09.001",
    journal = "Nucl. Phys. B",
    volume = "724",
    pages = "247--294",
    year = "2005",
    note = "[Erratum: Nucl.Phys.B 854, 504--507 (2012)]"
}

@article{Denner:2005nn,
    author = "Denner, Ansgar and Dittmaier, S.",
    title = "{Reduction schemes for one-loop tensor integrals}",
    eprint = "hep-ph/0509141",
    archivePrefix = "arXiv",
    reportNumber = "MPP-2005-84, PSI-PR-05-08",
    doi = "10.1016/j.nuclphysb.2005.11.007",
    journal = "Nucl. Phys. B",
    volume = "734",
    pages = "62--115",
    year = "2006"
}

@article{Denner:2006jr,
    author = "Denner, Ansgar and Jantzen, B. and Pozzorini, S.",
    title = "{Two-loop electroweak next-to-leading logarithmic corrections to massless fermionic processes}",
    eprint = "hep-ph/0608326",
    archivePrefix = "arXiv",
    reportNumber = "PSI-PR-06-10, MPP-2006-109",
    doi = "10.1016/j.nuclphysb.2006.10.014",
    journal = "Nucl. Phys. B",
    volume = "761",
    pages = "1--62",
    year = "2007"
}

@article{Denner:2008yn,
    author = "Denner, Ansgar and Jantzen, Bernd and Pozzorini, Stefano",
    title = "{Two-loop electroweak next-to-leading logarithms for processes involving heavy quarks}",
    eprint = "0809.0800",
    archivePrefix = "arXiv",
    primaryClass = "hep-ph",
    reportNumber = "PSI-PR-08-11, MPP-2008-89",
    doi = "10.1088/1126-6708/2008/11/062",
    journal = "JHEP",
    volume = "11",
    pages = "062",
    year = "2008"
}

@article{Denner:2014zga,
    author = "Denner, Ansgar and Lang, Jean-Nicolas",
    title = "{The Complex-Mass Scheme and Unitarity in perturbative Quantum Field Theory}",
    eprint = "1406.6280",
    archivePrefix = "arXiv",
    primaryClass = "hep-ph",
    doi = "10.1140/epjc/s10052-015-3579-2",
    journal = "Eur. Phys. J. C",
    volume = "75",
    number = "8",
    pages = "377",
    year = "2015"
}

@article{Denner:2016kdg,
    author = "Denner, Ansgar and Dittmaier, Stefan and Hofer, Lars",
    title = "{COLLIER: a fortran-based Complex One-Loop LIbrary in Extended Regularizations}",
    eprint = "1604.06792",
    archivePrefix = "arXiv",
    primaryClass = "hep-ph",
    reportNumber = "FR-PHENO-2016-003, ICCUB-16-016",
    doi = "10.1016/j.cpc.2016.10.013",
    journal = "Comput. Phys. Commun.",
    volume = "212",
    pages = "220--238",
    year = "2017"
}

@article{Denner:2017wsf,
    author = "Denner, Ansgar and Lang, Jean-Nicolas and Uccirati, Sandro",
    title = "{Recola2: REcursive Computation of One-Loop Amplitudes 2}",
    eprint = "1711.07388",
    archivePrefix = "arXiv",
    primaryClass = "hep-ph",
    doi = "10.1016/j.cpc.2017.11.013",
    journal = "Comput. Phys. Commun.",
    volume = "224",
    pages = "346--361",
    year = "2018"
}

@article{Denner:2019tmn,
    author = {Denner, Ansgar and Dittmaier, Stefan and Maierh{\"o}fer, Philipp and Pellen, Mathieu and Schwan, Christopher},
    title = "{QCD and electroweak corrections to WZ scattering at the LHC}",
    eprint = "1904.00882",
    archivePrefix = "arXiv",
    primaryClass = "hep-ph",
    reportNumber = "FR-PHENO-2019-001, Cavendish-HEP-19/05, TIF-UNIMI-2019-1,
  VBSCAN-PUB-02-19, TIF-UNIMI-2019-1, VBSCAN-PUB-02-19, Cavendish-HEP-19-05, TIF-UNIMI-2019-1",
    doi = "10.1007/JHEP06(2019)067",
    journal = "JHEP",
    volume = "06",
    pages = "067",
    year = "2019"
}

@article{Denner:2019vbn,
    author = "Denner, Ansgar and Dittmaier, Stefan",
    title = "{Electroweak Radiative Corrections for Collider Physics}",
    eprint = "1912.06823",
    archivePrefix = "arXiv",
    primaryClass = "hep-ph",
    reportNumber = "FR-PHENO-019",
    doi = "10.1016/j.physrep.2020.04.001",
    journal = "Phys. Rept.",
    volume = "864",
    pages = "1--163",
    year = "2020"
}

@article{Denner:2020bcz,
    author = "Denner, Ansgar and Pelliccioli, Giovanni",
    title = "{Polarized electroweak bosons in ${\bf \text{W}^+\text{W}^-}$ production at the LHC including NLO QCD effects}",
    eprint = "2006.14867",
    archivePrefix = "arXiv",
    primaryClass = "hep-ph",
    doi = "10.1007/JHEP09(2020)164",
    journal = "JHEP",
    volume = "09",
    pages = "164",
    year = "2020"
}

@article{Denner:2020zit,
    author = "Denner, Ansgar and Franken, Robert and Pellen, Mathieu and Schmidt, Timo",
    title = "{NLO QCD and EW corrections to vector-boson scattering into ZZ at the LHC}",
    eprint = "2009.00411",
    archivePrefix = "arXiv",
    primaryClass = "hep-ph",
    reportNumber = "Cavendish-HEP-20/11, VBSCAN-PUB-09-20",
    doi = "10.1007/JHEP11(2020)110",
    journal = "JHEP",
    volume = "11",
    pages = "110",
    year = "2020"
}

@article{Denner:2024yut,
    author = "Denner, Ansgar and Rode, Stefan",
    title = "{Automated resummation of electroweak Sudakov logarithms in diboson production at future colliders}",
    eprint = "2402.10503",
    archivePrefix = "arXiv",
    primaryClass = "hep-ph",
    doi = "10.1140/epjc/s10052-024-12879-3",
    journal = "Eur. Phys. J. C",
    volume = "84",
    number = "5",
    pages = "542",
    year = "2024"
}

@article{Denner:2026phn,
    author = "Denner, A. and Lombardi, D. and Lopez Portillo Chavez, S. and Pellen, M. and Pelliccioli, G.",
    title = "{MoCaNLO: a Monte Carlo integrator for NLO calculations}",
    eprint = "2602.19842",
    archivePrefix = "arXiv",
    primaryClass = "hep-ph",
    reportNumber = "COMETA-2026-03, FR-PHENO-26-04",
    doi = "10.1140/epjc/s10052-026-15752-7",
    journal = "Eur. Phys. J. C",
    volume = "86",
    number = "8",
    pages = "1011",
    year = "2026"
}

@article{Dercks:2016npn,
    author = "Dercks, Daniel and Desai, Nishita and Kim, Jong Soo and Rolbiecki, Krzysztof and Tattersall, Jamie and Weber, Torsten",
    title = "{CheckMATE 2: From the model to the limit}",
    eprint = "1611.09856",
    archivePrefix = "arXiv",
    primaryClass = "hep-ph",
    reportNumber = "CTPU-16-36, CSIC-16-116, TTK-16-47",
    doi = "10.1016/j.cpc.2017.08.021",
    journal = "Comput. Phys. Commun.",
    volume = "221",
    pages = "383--418",
    year = "2017"
}
